\documentclass[twoside,11pt]{article}

\usepackage{amsmath,amsthm}
\usepackage[preprint]{jmlr2e}
\usepackage{mathtools}
\usepackage{microtype}
\usepackage{booktabs}
\usepackage{tabularx,array}
\usepackage{enumitem}
\usepackage{tikz}
\usetikzlibrary{arrows.meta}
\usepackage{algorithm}
\usepackage{algpseudocode}
\makeatletter
\providecommand{\theHALG@line}{}
\newcommand{\schedulelineids}{\renewcommand{\theHALG@line}{schedule.\arabic{ALG@line}}}
\renewcommand{\theHALG@line}{\thealgorithm.\arabic{ALG@line}}
\makeatother

\usepackage[capitalize,noabbrev,nameinlink]{cleveref}
\setlist[itemize]{leftmargin=1.4em,itemsep=5pt,topsep=5pt}

\hypersetup{hidelinks,hypertexnames=false}

\renewenvironment{proof}[1][Proof]{\par\noindent{\bf #1\ }}{\ifhmode\unskip\nobreak\else\noindent\fi\hfill\BlackBox\par\addvspace{2mm}}

\newcommand{\pc}[1]{\,\textsuperscript{[#1]}}
\providecommand{\Description}[2][]{}

\newcommand{\I}{\mathcal I}
\newcommand{\E}{\mathbb E}
\newcommand{\OPT}{\mathrm{OPT}}
\newcommand{\minus}{\setminus}
\newcommand{\pt}{\operatorname{pt}}
\newcommand{\ind}{\mathbf 1}

\title{Submodular Maximization over \texorpdfstring{\(p\)}{p}-Systems\texorpdfstring{\\}{ }in One Random Pass}

\author{\name Vaneet Aggarwal \email vaneet@purdue.edu \\
       \addr Purdue University\\
       West Lafayette, Indiana, USA}

\begin{document}

\maketitle

\begin{abstract}
We study linear, monotone submodular, and nonmonotone submodular maximization in one random pass with memory near-linear in the rank. We consider general \(p\)-systems in polynomial and fixed-parameter time, and \(p\)-extendible, matroid \(p\)-parity, and \(p\)-exchange systems in polynomial time. For \(p\ge3\) we improve the previous upper bound in 14 of these 15 cases and the previous lower bound in 13. For linear objectives our upper and lower bounds then match in four of the five settings.

On parity and exchange systems the optimal linear factor is \(p\), attainable in polynomial time for fixed \(p\). On general systems we determine the optimal linear factor in fixed-parameter time exactly, and it is \(p+(2+o(1))/p\). In polynomial time we determine the optimal factor for every \(p\ge3\), and it lies between \(p+1-1/(p+1)\) and \(p+1-1/(p+2)\). At \(p=2\) it lies between \(2.682\) and \(2.726\).

For monotone objectives on general systems and \(p\ge3\) we reduce the polynomial-time factor from \(2p+2\) to at most \(p+4.14\). For nonmonotone objectives we obtain \(p+(1+o(1))\log p\). On parity and exchange systems our polynomial-time algorithms attain a monotone factor strictly below \(p+1\), which was the previous guarantee of exhaustive search, and a nonmonotone factor below \(p+2\) when \(p\ge4\). For nonmonotone objectives no algorithm with small memory and polynomially many queries can go below \(p+1\).
\end{abstract}


\clearpage
\setcounter{tocdepth}{2}
\tableofcontents
\clearpage

\section{Introduction}\label{sec:intro}

Consider choosing items for a recommendation list from a large collection that is read once. The list may contain only a limited number of items
per topic, per source, and per price range, and each new item adds less value when similar items are already on the list. If each item has one topic, one source, and one price range, then each family of limits is a partition matroid. A feasible list is therefore independent in three matroids, and its value is a submodular function. Such problems also arise
in data summarization and feature selection. When every remaining item can be inspected after each choice, the greedy algorithm has a provable guarantee. A streaming algorithm instead sees each item once and can store only a few of them, so it may discard an
item before learning that the item is useful. When the items arrive in uniformly random order, a short prefix is a representative sample of the
whole input, and the algorithm can use this sample to decide which later items to store.

How much of the greedy guarantee survives in one random pass? Even for linear objectives the answer was not known. Consider maximum weight in the intersection of three matroids, where greedy is within a factor three of the optimum. One random pass was known to attain \(3+\varepsilon\), but only by an exhaustive search over the stored items. A \(3\)-system is a less structured constraint for which greedy also has factor three. There the best known factors were four with exhaustive search and six in polynomial time, and no lower bound above three was known.

\subsection{Problem, previous bounds, and questions}\label{sec:question}

A \emph{\(p\)-system} is a nonempty family of feasible sets that is closed under taking subsets and
satisfies the following size condition. Within every subset of the ground set, any two
inclusion-maximal feasible sets differ in size by a factor of at most \(p\). The \emph{rank} is the
largest size of a feasible set. The input is a uniformly random permutation of \(n\) elements,
which we call \emph{records} because the algorithm stores them explicitly, together with an upper
bound \(r\) on the rank. The goal is a feasible set \(S\) of large value using memory near-linear in
\(r\) for fixed \(p\) and accuracy. An algorithm has \emph{factor} \(\alpha\) if the expected value of
its output is at least the optimum divided by \(\alpha\), so smaller factors are better.

Feasibility is tested by one membership oracle for the whole family, called the \emph{common
feasibility oracle}. For an intersection of matroids, this oracle reports whether all constraints
hold and does not name a violated one. Our algorithms query objective values only on feasible sets. An
objective is \emph{submodular} if the marginal value of a record cannot increase as the set to which it
is added grows, and it is \emph{monotone} if all marginal values are nonnegative. We consider
nonnegative linear objectives (L), nonnegative monotone submodular objectives (MS), and all
nonnegative submodular objectives (NS). \Cref{sec:prelim} gives the formal model.

\paragraph{Classes of constraints.}
We study \(p\)-systems and three classes with more structure. A \(p\)-system is \emph{\(p\)-extendible} if a record can enter a feasible set after at most \(p\) deletions, and the
deletions can avoid any prescribed subset that remains feasible with the new record. In a \emph{matroid
\(p\)-parity} system, each record is a bundle of at most \(p\) points of an underlying matroid, the bundles are
disjoint, and a set of records is feasible when the union of its bundles is independent. This class
includes intersections of \(p\) matroids and, more generally, \(p\)-matchoids. In a \emph{\(p\)-exchange system}~\citep{FNSW11}, several records can enter a feasible set at the same time, each after at most \(p\) deletions, and no deletion is needed for more than \(p\) of them. \Cref{eq:exchange} gives the precise condition. Both of these classes are \(p\)-extendible.

\paragraph{Previous bounds.}
Offline greedy has factor \(p\) for L and \(p+1\) for MS on every
\(p\)-system~\citep{Jen76,FNW78}. For one random pass, the best previous bounds are due to
\citet[Proposition~1.3, Corollary~1.4, and Table~1]{BFLS26}, abbreviated BFLS. Their
algorithm builds a solution from a short sample and stores each later record that would have improved
some choice in that solution. An offline algorithm then runs on the stored records, and its factor is
added to a charge for the sample. In polynomial time this gives \(2p\) for L and
\(2p+2\) for MS on general \(p\)-systems. With exact search over the stored records it gives \(p+1\) and \(p+2\) on general \(p\)-systems, and \(p\) and \(p+1\) on matroid parity and exchange systems. The search takes \emph{fixed-parameter
time} (FPT), which means a running time \(F(r,p,1/\varepsilon)\operatorname{poly}(n)\) for some
function \(F\).

The feasibility oracle matters for the comparison with other work. On \(p\)-matchoids,
\citet{Shadravan20} attains the factor \((p+1)/(1-e^{-(p+1)})\) for MS in one random pass when each matroid has its own oracle. This is about \(4.0746\) at \(p=3\). Our algorithms receive only the common oracle.

\paragraph{Questions.}
These bounds leave three questions open.
\begin{enumerate}[label=(Q\arabic*),itemsep=1pt,topsep=4pt]
\item On matroid parity and exchange systems, can a polynomial-time algorithm match exhaustive search?
\item Can any algorithm with small memory go below the greedy factors \(p\) and \(p+1\)?
\item On general \(p\)-systems, can one random pass attain the greedy factor at all, and what is the price of polynomial time?
\end{enumerate}

\subsection{Results and comparison with prior work}\label{sec:contributions}

We study the three objectives in five settings, where fixed-parameter time is considered separately only on general systems:
\begin{enumerate}[label=(\arabic*),itemsep=1pt,topsep=4pt]
\item general \(p\)-systems in polynomial time,
\item general \(p\)-systems in fixed-parameter time,
\item \(p\)-extendible systems in polynomial time,
\item matroid \(p\)-parity systems in polynomial time,
\item \(p\)-exchange systems in polynomial time.
\end{enumerate}
In settings (4) and (5), some of our algorithms are polynomial only for fixed \(p\).

\begin{table}[!t]
\caption{Factors of one uniform random pass with memory near-linear in the rank, for \(p\ge2\) and five settings. Smaller is better. Bold entries mark matching lower and upper bounds, which hold for L in setting (1) with \(p\ge3\) and in settings (2), (4), and (5) with \(p\ge2\). The last two columns evaluate the bounds at \(p=3\), where the arrows lead from the prior upper bound to ours.}
\label{tab:comparison}
\centering\footnotesize
\setlength{\tabcolsep}{1.2pt}
\renewcommand{\arraystretch}{1.08}
\newcommand{\ubref}[2]{\,{\scriptsize[\ref{#1}#2]}}
\newcommand{\resultgroup}[1]{\multicolumn{7}{@{}l}{\textit{#1}}\\[1pt]}
\begin{tabular*}{\linewidth}{@{\extracolsep{\fill}}lcccccc@{}}
\toprule
 & \multicolumn{2}{c}{Prior work} &\multicolumn{2}{c}{This paper [theorem]} &\multicolumn{2}{c}{Values at \(p=3\)}\\
\cmidrule(lr){2-3}\cmidrule(lr){4-5}\cmidrule(l){6-7}
 & Lower & Upper & Lower & Upper & Lower & Upper\\
\midrule
\resultgroup{(1) General \(p\)-systems, polynomial time}
L  & \(p\)\pc{b} & \(2p\)\pc{a} & \(\boldsymbol{Q_p}^{*}\)\ubref{thm:lower}{(ii)} & \(\boldsymbol{Q_p}\)\ubref{thm:explicit}{(i)} & \(\mathbf{3.789}\) & \(6\to\mathbf{3.789}\)\\
MS & \(h_p\)\pc{b} & \(2p+2\)\pc{a} & \(Q_p\)\(^{*}\)\ubref{thm:lower}{(ii)} & \(p+4.14\)\ubref{thm:explicit}{(i)} & \(3.789\) & \(8\to5.051\)\\
NS & \(h_p\)\pc{b} & \(2p+O(\sqrt p)\)\pc{a,b} & \(p+1\)\ubref{thm:lower}{(iv)} & \(p+(1+o(1))\log p\)\ubref{thm:explicit}{(i)} & \(4\) & \(13\to7.692\)\\
\midrule
\resultgroup{(2) General \(p\)-systems, fixed-parameter time}
L  & \(p\)\pc{c} & \(p+1\)\pc{a} & \(\boldsymbol{p+1/I_p}\)\ubref{thm:lower}{(ii)} & \(\boldsymbol{p+1/I_p}\)\ubref{thm:explicit}{(iii)} & \(\mathbf{3.354}\) & \(4\to\mathbf{3.354}\)\\
MS & \(p\)\pc{c} & \(p+2\)\pc{a} & \(h_p\)\ubref{thm:lower}{(iii)} & \(p+1+\min\{\frac25,\frac{6.2}{p+3}\}\)\ubref{thm:explicit}{(iii)} & \(3.527\) & \(5\to4.3539\)\\
NS & \(p\)\pc{c} & \(p+2\)\pc{a} & \(h_p\)\ubref{thm:lower}{(iii)} & \(p+2\)\pc{a} & \(3.527\) & \(5\to5\)\\
\midrule
\resultgroup{(3) \(p\)-extendible systems, polynomial time}
L  & \(p\)\pc{b} & \(2p\)\pc{a} & \(p\)\ubref{thm:lower}{(i)} & \(Q_p^{\rm ext}\le p+\frac12+\frac1{11p}\)\ubref{thm:explicit}{(ii)} & \(3\) & \(6\to3.5295\)\\
MS & \(h_p\)\pc{b} & \(2p+2\)\pc{a} & \(h_p\)\ubref{thm:lower}{(iii)} & \(p+1.89\)\ubref{thm:explicit}{(ii)} & \(3.527\) & \(8\to4.8145\)\\
NS & \(h_p\)\pc{b} & \(2p+3+\frac1p\)\pc{a,b} & \(p+1\)\ubref{thm:lower}{(iv)} & \(p+3+\frac{1.4}p\)\ubref{thm:explicit}{(ii)} & \(4\) & \(9.334\to6.4194\)\\
\midrule
\resultgroup{(4) Matroid \(p\)-parity systems, polynomial time (for fixed \(p\) in MS and NS)}
L  & \(c_p\)\pc{d,e} & \(p-1+(p+1)\log2\)\(^{\ddagger}\)\pc{a,f} & \(\boldsymbol{p}\)\ubref{thm:lower}{(i)} & \(\boldsymbol{p}\)\ubref{thm:structured}{(i)} & \(\mathbf{3}\) & \(4.773\to\mathbf{3}\)\\
MS & \(h_1\)\pc{b,e} & \(2p+1\)\pc{a} & \(h_p\)\ubref{thm:lower}{(iii)} & \(<p+1\)\ubref{thm:strict}{} & \(3.527\) & \(7\to3.999999433\)\\
NS & \(2.125\)\pc{g,e} & \(2p+2+\frac1p\)\pc{a,b} & \(p+1\)\ubref{thm:lower}{(iv)} & \(<p+2\)\(^{\dagger}\)\ubref{thm:structured}{(iii)} & \(4\) & \(8.334\to5.0135\)\\
\midrule
\resultgroup{(5) \(p\)-exchange systems, polynomial time for fixed \(p\)}
L  & \(c_p\)\pc{d,e} & \((3p-1)/2\)\pc{a,h} & \(\boldsymbol{p}\)\ubref{thm:lower}{(i)} & \(\boldsymbol{p}\)\ubref{thm:structured}{(ii)} & \(\mathbf{3}\) & \(4\to\mathbf{3}\)\\
MS & \(h_1\)\pc{b,e} & \((3p+3)/2\)\pc{a,i} & \(h_p\)\ubref{thm:lower}{(iii)} & \(<p+1\)\ubref{thm:strict}{} & \(3.527\) & \(6\to3.999996882\)\\
NS & \(2.125\)\pc{g,e} & \(2p+1+\frac1{p-1}\)\pc{a,j} & \(p+1\)\ubref{thm:lower}{(iv)} & \(<p+2\)\(^{\dagger}\)\ubref{thm:structured}{(iii)} & \(4\) & \(7.5\to5.0135\)\\
\bottomrule
\end{tabular*}

\smallskip
\begin{minipage}{\linewidth}\footnotesize
L, MS, and NS denote linear, monotone submodular, and nonnegative submodular objectives. The numbers \(Q_p\), \(Q_p^{\rm ext}\), and \(I_p\approx(p+3)/2\) are defined in \cref{sec:statements}, and \(p+1-\frac1{p+1}\le Q_p\le p+1-\frac1{p+2}\). The number \(h_p=1/(1-e^{-1/p})\) lies between \(p+\frac12\) and \(p+1\) for \(p\ge2\).
($*$) The lower bound \(Q_p\) holds for \(p\ge3\), and for L it then matches the upper bound. For \(p=2\) the lower bound is above \(2.682\) for both L and MS, and for L the upper bound \(Q_2\) is below \(2.726\).
(\(\dagger\)) For \(p\ge4\). At \(p=2\) and \(p=3\) the factors are below \(4.06123\) and \(5.0135\).
(\(\ddagger\)) For \(p\ge3\). At \(p=2\) greedy gives the smaller factor \(3\), and \cref{sec:related} discusses better factors with a degree that depends on the accuracy.
The numbers \(1\le c_p<1.03\) and the special cases of prior bounds are explained in \cref{sec:related}.
Upper bounds allow an arbitrary additive \(\varepsilon\). Our upper values at \(p=3\) in settings (1) to (3) are \cref{thm:explicit}(iv). Matching bounds at \(p=3\) are rounded to the nearest displayed decimal place. The other lower bounds are rounded down, and the other upper bounds are rounded up.
Sources: [a]~\citet{BFLS26}, [b]~\citet{FHK23}, [c]~\citet{BV14}, [d]~\citet{CC06},
[e]~\citet{HM26}, [f]~\citet{FW26}, [g]~\citet{AL26},
[h]~\citet{FNSW11}, [i]~\citet{Ward12}, and [j]~\citet{Fel13}.
\end{minipage}
\Description{For each of five settings and three objectives, the table gives prior and new lower and upper bounds and their values at p = 3.}
\end{table}

\Cref{tab:comparison} lists the previous and the new bounds. For \(p\ge3\) we improve 14 of the 15 upper bounds and 13 of the 15 lower bounds. The exception among the upper bounds is NS in setting (2), where we retain the BFLS guarantee. The exceptions among the lower bounds are L and MS in setting (3). There the values \(p\) and \(h_p\) were known for polynomially many queries, and we show that they also hold
with unrestricted computation when the memory is near-linear in the rank. For L the upper and lower bounds match up to the additive \(\varepsilon\) in setting (1) for \(p\ge3\) and in settings (2), (4), and (5) for \(p\ge2\).
Every lower bound in the table holds for algorithms with memory near-linear in \(r\), and the lower bounds in setting (2) hold for unrestricted computation. \Cref{sec:statements} states the four theorems behind the table, and \cref{sec:general,sec:algorithm,sec:ms-proof,sec:lowerbounds} prove them. The following paragraphs answer the three questions.

\paragraph{Matroid parity and exchange systems, settings (4) and (5).}
The answer to (Q1) is yes for L and MS. For L we attain the factor \(p\) in polynomial time, where the previous factors were about \(1.69p\) on parity systems and \(1.5p\) on exchange systems for \(p\ge3\) (\cref{sec:related} discusses \(p=2\)). For MS we improve on the factor \(p+1\) of exhaustive search. For NS and \(p\ge4\) our factor is below \(p+2\), while the previous polynomial-time factors were about \(2p\). Exhaustive search gives \(p+1\) for NS, and we do not know whether polynomial time suffices for this factor.

The answer to (Q2) depends on the objective. For L no algorithm with small memory can go below \(p\), so our factor is optimal. This separates one random pass from offline computation, since offline local search attains about \((p+1)/2\) on \(p\)-exchange systems~\citep{FNSW11}. For MS a factor below \(p+1\) is possible, and we attain one. The saving is exponentially small in \(p\) by \cref{lem:strict-size}, and the lower bound \(h_p\) limits any saving to less than one half. For NS no algorithm with polynomially many queries can go below \(p+1\).

\paragraph{General \(p\)-systems, settings (1) and (2).}
For L the answer to the first part of (Q3) is no. Even with unrestricted computation the greedy factor \(p\) is out of reach. In fixed-parameter time the optimum is \(p+1/I_p\approx p+2/(p+3)\), which lies between the factors \(p\) and \(p+1\) known before. In polynomial time the optimum for \(p\ge3\) is \(Q_p\), where the previous upper bound was \(2p\) and the known lower bound was \(p\). Since \(p+1-Q_p\) tends to zero, the price of polynomial time is almost one in the factor for large \(p\). The only open linear case on general systems is \(p=2\) in polynomial time, where our bounds are \(2.682\) and \(2.726\) (\cref{cor:linear-gaps}).

For MS in polynomial time and \(p\ge3\) we reduce \(2p+2\) to at most \(p+4.14\), so the leading constant drops from two to one, which is optimal. At \(p=2\) the factor drops from \(6\) to below \(4.236\) by \cref{thm:explicit}(i). In fixed-parameter time the factor drops from \(p+2\) to at most \(p+1+\min\{2/5,6.2/(p+3)\}\) for \(p\ge2\), and the gap to the lower bound \(h_p\) tends to one half. For NS in polynomial time the excess over the lower bound \(p+1\) is logarithmic in \(p\) instead of linear.

\paragraph{Extendible systems, setting (3).}
For each objective we reduce the previous factor of about \(2p\) to within a constant of \(p\). The gap between our bounds is slightly more than \(\frac12\) for L, at most \(1.39\) for MS, and at most \(2+\frac{1.4}p\) for NS.

\subsection{Technical novelty}\label{sec:overview}

Our algorithms build on the filter of BFLS. A greedy solution built from a short sample, called a \emph{seed}, assigns a threshold to
each of its positions, and a later record is stored if it would have beaten the threshold at some position. The stored records form the
\emph{pool}. BFLS runs an offline algorithm on the pool after the pass, so its factor is the sum of the offline factor and a charge for the records that the sample missed. This sum is the reason for the leading constant two in the previous polynomial-time bounds on general systems. Our improvements come from paying for both losses with the same gain.

\paragraph{Stored records compete again.}
On a general \(p\)-system, a stored record causes a charge because it passed the test of a seed that is already complete. We build several seeds during the pass and let each stored record compete again in the later ones. When it wins a position, its full marginal value pays part of the charge. We may also discount its score. The solution then still gains the full marginal, while the other records need to beat only the discounted score.

For linear objectives the score of a record increases from seed to seed, and it depends on the time at which the record first passed a test. We choose the score so that the expected charge per unit weight is at most the probability that \(p\) independent arrivals all miss a time interval. An identity for sums of waiting times then bounds the total weight of the optimal records that have passed a test by any given time. On general systems the resulting factors are optimal, in polynomial time for \(p\ge3\) and with exact search for \(p\ge2\), because the same waiting times limit every algorithm in our lower bounds.

\paragraph{Capped scores for submodular objectives.}
For submodular objectives, a win of one record also changes which later records are stored, and this effect can spread to all later seeds. We cap the score of each stored record by a multiple of a marginal observed at its arrival. A win at a small score can then affect only competitors with small scores (\cref{lem:first-difference}), and the gain of the win covers this effect as well. For MS each stored record competes in every later seed with a discount that decreases with its age, which keeps the excess over \(p+1\) bounded. For NS every offer also raises the probability that a record enters a seed, and this can lower the value of the union with an optimum. We therefore make only a few capped offers, and the excess becomes logarithmic.

\paragraph{One charge for rejected and competing records.}
On matroid parity, an optimal record can fail the test of the seed, or it can lose to other records of the pool. BFLS bounds the two losses separately, which gives \((p-1)+p\) for L. We charge both to decreases of matroid rank at each weight level, and the total decrease is at most \(p\) times the weight of the seed. A general exchange system has no such rank function. There we insert two records together when both require the same deletion, so that this deletion is charged once.

\paragraph{Prices and recovered value.}
For submodular objectives, deleting two records can cost more than the sum of the two separate losses. We value the records of a solution in insertion order, which bounds the loss of any deleted group. Each record also carries a price equal to part of the gain made when it entered, and a later exchange that deletes the record must cover this price. The prices accelerate the exchange process of \citet{Shadravan20}, and a random starting solution handles NS. Our conditional sampling argument extends that of \citet[Appendix~C]{LRVZ21} from an empty start to a start built in several phases.

With one insertion per exchange, the factor for MS stays above \(p+1\), because a stored optimal record may add nothing to a solution that already covers its value. Two new arguments bring the factor below \(p+1\). First, an exchange may insert stored records whose value was covered by a record that is being deleted, and a potential function measures how much value can be recovered in this way. Second, the sample is compared at a random subset of each prefix, which increases the credit for records that several choices block.

\paragraph{Lower bounds for arbitrary encodings of the memory.}
An algorithm may encode its memory arbitrarily, so counting the records that it stores does not give a lower bound. We count instead the names of earlier records that can be recovered from \(s\) bits of memory. For unit weights, detecting a repeated color gives the bound \(p\) even for several passes.

For linear objectives on general systems, we adapt the layers of the adversarial-order construction of BFLS (Section~6) to random order. Records in a layer occupy slots of size \(p\), and a set earns one place for each slot it reaches. Progress therefore depends on the first usable arrival among \(p\) records. For polynomially many queries and \(p\ge3\) we divide the earlier layers into many disjoint groups, and the number of records that a solution takes from each group determines how many records of the next layer it may add. One insertion changes the contribution of only one group, and this keeps the family a \(p\)-system. At \(p=2\) we instead change which slots a test counts. As new slots become recognizable, the test stops counting the earliest ones, so it covers at most half of the layer. A solution can then always hold half a layer of arbitrary records, and this makes the family a \(2\)-system with single layers. The slots that are no longer counted need not be filled, which is why the bound stays slightly below \(Q_2\).

For submodular objectives, hidden blocks give the bound \(h_p\) for unrestricted computation on all our classes, where \citet{FHK23} proved it for polynomially many queries on extendible systems. A second coloring raises the bound for NS to \(p+1\) for polynomially many queries.

\subsection{Statements of the theorems}\label{sec:statements}

Throughout the paper, \(\log\) is the natural logarithm and \([x]_+=\max\{0,x\}\).
Memory is counted in words, each of which holds one record, one oracle answer, or a number of \(O(\log n)\) bits. The notation \(\widetilde O\)
suppresses factors that are logarithmic in the displayed parameters and in \(n\).

\paragraph{General and extendible systems.}
Our first theorem covers settings (1) to (3). For all three objectives on extendible systems, the additive
loss above \(p\) is bounded independently of \(p\). On general systems it is below one for L, bounded by an absolute constant
for MS, and at most logarithmic in \(p\) for NS.

To describe the linear factors, suppose that \(p\) records arrive at independent uniform times in \([0,1]\). The time until the first of them arrives is the minimum of \(p\) uniform draws, and it has mean \(1/(p+1)\).
We repeat this experiment independently and let \(T_k\) be the sum of the first \(k\) waiting times, with \(T_0=0\). Let
\begin{equation}\label{eq:intro-wait}
 F_k(t)=\Pr(T_k\le t),\qquad V(t)=\sum_{k\ge0}F_k(t),\qquad
 I_p=\int_0^1 V(t)\,dt .
\end{equation}
Thus \(V(t)\) is the expected number of the times \(T_0,T_1,\ldots\) up to time \(t\), and \(I_p\) is its average over \([0,1]\). Since the mean waiting time is \(1/(p+1)\), \(V(1)\) is close to \(p+2\) and \(I_p\) is close to \((p+3)/2\) (\cref{lem:renewal}).
For \(p\ge2\) the linear factors are
\[
 Q_p=p+\frac{p}{V(1)-1},\qquad Q_p^{\rm pool}=p+\frac1{I_p}.
\]
The first lies between \(p+1-\frac1{p+1}\) and \(p+1-\frac1{p+2}\), and the second is about \(p+2/(p+3)\). For example, \(Q_3\approx3.789\) and \(Q_3^{\rm pool}\approx3.354\).
For extendible systems let \(N(x)\) be the expected number of partial sums at most \(x\), including the empty sum, when the waiting times are independent and uniform on \([0,1]\). The linear factor on these systems is \(Q_p^{\rm ext}=p+p/(N(p)-1)\) for \(p\ge2\). The number \(N(p)\) differs from \(2p+\frac23\) by less than \(2^{-p}\) (\cref{lem:uniform-count}), so \(Q_p^{\rm ext}\) is slightly above \(p+\frac12\).
A \(1\)-system is a matroid, on which a streaming version of greedy is optimal, and we put \(Q_1=Q_1^{\rm pool}=Q_1^{\rm ext}=1\).

For submodular objectives the algorithms divide the pass into phases, build one solution at the start of each phase, and offer the stored records to the later solutions. The more phases we can use, the smaller is the charge per solution. Two numbers of phases, \(k\) and \(J\), appear in the bounds. Let
\begin{equation}\label{eq:phase-numbers}
 \begin{aligned}
 d&=\frac1{1-(p+1)^{-1/p}},& m&=\lfloor d\rfloor,\\
 k&=m+\frac{p+1}p\left(1-\left(\frac md\right)^p\right),\qquad&
 J&=\Bigl\lfloor\frac{17p+51}{40}\Bigr\rfloor+1 .
 \end{aligned}
\end{equation}
A phase of length \(1/d\) contains none of \(p\) independent uniform arrivals with probability \(1/(p+1)\). The pass holds \(m\) such phases and one shorter phase, and \(k\) counts the shorter phase as a fraction of a full one. We have \(d\le k\le m+1\), so \(k\) grows like \(p/\log p\). The second number \(J\) belongs to an algorithm that offers each stored record in all later phases, and it grows like \(17p/40\). For example, \(k\approx2.79\) at \(p=3\), and \(k\approx22.5\) and \(J=44\) at \(p=100\).

The first two parts of the theorem give polynomial-time guarantees. The third part allows exact search on the stored records, and the last part evaluates our bounds at \(p=3\).

\begin{theorem}[General and extendible systems]\label{thm:explicit}
Let \(p\ge1\) be an integer, let \(\varepsilon>0\), and let \(k\) and \(J\) be the numbers in \cref{eq:phase-numbers}. The terms with \(J\) apply only for \(p\ge18\).
For families of rank at most \(r\), one uniform random pass attains the
following factors.
\begin{enumerate}[label=(\roman*)]
\item On every \(p\)-system, in polynomial time with exponent independent of \(p\),
\[
\begin{aligned}
 &Q_p+\varepsilon &&\text{for L},\\
 &p+1+\min\left\{\frac{157}{50},\ \frac{p+1}{k},\ \frac{527(p+1)}{400J-527}\right\}+\varepsilon &&\text{for MS},\\
 &\min\Bigl\{p+1+\min_{j\in\mathbb Z,\,j\ge1}\Bigl(j+\frac{2p+1}j\Bigr),\ (p+1)\Bigl(1+\frac2{k-1}\Bigr)\Bigr\}+\varepsilon
   &&\text{for NS}.
\end{aligned}
\]
In particular the MS factor is at most \(p+4.14+\varepsilon\). For NS the factor is also at most \(p+1+(1+o(1))\log p+\varepsilon\) as \(p\to\infty\).
\item On every \(p\)-extendible system, in polynomial time with exponent independent of \(p\), the factors
\(Q_p^{\rm ext}+\varepsilon\le p+\frac12+\frac1{11p}+\varepsilon\) for L, \(p+1.89+\varepsilon\) for MS, and \(p+3+\frac{1.4}p+\varepsilon\) for NS and \(p\ge2\). For \(p\ge23\) the NS factor is below \(p+3+\varepsilon\). For all sufficiently large \(p\), the factors for MS and NS are below \(p+1.77+\varepsilon\) and \(p+2.795+\varepsilon\), respectively.
\item On every \(p\)-system, in fixed-parameter time, the factors
\[
\begin{aligned}
 &Q_p^{\rm pool}+\varepsilon\le p+\frac{2}{p+3-2/(p+2)}+\varepsilon &&\text{for L},\\
 &p+1+\min\left\{\frac25,\frac{2}{k+1},\frac{527}{200J}\right\}+\varepsilon &&\text{for MS, }p\ge2.
\end{aligned}
\]
For MS at \(p=1\) the factor is \(2+32/57+\varepsilon\). For all \(p\ge1\) the MS factor is at most \(p+1+\frac{6.2}{p+3}+\varepsilon\).
\item At \(p=3\), our factors for MS and NS in the last column of \cref{tab:comparison} for settings (1) to (3), up to an additive \(\varepsilon\). For L the factors are \(Q_3<3.790\), \(Q_3^{\rm pool}<3.354\), and \(3.5295\) in settings (1), (2), and (3), again up to \(\varepsilon\).
\end{enumerate}
Every algorithm uses \(\widetilde O(r\operatorname{poly}(p,1/\varepsilon))\) words on every execution and requires only
the common feasibility oracle and value queries on feasible sets.
\end{theorem}

The three terms for MS on general systems come from three algorithms. The term with \(k\) has an excess over \(p+1\) that grows like \(\log p\), and it is below \(3\) for \(p\le17\). The term with \(J\) has a bounded excess that tends to \(3.1\), and it is below \(3.14\) for \(p\ge66\). For the values of \(p\) in between, a record can compete sooner if we know when it first passed a test, and this gives the constant \(\frac{157}{50}\) (\cref{lem:ext-delay}).

For a given \(p\) the algorithms can choose the phase lengths and the weights of the solutions before the pass. Part (iv) gives the improved bounds obtained this way at \(p=3\).
The algorithm in part (iii) searches exhaustively over the stored records. For NS on general systems, the best fixed-parameter factor that we know is \(p+2+\varepsilon\) of BFLS
(Corollary~1.4).

\paragraph{Parity and exchange systems.}
Our second theorem covers settings (4) and (5). Matroid \(p\)-parity and \(p\)-exchange systems share one property, which we state first. A down-closed family \(\I\) has the
\emph{bounded-exchange property} if, for all \(S,O\in\I\), there are
sets \(Y_o\subseteq S\minus O\), one for each \(o\in O\minus S\), such that
\begin{equation}\label{eq:exchange}
\begin{split}
|Y_o|&\le p,\qquad (S\minus Y_o)\cup\{o\}\in\I,\\
\bigl|\{o\in O\minus S:s\in Y_o\}\bigr|&\le p
\qquad(s\in S\minus O).
\end{split}
\end{equation}
The first line says that each record of \(O\) can enter \(S\) after at most \(p\) deletions, and the
second line says that each record of \(S\) is deleted for at most \(p\) such insertions. The sets \(Y_o\)
are called \emph{witnesses}. Every matroid \(p\)-parity system has this property by \cref{prop:classes}. A
\emph{\(p\)-exchange system} is a down-closed family whose witnesses in \cref{eq:exchange} can be used
simultaneously, as in \citet[Definition~1]{FNSW11}. This means that
\[
 \left(S\minus\bigcup_{o\in T}Y_o\right)\cup T\in\I
 \quad\text{for every }T\subseteq O\minus S.
\]

For linear objectives, one random pass matches the factor \(p\) of offline greedy on both classes.
For submodular objectives, one algorithm handles every family with bounded exchanges, and it applies to linear objectives as well. Its
factors are \(L_p\) for L, \(A_p\) for MS, and \(T_p\) for NS. Their exact values are the solutions of the optimization problems in \cref{eq:whole-factor,eq:Tp}, and the theorem gives simple bounds.

\begin{theorem}[Parity and exchange systems]\label{thm:structured}
Let \(\varepsilon>0\). For families of rank at most \(r\), one uniform random pass attains the following factors, using only the
common feasibility oracle and value queries on feasible sets.
\begin{enumerate}[label=(\roman*)]
\item On matroid \(p\)-parity systems with \(p\ge1\), the factor \(p+\varepsilon\) for L. The algorithm uses \(\widetilde O(r(p+1)^2\max\{1,\varepsilon^{-2}\})\) words on every execution and runs in time polynomial in
\(n,p,1/\varepsilon\) with an absolute exponent.
\item On \(p\)-exchange systems with \(p\ge2\), the factor \(p+\varepsilon\) for L. The algorithm uses \(O(pr\max\{1,1/\varepsilon\})\) words on every
execution and runs in polynomial time for fixed \(p\), with degree independent of \(\varepsilon\).
\item On every down-closed family satisfying \cref{eq:exchange} with \(p\ge2\), the factors \(L_p+\varepsilon\) for L, \(A_p+\varepsilon\) for
MS, and \(T_p+\varepsilon\) for NS, where
\[
\begin{aligned}
 L_p&<\frac{p}{1-e^{-p}},&
 A_p&<\frac{p+1}{1-e^{-(p+1)}},\\
 T_p&<p+2\quad(p\ge4).
\end{aligned}
\]
Moreover \(T_2<4+3/49\) and \(T_3<5+27/2000\). As \(p\to\infty\), \(T_p-p\) converges to a constant below two.
The algorithms use \(\widetilde O(r\operatorname{poly}(p,1/\varepsilon))\) words on every execution and run in polynomial time for
fixed \(p\), with degree independent of \(\varepsilon\).
\end{enumerate}
The algorithms in parts (i) and (ii) query only singleton weights.
\end{theorem}

For parity systems, the analysis in \cref{sec:tight} charges the weight lost in each insertion to a decrease of matroid
rank. On exchange systems \cref{sec:joint} inserts a
stored record together with a new one when both require the same deletion. The factors in parts (i) and (ii) are optimal for every \(p\ge2\) by
\cref{thm:lower}(i) below, even for unit weights and unrestricted computation. The differences \(L_p-p\) and \(A_p-(p+1)\) decrease exponentially in \(p\). The bound on \(A_p\) is the factor of \citet{Shadravan20} for \(p\)-matchoids with one oracle per matroid. For NS the limit of \(T_p-p\) is about \(1.883\) by \cref{lem:nscap}.

\paragraph{Monotone objectives below \(p+1\).}

The factor \(A_p\) is slightly above \(p+1\). In settings (4) and (5), which have more structure than \cref{eq:exchange}, a second
algorithm attains the factors \(M_p^{\rm par}\) and \(M_p^{\rm ex}\), respectively. In each case
\(M_p=(p+1)/(1+\kappa_p)\), where \(\kappa_p>0\) is a small number that depends on the class and is given in \cref{eq:strict-factor}.

\begin{theorem}[Monotone objectives below \(p+1\)]\label{thm:strict}
Let \(p\ge2\) be an integer and \(\varepsilon>0\). For monotone submodular objectives and families of rank at most \(r\), one uniform random
pass attains the factor \(M_p^{\rm par}+\varepsilon\) on matroid \(p\)-parity systems and the factor \(M_p^{\rm ex}+\varepsilon\) on \(p\)-exchange systems. Both \(M_p^{\rm par}\) and \(M_p^{\rm ex}\) are less than \(p+1\).
The algorithms use \(\widetilde O(r\operatorname{poly}(p,1/\varepsilon))\) words on every execution, a common feasibility oracle,
and only feasible-set value queries. They run in polynomial time for fixed \(p\), with degree independent of \(\varepsilon\), and also in
fixed-parameter time in \(r,p,1/\varepsilon\).
\end{theorem}

The saving below \(p+1\) has order \(1/(p^3\binom{3p}{p})\) by \cref{sec:strict-size}, so it is exponentially small. At \(p=3\) the saving exceeds \(5.67\cdot10^{-7}\) for parity and \(3.118\cdot10^{-6}\) for exchange systems (\cref{lem:strict-value-three}).

\paragraph{Lower bounds.}
The lower bounds allow the algorithm to encode its memory
arbitrarily. They use the following numbers.

For submodular objectives the bound is
\[
 h_p=\frac1{1-e^{-1/p}} .
\]
This is \(e/(e-1)\) for \(p=1\), which is the classical bound for monotone submodular maximization under a cardinality constraint. For larger \(p\) it lies between \(p+\frac12\) and \(p+1\), and it approaches \(p+\frac12\). For example, \(h_2\approx2.54\) and \(h_3\approx3.53\).

For linear objectives on general \(p\)-systems the bounds are \(Q_p^{\rm pool}\) for unrestricted queries and \(Q_p\) for polynomially many queries and \(p\ge3\). For polynomially many queries at \(p=2\) we use a different construction, in which every test counts only an interval of the most recent slots. The bound decreases with the length of this interval, and \(D_\circ\) denotes the least length for which the construction works. \Cref{sec:window-size} characterizes \(D_\circ\) by an iteration and proves \(D_\circ<1.965766\). We write
\begin{equation}\label{eq:layer-nums}
 B_{\rm mem}=Q_p^{\rm pool}\quad(p\ge2),\qquad
 B_{\rm poly}=\begin{cases}Q_p,&p\ge3,\\[2pt] 4D_\circ/(2D_\circ-1),&p=2.\end{cases}
\end{equation}
Thus \(B_{\rm poly}>2.682\) at \(p=2\), whereas \(Q_2<2.726\).

The next theorem states the lower bounds for all five settings.

\begin{theorem}[Lower bounds]\label{thm:lower}
Consider always-feasible random-order algorithms with a common feasibility oracle and \(s\) bits of memory. Queries and outputs may
contain only records that were seen and can be reconstructed from memory. In each part \(p\) and the factor \(\alpha\ge1\) are fixed, all records have
\(O(\log n)\) bits, and the constants may depend on the fixed parameters.
\begin{enumerate}[label=(\roman*)]
\item Let \(p\ge2\) and \(\alpha<p\). An algorithm with factor \(\alpha\) and \(K\) passes over the same permutation satisfies
\(K(s+1)=\Omega(n)\), even for cardinality maximization over intersections of \(p\) partition matroids of rank at most \(p\) when the rank
bound \(r=p\) is supplied.
\item Let \(p\ge2\), and consider linear objectives on \(p\)-systems. For \(\alpha<B_{\rm mem}\), one pass requires \(s=\Omega(n\log n)\) on instances whose rank is bounded by a constant, even with an unrestricted number of queries. For \(\alpha<B_{\rm poly}\), one pass with at most \(n^b\) queries, for fixed \(b\),
requires \(s=\Omega(n\log n)\) on instances of rank \(\Theta(\log n)\).
\item Let \(p\ge1\) and \(\alpha<h_p\). For monotone submodular objectives over intersections of \(p\) partition matroids, one pass
requires \(s=\Omega(n\log n)\) on instances of some fixed rank, even with unrestricted computation. The same holds for nonnegative submodular
objectives that are not monotone.
\item Let \(p\ge1\) and \(\alpha<p+1\). For nonnegative submodular objectives over intersections of \(p\) partition matroids, one pass with at most
\(n^b\) queries, for fixed \(b\ge1\), requires \(s=\Omega(n\log n)\) on instances of rank \(\Theta(\log n)\). The oracle answers have \(O(\log n)\) bits.
\end{enumerate}
The instances in parts (i), (iii), and (iv) are simultaneously matroid \(p\)-parity and \(p\)-exchange systems. The bounds in parts
(iii) and (iv) also allow value queries on infeasible sets of seen records.
\end{theorem}

Parts (i) and (iii) apply in all five settings, and part (iv) applies in the four polynomial-time settings. Part (ii) strengthens part (i) in settings (1) and (2). \Cref{sec:lower} proves part (i), \cref{sec:low,sec:low-groups,sec:window} prove part (ii), and \cref{sec:hidden,sec:ns-hidden} prove parts (iii) and (iv).
For one pass, \cref{cor:hidden-cardinality} strengthens part (i)
to \(\Omega(n\log n)\) bits.
Since nonnegative linear functions are monotone submodular, part (ii) also applies to MS on general systems. With polynomially many queries the lower bound for MS is therefore \(\max\{h_p,B_{\rm poly}\}\). The second number is the larger one for every \(p\ge2\) (\cref{lem:compare-hp}).

For linear objectives on general systems, the upper and lower bounds leave little room. They coincide in fixed-parameter time and, for \(p\ge3\), in polynomial time, and at \(p=2\) the gap in polynomial time is below \(0.04344\).

\begin{corollary}[Linear objectives on general systems]\label[corollary]{cor:linear-gaps}
Consider linear objectives on \(p\)-systems and one random pass with memory near-linear in the rank.
\begin{enumerate}[label=(\roman*)]
\item For \(p\ge2\) the optimal factor with unrestricted computation is \(Q_p^{\rm pool}=p+1/I_p\), up to an arbitrary additive \(\varepsilon\). It is attained in fixed-parameter time. In particular the optimal factor at \(p=2\) is \(2+1/(e\sin 1)\).
\item For \(p\ge3\) the optimal factor with polynomially many queries is \(Q_p=p+p/(V(1)-1)\), up to an arbitrary additive \(\varepsilon\). It is attained in polynomial time.
\item For \(p=2\) the optimal factor with polynomially many queries lies between \(B_{\rm poly}>2.682237\) and \(Q_2<2.725677\). The difference is less than \(0.04344\).
\end{enumerate}
\end{corollary}
The proof is at the end of \cref{sec:window}.

\subsection{Related work}\label{sec:related}

This subsection explains the entries for prior work in \cref{tab:comparison} and relates our techniques to
earlier ones. For \(x\ge1\) we write
\begin{equation}\label{eq:sigma}
 \sigma(x)=\min_{j\in\mathbb Z,\,j\ge1}\left(j+\frac xj\right).
\end{equation}

\paragraph{General and extendible systems.}
The reduction in BFLS (Proposition~1.3 and Corollary~1.4) adds an offline factor to a charge for
the sample, which on these classes is \(p\) for L and \(p+1\) for MS and NS. Greedy, exact
search, and the nonmonotone algorithms of \citet[Theorem~2 and Propositions~4 and~13]{FHK23}
then give the prior upper bounds in settings (1) to (3) of \cref{tab:comparison}. The offline NS factor on general systems is
\[
 \alpha_p=\min_{t\in\mathbb Z,\ t\ge2}\frac{p+t}{1-1/t}
          =p+2+\sigma(p+1),
\]
where the second expression follows from the substitution \(j=t-1\). Our NS factor on general systems is at most
\(p+1+\sigma(2p+1)\), so it improves on the prior streaming factor \(p+1+\alpha_p\) by at least
\(p+2+\sigma(p+1)-\sigma(2p+1)\ge2\). The last inequality holds because each function \(x\mapsto j+x/j\)
has slope at most one.

\paragraph{Fixed-parameter time on matroid parity and exchange systems.}
On these systems the charge for the sample in BFLS (Proposition~1.3) is \(p-1\) for L and \(p\) for MS and
NS. The pool has size bounded in terms of \(r,p,1/\varepsilon\), so exact search over its feasible
subsets has offline factor one and gives the factors \(p\), \(p+1\), and \(p+1\). \Cref{thm:structured} attains the first factor in polynomial time for fixed \(p\), and
\cref{thm:strict} improves the second. For NS our polynomial-time factor \(T_p\) remains above \(p+1\),
and \cref{thm:lower}(iv) shows that no algorithm with polynomially many queries and near-linear memory in the rank can go below
\(p+1\).

\paragraph{Polynomial time on matroid parity.}
For L, greedy and \citet[Theorem~1.1]{FW26} give the offline factor
\(\min\{p,(p+1)\log2\}\) with polynomial degree independent of \(p\), where the second entry is smaller for \(p\ge3\).
For MS and NS, greedy and the algorithm of \citet[Theorem~2]{FHK23} give the offline factors \(p+1\) and \(p+2+1/p\). With the charge \(p\) for the sample, the prior streaming factors are \(2p+1\) and \(2p+2+1/p\).
Better offline factors are known for large \(p\) if the algorithm may evaluate the objective on infeasible sets. They are \((\frac12+o(1))p\) for MS~\citep[Theorem~3 and Definition~2]{ST26} and \((\frac{2\log2}{1+\log2}+o(1))p\approx0.82p\) for NS~\citep[Theorem~1.2 and Definition~3.1]{FW26}, and they
would give streaming factors of about \(1.5p\) and \(1.82p\). Our factors for MS and NS are below \(p+1\) and, for \(p\ge4\), below \(p+2\), and our algorithms evaluate only feasible sets.
With access to the points of the matroid, \citet[Theorem~1.4]{HM26} give the offline factor
\((1/4+\delta)p\) for L and all sufficiently large \(p\), whereas our algorithms test only whole records.

\paragraph{Polynomial time on exchange systems.}
The prior factors for L and MS use \citet[Theorem~7 and Corollary~2]{FNSW11}
and \citet[Theorem~5]{Ward12}. At \(p=2\) the prior factors improve to \(2+1/t\) for L and \(4+1/t\) for MS, for any fixed \(t\ge2\), by
\citet[Eq.~(6) and Corollary~1]{FNSW11}. On matroid parity with \(p=2\), the factor for L improves to \(2+\delta\) for any fixed \(\delta>0\) by \citet[Theorem~9.1]{HM26}, whose
algorithm tests only whole records. The degree of these algorithms depends on the accuracy, whereas the degree in
\cref{thm:structured}(ii) does not. For NS, Theorem~5.3.2 of \citet{Fel13} gives the limiting factor \(2p+1+1/(p-1)\)
in BFLS (Table~1), again with a degree that depends on the accuracy.

\paragraph{Lower bounds for the time regimes.}
An offline algorithm can simulate a random stream, so offline hardness applies here. For polynomially many queries, \citet[Theorems~43 and~44]{FHK23}
prove the lower bounds \(p\) for L and \(h_p\) for MS on \(p\)-extendible systems. The bound for MS
applies to NS because every nonnegative monotone submodular objective is allowed there. For fixed-parameter time on general
systems, we fix the rank in the construction of \citet[Theorem~7.1]{BV14}. A set is feasible there if it
has size at most \(u\) or lies in a hidden random set of size \(pu\). A query of size above \(u\) lies in the hidden
set with probability at most \((pu/n)^{u+1}\), so \(O(n^d)\) queries with \(d<u\) do not find it, and the factor is \(p\).

On matroid parity and exchange systems, the lower bounds for MS and NS follow from cardinality constraints, since a
uniform matroid belongs to both classes. For MS the bound is \(h_1=e/(e-1)\) by \citet[Theorem~44]{FHK23} at \(k=1\).
For NS the bound is about \(2.1256\) by \citet[Eq.~(2) and Corollary~8.6]{AL26}.
For L, let \(c_2=1\) and, for \(p\ge6\),
\[
 (c_3,c_4,c_5,c_p)=(1.010661,1.0215517,1.0225225,1.0235849).
\]
The bounds \(c_p\) with \(p\ge3\) assume \(\mathrm{NP}\nsubseteq\mathrm{BPP}\) and follow from the hardness of
maximum independent set in graphs of maximum degree \(p\) \citep[Corollary~18]{CC06}, where each vertex is
represented by its incident edges. For every fixed \(\delta>0\) and all sufficiently large \(p\), these six entries also take the
maximum with \(p/(4+\delta)\). On matroid parity this is an unconditional query bound of \citet[Theorem~1.7]{HM26}, and on
exchange systems it holds under \(\mathrm{NP}\nsubseteq\mathrm{BPP}\) by their Theorem~1.5.

\paragraph{Random-order algorithms.}
\citet{ASS19} introduced shortlists for submodular secretary problems, and
\citet{Shadravan20Matroid,Shadravan20} extended the method to matchoids with factor
\((p+1)/(1-e^{-(p+1)})\) for MS when each matroid has its own oracle. We use the same division of the pass into
random slots, but we find deletions with the common oracle and keep the records that exchanges remove.
On a single matroid, \citet[Theorem~2]{NVZ26} attain \(2+\varepsilon\) for NS in one random pass in fixed-parameter time. A factor below
two requires large memory even for cardinality constraints when
\(n=2^{o(r)}\)~\citep[Theorem~3]{RZ22}.

\paragraph{Space lower bounds.}
In adversarial order, \citet{FNSZ22} prove the lower bound \(p\) for intersections of matroids with a common oracle and
arbitrary memory encodings. The adversarial-order bound of BFLS (Section~6) for general systems grows
quadratically in \(p\) and applies to algorithms that store records explicitly. For random order and several
passes, our reduction starts from the needle problem of \citet{LZ23} and uses the bound of
\citet[Theorem~1.9]{BGLWWZ24}.

\section{Model and preliminaries}\label{sec:prelim}

We consider a finite ground set \(N\) of \(n\ge1\) distinct elements, a
nonempty down-closed family \(\I\subseteq2^N\) of feasible sets, and a
nonnegative objective \(f:2^N\to\mathbb R_{\ge0}\). Down-closure means
that every subset of a feasible set is feasible. The rank of \(\I\) is
the largest cardinality of a feasible set, and an integer upper bound
\(1\le r\le n\) on the rank is supplied together with \(n\).
For the empty input we return \(\varnothing\). A basis of a
set \(U\subseteq N\) is an inclusion-maximal feasible subset of \(U\),
and \(\I\) is a \(p\)-system if, for every \(U\subseteq N\), any two
bases of \(U\) have cardinalities within a factor \(p\) of each other.
We call the elements of \(N\) \emph{records}.

Write \(A+e=A\cup\{e\}\) and \(A-e=A\setminus\{e\}\). A down-closed family is
\(p\)-extendible if, whenever
\(X\subseteq Y\in\I\), \(e\notin Y\), and \(X+e\in\I\),
there is \(Z\subseteq Y\setminus X\) with \(|Z|\le p\) and
\((Y\setminus Z)+e\in\I\). Every \(p\)-extendible system is a \(p\)-system~\citep{FHK23}, and the definition also preserves the prescribed
subset \(X\) during the insertion.

We write \(f(e\mid A)=f(A+e)-f(A)\). The
function \(f\) is submodular if \(f(e\mid A)\ge f(e\mid B)\) whenever
\(A\subseteq B\) and \(e\notin B\), and it is monotone if
\(f(A)\le f(B)\) whenever \(A\subseteq B\). A nonnegative linear
objective has the form \(f(A)=\sum_{e\in A}w_e\) with weights
\(w_e\ge0\). We allow \(f(\varnothing)>0\). Let
\(\OPT=\max_{T\in\I}f(T)\). An algorithm has approximation factor
\(A\ge1\) if its output \(S\) is feasible and satisfies
\(\E f(S)\ge\OPT/A\), where the expectation is over the arrival order
and the random choices of the algorithm.

The input is a uniformly random permutation of \(N\). The algorithm
accesses \(\I\) only through the common feasibility oracle, which
answers whether a given set is feasible, and it accesses \(f\) through
a value oracle. Both oracles are queried only on sets of records that
the algorithm currently stores. Memory is counted in words, and each word holds one record, one oracle answer, or a number of \(O(\log n)\) bits. A longer number occupies as many words as its length requires. The memory includes everything that is needed to continue the computation, in particular counters and control information. If records and oracle answers have \(O(\log n)\) bits, then memory near-linear in the rank means \(r\operatorname{polylog}(n)\) bits for fixed \(p\) and accuracy. Random
decisions use finitely many random bits, and when the oracle values
are rationals of bounded encoding length, all arithmetic has
polynomial cost. Polynomial time means time polynomial in \(n\),
\(p\), and the displayed inverse-accuracy parameters. The polynomial algorithms of \cref{sec:general,sec:tight}
have running-time exponents independent of \(p\), while those of
\cref{sec:joint,sec:smoothed,sec:ms-proof} enumerate exchanges whose size depends on \(p\)
and are polynomial for fixed \(p\).

We use the following conventions in \cref{sec:general,sec:algorithm,sec:ms-proof}. The letter \(O\) denotes a fixed optimum and
\(W\) its value. The letter \(S\) denotes a seed or the current solution, \(P\) denotes the pool of stored records, and \(S_{<j}\) denotes the part of \(S\) that was built before position \(j\) or, for a record \(j\) of \(S\), the records inserted before it. A sample has total probability \(\rho\), and thresholds are rounded with relative accuracy \(\eta\). Other letters are defined
where they are first used, and some of them are defined anew in a later subsection. Most proofs that attain a factor end with a part on finite
precision. It replaces real parameters by rational ones, limits the storage, and generates the random choices from finitely many bits. These parts
add at most \(\varepsilon\) to the factor and can be skipped on a first reading. Proofs that only evaluate constants, optimize parameters, or bound rounding errors are in the appendices, and the main text states what they prove.

Our algorithms cut the random stream into consecutive phases of random lengths. When the lengths
follow a multinomial distribution, different records choose their phases independently, so the analysis can
remove one record from the stream without changing the phases of the others. The next lemma states this
standard fact.

\begin{lemma}[Random phases]\label[lemma]{lem:phases}
Let \(\pi_1,\ldots,\pi_M\ge0\) sum to one. Draw the phase lengths
\[
(L_1,\ldots,L_M)\sim\operatorname{Multinomial}(n;\pi_1,\ldots,\pi_M)
\]
independently of a uniformly random permutation of \(N\), and let
phase \(i\) consist of the next \(L_i\) records of the permutation.
Then every record lies in phase \(i\) independently with probability
\(\pi_i\), and conditioned on the assignment of records to phases, the
records within each phase are uniformly ordered.
\end{lemma}

\begin{proof}
Fix an assignment \(\sigma:N\to[M]\) of records to phases, and let
\(\ell_i=|\sigma^{-1}(i)|\) be its phase sizes, so that
\(\sum_i\ell_i=n\). The construction assigns the records according to
\(\sigma\) exactly when two events occur. The first event, \(E_1\), is
that the length vector equals \((\ell_1,\ldots,\ell_M)\). The second
event, \(E_2\), is that the permutation lists the records of
\(\sigma^{-1}(1)\) in its first \(\ell_1\) positions, the records of
\(\sigma^{-1}(2)\) in the next \(\ell_2\) positions, and so on. By the
multinomial formula,
\begin{equation}\label{eq:phase-length-prob}
\Pr[E_1]=\frac{n!}{\ell_1!\cdots\ell_M!}\prod_{i=1}^M\pi_i^{\ell_i}.
\end{equation}
A permutation satisfies \(E_2\) exactly when, for every \(i\), it places
the records of \(\sigma^{-1}(i)\) in the \(i\)-th block of positions in
some order. There are \(\ell_1!\cdots\ell_M!\) such permutations among
the \(n!\) permutations, so
\begin{equation}\label{eq:phase-perm-prob}
\Pr[E_2]=\frac{\ell_1!\cdots\ell_M!}{n!}.
\end{equation}
The lengths and the permutation are independent, so multiplying
\cref{eq:phase-length-prob} and \cref{eq:phase-perm-prob} gives
\[
\Pr[\text{the records are assigned by }\sigma]
=\Pr[E_1]\Pr[E_2]
=\prod_{i=1}^M\pi_i^{\ell_i}
=\prod_{e\in N}\pi_{\sigma(e)}.
\]
The right side is the probability that \(\sigma\) results when every
record chooses its phase independently, choosing phase \(i\) with
probability \(\pi_i\). Since this holds for every \(\sigma\), the
assignment has the law of independent choices, which proves the first
claim.

For the second claim, condition on the event \(E_1\cap E_2\) for a
fixed \(\sigma\). The permutation is uniform and independent of the
lengths, so conditioned on this event it is uniform over the
\(\ell_1!\cdots\ell_M!\) permutations that satisfy \(E_2\). Each such
permutation is determined by choosing, independently for every \(i\),
an order of \(\sigma^{-1}(i)\), and every combination of orders occurs
exactly once. So the orders within the phases are independent, and each
is uniform.
\end{proof}

Equivalently, each record receives a phase label and an independent continuous priority, and the records
within each phase are ordered by priority. Removing one record then preserves the labels and relative orders of
all other records. The continuous priorities appear only in the analysis, and the implementation generates only the phase lengths.

The second lemma extends the basis argument for greedy to general \(p\)-systems. It distributes the elements
of a feasible set \(T\) among the prefixes of a greedy solution \(S\) so that each prefix receives at most
\(p\) elements that could extend it. The lemma follows Lemma~4.7 of BFLS, with the additional requirement that an
element is absent from the prefix to which it is assigned. This allows \(T\) to overlap \(S\).
\Cref{app:epoch-partition} contains the proof.

\begin{lemma}[Assigning records to prefixes]\label[lemma]{lem:epoch-partition}
Let \(S=\{s_1,\ldots,s_t\}\) and \(T\) be feasible sets in a
\(p\)-system, where \(p\) is an integer, and suppose that \(S\)
is a basis of \(S\cup T\). There is a partition
\(T_1,\ldots,T_t\) of \(T\) with \(|T_i|\le p\) such that,
for \(S_{i-1}=\{s_1,\ldots,s_{i-1}\}\) and every \(e\in T_i\),
\[
e\notin S_{i-1},
\qquad
S_{i-1}\cup\{e\}\in\I.
\]
Moreover, whenever \(s_i\in T\), we can require \(s_i\in T_i\).
\end{lemma}

For nonmonotone objectives we also use the following bound, which holds even when the inclusion events are
dependent.

\begin{lemma}[{\citealp[Lemma 2.2]{BFNS14}}]\label[lemma]{lem:randomset}
Let \(g:2^N\to\mathbb R_{\ge0}\) be submodular.
If a random set \(X\) satisfies
\(\Pr[e\in X]\le t\) for every \(e\in N\), then
\(\E g(X)\ge(1-t)g(\varnothing)\).
\end{lemma}

\section{General and extendible systems}\label{sec:general}

This section proves \cref{thm:explicit}. All algorithms have the same structure.
A short part of the stream supplies a feasible set, called a \emph{seed}, whose greedy choices
give thresholds for later records. The algorithm stores every record that beats such a threshold and could have
taken the corresponding place in the seed. After building a new seed, it continues to apply all earlier tests, so
the opportunities of a record are determined by the time at which it first passes a test.

\Cref{sec:filters} describes the procedure when every stored record competes at full value, and \cref{sec:tight} reuses it with a single seed. \Cref{sec:later-seeds} varies which stored records compete in each seed and chooses the best rule by a linear program. \Cref{sec:refinements} improves this program in three ways. It discounts the scores, searches the final pool, and uses the time of the first acceptance to identify the seeds that can have used a record.

The remaining subsections contain the rules behind the main bounds. For linear objectives, \cref{sec:fixed-priority} increases the scores from seed to seed. The resulting factors match the lower bounds for \(p\ge3\) in polynomial time and for \(p\ge2\) with exact search over the pool. For submodular objectives the marginal value of a record can change from seed to seed. \Cref{sec:capped-offers} therefore caps the scores, bounds the effect of one record on all later seeds, and applies this bound to MS and NS on general systems and to extendible systems. \Cref{sec:general-proofs} collects all factors in \cref{thm:offers} and derives \cref{thm:explicit}.

\subsection{Filters that store useful records}\label{sec:filters}

The sampling procedure keeps one filter per seed, and its memory is near-linear in the rank.

\subsubsection{Building and keeping the filters}\label{sec:epochs}

Throughout \cref{sec:filters}, \(f\) is monotone submodular. We may subtract \(f(\varnothing)\) from
every value, because this leaves all marginal values unchanged. If the resulting algorithm has factor
\(A\ge1\), then its output \(S\) satisfies
\[
 \E f(S)\ge f(\varnothing)+\frac{\OPT-f(\varnothing)}{A}
 \ge\frac{\OPT}{A}.
\]
We therefore assume \(f(\varnothing)=0\) in \cref{sec:filters}.

The parameters are a number \(J\ge1\) of seeds, a sample probability
\(\rho\in(0,1)\), a rounding parameter \(\eta\in(0,1]\), and filter
weights \(\lambda_1,\ldots,\lambda_J\ge0\) with
\(\sum_k\lambda_k=1\). For each \(k=1,\ldots,J\) the stream contains \(r\) sample phases followed by one filter phase. The algorithm builds seed \(k\) in the sample phases. Every sample phase has probability \(\rho/(Jr)\), and the filter phase after seed \(k\) has probability \((1-\rho)\lambda_k\). Independently of the input permutation, the algorithm
draws all \(J(r+1)\) phase lengths from the multinomial distribution
with these probabilities and then reads the stream phase by phase. By
\cref{lem:phases}, different records choose their phase labels independently.
Conditioned on the labels, each phase has a uniform internal order, and a phase may be empty. The greedy
choices depend on the current phase and the stored records but not on the lengths of later phases.

Let \(P_0=\varnothing\). Before seed \(k\) is built, the algorithm holds
the pool \(P_{k-1}\) of stored records and sets
\(S_{k,0}=\varnothing\). In sample phase \(j\), it considers the records
of \(P_{k-1}\) and of phase \(j\) that are not in \(S_{k,j-1}\) and
satisfy \(S_{k,j-1}+e\in\I\), and it picks one of maximum marginal
value \(f(e\mid S_{k,j-1})\), breaking ties by a fixed total order. If
a candidate exists and its marginal is positive, the algorithm sets
\(S_{k,j}=S_{k,j-1}+e\) and stores \(e\). Otherwise it sets
\(S_{k,j}=S_{k,j-1}\), and we call position \(j\) a no-operation. We
write \(g_{k,j}\) for the selected marginal, with \(g_{k,j}=0\) at a
no-operation, and \(S_k=S_{k,r}\) for the completed seed.
The selected marginals telescope, so \(\sum_jg_{k,j}=f(S_k)\).

The filter of \(S_k\) compares later records with the gains at each of its \(r\) positions. As in
BFLS~(Lemma~4.3), we round the gains to limit the number of distinct thresholds. Let
\[
k_0=\left\lceil\frac{\log(r/\eta)}{\log(1+\eta)}\right\rceil,
\qquad b_k=\max_jg_{k,j}.
\]
If \(b_k>0\), the algorithm rounds each selected marginal up to the
smallest value of the grid \(\{b_k(1+\eta)^{-i}:0\le i\le k_0\}\) that is
at least the marginal, and it gives a no-operation, or a marginal
below the grid, the bottom value \(b_k(1+\eta)^{-k_0}\). If \(b_k=0\),
all thresholds are zero. Let \(a_{k,j}\) be the threshold of position
\(j\). The choice of \(k_0\) gives
\(b_k(1+\eta)^{-k_0}\le\eta b_k/r\le\eta f(S_k)/r\), and rounding up
within the grid multiplies a marginal by at most \(1+\eta\).
Therefore, in all cases,
\begin{equation}\label{eq:epoch-rounding}
g_{k,j}\le a_{k,j}
\le
\max\left\{(1+\eta)g_{k,j},\frac{\eta f(S_k)}r\right\}.
\end{equation}
The filter of \(S_k\) accepts a record \(e\) when some \(j\in[r]\)
satisfies
\begin{equation}\label{eq:epoch-test}
S_{k,j-1}\cup\{e\}\in\I,
\qquad
f(e\mid S_{k,j-1})>a_{k,j}.
\end{equation}
A record of \(S_{k,j-1}\) has marginal zero with respect to that prefix,
so it fails the test at position \(j\).

During the filter phase after seed \(k\), the algorithm stores an
arriving record if the filter of at least one of the seeds
\(S_1,\ldots,S_k\) accepts it. Let \(H_k\) be the set of records
stored in this phase, and set \(P_k=P_{k-1}\cup S_k\cup H_k\). The algorithm keeps the prefixes and thresholds of every seed until the end of the pass. Since the records of every
seed belong to the pool, a stored filter takes \(O(r)\) words for pointers to its records, their order, and its
thresholds. The output is the most valuable seed or, when exact search is allowed, an optimal feasible subset of the
final pool.

\begin{figure}[t]
\centering
\resizebox{\textwidth}{!}{%
\begin{tikzpicture}[font=\footnotesize]
  \foreach \x/\k in {0/1,4.0/2,8.8/J}{
    \foreach \j in {0,1,2}{
      \draw[fill=orange!30] (\x+0.3*\j,0) rectangle (\x+0.3*\j+0.3,0.5);}
    \draw[fill=teal!12] (\x+0.9,0) rectangle (\x+3.7,0.5);
    \node at (\x+2.3,0.25) {filter phase};
    \node[below] at (\x+1.85,0) {\(k=\k\)};
  }
  \node at (8.4,0.25) {\(\cdots\)};
  \draw[very thick,teal!70!black,-{Stealth}] (0.9,0.85) -- (12.6,0.85)
    node[right] {filter of \(S_1\)};
  \draw[very thick,teal!70!black,-{Stealth}] (4.9,1.25) -- (12.6,1.25)
    node[right] {filter of \(S_2\)};
  \draw[very thick,teal!70!black,-{Stealth}] (9.7,1.65) -- (12.6,1.65)
    node[right] {filter of \(S_J\)};
\end{tikzpicture}}
\caption{One pass of \cref{alg:historical}. The algorithm builds each seed in \(r\) short sample phases (orange), using fresh records and the stored pool, and then filters a long phase (teal). The filter of every seed
remains active until the end of the pass, so an arrival is stored
if any stored filter accepts it.}
\label{fig:timeline}
\Description{A horizontal timeline of one pass divided into parts 1, 2, and J. Each part has
three short orange sample phases followed by a long teal filter phase. Above the timeline,
arrows labeled filter of S_1, filter of S_2, and filter of S_J start at the filter phase of
their part and run to the end of the pass.}
\end{figure}
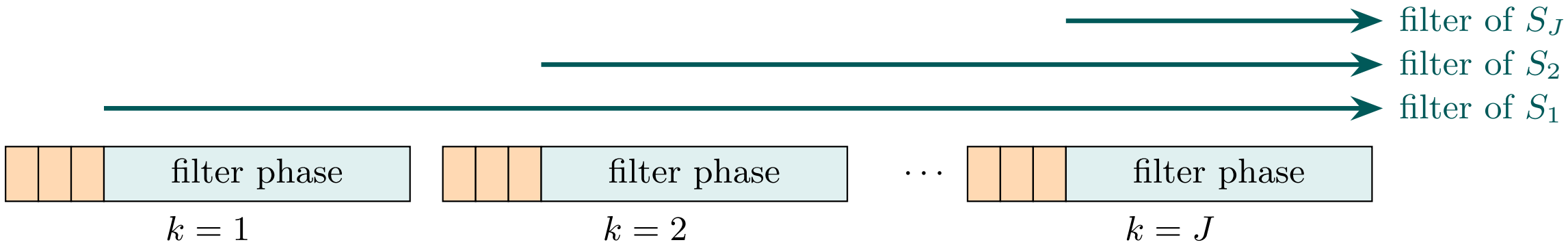

Each comparison first tests feasibility and evaluates a marginal only when the enlarged prefix is feasible. While
reading a sample phase, the algorithm needs only the current prefix and the best candidate found so far.
\Cref{alg:historical} summarizes the procedure, and \cref{fig:timeline} shows one pass.

\begin{algorithm}[t]
\caption{Historical filters for linear and monotone objectives, before the storage cap.}
\label{alg:historical}
\begin{algorithmic}[1]
\Require rank bound \(r\), number \(J\) of seeds, sample probability \(\rho\), rounding parameter \(\eta\), filter weights \(\lambda_k\)
\State Draw all \(J(r+1)\) phase lengths jointly from the multinomial distribution with \(n\) trials, where each \(k\le J\) has \(r\) sample phases of probability \(\rho/(Jr)\) and one filter phase of probability \((1-\rho)\lambda_k\) \Comment{\cref{lem:phases}}
\State \(P_0\gets\varnothing\)
\For{\(k=1,\ldots,J\)}
  \State \(S_{k,0}\gets\varnothing\)
  \For{\(j=1,\ldots,r\)} \Comment{sample phase \(j\) of seed \(k\)}
    \State \(S_{k,j}\gets S_{k,j-1}\), \(g_{k,j}\gets0\)
    \State Among records of \(P_{k-1}\) and the fresh phase outside \(S_{k,j-1}\) that extend it feasibly, find a maximum positive marginal, using the fixed tie order
    \State \textbf{if} a record \(e\) is found \textbf{then} \(g_{k,j}\gets f(e\mid S_{k,j-1})\), \(S_{k,j}\gets S_{k,j-1}+e\), and keep \(e\)
  \EndFor
  \State \(S_k\gets S_{k,r}\) and round each \(g_{k,j}\) up to a threshold \(a_{k,j}\) on a geometric grid \Comment{\cref{eq:epoch-rounding}}
  \State \(H_k\gets\varnothing\)
  \For{each record \(e\) of the filter phase after seed \(k\)}
    \If{some \(i\le k\) and \(j\le r\) satisfy \(S_{i,j-1}+e\in\I\) and \(f(e\mid S_{i,j-1})>a_{i,j}\)}
      \State \(H_k\gets H_k+e\) \Comment{every stored filter stays active}
    \EndIf
  \EndFor
  \State \(P_k\gets P_{k-1}\cup S_k\cup H_k\)
\EndFor
\State \Return the most valuable seed, or an optimum on \(P_J\) when using exact search
\end{algorithmic}
\end{algorithm}

\subsubsection{Storage and implementation}\label{sec:storage}
The next lemma bounds the memory of the algorithm. The filter of a seed remains active for the rest of the
pass, and yet a single sample comparison controls all later records that exceed the corresponding threshold.
\Cref{app:historical-storage} contains the proof, which adapts the sampling argument of BFLS~(Lemma~4.3) to
this longer interval.

\begin{lemma}[Storage and random phases]\label[lemma]{lem:historical-storage}
Consider \cref{alg:historical} with parameters \(J,r,\rho,\eta\) and let \(\gamma,\xi\in(0,1)\). Let
\begin{equation}\label{eq:historical-storage-parameters}
k_0=\left\lceil\frac{\log(r/\eta)}{\log(1+\eta)}\right\rceil,
\qquad
h=\left\lceil\frac{Jr}{\rho}\log\frac{Jr}{\gamma}\right\rceil.
\end{equation}
\begin{enumerate}[label=(\roman*)]
\item With probability at least \(1-\gamma\), the algorithm stores at
most \(J(k_0+1)h\) records in filter phases. It always stores at most
\(Jr\) records in sample phases.
\item Stop the algorithm when the number of records stored in filter
phases would exceed \(J(k_0+1)h\), and return the best seed constructed
so far. The capped algorithm stores
\begin{equation}\label{eq:historical-storage}
O\bigl(Jr+J(k_0+1)h\bigr)
=O\left(\frac{J^2r}{\rho\eta}
\log\left(\frac{r}\eta+1\right)
\log\left(\frac{Jr}{\gamma}+1\right)\right)
\end{equation}
words, in addition to the workspace of the offline algorithm, and its
expected returned value is smaller than that of the uncapped algorithm
by at most \(\gamma\OPT\).
\item The phase lengths can be generated with \(O(n\log(1+nJr/\xi))\)
random bits and \(O(Jr)\) counters by a sampler whose output can be coupled with the exact multinomial
phase lengths so that the two differ with probability at most \(\xi\). This
changes the expected returned value by at most \(\xi\OPT\).
\item The streaming stage uses polynomially many queries in \(n,J,r\) of the common
feasibility oracle and of the value oracle, and every value query is on
a feasible set.
\end{enumerate}
\end{lemma}

The failure probabilities enter the approximation factor through the following conversion. If an algorithm guarantees
expected value at least \(\OPT/A\), and truncation and finite sampling together lose at most \(\delta\OPT\) in
expectation, then the remaining guarantee is \((1/A-\delta)\OPT\). For \(\delta A<1\), the increase in the factor is
\begin{equation}\label{eq:filter-loss}
 \frac{A}{1-\delta A}-A=\frac{\delta A^2}{1-\delta A}.
\end{equation}

\subsection{Stored records compete in later seeds}\label{sec:later-seeds}

A stored record can compete again in every seed that is built after its arrival. This subsection bounds the charge of such a record over all seeds and optimizes the times of the seeds and the offer probabilities.

\subsubsection{Which records compete in each seed}\label{sec:offers}

Consider a record that passes a test in a run that omits it. Had the record been available to compete, it would
have won at that position or earlier. The missed gain from such records can therefore be bounded by the gain from
actual insertions. For nonmonotone objectives the bound also depends on how often the same record enters different
seeds.

We choose \(J\) seeds with times \(0=z_1\le z_2\le\cdots\le z_J=1\).
Here time is the fraction of the nonsample stream that precedes a seed. In the notation of \cref{sec:epochs}, the
filter phase after seed \(i<J\) has conditional probability \(\lambda_i=z_{i+1}-z_i\), and \(\lambda_J=0\). A phase
of length zero is skipped. Each seed starts empty and has \(r\) greedy positions, and each position has a fresh
sample phase of probability \(\rho/(Jr)\). These phases have the joint law of \cref{lem:phases}. We describe a
nonsample label by a uniform point of \([0,1]\), of which the algorithm uses only the interval that contains it in a finite
partition specified below. As before, \(S_i\) denotes the \(i\)th seed.

An arrival in a filter phase enters the pool if it passes any filter built so far, and it then remains in the pool. The
algorithm stores its arrival interval and the earliest time of a filter that it passes. Before building \(S_i\), the
algorithm chooses which of these pool records to \emph{offer}, and each offered record competes at every position until it
wins. Sample winners are stored for the output and the filter but receive no offers, and fresh sample records compete only
at their own position. As before, each position selects the largest positive feasible marginal with the fixed tie order. The
output is the best of all seeds and the empty set.

For seed \(i\), the algorithm uses a cutoff \(0\le u_i\le z_i\), and only pool records that pass a filter built by time
\(u_i\) may compete in this seed. Later acceptances are kept for use in other seeds. Because an arrival after \(u_i\)
cannot affect the filters used to build \(S_i\), recent arrivals can be offered at a higher rate.

\subsubsection{Charges for a single seed}\label{sec:charges}

Fix an optimal set \(O\) of value \(W\). We order its records once, let
\(O_{<e}\) denote the predecessors of \(e\), and let
\(w_e=f(e\mid O_{<e})\). These weights are nonnegative even if \(f\) is nonmonotone, because \(O-e\) is feasible and
\[
 w_e\ge f(e\mid O-e)=f(O)-f(O-e)\ge0.
\]
By telescoping, \(w(O)=W-f(\varnothing)\le W\). For \(T\subseteq O\),
summing the marginal values in the induced order on \(T\) gives
\(f(T)\ge f(\varnothing)+w(T)\) by diminishing returns.

Consider one seed \(S\). Let \(S_{<j}\) be its prefix just before
position \(j\), \(g_j\) the selected marginal (zero at a no-operation)
and \(a_j\) the threshold obtained by the rounding rule of
\cref{sec:epochs}. The same rule works for nonmonotone objectives
because every \(g_j\ge0\) and
\(\sum_jg_j=f(S)-f(\varnothing)\le f(S)\).

For \(e\in O\) let \(G_e(S)\) be its insertion gain, or zero if
\(e\notin S\). Let \(J_e(S)\) be the positions \(j\) at which
\(e\notin S_{<j}\), \(S_{<j}+e\in\I\), and \(f(e\mid S_{<j})>a_j\). The charge of a record
is the largest marginal that witnesses a successful test, capped by its weight in \(O\). Thus we define
\[
 X_e(S)=\min\{w_e,\max_{j\in J_e(S)}f(e\mid S_{<j})\},\qquad
 X(S)=\sum_{e\in O}X_e(S),\qquad G(S)=\sum_{e\in O}G_e(S),
\]
where an empty maximum equals zero. Every offered record \(e\in O\) has \(X_e(S)=0\). Until it wins, its feasible marginal cannot
exceed the chosen marginal, and after it wins the prefix contains it.

The next lemma bounds the optimum by the value of one seed, the charge \(X(S)\) for successful tests, and a saving for
optimal records that the seed already contains. The saving comes from \cref{lem:epoch-partition}, which reserves a place for
each selected optimal record. Under extendibility the saving is larger, because no other record needs to be charged to the
same insertion.

\begin{lemma}[One-seed comparison]\label[lemma]{lem:new-seed}
Let \(\Delta=(2p+1)\eta\).
\begin{enumerate}[label=(\roman*)]
\item On a general \(p\)-system,
\[
 \begin{aligned}
 W&\le(p+\Delta)f(S)+X(S)&&\text{for linear }f,\\
 f(O\cup S)&\le(p+1+\Delta)f(S)+X(S)-G(S)&&\text{for submodular }f.
 \end{aligned}
\]
\item On a \(p\)-extendible system, \(W\le(p+\Delta)f(S)+X(S)-(p-1)G(S)\) for linear \(f\), and for submodular \(f\)
\begin{equation}\label{eq:smoothed-seed}
 f(O\cup S)\le (p+1+\Delta)f(S)+X(S)-pG(S).
\end{equation}
\end{enumerate}
\end{lemma}
\begin{proof}
Each part charges the following quantity. For linear \(f\) let \(v_e=w_e\), so that
\(\sum_{e\in O}v_e=W\). For submodular \(f\) let \(v_e=f(e\mid O_{<e}\cup S)\). These values can be negative, but they
satisfy
\begin{equation}\label{eq:seed-values}
 \sum_{e\in O}v_e=f(O\cup S)-f(S),\qquad
 v_e=0\ \ (e\in S),\qquad v_e\le w_e\ \ (e\in O).
\end{equation}
The sum telescopes because \(O_{<e}\cup S\cup\{e\}\) is the conditioning set of the next record of \(O\). If
\(e\in S\), adding \(e\) changes nothing, so \(v_e=0\le w_e\). If \(e\notin S\), then
\(O_{<e}\subseteq O_{<e}\cup S\) and \(e\notin O_{<e}\cup S\), so diminishing returns gives
\(v_e\le f(e\mid O_{<e})=w_e\).

For both choices and every \(e\in O\setminus S\), we have
\(v_e\le f(e\mid S_{<j})\) at every position \(j\).
In the linear case both sides equal \(w_e\). In the submodular case
\(S_{<j}\subseteq S\subseteq O_{<e}\cup S\) and \(e\) is outside the larger
set, so this is again diminishing returns.

Now suppose that \(e\in O\setminus S\) extends \(S_{<j}\). If \(e\) fails the marginal test at position \(j\), then
\(v_e\le f(e\mid S_{<j})\le a_j\). If it passes, then \(j\in J_e(S)\), and
\[
 v_e\le\min\{w_e,f(e\mid S_{<j})\}
     \le\min\Bigl\{w_e,\max_{i\in J_e(S)}f(e\mid S_{<i})\Bigr\}=X_e(S).
\]
Since both \(a_j\) and \(X_e(S)\) are nonnegative, the two cases together give
\begin{equation}\label{eq:seed-place}
 v_e\le a_j+X_e(S)
 \qquad(e\in O\setminus S,\ S_{<j}+e\in\I).
\end{equation}
Records that extend the entire seed are handled together. If such a record \(e\) lies outside \(S\), then \(S+e\) is
feasible, so \(|S|<r\). Each of the \(r\) positions inserts at most one record, and hence some position \(j\) is a
no-operation. Every record that extends \(S\) also extends \(S_{<j}\), because \(S_{<j}\subseteq S\) and the family is
down-closed. Since \(g_j=0\), the rounding rule \cref{eq:epoch-rounding} gives \(a_j\le\eta f(S)/r\). By
\cref{eq:seed-place}, the charge of the record apart from \(X_e(S)\) is at most this amount. The records in question
belong to the feasible set \(O\), so there are at most \(r\) of them, and their total extra charge is at most
\(\eta f(S)\).

\emph{Part (i).} We remove the records
just handled from \(O\), leaving a feasible set \(T\) that contains
\(O\cap S\). No member of \(T\setminus S\) extends \(S\), so \(S\)
is a basis of \(S\cup T\). We apply \cref{lem:epoch-partition} to the
actual insertions of \(S\), omitting the no-operations. At each
inserting position \(j\), at most \(p\) assigned records extend
\(S_{<j}\) and lie outside \(S_{<j}\). If the inserted record belongs to
\(O\), one of the assigned records is that record itself.

Consider an inserting position \(j\) whose inserted record \(e\) belongs to \(O\). In the linear case its charge is
\(v_e=g_j\le a_j\). In the submodular case its charge is \(v_e=0\), and the at most \(p-1\) other records assigned to this position cost
at most \((p-1)a_j=pa_j-a_j\le pa_j-g_j\), apart from their terms \(X_e(S)\). Every other assigned record lies
outside \(S\), since a selected record is assigned to its own insertion, and it therefore satisfies
\cref{eq:seed-place}. The gains \(g_j\) at the insertions from \(O\) sum to \(G(S)\).
Summing over the inserting positions \(\mathcal J\) gives
\[
 \sum_{e\in O}v_e
 \le p\sum_{j\in\mathcal J}a_j+\eta f(S)+X(S)-sG(S),
\]
where \(s=0\) in the linear estimate and \(s=1\) in the submodular
estimate. The rounding rule implies
\[
 \sum_{j\in\mathcal J}a_j
 \le(1+\eta)\sum_{j\in\mathcal J}g_j+
          |\mathcal J|\,\eta f(S)/r
 \le(1+2\eta)f(S).
\]
Hence the total rounding and no-operation error is at most \((2p+1)\eta f(S)=\Delta f(S)\). For linear \(f\) the left
side is \(W\), and for submodular \(f\) it equals \(f(O\cup S)-f(S)\) by \cref{eq:seed-values}. This proves part (i).

\emph{Part (ii).} We process the insertions of \(S\) in order and maintain two sets. The set \(P\) is the current
prefix, and \(Q\) contains the optimal records that remain to be charged. Initially \(P=\varnothing\) and \(Q=O\).
Throughout the process we maintain the invariants
\begin{equation}\label{eq:seed-invariants}
 P\cap Q=\varnothing,\qquad P\cup Q\in\I,\qquad (O\cap S)\setminus P\subseteq Q .
\end{equation}
When the next insertion \(e\) belongs to \(O\), we transfer it from \(Q\) to \(P\). The union \(P\cup Q\) does not
change, so the invariants remain true, and no other record leaves \(Q\). This insertion costs \(g_j\) in the linear
case and zero in the submodular case.

When the next insertion \(e\) does not belong to \(O\), consider the sets
\[
 X=P\cup((O\cap S)\setminus P),\qquad Y=P\cup Q .
\]
By \cref{eq:seed-invariants} we have \(X\subseteq Y\in\I\) and \(e\notin Y\). Moreover \(X+e\subseteq S\) is
feasible. Extendibility therefore gives a set \(Z\subseteq Y\setminus X\) of size at most \(p\) with
\((Y\setminus Z)+e\in\I\). We remove \(Z\) from \(Q\) and insert \(e\) into \(P\).

It remains to check \cref{eq:seed-invariants} for \(P'=P+e\) and \(Q'=Q\setminus Z\). Since \(Z\) avoids
\(X\supseteq P\), it is contained in \(Q\). The new sets are disjoint because \(e\notin O\) and \(Q'\subseteq O\),
and their union is the feasible set \((Y\setminus Z)+e\). Finally \(Z\) avoids \((O\cap S)\setminus P\), so
\((O\cap S)\setminus P'=(O\cap S)\setminus P\subseteq Q'\).

Each removed record lies outside \(S\), because the members of \(O\cap S\) that are not yet inserted belong to
\(X\). It also extended the old prefix, since \(P\cup Q\) was feasible, so \cref{eq:seed-place} bounds its charge at
this position. At the end of the process \(P=S\), and \(S\cup Q\) is feasible with \(Q\) disjoint from \(S\). Every
remaining record of \(Q\) therefore extends \(S\) and is covered by the estimate for no-operations.

We now add the costs. A position that inserts a record outside \(O\) costs at most \(pa_j\), and the positions that insert records of \(O\) are
excluded from this sum. Since each excluded position has \(a_j\ge g_j\), the included positions cost at most
\(p\sum_{j\in\mathcal J}a_j-pG(S)\) apart from \(X(S)\). The insertions from \(O\) cost \(G(S)\) in the linear case
and zero in the submodular case. Together with the bound on \(\sum_{j\in\mathcal J}a_j\) from part (i), this gives
\[
 \sum_{e\in O}v_e
 \le (p+\Delta)f(S)+X(S)-
 \begin{cases}
  (p-1)G(S) & \text{in the linear estimate},\\
  pG(S)     & \text{in the submodular estimate}.
 \end{cases}
\]
For linear \(f\) this is the first claim of part (ii). For submodular \(f\), adding \(f(S)\) to both sides and using
\cref{eq:seed-values} proves \cref{eq:smoothed-seed}.
\end{proof}

\subsubsection{Offers after the first acceptance}\label{sec:unequal}

We now specify how often a stored record is offered. Fix \(s\ge0\), and for each seed let \(d_i\ge 1+s\) be a
parameter with \(\mu_i=1/d_i\). Consider a record whose first accepting filter has time \(x\) and whose nonsample
arrival label is \(a\). Its offer probability in seed \(i\) is zero if \(x>u_i\), and otherwise it equals
\begin{equation}\label{eq:delayed-offer}
 \pi_i(x,a)=\begin{cases}
  1/d_i & x\le a<u_i,\\
  \displaystyle\min\left\{1,\frac{1-u_i+x}{d_i(z_i-u_i)}\right\}
           & u_i\le a<z_i,\\
  0 &\text{otherwise}.
 \end{cases}
\end{equation}
When \(u_i=z_i\) the second case is empty. Each decision uses a fresh independent coin and does not depend on the
record's past wins. The algorithm therefore needs only the interval that contains \(a\) in the partition by all seed times and
cutoffs.

The analysis uses two functions of the first acceptance time \(x\), namely
\begin{equation}\label{eq:cutoff}
 \begin{aligned}
 K_i(x)&=\begin{cases}
  \min\{1,u_i-x+d_i(z_i-u_i)\} &x\le u_i,\\
  0 &u_i<x\le z_i,\\
  1 &x>z_i ,
 \end{cases}\\
 \Phi_i(x)&=\begin{cases}
 K_i(x)/d_i & x\le z_i,\\
 0 & x>z_i .
 \end{cases}
 \end{aligned}
\end{equation}
The value \(K_i(x)\) is the fraction of the weight of a record that need not be charged to a missed test at seed
\(i\), and \(\Phi_i(x)\) will be the total offer probability at this seed. For \(x>z_i\) the seed precedes the first
acceptance, so the record is not offered and its test fails, which explains the value \(K_i(x)=1\).

We take nonnegative weights \(v_i\) with \(B=\sum_i v_i>0\).
The additional allowance \(t_i\) on insertion gains and the two
charges for missed tests and inclusion are
\begin{equation}\label{eq:unequal}
 \begin{aligned}
 t_i&=(d_i-1-s)v_i,\qquad b_i=(1+s)v_i+t_i=d_i v_i,\\
 R_i(x)&=v_i(1-K_i(x)),\qquad
 A=\max_{0\le x\le1}\sum_i R_i(x),\qquad
 I_*=\sum_i v_i\Phi_i(0).
 \end{aligned}
\end{equation}
The maximum defining \(A\) occurs at some seed time, because moving \(x\) to the next seed time cannot decrease any \(R_i(x)\). Likewise each \(\Phi_i(x)\) attains its maximum at zero.

The next lemma averages over the seeds. Its first bound says that the weighted charges for missed tests are paid by \(AW\)
and the insertion gains, and its second bound controls the probability that a record enters a randomly chosen seed.

\begin{lemma}[Average over the seeds]\label[lemma]{lem:new-repeat}
For the uncapped algorithm and an independent index \(I\) with
\(\Pr[I=i]=v_i/B\),
\begin{align}
 \sum_i v_i\E X(S_i)&\le(A+\rho B)W+
 \sum_i(sv_i+t_i)\E G(S_i),\label{eq:weighted-repeat}\\
 \Pr[e\in S_I]&\le I_*/B+\rho\qquad\text{for every record }e.
 \label{eq:weighted-inclusion}
\end{align}
\end{lemma}
\begin{proof}
Fix a record \(e\) and condition on a nonsample label for it. We also fix the labels and order priorities of the other
records and all their offer coins, where every record has a potential coin at every seed, whether or not it is used. Run the
algorithm without \(e\), and let \(x\) be the earliest time of a filter that accepts \(e\) in this run. If there is no
such filter, then \(e\) never enters the pool and does not affect the execution. Otherwise a label before \(x\) causes
\(e\) to be discarded, and a later label causes it to be stored with first acceptance time \(x\). This holds because
the runs with and without \(e\) agree until its arrival and all previous filters stay active. The endpoints of the intervals have
probability zero.

To prove \cref{eq:weighted-inclusion}, suppose first that \(x\le u_i\). Integrating \cref{eq:delayed-offer} over the
arrival label gives total offer probability
\[
 \frac{u_i-x}{d_i}+\min\{z_i-u_i,(1-u_i+x)/d_i\}=\Phi_i(x).
\]
The first term integrates \(1/d_i\) over \([x,u_i)\). On
\([u_i,z_i)\) the offer probability is constant, and multiplying it
by the length \(z_i-u_i\) gives the second term. The sum equals
\(\min\{u_i-x+d_i(z_i-u_i),1\}/d_i\), which is \(K_i(x)/d_i\) by
\cref{eq:cutoff}. If \(x>u_i\) the offer probability is zero.
A nonsample record can be selected only after an offer. Conditional
on a nonsample label, the probability that \(e\in S_I\) is therefore
at most
\[
 \sum_i\frac{v_i}B\,\Phi_i(x)\le\sum_i\frac{v_i}B\,\Phi_i(0)=\frac{I_*}B .
\]
A sample label has probability \(\rho\), and we allow the bound one
in that case. This proves \cref{eq:weighted-inclusion}.

To prove \cref{eq:weighted-repeat}, let \(e\in O\). We bound its expected contribution
\(v_i X_e(S_i)-(sv_i+t_i)G_e(S_i)\).
If \(x>z_i\), every label either causes \(e\) to be discarded or
places it after the seed. The seed then agrees with the omitted run,
whose filter rejects \(e\), and the contribution is zero.
If \(u_i<x\le z_i\), the record receives no offer in this seed and
its contribution is at most \(v_iX_e(S_i)\le v_iw_e\).
By \cref{eq:cutoff} we have \(K_i(x)=1\) in the first case and
\(K_i(x)=0\) in the second. Both bounds agree with \(R_i(x)w_e\).
The remaining case is \(x\le u_i\). Suppress the current offer of \(e\), and let \(y\) be the resulting value of
\(X_e(S_i)\). We claim that an actual offer gives \(X_e(S_i)=0\) and \(G_e(S_i)\ge y\). For \(y=0\) this holds because
the gains are nonnegative. If \(y>0\), the largest passing marginal strictly exceeds the threshold and hence the
selected gain at its witnessing position. The prefixes agree until \(e\) first wins, so an offered record wins by that
position, and an earlier win gains at least this marginal by diminishing returns.

First consider labels in \([x,u_i)\). The suppressed outcome may depend on earlier wins, so we fix each such history
and leave only the new coin random. With probability \(1-1/d_i\) there is no offer, and the contribution is \(v_iy\).
With probability \(1/d_i\) there is an offer, and the contribution is at most \(-(sv_i+t_i)y\). By \cref{eq:unequal} the expected
contribution is at most
\[
 \Bigl(1-\frac1{d_i}\Bigr)v_iy-\frac{(s v_i+t_i)y}{d_i}
 =\Bigl(v_i-\frac{(1+s)v_i+t_i}{d_i}\Bigr)y
 =\Bigl(v_i-\frac{b_i}{d_i}\Bigr)y=0 .
\]
Next consider the remaining labels, of total mass \(1-u_i+x\). On these labels the suppressed outcome is the same as
in the omitted run. Labels before \(x\) lead to rejection. On labels at least \(u_i\), the filters through time
\(u_i\) are unchanged, and the other competitors of \(S_i\) depend only on those filters, their own labels, and
their fresh coins. A later filter may have changed, but it cannot decide eligibility for \(S_i\), and the fresh
sample phases of this seed are unchanged as well. The case \(u_i=z_i\) is included, since a record that arrives after
the seed has no influence on it.

Among these remaining labels, the mass offered is
\(m_i=\min\{z_i-u_i,(1-u_i+x)/d_i\}\). The common suppressed
value satisfies \(0\le y\le w_e\). The mass \(1-u_i+x-m_i\) without
an offer contributes \(v_iy\) per unit, and the mass \(m_i\) with an
offer contributes at most \(-(sv_i+t_i)y=(v_i-b_i)y\) per unit.
Their total contribution is at most
\[
 \bigl((1-u_i+x)v_i-b_i m_i\bigr)y
 =v_i[1-u_i+x-d_i(z_i-u_i)]_+y\le R_i(x)w_e .
\]
For the equality, if \(m_i=(1-u_i+x)/d_i\) then \(b_im_i\) cancels
the first term, and the positive part vanishes. Otherwise
\(m_i=z_i-u_i\) and \(b_i=d_iv_i\). The last inequality uses
\(R_i(x)=v_i(1-K_i(x))\) and \cref{eq:cutoff}.

Summing over \(i\) gives at most \(\sum_iR_i(x)w_e\le Aw_e\) for each
nonsample record. On a sample label, \(X_e(S_i)\le w_e\) bounds the
sum by \(Bw_e\). Taking expectations over the labels, summing over
\(e\in O\), and using \(w(O)\le W\) gives
\[
 \sum_i\E\bigl[v_iX(S_i)-(sv_i+t_i)G(S_i)\bigr]
 \le\bigl((1-\rho)A+\rho B\bigr)W\le(A+\rho B)W ,
\]
which is \cref{eq:weighted-repeat}.
\end{proof}

\subsubsection{Choosing the phase lengths and the weights}\label{sec:new-factors}

Together the two lemmas reduce the choice of the seed times, cutoffs, rates, and weights to one optimization problem. The parameters \(c,s,h\)
distinguish the settings. On general systems let \((c,s)=(p,0)\) for linear objectives and \((c,s)=(p+1,1)\) for submodular
objectives. Under extendibility let \(s=c-1\) with the same values of \(c\). We set \(h=1\) for nonmonotone
objectives and \(h=0\) otherwise.

Write \(Z_i=W\) for the linear estimate and \(Z_i=f(O\cup S_i)\)
for the submodular estimate. When \(h=0\), \(Z_i\ge W\) by monotonicity.
When \(h=1\), the function \(T\mapsto f(O\cup T)\) is nonnegative
and submodular and has value \(W\) at \(\varnothing\).
By \cref{lem:randomset,eq:weighted-inclusion},
\(\E Z_I\ge(1-I_*/B-\rho)W\). Therefore in all cases
\[
 \sum_i v_i\E Z_i=B\,\E Z_I
 \ge (B-hI_*-h\rho B)W .
\]
On the other hand \cref{lem:new-seed} gives
\(Z_i\le(c+\Delta)f(S_i)+X(S_i)-sG(S_i)\).
Multiplying by \(v_i\), summing, and applying \cref{eq:weighted-repeat}
cancels the terms \(sv_i\E G(S_i)\). Since the returned value \(Y\)
satisfies \(G(S_i)\le f(S_i)\le Y\), we obtain
\[
 \begin{aligned}
 \sum_i v_i\E Z_i
 &\le (c+\Delta)\sum_i v_i\E f(S_i)+(A+\rho B)W+
          \sum_i t_i\E G(S_i)\\
 &\le \left((c+\Delta)B+\sum_i t_i\right)\E Y+(A+\rho B)W .
 \end{aligned}
\]
Comparing the lower and upper bounds on this sum yields
\begin{equation}\label{eq:weighted-combined}
 \bigl(B-A-h I_*-(1+h)\rho B\bigr)W
 \le\left((c+\Delta)B+\sum_i t_i\right)\E Y .
\end{equation}

When \(\rho,\Delta\) tend to zero the factor becomes
\(N_0/(B-A-hI_*)\), where \(N_0=cB+\sum_i t_i\), provided
the denominator is positive. Scaling all the weights multiplies
the numerator and denominator by the same constant. Thus we can
normalize the denominator to one. Define \(P(c,s,h)\) to be the
infimum of
\begin{equation}\label{eq:offer-program}
 \min_{v_i\ge0}\ cB+\sum_i t_i
 \qquad\text{subject to}\qquad B-A-hI_*\ge1
\end{equation}
over all finite lists of times, cutoffs, and rates as above. This is a linear program for any fixed list, because \(t_i\) and \(I_*\) are linear in the weights. The constraint says that for each
seed time \(x\),
\[
 \sum_i v_i\bigl(K_i(x)-h\Phi_i(0)\bigr)\ge1.
\]
Repeated times are allowed, in which case the seeds at the same time use their own sample phases with no filter
arrivals between them. Times zero and one can always be included with weight zero.

The program balances three quantities. The total weight \(B\) counts the comparisons of the optimum with a seed. The number \(A\) is the largest
total charge of one record over all seeds, and \(I_*\) is the loss from the records that enter the seeds of a nonmonotone objective. Rarer offers, which correspond to larger \(d_i\), lower \(A\) and \(I_*\) but raise the allowances \(t_i\).

Explicit choices of the parameters give closed bounds on these infima. The choices below use one seed at each time and the preceding seed
time as the cutoff. For a list of \(k\) positive
filter probabilities summing to one take \(J=k+1\),
\(z_i=\sum_{a<i}\lambda_a\), \(u_i=z_{i-1}\) for \(i>1\),
and \(d_1=1+s\). For \(j<i\) write \(L_{ji}=z_i-z_j\),
\(R_{ji}=R_i(z_j)\) and \(\Phi_{ji}=\Phi_i(z_j)\). Then
\[
 R_{ji}=v_i[1-L_{ji}-(d_i-1)\lambda_{i-1}]_+,\quad
 \Phi_{ji}=(1-R_{ji}/v_i)/d_i\quad(v_i>0).
\]
Indeed \(z_j\le z_{i-1}=u_i\) for \(j<i\), so \cref{eq:cutoff} gives
\[
 1-K_i(z_j)=[1-(u_i-z_j)-d_i(z_i-u_i)]_+
           =[1-L_{ji}-(d_i-1)\lambda_{i-1}]_+ ,
\]
using \(z_i-u_i=\lambda_{i-1}\) and
\(u_i-z_j=L_{ji}-\lambda_{i-1}\). The formula for \(\Phi_{ji}\) is
\(K_i(z_j)/d_i\).
The row at \(z_j\) contributes \(v_j+\sum_{i>j}R_{ji}\) to the
maximum defining \(A\). At \(i=j>1\) the point \(x=z_j\) satisfies
\(u_j<x\le z_j\), so \(K_j(z_j)=0\) and the seed is charged fully. For \(j=1\)
the first branch of \cref{eq:cutoff} has \(u_1=x=z_1=0\) and also
gives zero. For \(i<j\) the seed precedes the acceptance and
contributes nothing.

\begin{lemma}[Explicit values]\label[lemma]{lem:program-values}
With \(\sigma\) from \cref{eq:sigma}, the infima defined by \cref{eq:offer-program} satisfy
\[
 \begin{aligned}
 P(p+1,1,1)&\le p+1+\sigma(2p+1),\\
 P(c,c-1,0)&<c+1-\frac1{(c+1)(c+2)+1}\qquad(c\ge2),\\
 P(p+1,p,1)&<p+3+\frac2p-\frac1{(p+2)^2}.
 \end{aligned}
\]
Moreover \(P(c,s,h)\le3c\) in every setting above, and each bound follows from a choice of weights of total at most three.
\end{lemma}

The proof is in \cref{app:explicit}.

For every \(\varepsilon>0\), parameters from a finite grid give a one-pass algorithm within \(\varepsilon\) of these infima, and its memory is near-linear in the rank.

\begin{lemma}[Approaching the infimum]\label[lemma]{lem:program-algorithm}
Let \(\varepsilon>0\). For the parameters \((c,s,h)\) of each setting above, one random pass attains factor
\(P(c,s,h)+\varepsilon\) with the resource bounds of \cref{thm:explicit}(i).
\end{lemma}

The proof is in \cref{app:explicit}.

\subsection{Smaller charges by discounts, exact search, and earlier cutoffs}\label{sec:refinements}

Each of the following three changes improves the program of \cref{sec:new-factors}. The factors at \(p=3\) for MS and NS come from the last one.

\subsubsection{Random discounts for returning records}\label{sec:discount}

A missed test needs to pay only the excess of the marginal over the threshold. This allows a returning record to compete at
a discount. If the record wins at a small fraction of its marginal value, the threshold that is used to charge other optimal
records falls by the same factor. On a general \(p\)-system, this reduces the charge at as many as \(p-1\) other places.

We use \(s=0\) for L and \(s=1\) for MS and NS, with \(c=p+s\). Each offered record draws a discount \(u\in[0,1)\) and
competes throughout the seed at score \((1-u)f(e\mid S_{<j})\). Fresh sample records have discount zero. Each position selects a
maximum positive feasible score and records both the actual marginal \(g_j\) and the discount \(u_j\) of the winner, which
are both zero at an empty position. We apply the rounding rule of \cref{sec:epochs} to the scores, which gives thresholds
\(a_j\) satisfying
\begin{equation}\label{eq:discount-rounding}
 (1-u_j)g_j\le a_j\le(1+\eta)(1-u_j)g_j+\eta f(S)/r.
\end{equation}
A filter still tests the full marginal of each later arrival. The bound of \cref{lem:historical-storage} remains valid,
since fresh sample records also compete at full marginal.

The distribution of the discount depends on the rate \(1/d\) of the offers. For \(d\ge1\) define
\begin{equation}\label{eq:Cp}
 C_p(d)=\frac{p(d-1)^p}{d^p-(d-1)^p},
\end{equation}
and for \(d>1\) write \(b=C_p(d)\) and
\begin{equation}\label{eq:discount-law}
 A(u)=1-\left(\frac b{b+pu}\right)^{1/p},
 \qquad 0\le u\le1 .
\end{equation}
Conditional on an offer, the probability that the discount is at most \(u\) is \(d\cdot A(u)\). For \(d=1\) the discount is
zero. The next lemma shows that this is a probability distribution and gives the identity on which the analysis rests.

\begin{lemma}[Discount distribution]\label[lemma]{lem:discount-law}
Let \(d>1\) and \(b=C_p(d)\). The function \(d\cdot A\) increases from zero to one on \([0,1]\), and
\begin{equation}\label{eq:discount-identity}
 \int_0^t\bigl(b+(p-1)u+t\bigr)A'(u)\,du=t\qquad(0\le t\le1).
\end{equation}
Moreover \(d-p\le C_p(d)\le d-1\) and \(0\le C_p'(d)\le1\).
\end{lemma}
\begin{proof}
By \cref{eq:discount-law}, \(A\) is increasing with \(A(0)=0\). The condition \(A(1)=1/d\) is equivalent to
\(b/(b+p)=(1-1/d)^p\). Solving this equation for \(b\) gives \(b=p(1-1/d)^p/(1-(1-1/d)^p)\), which is \(C_p(d)\) by
\cref{eq:Cp}. This proves the first claim.

Both sides of \cref{eq:discount-identity} vanish at \(t=0\), so it suffices to compare derivatives. The derivative of the
left side in \(t\) is the integrand at \(u=t\) plus the integral of its partial derivative in \(t\), which equals
\[
 \bigl(b+(p-1)t+t\bigr)A'(t)+\int_0^tA'(u)\,du=(b+pt)A'(t)+A(t).
\]
From \cref{eq:discount-law},
\[
 1-A(t)=b^{1/p}(b+pt)^{-1/p},\qquad
 A'(t)=b^{1/p}(b+pt)^{-1/p-1}=\frac{1-A(t)}{b+pt}.
\]
Hence \((b+pt)A'(t)+A(t)=1\), which is the derivative of the right side.

For the bounds on \(C_p\), we first write
\[
 C_p(d)=\frac{p}{(1+1/(d-1))^p-1}\le\frac p{p/(d-1)}=d-1 ,
\]
where the inequality keeps only the first two terms of the binomial expansion. For the lower bound let \(r_0=1-1/d\). Then
\(1-r_0^p=(1-r_0)(1+r_0+\cdots+r_0^{p-1})\) and \(1-r_0=1/d\), so
\[
 C_p(d)=\frac{p\,r_0^p}{1-r_0^p}=\frac{p\,d\,r_0^p}{1+r_0+\cdots+r_0^{p-1}}
 \ge d\,r_0^p=d\Bigl(1-\frac1d\Bigr)^p\ge d\Bigl(1-\frac pd\Bigr)=d-p .
\]
The first inequality holds because the denominator has \(p\) terms that are at most one, and the second is Bernoulli's
inequality.

It remains to bound the derivative. Since \(dr_0/dd=1/d^2=(1-r_0)^2\), differentiating \(p\,r_0^p/(1-r_0^p)\) gives
\[
 C_p'(d)=\frac{p^2r_0^{p-1}(1-r_0)^2}{(1-r_0^p)^2}
 =\frac{p^2 r_0^{p-1}}{(1+r_0+\cdots+r_0^{p-1})^2}\ge0 .
\]
The mean of \(1,r_0,\ldots,r_0^{p-1}\) is at least their geometric mean \(r_0^{(p-1)/2}\). The denominator is therefore at
least \(p^2r_0^{p-1}\), and \(C_p'(d)\le1\).
\end{proof}

We now repeat the analysis of \cref{sec:new-factors} for discounted scores. The allowances become
\begin{equation}\label{eq:discount-allowance}
 t_i=v_i[C_p(d_i)-s]_+ ,
\end{equation}
which are at most the allowances \((d_i-1-s)v_i\) in \cref{eq:unequal} because \(C_p(d_i)\le d_i-1\). Let \(P_*(p,s,h)\) be
the infimum in \cref{eq:offer-program} with \(c=p+s\), these
allowances, and the following smaller charges in the definition of
\(A\). The probabilities in \cref{eq:delayed-offer} and hence \(I_*\)
stay unchanged. For \(x\le u_i\), put
\[
 w=1-u_i+x,\qquad l=z_i-u_i,\qquad b=C_p(d_i).
\]
Here \(w\) is the total length of the labels for which the seed without the current offer agrees with the run without the record. Only a part of length \(l\) of these labels allows an offer. We replace \(R_i(x)\) by
\begin{equation}\label{eq:fresh-row}
 \widehat R_i(x)=v_i w\left[\left(1+\frac bp\right)
                    (1-l/w)^p-\frac bp\right]_+\qquad(x\le u_i)
\end{equation}
with value zero when \(w=0\), and for \(x>u_i\) we keep \(\widehat R_i(x)=R_i(x)\). As a function of \(r=l/w\), the positive part in \cref{eq:fresh-row} is convex on \([0,1]\), equals one at
zero and vanishes for \(r\ge1/d_i\) by \cref{eq:Cp}. The chord
between zero and \(1/d_i\) therefore bounds it by \([1-d_i r]_+\).
Thus \(\widehat R_i(x)\le R_i(x)\), with strict inequality for
\(p>1,\ v_i>0,\ 0<l/w<1/d_i\). In particular
\(P_*(p,s,h)\le P(p+s,s,h)\).

The smaller charge comes from a discount distribution that depends on the length \(l\). When an offer is unlikely, larger discounts reserve it for large excesses. On the earlier labels \([x,u_i)\) we keep the distribution of \cref{eq:discount-law}. For the remaining labels let
\[
 \pi=\min\{l/w,1/d_i\},\qquad
 \alpha=\left(1+\frac bp\right)(1-\pi)^p-\frac bp .
\]
For \(w=0\) or \(\pi=0\) no draw is needed. Otherwise a record with such a label is offered with probability \(\pi\) on average, and conditional on an offer the discount has the distribution function \(A_\alpha(u)/\pi\), where
\begin{equation}\label{eq:fresh-law}
 A_\alpha(u)=
 \begin{cases}
 0& u<\alpha,\\
 1-\left(\dfrac{b+p\alpha}{b+pu}\right)^{1/p}&\alpha\le u\le1 .
 \end{cases}
\end{equation}
When \(b=\alpha=0\), the discount is zero. Otherwise the function is continuous and increasing on \([\alpha,1]\), and \(A_\alpha(1)=\pi\) because \(b+p\alpha=(b+p)(1-\pi)^p\). For \(\pi=1/d_i\), \cref{eq:Cp} gives \(\alpha=0\), and we recover the law in \cref{eq:discount-law}. The distribution depends only on the first acceptance time and the parameters of the seed, which are known when the offer is made.

\begin{lemma}[Equal phases after a short first phase]\label[lemma]{lem:short-phase}
The numbers in \cref{eq:phase-numbers} satisfy \(m+1\ge k\ge d\ge2\) and \(d>p/\log(p+1)\), and
\[
 P_*(p,1,0)\le(p+1)\Bigl(1+\frac1k\Bigr),\qquad
 P_*(p,1,1)\le(p+1)\Bigl(1+\frac2{k-1}\Bigr).
\]
\end{lemma}

The proof is in \cref{app:explicit}.

One pass with the same resources also comes within \(\varepsilon\) of the infima over the discounted programs.

\begin{lemma}[Discounted offers]\label[lemma]{lem:discount-program}
Let \(\varepsilon>0\). On \(p\)-systems, one random pass attains the factors \(P_*(p,0,0)+\varepsilon\) for L,
\(P_*(p,1,0)+\varepsilon\) for MS, and \(P_*(p,1,1)+\varepsilon\) for NS, with the resource bounds of
\cref{thm:explicit}(i).
\end{lemma}
\begin{proof}
For an unselected \(e\in O\) define
\begin{equation}\label{eq:discount-excess}
 \widetilde X_e=\max_{j:\,S_{<j}+e\in\I}
       [\min\{w_e,f(e\mid S_{<j})\}-a_j]_+ ,
 \qquad \widetilde X=\sum_{e\in O}\widetilde X_e ,
\end{equation}
with \(\widetilde X_e=0\) for selected records. Let \(v_e\) be the values in the proof of \cref{lem:new-seed}. Since
\(v_e\) is at most \(w_e\) and at most \(f(e\mid S_{<j})\), the charge in \cref{eq:seed-place} is at most
\(a_j+\widetilde X_e\) for every unselected record. Consider an insertion at \(j\) that belongs to \(O\). Its reserved
place costs \((1-s)g_j\), and the other \(p-1\) places cost \(a_j\) each apart from the excesses. Before rounding, these
costs sum to
\[
 (1-s)g_j+(p-1)(1-u_j)g_j
      =pg_j-\bigl(s+(p-1)u_j\bigr)g_j.
\]
Every other insertion costs \(p(1-u_j)g_j\le pg_j\). The rounding and no-operation estimates in the proof of
\cref{lem:new-seed} apply with \cref{eq:discount-rounding} in place of \cref{eq:epoch-rounding}. With \(Z=W\) for linear
\(f\) and \(Z=f(O\cup S)\) for submodular \(f\), we obtain
\begin{equation}\label{eq:discount-seed}
 Z\le (c+\Delta)f(S)+\widetilde X-
       \sum_{e\in O}\bigl(s+(p-1)u_e\bigr)G_e ,
\end{equation}
where \(u_e\) is the discount with which \(e\) won, and the term is zero for an unselected \(e\).

To measure the effect of one offer, suppress the current offer of \(e\), and suppose that the resulting excess is
\(\widetilde X_e=y>0\). At a position that attains the maximum in \cref{eq:discount-excess}, let
\(m=\min\{w_e,f(e\mid S_{<j})\}\) and \(t=y/m\). Then \(y=m-a_j\) and \(t\in(0,1]\). Let \(a=[C_p(d)-s]_+\), so that
\(s+a\ge b\). We compare the values of
\begin{equation}\label{eq:discount-charge}
 \widetilde X_e-\bigl(s+a+(p-1)u_e\bigr)G_e
\end{equation}
with and without the offer. If the discount satisfies \(u<t\), the score of \(e\) at this position is at least
\((1-u)m>(1-t)m=a_j\), so \(e\) wins here or earlier and gains at least \(m\) by diminishing returns. The value of
\cref{eq:discount-charge} is then at most \(-(b+(p-1)u)m\), and it has decreased from \(y=tm\) by at least
\(m(t+b+(p-1)u)\). For any other discount the value cannot increase, since a win makes it nonpositive and a loss leaves the
seed unchanged. By \cref{eq:discount-identity}, the expected decrease conditional on an offer is at least
\[
 d\,m\int_0^t\bigl(b+(p-1)u+t\bigr)A'(u)\,du=d\,mt=d\,y .
\]
For \(d=1\) the discount is zero, \(b=0\), and the decrease is at least \(mt=y\). For \(y=0\) the value cannot increase
either. Hence under the original law an offer of probability \(\pi\) leaves an expected value of at most \((1-d\pi)y\).

We now average over the labels, as in \cref{lem:new-repeat}.
On \([x,u_i)\) we use the original law with offer probability \(1/d_i\),
so the expected charge is at most zero, even conditional on the
preceding history. On the other labels of total length \(w\), the
competitors in the suppressed seed are exactly those in the run
without \(e\). In particular the numbers \(m\) and \(t\) do not depend on the label. For \(b+p\alpha>0\) we claim that
\[
 \int_{\alpha}^{t}(t+b+(p-1)u) A_\alpha'(u)\,du
 = t-\alpha \qquad(t\ge\alpha).
\]
Both sides vanish at \(t=\alpha\). The derivative of the integral with respect to \(t\) is \(A_\alpha(t)+(b+pt)A_\alpha'(t)\), and \cref{eq:fresh-law} gives \(A_\alpha'(t)=(1-A_\alpha(t))/(b+pt)\), so this derivative equals one. As before, an offer with a discount below \(t\) wins, and the value of \cref{eq:discount-charge} decreases by at least \(m(t+b+(p-1)u)\). Averaging over the offer and its discount, the expected decrease on these labels is therefore at least \(m[t-\alpha]_+\). This also holds for \(\pi=0\)
and for the point mass at zero. The remaining charge is at most
\(m\min\{t,\alpha\}\le w_e\alpha\). Multiplying by \(v_i w\) gives \(\widehat R_i(x)w_e\), because \(\alpha=0\) for \(l/w\ge1/d_i\). If the excess without the offer is zero, the charge is at most zero. For \(x>u_i\) there is no offer, and the bound \(R_i(x)w_e\) from the proof of \cref{lem:new-repeat} applies.

The offer probabilities have not changed, so \cref{eq:weighted-inclusion}
still holds. Multiplying \cref{eq:discount-seed} by \(v_i\), summing,
and using \(G(S_i)\le Y\) gives \cref{eq:weighted-combined} with
the allowances in \cref{eq:discount-allowance} and
\(A=\max_x\sum_i\widehat R_i(x)\). Each charge is nondecreasing
up to its seed time and zero afterwards, so checking seed times
still suffices.

For finite precision we need to control the effect of rounding
the times and cutoffs on \cref{eq:fresh-row}. Wherever the bracket
is positive, the derivatives of the coefficient \(w\alpha\)
with respect to \(l\) and \(w\) are
\[
 -(p+b)(1-l/w)^{p-1},\qquad
 (1+b/p)(1-l/w)^{p-1}(1+(p-1)l/w)-b/p .
\]
The derivative with respect to \(w\) lies in \([0,1]\). Its lower
bound follows from the positive bracket, and the product
\((1-y)^{p-1}(1+(p-1)y)\) is nonincreasing from one on \([0,1]\).
Both bounds extend across the zero region as difference bounds
by continuity. Increasing \(d_i\) can only reduce the charge
since \(C_p\) increases.

Use the grid of \cref{lem:program-algorithm} with ten times as
many subdivisions. In the comparison of \(x\) to \(x'\) in that
proof, \(w\) increases by at most \(1/n_0\) and \(l\) decreases
by at most \(1/n_0\). The coefficient thus increases by at most
\((p+1+b)/n_0\le(p+d_i)/n_0\). This bound also covers a clipped
\(d_i>n_0\). The numerator \(N_0\) bounds both \(pB\) and
\(\sum_i v_i d_i\), since \(C_p(d)\ge d-p\). Thus \(A\)
increases by at most \(2N_0/n_0\). The inclusion error is unchanged,
and \(C_p'(d)\le1\) bounds the objective increase by \(B/n_0\).
The factor after rescaling is at most
\((N_0+B/n_0)/(1-(2N_0+B)/n_0)\le N_0+\tau/5\).
All coefficients on the grid are rational with polynomial bit length.

Divide each conditional discount distribution into \(M\) intervals
of equal mass and use their left endpoints. For \cref{eq:fresh-law}
these are the rational numbers
\[
 u_j=\frac{(b+p\alpha)(1-j\pi/M)^{-p}-b}{p}
       \qquad(0\le j<M).
\]
Here \(\pi=\min\{l/w,1/d_i\}\) is the offer probability averaged over the labels of total length \(w\). A record with a label in \([u_i,z_i)\) is offered with probability \(\min\{1,w/(d_il)\}\).
For \cref{eq:discount-law} take \(\alpha=0,\pi=1/d\).
The point mass at zero needs no rounding.

Rounding a discount \(u<t\) down to \(u'\) preserves the forced win.
The saving is still at least \(m(t+b+(p-1)u')\), and outside
this event it is nonnegative. Hence the lower bound on the expected
saving falls by at most \((p-1)m/M\), since each interval has
probability \(1/M\) and the widths sum to \(1-\alpha\le1\).

As \(m\le w_e\), the total
extra charge is at most \(B(p-1)W/M\). We take \(M=\lceil p/\rho\rceil\), so that the denominator per unit weight loses at
most another \(\rho\). The bound on \(F'-F\) in the proof of \cref{lem:program-algorithm} then holds with \(3\rho\) in place of
\(2\rho\), and it remains below \(\tau/5\) because its numerator is at most \((2p+1)\eta+18(p+2)\rho\).

To sample an index, we round its cumulative probabilities to multiples of \(2^{-b'}\). This costs at most \(M2^{-b'}\) in
probability of disagreement per draw. With \(2^{b'}\ge4MnJ/\gamma\) for these draws and the offer coins, their combined error is at
most \(\gamma/2\). The storage cap and the phase sampler are the same as in \cref{lem:program-algorithm}.
\end{proof}

\subsubsection{Exact optimization on the stored records for MS}
\label{sec:exact-offers}

Exact search on the pool allows a further improvement. A record that first passes a test at time \(x\) has probability
\(1-x\) of arriving in a later filter phase, conditional on a nonsample label. The search can therefore charge the excess of
that record in proportion to \(1-x\), so a late acceptance, which leaves few opportunities to store the record, costs
little.

Consider finite lists of times, cutoffs, and values \(d_i\ge2\) as in \cref{sec:discount}, and let
\(c_i=p+1+[C_p(d_i)-1]_+\). We define \(P^{\rm pool}_p\) as the infimum of
\begin{equation}\label{eq:pool-program}
 \begin{aligned}
 &\sum_i c_i v_i + b \\
 &\text{subject to}\qquad
 v_i\ge0,\quad \sum_i v_i=1,\quad b\ge0,\qquad
 \sum_i \widehat R_i(x)\le b(1-x)\quad(0\le x\le1)
 \end{aligned}
\end{equation}
over such lists and weights. Here \(\widehat R_i\) is the charge in \cref{eq:fresh-row}. For a fixed list it suffices to check the rows at seed times and at one, because moving \(x\) up to the next such time
cannot decrease the left side or increase the right side.
The solution of this program is the factor that the algorithm attains.

\begin{lemma}[Exact search on the pool]\label[lemma]{lem:pool-program}
For monotone submodular maximization on a \(p\)-system, one random
pass suffices for factor \(P^{\rm pool}_p+\varepsilon\) in
fixed-parameter time with
\(\widetilde O(r\operatorname{poly}(p,1/\varepsilon))\) words.
For the number \(k\) in \cref{eq:phase-numbers},
\[
 P^{\rm pool}_p\le p+1+
 \min\left\{\frac{32}{57},\frac{2}{k+1}\right\}.
\]
\end{lemma}
\begin{proof}
Build the seeds using the offers and discounts of \cref{sec:discount}.
Let \(Y\) be the largest value of a seed, the empty set or an
exact optimum on the final pool. In the run omitting \(e\in O\)
let \(x_e\) be its first acceptance time, taking \(x_e=1\) if
there is none. On a nonsample label, \(e\) is stored exactly when it arrives after that time, since the omitted and actual runs agree up
to the arrival and every earlier filter remains active. The random time \(x_e\) depends only on the other records'
labels, orders, and coins. The stored records from \(O\) form a
feasible set whose value is at least their weight, so
\begin{equation}\label{eq:pool-saving}
 \E Y\ge(1-\rho)\sum_{e\in O} w_e\E(1-x_e).
\end{equation}

Suppose the right side of each row in \cref{eq:pool-program}
is relaxed to \(b(1-x)+\delta\) for some \(\delta\ge0\).
Write \(F=\sum_i c_i v_i+b\). We keep the individual
charges \(\widehat R_i(x_e)w_e\) in the proof of
\cref{eq:weighted-combined} instead of maximizing over \(x_e\).
For a record with no acceptance the nonsample charge is zero,
so the same upper bound applies with our convention for \(x_e\).
The sample labels cost at most \(\rho W\) and the finite discount
distribution of \cref{sec:discount} costs at most another \(\rho W\).
For MS, \cref{eq:discount-seed} reads
\(f(O\cup S_i)\le(p+1+\Delta)f(S_i)+\widetilde X(S_i)-\sum_{e\in O}(1+(p-1)u_e)G_e\).
We multiply this inequality by \(v_i\) and sum over \(i\). The total allowance at seed \(i\) satisfies
\(v_i[C_p(d_i)-1]_+G(S_i)\le v_i[C_p(d_i)-1]_+Y\) and enters the coefficient \(c_i\), as in \cref{eq:weighted-combined}.
Using \(f(O\cup S_i)\ge W\) and \(\sum_i v_i=1\), we obtain
\begin{align*}
 W&\le \left(\sum_i c_i v_i+\Delta\right)\E Y
 +(1-\rho)\sum_{e\in O}w_e\E\sum_i \widehat R_i(x_e)+2\rho W\\
 &\le (F+\Delta)\E Y+(\delta+2\rho)W .
\end{align*}
The last inequality uses \cref{eq:pool-saving} for the terms
\(b(1-x_e)\) and \(w(O)\le W\) for the remaining error.

For the bound \(2/(k+1)\) we use the seed times, cutoffs, and rate in the proof of \cref{lem:short-phase}, with the same \(L\) and \(\alpha\). We choose the weights
\[
 v_i=b(1-z_i)\quad (1\le i\le m+1),\qquad v_0=b\left(1-\alpha\frac md\right).
\]
The numbers \(1-z_i\) for \(i=1,\ldots,m+1\) are \(m/d,(m-1)/d,\ldots,0\), and they sum to \(m(m+1)/(2d)\). The weights are nonnegative, and they sum to one for
\[
 \frac1b=1-\alpha\frac md+\frac{m(m+1)}{2d}.
\]
At time zero the charge is \(v_0+\alpha v_1=b\bigl(1-\alpha\frac md\bigr)+\alpha b\frac md=b\). At every later seed time \(z_i\) only the seed built at this time is charged, and the charge is \(v_i=b(1-z_i)\). The constraints in \cref{eq:pool-program} therefore hold with this \(b\). Since \(C_p(d)=1\), every \(c_i\) equals \(p+1\), and the objective is \(p+1+b\). If \(L=0\), we have \(\alpha=1\), and we give the weight \(v_0\) to a second seed at time zero with its own sample and no offers.

To bound \(b\), we insert \(k=m+1-\alpha\) and collect the terms with \(\alpha\):
\[
 2d\left(\frac1b-\frac{k+1}2\right)
 =2d-2\alpha m+m(m+1)-d(m+2-\alpha)
 =m(k-d)+\alpha(d-m)\ge0 .
\]
The last step uses \(k\ge d\ge m\) and \(\alpha\ge0\). This proves \(b\le2/(k+1)\).

For the bound \(32/57\) we use four equal phases and seed times \(z_i=(i-1)/4\) for \(1\le i\le4\), with \(u_1=0\), \(u_i=z_{i-1}\) for \(i>1\), \(d_i=2\), and \(v=(21,16,12,8)/57\). A seed at one can be added with weight zero.
By \cref{eq:cutoff}, \(1-K_i(z_j)=[1-(i-j-1)/4-2/4]_+\) for \(i>j\).
This equals \(1/2\) at \(i=j+1\), \(1/4\) at \(i=j+2\), and zero
afterwards.
With \(v_i=0\) beyond this list, the charge with \(R_i\) in place of \(\widehat R_i\) at \(z_j\) is
\(v_j+v_{j+1}/2+v_{j+2}/4=32(1-z_j)/57\). In units of \(1/57\) the
four rows are \(21+8+3=32\), \(16+6+2=24\), \(12+4=16\), and \(8\),
and \(1-z_j\) equals \(1,3/4,1/2,1/4\). The weights sum to one.
Since \(\widehat R_i\le R_i\), this makes \(b=32/57\) valid, and \(C_p(2)=p/(2^p-1)\le1\).

It remains to approximate the infimum using finite parameters.
Let \(\tau=\min\{1,\varepsilon\}\) and let \(n_0\) be the least
multiple of four at least \(2000(p+2)^2/\tau\).
We use all triples on the grid of mesh \(1/n_0\) with
\(0\le u_i\le z_i\le1\) and \(2\le d_i\le n_0\).
On this grid we solve the relaxed program with \(\delta=2(p+2)/n_0\).
The four-phase choice belongs to the grid, so the optimum is
below \(p+2\).

To compare the two optima, consider any list in the unrelaxed program with \(F\le p+2\).
We round the times and cutoffs down to the grid, and round the
\(d_i\) up, clipping them at \(n_0\). At a grid row \(x\), the
comparisons \(x\le u_i\) and \(x\le z_i\) do not change. The length \(l\) can decrease by at most \(1/n_0\), and \(w\)
can increase by at most \(1/n_0\). The derivative bounds in the
proof of \cref{lem:discount-program} therefore give a row increase
of at most
\(\sum_i v_i(p+d_i)/n_0\le\delta\), since \(c_i\ge d_i\) and
\(F\le p+2\). By \(C_p'(d)\le1\) the increase in the
objective is at most \(1/n_0\). Combining identical rounded
triples gives a feasible grid solution. The grid optimum
\(F_*\) is consequently at most \(P^{\rm pool}_p+1/n_0\).

We use \(\eta=\rho=\tau/(1000(p+2))\) and
\(\gamma=\tau/(10^4(p+2)^2)\). Since \(\delta\le\rho\),
the factor before the storage cap and finite coin sampling
is at most
\[
 F'=\frac{F_*+\Delta}{1-\delta-2\rho}
 \le F_*+\frac{(2p+1)\eta+3(p+2)\rho}{1-3\rho}
 < F_*+\tau/5 .
\]
We use the grid, the storage cap, and the sampler from the proof of \cref{lem:discount-program}. The cap and the finite sampling fail with total probability at most \(2\gamma\). Since \(F'\le7(p+2)\), \cref{eq:filter-loss} bounds the resulting increase of the factor by
\[
 \frac{2\gamma(F')^2}{1-2\gamma F'}\le\frac{98\gamma(p+2)^2}{1-14\gamma(p+2)}<\tau/5 .
\]
The total excess is therefore below \(\varepsilon\).
The capped pool size depends only on \(r,p,1/\tau\). Enumerating
all its subsets of size at most \(r\) takes fixed-parameter
time, with linear space in the pool size.
\end{proof}

\subsubsection{The last seed that can have used a record}\label{sec:effective-cutoff}

The analysis in \cref{sec:unequal,sec:discount} treats every arrival before the cutoff \(u_i\) as if earlier seeds could have used it. The time of first acceptance often rules out some of these seeds.
Suppose a record first passes a test at time \(x\le u_i\). Among the seeds built by time \(u_i\), only those whose own cutoff is at least \(x\) offer it. Define
\begin{equation}\label{eq:effective-cutoff}
 a_i(x)=\max\bigl(\{x\}\cup\{z_j:z_j\le u_i,\ u_j\ge x\}\bigr)\le u_i .
\end{equation}
We keep the eligibility test \(x\le u_i\). For eligible records we replace \(u_i\) by \(a_i(x)\) in the offer probabilities of \cref{eq:delayed-offer} and in the
discount law of \cref{eq:fresh-law}. For \(x\le u_i\) put
\[
 w=1-a_i(x)+x,\qquad l=z_i-a_i(x),\qquad
 \phi_i(x)=\min\{1/d_i,\ l+(a_i(x)-x)/d_i\}.
\]
On general systems let \(r_i(x)\) be the charge in \cref{eq:fresh-row} with these \(w,l\) and with \(v_i=1\), and let \(c_i=p+1+[C_p(d_i)-1]_+\). On extendible systems we take \(d_i=p+1\) and full
marginals, and put \(r_i(x)=[w-d_i l]_+\) and \(c_i=p+1\). In both cases \(\phi_i(x)=0\) and \(r_i(x)=\mathbf1_{\{x\le z_i\}}\) for \(x>u_i\).

A longer delay leaves more arrivals that cannot yet have affected an earlier filter, but it also excludes more recent acceptances. We can choose this delay separately at each time. We use the grids \(T=\{i/m:0\le i\le m\}\) with integers \(1\le m\le4096(p+1)\). For extendible systems we also allow \(m=(p+1)(p+2)\) and \(m=(p+1)(p+2)+1\). A choice of delays is an integer vector \((D_0,\ldots,D_m)\) with \(1\le D_i\le m\). The cutoff for each seed at time \(i/m\) is \([i-D_i]_+/m\). On extendible systems we also allow the cutoffs \(u_i=(i-D_i)/m\) for all seeds of a run. A seed with negative cutoff makes no offers. The cutoffs are fixed before any records arrive. We allow a list of polynomially many such vectors. It contains all constant vectors and, for \(p=3\), the vectors in the proof of \cref{lem:values-three}. Each vector specifies a separate run of the algorithm. Only its weights and factor need to be computed before the pass, since we run the algorithm for the best choice.

On general systems
there is one seed for each rate \(d\in\{j/20:40\le j\le40(p+1)\}\cup\{1689/625\}\) at every time, and on extendible systems there is one seed at every time. For nonnegative weights \(v_i\) let
\[
 A=\max_{x\in T}\sum_i v_i r_i(x),\qquad
 I=\max_{x\in T}\sum_i v_i\phi_i(x),\qquad B=\sum_i v_i .
\]
Let \(Z^{\rm gen}_{p,h}\) and \(Z^{\rm ext}_{p,h}\) denote the minimum over the applicable grids, the listed vectors, and the weights of
\begin{equation}\label{eq:effective-program}
 \frac{\sum_i c_i v_i}{B-A-hI}
\end{equation}
subject to a positive denominator, where \(h=0\) for MS and \(h=1\) for NS. Let \(Z^{\rm pool}_p\) be the minimum over the same grids and vectors of the program \cref{eq:pool-program} with the charges
\(v_i r_i(x)\) and with rows only at \(x\in T\).
The minima of these programs over the grids are the factors of the corresponding algorithms.

\begin{lemma}[Extended offer intervals]\label[lemma]{lem:effective}
Let \(p\ge2\) and \(\varepsilon>0\). One random pass attains \(Z^{\rm gen}_{p,0}+\varepsilon\) for MS and \(Z^{\rm gen}_{p,1}+\varepsilon\) for NS on general \(p\)-systems, and
\(Z^{\rm ext}_{p,0}+\varepsilon\) for MS and \(Z^{\rm ext}_{p,1}+\varepsilon\) for NS on \(p\)-extendible systems, with the resource bounds of \cref{thm:explicit}(i). Exact search on the pool attains
\(Z^{\rm pool}_p+\varepsilon\) for MS on general systems with the resource bounds of \cref{thm:explicit}(iii). The bounds for extendible systems also hold for \(p=1\).
\end{lemma}
\begin{proof}
Fix a record \(e\) with a nonsample label, and consider the run without \(e\). Let \(x\) be its first acceptance time in this run. Every possible value of \(x\) is a seed time and lies in \(T\). If there is no
such time, then \(e\) is never stored and has zero charge and zero inclusion probability.

For \(x\le u_i\) we first show that for an arrival after \(a_i(x)\) all filters through time \(u_i\) agree in the runs with and without \(e\). Suppose that some filter differs, and take the first one, at
time \(z_j\le u_i\). The earlier filters agree, so all pools and offers up to this seed agree except for the offer of \(e\). The record \(e\) must therefore have been offered in this seed, which requires
\(u_j\ge x\) and an arrival before \(z_j\). By \cref{eq:effective-cutoff}, \(z_j\le a_i(x)\), so the arrival precedes \(a_i(x)\), a contradiction.

Consider now a seed \(i\) with \(x\le u_i\), and suppress the offer of \(e\) in this seed. For labels in \([x,a_i(x))\) the suppressed outcome can depend on earlier wins of \(e\). The record receives an independent
offer of probability \(1/d_i\), so its expected charge is nonpositive conditional on every history, by the proof of \cref{lem:discount-program} or of \cref{lem:new-repeat}. The remaining labels have total
length \(w\). A label before \(x\) leads to rejection. For a label in \([a_i(x),z_i)\), the filters through time \(u_i\) agree with the run without \(e\). Every other competitor is eligible in this seed only if its first acceptance
is at most \(u_i\). Its eligibility, its first acceptance time, and its offer rule in this seed therefore agree in the two runs, and so does the suppressed seed. A label after \(z_i\) does not affect the seed. Among these labels a mass \(\min\{l,w/d_i\}\)
receives an offer. These are exactly the conditions under which the two proofs bound the expected charge, with \(1-u_i+x\) and \(z_i-u_i\) replaced by \(w\) and \(l\). They give the bound \(r_i(x)w_e\)
apart from the same rounding errors. For \(x>u_i\) there is no offer, and the charge is at most \(r_i(x)w_e\) as before.

For \(x\le u_i\) the total offer probability over the nonsample labels is \((a_i(x)-x)/d_i+\min\{l,w/d_i\}=\phi_i(x)\), since \(w+a_i(x)-x=1\). A seed chosen with probability proportional to \(v_i\) therefore contains \(e\) with probability at most \(I/B+\rho\). We
take the maximum over all \(x\in T\) in \(I\), because \(\phi_i\) need not be largest at zero.

Summing the comparisons with one seed with weights \(v_i\), as in \cref{eq:weighted-combined}, gives \cref{eq:effective-program} for the polynomial-time algorithms. For exact search, \cref{eq:pool-saving} pays for the charges as in
the proof of \cref{lem:pool-program}, which gives the factor \(Z^{\rm pool}_p\).

It remains to compute the weights and to bound the errors. For each grid and vector, scaling the denominator of \cref{eq:effective-program} to one gives a linear program with variables for upper bounds on \(A\) and \(I\), and the program for exact search is
already linear. All coefficients are rational with polynomial bit length, so taking the minimum over the supplied list takes polynomial time. A single vector suffices to certify an upper bound on this minimum.

We next bound the optimum. On a grid with \(m\) a multiple of four, we take \(D_i=m/2\) at every time and give weight one to the seeds at times zero and \(1/2\). On general systems these seeds have rate two. Each of them costs \(p+1\), since \(C_p(2)=p/(2^p-1)\le1\). At \(x=0\) the second seed has
\(w=1\) and \(l=1/2\) and hence zero charge. At \(x>0\) the first seed has zero charge. Thus \(A\le1\). Of the two seeds with positive weight, only the second makes offers, so \(I\le1/2\). The denominator is at least \(1/2\), and the factor is at most \(4(p+1)\). In the program for exact search,
the weight one at time zero with \(b=1\) gives \(p+2\).

We normalize the optimal weights to \(B=1\). Every seed costs at least \(p+1\), so the denominator of \cref{eq:effective-program} is at least \(1/4\). We use \(\eta=\rho=\gamma=\min\{1,\varepsilon\}/(10^4(p+2)^2)\). As in the proofs of
\cref{lem:discount-program,lem:pool-program}, the finite discount distributions and the sample labels decrease the denominator by at most \(3\rho\), and the rounding of thresholds increases the numerator by at most \((2p+1)\eta\). Either factor increases by at
most
\[
 \frac{(2p+1)\eta+12(p+1)\rho}{1/4-3\rho}<\varepsilon/2 .
\]
The storage cap and finite sampling fail with total probability at most \(2\gamma\) by the same proofs. The factor before this step is at most \(5(p+1)\), so \cref{eq:filter-loss} bounds the additional increase by
\(50\gamma(p+1)^2/(1-10\gamma(p+1))<\varepsilon/2\).
\end{proof}

The simplest choice is a constant delay. The charge of a record in a seed then depends only on the time since the record first passed a test and on whether this happened at time zero. We can therefore choose the weights one after the other, starting with the last seed, such that the bounds on the charges at every first acceptance time add up to exactly the allowed amount.
This choice gives closed forms for the factors.

\begin{lemma}[Constant delays]\label[lemma]{lem:ext-delay}
On general systems we have
\[
 Z^{\rm pool}_p<p+1+\frac25\quad(p\ge2),\qquad
 Z^{\rm gen}_{p,0}<p+1+\frac{157}{50}\quad(18\le p\le65).
\]
On extendible systems we have
\[
 Z^{\rm ext}_{p,0}<p+1+\frac{89}{100}\quad(1\le p\le8),\qquad
 Z^{\rm ext}_{p,1}<p+3+\frac{7}{5p}\quad(2\le p\le16).
\]
\end{lemma}

The proof is in \cref{app:explicit}.

\subsection{Linear objectives by increasing priorities}\label{sec:fixed-priority}

For \(p=1\) all maximal feasible subsets of any set have the same size, so the system is a matroid. We keep a greedy solution of the records seen so far and, after each arrival, run greedy again on the stored set and the new record.
A record that is discarded is spanned by stored records of at least its weight, and this remains true after later updates. The stored set is therefore optimal at all times and uses \(O(r)\) words. We put \(Q_1=Q_1^{\rm pool}=Q_1^{\rm ext}=1\) and assume \(p\ge2\) in the rest of this subsection.

For linear objectives the discount can depend on when a record first passed a test. Suppose that this happens at time \(x\).
Only an arrival label in \((x,z)\) lets the record compete in a seed at time \(z\). We choose its score so that the expected charge
is at most its weight times the probability that \(p\) independent uniform labels all miss this interval. The same probability
determines in \cref{sec:low} how quickly any algorithm can recognize useful records.

Let \(p\ge2\), and let a stored nonsample record have arrival label \(a\) and first acceptance time \(x<a\). In a seed at
time \(z\ge a\), write \(s=z-x\) and \(v=a-x\). On a general system we discount the weight by the fraction
\begin{equation}\label{eq:priority-dist}
 U_s(v)=\left(\frac{1-s}{1-s+v}\right)^p
       =\left(\frac{1-z+x}{1-z+a}\right)^p .
\end{equation}
The score before rounding is the remaining fraction \(1-U_s(v)\) of the weight. The ratio \((1-z+x)/(1-z+a)\) is nonincreasing in \(z\)
because \(x<a\). The discount therefore decreases and the score increases from seed to seed. This monotonicity permits a comparison with
the run that omits the record. On extendible systems the record competes at its full weight. We use the exact arrival label first and
show below how to implement the rule with finitely many phases.

The bound on the charge uses the survival function
\begin{equation}\label{eq:priority-kernel}
 K(s)=\begin{cases}[1-s]_+^p&\text{on general systems},\\ [1-ps]_+&\text{on extendible systems}\end{cases}\qquad(s\ge0).
\end{equation}
In both cases \(K(0)=1\), and \(K\) is nonincreasing and \(p\)-Lipschitz. Let \(T_0=0\), and let \(T_j\) be the sum of \(j\) independent
waiting times with survival function \(K\). Write
\[
 N_K(t)=\sum_{j\ge0}\Pr(T_j\le t),\qquad I_K=\int_0^1 N_K(t)\,dt .
\]
Bernoulli's inequality gives \(K(s)\ge[1-ps]_+\), so each waiting time stochastically dominates a uniform variable on \([0,1/p]\). The
joint density of \(j\) such uniform variables is at most \(p^j\), and the simplex of nonnegative coordinates with sum at most \(t\) has volume
\(t^j/j!\). Hence \(\Pr(T_j\le t)\le(pt)^j/j!\) and \(N_K(t)\le e^{pt}\).

For general systems define
\begin{equation}\label{eq:priority-factors}
 Q_p=p+\frac{p}{N_K(1)-1},\qquad
 Q_p^{\rm pool}=p+\frac1{I_K}.
\end{equation}
The minimum of \(p\) independent uniform labels has survival function \([1-s]_+^p\), so \(N_K=V\) and \(I_K=I_p\) in the notation of
\cref{eq:intro-wait}. For extendible systems let \(Q_p^{\rm ext}\) denote the first expression with the second function in
\cref{eq:priority-kernel}. We also write \(N(x)\) for the expected number of partial sums, including the empty one, that are at most \(x\) when the
increments are independent and uniform on \([0,1]\). Scaling the waiting times by \(p\) shows that \(N_K(1)=N(p)\) on extendible systems.

\subsubsection{The algorithm}

Write \(w_e\) for the weight of a record. Let \(b\) be the maximum weight of a feasible singleton in the first
sample position of the first seed, or zero if there is none. If \(b>0\), the algorithm selects its earliest maximizer. Weights
above \(b\) are kept exact, and every other weight is rounded down to the largest point that it dominates in
\[
 \{0\}\cup\{b/(1+\eta)^k:0\le k\le k_0\},
 \qquad k_0=\lceil\log_{1+\eta}(r/\eta)\rceil .
\]
The result is called \(\widehat w_e\), and the rule also applies when \(b=0\).

On a general system, a stored nonsample record receives its discount \(u_e\) in the current seed from \cref{eq:priority-dist}. In all other
cases \(u_e=0\), including fresh sample records. The discounted score \((1-u_e)\widehat w_e\) is kept exact above \(b\) and is rounded up on
the same grid at or below \(b\). This gives a score \(q_e\) with
\begin{equation}\label{eq:priority-score}
 (1-u_e)\widehat w_e\le q_e\le\widehat w_e,\qquad
 q_e\le (1-u_e)\widehat w_e+\eta\widehat w_e+\eta b/r .
\end{equation}
Every stored nonsample record competes in every later seed. A position selects a feasible record with the largest
positive \(q_e\), with ties broken by earliest arrival, and uses the winning score as its threshold, or zero if it is empty.
Each filter tests the rounded weight \(\widehat w_e\) before discounting.

\subsubsection{The charge of one record}

For the analysis fix an optimum \(O\) of weight \(W\). For \(e\in O\), let \(X_e\) be the excess
\(\widetilde X_e\) of \cref{eq:discount-excess} for the rounded objective. Thus a selected record has \(X_e=0\), and otherwise
\(X_e\) is the largest positive excess of \(\widehat w_e\) over a threshold at which it is feasible, or zero. Let \(G_e\) be
the rounded weight of \(e\) when it is selected and zero otherwise. Write \(H_e=(p-1)u_e\) on general systems and
\(H_e=p-1\) on extendible systems.
The first comparison is between \(O\) and one seed. The seed pays for \(O\) with \(p\) times its value and the charges \(X_e\), and every selected optimal record reduces its charge by \(H_eG_e\).

\begin{lemma}[One seed with discounted weights]\label[lemma]{lem:priority-seed}
Every seed \(S_i\) satisfies
\begin{equation}\label{eq:priority-seed}
 (1-2\eta)W\le
 (p+2p\eta)\widehat w(S_i)+p\eta W+
     \sum_{e\in O}(X_e-H_eG_e).
\end{equation}
\end{lemma}
\begin{proof}
We first show that rounding loses little of the optimum. At a positive grid point
the relative loss is at most \(1-1/(1+\eta)\le\eta\), because consecutive grid points differ by the factor \(1+\eta\). A
record rounded to zero has weight at most \(b(1+\eta)^{-k_0}\le\eta b/r\) by the choice of \(k_0\), and \(O\) has at most
\(r\) such records. Since \(b\) is the weight of a feasible singleton, \(b\le W\), and therefore
\(\widehat w(O)\ge W-\eta W-\eta b\ge(1-2\eta)W\). It remains to bound \(\widehat w(O)\) by the right side of
\cref{eq:priority-seed}. The assignments used below need only that \(O\) is feasible.

On a general system, the assignment in the proof of \cref{lem:discount-program} gives at most \(p\) places to each
insertion. An unselected record of \(O\) that is assigned to a place with threshold \(a_j\) has rounded weight at most \(a_j+X_e\). An insertion
of score \(q_e\) by a record outside \(O\) therefore costs at most
\[
 pq_e\le p\widehat w_e+p\eta\widehat w_e+p\eta b/r
\]
apart from the excesses. An insertion by \(e\in O\) uses one of its places for \(e\) itself and costs in total at most
\[
 \widehat w_e+(p-1)q_e
 \le p\widehat w_e-(p-1)u_e\widehat w_e+(p-1)\eta(\widehat w_e+b/r)
\]
by \cref{eq:priority-score}, and the second term on the right is \(H_eG_e\). There are at most \(r\) insertions, so the rounding terms add at most
\(p\eta\widehat w(S_i)+p\eta b\le p\eta\widehat w(S_i)+p\eta W\). A record of \(O\) that extends the whole seed
is charged at an empty position of threshold zero and pays only \(X_e\). Adding these costs proves \cref{eq:priority-seed}.

On an extendible system the scores and thresholds are the rounded weights themselves. The assignment of
\cref{lem:new-seed} charges \(p\) places only to insertions outside \(O\), and an insertion by \(e\in O\) costs its own weight
\(\widehat w_e=p\widehat w_e-(p-1)G_e\). This gives the bound \(p\widehat w(S_i)+\sum_{e\in O}(X_e-(p-1)G_e)\) without any rounding error.
\end{proof}

\subsubsection{The effect of one arrival}

To bound the charge of a record \(e\in O\), we compare the run of the algorithm with the run that omits \(e\) from the stream. The labels and relative orders of all other records are the same in both runs. In this comparison \(e\) cannot influence records that outweigh its own score.

\begin{lemma}[Records above the score]\label[lemma]{lem:priority-filters}
Let \(e\in O\) have a nonsample label \(a\), fix a seed \(i\) with \(z_i>a\), and suppose that \(e\) is stored and has score \(q\) in seed \(i\). Then every other
nonsample record \(g\) with \(\widehat w_g>q\) passes the same filters on arrival in both runs, for all filters through seed \(i\). In particular
\(g\) has the same first acceptance time and the same score in every seed through \(i\) in both runs.
\end{lemma}
\begin{proof}
The two runs have the same scale \(b\) and agree until \(e\) arrives. The score of \(e\) before rounding is nondecreasing over the seeds, and rounding up preserves
the order. Hence the score of \(e\) is at most \(q\) in every seed through \(i\).

We use induction over the seeds. Take a seed \(i'\le i\), and assume the claim for all earlier filters. A competitor \(g\ne e\) with score above \(q\) in
this seed satisfies \(\widehat w_g>q\). By induction it is stored in both runs or in neither, with the same first acceptance time and hence with the
same score. The fresh sample records of seed \(i'\) are the same in both runs, since \(e\) has a nonsample label. The two sets of competitors with
score above \(q\) therefore coincide.

At each position we record the pair of the winner and its score, or \((\varnothing,0)\) at an empty position. Consider the first position, if any,
at which the pairs of the two runs differ. The prefixes before this position agree, so the feasible competitors of score above \(q\) are the
same in both runs. If one run chose such a competitor, it would be the best one in the other run as well, contrary to the difference. Hence both winning scores
at the difference are at most \(q\), and so are both thresholds.

Now let \(g\) be a nonsample record with \(\widehat w_g>q\) that arrives after seed \(i'\). Suppose that \(g\) passes the test of some position of this
seed in one run. If this position precedes the difference, or if there is no difference, the test is identical in the other run. Otherwise \(g\) extends the prefix at that
position, and by down-closure it extends the common prefix at the difference. Its rounded weight exceeds both thresholds there, so \(g\) passes this filter in both
runs. The filter therefore makes the same decision on \(g\) in both runs, which completes the induction. The first acceptance time of \(g\) is the earliest of
these filters, and the score of \(g\) depends only on this time, its label, and the seed.
\end{proof}

The second lemma bounds the expected charge of \(e\) over its random label.

\begin{lemma}[Charges with increasing priorities]\label[lemma]{lem:priority-charge}
Let \(e\in O\) have a nonsample label, and let \(x\) be the time of the first seed whose test it passes in the run without
\(e\). If \(x\le z_i\), then conditional on the labels and relative orders of the other records,
\begin{equation}\label{eq:priority-missed}
 \E[X_e-H_eG_e]\le w_e K(z_i-x)
\end{equation}
in seed \(i\). The charge \(X_e-H_eG_e\) is zero if \(x>z_i\) or if \(e\) passes no test.
\end{lemma}
\begin{proof}
If \(x>z_i\), or if \(e\) passes no test, then \(e\) never competes through seed \(i\) and this seed agrees with the omitted run. Its filter rejects \(e\), so the charge is
zero. Let \(x\le z_i\), and let \(y\) be the value of \(X_e\) for seed \(i\) in the run without \(e\). Both \(x\) and \(y\) are independent of the label \(a\) of
\(e\). If \(\widehat w_e=0\), then the score, excess, and gain of \(e\) vanish. We therefore assume \(\widehat w_e>0\).

If \(a<x\), then \(e\) is discarded on arrival, and if \(a>z_i\), then seed \(i\) is complete before \(e\) arrives. In both cases the charge equals \(y\). Let now \(x<a<z_i\). Then \(e\)
is stored with first acceptance time \(x\) and competes in seed \(i\) with a positive score \(q\). We show the following two statements.
\begin{enumerate}[label=(\alph*)]
\item If \(e\) loses throughout seed \(i\), then \(X_e=y\).
\item If \(e\) has not won before a position and is feasible there, then the prefixes of the two runs at this position agree.
\end{enumerate}
For (b), suppose that the pairs of winner and score differ at an earlier position. Take the first such position. The record \(e\) is feasible there by
down-closure and has not won. By \cref{lem:priority-filters}, the competitors other than \(e\) with score above \(q\) are the same in both runs. The prefixes before this position agree, so the same ones among them are feasible. If there were a feasible one, the best of them would win in both runs, and the position would not differ. Hence none of them
wins in either run at this position. The actual run has the feasible competitor \(e\) of score \(q\), so its winner is another record \(g\) of score \(q\) that arrived before \(e\). The status and the
score of \(g\) were determined before \(e\) arrived. Hence \(g\) competes with the same score in the omitted run. No competitor has a larger score there, and a competitor of the
same score that arrived before \(g\) would also have been present in the actual run. So \(g\) wins in both runs, a contradiction. This proves (b). For (a), if \(e\) loses, then by (b)
all prefixes at which \(e\) is feasible agree in the two runs. The winners at these positions agree as well by the same argument, and with them the thresholds. The excess depends only on these thresholds.

Let \(t=y/\widehat w_e\in[0,1]\), and let \(u\) be the discount of \(e\). Suppose \(t>0\) and \(u<t\). At a position that attains the excess in the run without \(e\), the
threshold is
\[
 \widehat w_e-y=(1-t)\widehat w_e<(1-u)\widehat w_e\le q .
\]
If \(e\) had not won by this position, the prefixes would agree by (b), and the score of \(e\) would exceed the winning score of the omitted run, so \(e\) would win at this position. Hence \(e\) wins in this seed. Its
excess becomes zero and \(G_e=\widehat w_e\), so its charge is \(-H_e\widehat w_e\). Compared with \(y\), the charge has decreased by \((t+(p-1)u)\widehat w_e\) on general systems and by
\((t+p-1)\widehat w_e\) on extendible systems. For every other discount a loss gives charge \(y\) by (a), and a win gives a nonpositive charge.

We integrate this decrease over the label \(a\), and write \(s=z_i-x\). For \(t=0\) the charge is nonpositive on every label, so suppose
\(t>0\). On extendible systems \(u=0\), so every label in \((x,z_i)\)
forces a win, and \(t+p-1\ge pt\). The expected charge is at
most
\[
 t\widehat w_e-s(t+p-1)\widehat w_e\le t(1-ps)\widehat w_e\le K(s)w_e .
\]
On general systems, first let \(s=1\). Then every nonsample label gives discount zero, so \(e\) wins whenever \(t>0\), and the charge is at most zero. Now let \(0\le s<1\).
The function \(U_s\) decreases from one at \(v=0\) to \((1-s)^p=K(s)\) at \(v=s\). If \(t\le K(s)\), then the charge is at most \(t\widehat w_e\le K(s)w_e\). If \(t>K(s)\), let
\(v_0\in[0,s)\) satisfy \(U_s(v_0)=t\). Every label with \(v_0<a-x<s\) has discount below \(t\) and forces a win. Subtracting the integral of the decrease from \(t\) shows that the
expected charge per unit of \(\widehat w_e\) is at most
\[
 t-\int_{v_0}^s\bigl(t+(p-1)U_s(v)\bigr)dv=D_s(v_0),\qquad
 D_s(v)=U_s(v)(1-s+v)-(p-1)\int_v^s U_s(b')\,db' .
\]
Differentiating \cref{eq:priority-dist} gives \((1-s+v)U_s'(v)=-pU_s(v)\), and therefore
\[
 D_s'(v)=U_s(v)+(1-s+v)U_s'(v)+(p-1)U_s(v)=0 .
\]
The bound is thus the same for every \(t>K(s)\), and \(D_s(v_0)=D_s(s)=U_s(s)=(1-s)^p=K(s)\). Multiplying by \(\widehat w_e\le w_e\) proves
\cref{eq:priority-missed}.
\end{proof}

\subsubsection{The weight that has passed a test}

A record first accepted at \(x\) contributes its weight times \(K(t-x)\) to the charge at time \(t\ge x\). The next lemma recovers from these discounted sums the total weight of the records accepted by a given time. Let \(dN_K\) be the expected counting measure of the partial sums \(T_j\), so that \(N_K(t)=\int_{[0,t]}dN_K\). It has an atom of mass one at zero, since \(T_0=0\).

\begin{lemma}[Sums of waiting times]\label[lemma]{lem:renewal}
\begin{enumerate}[label=(\roman*)]
\item Let \(K\) be one of the functions in \cref{eq:priority-kernel}, and let \(F(t)\) be the mass of \([0,t]\) under a finite nonnegative measure \(dF\) on \([0,1]\). Then for \(0\le t\le1\)
\begin{equation}\label{eq:Rnu}
 C(t)=\int_{[0,t]}K(t-x)\,dF(x)
 \quad\text{implies}\quad
 F(t)=\int_{[0,t]}C(t-u)\,dN_K(u).
\end{equation}

\item For \(p\ge2\),
\begin{equation}\label{eq:V-bounds}
 1+(p+1)t-\frac1{p+1}\le V(t)\le 1+(p+1)t
 \qquad(0\le t\le1).
\end{equation}
In particular \((p+3)/2-1/(p+2)\le I_p\le(p+3)/2\).
\end{enumerate}
\end{lemma}
\begin{proof}
\emph{Part (i).} We first show that
\begin{equation}\label{eq:last-sum}
 \int_{[0,v]}K(v-u)\,dN_K(u)=1\qquad(0\le v\le1).
\end{equation}
Given \(T_j=u\le v\), the next increment exceeds \(v-u\) with probability \(K(v-u)\). The left side is therefore \(\sum_{j\ge0}\Pr(T_j\le v<T_{j+1})\). These events are disjoint, and exactly one of them occurs unless all partial sums stay at most \(v\). The probability of the latter is at most \(\Pr(T_j\le1)\le p^j/j!\) for every \(j\), and hence it is zero.

We insert the formula for \(C\) on the right side of the implication and exchange the order of integration:
\[
 \int_{[0,t]}C(t-u)\,dN_K(u)
 =\int_{[0,t]}\left(\int_{[0,t-x]}K(t-x-u)\,dN_K(u)\right)dF(x)
 =\int_{[0,t]}dF(x)=F(t).
\]
The middle step applies \cref{eq:last-sum} with \(v=t-x\).

\emph{Part (ii).} Fix \(0\le t\le1\), and let \(L\) be the first index with \(T_L>t\). Then \(\E L=\sum_{j\ge0}\Pr(T_j\le t)=V(t)\). Each waiting time has mean
\(\int_0^1(1-s)^p\,ds=1/(p+1)\), and the event \(L\ge j\) depends only on the waiting times before the \(j\)th. Summing the expected waiting times up to \(L\) gives
\[
 \E T_L=\sum_{j\ge1}\frac{\Pr(L\ge j)}{p+1}=\frac{V(t)}{p+1} .
\]
Let \(A=t-T_{L-1}\) be the time since the last partial sum. Conditional on \(A\), the current waiting time exceeds \(A\), and the probability that it exceeds \(A+w(1-A)\) is
\(((1-A)(1-w))^p/(1-A)^p=(1-w)^p\) for \(0\le w\le1\). The remaining wait is therefore distributed as \(1-A\) times a fresh waiting time, and \(\E T_L=t+(1-\E A)/(p+1)\).
Comparing the two expressions for \(\E T_L\) gives
\[
 V(t)=1+(p+1)t-\E A .
\]
To bound \(\E A\), let \(0<u<t\). If \(A>u\), then no partial sum lies in \([t-u,t]\). Conditional on the process up to time \(t-u\), let \(b\) be the time since the last partial sum. The current
waiting time survives a further \(u\) with probability \(([1-b-u]_+/(1-b))^p\le(1-u)^p\). Hence \(\Pr(A>u)\le(1-u)^p\) and \(0\le\E A\le1/(p+1)\), which proves
\cref{eq:V-bounds}. For the integral we can keep the dependence on \(t\).
Since \(A\le t\), integrating its tail and then exchanging the order
of integration gives
\[
 \int_0^1\E A\,dt\le \int_0^1\int_0^t(1-u)^p\,du\,dt
 =\int_0^1(1-u)^{p+1}\,du=\frac1{p+2}.
\]
Integrating the identity for \(V(t)\) gives \(I_p=1+\frac{p+1}2-\int_0^1\E A\,dt=\frac{p+3}2-\int_0^1\E A\,dt\), and hence both bounds on \(I_p\).
\end{proof}

For extendible systems we need the function \(N\) from the beginning of this subsection, which counts the partial sums of uniform increments. At an integer \(p\) it is close to \(2p+\frac23\), with an error that decreases exponentially in \(p\).

\begin{lemma}[Partial sums of uniform variables]\label[lemma]{lem:uniform-count}
We have
\begin{equation}\label{eq:uniform-count}
 N(x)=\sum_{j=0}^{\lfloor x\rfloor}
       \frac{(-1)^j(x-j)^j e^{x-j}}{j!}\qquad(x\ge0),
\end{equation}
and \(N(2)>4+\frac23\). Moreover \(\bigl|N(3)-6-\frac23\bigr|<\frac1{7200}\), and for every integer \(p\ge1\)
\[
 \left|N(p)-2p-\frac23\right|\le\frac{1}{9\cdot2^p}.
\]
\end{lemma}

The proof is in \cref{app:explicit}.

\subsubsection{The approximation factor}

We weight the seeds so that the total expected charge of every record is at most its weight. The sum of the weights then determines the factor.

\begin{lemma}[Increasing priorities]\label[lemma]{lem:priority}
Let \(p\ge2\). For linear objectives one random pass attains
\(Q_p+\varepsilon\) on general systems and
\(Q_p^{\rm ext}+\varepsilon\) on extendible systems in polynomial
time. Exact search on the stored records gives
\(Q_p^{\rm pool}+\varepsilon\) on general systems in fixed-parameter
time. All three algorithms use
\(\widetilde O(r\operatorname{poly}(p,1/\varepsilon))\) words. Moreover,
\[
\begin{aligned}
Q_p&=p+\frac{p}{V(1)-1}\le p+\frac{p+1}{p+2}<p+1,\\
 Q_p^{\rm pool}&=p+\frac1{I_p}\le p+\frac2{p+3-2/(p+2)},\\
 Q_p^{\rm ext}&=p+\frac{p}{N(p)-1}<p+\frac12+\frac1{11p}.
\end{aligned}
\]
\end{lemma}
\begin{proof}
The algorithm uses every time \(z_i=i/m\), \(0\le i\le m\), for a seed. We first consider exact phase sampling without a storage cap. Let \(Y\) be the largest weight of a seed or, for the fixed-parameter algorithm, the better of this weight and the exact optimum on the pool \(P\).

We first express the charges through the first acceptance times. For \(e\in O\) let \(x_e\) be the first acceptance time in the run without \(e\), with \(x_e=\infty\) if \(e\) never passes a test. Define
\begin{equation}\label{eq:first-F}
 F(t)=(1-\rho)\sum_{e\in O}w_e\Pr(x_e\le t),\qquad
 C(t)=\int_{[0,t]} K(t-x)\,dF(x).
\end{equation}
Here \(F(t)\) is the expected weight of the optimal records with a nonsample label that would pass a test by time \(t\), and \(F(1)\le W\).
The time \(x_e\) depends only on the other records, and the run agrees with the run without \(e\) until \(e\) arrives. A record \(e\) with a nonsample label is therefore stored if it arrives after \(x_e\). The arrival time is uniform on \([0,1]\) under such a label, so
\begin{equation}\label{eq:first-pool}
 \int_0^1 F(t)\,dt=(1-\rho)\sum_{e\in O} w_e\E[1-x_e]_+
 \le \E w(O\cap P).
\end{equation}

We next bound \(C\) from below. In every discount calculation we round the label of a nonsample record up to the right endpoint of its grid cell, and we use the same endpoint in every seed. The scores remain nondecreasing over the seeds, so \cref{lem:priority-filters} still applies. Rounding up can only reduce the discount and thus preserves every forced win in the proof of \cref{lem:priority-charge}. It reduces the credit \((p-1)u_e\). For fixed \(x_e\) and \(z_i\) the discount is nonincreasing in the label, so on each grid cell the average loss is at most \((p-1)w_e\) times the drop of the discount across the cell. These drops sum to at most one, and each cell has length \(1/m\), so the expected loss is at most \((p-1)w_e/m\).

By \cref{lem:priority-charge} and \cref{eq:priority-missed}, the expected charge in seed \(i\) of a record with a nonsample label is at most \(w_eK(z_i-x_e)+(p-1)w_e/m\) for \(x_e\le z_i\) and zero for \(x_e>z_i\). A sample label has probability \(\rho\) and costs at most \(w_e\). The expected charges in seed \(i\) thus sum to at most \(C(z_i)+\bigl(\rho+(p-1)/m\bigr)W\). We insert this in \cref{eq:priority-seed} and use \(\widehat w(S_i)\le Y\), which gives
\[
 C(z_i)\ge\Bigl(1-(p+2)\eta-\rho-\frac{p-1}m\Bigr)W-(p+2p\eta)\,\E Y .
\]
All first acceptance times are grid times. For \(t\in[z_i,z_{i+1})\) there is no acceptance in \((z_i,t]\), and the \(p\)-Lipschitz function \(K\) decreases by at most \(p/m\) between \(z_i-x\) and \(t-x\). Hence \(C(t)\ge C(z_i)-pW/m\). With
\begin{equation}\label{eq:first-d}
 \epsilon_0=(p+2)\eta+\rho+\frac{2p}m,\qquad b_0=p+2p\eta,\qquad
 \Delta=(1-\epsilon_0)W-b_0\,\E Y
\end{equation}
we have shown that \(C(t)\ge\Delta\) for every \(t\in[0,1]\). By \cref{lem:renewal}(i),
\begin{equation}\label{eq:first-inverse}
 F(t)=\int_{[0,t]}C(t-u)\,dN_K(u)\ge\Delta N_K(t)\qquad(0\le t\le1).
\end{equation}

The two factors follow from this inequality. In polynomial time we use \cref{eq:first-inverse} at \(t=1\). As \(F(1)\le W\), it gives \(W\ge\Delta N_K(1)\), and by \cref{eq:first-d}
\begin{equation}\label{eq:priority-poly}
 \left(1-\frac1{N_K(1)}-\epsilon_0\right)W\le b_0\,\E Y .
\end{equation}
For exact search, \(O\cap P\) is a feasible subset of the pool, so \(\E Y\ge\E w(O\cap P)\). Integrating \cref{eq:first-inverse} and using \cref{eq:first-pool}, we obtain \(\E Y\ge\Delta I_K\), and by \cref{eq:first-d}
\begin{equation}\label{eq:priority-fpt}
 (1-\epsilon_0)W\le\left(b_0+\frac1{I_K}\right)\E Y .
\end{equation}

Before the errors, the two factors are \(pN_K(1)/(N_K(1)-1)\) and \(p+1/I_K\), which are the expressions in \cref{eq:priority-factors}. For general systems \(V(1)-1\ge p+1-1/(p+1)=p(p+2)/(p+1)\) by \cref{eq:V-bounds}, and this gives the bound on \(Q_p\). The bound on \(Q_p^{\rm pool}\) follows from the lower bound on \(I_p\). For extendible systems \(N_K(1)=N(p)\). Write \(N(p)-1=2p-y\), so that
\[
 Q_p^{\rm ext}-p=\frac p{2p-y}=\frac12+\frac{y}{2(2p-y)} .
\]
The last term is less than \(\frac1{11p}\) if and only if \(y<\frac{4p}{11p+2}\). \Cref{lem:uniform-count} bounds \(y\) in three cases.
\begin{itemize}[itemsep=1pt,topsep=3pt]
\item At \(p=2\), \(N(2)>4+\frac23\) gives \(y<\frac13=\frac{4p}{11p+2}\).
\item At \(p=3\), \(y<\frac13+\frac1{7200}<\frac{12}{35}=\frac{4p}{11p+2}\).
\item For \(p\ge4\), \(y\le\frac13+\frac1{144}<\frac{16}{46}\le\frac{4p}{11p+2}\), because the last fraction increases with \(p\).
\end{itemize}
This proves the bound on \(Q_p^{\rm ext}\).

For finite precision take \(\tau=\min\{1,\varepsilon\}\), \(\eta=\rho=\gamma=\delta=\tau/(10^4(p+2)^2)\), and \(m=\lceil100p^2/\delta\rceil\). Then \(\epsilon_0\le(p+5)\delta\). The two factors before errors have numerator at most \(p+1\) and denominator at least \(1/2\), since \(N_K(1)\ge2\) and \(I_K\ge1\). The actual numerator increases by \(2p\delta\) and the denominator decreases by \(\epsilon_0\). Subtraction of the two fractions bounds the increase in the factor by
\[
 \frac{2p\delta+2(p+1)(p+5)\delta}{1/2-(p+5)\delta}<\tau/5,
\]
and the resulting factor is at most \(3p\).

For the storage bound, the first sample position uses exact weights. At every
other position the rounded weights are fixed before its fresh sample.
The bound of \cref{lem:historical-storage} for one position therefore
applies, where unseen records of equal rounded weight are ranked by any fixed order, because a successful test requires strict inequality.
All feasible nonsample arrivals of weight above \(b\) pass the very first
test. For the others only the \(k_0+2\) possible scores at or below
\(b\) matter, and only the first occurrence of each in a
seed is needed. With \(J=m+1\) seeds, we cap the number of stored filter arrivals at
\[
 J(k_0+3)\left\lceil(Jr/\rho)\log(Jr/\gamma)\right\rceil .
\]
Overflow has probability at most \(\gamma\), and then the algorithm returns the empty
set. We allow another \(\gamma\) for a mismatch in the
phase sampler of \cref{lem:historical-storage}(iii). By \cref{eq:filter-loss} the
factor increases by at most
\(2\gamma(3p)^2/(1-6p\gamma)<\tau/5\).
The two errors sum to less than \(\varepsilon\). The cap and \(O(Jr)\) words for the seeds give the space bound. For exact search the
cap depends only on \(r,p,1/\tau\), so the enumeration
in \cref{lem:pool-program} takes fixed-parameter time here as well.
\end{proof}

\subsection{Submodular objectives by capped scores}\label{sec:capped-offers}

For a submodular objective a record can have different marginals in different seeds, so \cref{lem:priority-filters} no longer applies. If a record wins in one seed, it changes the thresholds of this seed. This changes which later
arrivals are stored, and the changed arrivals compete in all later seeds. We limit this effect by capping the score of every stored record by a multiple of a marginal that was observed at its arrival. A win at a small score can then change only competitors with
small scores. \Cref{sec:caps,sec:one-record} prove the common estimates, and \cref{sec:repeated-caps,sec:repeated-ns,sec:three-ext} choose the scores for each class.

\subsubsection{Caps from the arrival of a record}\label{sec:caps}

The algorithms use \(K\) equal filter phases and \(J=K+1\) seeds at times \((i-1)/K\). \emph{Phase} \(\ell\) is the filter phase that follows seed \(\ell\). A stored record that arrives in phase \(\ell\) has \emph{age} \(h\) in seed \(\ell+h\). Let \(b\) be the maximum
feasible positive marginal at the first sample position, or zero if none exists. Scores are compared exactly. For the filter thresholds,
each winning score \(q\) is rounded up on the grid of \cref{sec:fixed-priority} for the scale \(b\), where zero and scores above \(b\) are kept
exact. The threshold \(a\) then satisfies
\begin{equation}\label{eq:two-rounding}
 q\le a\le(1+\eta)q+\eta b/r .
\end{equation}
Filters compare the full marginal of an arrival with the thresholds. For a stored record \(e\), let \(M_e\) be its largest marginal among all tests that it passed at its arrival. The
algorithm stores the cap
\begin{equation}\label{eq:two-Ce}
 C_e=\frac{[M_e-\eta b/r]_+}{1+\eta} .
\end{equation}
Fresh sample records compete at full marginal. The score of a stored record at a feasible prefix is a nondecreasing function of its marginal \(m\) at this prefix, and it is at most \([m]_+\). This function depends only on the age of the record, its first
acceptance time, its cap, and its own random draws, and not on whether the record won before. Each position selects a maximum positive score and breaks ties by a fixed order that is preserved when a record is omitted.

The storage bound of \cref{lem:historical-storage} applies to these algorithms. Every feasible nonsample record with singleton marginal above \(b\)
passes the first test. For the other records no marginal exceeds \(b\), so only the thresholds on the grid matter. By down-closure and diminishing returns, a record that passes some test with a given threshold also passes the first test of the same seed with this threshold, at a
marginal at least as large. The threshold at every position is at least every feasible marginal of a fresh record there, so the sampling argument of \cref{lem:historical-storage} is unchanged. For the same reason the first test at each threshold suffices to compute \(M_e\).

We next compare the optimum with one seed. Fix an optimum \(O\) of value \(W\) with the weights \(w_e\) of \cref{sec:charges}. Let \(X_e(S_i)\) be the excess \(\widetilde X_e\) of \cref{eq:discount-excess} in seed \(i\), and let \(G_e(S_i)\) be the gain when \(e\) is inserted and zero
otherwise. We say that a stored record is offered with \emph{discount} \(u\) if its score is at most \((1-u)[m]_+\).

\begin{lemma}[One seed with capped scores]\label[lemma]{lem:cap-seed}
For a nonnegative submodular objective and every seed \(S_i\),
\begin{equation}\label{eq:cap-seed}
 f(O\cup S_i)\le(p+1+p\eta)f(S_i)+p\eta W+
          \sum_{e\in O}\bigl(X_e(S_i)-L_{ei}G_e(S_i)\bigr).
\end{equation}
Here \(L_{ei}=p\) on extendible systems. On general systems \(L_{ei}=1+(p-1)u\) if \(e\) is a nonsample record that is offered in seed \(i\) with discount \(u\), and \(L_{ei}=0\) otherwise.
\end{lemma}
\begin{proof}
We use the values \(v_e=f(e\mid O_{<e}\cup S_i)\) from the proof of \cref{lem:new-seed}, whose sum over
\(O\) is \(f(O\cup S_i)-f(S_i)\). An unselected \(e\in O\) that is assigned to a position with threshold \(a\)
costs at most \(a+X_e(S_i)\), and a selected one has \(v_e=0\). A record of \(O\) that extends the whole seed is assigned to an empty position, whose threshold is zero.

An insertion with score \(q\) and gain \(g\) has \(q\le g\), so its threshold is at most \((1+\eta)g+\eta b/r\) by \cref{eq:two-rounding}. On extendible systems only insertions outside \(O\) pay for removed records, and each of them pays for at most \(p\). On general systems
every insertion pays for at most \(p\) records of \(O\). If the inserted record \(e\) belongs to \(O\), then one of its places is reserved for \(e\) itself and costs zero. Its other \(p-1\) places cost at most \((1+\eta)(1-u)G_e+\eta b/r\) each apart from the excesses, where \(u\) is the discount of the
offer, and \(p-(p-1)(1-u)=1+(p-1)u\).

The gains sum to \(f(S_i)-f(\varnothing)\le f(S_i)\), and there are at most \(r\) insertions. In both cases the costs without the excesses therefore sum to at most
\[
 p(1+\eta)f(S_i)-\sum_{e\in O}L_{ei}G_e(S_i)+p\eta b .
\]
Adding \(f(S_i)\) and using \(b\le W\) proves \cref{eq:cap-seed}.
\end{proof}

\subsubsection{The effect of one record on later seeds}\label{sec:one-record}

Let \(e\in O\) have a nonsample label, and compare the run of the algorithm with the run without \(e\), where all other records have the same labels, orders, and random draws. In the run without \(e\) let \(j\) be the first seed whose filter accepts
\(e\), and let \(U_i\) be the largest marginal, clipped at \(w_e\), with which \(e\) passes a test of the seeds \(1,\ldots,i\). We set \(U_i=0\) for \(i<j\), including nonpositive indices. If no seed accepts \(e\), then \(e\) is never stored. If \(e\) arrives in phase \(\ell\ge j\), it is
stored, because the runs agree until its arrival. For the same reason \(M_e\ge U_\ell\), and
\begin{equation}\label{eq:two-cap}
 C_e\ge U_\ell-\delta_e,\qquad
 \delta_e=\eta(w_e+b/r).
\end{equation}
For \(U_\ell<\eta b/r\) the bound is trivial. Otherwise \(C_e\ge(U_\ell-\eta b/r)/(1+\eta)\ge U_\ell-\eta U_\ell-\eta b/r\), and \(U_\ell\le w_e\).

Fix \(H\ge1\) and positive numbers \(\mu_1,\ldots,\mu_{H-1}\). Suppose that every record of age \(h<H\) has score at most \(\mu_hC\), where \(C\) is its cap. For an arrival of \(e\) in phase \(\ell\), let \(q_h\) be the score with which \(e\) wins in seed \(\ell+h\), and let \(q_h=0\) if it does
not win there. Define \(D_1=0\) and
\begin{equation}\label{eq:cap-D}
 D_h=\max_{1\le u<h}\mu_{h-u}H_u\quad(2\le h\le H),\qquad
 H_u=\max_{1\le g\le u}\max\{D_g,q_g\}.
\end{equation}
The next lemma shows that \(D_h\) bounds all changes in seed \(\ell+h\) that earlier wins of \(e\) can cause.

\begin{lemma}[Changes caused by one record]\label[lemma]{lem:first-difference}
Let \(e\) arrive in phase \(\ell\) and be stored. Suppose that every other record that arrives after phase \(\ell\) and has the same positive cap in both runs receives the same offers in the seeds \(\ell+1,\ldots,\ell+H\) of both runs. Then for \(1\le h\le H\) the following statements
hold for seed \(\ell+h\).
\begin{enumerate}[label=(\roman*)]
\item At a common prefix of the two runs, every competitor other than \(e\) whose score exceeds \(D_h\) in one run has the same score in the other run.
\item At the first position where the winner or the winning score differs between the runs, both winning scores are at most \(\max\{D_h,q_h\}\).
\item Let \(y\) be the excess of \(e\) in this seed in the run without \(e\). If \(e\) does not win, then its excess is at most \(y+D_h+\delta_e\). More precisely, a test at which \(e\) has clipped marginal \(m'\) contributes at most \(y\) to the excess if it precedes the first difference, and otherwise
\begin{equation}\label{eq:cap-late}
 m'\le y+(1+\eta)D_h+\eta b/r .
\end{equation}
\item Let \(m>0\) be the clipped marginal and \(a\) the threshold of \(e\) at a position of this seed in the run without \(e\). If \(e\) is offered and its score at every feasible prefix of marginal at least \(m\) exceeds both \(D_h\) and \(a\), then \(e\) wins in this seed with gain at least \(m\).
\end{enumerate}
\end{lemma}
\begin{proof}
We use induction on \(h\). Suppose that (ii) holds in the seeds \(\ell+1,\ldots,\ell+h-1\).

\emph{Part (i).} Fresh sample records are the same in both runs. A record \(g\ne e\) that arrived in a phase up to \(\ell\) was tested only by the filters of the seeds \(1,\ldots,\ell\), which agree in the two runs. Its cap, first acceptance time, and offers therefore agree as well.
Consider a record \(g\) that arrives in phase \(\ell+u\) with \(1\le u<h\), and let \(M\ge M'\) be its largest passing marginals in the two runs, with zero if it passes no test. We show that
\begin{equation}\label{eq:cap-dichotomy}
 M=M'\qquad\text{or}\qquad M\le(1+\eta)H_u+\eta b/r .
\end{equation}
Suppose that the second alternative fails, and consider a test that attains \(M\). If it belongs to a seed up to \(\ell\), or precedes the first difference in its seed, it occurs in both runs, and \(M=M'\). Otherwise it belongs to a seed \(\ell+g'\) with \(1\le g'\le u\) and is at or after the first difference there. By
down-closure and diminishing returns, \(g\) extends the common prefix just before this difference with marginal at least \(M\). By (ii) for seed \(\ell+g'\) and \cref{eq:two-rounding}, both thresholds at the difference are at most \((1+\eta)H_u+\eta b/r<M\). Hence \(g\) passes there in both runs with marginal at least \(M\), and again \(M'=M\).

In the first case of \cref{eq:cap-dichotomy} the caps of \(g\) agree. If the common cap is positive, the offers agree by assumption, so the scores agree. If it is zero, both scores vanish. In the second case \cref{eq:two-Ce} bounds both caps by \(H_u\), where a record that is not stored counts as having cap zero. The age of \(g\) in seed
\(\ell+h\) is \(h-u\), so both scores are at most \(\mu_{h-u}H_u\le D_h\). This proves (i).

\emph{Part (ii).} Let the winners or their scores differ for the first time at some position. If no record other than \(e\) wins there with score above \(D_h\) in either run, both scores are at most \(\max\{D_h,q_h\}\). Suppose now that a record \(g\ne e\) wins with score \(s>D_h\) in one run. By (i) the
competitors other than \(e\) with score above \(D_h\) are the same in both runs, so \(g\) is the best of them in both runs, and it wins in the run without \(e\). The winner or its score differs in the run with \(e\), which has no other new competitor of score above \(D_h\). Hence \(e\) wins there with score \(q_h\ge s\), and both winning scores are at most \(q_h\).

\emph{Part (iii).} Before the first difference the prefixes and thresholds agree, so a test there contributes at most \(y\). Consider a test at or after the first difference with clipped marginal \(m'\). By down-closure \(e\) extends the common prefix just before the difference, and its clipped marginal there is at least \(m'\). Since
\(e\) does not win, (ii) and \cref{eq:two-rounding} bound the threshold of the run without \(e\) at the difference by \((1+\eta)D_h+\eta b/r\). The excess \(y\) is at least the difference between marginal and threshold there, which proves \cref{eq:cap-late}. The excess at the test is at most \(m'\). If \(D_h\le w_e\), then \(\eta D_h+\eta b/r\le\delta_e\), and
\(m'\le y+D_h+\delta_e\). If \(D_h>w_e\), then \(m'\le w_e<D_h\).

\emph{Part (iv).} As long as the two runs agree, \(e\) has not won, and at every position up to the given one it is feasible with marginal at least \(m\) by down-closure and diminishing returns. Its score there exceeds \(D_h\) and \(a\).
Suppose first that the runs differ for the first time at or before the given position. The winning score of the run with \(e\) at this difference is at least the score of \(e\) and hence exceeds \(D_h\). If the winner were a record \(g\ne e\), then by (i) this record would have the same score in the run without \(e\)
and would be the best competitor there as well, so the runs would not differ. Hence \(e\) wins at this position.
Suppose now that the runs agree up to and including the given position. The winning score there is at most \(a\), which is below the score of \(e\), although \(e\) competes at this position. This is impossible. In all cases \(e\) wins at the given position or earlier, and its gain is at least \(m\) by diminishing returns.
\end{proof}

The algorithms for the three classes share the following estimate. If the idealized algorithm with exact draws has factor \((p+1+\beta)/(1-R)\) up to small errors, then rounding its scores and storing few records costs at most \(\varepsilon\).

\begin{lemma}[Precision of capped offers]\label[lemma]{lem:cap-precision}
Let \(p\ge2\), let \(0\le R\le1/2\) and \(0\le\beta\le1\), and put \(\eta=\rho=\gamma=\min\{1,\varepsilon\}/(10^4(p+2)^2)\). Suppose that an algorithm with capped scores, unlimited storage, and exact draws satisfies
\[
 (1-R-\zeta)W\le(p+1+\beta+p\eta)\E Y,\qquad 0\le\zeta\le(p+6)\eta+3\rho ,
\]
where \(Y\) is the value of its output. Suppose also that every record uses at most \(J\) draws, each from a rational distribution with at most \(\Lambda\) outcomes, where \(\Lambda\) and the bit lengths of the probabilities are polynomial in \(p,J,1/\varepsilon\). Then there is an implementation with factor \((p+1+\beta)/(1-R)+\varepsilon\) that stores
\(\widetilde O(r\operatorname{poly}(p,J,1/\varepsilon))\) words in addition to the workspace of an offline algorithm on the pool.
\end{lemma}

The proof is in \cref{app:explicit}.

\subsubsection{Monotone objectives on general systems}
\label{sec:repeated-caps}

On a general \(p\)-system, an optimal record that is selected at full marginal saves only one unit of its gain in
\cref{eq:cap-seed}. A discount increases this saving, but it can prevent a record with a small excess from winning.
We therefore offer each record in every later seed and decrease the discount with its age. We use a small cap at age one, when a win can have its largest effect on the next seed.
The cap is three times the original one at ages two and three, and it triples again after each further pair of ages. This gives records with growing marginals a better chance to win while limiting how much a win can change the competition in later seeds.

Let \(p\ge18\), \(K=\lfloor(17p+51)/40\rfloor\), and \(J=K+1\). We use the seeds, thresholds, and caps of \cref{sec:caps}. Put \(M=32768\). For each age \(h\ge1\) define
\[
 \mu_1=\frac{17}{20}\left(1+\frac1M\right),\qquad
 \mu_h=3^{\lfloor h/2\rfloor}\quad(h\ge2).
\]
Write \(s_h\) for the smallest discount at age \(h\). We set
\[
 s_0=1,\quad s_1=\frac3{20},\quad s_2=\frac3{16}s_1,\quad
 s_h=\frac{s_{h-1}}5\quad(h\ge3),\qquad
 \beta_h=1-s_h,\quad d_h=s_{h-1}-s_h .
\]
Thus \(\beta_0=0\). We divide \((\beta_{h-1},\beta_h]\) into \(M\) equal subintervals and use the right endpoints as multipliers. Denote the smallest endpoint by \(a_h=\beta_{h-1}+d_h/M\), and put \(A_h=1/(1-a_h/\mu_h)\).

An early win affects a later seed through the score with which the record won. A small multiplier limits this effect, even when the gain is large. We reserve part of the credit for these later comparisons in proportion to the multiplier. Specifically, put
\[
 \gamma_1=\frac{141}{250},\qquad \gamma_h=\frac{57}{100}\quad(h\ge2).
\]
A win with multiplier \(x\) has credit \(p(1-x)+x\) per unit gain by \cref{lem:cap-seed}. It also removes the excess from the test that forced the win. If the marginal there was \(m\) and the threshold was below \(xm\), this saves another \((1-x)m\). We use the two savings together. Put \(P=p+1\), so \(K=\lfloor17P/40+17/20\rfloor\). We reserve \(7x/20\) of the credit per unit gain for effects on later seeds in addition to the term with \(\gamma_h\). Each endpoint \(x\) at age \(h\) receives a probability \(P_{hx}\) that satisfies
\begin{equation}\label{eq:repeated-Px}
 P_{hx}\ge\left(\frac{17}{40}+\frac{17}{20P}\right)
 \frac{d_h/M}{1-(1+\gamma_hs_h-13/(20P))x}.
\end{equation}
Assign any remaining mass to \(\beta_h\). Each stored record competes in every seed after its arrival. At age \(h\) it draws a multiplier \(\theta_h=x\) independently and uses the score
\begin{equation}\label{eq:repeated-score}
 \min\{\theta_h[m]_+,\mu_h C_e\}
\end{equation}
at a feasible prefix of marginal \(m\).

The probabilities in \cref{eq:repeated-Px} fit within one unit of mass, and the charge due to the caps is bounded independently of \(p\).

\begin{lemma}[Constants of the repeated offers]\label[lemma]{lem:repeated-constants}
The probabilities in \cref{eq:repeated-Px} exist, and
\begin{equation}\label{eq:repeated-constants}
 \sum_{h\ge1}h\,d_hA_h<\frac{527}{400}.
\end{equation}
\end{lemma}

The proof is in \cref{app:explicit}.

We now bound the charge of one record over all seeds. Fix \(e\in O\) with a nonsample label, and use the notation of \cref{lem:first-difference} with the caps above and every \(H\le K\). Two runs with the same draws give a competitor with the same cap the same offers, so the lemma applies.
The multipliers \(\mu_h\) are nondecreasing and satisfy \(\mu_a\mu_b\le\mu_{a+b}\) for all \(a,b\ge1\). This follows from \(\mu_1\le1\) and \(\lfloor a/2\rfloor+\lfloor b/2\rfloor\le\lfloor(a+b)/2\rfloor\). Thus \cref{eq:cap-D} has the solution
\begin{equation}\label{eq:repeated-D}
 D_h=\max_{1\le g<h}\mu_{h-g}q_g ,
\end{equation}
where an empty maximum equals zero. We prove this by induction, assuming the formula for all ages below \(h\). The terms \(\mu_{h-u}q_u\) with \(u<h\) occur directly in \cref{eq:cap-D}. Terms \(\mu_{h-u}q_g\) with \(g<u\) are at most \(\mu_{h-g}q_g\). Every remaining term has the form \(\mu_{h-u}D_g\) with \(g\le u<h\). It is a maximum of numbers \(\mu_{h-u}\mu_{g-g'}q_{g'}\) with \(g'<g\), which are at most \(\mu_{h-g'}q_{g'}\).
Since \(q_g\le\mu_g C_e\) by \cref{eq:repeated-score}, we also have \(D_h\le\mu_h C_e\).
At a single age, a win reduces the excess \(y\) by \(t_hm\), up to the rounding error and three terms that come from the cap and from earlier wins.

\begin{lemma}[Charge at one age]\label[lemma]{lem:repeated-one}
Let \(e\) arrive in phase \(\ell\) and be stored, let \(i=\ell+h\le J\), and let \(y\) be its excess in seed \(i\) in the run without \(e\). If \(y>0\), let \(m\) be the clipped marginal and \(a\) the threshold at a
test that attains \(y=m-a\). If \(y=0\), let \(m=a=0\). Write \(G_h=G_e(S_i)\). For every draw \(x\) at age \(h\) and
\begin{equation}\label{eq:repeated-t}
 t_h=\frac{Kd_h}{MP_{hx}},\qquad t'_h=[t_h-(1-x)]_+
\end{equation}
we have
\begin{align}
 X_e(S_i)-t'_hG_h
 &\le y-t_hm\mathbf1_{\{\theta_hm>a\}}
 +\delta_e\notag\\
 &\quad +t_hm\mathbf1_{\{\theta_hm>\mu_h C_e\}}
       +\frac{1-\theta_h}{\theta_h}D_h
       +t_hm\mathbf1_{\{\theta_hm\le D_h\}} . \label{eq:repeated-one}
\end{align}
\end{lemma}
\begin{proof}
We first prove the bound
\begin{equation}\label{eq:repeated-excess}
 X_e(S_i)\le y+\delta_e+\frac{1-\theta_h}{\theta_h}D_h .
\end{equation}
It holds if \(e\) wins, since then \(X_e(S_i)=0\). Suppose that \(e\) loses, and consider a test with positive excess and clipped marginal \(m'\). If the test precedes the first difference of the two runs, its excess is at most \(y\). Otherwise \(e\) competes
at the common prefix just before the difference with marginal at least \(m'\) and loses there. By \cref{lem:first-difference}(ii) the winning score is at most \(D_h\), so
\[
 \min\{\theta_hm',\mu_h C_e\}\le D_h .
\]
Since \(e\) also loses at the position of the test, the threshold there is at least \(\min\{\theta_hm',\mu_h C_e\}\). There are two cases.
If \(\theta_hm'\le D_h\), then \(\theta_hm'\le\mu_h C_e\) because \(D_h\le\mu_h C_e\). The threshold is at least \(\theta_hm'\), and the excess at the test is at most
\((1-\theta_h)m'\le(1-\theta_h)D_h/\theta_h\).
If \(\theta_hm'>D_h\), then \(\mu_h C_e\le D_h\), and hence \(\mu_h C_e=D_h\). The threshold is at least \(D_h\), so the excess is at most \(m'-D_h\). By \cref{eq:cap-late} and \(D_h<m'\le w_e\) this is at most
\(y+\eta D_h+\eta b/r\le y+\delta_e\). This proves \cref{eq:repeated-excess}.

It remains to subtract the saving. If \(\theta_hm\le a\), then \cref{eq:repeated-one} follows from \cref{eq:repeated-excess} and \(G_h\ge0\). Let \(\theta_hm>a\). If \(\theta_hm\le D_h\), the last term of \cref{eq:repeated-one} cancels the subtracted term \(t_hm\). If \(\theta_hm>\mu_h C_e\), the two indicator terms cancel. In the remaining case
\(\theta_hm>\max\{a,D_h\}\) and \(\theta_hm\le\mu_h C_e\). The score of \(e\) at every feasible prefix of marginal at least \(m\) is then at least \(\theta_hm\), and
\cref{lem:first-difference}(iv) shows that \(e\) wins with \(G_h\ge m\). At the test attaining the maximum, the excess in the omitted run satisfies \(y=m-a>(1-\theta_h)m\). In the actual run it is zero. Since \(t'_h\ge0\) and \(t'_h\ge t_h-(1-\theta_h)\), we have
\[
 X_e(S_i)-t'_hG_h\le-t'_hm\le(1-\theta_h)m-t_hm<y-t_hm.
\]
The two terms involving \(D_h\) on the right of \cref{eq:repeated-one} are nonnegative, so the inequality follows.
\end{proof}

We next sum over the ages for a fixed arrival phase. The credit \(L_{ei}G_e(S_i)\) in \cref{eq:cap-seed} pays for the coefficient \(t'_h\) of the gain and for the effect of this gain on later seeds.

The changes that a win at age \(g\) causes at later ages are controlled by two sums.

\begin{lemma}[Sums over the later ages]\label[lemma]{lem:later-ages}
For every \(g\ge1\),
\[
 K\sum_{h>g}\frac{\mu_{h-g}d_h}{\beta_h}\le P s_g\gamma_g+\frac{17}{100},\qquad
 \frac35\sum_{h>g}\frac{\mu_{h-g}s_{h-1}}{17/20}<\frac9{50}.
\]
\end{lemma}

The proof is in \cref{app:explicit}.

The next lemma sums over the ages. In expectation, the reserved credits pay for all changes that the wins of \(e\) cause in later seeds.

\begin{lemma}[Transfers between seeds]\label[lemma]{lem:repeated-transfer}
Let \(v_1\ge\cdots\ge v_J\ge0\), and let \(e\) arrive in a fixed phase \(\ell\) and be stored. Write \(m_h\) for the clipped marginal \(m\) in \cref{lem:repeated-one} at age \(h\). Taking expectations over the draws of \(e\),
\[
 \E\sum_{h=1}^{J-\ell}v_{\ell+h}
 \left[t'_hG_h+\frac{1-\theta_h}{\theta_h}D_h
              +t_hm_h\mathbf1_{\{\theta_hm_h\le D_h\}}\right]
 \le\E\sum_{h=1}^{J-\ell}v_{\ell+h}L_{e,\ell+h}G_h .
\]
\end{lemma}
\begin{proof}
By \cref{eq:repeated-D} and \cref{eq:repeated-score}, \(D_h\le\sum_{g<h}\mu_{h-g}\theta_gG_g\). We fix an age \(g\), write \(x=\theta_g\), and bound the coefficient with which the three terms on the left charge the gain \(G_g\).

We begin with the last term at the ages \(h>g\). Condition on the run without \(e\) and the draws through age \(h-1\), which determine \(m_h\) and \(D_h\), and let \(m_h>0\). The subintervals of \((\beta_{h-1},\beta_h]\) whose right endpoints \(x'\) satisfy \(x'm_h\le D_h\) have total length at most
\[
 \min\{d_h,[D_h/m_h-\beta_{h-1}]_+\}\le d_h\frac{D_h}{\beta_hm_h}.
\]
The inequality holds because the left side is zero for \(D_h/m_h\le\beta_{h-1}\), linear in \(D_h/m_h\) up to \(\beta_h\), where both sides equal \(d_h\), and constant afterwards. By \cref{eq:repeated-t}, an endpoint \(x'\) contributes \(P_{hx'}t_hm_h=Kd_hm_h/M\) to the expectation, so the conditional expectation of the last term is at most \(Kd_hD_h/\beta_h\). This also holds for \(m_h=0\). By \cref{lem:later-ages}, these terms charge \(G_g\) with a coefficient of at most
\[
 Kx\sum_{h>g}\frac{\mu_{h-g}d_h}{\beta_h}\le x\left(P s_g\gamma_g+\frac{17}{100}\right).
\]

We next consider the middle terms. The probabilities in \cref{eq:repeated-Px} are nondecreasing in the endpoint, and the remaining mass goes to the largest endpoint. Pairing the smallest endpoint with the largest, the second smallest with the second largest, and so on shows that the expected multiplier at age \(h\) is at least the midpoint of \([\beta_{h-1},\beta_h]\). For \(h\ge2\) this gives
\[
 \E(1-\theta_h)\le\frac{s_{h-1}+s_h}2\le\frac35s_{h-1}.
\]
The draw at age \(h\) is independent of the earlier draws, which determine \(D_h\), and \(\theta_h\ge\frac{17}{20}\) for \(h\ge2\). By \cref{lem:later-ages} the middle terms charge \(G_g\) with a coefficient of at most \(\frac9{50}x\).

Finally we bound the coefficient \(t'_g\) of \(G_g\) at its own age. \Cref{eq:repeated-Px,eq:repeated-t} and \(K\le\frac{17P}{40}+\frac{17}{20}\) give
\[
 t_g\le P\Bigl(1-\bigl(1+\gamma_gs_g-\tfrac{13}{20P}\bigr)x\Bigr)=P(1-x)-P\gamma_gs_gx+\frac{13x}{20}.
\]
Subtracting \(1-x\) and using \(P-1=p\), we obtain
\[
 t'_g\le p(1-x)-P\gamma_gs_gx+\frac{13x}{20}.
\]
The right side is nonnegative, because \(1-x\ge s_g\) and \(P\gamma_g\le p\). The three coefficients sum to at most
\[
 p(1-x)+\left(\frac{13}{20}+\frac{17}{100}+\frac9{50}\right)x
 = p(1-x)+x=1+(p-1)(1-x)=L_{e,\ell+g}.
\]

The weights are nonincreasing, so \(v_{\ell+h}\le v_{\ell+g}\) for \(h>g\). Summing over \(g\) and taking expectations proves the lemma.
\end{proof}

It remains to average over the arrival phase. The savings at the different ages then cover the whole excess, and only the growth of the largest passing marginal is charged.

\begin{lemma}[Total charge with repeated offers]\label[lemma]{lem:repeated-total}
Let \(v_1\ge\cdots\ge v_J\ge0\) have sum one, let \(e\in O\) have a nonsample label, and let \(j\) be the first seed whose filter accepts \(e\) in the run without \(e\). Conditional on this run,
\[
 \E\sum_{i=1}^Jv_i\bigl(X_e(S_i)-L_{ei}G_e(S_i)\bigr)\le\tfrac{527}{400}v_jw_e+3\delta_e .
\]
If no seed accepts \(e\), the left side is zero.
\end{lemma}
\begin{proof}
If no seed accepts \(e\), then \(e\) is never stored and passes no test, so all terms vanish. Otherwise fix a seed \(i\), and let \(y,m,a\) be as in \cref{lem:repeated-one}. These numbers depend only on the run without \(e\), and \(m\le U_i\).
The arrival phase \(\ell\) of \(e\) is uniform on \(\{1,\ldots,K\}\) and independent of this run. For \(\ell<j\) the record is discarded, and for \(\ell\ge i\) it arrives after seed \(i\) is complete. In both cases its charge is \(y\).
For \(j\le\ell<i\) it is stored and has age \(h=i-\ell\) in seed \(i\), and \cref{lem:repeated-one} applies. By \cref{lem:repeated-transfer}, summing over the seeds, the credits pay for the terms with \(G_h\) and \(D_h\). In the remaining terms the phase \(\ell=i-h\) and the draw \(x\) have total
probability \(P_{hx}/K\), and
\[
 \frac{P_{hx}t_h}K=\frac{d_h}M .
\]
After these transfers we bound the total charge by the weighted sum of the following expressions, one for each seed \(i\),
\begin{equation}\label{eq:repeated-average}
 y+\delta_e-\sum_{h=1}^{i-j}\frac{d_h}M\sum_xm\mathbf1_{\{\theta_hm>a\}}
 +\sum_{h=1}^{i-j}\frac{d_h}M\sum_xm\mathbf1_{\{\theta_hm>\mu_h C_e\}} .
\end{equation}

We bound the second sum. For \(1\le h\le i-j\) and \(\ell=i-h\) we claim that
\begin{equation}\label{eq:repeated-caperror}
 \frac1M\sum_xm\mathbf1_{\{\theta_hm>\mu_h C_e\}}\le A_h(U_i-U_{i-h}+\delta_e).
\end{equation}
By \cref{eq:two-cap}, \(U_i-U_{i-h}+\delta_e\ge m-C_e\). This number is also nonnegative. The claim is therefore trivial if \(m=0\). Let \(m>0\) and \(z=\mu_h C_e/m\), so that \(m-C_e=m(1-z/\mu_h)\). If \(z\ge\beta_h\), then no multiplier exceeds \(z\) and the
left side is zero. If \(z\le a_h\), then the left side is at most \(m\), and \(A_h(1-z/\mu_h)\ge A_h(1-a_h/\mu_h)=1\). Finally let \(a_h<z<\beta_h\). The multipliers are \(a_h+kd_h/M\) for \(0\le k<M\), so at least a fraction \((z-a_h)/d_h\) of them is at most \(z\).
Thus the fraction above \(z\) is at most
\[
 1-\frac{z-a_h}{d_h}\,.
\]
For every \(h\), \(d_h\le\mu_h-a_h\), since \(\mu_1=17/20+17/(20M)\) at age one and \(\mu_h\ge3\) thereafter. The preceding bound is therefore at most
\[
 1-\frac{z-a_h}{\mu_h-a_h}=\frac{\mu_h-z}{\mu_h-a_h}=A_h\left(1-\frac z{\mu_h}\right).
\]
Multiplying by \(m\) proves \cref{eq:repeated-caperror}.

We now extend both sums in \cref{eq:repeated-average} to all \(h\ge1\), using the bound in \cref{eq:repeated-caperror} for the second sum. For \(h>i-j\) we have \(U_{i-h}=0\). The added saving is at most \(d_hm\), and the added bound is at least \(d_hA_hU_i\ge d_hm\), so the extension does not decrease the total.
The savings over all ages cover the excess. If \(m>0\), the subintervals whose right endpoint \(\theta_h\) exceeds \(a/m\) cover \((a/m,1)\), and they have length \(d_h/M\). Hence
\[
 \sum_{h\ge1}\frac{d_h}M\sum_xm\mathbf1_{\{\theta_hm>a\}}\ge m\left(1-\frac am\right)=y .
\]
The expression in \cref{eq:repeated-average} is thus at most \(\sum_{h\ge1}d_hA_h(U_i-U_{i-h})+(1+\sum_{h\ge1}d_hA_h)\delta_e\), and the coefficient of \(\delta_e\) is at most three by \cref{eq:repeated-constants}.

We sum over the seeds with the weights \(v_i\). The terms with \(i<j\) vanish, and \(v_i\le v_j\) for \(i\ge j\). For each \(h\) the sum \(\sum_{i\le J}(U_i-U_{i-h})\) telescopes to the last \(h\) values of \(U\), which are at most \(w_e\) each. Therefore the total is at most
\[
 v_j\sum_{h\ge1}d_hA_h\sum_{i=1}^J(U_i-U_{i-h})+3\delta_e
 \le v_jw_e\sum_{h\ge1}h\,d_hA_h+3\delta_e\le\tfrac{527}{400}v_jw_e+3\delta_e.\qedhere
\]
\end{proof}

The bound on the total charge determines the factors. The seeds have equal weights in polynomial time. In fixed-parameter time the weights decrease linearly, so that the optimum on the pool can pay for the charges.

\begin{lemma}[Repeated offers]\label[lemma]{lem:repeated-caps}
Let \(p\ge18\) and \(K=\lfloor(17p+51)/40\rfloor\). For MS on general \(p\)-systems, one random pass attains the factors
\begin{equation}\label{eq:repeated-caps}
\begin{aligned}
 &(p+1)\frac{K+1}{K+1-527/400}+\varepsilon
 &&\text{in polynomial time},\\
 &p+1+\frac{527}{200(K+1)}+\varepsilon
 &&\text{in fixed-parameter time}.
\end{aligned}
\end{equation}
The oracle and space bounds are those of \cref{thm:explicit}.
\end{lemma}
\begin{proof}
Let \(Y\) be the best seed value, including the empty set and, in fixed-parameter time, the exact optimum on the pool. We multiply \cref{eq:cap-seed} by \(v_i\), sum over \(i\), and take expectations. For monotone \(f\) the left side is at least \(W\).
A sample label has probability \(\rho\) and costs at most \(w_e\), and \(\sum_{e\in O}\delta_e\le\eta(W+b)\le2\eta W\). By \cref{lem:repeated-total},
\begin{equation}\label{eq:repeated-combined}
 W\le(p+1+p\eta)\E Y+\bigl((p+6)\eta+\rho\bigr)W+(1-\rho)\frac{527}{400}\sum_{e\in O}w_e\E v_{j(e)} ,
\end{equation}
where \(j(e)\) is the first seed that accepts \(e\) in the run without \(e\), and \(v_{j(e)}=0\) if there is none. Put \(\zeta=(p+6)\eta+\rho\).

In polynomial time we take \(v_i=1/J\). The last term is at most \(527W/(400J)\), and hence
\[
 \left(1-\frac{527}{400J}-\zeta\right)W\le(p+1+p\eta)\E Y .
\]
In fixed-parameter time we take \(v_i=\frac2J\bigl(1-\frac{i-1}K\bigr)\). These weights are nonincreasing, and their sum is \(\frac2J\cdot\frac{K+1}2=1\). The first acceptance time of \(e\) is \(x_e=(j(e)-1)/K\), so \(v_{j(e)}=2(1-x_e)/J\). By
\cref{eq:pool-saving} the last term of \cref{eq:repeated-combined} is at most \(\frac{527}{400}\cdot\frac2J\E Y=\frac{527}{200J}\E Y\), and hence
\[
 (1-\zeta)W\le\left(p+1+\frac{527}{200J}+p\eta\right)\E Y .
\]
Since \(p\ge18\), we have \(J\ge9\). Thus \(527/(400J)\le1/2\) and \(527/(200J)\le1\), and \cref{lem:cap-precision} applies with one draw of at most \(M\) outcomes per record and seed. Its two cases give \cref{eq:repeated-caps}.
The number of seeds is \(O(p)\), so the space bounds are those of \cref{thm:explicit}.
\end{proof}

\subsubsection{Nonmonotone objectives on general systems}
\label{sec:repeated-ns}

For NS, the probability that a record is selected matters as well as the charge for missing it.
We therefore make capped offers only at a limited number of ages and only with a small probability, and we use the independent discounted offers of \cref{sec:discount} at larger ages.
A record that arrives long after its first acceptance receives fewer capped offers.
These choices reduce the coefficient of \(\log p\) in the excess over \(p+1\) to one.

For integers \(2\le t\le p\) and \(1\le H\le K\le p\), put
\[
 \xi=1-\frac1t,\quad \lambda=\frac{1+\xi^{-1}}2,\quad
 J=K+1,\quad d=\left\lfloor(1-(p+1)^{-1/p})^{-1}\right\rfloor .
\]
At ages \(1\le h\le H\) use the multiplier \(\theta_h=1-\xi^h\). Put \(\theta_0=0\) and \(d_h=\theta_h-\theta_{h-1}=\xi^h/(t-1)\). We choose an offer probability for each age. A win at age \(g\) can affect a comparison at age \(h>g\), and the following sum accounts for all such comparisons before the cap is lifted.
\begin{equation}\label{eq:ns-age-rate}
 B_g=\theta_g\sum_{h=g+1}^H \lambda^{h-g}
             \left(1+\frac{Kd_h}{\theta_h}\right),\qquad
 q_g=\frac{Kd_g}{1+p\xi^g-B_g}.
\end{equation}
We require \(B_g\le 1+(p-1)\xi^g\) and \(q_g\le1\) for \(1\le g\le H\). These inequalities ensure that the denominators are positive and that the transfers to later ages fit within the available credit. Define
\begin{equation}\label{eq:repeated-ns}
\begin{aligned}
 A_h&=\frac1{1-\theta_h/\lambda^h},\qquad
 B=\frac{(K-H)(K-H+1)}{2K},\\
 I&=\frac1K\sum_{h=1}^H q_h(K-h+1-B)+\frac Bd,\\
 R&=\frac1J\left((J-B)\xi^H+\sum_{h=1}^H h\,d_h A_h+I\right).
\end{aligned}
\end{equation}

Let \(N_p\) be the minimum of \((p+1)/(1-R)\) over the triples with \(R\le1/2\), or \(+\infty\) if there is none.

The algorithm uses the seeds, thresholds, and caps of \cref{sec:caps} with \(K\) phases. Consider a stored record that arrives in phase \(\ell\), let \(j\le\ell\) be its first accepting seed, and put \(\alpha=\ell-j\).
At each age \(h\le H\) the record is offered independently with probability
\[
 q_h s_{\alpha,h},\qquad s_{\alpha,h}=1-\frac{[\alpha+h-H]_+}K .
\]
The score of an offered record of marginal \(m\) is \(\min\{\theta_h[m]_+,\lambda^h C_e\}\). At each age \(h>H\) the record is offered with probability \(1/d\) and a random discount from \cref{eq:discount-law}, applied to its full marginal without a cap.

For the charge of one record we need two estimates of these parameters. The inequality between arithmetic and geometric means gives \(\lambda\ge\xi^{-1/2}\). With \(\omega=\xi^{h/2}\) this implies \(\theta_h/\lambda^h\le(1-\omega^2)\omega\le2/(3\sqrt3)<1/2\), and therefore \(A_h\le2\).
Moreover \(\sum_{h\ge1}h\,d_h=\frac{1}{t-1}\cdot\frac{\xi}{(1-\xi)^2}=t\).

\begin{lemma}[Charge with fewer offers]\label[lemma]{lem:ns-charge}
Let \(e\in O\) have a nonsample label, and suppose that the discounts at ages above \(H\) follow the exact law \cref{eq:discount-law}. Conditional on the run without \(e\),
\[
 \E\sum_{i=1}^J\bigl(X_e(S_i)-L_{ei}G_e(S_i)\bigr)\le\left((J-B)\xi^H+\sum_{h=1}^H h\,d_h A_h\right)w_e+3J\delta_e .
\]
\end{lemma}
\begin{proof}
Let \(j\) be the first seed that accepts \(e\) in the run without \(e\). If there is none, the left side is zero. We assign independent uniform variables to all records and ages in advance and use the same variables in both runs.

We first verify the assumption of \cref{lem:first-difference} for \(\mu_h=\lambda^h\) and the given \(H\). Let \(e\) arrive in phase \(\ell\ge j\), and let a competitor that arrives in phase \(\ell+u\) with \(1\le u<H\) have the same positive cap in both runs. The filters of the seeds
\(1,\ldots,\ell\) agree. If its first acceptance is at such a seed in one run, it is the same in the other run. Otherwise both first acceptances are at seeds after \(\ell\), so its delay \(\alpha\) is below \(u\) in both runs. At any of its ages \(a\) in the comparison we have \(u+a\le H\), so \(s_{\alpha,a}=1\) in both runs.
In both cases the offer probabilities and hence the offers agree, and the lemma applies with \(D_h=\max_{g<h}\lambda^{h-g}Q_g\) as in \cref{eq:repeated-D}, writing \(Q_g\) for the winning score of \(e\) at age \(g\), zero on a loss.

Fix an age \(h\le H\) and the seed \(i=\ell+h\), and let \(y=m-a\) be the excess in the run without \(e\) as in \cref{lem:repeated-one}. Put
\[
 s_i=1-\frac{[i-H-j]_+}K,\qquad T_{ih}=Ks_id_h .
\]
Here \(G_h=G_e(S_i)\) and \(\alpha=\ell-j\). Since \(i-j=\alpha+h\), we have \(s_i=s_{\alpha,h}\). In particular \(T_{ih}/(q_hs_i)=Kd_h/q_h\). Conditional on all draws before the offer of \(e\) in seed \(i\), we claim that
\begin{align}
 \E\left[X_e(S_i)-\left(\frac{Kd_h}{q_h}-\xi^h\right)G_h\right]
 &\le y-T_{ih}m\mathbf1_{\{\theta_hm>a\}}
 +T_{ih} A_h(U_i-U_\ell+\delta_e)\notag\\
 &\quad+\delta_e
 +\left(1+\frac{T_{ih}}{\theta_h}\right)D_h .\label{eq:repeated-ns-one}
\end{align}
Here \(Kd_h/q_h-\xi^h=1+(p-1)\xi^h-B_h\ge0\). By \cref{lem:first-difference}(iii), \(X_e(S_i)\le y+D_h+\delta_e\) whether or not \(e\) is offered. We show that a forced win pays for \(T_{ih}m\) in expectation whenever \(\theta_hm>a\), up to the stated terms. If \(\theta_hm\le D_h\), then \(T_{ih}m\le T_{ih}D_h/\theta_h\).
If \(\theta_hm>\lambda^hC_e\), then \(C_e<\theta_hm/\lambda^h\), and \cref{eq:two-cap} gives
\[
 m\left(1-\frac{\theta_h}{\lambda^h}\right)<m-C_e\le U_i-U_\ell+\delta_e ,
\]
so \(m\le A_h(U_i-U_\ell+\delta_e)\). In the remaining case an offer has score at least \(\theta_hm>\max\{a,D_h\}\) at every feasible prefix of marginal at least \(m\), and \cref{lem:first-difference}(iv) gives \(G_h\ge m\). These conditions are determined before the offer draw. On an offer, the excess vanishes and \(y=m-a>\xi^h m\). Hence the decrease relative to \(y\), including the subtracted gain, is at least
\[
 y+\left(\frac{Kd_h}{q_h}-\xi^h\right)m\ge\frac{Kd_h}{q_h}m .
\]
The offer probability is \(q_hs_i\), so the expected decrease on these draws is at least \(Ks_i d_h m=T_{ih}m\). On the other draws the bound on \(X_e(S_i)\) pays for any increase, proving \cref{eq:repeated-ns-one}.

For a fixed arrival phase we have \(Q_g\le\theta_gG_g\) and \(D_h\le\sum_{g<h}\lambda^{h-g}Q_g\). Since \(T_{ih}\le Kd_h\), the coefficient on \(G_g\) from all the later terms with \(D_h\) is at most \(B_g\) in \cref{eq:ns-age-rate}. Together with the coefficient at age \(g\) this gives at most
\[
 \frac{Kd_g}{q_g}-\xi^g+B_g=1+(p-1)\xi^g .
\]
On a win this is precisely \(L_{e,\ell+g}\). Otherwise \(G_g=0\) and there is no cost to transfer.

Finally we average over the arrival phase \(\ell\), which is uniform on \(\{1,\ldots,K\}\). For a fixed seed \(i\ge j\), exactly \([i-H-j]_+\) phases give a stored record of age above \(H\). The proof of \cref{lem:discount-program} and \(C_p(d)\le1\) show that such a record has
nonpositive expected charge conditional on the preceding history. All other phases together contribute at most \(s_iy\) before the savings. The phase of age \(h\le H\) has probability \(1/K\) and contributes the saving \(s_id_hm\mathbf1_{\{\theta_hm>a\}}\) and the
error \(s_id_hA_h(U_i-U_{i-h}+\delta_e)\) of \cref{eq:repeated-ns-one}. We extend both sums to all ages \(1\le h\le H\). For an age with \(i-h<j\) we have \(U_{i-h}=0\). The added saving is at most \(s_id_hm\), and the added error bound is at least \(s_id_hA_hU_i\ge s_id_hm\), since \(A_h\ge1\) and \(U_i\ge m\). The extension therefore does not decrease the total. The savings then sum to at least
\[
 s_i\sum_{h=1}^Hd_hm\mathbf1_{\{\theta_hm>a\}}\ge s_i(\theta_Hm-a)=s_i(y-\xi^Hm) .
\]
After the transfers, the contribution of seed \(i\) to the total expected charge is therefore at most
\[
 s_i\xi^Hw_e+\sum_{h=1}^Hd_hA_h(U_i-U_{i-h})+3\delta_e .
\]
Here we used \(s_i\le1\), \(A_h\le2\), and \(\sum_h d_h\le1\) for the error terms. The sum of \(s_i\) over \(j\le i\le J\) is largest at \(j=1\). It then equals \(J-\sum_{v=1}^{K-H}v/K=J-B\). For each \(h\) the differences \(U_i-U_{i-h}\) telescope to at most \(h w_e\), which proves the lemma.
\end{proof}

With the charge and the expected number of offers we obtain the factor for NS. Its excess over \(p+1\) grows at most like \(\log p\).

\begin{lemma}[Repeated offers for NS]\label[lemma]{lem:repeated-ns}
Whenever \(N_p\) is finite, one random pass attains the factor \(N_p+\varepsilon\) for NS on general \(p\)-systems,
with the resource bounds of \cref{thm:explicit}(i). Moreover,
\[
 \limsup_{p\to\infty}\frac{N_p-p-1}{\log p}\le1 .
\]
\end{lemma}
\begin{proof}
Fix the run without a given nonsample record. If no seed accepts the record, it receives no offers.
Otherwise, let \(j\) be the first accepting seed. For each \(\alpha\ge0\) at most one arrival phase, \(\ell=j+\alpha\), can give this delay. That phase has probability \(1/K\) if it exists. There are only \(J-\ell\le K-\alpha\) later seeds.
For a fixed \(h\le H\), the possible delays range from zero to at most \(K-h\). Their offer probabilities sum to at most
\[
 q_h\sum_{\alpha=0}^{K-h}\left(1-\frac{[\alpha+h-H]_+}K\right)
 =q_h(K-h+1-B).
\]
For a fixed delay there are at most \([K-\alpha-H]_+\) later ages above \(H\), each making an offer with probability \(1/d\). Dividing by \(K\) and summing over delays gives \(B/d\) from these ages. Adding the two contributions gives \(I\).

Hence a uniformly chosen seed contains a given record with probability at most \(I/J+\rho\).

We average \cref{eq:cap-seed} over the \(J\) seeds. By \cref{lem:randomset} the left side has expectation at least \((1-I/J-\rho)W\). The nonsample charges are bounded by \cref{lem:ns-charge}, the sample labels cost at most \(\rho W\), and the finite discount distribution of
\cref{lem:discount-program} costs at most another \(\rho W\). As \(\sum_{e\in O}\delta_e\le2\eta W\), we obtain
\[
 \bigl(1-R-(p+6)\eta-3\rho\bigr)W\le(p+1+p\eta)\E Y .
\]
Each record uses at most one draw per seed, which determines the offer and the discount and has at most \(\lceil p/\rho\rceil+1\) outcomes. Since \(R\le1/2\), \cref{lem:cap-precision} gives the factor \((p+1)/(1-R)+\varepsilon\). All rates and bounds in \cref{eq:ns-age-rate,eq:repeated-ns} are rational with polynomial bit length. The integer \(d\) is the largest integer with \(C_p(d)\le1\), so integer powers suffice to compute it. The algorithm minimizes over at most \(p^3\) triples.

For the asymptotic bound fix \(t\ge2\), put \(K=\lfloor p/(4t)\rfloor\), and choose the largest integer \(H\) with \(p\xi^H\ge8t^2\). For large \(p\), \(1\le H\le K\). We first check that the rates are allowed. Since \(\theta_g\le\theta_h\) for \(g<h\),
\[
 B_g\le\sum_{k=1}^{H-g}\lambda^k+
 \frac{K\xi^g}{t-1}\sum_{k\ge1}(\lambda\xi)^k .
\]
The first sum is at most \((2t-1)\lambda^{H-g}\). Using \(\lambda\le1/\xi\), we bound it by \((2t-1)p\xi^g/(8t^2)\le p\xi^g/(4t)\). In the second sum \(\lambda\xi=1-1/(2t)\), so the series equals \(2t-1\). Since \((2t-1)/(t-1)\le3\) and \(K\le p/(4t)\), it follows that
\[
 B_g\le p\xi^g/t,\qquad
 q_g\le\frac{K}{p(t-1)(1-1/t)}\le1.
\]
The first inequality implies \(B_g\le1+(p-1)\xi^g\), as required.

As \(p\to\infty\), \(K/p\to1/(4t)\), \(H/\log p\to1/\log(1/\xi)\) and \(d\log p/p\to1\). In \((p+1)R\) the contribution of \((J-B)\xi^H\) stays bounded, since \(p\xi^H<8t^2/\xi\). The contribution of \(\sum_h h d_h A_h\) stays bounded as well, since the sum is at most \(2t\). For the two terms of \(I\), note that \(B/K\to1/2\) and \(H/K\to0\). The term \((p+1)B/(Jd\log p)\) tends to \(1/2\), and the other term satisfies
\begin{align*}
 \frac{p+1}{JK\log p}\sum_{h=1}^H q_h(K-h+1-B)
 &\le \frac{(p+1)H(K-B)}{Jp(t-1)(1-1/t)\log p}\\
 &\longrightarrow\frac1{2(t-1)(1-1/t)\log(t/(t-1))}.
\end{align*}
In particular \(R\to0\) for these choices, so the triples are eligible for the minimum. The excess of the corresponding factor over \(p+1\) is \((p+1)R/(1-R)\).

Therefore
\[
 \limsup_{p\to\infty}\frac{N_p-p-1}{\log p}
 \le \frac12+\frac1{2(t-1)(1-1/t)\log(t/(t-1))}
\]
for every fixed \(t\ge2\). The right side tends to one as \(t\to\infty\).
\end{proof}

\subsubsection{Extendible systems}
\label{sec:three-ext}

On extendible systems the credit for a win is \(p\) times its gain at every discount. A record can therefore be offered at full marginal already in the third seed after its arrival, and only the first two offers are capped.

For \(p\ge6\) put
\[
 \begin{aligned}
 b_1&=\frac{1543}{5000},\qquad b_2=\frac{392}{625},\qquad
 c=1-b_2=\frac{233}{625},\\
 P&=p+c,\qquad k=\lfloor P/c\rfloor,\qquad J=k+1,\qquad A=3-b_1-b_2 .
 \end{aligned}
\]
As with the repeated offers, a win also removes the excess at the test that forced it. At each of the two capped ages we can use part of this saving to reduce the offer probability. The third offer also clears the excess on a win. These savings allow us to use \(P\) in place of \(p\) when choosing the number of phases.

The algorithm uses \(k\) filter phases and the caps of \cref{sec:caps}. Consider a stored record that arrives in phase \(\ell\) with first accepting seed \(j\), and put \(\alpha=\ell-j\).
For \(h\in\{1,2\}\) let
\begin{equation}\label{eq:three-prob}
 s_{\alpha,h}=1-\frac{[\alpha+h-3]_+}{k},\qquad
 u_{\alpha,h}=\frac{[s_{\alpha,h}-c]_+}{b_2},\qquad
 v_\alpha=\min\{1,s_{\alpha,1}/c\}.
\end{equation}
We use these parameters for NS. For MS set all of them equal to one.
At age three the record competes at full marginal with probability \(v_\alpha\). At each larger age it competes at full marginal with probability one for MS and \(1/(p+1)\) for NS. All draws are independent.

At ages one and two the score at marginal \(m\) is \(\theta\min\{[m]_+,C_e\}\), where \(\theta\) is a random multiplier. For \(u=u_{\alpha,h}\) define
\[
 S(u)=c+b_2u,\qquad x_0(u)=0,\qquad x_1(u)=b_1u,\qquad x_2(u)=b_2u/S(u).
\]
The two intervals \([x_0,x_1]\) and \([x_1,x_2]\) will pay a combined charge of \(S(u)[x_2(u)z-a]_+\) on a capped marginal \(z\) at threshold \(a\). Scaling the intervals and their masses together reduces the offer probabilities when \(u<1\). Put
\[
 \Lambda_1=b_2+\frac{b_1}{c}\left(1-\frac{b_1}{b_2}\right),\qquad
 \Lambda_2=b_1,\qquad M=16384.
\]
At age \(h\le2\) we divide \([x_{h-1}(u),x_h(u)]\) into \(M\) equal intervals. The right endpoint \(z\) of an interval of length \(\Delta\) has the probability
\begin{equation}\label{eq:three-law}
 \frac{k}{P}\frac{S(u)\Delta}{1-\Lambda_hz}.
\end{equation}
Assign the remaining probability to zero, which means no offer. Write \(P_h(u)\) for the total probability of a positive multiplier.
The bound on the expected number of offers for NS is
\[
 I=\frac1k\sum_{\alpha=0}^{k-1}\left(P_1(u_{\alpha,1})+\mathbf1_{\{\alpha\le k-2\}}P_2(u_{\alpha,2})
   +\mathbf1_{\{\alpha\le k-3\}}v_\alpha\right)
 +\frac{(k-2)(k-3)}{2k(p+1)}.
\]

For every discount the probabilities in \cref{eq:three-law} have total mass at most one, so the offers are well defined.

\begin{lemma}[Distributions of the multipliers]\label[lemma]{lem:three-law}
For \(0\le u\le1\), the probabilities above satisfy \(P_1(u),P_2(u)\le1\).
\end{lemma}

The proof is in \cref{app:explicit}.

To bound the charge of one record, we pay first for the effect of a win at age one on the seed at age two. This allows us to sum the charges over the first three ages for a fixed arrival phase and then to average over the arrival phase.

Fix \(e\in O\) with a nonsample label and the run without \(e\), and use the same draws in both runs. Let \(j\) be the first seed that accepts \(e\) in the run without \(e\), and let \(e\) arrive in phase \(\ell\ge j\).
We apply \cref{lem:first-difference} with \(H=3\), \(\mu_1=b_1\), and \(\mu_2=b_2\). To verify its assumption, consider a competitor that arrives in phase \(\ell+1\) or \(\ell+2\) and has the same positive cap in both runs. If its first acceptance
differs between the runs, both first acceptances are after seed \(\ell\). Then its own delay \(\alpha\) is at most one in both runs, so \(u_{\alpha,1}=u_{\alpha,2}=1\) by \cref{eq:three-prob}. The offers therefore agree. By \cref{eq:cap-D},
\begin{equation}\label{eq:three-D}
 D_1=0,\qquad D_2=b_1q_1,\qquad D_3=\max\{b_2q_1,b_1q_2\}.
\end{equation}

We use the following notation in the rest of this part. Write \(G_h=G_e(S_{\ell+h})\). Let \(y_h\) be the excess of \(e\) in seed \(\ell+h\) in the run without \(e\). If \(y_h>0\), let \(m_h\) be the clipped marginal and \(a_h\) the threshold at a test that attains it, so that \(y_h=m_h-a_h\). Otherwise put \(m_h=a_h=0\).
For \(h\in\{1,2\}\) let \(z_h=\min\{m_h,C_e\}\), let \(\theta_h\) be the drawn multiplier, and put
\[
 r_h=p(1-\Lambda_h\theta_h),\qquad r_h^+=P(1-\Lambda_h\theta_h),\qquad
 \mathcal B_h=\bigl\{\theta_hz_h>\max\{a_h,D_h\}\bigr\}.
\]
On \(\mathcal B_h\) an offer has score at least \(\theta_hz_h\) at every feasible prefix of marginal at least \(m_h\), so \cref{lem:first-difference}(iv) gives
\begin{equation}\label{eq:three-win}
 G_h\ge m_h\ge z_h .
\end{equation}
We split the credit \(pG_h\) into two nonnegative parts,
\begin{equation}\label{eq:three-split}
 pG_h=r_hG_h+p\Lambda_h\theta_hG_h ,\qquad \theta_hG_h\ge q_h .
\end{equation}
We use the first part at age \(h\) and transfer the second part to later ages. When the offer forces a win, the missed excess makes up the difference \(r_h^+-r_h=c(1-\Lambda_h\theta_h)\le c\) on the capped marginal.

By \cref{lem:first-difference}(iii), the excess at age two can be larger than \(y_2\) by \(D_2\) and an error \(\delta_e\). The next lemma pays for this increase and reserves another \(D_2\) for the change in the probability of a win at age two.

\begin{lemma}[Credit at age one]\label[lemma]{lem:three-credit}
For every draw at age one,
\begin{equation}\label{eq:three-credit}
 X_e(S_{\ell+1})-r_1G_1+2D_2\le y_1+\delta_e-r_1^+z_1\ind_{\mathcal B_1}.
\end{equation}
\end{lemma}
\begin{proof}
If \(e\) loses at age one, the seed is the same in both runs, so \(X_e(S_{\ell+1})=y_1\). Moreover \(G_1=q_1=D_2=0\), and \(\mathcal B_1\) does not occur by \cref{eq:three-win}.

Suppose that \(e\) wins. Then \(X_e(S_{\ell+1})=0\). The two runs have the same prefix at the winning position, and \(e\) is selected there with score \(q_1\). The winning score of the run without \(e\) at this position is therefore at most \(q_1\), and by \cref{eq:two-rounding} the threshold is at most \((1+\eta)q_1+\eta b/r\).
The clipped marginal of \(e\) at this position is \(\min\{G_1,w_e\}\), so
\[
 \min\{G_1,w_e\}-(1+\eta)q_1-\eta b/r\le y_1 .
\]
If \(q_1\le w_e\), then \(\eta q_1+\eta b/r\le\delta_e\). If \(q_1>w_e\), then \(\min\{G_1,w_e\}-q_1<0\). In both cases
\begin{equation}\label{eq:three-clipped}
 \min\{G_1,w_e\}-q_1\le y_1+\delta_e .
\end{equation}
Since \(b_1\le5/16\), we have \(1-b_1(1+2b_1)>c\). Using \(q_1\le b_1G_1\), \(D_2=b_1q_1\), and \(z_1\ind_{\mathcal B_1}\le G_1\) we obtain
\[
 \begin{aligned}
 2D_2+(r_1^+-r_1)z_1\ind_{\mathcal B_1}
 &\le 2b_1q_1+cG_1\le G_1-q_1\\
 &=[G_1-w_e]_++\min\{G_1,w_e\}-q_1\\
 &\le[G_1-w_e]_++y_1+\delta_e .
 \end{aligned}
\]

It remains to compare \([G_1-w_e]_+\) with the reserved credit. Since \(p\ge6\) and \(\Lambda_1\theta_1\le\Lambda_1b_1<\frac12\), we have \(r_1\ge1\). By \cref{eq:three-win} and \(z_1\le w_e\),
\[
 r_1\bigl(G_1-z_1\ind_{\mathcal B_1}\bigr)\ge G_1-z_1\ind_{\mathcal B_1}\ge[G_1-w_e]_+ .
\]
Adding the last two displays proves \cref{eq:three-credit}.
\end{proof}

The reserved credits also cover part of the excesses \(y_1\) and \(y_2\) themselves. For \(u\in[0,1]\) and \(z,a\ge0\) define
\begin{equation}\label{eq:three-reserved}
 \Psi_h(u,z,a)=S(u)\,[x_h(u)z-\max\{x_{h-1}(u)z,a\}]_+
 \qquad(h=1,2).
\end{equation}
The next lemma bounds the expected values of the reserved credits by these functions.

\begin{lemma}[Reserved credits]\label[lemma]{lem:three-reserved}
Conditional on the history before the draw at age \(h\in\{1,2\}\), and with \(u=u_{\alpha,h}\),
\[
 \E[r_h^+z_h\ind_{\mathcal B_h}]\ge k\,\Psi_h\bigl(u,z_h,\max\{a_h,D_h\}\bigr).
\]
Moreover
\begin{equation}\label{eq:three-shift}
 \Psi_2\bigl(u,z_2,\max\{a_2,D_2\}\bigr)\ge\Psi_2(u,z_2,a_2)-\left(1-\frac{b_1}{b_2}\right)D_2 .
\end{equation}
\end{lemma}
\begin{proof}
Let \(a=\max\{a_h,D_h\}\). An interval of length \(\Delta\) with right endpoint \(\theta\) satisfying \(\theta z_h>a\) contributes, by \cref{eq:three-law},
\[
 \frac{k}{P}\frac{S(u)\Delta}{1-\Lambda_h\theta}\cdot P(1-\Lambda_h\theta)z_h=kS(u)\Delta z_h .
\]
If a point \(\theta'\) of the multiplier interval satisfies \(\theta'z_h>a\), so does the right endpoint of its subinterval. The subintervals that contribute therefore cover all such points.

The length of these points, multiplied by \(S(u)z_h\), is \(\Psi_h(u,z_h,a)\). This proves the first claim.

For \cref{eq:three-shift}, there is no change if \(u=0\). Otherwise put \(T=\min\{x_2(u)z_2,D_2\}\). Raising the threshold removes a length times \(z_2\) of at most \([T-x_1(u)z_2]_+\). Since \(z_2\ge T/x_2(u)\), the loss is bounded by
\[
 S(u)\left(1-\frac{x_1(u)}{x_2(u)}\right)T
 =S(u)\left(1-\frac{b_1}{b_2}S(u)\right)T
 \le\left(1-\frac{b_1}{b_2}\right)D_2 .
\]
Indeed \(s(1-sb_1/b_2)\) increases on \([0,1]\), because \(2b_1<b_2\).
\end{proof}

The transferred credits pay for the remaining terms with \(D_2\) and \(D_3\). For one arrival phase, only the excesses at the first three ages remain, reduced by the reserved credits, and later ages cost nothing.

\begin{lemma}[Charge for one arrival phase]\label[lemma]{lem:three-phase}
Let \(e\) arrive in phase \(\ell\ge j\), let \(\alpha=\ell-j\), and write \(u_h=u_{\alpha,h}\). Then
\begin{align}
 \E\sum_{h=1}^3\bigl(X_e(S_{\ell+h})-pG_h\bigr)
 &\le y_1+y_2+2\delta_e-k\Psi_1(u_1,z_1,a_1)-k\Psi_2(u_2,z_2,a_2)\notag\\
 &\quad+(1-v_\alpha)y_3-v_\alpha pm_3 .\label{eq:three-third}
\end{align}
If \(\ell+h>J\), the terms of age \(h\) are omitted on both sides. The expected charge at every age of four or more is at most zero.
\end{lemma}
\begin{proof}
Consider first ages one and two. By \cref{eq:three-split,eq:three-credit},
\[
 X_e(S_{\ell+1})-pG_1\le y_1+\delta_e-r_1^+z_1\ind_{\mathcal B_1}-2D_2-p\Lambda_1q_1 .
\]
At age two, \cref{lem:first-difference}(iii) and \cref{eq:three-win,eq:three-split} give
\[
 X_e(S_{\ell+2})-pG_2\le y_2+D_2+\delta_e-r_2^+z_2\ind_{\mathcal B_2}-p\Lambda_2q_2 .
\]
To see the coefficient \(r_2^+\), suppose first that \(\mathcal B_2\) occurs. Then \(X_e(S_{\ell+2})=0\), \(G_2\ge z_2\), and
\[
 y_2=m_2-a_2\ge z_2-a_2>(1-\theta_2)z_2
 \ge c z_2\ge(r_2^+-r_2)z_2 .
\]
On the complementary event the indicated term is zero and we use the ordinary bound on the excess.
One copy of \(D_2\) remains available after the cancellation. We take expectations and apply \cref{lem:three-reserved}, where \(D_1=0\). The first two ages contribute at most
\begin{align*}
 &y_1+y_2+2\delta_e-k\Psi_1(u_1,z_1,a_1)-k\Psi_2(u_2,z_2,a_2)\\
 &\qquad+\E\left[k\left(1-\frac{b_1}{b_2}\right)D_2-D_2-p\Lambda_1q_1-p\Lambda_2q_2\right].
\end{align*}

At age three the offer uses the full marginal. Suppose that \(e\) is offered. It wins by the first position at which its marginal exceeds the threshold, so its excess is zero. Moreover \(G_3\ge m_3-D_3\). This is trivial for \(m_3\le D_3\), and for \(m_3>D_3\) we have \(m_3>a_3\) and \cref{lem:first-difference}(iv) gives \(G_3\ge m_3\).
Suppose that the offer is skipped, which is possible only for \(v_\alpha<1\). Then \(s_{\alpha,2}\le s_{\alpha,1}<c\), so \(u_1=u_2=0\) by \cref{eq:three-prob}. The record \(e\) was not offered before, the runs agree, and the excess is \(y_3\). Hence
\[
 \E\bigl[X_e(S_{\ell+3})-pG_3\bigr]\le(1-v_\alpha)y_3-v_\alpha pm_3+p\,\E D_3 .
\]

We now collect the terms with \(D_2\), \(D_3\), \(q_1\), and \(q_2\). By \cref{eq:three-D} and \(k\le p/c+1\),
\begin{align*}
 k\left(1-\frac{b_1}{b_2}\right)D_2-D_2+pD_3
 &\le \frac{p}{c}b_1\left(1-\frac{b_1}{b_2}\right)q_1+pb_2q_1+pb_1q_2\\
 &\le p\left(b_2+\frac{b_1}c\left(1-\frac{b_1}{b_2}\right)\right)q_1+pb_1q_2
 =p\Lambda_1q_1+p\Lambda_2q_2 .
\end{align*}
The sum of these terms is at most zero, which proves \cref{eq:three-third}. If the seed of age two or three does not exist, its nonnegative terms with \(D_2\) or \(D_3\) are absent as well, and the bound remains valid.

At an age of four or more the offer uses the full marginal and has probability \(\pi\ge1/(p+1)\). Fix the history before this offer, and let \(X'\) be the excess of \(e\) in the seed if it is not offered. If \(e\) is offered, its excess is zero, and for \(X'>0\) it wins with gain at least \(X'\). The expected charge is at
most \((1-\pi)X'-\pi pX'=(1-\pi(p+1))X'\le0\).
\end{proof}

Averaging this bound over the arrival phase replaces the excesses by the constant \(A\), which does not depend on \(p\).

\begin{lemma}[Charge with three offers]\label[lemma]{lem:three-charge}
Let \(e\in O\) have a nonsample label. Conditional on the run without \(e\), both for MS and for NS
\[
 \E\sum_{i=1}^J\bigl(X_e(S_i)-pG_e(S_i)\bigr)\le Aw_e+3J\delta_e .
\]
\end{lemma}
\begin{proof}
If no seed accepts \(e\) in the run without \(e\), the left side is zero. Otherwise let \(j\) be the first seed that does.
The arrival phase is uniform on \(\{1,\ldots,k\}\). Fix a seed \(i\), and let \(y=m-a\) be the excess in the run without \(e\), where \(m\le U_i\), with \(m=a=0\) if there is no excess. For \(i<j\) the charge is zero. If \(e\) arrives in a phase \(\ell<j\), it is discarded, and if \(\ell\ge i\), the seed is complete before \(e\) arrives. These phases contribute the charge \(y\) each. For \(i=j\) there are no other phases, so the charge is at most \(m\le U_j\).

Let \(i>j\). The phase \(\ell=i-1\) gives age one, and for \(i\ge j+2\) the phase \(\ell=i-2\) gives age two. By \cref{eq:two-cap} the caps \(C_e\) in these phases are at least \(U_{i-1}-\delta_e\) and \(U_{i-2}-\delta_e\).

In the seed \(i=j+1\) only age one occurs, with \(\alpha=0\) and \(u_{\alpha,1}=1\). The probability \(1/k\) of this phase cancels the factor \(k\) in \cref{eq:three-third}. Apart from the terms with \(\delta_e\), the expected charge is at most
\[
 m-a-\bigl[b_1\min\{m,U_j\}-a\bigr]_+\le m-b_1\min\{m,U_j\}\le U_{j+1}-b_1U_j ,
\]
since the middle expression is nondecreasing in \(m\le U_{j+1}\).

Let \(i\ge j+2\), so that both capped ages occur, and put \(z=\min\{m,U_{i-2}\}\). Both ages use the same parameter \(u\), because \(\alpha+h=i-j\) in both phases. Both functions in \cref{eq:three-reserved} are nondecreasing in the capped marginal. Their intervals are adjacent, so
\begin{equation}\label{eq:three-psi-sum}
 \Psi_1(u,t,a)+\Psi_2(u,t,a)=S(u)[x_2(u)t-a]_+ .
\end{equation}
The two capped marginals are at least \(t=[z-\delta_e]_+\). Since \(S(u)x_2(u)=b_2u\le1\), we get
\begin{equation}\label{eq:three-two}
 \Psi_1(u,z_1,a)+\Psi_2(u,z_2,a)\ge S(u)[x_2(u)z-a]_+-\delta_e .
\end{equation}

For \(i=j+2\) we have \(\alpha\le1\) and \(u=1\), so \(S(u)x_2(u)=b_2\) and \(S(u)=1\). Each of the two phases has probability \(1/k\), which cancels the factor \(k\) in \cref{eq:three-third}. By \cref{eq:three-two}, the expected charge apart from the terms with \(\delta_e\) is at most \(m-a-[b_2z-a]_+\le m-b_2z\) with \(z=\min\{m,U_j\}\). This is nondecreasing in \(m\le U_{j+2}\), so it is at most \(U_{j+2}-b_2U_j\).

Let \(i\ge j+3\). Exactly \(i-j-3\) phases give an age of four or more, and they contribute at most zero. For NS put \(s=1-(i-j-3)/k\), and for MS put \(s=1\). The first two ages use \(u=[s-c]_+/b_2\), and at age three \(v_\alpha\ge\min\{1,s/c\}\) by \cref{eq:three-prob}. Write \(v=v_\alpha\) for the third offer probability. In \cref{eq:three-third}, the saving at age three includes \(v y_3\) as well as \(vp m_3\). Thus after averaging and apart from the terms with \(\delta_e\), the expected charge is at most
\[
 s(m-a)-\frac vk\bigl((p+1)m-a\bigr)-S(u)[x_2(u)z-a]_+ .
\]
If \(a\le b_2m\), the middle saving is at least \(v(p+c)m/k\ge\min\{c,s\}m\). Since \(s-\min\{c,s\}=b_2u\), the charge is nonpositive for \(u=0\). For \(u>0\), \(S(u)=s\) and the bound is at most
\[
 b_2u m-sa-s(x_2(u)z-a)=b_2u(m-z)\le b_2(U_i-U_{i-2}).
\]
If \(a>b_2m\), use \(v\ge s\), \(m-a\le cm\), and \((k-1)c\le p\). The first two terms together are at most
\(s((k-1)(m-a)-pm)/k\le0\).
Thus the same bound holds in both cases.

We sum these bounds over the seeds. If fewer than two seeds follow seed \(j\), we put \(U_i=U_J\) for \(i>J\) and include the missing bounds, which are nonnegative. The bounds for \(i\ge j+3\) telescope, and their sum is at most \(b_2(2w_e-U_{j+1}-U_{j+2})\). The total without \(\delta_e\) is therefore at most
\[
 (1-b_1-b_2)U_j+(1-b_2)(U_{j+1}+U_{j+2})+2b_2w_e\le(3-b_1-b_2)w_e=Aw_e ,
\]
because all coefficients are positive. In each seed the terms with \(\delta_e\) contribute at most \(2\delta_e/k\) from \cref{eq:three-third} and at most \(\delta_e\) from the caps in \cref{eq:three-two}, which is at most \(3\delta_e\) in total.
\end{proof}

The total charge \(A\) and the expected number \(I\) of offers determine the two factors on extendible systems.

\begin{lemma}[Three offers on extendible systems]\label[lemma]{lem:three-ext}
For \(p\ge6\) and \(p\)-extendible systems, one random pass attains the factors
\begin{equation}\label{eq:three-ext}
 F_p^{\rm ext}=\frac{(p+1)J}{J-A}\quad\text{for MS},\qquad
 \widehat F_p^{\rm ext}=\frac{(p+1)J}{J-A-I}\quad\text{for NS},
\end{equation}
up to an additive \(\varepsilon\), with the resource bounds of \cref{thm:explicit}(i).
\end{lemma}
\begin{proof}
We first bound the expected number of offers of a nonsample record for NS. Let \(j\) be its first accepting seed. The value \(\alpha\) occurs for at most one of the \(k\) equally likely arrival phases, namely \(\ell=j+\alpha\ge1+\alpha\). The record then has \(J-\ell\le k-\alpha\) later seeds. Age two can occur only when \(\alpha\le k-2\), and age three only when \(\alpha\le k-3\). This accounts for the two indicators in \(I\). After age three there are at most \([k-\alpha-3]_+\) more seeds. Since
\[
 \sum_{\alpha=0}^{k-1}[k-\alpha-3]_+=\frac{(k-2)(k-3)}2 ,
\]
the expected number of offers is at most \(I\), and a uniformly chosen seed contains the record with probability at most \(I/J+\rho\).

We average \cref{eq:cap-seed} over the seeds. For MS the left side is at least \(W\), and for NS it has expectation at least \((1-I/J-\rho)W\) by \cref{lem:randomset}. The sample labels cost at most \(\rho W\), and \(\sum_{e\in O}\delta_e\le2\eta W\). With \(R=A/J\) for MS and \(R=(A+I)/J\) for NS, \cref{lem:three-charge} gives
\[
 \bigl(1-R-(p+6)\eta-2\rho\bigr)W\le(p+1+p\eta)\E Y .
\]
Here \(k\ge17\), \(J\ge18\), \(A<3\), and \(I\le3+k/(2(p+1))<5\), so \(R\le1/2\). Each record uses at most one draw per seed, which determines the offer and the multiplier and has at most \(M+2\) outcomes. \Cref{lem:cap-precision} therefore gives the factor \((p+1)/(1-R)+\varepsilon\), which is \cref{eq:three-ext} up to \(\varepsilon\).
\end{proof}

Both factors exceed \(p\) by a bounded amount. For NS the bound on the number \(I\) of offers holds for all \(p\ge12\) and not only in the limit.

\begin{lemma}[Size of the factors with three offers]\label[lemma]{lem:three-values}
We have
\[
 \lim_{p\to\infty}(F_p^{\rm ext}-p-1)=cA<\frac{77}{100},\qquad
 \limsup_{p\to\infty}(\widehat F_p^{\rm ext}-p)<\frac{559}{200},
\]
and for \(p\ge12\)
\begin{equation}\label{eq:three-finite}
 \widehat F_p^{\rm ext}<\frac{(p+1)(p+c)}{p+c-\frac{359}{200}}.
\end{equation}
\end{lemma}

The proof is in \cref{app:explicit}.

\subsection{Proof of \texorpdfstring{\cref{thm:explicit}}{the theorem}}\label{sec:general-proofs}

For each class of objectives we can run several of the preceding algorithms on the same permutation and return the best output. The resulting factors are
\begin{equation}\label{eq:weighted-factors}
\begin{aligned}
 \mathcal G_1&=\min\{P_*(p,1,0),\,C_p^{\rm rep},\,Z^{\rm gen}_{p,0}\},\\
 V_p&=\min\{P_*(p,1,1),\,N_p,\,Z^{\rm gen}_{p,1}\},\\
 \mathcal P_p&=\min\{P^{\rm pool}_p,\,F_p^{\rm rep},\,Z^{\rm pool}_p\},\\
 E(p+1)&=\min\{P(p+1,p,0),\,F_p^{\rm ext},\,Z^{\rm ext}_{p,0}\},\\
 D_p&=\min\{P(p+1,p,1),\,\widehat F_p^{\rm ext},\,Z^{\rm ext}_{p,1}\},
\end{aligned}
\end{equation}
together with \(Q_p\), \(Q_p^{\rm pool}\), and \(Q_p^{\rm ext}\) from \cref{sec:fixed-priority}. The programs \(P\) and \(P_*\) are defined in \cref{sec:new-factors,sec:discount}. Here \(C_p^{\rm rep}\) and \(F_p^{\rm rep}\) denote the polynomial-time and
fixed-parameter factors of \cref{eq:repeated-caps} without \(\varepsilon\). We set a factor to \(+\infty\) where it was not defined. This applies to \(C_p^{\rm rep}\) and \(F_p^{\rm rep}\) for \(p<18\), to the factors in \cref{eq:three-ext} for \(p<6\), and to \(Z^{\rm gen}_{p,h}\) and \(Z^{\rm pool}_p\) for \(p=1\).

Each of these factors is attained, up to \(\varepsilon\), by the best of the algorithms of this section for the setting in question.

\begin{lemma}[Best of the algorithms]\label[lemma]{thm:offers}
Let \(p\ge1\) be an integer and \(\varepsilon>0\). On any \(p\)-system of rank at most \(r\), one uniform random pass
attains the factors
\[
 Q_p+\varepsilon,\qquad \mathcal G_1+\varepsilon,\qquad V_p+\varepsilon
\]
for nonnegative linear, nonnegative monotone submodular, and nonnegative submodular objectives, respectively. On
\(p\)-extendible systems it attains the factors
\[
 Q_p^{\rm ext}+\varepsilon,\qquad E(p+1)+\varepsilon,\qquad D_p+\varepsilon .
\]
Each algorithm runs in polynomial time with exponent independent of \(p\), uses
\(\widetilde O(r\operatorname{poly}(p,1/\varepsilon))\) words on every execution, and requires only the common feasibility
oracle and value queries on feasible sets.
\end{lemma}
\begin{proof}
For linear objectives, \cref{lem:priority} attains \(Q_p\) and \(Q_p^{\rm ext}\) for \(p\ge2\), and greedy is exact for \(p=1\) by \cref{sec:fixed-priority}.

On general systems, \cref{lem:discount-program} attains \(P_*(p,1,0)\) for MS and \(P_*(p,1,1)\) for NS. \Cref{lem:repeated-caps,lem:repeated-ns} attain
\(C_p^{\rm rep}\) and \(N_p\), and \cref{lem:effective} attains \(Z^{\rm gen}_{p,0}\) and \(Z^{\rm gen}_{p,1}\).
On extendible systems, \cref{lem:program-algorithm} attains \(P(p+1,p,0)\) for MS and \(P(p+1,p,1)\) for NS. \Cref{lem:three-ext} attains the two factors in \cref{eq:three-ext}, and \cref{lem:effective} attains \(Z^{\rm ext}_{p,0}\) and \(Z^{\rm ext}_{p,1}\).
All factors are attained up to an additive \(\varepsilon\).

For a minimum we run the applicable algorithms, of which there are at most three for each objective, on the same
permutation and return the best feasible output. Its expected
value is at least that of any one algorithm, and the resource bounds are preserved.
\end{proof}

For large \(p\), \cref{lem:repeated-caps} with \(K+1=J\) and \(J/p\to17/40\) gives
\begin{equation}\label{eq:gen-limits}
 \limsup_{p\to\infty}(\mathcal G_1-p-1)\le\frac{527}{400}\cdot\frac{40}{17}=\frac{31}{10},\qquad
 \limsup_{p\to\infty}p(\mathcal P_p-p-1)\le\frac{527}{200}\cdot\frac{40}{17}=\frac{31}{5} ,
\end{equation}
and \cref{lem:three-values} gives
\begin{equation}\label{eq:ext-limits}
 \limsup_{p\to\infty}\bigl(E(p+1)-p-1\bigr)<\frac{77}{100},\qquad
 \limsup_{p\to\infty}(D_p-p)<\frac{559}{200}.
\end{equation}

We now derive the explicit factors in the introduction.

\begin{proof}[Proof of \cref{thm:explicit}(i) and (ii)]
For part (i), \cref{lem:priority} gives the stated bounds on \(Q_p\). For MS, \cref{lem:short-phase} gives \(\mathcal G_1\le P_*(p,1,0)\le(p+1)(1+1/k)\).
For \(p\ge18\) the minimum also includes \(C_p^{\rm rep}\), which is the second term for MS since \(K+1=J\). For NS, \cref{lem:short-phase} gives
\(V_p\le P_*(p,1,1)\le(p+1)(1+2/(k-1))\). Moreover \(P_*(p,1,1)\le P(p+1,1,1)\), and \cref{lem:program-values} bounds the latter by
\(p+1+\sigma(2p+1)\), where \(\sigma(2p+1)=\min_{j\ge1}(j+(2p+1)/j)\) by \cref{eq:sigma}. Since \(V_p\le N_p\), \cref{lem:repeated-ns} gives the bound for \(p\to\infty\).

It remains to show in part (i) that the excess of the MS factor over \(p+1\) is at most \(\frac{157}{50}\). We use a different algorithm on each of three ranges of \(p\).

Let first \(p\le17\). The term with \(k\) has the excess \((p+1)/k\). At \(p=1\) we have \(k=2\), and the excess is one. For \(2\le p\le17\) put \(x=\log(p+1)/p\). The function \((2+x)e^{-x}-(2-x)\) vanishes at zero and has the derivative \(1-(1+x)e^{-x}>0\) for \(x>0\). Hence \(e^{-x}>\frac{2-x}{2+x}\), and
\[
 k\ge d=\frac1{1-e^{-x}}>\frac{2+x}{2x}=\frac1x+\frac12=\frac p{\log(p+1)}+\frac12>\frac p3+\frac12 .
\]
The last inequality uses \(\log18<3\). The excess is therefore less than \(\frac{p+1}{p/3+1/2}=\frac{6(p+1)}{2p+3}<3\).

For \(18\le p\le65\), \cref{lem:ext-delay} gives the claim.

For \(p\ge66\) we use the repeated offers. Their excess is
\[
 \frac{p+1}{1-\frac{527}{400J}}-(p+1)=\frac{527(p+1)}{400J-527} .
\]
Since \(J\) is an integer above \(\frac{17p+51}{40}\), we have \(40J\ge17p+52\) and \(400J-527\ge170p-7\). For \(p\ge81\)
\[
 \frac{527(p+1)}{170p-7}\le\frac{157}{50},
\]
because this inequality is equivalent to \(340p\ge27449\). Let \(66\le p\le80\). For fixed \(J\) the excess increases with \(p\), so it suffices to check the largest \(p\) in this range for every value of \(J\).
\[
 \begin{array}{c|rrrrrrr}
 J&30&31&32&33&34&35&36\\ \hline
 p&67&69&72&74&76&79&80
 \end{array}
\]
In each column \(50\cdot527(p+1)<157(400J-527)\).

For part (ii), \cref{lem:priority} gives the bound for L and \(p\ge2\), and at \(p=1\) the linear factor is one.

For MS, \cref{lem:ext-delay} gives the excess \(\frac{89}{100}\) for \(p\le8\). For \(p\ge9\) we use the three offers of \cref{sec:three-ext} with \(c=\frac{233}{625}\), \(J=\lfloor p/c\rfloor+2\), and \(A=3-b_1-b_2\). The excess of \(F_p^{\rm ext}\) is \(\frac{(p+1)A}{J-A}\). At \(p=9\) and \(p=10\) we have \(J=26\) and \(J=28\), and the excess is below \(0.863\) and \(0.876\), respectively. Let \(p\ge11\). From \(J>1+p/c\) we get \(c(J-A)>p-c(A-1)\). With \(cA<\frac{77}{100}\) and \(c(A-1)<\frac25\),
\[
 \frac{(p+1)A}{J-A}=\frac{(p+1)cA}{c(J-A)}<\frac{77(p+1)}{100p-40}\le\frac{924}{1060}<\frac{89}{100},
\]
because the fraction in \(p\) decreases.

For NS, \cref{lem:ext-delay} gives the bound \(p+3+\frac7{5p}\) for \(2\le p\le16\). For \(p\ge17\) we use \cref{eq:three-finite}. Write \(\kappa=\frac{359}{200}\). For a number \(\delta\ge0\) the inequality
\[
 \frac{(p+1)(p+c)}{p+c-\kappa}<p+3+\delta
\]
is equivalent to
\begin{equation}\label{eq:ns-ext-check}
 2(p+c)-\kappa(p+3)+\delta(p+c-\kappa)>0 .
\end{equation}
We first take \(\delta=\frac7{5p}\). The left side is \((2-\kappa)p+2c-3\kappa+\frac75\bigl(1-\frac{\kappa-c}p\bigr)\), which increases with \(p\) since \(c<\kappa<2\). At \(p=17\) it exceeds \(\frac18\). This proves the bound for all \(p\ge17\). We next take \(\delta=0\). The left side \((2-\kappa)p+2c-3\kappa\) increases with \(p\) and is positive at \(p=23\), so the factor is below \(p+3\) for \(p\ge23\).

The bounds for large \(p\) follow from \cref{eq:ext-limits}, and the time and space guarantees follow from \cref{thm:offers}.
\end{proof}

\begin{proof}[Proof of \cref{thm:explicit}(iii)]
For L, greedy is exact at \(p=1\) and \cref{lem:priority} attains \(Q_p^{\rm pool}+\varepsilon\) for \(p\ge2\). For MS, \cref{lem:pool-program} attains
\(P^{\rm pool}_p+\varepsilon\). For \(p\ge2\), \cref{lem:effective,lem:ext-delay} give \(Z^{\rm pool}_p+\varepsilon<p+1+2/5+\varepsilon\) for MS. For \(p\ge18\), \cref{lem:repeated-caps} also gives \(F_p^{\rm rep}+\varepsilon\). We return the best of these outputs. The other explicit bounds are those of \cref{lem:priority,lem:pool-program,lem:repeated-caps}, where \(K+1=J\).
In each case the search uses only stored
records. It enumerates subsets of size at most \(r\) and tests feasibility before it evaluates the objective. Each subset needs at most
\(r\) indices, and the search keeps only the best feasible subset found so far. The storage caps in these lemmas bound the number of
records in terms of \(r\), \(p\), and \(1/\varepsilon\) alone, which gives the stated time and space bounds.

It remains to bound the MS excess over \(p+1\) by \(\frac{6.2}{p+3}=\frac{31}{5p+15}\). Let \(2\le p\le17\). As in part (i), \(k+1>\frac p{\log(p+1)}+\frac32>\frac p3+\frac32\), since \(18<e^3\). Hence \(31(k+1)>2(5p+15)\), and the term \(\frac2{k+1}\) has the required size. For \(p=1\) we have \(k=2\) and \(\frac23<\frac{31}{20}\). For \(p\ge18\), \(J>\frac{17(p+3)}{40}\) gives \(\frac{527}{200J}<\frac{31}{5p+15}\).
\end{proof}

\subsubsection{Values at \texorpdfstring{\(p=3\)}{p = 3}}\label{sec:values-three}

Part (iv) of the theorem states the upper bounds at \(p=3\). The three linear factors have closed forms. For the five submodular factors we give explicit weights for the programs of \cref{lem:effective}.

\begin{lemma}[Upper bounds at \(p=3\)]\label[lemma]{lem:values-three}
At \(p=3\) the factors in \cref{eq:priority-factors} satisfy
\[
 3.789<Q_3<3.790,\qquad 3.353<Q_3^{\rm pool}<3.354,\qquad Q_3^{\rm ext}<3.5295,
\]
and the factors in \cref{lem:effective} satisfy
\[
 Z^{\rm gen}_{3,0}<5.051,\quad Z^{\rm pool}_3<4.3539,\quad Z^{\rm gen}_{3,1}<7.692,\quad
 Z^{\rm ext}_{3,0}<4.8145,\quad Z^{\rm ext}_{3,1}<6.4194 .
\]
\end{lemma}

The proof is in \cref{app:explicit}.

\begin{proof}[Proof of \cref{thm:explicit}(iv)]
The bounds in \cref{lem:values-three} are strict, so \cref{lem:priority,lem:effective} give the three linear factors and the five submodular factors of that lemma up to an additive \(\varepsilon\). For NS in setting (2) we use \citet[Proposition~1.3 and Corollary~1.4]{BFLS26}. Exact search over the pool has factor one, and the charge for the sample is \(p+1\), giving \(p+2=5\) at \(p=3\) up to \(\varepsilon\).
\end{proof}

\section{Parity and exchange systems}\label{sec:algorithm}

This section proves \cref{thm:structured}. On parity and exchange systems, an optimal record can enter the current solution after at
most \(p\) deletions. \Cref{sec:model} states this property and shows that both classes have it. \Cref{sec:tight} proves part (i) of the theorem by an
argument on matroid rank. \Cref{sec:joint} proves part (ii) with simultaneous exchanges. It also introduces the division of the stream into slots, which all later exchange algorithms use. \Cref{sec:smoothed,sec:hybrid} use only the bounded-exchange property and prove part (iii),
the first for L and MS and the second for NS.

\subsection{A common exchange property}\label{sec:model}

The witnesses \(Y_o\) in \cref{eq:exchange} describe feasible insertions of individual records \(o\in O\minus S\) into the
current solution \(S\). The algorithm does not know \(O\), so it enumerates all small deletion sets and tests the resulting
sets with the common oracle. The best move found in this way gains at least as much as the witness used in the proof.

Every family with the bounded-exchange property is \(p\)-extendible. To prove this, let \(X\subseteq Y\in\I\), \(e\notin Y\),
and \(X+e\in\I\), and apply \cref{eq:exchange} with \(S=Y\) and \(O=X+e\). The deletion set for \(e\) is contained in
\(Y\setminus X\), has size at most \(p\), and makes the insertion of \(e\) feasible.

The next proposition shows that the property covers both classes in the title of this section. Its proof in
\cref{app:exchange} adapts BFLS~(Lemma~4.14) for parity systems and shortens each deletion set by basis extension.

\begin{proposition}[Classes with bounded exchanges]\label[proposition]{prop:classes}
Every \(p\)-exchange system and every matroid \(p\)-parity system
satisfies \cref{eq:exchange}. A \(p\)-matchoid is representable as a
matroid \(p\)-parity system, so it satisfies the same condition.
\end{proposition}

\subsection{Factor \texorpdfstring{\(p\)}{p} for linear objectives on parity systems}\label{sec:tight}
For linear objectives, the pool of a single seed is enough to reach the factor \(p\). A greedy choice from the pool may
require giving up several records of the seed, so we compare choices by the weight that they add after paying for these deletions.
The analysis assigns to each optimal record a cost defined by the rank of the underlying matroid. This cost bounds the weight that
the record can displace, and the total cost is at most \(p\) times the weight of the seed.

\subsubsection{The algorithm}
We use the first seed of \cref{sec:epochs} with \(J=1\), sample probability \(\rho\), and rounding parameter \(\eta\). Let
\(A\) be the seed and \(H\) the set of later records that pass its filter. The algorithm then processes the pool. It maintains the set \(B\) of
records added from \(H\), which is empty at the start, and the surviving part \(S\subseteq A\) of the seed, which is
\(A\) at the start. The current solution is \(B\cup S\).

In each iteration, every \(e\in H\minus B\) with \(B+e\) feasible starts a trial solution at \(B+e\). The algorithm scans
\(S\) in nonincreasing order of weight and keeps a record whenever its addition is feasible. Let \(S_e\) be the set of
records kept from \(S\), and define the gain
\[
 g(e)=w_e-w(S\minus S_e),\qquad w(U)=\sum_{a\in U}w_a .
\]
The algorithm chooses a record \(e\) of maximum positive gain, replaces \(S\) by \(S_e\), and adds \(e\) to \(B\). When there is no
positive gain, it stops and returns \(B\cup S\). There are at most \(r\) successful iterations and each scan makes at most
\(r+1\) feasibility queries, so this part of the algorithm uses at most \((r+1)^2|H|\) queries.

\subsubsection{Rank losses along the weight thresholds}
For a record \(o\) let \(\pt(o)\) be its bundle of points, and for a family of records \(U\) let \(\pt(U)\) be the union of
the bundles. Write \(r_M\) for the matroid rank and
\[
 r_M(X\mid F)=r_M(F\cup X)-r_M(F)
\]
for the rank contributed by the points \(X\) in the presence of \(F\). We say that \(F\) spans a point \(x\) if
\(r_M(\{x\}\mid F)=0\). By submodularity of the rank, \(r_M(X\mid F)\) can only decrease as \(F\) grows.

For a level \(s>0\) let \(A_s=\{a\in A:w_a\ge s\}\), which includes records that were already deleted. For a set of points
\(L\), the cost of a family \(U\) is its rank loss, integrated over all levels:
\begin{equation}\label{eq:rank-cost}
 d_L(U)=\int_0^\infty
 \left(|\pt(U)|-r_M(\pt(U)\mid L\cup \pt(A_s))\right)\,ds .
\end{equation}
We use this expression when \(\pt(U)\) is independent over \(L\), which means \(r_M(\pt(U)\mid L)=|\pt(U)|\). The integrand then
vanishes above the largest seed weight. It is nonnegative and can only increase when \(L\) grows. We abbreviate
\(d_L(\{o\})\) by \(d_L(o)\). In an iteration we take \(L=\pt(B)\). The next lemma shows that this cost bounds the weight lost in every
trial and the weight of every record that fails the filter.

\begin{lemma}[Rank costs]\label[lemma]{lem:rank-costs}
The following bounds hold.
\begin{enumerate}[label=(\roman*)]
\item If \(\pt(U)\) is independent over \(L\), then
\begin{equation}\label{eq:rank-sum}
 \sum_{o\in U}d_L(o)\le d_L(U),\qquad\text{and}\qquad d_\varnothing(U)\le p\,w(A)
 \quad\text{for feasible }U .
\end{equation}
\item In an iteration with \(L=\pt(B)\), every trial satisfies
\begin{equation}\label{eq:rank-trial}
 w(S\minus S_e)\le d_L(e).
\end{equation}
\item Every nonsample record \(o\) that belongs to a feasible optimum and fails the filter satisfies
\begin{equation}\label{eq:rank-miss}
 w_o\le (1+\eta)d_\varnothing(o)+\eta w(A)/r .
\end{equation}
\end{enumerate}
\end{lemma}
\begin{proof}
\emph{Part (i).} Fix a level and let \(F=L\cup \pt(A_s)\). The rank of a union is at most the sum of the ranks over the same
set \(F\), and the bundles are disjoint, so
\[
 |\pt(U)|-r_M(\pt(U)\mid F)\ge\sum_{o\in U}\bigl(|\pt(o)|-r_M(\pt(o)\mid F)\bigr).
\]
Integrating over \(s\) gives the first bound. For the second bound let \(L=\varnothing\) and \(F=\pt(A_s)\). Then
\(r_M(X\mid F)=r_M(F\cup X)-r_M(F)\ge r_M(X)-|F|\), and \(r_M(\pt(U))=|\pt(U)|\) because \(U\) is feasible. The integrand in
\cref{eq:rank-cost} is therefore at most \(|\pt(A_s)|\le p|A_s|\). Exchanging sum and integral gives
\(\int_0^\infty |A_s|\,ds=\sum_{a\in A}\int_0^{w_a}ds=w(A)\).

\emph{Part (ii).} Consider the scan that starts from \(B+e\), up to weight \(s\), and let \(S_s=S\cap A_s\). An accepted bundle
increases the rank of the points scanned so far by at most its size. A rejected bundle fails to add its full size to the smaller
set of points kept so far. Since rank increments only decrease as more points are present, it increases the rank of the points scanned so far by at most its size minus
one. Adding these increments over the scan shows that \(r_M(\pt(S_s)\mid L\cup \pt(e))\) is at most \(|\pt(S_s)|\) minus the number of
rejected bundles.

We next expand the rank of \(\pt(e)\cup \pt(S_s)\) over \(L\) in two orders. If \(\pt(e)\) comes first, it contributes \(|\pt(e)|\)
because \(B+e\) is feasible. If \(\pt(S_s)\) comes first, it contributes \(|\pt(S_s)|\) because \(B\cup S_s\) is feasible. Hence
\[
 |\pt(e)|+r_M(\pt(S_s)\mid L\cup \pt(e))=|\pt(S_s)|+r_M(\pt(e)\mid L\cup \pt(S_s)).
\]
The number of rejected bundles of weight at least \(s\) is therefore at most
\[
 \begin{aligned}
 |\pt(S_s)|-r_M(\pt(S_s)\mid L\cup \pt(e))
 &= |\pt(e)|-r_M(\pt(e)\mid L\cup \pt(S_s))\\
 &\le |\pt(e)|-r_M(\pt(e)\mid L\cup \pt(A_s)),
 \end{aligned}
\]
where the inequality uses \(S_s\subseteq A_s\). A rejected record of weight \(w\) is counted at the levels \(0<s\le w\), so the
integral of its contribution is \(w\). Integrating over \(s\) gives \(w(S\minus S_e)\) on the left and \(d_L(e)\) on the right.

\emph{Part (iii).} If \(w_o\le\eta w(A)/r\), the bound is immediate, so suppose that \(w_o>\eta w(A)/r\). At each position where \(o\) can
extend the preceding prefix, failure and \cref{eq:epoch-rounding} give \(w_o\le a_j\le\max\{(1+\eta)g_j,\eta w(A)/r\}\). The
second entry is smaller than \(w_o\), so the selected weight satisfies \(g_j\ge w_o/(1+\eta)\). Hence no position is empty before \(o\) becomes infeasible.

The record \(o\) must become infeasible by the end of the seed. Otherwise all \(r\) positions would insert records, and \(A+o\) would be a
feasible set of size \(r+1\), since \(o\) is a nonsample record outside \(A\). The prefix that first blocks \(o\) consists of
records selected while \(o\) was feasible, so it lies in \(A_s\) for every \(0<s\le w_o/(1+\eta)\). The bundle \(\pt(o)\) is not
independent over the points of this prefix, and hence not over \(\pt(A_s)\). At each such level the rank loss is a positive
integer. Integrating over these levels gives \(d_\varnothing(o)\ge w_o/(1+\eta)\), which proves \cref{eq:rank-miss}.
\end{proof}

\subsubsection{Accounting for the records removed from the optimum}
When a point enters \(L\), the costs of many records may increase. The next lemma pays for this increase by removing at most
one record from the comparison set for each point. The same record works at every weight level, so the bound can be integrated over the levels.
We write \(L+x=L\cup\{x\}\).

\begin{lemma}[Removing records from the comparison set]\label[lemma]{lem:chain-rank}
Let \(\pt(U)\) be independent over \(L\).
\begin{enumerate}[label=(\roman*)]
\item If \(x\) is a point not spanned by \(L\), there is a set \(Z\subseteq U\) of size at most one such that
\(\pt(U\minus Z)\) is independent over \(L+x\) and
\begin{equation}\label{eq:chain-point}
 d_{L+x}(U\minus Z)+\sum_{o\in Z}d_L(o)\le d_L(U).
\end{equation}
\item If \(L=\pt(B)\), \(B+e\) is feasible, and \(L'=\pt(B+e)\), there is a set \(Z\subseteq U\) of size at most \(p\) such that
\begin{equation}\label{eq:chain-bundle}
 \pt(U\minus Z)\text{ is independent over }L',\qquad
 d_{L'}(U\minus Z)+\sum_{o\in Z}d_L(o)\le d_L(U).
\end{equation}
\end{enumerate}
\end{lemma}
\begin{proof}
\emph{Part (i).} The claim is trivial for \(U=\varnothing\), so suppose \(U\ne\varnothing\). Consider the finite chain
of distinct sets \(F=L\cup \pt(A_s)\) in increasing order by inclusion, starting with \(L\). For \(o\in U\) write \(C=\pt(o)\) and
\(D=\pt(U\minus\{o\})\). Removing \(o\) pays the required cost at level \(F\) if
\[
 |D|-r_M(D\mid F+x)+|C|-r_M(C\mid F)\le|C|+|D|-r_M(C\cup D\mid F).
\]
Since \(r_M(C\cup D\mid F)=r_M(C\mid F)+r_M(D\mid F\cup C)\), this inequality is equivalent to
\begin{equation}\label{eq:chain-rank}
 r_M(D\mid F+x)\ \ge\ r_M(D\mid F\cup C).
\end{equation}

Suppose \cref{eq:chain-rank} fails at \(F\). Adding a point to \(F\) decreases the
conditional rank of \(D\) by at most one. Since ranks are integers and adding \(C\)
cannot increase that rank, we have
\(r_M(D\mid F)-1\le r_M(D\mid F+x)<r_M(D\mid F\cup C)\le r_M(D\mid F)\).
Failure therefore implies
\[
 r_M(D\mid F+x)=r_M(D\mid F)-1,\qquad
 r_M(D\mid F\cup C)=r_M(D\mid F).
\]
By the first equality, \(F\) does not span \(x\) but \(F\cup D\) does. By the second equality, after expanding the rank of
\(C\cup D\) over \(F\) in the other order, \(C\) contributes the same rank over \(F\cup D\) as over \(F\). Because \(F\cup D\) spans
\(x\), this rank is unchanged over \(F\cup D\cup\{x\}\). Consequently, for every \(D'\subseteq D\),
\[
 r_M(C\mid F\cup D')=r_M(C\mid F\cup D'\cup\{x\})=r_M(C\mid F),
\]
since both conditioning sets lie between \(F\) and \(F\cup D\cup\{x\}\). Expanding the rank of \(C\cup\{x\}\) over
\(F\cup D'\) in both orders now gives
\[
 r_M(\{x\}\mid F\cup D'\cup C)=r_M(\{x\}\mid F\cup D').
\]
Thus, if \cref{eq:chain-rank} fails for \(o\) at \(F\), the points of \(o\) can be discarded from any subfamily of \(U\)
without changing whether that subfamily together with \(F\) spans \(x\).

Suppose, for contradiction, that every record fails at some set of the chain. We choose a failing set for each record and order the records by these sets, smallest first. This gives \(U=\{o_1,\ldots,o_q\}\) with failing sets \(F_1\subseteq\cdots\subseteq F_q\). We show by induction that
\(F_i\cup \pt(\{o_{i+1},\ldots,o_q\})\) spans \(x\) for every \(i\).
At the first failure, \(F_1\) together with \(\pt(U\minus\{o_1\})\) spans \(x\) by the
first equality for \(o_1\). If the claim holds for \(i\), then
\(F_{i+1}\cup \pt(\{o_{i+1},\ldots,o_q\})\) spans \(x\), because the conditioning set only
grew. The preceding identity for \(o_{i+1}\) at its failing set \(F_{i+1}\), with
\(D'=\pt(\{o_{i+2},\ldots,o_q\})\), allows us to discard \(\pt(o_{i+1})\). This is the claim
for \(i+1\). For \(i=q\) it says that \(F_q\) alone spans \(x\),
contrary to the first equality at that failure.

Hence there is a record \(o\) for which \cref{eq:chain-rank} holds throughout the chain. At \(F=L\) its right side is \(|D|\), so
the remaining bundles are independent over \(L+x\). Integrating the inequality of each level over \(s\) proves
\cref{eq:chain-point} with \(Z=\{o\}\).

\emph{Part (ii).} We apply part (i) to the points of \(\pt(e)=\{x_1,\ldots,x_k\}\) one at a time. Let
\(L_i=L\cup\{x_1,\ldots,x_i\}\) and \(U_0=U\). Since \(B+e\) is feasible, \(x_i\) is not spanned by \(L_{i-1}\). Part (i)
gives a set \(Z_i\) for \(U_{i-1}\) and \(x_i\), and we let \(U_i=U_{i-1}\minus Z_i\). The independence of \(\pt(U_i)\) over \(L_i\)
is the hypothesis for the next point. By \cref{eq:chain-point},
\[
 \sum_{o\in Z_i}d_{L_{i-1}}(o)\le
 d_{L_{i-1}}(U_{i-1})-d_{L_i}(U_i).
\]
We sum over \(i\), and only \(d_L(U)-d_{L'}(U_k)\) remains on the right. The sets \(Z_i\) are disjoint and each contains at
most one record, so their union \(Z\) has size at most \(k\le p\). Replacing each \(d_{L_{i-1}}(o)\) by the smaller
\(d_L(o)\) gives \cref{eq:chain-bundle}. If \(e\in U\), we may remove \(e\) at once in place of this procedure, since expanding the rank in
\cref{eq:rank-cost} with \(\pt(e)\) first gives equality.
\end{proof}

\subsubsection{The approximation factor}
We now combine the two lemmas. The costs account both for records that failed the filter and for records that competed in a
trial, and only the latter need part of the gain of an iteration.

\begin{proof}[Proof of \cref{thm:structured}(i)]
Fix an optimum \(O\) of value \(W\), and let \(T\) be the set of records of \(O\) outside the sample. The comparison family
\(U\) starts at \(T\). At each successful iteration we remove from it the set \(Z\) of \cref{lem:chain-rank}(ii). The remaining family stays feasible together with \(B\). It
also stays disjoint from \(B\), because we may give any empty bundle a private free point, and then independence over \(\pt(B)\)
implies disjointness.

We first bound the weight of each removed record. If \(o\in H\), its trial was feasible at the start of the iteration, and
\cref{eq:rank-trial} gives \(w_o\le g_i+d_L(o)\), where \(g_i\) is the chosen gain. If \(o\notin H\), then \cref{eq:rank-miss} and
the monotonicity of the cost in \(L\) give \(w_o\le(1+\eta)d_L(o)+\eta w(A)/r\). The records left at termination satisfy the
same bounds with gain zero, since every feasible trial then has nonpositive gain. At most \(p\) records are removed per iteration, and
at most \(r\) rounding errors occur overall.

We next sum the costs. For iteration \(i\), let \(L_i\) be the points of \(B\) at its start, \(U_i\) the comparison family,
\(Z_i\) the removed records, and \(g_i\) the gain. After the last iteration \(q\) let \(L_*=L_{q+1}\) and \(U_*=U_{q+1}\). By \cref{eq:chain-bundle},
\(\sum_{o\in Z_i}d_{L_i}(o)\le d_{L_i}(U_i)-d_{L_{i+1}}(U_{i+1})\). Adding these and
\(\sum_{o\in U_*}d_{L_*}(o)\le d_{L_*}(U_*)\) from \cref{eq:rank-sum} shows that all the
costs charged to records of \(T\) sum to at most \(d_\varnothing(T)\).
The gains sum to \(\sum_i|Z_i|g_i\le p\sum_ig_i\). Hence
\[
 \begin{aligned}
 w(T)&\le p\sum_i g_i+(1+\eta)d_\varnothing(T)+\eta w(A)\\
 &\le p\bigl(w(B\cup S)-w(A)\bigr)+(p+(p+1)\eta)w(A)\\
 &\le (p+(p+1)\eta)w(B\cup S).
 \end{aligned}
\]
The second line uses the actual change in solution weight at each iteration, which is
exactly \(g_i\), and \(d_\varnothing(T)\le p\,w(A)\) from \cref{eq:rank-sum}. The third
line cancels \(p\,w(A)\) and uses \(w(A)\le w(B\cup S)\), since every \(g_i\) is positive.
It remains to account for the sample and the storage cap. The uncapped algorithm has \(\E w(T)=(1-\rho)W\). We cap the pool
by \cref{lem:historical-storage} and use the phase sampler of \cref{sec:storage}.
Let \(\tau=\min\{1,\varepsilon\}\), and take
\(\eta=\rho=\tau/(16(p+1))\). We allow total probability
\(\gamma=\tau/(16(p+1)^2)\) for overflow and sampling failure, divided equally.
Since even the uncapped solution weighs at most \(W\), the implemented factor is at most
\[
 \frac{p+(p+1)\eta}{1-\rho-\gamma(p+(p+1)\eta)}\le p+\varepsilon .
\]
The last inequality holds because the denominator is at least \(1-2\rho\) and the excess is at most \(((p+1)\eta+2p\rho)/(1-2\rho)<\tau\). The cap with \(J=1\) gives the stated
storage. Each trial needs only a copy of the current solution and the stored pool, and every feasibility question concerns whole records.
\end{proof}

\subsection{Factor \texorpdfstring{\(p\)}{p} for linear objectives on exchange systems}\label{sec:joint}

For a linear objective on a \(p\)-exchange system with \(p\ge2\), a record can be useful even after it leaves the current
solution. If a later arrival requires the same deletion as the earlier record, a move that inserts both pays for that deletion only
once. This subsection uses simultaneous exchange to quantify the saving. The analysis tracks both the weight of the solution and the weight of all optimal
records that were ever selected, including those that were removed later.

\subsubsection{Exchanges in random slots}\label{sec:procedure}

The parity algorithm processes its pool after the pass, because adding a bundle changes a single rank function. For exchange
systems we use the arrival order directly. Within a short interval, called a \emph{slot}, every arrival is compared against the
same current solution, and the feasible moves come from \cref{eq:exchange}. The analysis needs a lower bound on the probability
that a particular optimal record competes in a given slot, conditional on the earlier choices.

Both exchange algorithms use the independent labels of \cref{lem:phases} to divide an interval into \(m\) slots of
probability \(u\) each, so that the interval has probability \(mu\). The state is fixed during a slot. A proposed move uses at most one new arrival together with records already held. At the end of the slot the
best move is made, and any new record that it uses is kept permanently in a pool. All ties use a fixed order that is
independent of the arrival order.
We condition on the sequence of winning moves, including empty moves, but not on the slot lengths or the unsuccessful
candidates. Under this conditioning, the probability that a particular record arrives in the next slot can increase. The
next lemma gives a lower bound and an admission rule that makes the probability exact. The rule adapts the normalization of
\citet[Appendix~C]{LRVZ21} for independently admitted arrivals to moves that may delete several records and may use a stored
record as a partner for the arrival.

\begin{lemma}[Arrivals after conditioning]\label[lemma]{lem:history}
Suppose that, conditional on the choices before the interval, the
randomness of different records is independent. For each record \(e\)
not selected before the interval let \(Z_0(e)>0\) be the probability
mass of its labels and coins consistent with those choices under its
original law. Suppose all interval labels are still possible with their
full original mass. Suppose also that the recorded choices determine the
state and the comparison outcome of any proposed move.

Conditional on a positive-probability history of winning moves, the
records never selected remain independent. Admitting every arrival
gives each such record conditional probability at least \(u\) of
competing in the next slot. To give it exactly probability \(u\),
let \(d\) count earlier slots of this interval where it would have
won if admitted. Admit it on arrival with probability
\(Z_0(e)(1-u)^d\).
\end{lemma}
\begin{proof}
Fix the sequence of winners. At the beginning of a slot, this sequence
fixes the state, so for each record we can determine the best move
that would use it as the new arrival. A record that first entered on
the recorded move must have the corresponding label and have been
admitted. For every other possible arrival the only restriction is
that it cannot have made a move that beats the recorded one. A move
using only old records is already determined by the state.

These restrictions are also sufficient. In the first slot they give the specified winner. If the first \(i\) slots produce the
specified winners, then the state of slot \(i+1\) is the specified one. The recorded winner is available there and no other
available move beats it, so it wins. By induction the whole sequence is produced.

The history is therefore an intersection of events, one for each record,
where the event of record \(e\) concerns only its own label and coins.
No comparison requires two new arrivals, so there is no joint restriction.
Under the original law the labels and coins of different records are
independent. For any events \(H_e,H'_e\) of this form,
\[
 \Pr\Bigl[\bigcap_eH'_e\Bigm|\bigcap_eH_e\Bigr]
 =\prod_e\frac{\Pr[H'_e\cap H_e]}{\Pr[H_e]}
 =\prod_e\Pr[H'_e\mid H_e].
\]
Conditioning therefore preserves independence. If old records compete using additional coins, the outcomes of their offers
are recorded as well. Their restrictions remain separate, and their future coins remain independent.

Let \(Z\) be the remaining mass for a never-selected record just
before a slot. The current label has original mass \(u\) and satisfies
all earlier conditions. With all arrivals admitted its conditional
probability is \(u/Z\ge u\). For the second rule we show that
\(Z=Z_0(e)(1-u)^d\). This holds before the first slot. In a slot
where the candidate would lose, both sides stay unchanged. Where
it would win, the history excludes the current label together with
a successful admission coin. The admission probability is
\(Z=Z_0(e)(1-u)^d\le1\), so this event has original mass \(uZ\). The remaining
mass becomes \(Z-uZ=(1-u)Z\), which is the effect of increasing \(d\)
by one. In either case the event of competing in the current slot has
original mass \(uZ\) and is consistent with the history, whose mass for
this record is \(Z\). The conditional probability of competing is therefore
\(uZ/Z=u\), as claimed.
\end{proof}

The next lemma turns these arrival probabilities into expected progress. All exchange algorithms in this paper use it. A record that is available often enough wins unless another move is at least as good, and in that case the other move already provides the gain.

\begin{lemma}[Gain of the best available move]\label[lemma]{lem:best-move}
We condition on the choices before a slot. Let \(T\) be a finite set of records. Each \(o\in T\) has a fixed score \(g_o\ge0\) and is available in the slot with probability at least \(u\), independently of all other records. Whenever \(o\) is available and \(g_o>0\), there is an available move of score at least \(g_o\) with candidate \(o\), and every move has at most one candidate in \(T\). The empty move of score zero is always available. The slot makes an available move of maximum score, and \(o\) wins if this move has candidate \(o\). Let \(H_{-o}\ge0\) be the largest score of an available move whose candidate is not \(o\), or zero, and suppose that \(H_{-o}\) is independent of the availability of \(o\). Let \(G\) be a random variable that is at least the winning score, and let \(0\le\tau\le1\). If \(\Gamma\ge0\) satisfies \(\Gamma\ge\tau(g_o-H_{-o})\) whenever \(o\in T\) wins, then
\[
 \E\,\Gamma\ge\tau u\sum_{o\in T}g_o-u|T|\,\E\,G ,
\]
where all expectations are conditional on the preceding choices.
\end{lemma}
\begin{proof}
For \(u=0\) the right side is zero. Let \(u>0\), and let \(q_o\ge u\) be the conditional probability that \(o\) is available. Whenever \(o\) is available, we mark it with an independent coin of probability \(u/q_o\). A record is then marked with probability exactly \(u\). The marks are used only in this proof.

Let \(E_o\) be the event that \(o\) is marked and \(g_o>H_{-o}\). On this event a move of score at least \(g_o\) with candidate \(o\) is available, and it beats all moves with other candidates. Thus \(o\) wins, and \(\Gamma\ge\tau(g_o-H_{-o})\). Only one record can win, so the events \(E_o\) are disjoint. Since \(\Gamma\ge0\) on all other outcomes,
\begin{equation}\label{eq:best-move}
 \E\,\Gamma\ge\tau\sum_{o\in T}\E\bigl[\ind_{E_o}(g_o-H_{-o})\bigr]
 =\tau u\sum_{o\in T}\E[g_o-H_{-o}]_+ .
\end{equation}
The equality holds because \(H_{-o}\) is independent of the availability of \(o\) and hence of its mark.

The winning score is at least \(H_{-o}\) for every \(o\), so \(\E H_{-o}\le\E G\). With \([x]_+\ge x\) and \(\tau\le1\), the right side of \cref{eq:best-move} is at least
\[
 \tau u\sum_{o\in T}(g_o-\E G)\ge\tau u\sum_{o\in T}g_o-u|T|\,\E G .\qedhere
\]
\end{proof}

For an empty initialization, \(Z_0(e)=1\) in \cref{lem:history}. For an initialization built from earlier samples, the algorithm computes this
probability by replaying the earlier comparisons, which requires only the winners and the parameters of the comparisons. A cap on the number of stored
records can couple the labels of different records. We therefore analyze the algorithm without a cap first and bound the
probability of exceeding the cap separately.

\subsubsection{Exchanges with at most one new record}
Let \(w\) be the nonnegative weight function, and write \(w(U)=\sum_{e\in U}w_e\). We fix an integer \(m\ge p\) and use the
\(m\) slots of \cref{sec:procedure} with \(u=1/m\). The algorithm starts with an empty solution \(S\) and an empty pool
\(P\). The pool contains every record that has entered the solution, so \(S\subseteq P\). Both sets are fixed during each
slot.

A move inserts one or two records, of which at most one is a current arrival. All other insertions come from \(P\minus S\). For
\(p\ge3\) the move may delete at most \(2p-1\) records of \(S\). For \(p=2\) we also allow three insertions from
\(P\minus S\), and every move may delete at most four records. The algorithm tests feasibility after the move. It also considers doing
nothing, which wins ties at zero, and it breaks positive ties by a fixed order on moves. At the end of the slot it makes the move with the
largest increase in weight and adds its new record, if any, to \(P\). It returns the last solution.

Since each move contains at most one arrival, \cref{lem:history} applies with \(Z_0(e)=1\), where every arrival is admitted. Conditional on
the winning moves in all previous slots, the labels of the records outside \(P\) are independent, and each such record arrives in the current slot with
probability at least \(1/m\). In terms of the labels, the history excludes for a record outside \(P\) exactly those past slots in which a move
using it would have beaten the recorded move, and the remaining labels stay equally likely.

\subsubsection{The contribution of optimal records in the pool}
Fix an optimum \(O\) with weight \(W\). At a slot's input define
\[
 C=O\cap S,\qquad A=(O\cap P)\minus S,\qquad T=O\minus P,\qquad
 Z=w(O\cap P).
\]
Let \(\Delta\) be the largest nonnegative gain of a move that uses only \(P\), and for \(o\in T\) let \(g_o\) be the maximum of
zero and all gains of moves with new record \(o\). Without a pool, the witnesses charge at most \(p\,w(S)\) for deletions. Two insertions that share a deletion can be made together, so either their joint move has positive gain or their individual losses pay for the shared record. This improves the bound by a multiple of \(Z\). Let
\[
 \lambda=\begin{cases}1/2 & p=2,\\ 1/(2p-1)&p\ge3.\end{cases}
\]

The gains of the possible arrivals pay for the optimum, and the shared deletions contribute the additional term \(\lambda Z\).

\begin{lemma}[Gain from shared deletions]\label[lemma]{lem:joint-charge}
For every pair \(S\subseteq P\) with \(S\) feasible,
\begin{equation}\label{eq:joint-charge}
 \sum_{o\in T}g_o
 \ \ge\ W-p\,w(S)+\lambda Z-(1+\lambda)|A|\Delta .
\end{equation}
\end{lemma}
\begin{proof}
Take the simultaneous witnesses \(Y_e\) for \(S,O\) from \cref{sec:contributions}. They are subsets of \(S\minus C\). For
\(s\in S\minus C\), let \(k_s\) count its occurrences in the witnesses of \(A\) and \(t_s\) its occurrences in those of
\(T\), so that \(k_s+t_s\le p\). Define
\begin{equation}\label{eq:joint-slack}
\begin{gathered}
 U=\sum_{s\in S\minus C}(p-k_s-t_s)w_s,\qquad
 d_a=w(Y_a)-w_a+\Delta\quad(a\in A),\qquad D=\sum_{a\in A}d_a,\\
 E_o=g_o-w_o+w(Y_o)\quad(o\in T).
\end{gathered}
\end{equation}
All these quantities are nonnegative. For \(d_a\), the move that inserts \(a\) alone has gain \(w_a-w(Y_a)\le\Delta\), and for
\(E_o\), the move that inserts \(o\) alone has gain \(w_o-w(Y_o)\le g_o\). We bound the total cost
\(\sum_{a\in A}w(Y_a)=\sum_sk_sw_s\) of the witnesses of \(A\) in terms of these quantities, and treat separately the deletions with \(k_s\ge2\) and those with \(k_s=1\).

Suppose two distinct records \(a,a'\in A\) share a deletion \(s\).
Their witnesses have union of size at most \(2p-1\). By simultaneous
exchange the move inserting the pair and deleting this union is
feasible, and it is one of the moves tested on the pool. The union
counts \(w_s\) once instead of twice, so
\(w(Y_a\cup Y_{a'})\le w(Y_a)+w(Y_{a'})-w_s\). With
\(w_a-w(Y_a)=\Delta-d_a\), its gain is at least
\(2\Delta-d_a-d_{a'}+w_s\). It is at
most \(\Delta\). Thus \(w_s\le d_a+d_{a'}-\Delta\le d_a+d_{a'}\).

For each \(s\) with \(k_s\ge2\), arrange its \(k_s\) neighbors in \(A\) in a cyclic order, and apply this inequality to each
neighbor and its successor. The sum of these inequalities counts \(w_s\) exactly \(k_s\) times and each neighbor's \(d_a\) twice. For \(k_s=2\) the same
pair is used twice. Let \(h_a\) count the members of \(Y_a\)
with \(k_s\ge2\). Summing over \(s\) gives
\begin{equation}\label{eq:joint-cycles}
 \sum_{s:k_s\ge2}k_s w_s\le 2\sum_{a\in A}h_a d_a .
\end{equation}

For \(p=2\) we show that \(2h_a\) in \cref{eq:joint-cycles} can be replaced by \(1+h_a\). For each \(a\in A\) let \(Q_a\)
consist of \(a\) and the other neighbor at each of its \(h_a\) shared deletions. This set has at most three
members. The union of their witnesses has size at most \(2+h_a\le4\),
since each additional member shares at least one deletion with \(a\).
The gain from inserting \(Q_a\) is at most \(\Delta\). It exceeds the sum of the separate gains by at least the total weight of
the \(h_a\) shared deletions, because each of them lies in \(Y_a\) and in the witness of another member. Hence
\[
 \Delta\ge\sum_{b\in Q_a}(w_b-w(Y_b))+\sum_{s\in Y_a:k_s\ge2}w_s
       =|Q_a|\Delta-\sum_{b\in Q_a}d_b+\sum_{s\in Y_a:k_s\ge2}w_s ,
\]
and since \(|Q_a|\ge1\),
\[
 \sum_{s\in Y_a:k_s\ge2} w_s\le \sum_{b\in Q_a}d_b .
\]
We sum over \(a\). The left side becomes \(\sum_{s:k_s\ge2}k_sw_s\).
A record \(b\) belongs to \(Q_b\), and it belongs to \(Q_a\) with
\(a\ne b\) only if \(a\) is the other neighbor at one of the \(h_b\)
shared deletions of \(b\). At \(p=2\) such a deletion has exactly two
neighbors. Each \(b\) thus occurs in at most \(1+h_b\) sets \(Q_a\),
giving the claimed replacement.

For deletions shared between \(A\) and \(T\), we assign each \(s\) with \(k_s=1\) and \(t_s>0\) to one \(o\in T\) with
\(s\in Y_o\). If \(a\) is its
unique neighbor in \(A\), inserting \(o,a\) together and deleting
\(Y_o\cup Y_a\) saves at least \(w_s\). Consequently
\[
 g_o\ge w_o-w(Y_o)+\Delta-d_a+w_s,\qquad w_s\le E_o+d_a .
\]
The second inequality rearranges the first and drops \(\Delta\ge0\).
The deletion set has at most \(2p-1\) members, since the witnesses share
\(s\), and the move has one new record and one partner.
At most \(p\) deletions are assigned to each \(o\), because they lie in
\(Y_o\). Let \(m_a\) count
these shared deletions in \(Y_a\). Summing over the assigned deletions,
it follows that
\[
 \sum_{s:k_s=1,\,t_s>0}w_s\le p\sum_{o\in T} E_o+\sum_{a\in A}m_a d_a .
\]
Finally, each \(s\) with \(k_s=1\) and \(t_s=0\) contributes at least \(w_s\) to \(U\), since \(p\ge2\).
Combining the three cases yields
\[
 \sum_a w(Y_a)=\sum_s k_s w_s
 \le (1+1/\lambda)D+p\sum_{o\in T}E_o+U .
\]
Here the coefficient of \(d_a\) is \(2h_a+m_a\) for \(p\ge3\) and \(1+h_a+m_a\) for \(p=2\). Since the two counts
concern disjoint parts of \(Y_a\), we have \(h_a+m_a\le p\), and the coefficient is at most \(2p=1+1/\lambda\) for \(p\ge3\) and at most
\(3=1+1/\lambda\) for \(p=2\).

By \cref{eq:joint-slack}, \(w(A)=\sum_a w(Y_a)-D+|A|\Delta\), and therefore
\(w(A)-|A|\Delta\le D/\lambda+p\sum_{o\in T}E_o+U\). We multiply by \(\lambda\) and use \(p\lambda\le1\),
\(\lambda\le1\), and \(E_o,U\ge0\) to obtain
\begin{equation}\label{eq:joint-lower}
 D+\sum_{o\in T}E_o+U\ge\lambda(w(A)-|A|\Delta).
\end{equation}
It remains to expand the gains on \(T\). By \cref{eq:joint-slack},
\(\sum_{o\in T}g_o=w(T)-\sum_s t_s w_s+\sum_{o\in T} E_o\).
We substitute \(w(T)=W-w(A)-w(C)\) and
\[
 \sum_s t_s w_s=p(w(S)-w(C))-U-\sum_a w(Y_a),
\]
where the second identity is the definition of \(U\) together with \(\sum_sk_sw_s=\sum_aw(Y_a)\). Since
\(\sum_aw(Y_a)-w(A)=D-|A|\Delta\), this gives
\[
 \sum_{o\in T} g_o
 = W-p\,w(S)+(p-1)w(C)+D+\sum_{o\in T}E_o+U-|A|\Delta .
\]
By \cref{eq:joint-lower}, the right side is at least
\(W-p\,w(S)+(p-1)w(C)+\lambda w(A)-(1+\lambda)|A|\Delta\). Since \((p-1)w(C)\ge\lambda w(C)\) and \(Z=w(A)+w(C)\), this proves
\cref{eq:joint-charge}.
\end{proof}

\subsubsection{Progress in a slot}

The next lemma converts the gains of the possible arrivals into the expected progress of one slot. Let \(G\) be the increase
in the weight of the solution and \(L\) the increase in \(Z\) during the slot. If the arrival belongs to \(O\) and enters the
solution, \(L\) counts its full weight even when the move also deletes records. We write \(\E_j\) for the expectation conditional on the
winning moves before the slot.

\begin{lemma}[Progress in one slot]\label[lemma]{lem:joint-progress}
In every slot,
\begin{equation}\label{eq:joint-progress}
 \min\{\E_j G,\E_j L\}
 \ge u\bigl(W-p\,w(S)+\lambda Z\bigr)-2ru\,\E_j G .
\end{equation}
\end{lemma}
\begin{proof}
For \(o\in T\) let \(G_{-o}\) be the best gain among all moves that do not use \(o\) as a new arrival. Then \(\Delta\le G_{-o}\le G\), and \(G_{-o}\) depends only on the labels of the other records.

Suppose that \(o\) arrives and \(g_o>G_{-o}\). Then its move wins, which can happen for at most one \(o\), and
\(G=g_o\ge g_o-G_{-o}\). Since \(o\) enters the pool, \(L\ge w_o\). If we drop \(o\) from the winning move and keep its
deletions, the result is a feasible move on the pool by down-closure. Its gain is \(g_o-w_o\le\Delta\), and hence
\(L\ge g_o-\Delta\ge g_o-G_{-o}\). In all other cases \(G\ge0\) and \(L\ge0\). Both increases are therefore at least \(g_o-G_{-o}\) whenever \(o\) wins, and they are never negative.

By \cref{lem:history}, \(o\) arrives with conditional probability at least \(u\), independently of the other records. We apply \cref{lem:best-move} with \(\tau=1\) and \(H_{-o}=G_{-o}\), first with \(\Gamma=G\) and then with \(\Gamma=L\). This gives
\[
 \min\{\E_j G,\E_j L\}
 \ge u\left(\sum_{o\in T}g_o-|T|\E_jG\right).
\]
We insert \cref{eq:joint-charge} and
use \(\Delta\le\E_jG\) and \((1+\lambda)|A|+|T|\le2r\), which gives \cref{eq:joint-progress}.
\end{proof}

Both increases have the same lower bound. We can therefore combine them with weights that depend on the slot, chosen so that the coefficient
of the starting solution vanishes at the end.

\begin{proof}[Proof of \cref{thm:structured}(ii)]
Let \(F_j\) and \(Z_j\) be the expected solution weight and the expected weight of the optimal records in the pool after \(j\)
slots. For \(a,b\ge0\) let \(c=a+b\). By \cref{eq:joint-progress}, both \(F_j-F_{j-1}\) and \(Z_j-Z_{j-1}\) are at least the
expectation of its right side. Combining them with weights \(a\) and \(b\) gives
\begin{equation}\label{eq:joint-recursion}
 \begin{aligned}
 aF_j+bZ_j\ge{}&(a-puc)F_{j-1}+(b+\lambda uc)Z_{j-1}\\
              &+ucW-2ruc(F_j-F_{j-1}).
 \end{aligned}
\end{equation}
We choose the weights by the recursion \(a_0=1\), \(b_0=0\), \(c_i=a_i+b_i\), \(a_{i+1}=a_i-pu c_i\), and
\(b_{i+1}=b_i+\lambda u c_i\). Adding the two updates gives \(c_{i+1}=(1-(p-\lambda)u)c_i\), and hence
\(u\sum_{j<i}c_j=(1-c_i)/(p-\lambda)\). Since \(a_i=1-pu\sum_{j<i}c_j\) and \(b_i=\lambda u\sum_{j<i}c_j\), we obtain
\begin{equation}\label{eq:joint-weights}
 c_i=(1-(p-\lambda)u)^i,\qquad
 a_i=\frac{pc_i-\lambda}{p-\lambda},\qquad
 b_i=\frac{\lambda(1-c_i)}{p-\lambda}.
\end{equation}
In particular \(0\le c_i\le1\).
We next show that \(a_k\le0\) for some \(k\le m\), and we take the first such \(k\). By \cref{eq:joint-weights} it suffices that
\(c_m<\lambda/p\), and since \(c_m\le e^{-(p-\lambda)}\), it suffices that \(p-\lambda>\log(p/\lambda)\).
For \(p=2\) this is \(3/2>\log4\). For \(p\ge3\) the function \(x-1/(2x-1)-\log(x(2x-1))\) equals \(14/5-\log15>0.09\) at
\(x=3\), and it is increasing for \(x\ge3\) because its derivative exceeds \(1-1/x-2/(2x-1)>0\).

We apply \cref{eq:joint-recursion} backwards from slot \(k\) to slot one, with \((a,b)=(a_i,b_i)\) for slot \(k-i\). For \(i=0\) it
bounds \(F_k\) in terms of \(a_1F_{k-1}+b_1Z_{k-1}\) and the gain and error terms of slot \(k\). By induction, after \(i\) applications
\[
 F_k\ge a_iF_{k-i}+b_iZ_{k-i}
   +\sum_{h<i}\Bigl(uc_hW-2ruc_h(F_{k-h}-F_{k-h-1})\Bigr).
\]
The step from \(i\) to \(i+1\) requires \(a_i,b_i\ge0\), which holds for \(i<k\) by the choice of \(k\). For \(i=k\) the terms with
\(F_0\) and \(Z_0\) vanish because both sets start empty. Since \(F_j\) is nondecreasing and \(0\le c_h\le1\), the total error is
at most \(2ru\sum_h(F_{k-h}-F_{k-h-1})=2ru F_k\). Moreover \(u\sum_{i<k}c_i=(1-a_k)/p\ge1/p\). Thus
\[
 (1+2ru)F_k\ge\frac{1-a_k}{p}W\ge W/p .
\]
The algorithm does not need to know \(k\), since \(F_m\ge F_k\).

For the precision, let \(\tau=\min\{1,\varepsilon\}\) and \(m=\lceil 4pr/\tau\rceil\). The factor with exact labels is
at most \(p+\tau/2\). As in \cref{lem:historical-storage}, the algorithm generates the multinomial counts by \(n\)
independent rounded categorical draws with \(m\) counters.
Rounding each probability to within \(\gamma/(nm)\) with
\(\gamma=\tau/(8(p+1)^2)\) gives a coupling failure probability at most
\(\gamma\). This adds at most
\(\gamma(p+\tau/2)^2/(1-\gamma(p+\tau/2))<\tau/2\) to the factor.
Each slot stores at most one additional record. The slot counts,
solution, pool, current trial, and best move use \(O(m+r)\) words.
Let \(b=2,d=2p-1\) for \(p\ge3\), and \(b=3,d=4\) for \(p=2\).
For each fresh record there are at most \(m+1\) choices for an optional partner. In each slot there are at most
\((m+1)^b\) lists of old insertions, where shorter lists are padded with empty positions. The number of feasibility tests is therefore at most
\[
 \bigl(n(m+1)+m(m+1)^b\bigr)(r+1)^d .
\]
Every queried record has already arrived.
\end{proof}

\subsection{Linear and monotone objectives by exchanges with prices}\label{sec:smoothed}
For a submodular objective, the loss from deleting several records can exceed the sum of the losses from deleting them
separately. For example, two records that cover the same unit have zero individual deletion loss and joint loss one. If the unit is assigned
to the first of the two records, its value is counted exactly once when both leave. This subsection bounds deletion losses in this way.
It also assigns part of the gain of an exchange to the entering record as a \emph{price}. A later exchange that removes this record must
compensate for the price, and this accelerates the growth of the solution value over the slots.

For an ordered set \(S=(s_1,\ldots,s_k)\), let \(S_{<i}=\{s_1,\ldots,s_{i-1}\}\)
and \(w_{s_i}=f(s_i\mid S_{<i})\). These numbers sum to
\(f(S)-f(\varnothing)\). They bound the loss of an arbitrary group of deletions. If we remove \(Y\subseteq S\) and list the remaining records in their original order, each of them has a subset of its former predecessors, so its marginal can only increase. It follows that
\begin{equation}\label{eq:deletion-loss}
 f(S\minus Y)\ge f(\varnothing)+\sum_{s\in S\minus Y}w_s,
 \qquad f(S)-f(S\minus Y)\le\sum_{s\in Y}w_s .
\end{equation}
This bound uses only the original prefixes. If each record were evaluated against all other records, both copies in the
example would receive weight zero.

\subsubsection{The exchange rule}
Fix \(p\ge2\), and let \(c=p+1\) and \(\ell=p/c\). The rule has a parameter \(K\) that limits the prices. It satisfies
\(1\le K\le K_p\), where \(K_p\) is the solution of
\[
 \ell^2(K_p\log K_p-K_p+1)=1,\qquad K_p>1 .
\]
The function \(K\log K-K+1\) is strictly increasing for \(K>1\), since its derivative is \(\log K\). Its value at the root is
\((c/p)^2\in(1,9/4]\). At \(K=2\) it is \(2\log2-1<1\), and at \(K=4\) it is \(4\log4-3>9/4\). Hence
\(2<K_p<4\) for every \(p\ge2\).
We use \(m\ge10c\) slots of probability \(u=q/m\) each, where \(0\le q\le1\) is the length of the interval. Let \(i\) be the number of slots that remain. The analysis gives the current value of the solution the weight \(a_i\). An optimal record that enters receives an additional credit \(b_i\) per unit of its score, so its gain counts with weight \(t_i=a_i+b_i\). These coefficients are
\begin{equation}\label{eq:price-discrete}
 a_0=1,\qquad
 b_i=\ell(\min\{1,K a_i\}-a_i),\qquad
 t_i=a_i+b_i,\qquad a_{i+1}=a_i-cu t_i .
\end{equation}
The coefficients satisfy \(a_i,t_i>0\), \(b_i\ge0\), and \(a_i\le t_i\le K a_i\). To prove this by induction, suppose
\(0<a_i\le1\). Then \(\min\{1,Ka_i\}\ge a_i\) gives \(b_i\ge0\), and
\(t_i=(1-\ell)a_i+\ell\min\{1,Ka_i\}\le Ka_i\). Consequently
\(a_{i+1}\ge(1-cuK)a_i\), which is positive because \(cu\le1/10\) and
\(K<4\), and \(a_{i+1}\le a_i\). Moreover \(t_i\le1\) since
\(t_i\le (1-\ell)a_i+\ell\).

The initial solution is ordered so that every ordered marginal is nonnegative, which holds for our seeds. During the
algorithm, the remaining records keep their order and each entering record is appended. Write \(w_s=f(s\mid S_{<s})\) in the current
solution \(S\).
A record inserted when \(j\) slots remain after its insertion receives the number \(z_s\) equal to its winning score
below. At a later slot, with \(i<j\) slots remaining after it, let
\begin{equation}\label{eq:price}
 B_{ji}=\ell[\min\{1,K a_j\}-a_i]_+,\qquad h_s=B_{ji}/a_i .
\end{equation}
The price of deleting \(s\) is \(h_sz_s\). For initial records we use \(z_s=h_s=0\) until \cref{sec:hybrid}, where they receive initial credits. The score of an
available record \(e\notin S\) is the maximum of zero and the quantities
\begin{equation}\label{eq:price-score}
 f(e\mid S\minus Y)-\sum_{s\in Y}(w_s+h_s z_s)
\end{equation}
over \(Y\subseteq S\) with \(|Y|\le p\) and \((S\minus Y)+e\) feasible.
For \(e\in S\) the score is zero. The largest positive score wins, with ties broken by a fixed order, and the solution does not
change if all scores vanish. The rule for which records are available depends on the objective and is given below.

The ordered marginal of every remaining record can only increase, because deletions
remove predecessors and new records are appended at the end. The marginal of the entering record is at least its score, so \(0\le z_s\le w_s\) throughout.
A record that leaves and returns receives the score of its new insertion.
Let \(G\) be the actual increase of the value and \(g\) the winning score, attained by \(e\) and \(Y\). Then
\[
 G=f(e\mid S\minus Y)-\bigl(f(S)-f(S\minus Y)\bigr)
  \ge f(e\mid S\minus Y)-\sum_{s\in Y}w_s ,
\]
by \cref{eq:deletion-loss}. The right side is \(g\) plus the prices, so
\begin{equation}\label{eq:price-gain}
 G\ge g+\sum_{s\in Y}h_s z_s .
\end{equation}
The algorithm evaluates only feasible sets.

\subsubsection{Progress in one slot}
Fix an optimum \(O\) of value \(W>0\). For a record inserted when \(j\) slots remain, we extend \cref{eq:price} to \(i=j\), so
that \(B_{jj}=b_j\), and define
\begin{equation}\label{eq:price-C}
 C_{ji}=\ell\sum_{k=0}^{i-1}(a_k-a_{k+1})\, B_{jk}/a_k
 \qquad(0\le i\le j).
\end{equation}
The coefficients \(B_{ji}\) and \(C_{ji}\) are zero for initial records. The number \(B_{ji}z_s\) is the credit that remains for an optimal
record \(s\) in the solution, and \(C_{ji}z_s\) bounds the prices that a nonoptimal record can still cause. The next lemma bounds the scores of the
optimal records and shows that every insertion can pay for its later charges.

\begin{lemma}[Scores and prices]\label[lemma]{lem:price-bounds}
Let \(g_o\) be the score of \(o\in O\) when it is available, whether or not it arrives.
\begin{enumerate}[label=(\roman*)]
\item In every slot,
\begin{equation}\label{eq:price-charge}
 \sum_{o\in O} g_o\ge f(O\cup S)-c f(S)
    +p\sum_{s\in S\cap O}z_s-p\sum_{s\in S\minus O}h_s z_s .
\end{equation}
\item For \(0\le i\le j\),
\begin{equation}\label{eq:price-integral}
 C_{ji}\le C_{jj}
 \le\ell^2\int_{a_j}^{K a_j}\frac{K a_j-x}{x}\,dx
 =\ell^2 a_j(K\log K-K+1)\le a_j .
\end{equation}
\end{enumerate}
\end{lemma}
\begin{proof}
\emph{Part (i).} The witnesses in \cref{eq:exchange} delete no record of \(S\cap O\). Order \(O\minus S\) arbitrarily.
By submodularity, the marginal of \(o\) on \(S\minus Y_o\) is at least its marginal on \(S\) together with the preceding records of
\(O\minus S\), and these marginals telescope. Hence
\[
 \sum_{o\in O\minus S}f(o\mid S\minus Y_o)\ge f(O\cup S)-f(S).
\]
Records of \(O\cap S\) have score zero, and each other \(g_o\) is at least the quantity in \cref{eq:price-score} for \(Y=Y_o\).
Each record of \(S\minus O\) is deleted for at most \(p\) of the records \(o\). Since the ordered marginals sum to
\(f(S)-f(\varnothing)\), the total deletion charge is at most
\[
 p\sum_{s\in S\minus O}(w_s+h_s z_s)
 = p\bigl(f(S)-f(\varnothing)\bigr)
   -p\sum_{s\in S\cap O}w_s + p\sum_{s\in S\minus O}h_s z_s .
\]
We subtract this from the bound on the marginals, drop the nonnegative term \(pf(\varnothing)\), and replace \(w_s\) by the
smaller \(z_s\) on the common records. This gives \cref{eq:price-charge}.

\emph{Part (ii).} The first inequality holds because all terms in \cref{eq:price-C} are nonnegative. For the second, consider
the term with index \(k<j\). The \(a_k\) decrease in \(k\), so \(a_k\ge a_{k+1}\ge a_j\). Since
\(\min\{1,Ka_j\}\le Ka_j\) and \(x\mapsto[K a_j-x]_+/x\) is nonincreasing,
\[
 (a_k-a_{k+1})\frac{[\min\{1,Ka_j\}-a_k]_+}{a_k}
 \le\int_{a_{k+1}}^{a_k}\frac{[Ka_j-x]_+}x\,dx .
\]
The intervals \([a_{k+1},a_k]\) are disjoint and lie above \(a_j\), and the integrand vanishes above \(K a_j\). Summing over \(k\) gives the
integral in \cref{eq:price-integral}, whose antiderivative is \(K a_j\log x-x\). The last inequality is the choice of \(K_p\).
\end{proof}

We now define a potential that includes the credits and the future prices.
Let \(j(s)\) be the number of slots left immediately after the most
recent insertion of \(s\). With \(i\) slots left, define
\begin{equation}\label{eq:price-potential}
 V_i(S)=a_i f(S)+\sum_{s\in S\cap O}B_{j(s),i}z_s
                     -\sum_{s\in S\minus O}C_{j(s),i}z_s .
\end{equation}
In particular \(V_0(S)=f(S)\). The next lemma bounds the expected increase of the potential in one slot. We call the information that
determines all scores the history, and we assume that conditional on the history the availability indicators are independent and
each optimal record outside the solution is available with probability at least \(u\). The initializations below satisfy this assumption.

\begin{lemma}[Increase of the potential]\label[lemma]{lem:price-step}
For input \(S\), output \(S'\), and \(i\) slots left after the move,
let \(\E_i\) denote the conditional expectation given the history before the slot.
Then
\[
 \E_i V_i(S')\ge V_{i+1}(S)+u t_i f(O\cup S)-ru\,\E_i G .
\]
\end{lemma}
\begin{proof}
We first hold the coefficients fixed at index \(i\). Suppose that a move with score \(g>0\), entering record \(e\), and deletion set \(Y\) is made.
The change of the potential is
\[
 a_iG-\sum_{s\in Y\cap O}B_{j(s),i}z_s+\sum_{s\in Y\setminus O}C_{j(s),i}z_s
 +\begin{cases}b_ig&e\in O,\\-C_{ii}g&e\notin O,\end{cases}
\]
because the entering record receives \(z_e=g\) and insertion index \(i\).
By \cref{eq:price-gain}, deleting an optimal record loses at most
\(B_{j(s),i}z_s=a_i h_s z_s\) from the extra sum, exactly covered
by the additional gain. Removing a nonoptimal record drops a
nonpositive term. If the winner is optimal the new score contributes
\((a_i+b_i)g=t_i g\). Otherwise its contribution is at least
\((a_i-C_{ii})g\ge0\) by \cref{eq:price-integral}.

The potential at fixed coefficients thus grows by at least \(t_ig_o\) if a record \(o\in O\) wins, and it never decreases. We apply \cref{lem:best-move} to the records of \(O\minus S\) with \(\tau=t_i\le1\), where \(\Gamma\) is this increase and \(G\) is at least the winning score. The records of \(O\cap S\) have score zero, so the sum of the scores extends to \(O\). As \(|O\minus S|\le r\), we obtain
\[
 \E_i[V_i(S')-V_i(S)]\ge u t_i\sum_{o\in O}g_o-ru\,\E_iG .
\]
For a record of \(S\) inserted at \(j\ge i+1\), the changes of the coefficients satisfy
\[
 B_{j,i+1}-B_{ji}\le\ell(a_i-a_{i+1})=pu t_i,\qquad
 C_{j,i+1}-C_{ji}=pu t_i B_{ji}/a_i .
\]
For the first inequality, replacing \(a_i\) by \(a_{i+1}\) increases the positive part in \(B_{ji}\) by at most
\(a_i-a_{i+1}=cu t_i\). For the equality, only the summand with \(k=i\) in \cref{eq:price-C} is new. Since \(C\) enters
\cref{eq:price-potential} with a minus sign, the two relations give
\[
 \begin{aligned}
 V_{i+1}(S)-V_i(S)
 \le u t_i\left(-cf(S)+p\sum_{s\in S\cap O}z_s
                    -p\sum_{s\in S\minus O}h_s z_s\right).
 \end{aligned}
\]
By \cref{eq:price-charge}, the right side is at most \(ut_i\bigl(\sum_{o\in O}g_o-f(O\cup S)\bigr)\). Adding this inequality to the
bound on the expected increase and canceling \(ut_i\sum_{o\in O}g_o\) proves the claim.
\end{proof}

\subsubsection{The value after an interval of given length}

Summing over the slots leaves two coefficients, one for the initial value and one for the contribution of the optimum. In the limit of short slots, both are
functions of the length \(q\) of the interval. Let
\begin{equation}\label{eq:tail-weights}
\begin{aligned}
 s_0&=\log\frac{c}{p+1/K},\\
 a(s)&=\begin{cases}
 ce^{-s}-p,&s\le s_0,\\
 K^{-1} e^{-(1+pK)(s-s_0)},&s>s_0,
 \end{cases}\\
 b(s)&=e^{-s}\left(\min\{s,s_0\}
              +\frac{1-e^{-pK[s-s_0]_+}}{pK}\right).
\end{aligned}
\end{equation}
The function \(a\) is the limit of the coefficients \(a_i\) in \cref{eq:price-discrete}, and \(b(q)\) is the coefficient of the
optimum over the entire interval, which differs from the coefficient \(b_i\) of a single slot. With
\begin{equation}\label{eq:T-map}
 T(x)=x+\ell(\min\{1,Kx\}-x),
\end{equation}
these functions satisfy
\begin{equation}\label{eq:tail-integrals}
 a(0)=1,\quad a'(s)=-cT(a(s)),\quad
 b(q)=\int_0^q T(a(s)) e^{s-q}\,ds,\quad
 \int_0^q T(a(s))\,ds=\frac{1-a(q)}{c}.
\end{equation}
We verify the differential equation. Both branches give \(a(s_0)=1/K\). For \(a\ge1/K\) we have \(cT(a)=a+p\), and the first branch satisfies
\((a+p)'=-(a+p)\). For \(a\le1/K\) we have \(cT(a)=(1+pK)a\), and the second branch satisfies \(a'=-(1+pK)a\). The last identity follows by
integrating \(-a'/c\). For \(b\), the integrand \(e^sT(a(s))\) equals one up to \(s_0\), because there
\(T(a)=(a+p)/c=e^{-s}\). After \(s_0\) it is proportional to \(e^{-pKs}\), and it equals \(e^{-pK(s-s_0)}\) by continuity. Integrating
the two pieces gives the formula for \(b\).
At the end of an interval, the initial value has been reduced by the factor \(a(q)\), and the optimum has contributed the complementary share. The error decreases like \(1/m\).

\begin{lemma}[Value after an interval]\label[lemma]{lem:tail-value}
Suppose that the initial solution has expected value at least \(vW\), and that conditional on the history every optimal
record outside the current solution is available with probability at least \(u\). For NS suppose also that every record belongs to the initial solution with probability at most \(\pi\), and that a record that is not in the initial solution and has not yet won is available with probability exactly \(u\). After \(m\) slots of total length \(q\), the expected value of the solution divided by
\(W\) is at least
\begin{equation}\label{eq:tail-value}
 a(q)v+
 \begin{cases}
 (1-a(q))/c&\text{for MS},\\
 (1-\pi)b(q)&\text{for NS}
 \end{cases}
 \quad-\frac{r+20c^2}{m}.
\end{equation}
\end{lemma}
\begin{proof}
Let \(S^{(i)}\) be the solution with \(i\) slots left, so that \(S^{(m)}\) is the initial and
\(S^{(0)}\) the final solution. We take expectations in \cref{lem:price-step} and sum over \(i=m-1,\ldots,0\) to obtain
\[
 \E V_0(S^{(0)})\ge\E V_m(S^{(m)})
   +u\sum_{i=0}^{m-1}t_i\,\E f(O\cup S^{(i+1)})-ru\sum_i\E G .
\]
Here \(V_0=f\), since \(a_0=1\), \(B_{j0}=\ell[\min\{1,Ka_j\}-1]_+=0\), and \(C_{j0}\) is an empty sum. Moreover
\(V_m(S^{(m)})=a_mf(S^{(m)})\), because the initial records have zero credits. The increases sum to at most \(W\), and
\(ru\le r/m\).

For MS, \(f(O\cup S)\ge W\), and the main sum is at least \(u\sum_it_iW=(1-a_m)W/c\). For NS, the probability that a record has entered the solution
by the end of slot \(j\), including the initialization, is at most \(1-(1-\pi)(1-u)^j\). \Cref{lem:randomset}, applied to
\(D\mapsto f(O\cup D)\), shows that the expected union value at the start of slot \(j+1\) is at least \((1-\pi)(1-u)^jW\). The
main sum is therefore at least
\begin{equation}\label{eq:tail-sum}
 (1-\pi)W\,u\sum_{i=0}^{m-1}t_i(1-u)^{m-i-1}.
\end{equation}

To bound the discretization error, we use that \(T\) is increasing, is at most one on \([0,1]\), and has slopes at most four. For \(m\ge10c\) the map \(x\mapsto x-cuT(x)\)
is increasing and nonexpansive. Integrating the differential equation over one step gives a local error of at most \(2c^2u^2\),
since \(|a'|\le c\). Hence \(|a_i-a(iu)|\le2c^2/m\), which gives the claim for MS. Moreover \(|(1-u)^{m-i-1}-e^{iu-q}|\le2/m\) by the
logarithm series. Replacing \(t_i\) and the powers in \cref{eq:tail-sum} by \(T(a(iu))\) and \(e^{iu-q}\) costs at most \((8c^2+2)/m\). The
integrand of \(b(q)\) in \cref{eq:tail-integrals} has derivative at most \(4c+1\) in absolute value on each piece, so the left endpoint sum costs
at most a further \((4c+1)/m\). The errors sum to at most \((r+20c^2)/m\).
\end{proof}

\subsubsection{Monotone and linear objectives}\label{sec:whole-pass}

For monotone objectives, one interval that covers the whole pass is enough. The resulting factors are values of one function. For
\(c\ge2\) and \(K>1\) let
\begin{equation}\label{eq:whole-factor}
 s(c,K)=\log\frac{c}{c-1+1/K},\quad
 A(c,K)=\frac{c}{1-K^{-1}\exp\bigl(-(1+(c-1)K)(1-s(c,K))\bigr)} .
\end{equation}
Let \(K_p^{\rm L}>1\) be the root of \(K\log K-K+1=p/(p-1)\). As for \(K_p\), the right side lies in \([1,9/4]\), so
\(2<K_p^{\rm L}<4\). We define \(L_p=A(p,K_p^{\rm L})\) and \(A_p=A(p+1,K_p)\). Both are slightly above their first argument. For \(c\ge2\) and \(K>1\) we have
\begin{equation}\label{eq:whole-excess}
 c<A(c,K)<\frac c{1-e^{-c}} .
\end{equation}
To prove this, let \(a\) be the function in \cref{eq:tail-weights} and \(T\) the function in \cref{eq:T-map}, with \(p=c-1\) and \(\ell=(c-1)/c\). Then \(s(c,K)=s_0<\log2\), because \(c-1\ge c/2\), so the second branch of \cref{eq:tail-weights} gives \(A(c,K)=c/(1-a(1))\). Since \(K>1\), we have \(T(x)>x\) for \(0<x<1\). The equation \(a'=-cT(a)\) in \cref{eq:tail-integrals} therefore yields
\[
 \frac{d}{ds}\bigl(e^{cs}a(s)\bigr)=c\,e^{cs}\bigl(a(s)-T(a(s))\bigr)<0\qquad(0<s\le1).
\]
As \(a(0)=1\), it follows that \(0<a(1)<e^{-c}\), which proves \cref{eq:whole-excess}.

The algorithm uses \(m\) slots of probability \(1/m\) and starts at
\(\varnothing\). In each slot it compares all arrivals and all previous winners that are currently outside the solution, using the scores
in \cref{eq:price-score}. A previous winner remains available after its deletion. For a linear objective the same algorithm runs with \(c\) and
\(\ell\) replaced by
\[
 c'=p,\qquad \ell'=\frac{p-1}p,
\]
in \cref{eq:price-discrete,eq:price}, and with \(K=K_p^{\rm L}\).

\begin{lemma}[Whole pass]\label[lemma]{lem:whole-pass}
The outputs of these algorithms satisfy
\begin{equation}\label{eq:whole-pass}
 \frac{\E f(S_{\rm out})}W
 \ge \frac1{A_p}-\frac{r+20(p+1)^2}{m}\quad\text{for MS},\qquad
 \frac{\E f(S_{\rm out})}W
 \ge \frac1{L_p}-\frac{r+20p^2}{m}\quad\text{for L}.
\end{equation}
\end{lemma}
\begin{proof}
For monotone objectives, \cref{lem:history} shows that each optimal record outside the solution is available with conditional probability at least \(1/m\). \Cref{lem:tail-value} with \(K=K_p\), \(q=1\), and \(v=0\) gives the fraction
\((1-a(1))/(p+1)-(r+20(p+1)^2)/m\). Since \(s_0=s(p+1,K_p)<1\), the value \(a(1)\) is given by the second branch of
\cref{eq:tail-weights}, and \((1-a(1))/(p+1)=1/A_p\) by \cref{eq:whole-factor}.

For linear objectives, let \(a_i,b_i,t_i,B_{ji}\) denote the coefficients for \(c'\) and \(\ell'\). Only the
records of \(O\setminus S\) need to enter, and their total weight is \(W-f(O\cap S)\). The deletion charge is at most
\(p(f(S)-f(O\cap S))+p\sum_{s\in S\setminus O}h_s z_s\). Subtracting this charge and using \(z_s\le w_s\) on the common records gives
\begin{equation}\label{eq:linear-charge}
\begin{aligned}
 \sum_{o\in O} g_o&\ge
 W-p f(S)+(p-1)f(O\cap S)-p\sum_{s\in S\setminus O}h_sz_s\\
 &\ge W-c'f(S)
       +(p-1)\sum_{s\in S\cap O}z_s
       -p\sum_{s\in S\setminus O}h_s z_s ,
\end{aligned}
\end{equation}
which replaces \cref{eq:price-charge}. The two sums now have different coefficients. In place of \cref{eq:price-C} we use
\[
 C_{ji}=\sum_{k=0}^{i-1}(a_k-a_{k+1}) B_{jk}/a_k ,
\]
where the factor in front of the sum is one. The integral in \cref{eq:price-integral} and the choice of \(K_p^{\rm L}\) give
\[
 C_{jj}\le\ell' a_j(K\log K-K+1)=a_j .
\]
In the proof of \cref{lem:price-step}, the change of the potential at fixed coefficients and the bound on its expected increase therefore remain valid. For the change of the coefficients, \(a_i-a_{i+1}=c'ut_i=put_i\) gives
\[
 B_{j,i+1}-B_{ji}\le\ell' c' u t_i=(p-1)u t_i,\qquad
 C_{j,i+1}-C_{ji}=(a_i-a_{i+1})B_{ji}/a_i=pu t_i B_{ji}/a_i ,
\]
and hence
\[
 V_{i+1}(S)-V_i(S)\le ut_i\Bigl(-c'f(S)+(p-1)\sum_{s\in S\cap O}z_s
                      -p\sum_{s\in S\setminus O}h_sz_s\Bigr).
\]
By \cref{eq:linear-charge} the right side is at most \(ut_i(\sum_{o\in O}g_o-W)\). As in \cref{lem:price-step}, the expected increase of the potential in
one slot is at least \(ut_i W-ru\,\E_i G\). Summing over the slots gives \((1-a_m)W/c'-rW/m\), since \(c'ut_i=a_i-a_{i+1}\).

In the limit the coefficients satisfy \(a'=-a-(p-1)\min\{1,Ka\}\) and \(a(0)=1\). Up to time \(s(p,K)\) the solution is
\(pe^{-s}-(p-1)\), and thereafter it is \(K^{-1}\exp(-(1+(p-1)K)(s-s(p,K)))\). The discretization estimates in the proof of
\cref{lem:tail-value} apply with \(c'\) because \(K<4\). This gives the fraction \(1/L_p-(r+20p^2)/m\).
\end{proof}

\subsection{Nonmonotone objectives by two exchange intervals}\label{sec:hybrid}

For NS the value of the union with the optimum can decrease during the pass, so a single interval no longer suffices. We
combine two processes that use different suffixes of the stream. The first starts with a seed built from the sample alone, and the
second starts with one of several later seeds, which use records stored by earlier filters. The more often such a record is offered,
the more likely it is to belong to a seed and to reduce the value of the union with the optimum. We therefore give each offer a random discount, which allows a
smaller offer probability. A larger discount makes the record less likely to win. If the record does win, it receives more credit
in the exchange interval.

\subsubsection{Discounted seeds and initial credit}

Let \(g(h)=h\log h-h+1\) in this subsection. We choose \(e\le K\le K_p\), \(1\le h\le e\), and an integer \(p\le M\le2p\), where
\(e\) denotes the base of the natural logarithm when it is used as a numerical constant. The \(M\) seeds that follow the
sample seed use the same distribution of discounts. For any positive integer \(N\) let
\[
 h_j=1+\frac{j}{N}(h-1),\qquad
 u_j=\ell g(h_j)\quad(0\le j\le N),\qquad u_{N+1}=1 .
\]
The discounts \(u_j\) start at zero and satisfy \(u_j\le\ell<1\) for \(j\le N\), since \(g'(h)=\log h\ge0\), \(g(1)=0\), and
\(g(e)=1\). Define masses \(P_j\) and an offer rate \(\mu\) by
\begin{equation}\label{eq:credit-rate}
 P_j=\left(1-\sum_{k<j}P_k\right)
       \frac{u_{j+1}-u_j}{p h_j+u_{j+1}},\qquad
 \mu=\sum_{j=0}^N P_j,\qquad \beta=1-\mu .
\end{equation}
Each mass is nonnegative and does not exceed the remaining mass, because
\(0\le u_{j+1}-u_j\le u_{j+1}\le ph_j+u_{j+1}\).

When a stored record is offered, its index \(j\) is drawn with probability \(P_j/\mu\), independently for each offer. It then
competes at every position of this seed with score \((1-u_j)m'\), where \(m'\) is its current marginal. A fresh sample record
competes at its full marginal, which corresponds to index zero. Each position selects a maximum positive score, and the winning
scores are rounded to form the thresholds as in \cref{eq:epoch-rounding}. Later arrivals are tested against these thresholds at
their full marginals. The storage bound of \cref{lem:historical-storage} still holds, because the winning score dominates every
fresh sample marginal and the number of distinct thresholds is unchanged.

These masses are chosen so that they pay for any excess \(x\) over a threshold, and a record that was missed until the end is paid for exactly.

\begin{lemma}[Balance of the discounts]\label[lemma]{lem:mark-balance}
For \(0\le x\le1\),
\begin{equation}\label{eq:mark-balance}
 \sum_{j:u_j<x}(p h_j+x)P_j\ \ge\ x ,
\end{equation}
with equality at \(x=1\). Moreover \(1/(pe+1)\le\mu\le1/c\).
\end{lemma}
\begin{proof}
We first show by induction on \(j\) that equality holds at \(x=u_{j+1}\), where the sum includes the indices up to \(j\). At \(x=0\) both sides vanish.
Suppose that the sum over the indices below \(j\) equals \(u_j\) at \(x=u_j\). Increasing \(x\) to \(u_{j+1}\) adds
\((u_{j+1}-u_j)\sum_{k<j}P_k\) to these terms. By \cref{eq:credit-rate}, the term of index \(j\) is
\((ph_j+u_{j+1})P_j=(u_{j+1}-u_j)(1-\sum_{k<j}P_k)\). The total is
\[
 u_j+(u_{j+1}-u_j)\sum_{k<j}P_k+(u_{j+1}-u_j)\Bigl(1-\sum_{k<j}P_k\Bigr)
 =u_{j+1}.
\]
If \(u_j=u_{j+1}\), the mass \(P_j\) is zero and nothing changes. On \((u_j,u_{j+1}]\) the left side of \cref{eq:mark-balance} has slope
\(\sum_{k\le j}P_k\le1\), while the right side has slope one. Since the two sides agree at \(u_{j+1}\), the left side is at
least the right side on the whole interval.

At \(x=1\) equality reads \(\sum_j(ph_j+1)P_j=1\). The bounds on \(\mu\) follow from \(1\le h_j\le e\).
\end{proof}

The same index determines the price of removing a record from the initial solution of the second interval. Let
\[
 L(h)=\log\frac{c}{p+1/h},\qquad
 \delta_j=\ell^2 g(h_j)=\ell u_j ,
\]
and consider an interval of length \(L(h)\le q\le1/c\). For each initial record \(s\) of index \(j\), let \(z_s\) be its actual
marginal at insertion in the seed, without the discount. We treat \(s\) as a record inserted when \(m\) slots remain, where
\(m\) is the number of slots of the interval. Until its first deletion it has the coefficients
\begin{equation}\label{eq:seed-coefficients}
 B_{mi}^{s}=\ell[h_j a_m-a_i]_+,\qquad
 C_{mi}^{s}=\ell\sum_{k=0}^{i-1}(a_k-a_{k+1}) B_{mk}^{s}/a_k ,
\end{equation}
and the price multiplier of \(s\) in \cref{eq:price-score} is \(B_{mi}^{s}/a_i\). Later insertions, including reinsertions, follow the
original rule. For a seed \(S_i\), write \(j(s)\) for the index of \(s\), and define
\begin{equation}\label{eq:credited-value}
 D_i=\sum_{s\in S_i\setminus O}u_{j(s)}z_s,\qquad
 E_i=\sum_{s\in S_i\cap O}(h_{j(s)}-1)z_s,\qquad
 V_i^* = f(S_i)+\ell(E_i-D_i).
\end{equation}

The next lemma shows that the interval starts with the credited value \(V_i^*\) in place of \(f(S_i)\).

\begin{lemma}[Value with initial credits]\label[lemma]{lem:credited-tail}
Suppose that the assumptions of \cref{lem:tail-value} for NS hold for the initial solution \(S_i\) with the coefficients
in \cref{eq:seed-coefficients}, and let \(L(h)\le q\le1/c\). Then the final value divided by \(W\) has expectation at least
\begin{equation}\label{eq:credited-tail}
 a_m\frac{\E V_i^*}{W}+(1-\pi)b(q)-\frac{r+20c^2}m ,
\end{equation}
and \(a_m\) converges to \(a(q)\) as \(m\to\infty\).
\end{lemma}
\begin{proof}
We check that \cref{lem:price-step} still applies and then compute the initial potential. Since \(h\le K\), \cref{eq:tail-weights} gives
\(a(L(h))=1/h\), and hence \(a(q)\le1/h\). By \cref{eq:tail-integrals}, \(a'=-cT(a)\) is nondecreasing in time, so \(a\) is convex and each step of
\cref{eq:price-discrete} follows a tangent below the solution. The step map is increasing, so \(a_m\le a(q)\le1/h\) by
induction. Therefore \(h_ja_m\le1\) and \(B_{m0}^{s}=0\), which means that the final potential is again \(f\).

The integral in \cref{eq:price-integral} with \(h_j\) in place of \(K\) gives \(C_{mm}^{s}\le\delta_j a_m\). We check the two relations that the proof of \cref{lem:price-step} uses when the number of slots left changes from \(i+1\) to \(i\). The function \(x\mapsto[h_ja_m-x]_+\) has slope at most one in absolute value, and the sum in \cref{eq:seed-coefficients} gains the term with \(k=i\). With \(a_i-a_{i+1}=cut_i\) and \(c\ell=p\) this gives
\[
 B_{m,i+1}^s-B_{mi}^s\le\ell(a_i-a_{i+1})=put_i,\qquad
 C_{m,i+1}^s-C_{mi}^s=\ell(a_i-a_{i+1})\frac{B_{mi}^s}{a_i}=put_i\frac{B_{mi}^s}{a_i} .
\]
These are the relations for records inserted during the interval. Moreover \(0\le z_s\le w_s\) until deletion, so \cref{eq:price-charge} holds with the price multipliers \(B_{mi}^s/a_i\) of the initial records. The conclusion of \cref{lem:price-step} therefore holds for this interval. At the start, a record of \(S_i\cap O\) contributes \(B^s_{mm}z_s=\ell(h_j-1)a_mz_s\) to the potential, and one
of \(S_i\setminus O\) contributes at least \(-\delta_ja_mz_s=-\ell u_ja_mz_s\). Adding \(a_mf(S_i)\) shows that the initial
potential is at least \(a_m(f(S_i)+\ell E_i-\ell D_i)=a_mV_i^*\). The rest follows from the summation in the proof of
\cref{lem:tail-value}.
\end{proof}

\subsubsection{The value of the seeds}

We take \(J=M+1\) seeds. The first \(M\) filter phases have mass \(\mu\) each, conditional on a nonsample label, and the
remaining mass \(1-M\mu\) follows the last seed. We require
\[
 L(h)\le q\le \min\{1/c,1-M\mu\}.
\]
The initial seed \(S_1\) makes no offers. For \(i>1\), the seed \(S_i\) uses the preceding seed time as the cutoff in
\cref{eq:delayed-offer} with \(d_i=1/\mu\). An arrival between the cutoff \(u_i^{\rm cut}=(i-2)\mu\) and the seed time
\((i-1)\mu\) is therefore offered with probability \(1-u_i^{\rm cut}+x\) if its first acceptance time is
\(x\le u_i^{\rm cut}\). On labels between \(x\) and the cutoff the probability is \(\mu\). The next lemma bounds the sum of the credited
values \(V_i^*\) that these seeds provide.

\begin{lemma}[Credited values of the seeds]\label[lemma]{lem:ns-initial}
Every seed satisfies the inclusion bound \(\rho\) for \(i=1\) and \(\rho+\mu\) for \(i>1\). With \(\Delta=(2p+1)\eta\),
\begin{equation}\label{eq:ns-initial}
 c\sum_{i=1}^J\frac{\E V_i^*}W
 \ge M\beta-(2\rho+\Delta)J.
\end{equation}
\end{lemma}
\begin{proof}
The proof compares the optimum with one seed, bounds the charges of one record over all seeds, and combines the two estimates.

For the comparison with one seed, we order the optimal records as in \cref{sec:charges}, with fixed weights \(w_o=f(o\mid O_{<o})\). For an optimal
record \(o\) let \(X_o^*(S_i)=0\) when \(o\in S_i\), and otherwise let
\[
 X_o^*(S_i)=
 \max_{k:\,S_{i,<k}+o\in\I}
   [\min\{w_o,f(o\mid S_{i,<k})\}-a_k]_+ ,
\]
where \(S_{i,<k}\) is the prefix of \(S_i\) before position \(k\), \(a_k\) is the rounded score threshold, and an empty maximum is zero. Let
\(X_i^*=\sum_{o\in O}X_o^*(S_i)\), and let \(Z_{oi}=h_{j(o)}z_o\) if \(o\in S_i\) and \(Z_{oi}=0\) otherwise. We claim that
\begin{equation}\label{eq:mark-seed}
 f(O\cup S_i)\le c V_i^*+\Delta f(S_i)+X_i^*
                         -p\sum_{o\in O}Z_{oi}.
\end{equation}
In the assignment for extendible systems of \cref{lem:new-seed}, each assigned record outside the seed contributes at most the rounded threshold
plus its excess \(X_o^*\). Only insertions outside \(O\) need to pay the thresholds, and their scores sum to
\[
 \sum_{s\in S_i\setminus O}(1-u_{j(s)})z_s
 \le f(S_i)-\sum_{s\in S_i\cap O}z_s-D_i .
\]
Multiplying by \(p\) bounds the threshold costs up to the rounding error \(\Delta f(S_i)\), since every score is at most its true
gain. Adding \(f(S_i)\) gives
\[
 f(O\cup S_i)\le cf(S_i)-p\sum_{s\in S_i\cap O}z_s-pD_i+X_i^*+\Delta f(S_i).
\]
By \cref{eq:credited-value} and \(c\ell=p\) we have \(cV_i^*=cf(S_i)+pE_i-pD_i\), and
\(E_i+\sum_{s\in S_i\cap O}z_s=\sum_{o\in O}Z_{oi}\). Substituting proves \cref{eq:mark-seed}.

To measure the effect of one offer, suppress the current offer of \(o\) to a seed, and fix all other competitors and their indices. Suppose that the
excess \(y=X_o^*(S_i)\) is then positive. Take a position that attains it and write \(m'=f(o\mid S_{i,<k})>0\) and \(t=y/m'\). A
discount with \(u_j<t\) gives the score \((1-u_j)m'>m'-y\ge a_k\), so the record wins at or before this position, since the prefixes
agree until it wins. Its actual gain is at least \(m'\) by diminishing returns. A win with index \(j\) removes the excess
\(tm'\) and adds at least \(ph_jm'\) to the subtracted credit, and a loss leaves the seed unchanged. Conditional on an offer,
the expected decrease in \(X_o^*-p Z_{oi}\) is therefore at least
\begin{equation}\label{eq:mark-decrease}
 \frac{m'}{\mu}\sum_{j:u_j<t}(t+p h_j)P_j
 \ge \frac{m't}{\mu}=\frac y\mu ,
\end{equation}
where the inequality is \cref{eq:mark-balance} at \(x=t\). For \(y=0\) the decrease is nonnegative.

We next prove that
\begin{equation}\label{eq:mark-repeat}
 \sum_{i=1}^J \E \left[X_i^*-p\sum_{o\in O}Z_{oi}\right]
 \le(1+\rho J)W .
\end{equation}
Omit \(o\) from the run and fix the labels and coins of the other records, as in the proof of \cref{lem:new-repeat}. On a nonsample
label, let \(x\) be the first seed time that accepts \(o\) in this run. Before this time the excess of \(o\) is zero, and at the
first accepting seed it is at most \(w_o\). In each later seed \(x\le u_i^{\rm cut}\). On labels in
\([x,u_i^{\rm cut})\) we also condition on the earlier offers to \(o\). The new offer has probability \(\mu\), so by
\cref{eq:mark-decrease} it pays the entire excess that remains when the offer is suppressed. On the remaining labels, of mass
\(1-u_i^{\rm cut}+x\), suppressing the offer leaves the same seed as in the run without \(o\). A label before \(x\)
led to rejection, and a label at or after the cutoff could not have affected the filters through the cutoff. Let \(y\) be the common excess on
these labels. Their total offer mass is \(\mu(1-u_i^{\rm cut}+x)\), so by \cref{eq:mark-decrease} their expected contribution is at most
\[
 (1-u_i^{\rm cut}+x)y-\mu(1-u_i^{\rm cut}+x)\frac y\mu=0 .
\]
Hence a nonsample record costs at most \(w_o\) in all seeds together. A sample label has probability \(\rho\) and costs at most
\(Jw_o\). Summing over \(o\) and using \(w(O)\le W\) proves \cref{eq:mark-repeat}.

A record enters a seed only from the sample or through an offer. The total offer mass on nonsample labels is at most \(\mu\)
for \(i>1\) and zero for \(i=1\), which gives the inclusion bounds. By \cref{lem:randomset}, the expected union values divided by
\(W\) sum to at least \((1-\rho)+M(1-\rho-\mu)=1+M\beta-\rho J\). Summing \cref{eq:mark-seed} over the seeds, inserting
\cref{eq:mark-repeat}, and using \(f(S_i)\le W\) bounds the same sum from above by
\(c\sum_i\E V_i^*/W+\Delta J+1+\rho J\). Comparing the two bounds gives \cref{eq:ns-initial}.
\end{proof}

\subsubsection{Combining the two intervals}

We start one exchange process at \(S_1\) with length \(0\le Q\le2/c\) and zero initial credits. Independently we choose \(I\)
uniformly from \(\{2,\ldots,J\}\) and start a second process at \(S_I\) with length \(q\) and the initial credits above. Each
process uses a suffix of the stream. In this subsubsection we assume \(q<1-M\mu\) and take \(\rho\) so small that
\(Q\le1-\rho\) and \(q\le(1-\rho)(1-M\mu)\). The phase counts are generated from the common refinement of the seed phases and both
suffixes, as in \cref{lem:phases}, and all probabilities are exact. \Cref{lem:finite-exchange} below treats finite precision and the case \(q=1-M\mu\).

A suffix of length \(l>0\) is divided into \(m\) slots of probability \(w=l/m\), and a zero length returns its seed. The scores are
those in \cref{eq:price-score}. All earlier slot winners of a process remain available. For the process that starts at
\(S_i\), a record selected in any of \(S_1,\ldots,S_i\) that is not yet a slot winner receives an independent offer of
probability \(w\) in each slot. The rule uses no choices from later seeds or from the other process.

Each fresh record is admitted with a probability that makes its conditional availability exactly \(w\), as in \cref{lem:history}. For a
record \(o\) we first compute the probability \(Z_0(o)\) that its label and coins would have left it unselected in the initialization. Let
\(M_i(o)\) count the sample positions through seed \(i\) at which \(o\) would have lost, and let \(x\) be its first accepting
time, which the stored filters determine. For each seed \(k\le i\), let \(c_k(o)\) be the probability that \(o\) would have beaten a recorded
winner at some position if it had been offered. The algorithm computes it by testing each discount on the recorded prefixes and adding its
conditional mass \(P_j/\mu\) if it wins at least once, where the same discount applies at all positions of the seed.

Write \(\lambda_1,\ldots,\lambda_J\) for the nonsample phase probabilities, and choose one point \(a_b\) within each nonempty phase
\(b\). With \(\pi_k\) from \cref{eq:delayed-offer},
\begin{equation}\label{eq:survival-mass}
 \begin{aligned}
 Z_{\rm filt}(o)&=\sum_{b=1}^J\lambda_b
        \prod_{k=1}^i(1-c_k(o)\pi_k(x,a_b)),\\
 Z_0(o)&=(1-\rho)Z_{\rm filt}(o)+
      \rho\left(1-\frac iJ+\frac{M_i(o)}{Jr}\right).
 \end{aligned}
\end{equation}
The offer probability is zero for the first seed and when no filter accepts \(o\) by the cutoff. The product uses the independence of
the offers and discounts of different seeds, conditional on the label. The second line includes sample labels after seed \(i\) and
losing sample positions up to that seed. Every label in the chosen suffix retains its full mass. A fresh record that arrives in slot
\(j\) is admitted with probability \(Z_0(o)(1-w)^{a_j(o)}\), where \(a_j(o)\) counts the earlier slots in which it would have beaten the
recorded winner.
The better of the two outputs has the following guarantee, in which the credits of both processes and the values of their intervals are combined.

\begin{lemma}[The better of two intervals]\label[lemma]{lem:hybrid}
Conditional on the history of a process, different records are independent, and every record that has not yet won a slot is available with probability \(w\).
As \(m\to\infty\) and \(\rho,\eta\to0\), the better of the two outputs has expected value at least \((\mathcal R_p-o(1))W\), where
\begin{equation}\label{eq:hybrid}
 \mathcal R_p(q,Q,K,M,h)=
 \frac{\displaystyle M\beta/c+\frac{b(Q)}{a(Q)}
                     +\frac{M\beta b(q)}{a(q)}}
      {\displaystyle \frac1{a(Q)}+\frac{M}{a(q)}} .
\end{equation}
\end{lemma}
\begin{proof}
The history consists of the initial index, the recorded wins through the starting seed with the discount of
each winning old record, and the winning moves in the earlier slots of this process, including the slots without a move. It does not contain the arrivals that lost. The label and coins of a record must reproduce all its wins and
losses against the recorded prefixes. These individual requirements are sufficient by induction over the comparisons, because a loss
leaves the prefix unchanged and the recorded scores fix the thresholds of a completed seed. The history is thus an intersection of events, one for each record, and the event of a record concerns only its own label and coins. These are independent for different records under the original law. The conditional probability of any further events of this form is therefore the product of their conditional probabilities, so the records remain independent.

The mass that remains for an unselected record at slot \(j\) is \(Z_0(o)(1-w)^{a_j(o)}\). At a slot that it would have won,
the admission rule removes exactly \(w\) times the preceding mass, and a losing slot removes none. The slot has unconditional probability
\(w\). Dividing it by the remaining mass and multiplying by the admission probability gives the conditional availability \(w\). The
selected records that receive independent offers in the suffix also have availability \(w\) until their first slot win. The assumptions
of \cref{lem:tail-value} therefore hold with the inclusion bounds of \cref{lem:ns-initial}.

Let \(y\) be the expected value of the better output divided by \(W\). In the limit,
\cref{lem:tail-value,lem:credited-tail} give
\[
 y\ge a(Q)\frac{\E f(S_1)}W+b(Q),\qquad
 y\ge \frac{a(q)}M\sum_{i=2}^{J}\frac{\E V_i^*}W+\beta b(q).
\]
We multiply the first inequality by \(1/a(Q)\) and the second by \(M/a(q)\) and add them. Since \(V_1^*=f(S_1)\), the sum
contains the left side of \cref{eq:ns-initial}, and
\[
 y\Bigl(\frac1{a(Q)}+\frac M{a(q)}\Bigr)
 \ge\sum_{i=1}^J\frac{\E V_i^*}W+\frac{b(Q)}{a(Q)}+\frac{M\beta b(q)}{a(q)}
 \ge\frac{M\beta}c+\frac{b(Q)}{a(Q)}+\frac{M\beta b(q)}{a(q)} .
\]
This is \(y\ge\mathcal R_p\). The outputs need not be independent, because the better one is at least as good as either on
every execution.
\end{proof}

An alternative is to start the first interval at the empty set with \(Z_0=1\) and to ignore the stream before that suffix. By
\cref{eq:tail-value} this gives the fraction \(b(Q)\).

\subsubsection{The optimal parameters}

For fixed \(h\), subdividing each discount interval reduces the offer rate or leaves it unchanged. We obtain a formula for the limiting
rate and an explicit bound on the error of a finite subdivision.
Write \(\mu_N,\beta_N\) for the quantities in \cref{eq:credit-rate}
with \(N\) subintervals. For \(0\le z\le1\) put
\[
 w(z)=z-1+e^{-z},\qquad v(z)=1-z+z^2/2,\qquad
 I(z)=\int_0^z\frac{x}{c+w(x)}\,dx .
\]
In the rest of this subsection the unindexed rates are
\begin{equation}\label{eq:rate-law}
 z=\log h,\qquad
 \beta=\frac{1+w(z)/c}{1+e^{-z}/p}\exp(-I(z)),
 \qquad \mu=1-\beta .
\end{equation}

The finite rates converge to \(\mu\) with an error of order \(1/N\), and \(\mu\) is of order \(1/p\).

\begin{lemma}[Offer rate]\label[lemma]{lem:rate-limit}
For every \(h\in[1,e]\) the finite and limiting rates satisfy
\begin{equation}\label{eq:rate-limit}
 0\le\mu_N-\mu\le\frac{2}{pN},\qquad
 \frac{1}{pe+1}\le\mu\le\frac1c,\qquad
 \lim_{p\to\infty}p\mu=v(\log h),
\end{equation}
where convergence is uniform in \(h\).
\end{lemma}

The proof is in \cref{app:Tp}.

With the limiting rates \(\mu,\beta\) in \cref{eq:hybrid}, define
\begin{equation}\label{eq:Tp}
 T_p^{-1}=\max_{q,Q,K,M,h}\max\{b(Q),\mathcal R_p(q,Q,K,M,h)\},
\end{equation}
where \(e\le K\le K_p\), \(0\le Q\le2/c\),
\(p\le M\le2p\) is integral, \(1\le h\le e\) and
\(L(h)\le q\le\min\{1/c,1-M\mu\}\). Here \(\mu\) depends on \(h\)
through \cref{eq:rate-law}. The domain is compact, and it contains
\(h=1\), \(M=p\), \(q=0\). The finite implementation allows for
the approximation error in \cref{eq:rate-limit} even at
\(q=1-M\mu\).

\subsubsection{Explicit bounds on the factor}

The factor \(T_p\) is defined by a maximum over five parameters. Suitable choices of the parameters give explicit upper bounds.

For \(p=2,3\) we take \(M=2p\) and give the second interval its shortest allowed length. The second bound below gives the NS entries for settings (4) and (5) in \cref{tab:comparison}.

\begin{lemma}[The nonmonotone factor at \(p=2,3\)]\label[lemma]{lem:ns-value-three}
We have \(T_2<4+\frac3{49}\) and \(T_3<5+\frac{27}{2000}\).
\end{lemma}

The proof is in \cref{app:Tp}.

Put
\[
 P(x)=116-785x+1147x^2-385x^3-133x^4,\qquad
 B(z)=1+(1+e^{-z})v(z)+\tfrac12(1-e^{-z})^2 .
\]

For \(p\ge4\) a single choice of the parameters shows that \(T_p\) stays below \(p+2\). The limiting excess in part (ii) of the next lemma is optimal within the family \cref{eq:Tp}.

\begin{lemma}[The nonmonotone factor for \(p\ge4\)]\label[lemma]{lem:nscap}
The factor \(T_p\) satisfies the following statements.
\begin{enumerate}[label=(\roman*)]
\item For \(p\ge4\), \(P(1/(p+1))>0\) and
\[
 T_p<p+2-\frac{P(1/(p+1))}{1000(1-1/(p+1)^2)}<p+2 .
\]
\item As \(p\to\infty\),
\begin{equation}\label{eq:ns-cap}
\lim_{p\to\infty}(T_p-p)=\min_{0\le z\le1} B(z)<2 .
\end{equation}
\end{enumerate}
\end{lemma}

The proof is in \cref{app:Tp}. It evaluates the chosen parameters for part (i) and passes to the limit in \cref{eq:Tp} for part (ii).

\subsubsection{Proof of the theorem on bounded exchanges}

The factors above assume exact probabilities and, for NS, vanishing errors. The next lemma states that finite rational parameters lose little.

\begin{lemma}[Finite parameters]\label[lemma]{lem:finite-exchange}
Let \(\alpha_*\) be one of \(L_p\), \(A_p\), and \(T_p\), let \(0<\varepsilon\), and let \(\gamma=\min\{1,\varepsilon\}/(10^6c^5)\). The
corresponding algorithm has an implementation with rational parameters, computed from \(p\), \(r\), and \(\varepsilon\), whose output
has expected value at least \((1/\alpha_*-30c\gamma)W\). It uses \(\widetilde O(r\operatorname{poly}(p,1/\varepsilon))\) words on every
execution and polynomial time for fixed \(p\), with degree independent of \(\varepsilon\).
\end{lemma}

The proof is in \cref{sec:precision-new}. It rounds the discounts, lengths, prices, and probabilities, and it bounds the loss from each rounding.

\begin{proof}[Proof of \cref{thm:structured}(iii)]
The only structural assumption in \cref{lem:price-bounds,lem:whole-pass} is \cref{eq:exchange}. For NS this assumption also implies extendibility by
\cref{sec:model}, which the seeds require. \Cref{lem:whole-pass} gives the factors \(A_p\) and \(L_p\) for monotone and linear
objectives in the limit \(m\to\infty\). For NS, \cref{lem:hybrid} and the single interval from the empty set give \(T_p\) in
\cref{eq:Tp}. The explicit bounds on \(L_p\) and \(A_p\) are \cref{eq:whole-excess} with \(c=p\) and \(c=p+1\). \Cref{lem:ns-value-three,lem:nscap} give the bounds and the limit for \(T_p\).

By \cref{lem:finite-exchange}, the implemented algorithm returns expected value at least \((1/\alpha_*-30c\gamma)W\) for the target
\(\alpha_*\in\{L_p,A_p,T_p\}\). We have \(\alpha_*\le2c\). For \(L_p\) and \(A_p\) this follows from \cref{eq:whole-factor}, since \(K>2\) and \(s(c,K)<1\) make the denominator at least \(\frac12\), and for \(T_p\) it follows from \cref{lem:ns-value-three,lem:nscap}. Hence \cref{eq:filter-loss} bounds the increase of the factor by
\[
 \frac{30c\gamma(2c)^2}{1-60c^2\gamma}<\varepsilon .
\]
The resource bounds are those of \cref{lem:finite-exchange}.
\end{proof}

\section{Below \texorpdfstring{\(p+1\)}{p+1} for monotone objectives}\label{sec:ms-proof}

The algorithm of \cref{sec:whole-pass} starts from the empty set, and its guarantee stays above \(p+1\) by an amount that
decreases exponentially in \(p\). This section proves \cref{thm:strict}, which attains factors below \(p+1\) on parity and exchange
systems. The algorithm starts from a sample and stores the records that pass its filter. It then uses two exchange
intervals. The first interval reduces the shortfall of the initial seed, and the last interval uses the stored records to cover the remaining
shortfall.

Throughout the section the objective is monotone. We subtract \(f(\varnothing)\), which preserves the approximation guarantee when
the constant is restored. Fix an optimum \(O\) of normalized value \(W>0\), since the empty set solves the case \(W=0\). Write
\(c=p+1\) and \(f(A\mid S)=f(A\cup S)-f(S)\), and use the fixed weights \(w_o=f(o\mid O_{<o})\) of \cref{sec:charges}. Then
\(w(O)=W\) and \(f(A)\ge w(A)\) for \(A\subseteq O\).

The algorithm builds one seed \(S^0\) by \cref{sec:epochs}. If its expected value falls short of \(W/c\) by \(dW/c\), then
\cref{lem:new-seed} shows that the sample records and the passing arrivals contain optimal weight of at least \(dW\) in expectation, up to rounding. This
stored weight should pay for the shortfall. The difficulty is that a stored optimal record may have zero marginal at the current
solution, because the solution already covers its value. The algorithm therefore also tests exchanges that delete the records covering this value and insert the stored record together with an arriving record or with other stored records.

The analysis has two stages. The first stage attains the factor \(p+1\). \Cref{sec:shared} bounds the gain from shared deletions for linear values and extends the rank
calculation of \cref{sec:tight} and the simultaneous moves of \cref{sec:joint}. \Cref{sec:D-potential} defines a potential \(D\) to compare the loss of a joint deletion
with the sum of the Shapley values of the deleted records, and \cref{sec:recover-overlap} uses it to recover covered value. \Cref{sec:two-intervals} combines
these bounds over the two intervals. The second stage goes below \(p+1\). \Cref{sec:prefix-gain} adds a short interval after the sample that improves the comparison for the sample
itself, and \cref{sec:strict-size} proves the theorem and determines the size of the improvement.

\Cref{alg:oneMS} lists the candidates that are compared in each slot. The last interval maximizes \(f+\delta D\), where \(D\) is defined in
\cref{eq:D-definition}, and \cref{sec:ms-limit} specifies the interval lengths and the coefficient \(\delta\), which decreases to zero.
\begin{algorithm}[htbp]
\caption{The two main intervals for a monotone objective}\label{alg:oneMS}
\begin{algorithmic}[1]
\State Build the seed \(S^0\), for \cref{thm:strict} with the scores in \cref{eq:biased-comparison} and otherwise with the marginals, and set \(P\gets S\gets S^0\).
\State For \cref{thm:strict}, run the extra slots of \cref{sec:early} from \(S^0\) and add every winning and passing arrival to \(P\). Save the resulting solution as \(B_{\rm end}\) and set \(S\gets B_{\rm end}\).
\State Set the prices of all records of \(S\) to zero.
\For{each slot of the first interval}
 \State Compare the seed, all prior winners, and new arrivals by \cref{eq:price-score}.
 \State Update \(S\) by the best positive move, if any.
 \State Add the winner and every passing arrival to \(P\).
\EndFor
\For{each slot of the last interval}
 \State Test bounded exchanges with stored records and at most one arrival.
 \For{each record \(o\) in \(P\setminus S\) or arriving in this slot}
  \State Try every feasible insertion of \(o\) deleting at most \(p\) records.
  \State From each result search for partners in \(P\setminus S\), keeping \(o\).
 \EndFor
 \State Among the bounded trials and search outputs, take the largest positive increase in \(f+\delta D\), if any.
 \State Update \(S\) and add the winning arrival, if any, and all passing arrivals to \(P\).
\EndFor
\State \Return the better of \(S\) and \(B_{\rm end}\) if the extra slots ran, and \(S\) otherwise.
\end{algorithmic}
\end{algorithm}

In each slot the algorithm fixes the pool and the solution before it examines any arrivals. It completes the trials for one
arrival at a time and stores the best so far. A stored record can serve as a partner only in the last interval and only after its own
slot has ended.

\subsection{Paying once for shared deletions}\label{sec:shared}

This subsection compares gains for nonnegative weights. The two classes need different witnesses, but the conclusion has the same form.

\subsubsection{Shared deletions on matroid parity}\label{sec:parity-pairs}

For a monotone objective, several stored records may join an arrival in one exchange. The linear comparison for such trials is as
follows. Let \(S\) and \(A\cup T\) be disjoint feasible sets with \(A\cap T=\varnothing\). The records in \(A\) are available
already, and those in \(T\) must arrive before they can be used. The records of \(S\) have nonnegative costs \(w\), and those of
\(A\cup T\) have nonnegative values \(v\). A trial inserts up to \(p\) records, at most one from \(T\), and deletes at most
\(p^2\) records of \(S\). Its gain is the value inserted minus the cost deleted. Let \(\Delta\ge0\) bound every feasible gain that
uses only \(A\). For \(o\in T\), let \(g_o\ge0\) bound every feasible gain of a trial that inserts \(o\), possibly with members of
\(A\). We prove the following bound, which improves the ordinary comparison by a multiple of \(v(A)\).

\begin{lemma}[Shared deletions on parity systems]\label[lemma]{lem:parity-pairs}
For matroid \(p\)-parity with \(p\ge2\), let
\[
 \lambda_{\rm par}^{-1}=
   \begin{cases}21 &p=2,\\ 11p/2+2+6/(p-2)&p\ge3.\end{cases}
\]
Then the trials satisfy
\begin{equation}\label{eq:pair-claim}
 \sum_{o\in T}g_o\ge v(A\cup T)-p w(S)
       +\lambda v(A)-(1+\lambda)|A|\Delta,\qquad
 \lambda=\lambda_{\rm par}.
\end{equation}
\end{lemma}

The proof uses two lemmas about a single cost level. Write \(O'=A\cup T\), and let \(g_o=\Delta\) for \(o\in A\). We use the point
notation of \cref{eq:rank-cost}, now with \(S_x=\{s\in S:w_s\ge x\}\). For \(Q\subseteq O'\) let
\[
 D_x(Q)=|\pt(Q)|-r_M(\pt(Q)\mid \pt(S_x)),\qquad
 d(Q)=\int_0^\infty D_x(Q)\,dx ,
\]
and write \(D_x(o)\) and \(d(o)\) for single records. By the scan in the proof of \cref{lem:rank-costs}(ii), a single record \(o\)
can enter at cost at most \(d(o)\). It causes at most \(p\) deletions, as the scan shows when the zero-cost records are included at its end. Define
\begin{equation}\label{eq:pair-slack}
 e_o=d(o)+g_o-v_o,\quad
 N_x=p|S_x|-D_x(O'),\quad
 E_x=D_x(O')-\sum_{o\in O'}D_x(o).
\end{equation}
All three quantities are nonnegative. The trial that inserts \(o\) alone has gain at least \(v_o-d(o)\), which is at most
\(g_o\). The loss \(D_x(O')\) is at most \(|\pt(S_x)|\le p|S_x|\), and \(E_x\ge0\) by the first bound in
\cref{eq:rank-sum} at one level. Since \(N_x+E_x=p|S_x|-\sum_{o\in O'}D_x(o)\) and \(\int_0^\infty|S_x|\,dx=w(S)\), their total is
\begin{equation}\label{eq:pair-budget}
 R:=\sum_{o\in O'}e_o+\int_0^\infty(N_x+E_x)\,dx
  =p w(S)+\sum_{o\in O'}g_o-v(O').
\end{equation}
This is the slack of the ordinary comparison, and the proof bounds \(\sum_{o\in A}d(o)\) by a multiple of \(R\).

For a level \(x>0\) let \(b=3/2\), \(H=S_{bx}\), and \(C=S_x\setminus H\). The records of \(C\) cause the rank losses
\(I_o(x)=D_x(o)-D_{bx}(o)\). The first lemma assigns points of \(O'\) that represent these losses to the individual records of \(C\).

\begin{lemma}[Losses at one level]\label[lemma]{lem:pair-level}
For every \(x>0\) there are a set \(U\subseteq \pt(O')\) that is maximal independent over \(\pt(S_x)\) and disjoint sets
\(V_s\subseteq \pt(O')\setminus U\) for \(s\in C\), each of size at most \(p\), such that
\begin{equation}\label{eq:pair-parts}
 \pt(S_x-s)\cup U\cup V_s\quad\text{is independent for every }s\in C.
\end{equation}
Every record \(o\) with a point in some \(V_s\) satisfies \(|\pt(o)\cap U|=|\pt(o)|-D_x(o)\) and has at most \(I_o(x)\) points in
\(\bigcup_sV_s\). If \(h_s\) and \(j_s\) count the points of \(V_s\) from \(A\) and \(T\), and \(n_s=p-h_s-j_s\), then
\begin{equation}\label{eq:pair-count}
 \sum_{o\in A}I_o(x)\le\sum_{s\in C} h_s+E_{bx}+(p-1)E_x,
 \qquad \sum_{s\in C} n_s\le N_x+pE_x .
\end{equation}
\end{lemma}
\begin{proof}
We choose \(U\subseteq \pt(O')\) maximal independent over \(\pt(S_x)\). Then
\(|U|=r_M(\pt(O')\mid \pt(S_x))=|\pt(O')|-D_x(O')\). For a record \(o\), the set \(\pt(o)\cap U\) is independent over \(\pt(S_x)\) and has at most
\(|\pt(o)|-D_x(o)\) points. Hence \(\pt(o)\) has \(D_x(o)+m_o\) points outside \(U\) for some integer \(m_o\ge0\). These points number
\(D_x(O')\) in total, so \(\sum_o m_o=D_x(O')-\sum_oD_x(o)=E_x\).

We next choose \(V\subseteq \pt(O')\setminus U\) maximal independent over \(\pt(H)\cup U\). The set \(U\) is also independent over
\(\pt(H)\), and \(r_M(\pt(O')\mid \pt(H))=|\pt(O')|-D_{bx}(O')\). Computing the rank of \(\pt(O')\) over \(\pt(H)\) and subtracting
\(|U|\) gives
\begin{equation}\label{eq:pair-V}
 |V|=D_x(O')-D_{bx}(O')
     =\sum_o I_o(x)+E_x-E_{bx}\ge p|C|-N_x .
\end{equation}
The second equality inserts \(D_y(O')=\sum_oD_y(o)+E_y\) at \(y=x\) and \(y=bx\), and the inequality uses
\(D_x(O')=p|S_x|-N_x\) and \(D_{bx}(O')\le p|H|\). If \(m_o=0\), then \(|\pt(o)\cap V|\le I_o(x)\), because
\(\pt(o)\cap(U\cup V)\) is independent over \(\pt(H)\) and has at most \(|\pt(o)|-D_{bx}(o)\) points, of which \(|\pt(o)|-D_x(o)\) lie in \(U\).

We next assign \(V\) to the records of \(C\). In the contraction by \(\pt(H)\cup U\), the set \(\pt(C)\) is independent, because
\(\pt(S_x)=\pt(H)\cup \pt(C)\) is independent and \(U\) is independent over it. By maximality of \(U\), it spans \(V\). We extend \(V\) to a
basis of the restriction to \(V\cup \pt(C)\) by points of \(\pt(C)\) and contract these added points. In the resulting matroid, \(V\) and the set \(P'\) of the
remaining points of \(\pt(C)\) are both bases. We partition \(P'\) by the records \(s\in C\), and let \(P'_s\) be the part of
\(s\). The partition exchange theorem of \citet[Proposition~5]{Las15} gives a partition of \(V\) into sets \(V_s\) with
\(|V_s|=|P'_s|\le p\) such that \((P'\setminus P'_s)\cup V_s\) is a basis for each \(s\). Undoing the two contractions restores
\(\pt(H)\cup U\) and the added points of \(\pt(C)\). Dropping any added points of \(s\) then gives \cref{eq:pair-parts}.

To prove \cref{eq:pair-count}, we discard from the sets \(V_s\) all points of records with \(m_o>0\). Since the \(m_o\) are integers with sum
\(E_x\), there are at most \(E_x\) such records and at most \(pE_x\) such points. Each remaining record \(o\) has at most
\(I_o(x)\) points in the sets \(V_s\). By \cref{eq:pair-V}, their total rank deficit over \(O'\) is at most
\[
 \sum_{o\in O'}I_o(x)-(|V|-pE_x)=E_{bx}+(p-1)E_x .
\]
This proves the first bound in \cref{eq:pair-count}. The second follows from
\(\sum_sn_s\le p|C|-(|V|-pE_x)\le N_x+pE_x\).
\end{proof}

We make the same choices whenever \(S_x\) and \(S_{bx}\) are unchanged, so all counts are step functions of \(x\). The second lemma
bounds the gain of the trial that exchanges \(s\) for the records assigned to it.

\begin{lemma}[A trial for one deletion]\label[lemma]{lem:pair-trial}
Let \(s\in C\), and let \(k_s=h_s+\ind\{j_s>0\}\ge2\). Choose all points of \(V_s\) from \(A\) and, if possible, one from
\(T\), and let \(Q\) be the set of records that contain the chosen points. Then
\begin{equation}\label{eq:pair-saving}
 (k_s-b)x\le \sum_{o\in Q} e_o+d(Q)-\sum_{o\in Q}d(o).
\end{equation}
\end{lemma}
\begin{proof}
Several chosen points can come from one bundle. By \cref{lem:pair-level}, \(\pt(Q)\cap U\) contributes
\(\sum_{o\in Q}(|\pt(o)|-D_x(o))\) points, and the chosen points contribute \(k_s\) more. By \cref{eq:pair-parts}, these points together are independent over
\(\pt(S_x-s)\). Since \(\sum_{o\in Q}D_x(o)\le D_x(Q)\),
\begin{equation}\label{eq:pair-rank}
 |\pt(Q)|-r_M(\pt(Q)\mid \pt(S_x-s))\le\sum_{o\in Q}D_x(o)-k_s\le D_x(Q)-k_s .
\end{equation}

The trial deletes \(s\) and scans \(S-s\) in decreasing cost order, starting with \(Q\). We bound
the number of rejected records with cost at least \(z\). For \(z>x\) it is at most \(D_z(Q)\) by the rank bound for the scan. For
\(z=x\) it is at most \(D_x(Q)-k_s\) by \cref{eq:pair-rank}. For \(0<z<x\) we show that at most \(D_z(Q)-D_x(Q)\) further records are
rejected. Let \(L=\pt(S_z\setminus S_x)\). The rank deficit on these points is largest if we condition on all of
\(\pt(S_x)\cup \pt(Q)\), which contains \(\pt(Q)\) and the points kept at level \(x\). Over \(\pt(S_x)\), the set \(L\cup \pt(Q)\) has rank
\(|L|+r_M(\pt(Q)\mid \pt(S_z))\) when \(L\) comes first and \(r_M(\pt(Q)\mid \pt(S_x))+r_M(L\mid \pt(S_x)\cup \pt(Q))\) in the other
order. Since \(r_M(\pt(Q)\mid \pt(S_y))=|\pt(Q)|-D_y(Q)\), this gives
\[
 |L|-r_M(L\mid \pt(S_x)\cup \pt(Q))=D_z(Q)-D_x(Q).
\]
Thus at most \(D_z(Q)-k_s\) records of cost at least \(z\) are rejected for \(z\le x\). With all zero-cost records included, the same
count shows that the number of deletions, including \(s\), is at most \(|\pt(Q)|-k_s+1\). Since \(Q\) has at most
\(k_s\le p\) records of at most \(p\) points and \(k_s\ge2\), this is below \(p^2\).

Integrating the number of rejected records over \(z\) bounds the cost of the deletions other than \(s\) by \(d(Q)-k_sx\). Since
\(s\notin H\), we have \(w_s<bx\), and the total cost is at most \(d(Q)-(k_s-b)x\). The trial uses at most one member of
\(T\), so its gain is at most \(\sum_{o\in Q}g_o\). If it uses only \(A\), this sum includes at least one allowance \(\Delta\), and if it uses \(o\in T\),
the sum includes \(g_o\) and nonnegative terms. Hence
\[
 \sum_{o\in Q}v_o-d(Q)+(k_s-b)x\le\sum_{o\in Q}g_o .
\]
Substituting \(g_o-v_o=e_o-d(o)\) from \cref{eq:pair-slack} and rearranging gives \cref{eq:pair-saving}.
\end{proof}

\begin{proof}[Proof of \cref{lem:parity-pairs}]
We first show that the bound
\begin{equation}\label{eq:pair-target}
 d_A:=\sum_{o\in A}d(o)\le R/\lambda_{\rm par}
\end{equation}
is sufficient. Since \(e_o\ge0\) on \(A\), we have \(v(A)\le d_A+|A|\Delta\), and \cref{eq:pair-target} gives
\(\lambda(v(A)-|A|\Delta)\le R\). In \cref{eq:pair-budget}, \(\sum_{o\in O'}g_o=|A|\Delta+\sum_{o\in T}g_o\). Substituting gives
\[
 \sum_{o\in T}g_o\ge v(O')-p\,w(S)-|A|\Delta+\lambda(v(A)-|A|\Delta),
\]
which is \cref{eq:pair-claim}. It remains to prove \cref{eq:pair-target}.

To sum the last two terms of \cref{eq:pair-saving}, order \(O'\) once and define
\[
 L_o=\int_0^\infty\!
 \bigl(D_z(O'_{<o}+o)-D_z(O'_{<o})-D_z(o)\bigr)\,dz .
\]
By submodularity of the rank, \(D_z\) is supermodular as a function of records, so \(L_o\ge0\). When the records of \(Q\) are added in the
induced order, the increment of \(d\) on adding \(o\) is at most its increment on adding \(o\) to all of \(O'_{<o}\), which
is \(d(o)+L_o\). Hence \(d(Q)-\sum_{o\in Q}d(o)\le\sum_{o\in Q}L_o\). Telescoping over \(O'\) gives
\(\sum_o L_o=d(O')-\sum_od(o)=\int_0^\infty E_z\,dz\), and therefore
\begin{equation}\label{eq:pair-total}
 \sum_{o\in O'}(e_o+L_o)\le R .
\end{equation}
By \cref{lem:pair-level}, each record \(o\) occurs in at most \(I_o(x)\) of the trials at level \(x\). Summing
\cref{eq:pair-saving} over \(s\in C\) therefore gives
\begin{equation}\label{eq:pair-level-sum}
 x\sum_{s\in C}[k_s-b]_+\le\sum_{o\in O'}I_o(x)(e_o+L_o),
\end{equation}
where the parts with \(k_s\le1<b\) contribute zero to the left side.

The left side bounds the number of points from \(A\) through the inequality
\[
 h_s\le \alpha[k_s-b]_++\beta n_s,\qquad
 (\alpha,\beta)=
 \begin{cases}(4,1)&p=2,\\(2,1/(p-2))&p\ge3.\end{cases}
\]
To verify it, suppose first that \(j_s>0\) and \(h_s\ge1\). Then \(2(k_s-b)=2h_s-1\ge h_s\). If \(j_s=0\), the same bound holds for
\(h_s\ge3\). For \(h_s=1\) and \(j_s=0\), the \(p-1\) unused places suffice. For \(h_s=2\), \(j_s=0\), and \(p\ge3\), the two terms
contribute one each, and for \(p=2\) the coefficient four pays for both points. Inserting this inequality in \cref{eq:pair-count} gives
\begin{equation}\label{eq:pair-level-bound}
 \sum_{o\in A}I_o(x)\le\alpha\sum_{s\in C}[k_s-b]_+
       +\beta(N_x+pE_x)+E_{bx}+(p-1)E_x .
\end{equation}

It remains to integrate over the levels. The function \(D_x(o)\) is a decreasing step function with at most \(p\) unit drops, counted with multiplicity. A
drop at \(z\) contributes to \(I_o(x)\) for \(z/b<x\le z\), and \(\int_{z/b}^zdx/x=\log b\). Moreover
\(\int_0^\infty D_{bx}(o)\,dx=d(o)/b\). Hence
\[
 \int_0^\infty I_o(x)\frac{dx}{x}\le p\log b,\qquad
 \int_0^\infty I_o(x)\,dx=(1-1/b)d(o).
\]
We divide \cref{eq:pair-level-sum} by \(x\) and integrate. By the first integral and \cref{eq:pair-total}, the integral of \(\sum_s[k_s-b]_+\) is at
most \(p\log(b)R\). By \cref{eq:pair-budget}, \(\int_0^\infty (N_x+pE_x)\,dx\le pR\), \(\int_0^\infty E_x\,dx\le R\), and
\(\int_0^\infty E_{bx}\,dx=\frac23\int_0^\infty E_x\,dx\). Integrating \cref{eq:pair-level-bound} therefore gives
\[
 \frac13\sum_{o\in A}d(o)
 \le\left(\alpha p\log(3/2)+\frac23+p-1+\beta p\right)R .
\]
Integrating \(1/(1+t)\le1-t+t^2\) from zero to \(1/2\) gives \(\log(3/2)\le5/12\). After multiplication by three, the
coefficient for \(p=2\) is at most \(3(10/3+2/3+1+2)=21\). For \(p\ge3\) it is at most
\[
 3\left(\frac{5p}6+\frac23+p-1+\frac p{p-2}\right)
 =\frac{11p}2-1+\frac{3p}{p-2}=\frac{11p}2+2+\frac6{p-2}.
\]
This proves \cref{eq:pair-target}.
\end{proof}

\subsubsection{Shared deletions on exchange systems}\label{sec:exchange-groups}

On exchange systems the witnesses are simultaneous, and the same comparison holds with a larger constant.

\begin{lemma}[Shared deletions on exchange systems]\label[lemma]{lem:exchange-groups}
For a \(p\)-exchange system, \cref{eq:pair-claim} holds with \(\lambda=1/p\) if a trial may insert up to \(p+1\) records, at
most one from \(T\), and delete up to \(p(p+1)\) records.
\end{lemma}
\begin{proof}
The proof groups several of the pairs in the proof of \cref{lem:joint-charge} into one trial. We take the simultaneous witnesses \(Y_e\) for
\(S,A\cup T\). Let \(k_s\) and \(t_s\) count the witnesses that use \(s\) from \(A\) and \(T\), respectively, and define
\begin{equation}\label{eq:group-slack}
 \begin{aligned}
 d_a&=w(Y_a)-v_a+\Delta,\quad D=\sum_{a\in A}d_a,\qquad
 E_o=w(Y_o)-v_o+g_o\quad(o\in T),\\
 U&=\sum_{s\in S}(p-k_s-t_s)w_s .
 \end{aligned}
\end{equation}
These quantities are nonnegative, because the trial that inserts a single record is allowed and \(k_s+t_s\le p\).

Consider first the deletions with \(k_s\ge2\). For each such \(s\), order its neighbors from \(A\) cyclically. For \(a\in A\) let \(Q_a\) contain
\(a\) and the successor of \(a\) at each such \(s\in Y_a\). This set has at most \(p+1\) members. Consider the trial that inserts \(Q_a\) and
deletes the union of the witnesses. Each of the deletions \(s\) lies in \(Y_a\) and in another witness, so paying for it once saves at
least \(w_s\). The gain of the trial is therefore at least
\[
 \sum_{a'\in Q_a}(v_{a'}-w(Y_{a'}))+\sum_{s\in Y_a:k_s\ge2}w_s
 =|Q_a|\Delta-\sum_{a'\in Q_a}d_{a'}+\sum_{s\in Y_a:k_s\ge2}w_s ,
\]
and it is at most \(\Delta\le|Q_a|\Delta\). Consequently
\[
 \sum_{s\in Y_a:k_s\ge2}w_s\le\sum_{a'\in Q_a}d_{a'}.
\]
Let \(h_a\) count the deletions in this sum. Then \(a\) occurs in at most \(1+h_a\) of the sets \(Q_{a'}\), namely its own and at most one for
each shared deletion. Summing over \(a\) gives
\begin{equation}\label{eq:group-old}
 \sum_{s:k_s\ge2}k_s w_s\le\sum_a(1+h_a)d_a.
\end{equation}

Consider next the deletions with \(k_s=1\). We assign each \(s\) with \(k_s=1\) and \(t_s>0\) to one neighbor \(o\in T\). For \(o\in T\) let
\(A_o\) be the set of neighbors in \(A\) of the deletions assigned to \(o\), and consider the trial that inserts \(o\) and \(A_o\). It inserts at
most \(p+1\) records. Each assigned deletion lies in \(Y_o\) and in the witness of its neighbor in \(A\), so its cost is saved at
least once, and
\[
 g_o\ge v_o-w(Y_o)+\sum_{a\in A_o}(\Delta-d_a)+\sum_{s\text{ assigned to }o}w_s .
\]
The costs assigned to \(o\) therefore sum to at most \(E_o+\sum_{a\in A_o}d_a\). A record \(a\) belongs to at most one set \(A_o\) for each
assigned deletion in its witness, so summing over \(o\) gives
\begin{equation}\label{eq:group-new}
 \sum_{s:k_s=1,\,t_s>0}w_s\le\sum_{o\in T}E_o+
                         \sum_{a\in A}(|Y_a|-h_a)d_a .
\end{equation}
If \(k_s=1\) and \(t_s=0\), the term of \(s\) in \(U\) is at least \(w_s\).

By \cref{eq:group-slack}, \(v(A)-|A|\Delta=\sum_s k_s w_s-D\). Combining \cref{eq:group-old,eq:group-new} and the last case, and using
\(|Y_a|\le p\), gives
\[
 v(A)-|A|\Delta\le pD+\sum_{o\in T}E_o+U ,
 \qquad\text{hence}\qquad
 \lambda(v(A)-|A|\Delta)\le D+\sum_{o\in T}E_o+U .
\]
To compute the gains on \(T\), we use \(\sum_{o\in T}g_o=v(T)-\sum_st_sw_s+\sum_oE_o\). The definition of \(U\) gives
\(\sum_st_sw_s=p\,w(S)-U-\sum_aw(Y_a)\), where \(\sum_aw(Y_a)=v(A)+D-|A|\Delta\). Hence
\[
 \sum_{o\in T}g_o=v(A\cup T)-p w(S)+D+\sum_{o\in T} E_o+U-|A|\Delta ,
\]
and inserting the preceding bound proves \cref{eq:pair-claim}.
\end{proof}

\subsection{Recovering value that the solution covers}\label{sec:covered}

A stored optimal record may contribute little when it is added to the solution, because the solution already covers its value. This subsection shows how much of this value an exchange can recover. It first defines a potential for joint deletions, then compares the recovered value with the losses of the deletions, and finally turns this comparison into a gain for one slot.

\subsubsection{A potential for joint deletions}\label{sec:D-potential}

Deleting several records together may cost much less than the sum of their ordered weights. The potential in this subsection measures the
difference by an average over all orders. Write \(S_t\) for the subset of \(S\) obtained by
keeping each member independently with probability \(t\), and let
\(g_t(S)=\E f(S_t)\). We use the same coin for a record in all
subsets sampled at the same rate. For \(Y\subseteq S\), let
\[
 \ell_S(Y)=f(S)-f(S\setminus Y),\qquad
 w^*_S(Y)=\sum_{e\in Y}\int_0^1
        \E f(e\mid (S\setminus\{e\})_t)\,dt .
\]
The term of \(e\) is the Shapley value of \(e\) in \(S\). To see this, assign independent uniform priorities in \([0,1]\) and
reveal the records in increasing order of priority. Conditional on the priority \(t\) of \(e\), its predecessors are distributed as \((S\setminus\{e\})_t\).
Consequently \(w^*_S(S)=f(S)\). Moving all records of \(Y\) to the end of the order can only decrease their marginals, so
\(w^*_S(Y)\ge\ell_S(Y)\).

For each nonempty \(B\subseteq S\) of size at most \(p\), choose
\(\alpha_B\ge0\) so that \(\sum_{B\ni e}\alpha_B=1\) for each
\(e\in S\). Define
\[
\begin{aligned}
 C_{t,\alpha}(S)&=\sum_B\alpha_B\,\E f(B\mid S_t)-\E f(S\mid S_t),\\
 R_{t,\alpha}(S)&=g_t(S)-\sum_B\alpha_B\bigl(g_t(S)-g_t(S\setminus B)\bigr).
\end{aligned}
\]
Both quantities are nonnegative. For \(C_{t,\alpha}\), fix \(S_t\) and expand the marginal of \(S\) in a fixed order. The marginal of
each \(B\) is at least the sum of the corresponding terms, and these terms have total coefficient one per record. For
\(R_{t,\alpha}\) we use the same order for \(g_t\), which is submodular by coupling the random subsets. Moving \(B\) to the end can only
decrease the sum of its terms.

We average over the sampling rate with the following densities on \([0,1]\), where the constant \(b_p\) is the mean of \(t^{-p}\).
\[
\begin{aligned}
 \pi_2(t)&=840t^6(1-t)^3,
     & b_2&=3,\\
 \pi_p(t)&=p b_p t^p(1-t)^{p-1}
     &(p\ge3),\qquad b_p&=\binom{2p}{p}.
\end{aligned}
\]
Since \(\int_0^1 t^j(1-t)^k\,dt=j!k!/(j+k+1)!\) for nonnegative integers \(j,k\), these are probability densities with
\(\int_0^1 t^{-p}\pi_p(t)\,dt=b_p\). For \(p\ge3\) the total mass is \(p\,b_p\,p!\,(p-1)!/(2p)!=b_p(p!)^2/(2p)!=1\), and the mean of
\(t^{-p}\) is \(p\,b_p\int_0^1(1-t)^{p-1}\,dt=b_p\). For \(p=2\) the two values are \(840\cdot6!\,3!/10!=1\) and
\(840\cdot 4!\,3!/8!=3\).
The same integrals give
\[
 \int_0^1(1-t)^p\pi_p(t)\,dt=
 \begin{cases}
 5/33 & p=2,\\
 b_p/(2\binom{3p}{p}) & p\ge3 .
 \end{cases}
\]
The potential is
\begin{equation}\label{eq:D-definition}
 D(S)=\min_\alpha\int_0^1\pi_p(t)
    \bigl(C_{t,\alpha}(S)+(t^{-p}-1)R_{t,\alpha}(S)\bigr)\,dt .
\end{equation}
The density cancels the singularity of \(t^{-p}\) at zero, and the same \(\alpha\) is used for all \(t\). The minimum exists because the
feasible vectors form a nonempty compact polytope and the objective is affine in \(\alpha\).
The next lemma shows that \(D\) can be estimated in space near-linear in the rank, although \(\alpha\) has one variable for each subset of at
most \(p\) records.

\begin{lemma}[Estimating the potential]\label[lemma]{lem:D-computation}
Fix a stored feasible \(S\), let \(M=\max_{s\in S}f(\{s\})\) with \(M=0\) for the empty set, and let \(0<\xi,\beta<1\). There is an
algorithm that, with probability at least \(1-\beta\), estimates \(D(S)\) and every \(w^*_S(\{s\})\) to additive error \(\xi M\). It uses
\(O(r+p)\) counters and oracle values and, for fixed \(p\), a number of operations that is polynomial in \(r\), \(1/\xi\), and \(\log(1/\beta)\). Every
query is on a subset of \(S\).
\end{lemma}

The proof is in \cref{sec:D-computation}. It solves the minimization by a projected gradient method that stores one number per record.

The coefficient of \(R_{t,\alpha}\) is chosen to compensate for changes of the sets \(B\) that do not contain an entering record
\(e\). A set that contains \(e\) leaves at most \(p-1\) other records in the conditional marginal of \(e\). The next lemma shows how
\(D\) changes when a record enters and when a set is deleted. For a deletion, the decrease of \(D\) is bounded by the difference between the
Shapley weight of the deleted set and its actual cost.

\begin{lemma}[Changes of the potential]\label[lemma]{lem:D-changes}
Let \(k_2=51/8\) and \(j_2=29/4\). For \(p\ge3\) let
\[
 k_p=b_p\left(1-2^{1-p}+\frac{(1-1/p)^{p-1}}p\right),
 \qquad j_p=b_p(2-2^{1-p}).
\]
\begin{enumerate}[label=(\roman*)]
\item For each \(e\notin S\) there is a set \(B_e\subseteq S\) with \(|B_e|\le p-1\) such that
\begin{equation}\label{eq:D-entry}
 D(S+e)-D(S)\ge
 \int_0^1\pi_p(t)\,\E f(e\mid S_t\cup B_e)\,dt-f(e\mid S).
\end{equation}
\item For every \(Y\subseteq S\) with \(|Y|\le p\),
\begin{equation}\label{eq:D-small}
 D(S)-D(S\setminus Y)\le k_p\bigl(w^*_S(Y)-\ell_S(Y)\bigr).
\end{equation}
\item Let \(Y\subseteq S\), and let \(\gamma\ge0\) be a fractional cover of \(Y\) by nonempty subsets \(B\subseteq Y\) of size at
most \(p\) with \(\sum_{B\ni e}\gamma_B=1\) for each \(e\in Y\). Then
\begin{equation}\label{eq:D-sharp}
 D(S)-D(S\setminus Y)\le
 (b_p-1)\Bigl(\ell_S(Y)-\sum_B\gamma_B\ell_S(B)\Bigr)
 +j_p\bigl(w_S^*(Y)-\ell_S(Y)\bigr),
\end{equation}
and consequently
\begin{align}
 D(S)-D(S\setminus Y)
 &\le j_p\bigl(w^*_S(Y)-\ell_S(Y)\bigr)
         +(b_p-1)\ell_S(Y), \label{eq:D-large}\\
 D(S)-D(S\setminus Y)
 &\le j_p\sum_B\gamma_B\bigl(w^*_S(B)-\ell_S(B)\bigr). \label{eq:D-union}
\end{align}
In particular \cref{eq:D-union} holds for a partition of \(Y\) into sets of size at most \(p\).
\item \(D\) satisfies
\begin{equation}\label{eq:D-R}
 0\le D(S)\le(b_p-1)\min_\alpha R_{1,\alpha}(S)
       \le(b_p-1)f(S).
\end{equation}
\end{enumerate}
\end{lemma}

Parts (ii) and (iii) compare \(D(S)\) with \(D(X)\) for \(X=S\setminus Y\). We first bound the contribution of the sets of a minimizing vector
on \(X\), which both parts need. Write
\[
 I(U,V\mid Z)=f(U\mid Z)-f(U\mid Z\cup V),
\]
which is symmetric in \(U,V\) and nonnegative.

\begin{lemma}[Sets outside the deletion]\label[lemma]{lem:D-outside}
Let \(Y\subseteq S\) and \(X=S\setminus Y\), and define
\[
 \begin{gathered}
 L(t)=\E f(Y\mid X_t),\qquad
 M(t)=\sum_{y\in Y}\E f(y\mid(S\setminus\{y\})_t),\\
 h(t)=\sum_{b\in X}\E I(\{b\},Y_t\mid(X\setminus\{b\})_t).
 \end{gathered}
\]
Then \(\frac{d}{dt}(g_t(S)-g_t(X))=M(t)-h(t)\), and
\begin{gather}
 \int_0^1 h(t)\,dt=w^*_S(Y)-\ell_S(Y),\label{eq:D-slack}\\
 h(t)\ge t^{|Y|}(-L'(t)).\label{eq:D-derivative}
\end{gather}
Let \(\alpha\) be a feasible vector on \(X\). In the objective of \cref{eq:D-definition}, replacing \(X\) by \(S\) increases the total contribution of the terms of the
sets \(B\subseteq X\) with coefficients \(\alpha_B\) by at most
\begin{equation}\label{eq:D-outside}
 (j_p-b_p)\bigl(w^*_S(Y)-\ell_S(Y)\bigr).
\end{equation}
\end{lemma}
\begin{proof}
To differentiate an expectation over independent samples, we vary one inclusion probability at a time and sum the
partial derivatives. Each partial derivative is the difference between the conditional expectations with the record present and
absent. For \(g_t(S)-g_t(X)\), the records of \(Y\) contribute \(M(t)\), and a record \(b\in X\) contributes
\[
 \E f(b\mid(S\setminus\{b\})_t)-\E f(b\mid(X\setminus\{b\})_t)
 =-\E I(\{b\},Y_t\mid(X\setminus\{b\})_t),
\]
since \((S\setminus\{b\})_t=(X\setminus\{b\})_t\cup Y_t\). This proves the first claim. By definition \(\int_0^1M=w_S^*(Y)\), and
\(g_t(S)-g_t(X)\) runs from zero at \(t=0\) to \(\ell_S(Y)\) at \(t=1\). Integrating gives \cref{eq:D-slack}.

For \(L(t)=\E f(Y\mid X_t)\) the partial derivative in the inclusion probability of \(b\in X\) is
\[
 \E f\bigl(Y\mid(X\setminus\{b\})_t\cup\{b\}\bigr)-\E f\bigl(Y\mid(X\setminus\{b\})_t\bigr)
 =-\E I(\{b\},Y\mid(X\setminus\{b\})_t),
\]
where we used that \(I\) is symmetric. Hence \(-L'(t)=\sum_{b\in X}\E I(\{b\},Y\mid(X\setminus\{b\})_t)\). The event \(Y_t=Y\) has probability
\(t^{|Y|}\) and is independent of the sample of \(X\). As \(I\) is nonnegative, restricting the expectation in \(h(t)\) to this event gives \(h(t)\ge t^{|Y|}(-L'(t))\), which is \cref{eq:D-derivative}.

For \(B\subseteq X\) of positive weight define
\[
 H_B(q)=\sum_{b\in B}\E I\bigl(\{b\},Y_t\mid
           (X\setminus B)_t\cup(B\setminus\{b\})_q\bigr).
\]
In the difference of the \(C\) terms, \(B\) contributes, before multiplication by \(\alpha_B\),
\[
 \E f(B\mid S_t)-\E f(B\mid X_t)=-\E I(B,Y_t\mid X_t)=-\int_t^1 H_B(q)\,dq .
\]
In the \(R\) terms, the loss \(g_t(S)-g_t(S\setminus B)=\E f(B_t\mid(S\setminus B)_t)\) replaces
\(\E f(B_t\mid(X\setminus B)_t)\) with a minus sign. The contribution is therefore
\[
 \E I(B_t,Y_t\mid(X\setminus B)_t)=\int_0^t H_B(q)\,dq .
\]
Both integrals follow by varying the sampling rate on \(B\) alone. At \(q=t\), the unit total coefficient on each \(b\in X\) gives
\begin{equation}\label{eq:D-HB}
 \sum_B\alpha_B H_B(t)=h(t).
\end{equation}

A fixed sample of \(B\setminus\{b\}\) with \(j\) present and \(k\) absent records has probability at rate \(q\)
equal to \((q/t)^j((1-q)/(1-t))^k\) times its probability at rate \(t\), and \(j+k\le p-1\). For \(q\le t\) this ratio is at most
\(((1-q)/(1-t))^{p-1}\), and for \(q\ge t\) it is at least this value. Every summand of \(H_B\) is nonnegative, so by \cref{eq:D-HB}
the total contribution of the sets in \(X\), including the density and the factor \(t^{-p}-1\), is at most
\begin{align*}
 &\pi_p(t)\left((t^{-p}-1)
           \int_0^t\left(\frac{1-q}{1-t}\right)^{p-1}dq
          -\int_t^1\left(\frac{1-q}{1-t}\right)^{p-1}dq\right)h(t)\\
 &\hspace{8mm}=\frac{\pi_p(t)\bigl(1-t^p-(1-t)^p\bigr)}
                        {pt^p(1-t)^{p-1}}h(t)
      \le (j_p-b_p)h(t).
\end{align*}
For the equality, the two integrals are \((1-(1-t)^p)/(p(1-t)^{p-1})\) and \((1-t)^p/(p(1-t)^{p-1})\), and
\((t^{-p}-1)(1-(1-t)^p)-(1-t)^p=t^{-p}(1-t^p-(1-t)^p)\). For the inequality with \(p=2\), the coefficient is
\(\pi_2(t)/t=840t^5(1-t)^3\), whose maximum at \(t=5/8\) is less than \(17/4=j_2-b_2\). For \(p\ge3\) it is
\(b_p(1-t^p-(1-t)^p)\le b_p(1-2^{1-p})\). Integrating over \(t\) and using \cref{eq:D-slack} gives \cref{eq:D-outside}.
\end{proof}

\begin{proof}[Proof of \cref{lem:D-changes}]
\emph{Part (i).} Choose a minimizing vector on \(S+e\) and remove \(e\) from its
sets, adding the coefficients of equal sets and dropping the empty set.
This gives a feasible vector on \(S\). Subtracting the objective
for this vector from the minimum on \(S+e\) gives a lower bound
on the increase. Fix \(t\in(0,1)\) and let
\(m_U=\E f(e\mid S_t\cup U)\) for \(U\subseteq S\).
For each \(B\) that does not contain \(e\), let
\[
 J_B=\E f(e\mid(S\setminus B)_t)-m_B,\qquad
 K_B=\E f(e\mid(S\setminus B)_t)-m_\varnothing.
\]
Condition on the sample outside \(B\). The reduction in marginal
from adding \(B_t\) is nonnegative, and on the event \(B_t=B\)
it equals the reduction from adding all of \(B\). Hence
\(K_B\ge t^{|B|}J_B\ge t^p J_B\).

We compute the two differences. The sample \((S+e)_t\) is \(S_t\) with
\(e\) added independently with probability \(t\), so
\(g_t(S+e)-g_t(S)=tm_\varnothing\) and
\[
 -\E f(S+e\mid(S+e)_t)+\E f(S\mid S_t)=-f(e\mid S)+tm_\varnothing .
\]
Consider a set \(B\ni e\) and let \(B'=B\setminus\{e\}\). Whether or not
\(e\) is sampled, \(B\cup(S+e)_t=B'\cup S_t\cup\{e\}\). Hence
\[
 \E f(B\mid(S+e)_t)-\E f(B'\mid S_t)
 =\E f(S_t\cup B'+e)-\E f(S_t\cup B')-tm_\varnothing=m_{B'}-tm_\varnothing .
\]
For a set \(B\not\ni e\) only the event that \(e\) is sampled matters, and
the difference is
\[
 t\,\E\bigl[f(B\mid S_t+e)-f(B\mid S_t)\bigr]
 =t(m_B-m_\varnothing)=-t(J_B-K_B).
\]
In the difference of the \(C\) terms, a set containing \(e\) thus
contributes \(m_{B\setminus\{e\}}-t m_\varnothing\) before
multiplication by its coefficient. The terms in
\(-t m_\varnothing\) cancel the increase of \(g_t(S)\), since
the coefficients on these sets sum to one.

For \(R\) write \(\Delta_B(S)=g_t(S)-g_t(S\setminus B)\). If \(B\ni e\), then
\((S+e)\setminus B=S\setminus B'\), so
\(\Delta_B(S+e)-\Delta_{B'}(S)=tm_\varnothing\). If \(B\not\ni e\), then
\(\Delta_B(S+e)-\Delta_B(S)=tm_\varnothing-t\,\E f(e\mid(S\setminus B)_t)=-tK_B\).
The increase of \(g_t(S)\) therefore cancels the contribution
of the sets containing \(e\), leaving
\(t\sum_{B\not\ni e}\alpha_B K_B\). Adding \(t^{-p}-1\) times this to the
change of \(C\), the combined change is
\[
 \sum_{B\ni e}\alpha_B m_{B\setminus\{e\}}-f(e\mid S)
      +t\sum_{B\not\ni e}\alpha_B(t^{-p}K_B-J_B).
\]
The last sum is nonnegative because \(K_B\ge t^pJ_B\). After integrating, choose
\(B_e=B\setminus\{e\}\) attaining the smallest integrated marginal
among the terms of positive weight in the first sum. This proves
\cref{eq:D-entry}.

\emph{Part (ii).} For \(Y=\varnothing\) both sides vanish, so let \(1\le|Y|\le p\). We take a minimizing vector on \(X=S\setminus Y\) and extend it to \(S\) by the single set \(Y\) with coefficient one. The difference of the two objectives bounds \(D(S)-D(X)\) from above, and the sets in \(X\) contribute at most \cref{eq:D-outside} to it. The remaining terms in the difference of the \(R\) expressions are
\((g_t(S)-g_t(X))-(g_t(S)-g_t(S\setminus Y))=0\). Those in the difference of the \(C\) expressions are
\[
 \E f(Y\mid S_t)-\E f(S\mid S_t)+\E f(X\mid X_t)
 =\E f(X_t\cup Y)-f(S)+f(X)-g_t(X)=L(t)-\ell_S(Y),
\]
since \(S_t\cup Y=X_t\cup Y\). Let \(\Pi_p(x)=\int_0^x\pi_p(t)\,dt\). Since \(L(1)=\ell_S(Y)\), changing the order of integration and
using \cref{eq:D-derivative} with \(|Y|\le p\) gives
\[
 \int_0^1\pi_p(t)(L(t)-\ell_S(Y))\,dt
    =\int_0^1\Pi_p(x)(-L'(x))\,dx
    \le\int_0^1\frac{\Pi_p(x)}{x^p}h(x)\,dx .
\]
For \(p=2\) the bound \(\pi_2(t)\le17t/4\) gives \(\Pi_2(x)/x^2\le17/8=k_2-(j_2-b_2)\). For \(p\ge3\) the substitution \(t=xy\) gives
\[
 \frac{\Pi_p(x)}{x^p}
 =p b_p\int_0^1 y^{p-1}\bigl[xy(1-xy)^{p-1}\bigr]\,dy
 \le b_p\frac{(1-1/p)^{p-1}}p ,
\]
because \(z(1-z)^{p-1}\) is largest at \(z=1/p\). Adding \cref{eq:D-outside} and using \cref{eq:D-slack} proves \cref{eq:D-small}.

\emph{Part (iii).} We extend the minimizing vector on \(X\) by the cover \(\gamma\) of \(Y\). Let \(V(t)=g_t(S)-g_t(X)\). Apart
from the sets in \(X\), the differences in \(C\) and \(R\) are
\[
\begin{aligned}
 C_Y(t)&=V(t)-\ell_S(Y)+\sum_B\gamma_B\E f(B\mid S_t),\\
 R_Y(t)&=V(t)-\sum_B\gamma_B\bigl(g_t(S)-g_t(S\setminus B)\bigr).
\end{aligned}
\]
We compute their derivatives. By \cref{lem:D-outside}, \(V'=M-h\). For \(e\in S\setminus B\) let
\[
 J_{Be}(t)=\E I(\{e\},B\mid(S\setminus\{e\})_t),\qquad
 K_{Be}(t)=\E I(\{e\},B_t\mid(S\setminus(B\cup\{e\}))_t).
\]
Changing the sampling probability of \(e\in B\) changes \(f(S_t\cup B)-f(S_t)\) by \(-f(e\mid(S\setminus\{e\})_t)\) in expectation and
\(g_t(S)-g_t(S\setminus B)\) by the same amount with the opposite sign. Since each member of \(Y\) has total coefficient one, these
derivatives cancel \(M\) in both expressions. The records outside \(B\) contribute the remaining terms, and
\begin{equation}\label{eq:D-CR}
 C_Y'=-h-\sum_B\gamma_B\sum_{e\in S\setminus B} J_{Be},\qquad
 R_Y'=-h+\sum_B\gamma_B\sum_{e\in S\setminus B} K_{Be}.
\end{equation}
The marginal reduction from adding \(B\) splits into the reduction from \(B_t\) and that from the remaining records of \(B\), so
\[
 \E I(\{e\},B\mid(S\setminus(B\cup\{e\}))_t)=K_{Be}+J_{Be}.
\]
On the event \(B_t=B\), which has probability at least \(t^p\) and is independent of the other samples, the first part is the whole
reduction. Hence \(K_{Be}\ge t^p(J_{Be}+K_{Be})\), or equivalently \((t^{-p}-1)K_{Be}-J_{Be}\ge0\).

Let \(H_Y(t)=C_Y(t)+(t^{-p}-1)R_Y(t)\), which is the integrand of the remaining contribution. By \cref{eq:D-CR} and the last inequality,
\[
 H_Y'(t)\ge-t^{-p}h(t)-p t^{-p-1}R_Y(t),\qquad
 R_Y(t)\le R_Y(1)+\int_t^1 h(x)\,dx ,
\]
where the second bound uses \(R_Y'\ge-h\). At \(t=1\) we have \(V(1)=\ell_S(Y)\) and \(f(B\mid S)=0\), so \(H_Y(1)=C_Y(1)=0\).
Integrating the first bound from \(t\) to one and inserting the second gives
\[
 H_Y(t)\le (t^{-p}-1)R_Y(1)+t^{-p}\int_t^1 h(x)\,dx ,
\]
since the coefficient of \(h(x)\) is \(x^{-p}+\int_t^x p z^{-p-1}\,dz=t^{-p}\). We integrate against \(\pi_p\) and use
\(\int_0^1 t^{-p}\pi_p(t)\,dt=b_p\), \(R_Y(1)=\ell_S(Y)-\sum_B\gamma_B\ell_S(B)\), and \cref{eq:D-slack}. The remaining contribution is at
most
\[
 (b_p-1)\left(\ell_S(Y)-\sum_B\gamma_B\ell_S(B)\right)
       +b_p\bigl(w^*_S(Y)-\ell_S(Y)\bigr).
\]
Adding \cref{eq:D-outside} proves \cref{eq:D-sharp}.

Dropping the terms \(-\ell_S(B)\) in \cref{eq:D-sharp} gives \cref{eq:D-large}. For \cref{eq:D-union}, the first parenthesis in
\cref{eq:D-sharp} is nonnegative, as we see by expanding the marginal of \(Y\) after \(X\) in a fixed order and comparing each \(B\) with
its marginal at the end. Since \(b_p-1\le j_p\), we may replace the first coefficient by \(j_p\), and
\(\sum_B\gamma_B w^*_S(B)=w^*_S(Y)\) gives the claim.

\emph{Part (iv).} The lower bound holds because both terms in \cref{eq:D-definition} are nonnegative. For the upper bound let
\(Y=S\). Then \(X=\varnothing\), \(h=0\), and \(D(\varnothing)=0\). With a minimizer \(\gamma\) of \(R_{1,\gamma}(S)\), \cref{eq:D-sharp} gives
\(D(S)\le(b_p-1)R_{1,\gamma}(S)\), since \(\ell_S(S)=w_S^*(S)=f(S)\). Finally \(R_{1,\gamma}(S)\le f(S)\) by definition.
\end{proof}

We now fix one fractional cover of \(S\) for all deletions. This assigns an additional cost to each record before the algorithm considers a trial.
For such a cover we can bound \(R_Y(t)\) separately at each sampling rate. This gives the same coefficient \(k_p\) for the difference between Shapley weight and deletion loss as for a deletion of at most \(p\) records. In particular, for given witnesses of size and load at
most \(p\), we can give each witness the coefficient \(1/p\) and fill the remaining coefficient at each record with its
singleton.

\begin{lemma}[Costs from a fixed cover]\label[lemma]{cor:D-weights}
Let \(\alpha\) be any fractional cover of \(S\) by sets of size
at most \(p\) with unit total coefficient at each record. Let
\[
 a_S(B)=w^*_S(B)-\ell_S(B),\qquad
 q_s=\sum_{B\ni s}\alpha_B a_S(B).
\]
For every \(Y\subseteq S\),
\begin{equation}\label{eq:D-weights}
 D(S)-D(S\setminus Y)
  \le k_p a_S(Y)+(b_p-1)\sum_{s\in Y} q_s .
\end{equation}
Moreover \(\sum_{s\in S}q_s\le p R_{1,\alpha}(S)\).
\end{lemma}
\begin{proof}
Let \(X=S\setminus Y\), and restrict the cover to \(Y\) by replacing each \(B\) meeting \(Y\) by \(B\cap Y\) with the same coefficient. We first show
\begin{equation}\label{eq:fixed-cover-loss}
 \ell_S(Y)-\sum_{B\cap Y\ne\varnothing}\alpha_B\ell_S(B\cap Y)
 \le \sum_{B\cap Y\ne\varnothing}\alpha_B a_S(B).
\end{equation}
Since each record of \(Y\) receives coefficient one, the left side equals
\(\sum_{B\cap Y\ne\varnothing}\alpha_B a_S(B\cap Y)-a_S(Y)\).
The function \(a_S\) is submodular, since \(w^*_S\) is modular and
\(\ell_S\) is supermodular. Therefore
\[
\begin{aligned}
 a_S(B\cap Y)
 &\le a_S(B)+a_S(Y)-a_S(B\cup Y)\\
 &=a_S(B)+\ell_X(B\setminus Y)-w^*_S(B\setminus Y)\\
 &\le a_S(B)+w^*_X(B\setminus Y)-w^*_S(B\setminus Y).
\end{aligned}
\]
Restricting a uniform order of \(S\) to \(X\) gives a uniform
order of \(X\). By diminishing returns each surviving record has
weakly larger marginal in the restriction. The increases sum to
\(f(X)-w^*_S(X)=f(X)-f(S)+w_S^*(Y)=a_S(Y)\). Thus the weighted sum of the last two
terms over sets meeting \(Y\) is at most \(a_S(Y)\), since each
record of \(X\) receives total coefficient at most one.
This proves \cref{eq:fixed-cover-loss}.

For \(0<t\le1\), apply \cref{eq:fixed-cover-loss} to \(g_t\). Denote the difference between Shapley weight and deletion loss for this function by \(a_S^{(t)}(B)\). By \cref{lem:D-outside} with deletion \(B\),
\[
 a_S^{(t)}(B)=\int_0^t h_B(x)\,dx\le\int_0^1 h_B(x)\,dx=a_S(B),
\]
where \(M_B,h_B\) are the functions \(M,h\) of that lemma with \(Y=B\). Indeed, the marginal of a record in \(g_t\) has a factor \(t\) for the event that the record is sampled. Sampling its predecessors independently at rate \(u\) and then at rate \(t\) gives rate \(ut\), so the Shapley weight of \(B\) for \(g_t\) is \(\int_0^1 t M_B(ut)\,du=\int_0^t M_B(x)\,dx\). The loss is the integral of \(M_B-h_B\) over the same range. For the restricted cover the left side of \cref{eq:fixed-cover-loss} for \(g_t\) is exactly \(R_Y(t)\) in the proof of \cref{eq:D-sharp}. We obtain
\[
 R_Y(t)\le \sum_{B\cap Y\ne\varnothing}\alpha_B a_S(B)
             \le \sum_{s\in Y} q_s .
\]
We use this bound in \(H_Y'(x)\ge-x^{-p}h(x)-p x^{-p-1}R_Y(x)\) from that proof. Since \(H_Y(1)=0\), integration yields
\[
 H_Y(t)\le\int_t^1 x^{-p}h(x)\,dx+(t^{-p}-1)\sum_{s\in Y}q_s .
\]
Averaging the integral against \(\pi_p\) gives
\(\int_0^1 \Pi_p(x)x^{-p}h(x)\,dx\), which is at most
\((k_p-(j_p-b_p))a_S(Y)\) by the bound on \(\Pi_p\) in the proof of \cref{eq:D-small}. The second term averages to \((b_p-1)\sum_{s\in Y}q_s\). Adding the contribution \((j_p-b_p)a_S(Y)\) from \cref{eq:D-outside} proves \cref{eq:D-weights}.
Finally,
\[
 \sum_{s\in S}q_s=\sum_B |B|\alpha_B a_S(B)
       \le p\sum_B\alpha_B a_S(B)=p R_{1,\alpha}(S).
\]
\end{proof}

\subsubsection{Disjoint and overlapping deletions}\label{sec:recover-overlap}

Deleting a set
\(Y\subseteq S\) can make a covered record valuable again, and the algorithm tries to recover this value in the move that deletes \(Y\). The difficulty is
that the same stored record may be useful in many moves. We first prove a comparison for disjoint deletion sets, and then limit the number
of moves in which each stored record is needed.

For a normalized monotone submodular function \(g\), use
\[
 I_g(X;Y\mid Z)=g(X\mid Z)-g(X\mid Y\cup Z).
\]
This quantity is symmetric in \(X,Y\), nonnegative by submodularity, and nondecreasing in \(X\) and in \(Y\) by symmetry and
diminishing returns.

The comparison deletes a random collection of disjoint blocks. We first choose the probability of these deletions. Let \(t\) have the density \(\pi_p\) from \cref{eq:D-definition}, and draw the sample \(S_t\). A block is deleted only if the sample misses it, and a block of size at most \(p\) is missed with probability at least \(y_t=(1-t)^p\). We can therefore delete every block with the same probability \(x\) for any \(x\le y_t\).

A stored record may need help from at most \(p-1\) of the blocks, and the argument below can charge it directly if at most one of them is deleted. The probability that at least two of \(p-1\) blocks are deleted is
\begin{equation}\label{eq:two-deletions}
 q_p(x)=1-(1-x)^{p-2}\bigl(1+(p-2)x\bigr),
\end{equation}
and in particular \(q_2=0\). The comparison recovers \(f(H)\) with the coefficient \(x-q_p(x)\). For \(p\ge3\), let \(\xi_p\) be the first positive root of
\[
 q_p'(x)=(p-1)(p-2)x(1-x)^{p-3}=1 .
\]
We choose
\begin{equation}\label{eq:deletion-rate}
 x_t=\begin{cases}
 y_t &p=2,\\
 \min\{y_t,\xi_p\}&p\ge3 .
 \end{cases}
\end{equation}
This choice maximizes \(x-q_p(x)\) on \([0,y_t]\). For \(p=3\) we have \(\xi_3=1/2\) and the function is \(x-x^2\). For \(p\ge4\) the derivative \(q_p'\) increases up to \(1/(p-2)\), where its value exceeds \((p-1)/e>1\), and then decreases to zero. Thus \(x-q_p(x)\) increases up to \(\xi_p\), decreases up to the second root, and then increases to zero at \(x=1\). Only the first interval can contain a positive maximum.

The comparison then has the constants
\begin{equation}\label{eq:entropy-constants}
 U_p=\E x_t,\qquad
 A_p'=\E[x_t-q_p(x_t)],\qquad
 B_p'=\begin{cases}
 (5/2)U_2 &p=2,\\
 (2+2/p)U_p &p\ge3.
 \end{cases}
\end{equation}

The constants \(A_p'\) and \(U_p\) agree up to a constant factor and are of order \(b_p/\binom{3p}p\).

\begin{lemma}[Constants of the recovery comparison]\label[lemma]{lem:entropy}
We have \(A_2'=U_2=5/33\) and \(B_2'=25/66\). For \(p\ge3\), let
\[
 r_p=\frac{(p-1)(p-2)}3\frac{\binom{3p}p}{\binom{4p}p},
 \qquad F(r)=\max_{0\le v\le1}v(1-rv).
\]
Then
\begin{equation}\label{eq:entropy-values}
 \frac{b_p}{12\binom{3p}p}
 \le \frac{b_pF(r_p)}{2\binom{3p}p}< A_p'\le U_p
 \le\frac{b_p}{2\binom{3p}p}.
\end{equation}
\end{lemma}

The proof is in \cref{app:schedule}.

The comparison also needs one moment of \(x_t\), which determines the constant \(B_p'\).

\begin{lemma}[Moment of the deletion probability]\label[lemma]{lem:entropy-moment}
For every \(p\ge2\),
\begin{equation}\label{eq:entropy-moment}
 \E\left[\frac{x_t(2-x_t)}{1-x_t}\right]\le B_p'.
\end{equation}
\end{lemma}

The proof is in \cref{app:schedule}.

The next lemma compares the value of a set \(H\) of stored records with the losses of disjoint deletions. The quantity
\(D_0\) in the lemma measures how much is lost by considering every deletion separately, always starting with the full set.

\begin{lemma}[Disjoint deletions]\label[lemma]{lem:disjoint-recovery}
Let \(Y_1,\ldots,Y_m\) partition \(S\) into sets of size at most
\(p\). Write \(Y_{-j}=S\setminus Y_j\).
For each \(e\in H\) let \(A_e\subseteq S\) have size at most
\(p-1\). Define \(H_j=\{e\in H:A_e\cap Y_j\ne\varnothing\}\)
and
\[
 \epsilon_e=\int_0^1 \pi_p(t)\,\E f(e\mid S_t\cup A_e)\,dt .
\]
Let \(I_j=I_f(Y_j;H_j\mid Y_{-j})\) and
\(D_0=f(S)-\sum_j f(Y_j\mid Y_{-j})\). Then
\[
 A_p'f(H)+(1-U_p)f(H\mid S)
 \le B_p'D_0+U_p\sum_j I_j+\sum_e\epsilon_e .
\]
\end{lemma}
\begin{proof}
Adding the \(Y_j\) one at a time gives \(D_0\ge0\), since the marginal of \(Y_j\) on the earlier blocks is at least
\(f(Y_j\mid Y_{-j})\). The proof deletes a random set of blocks and estimates the marginal value of \(H\) after the deletion in two ways.

For \(0<t<1\), draw \(Q=S_t\) and set \(x=x_t\).
An index \(j\) belongs to the set \(J\) only if \(Y_j\cap Q=\varnothing\), and in that case it is included with probability
\(x/(1-t)^{|Y_j|}\) by an independent coin.
This probability is at most one, because \(x_t\le(1-t)^p\) and
\(|Y_j|\le p\). The event \(Y_j\cap Q=\varnothing\) has probability
\((1-t)^{|Y_j|}\). The \(Y_j\)'s are disjoint,
so the indices belong to \(J\) independently with probability \(x\).
Write \(Y_J=\bigcup_{j\in J}Y_j\), and let \(\bar J\) be the
complementary index set. By construction \(Q\subseteq Y_{\bar J}\). Until we integrate over \(t\), all expectations are conditional on \(t\).

For the lower estimate, we have
\[
 \begin{aligned}
 \E f(H\mid Y_{\bar J})
 &= f(H)+\E f(Y_{\bar J}\mid H)-\E f(Y_{\bar J})\\
 &\ge f(H)+(1-x)f(S\mid H)-f(S)+x\bigl(f(S)-D_0\bigr)\\
 &= xf(H)+(1-x)f(H\mid S)-xD_0 .
 \end{aligned}
\]
For the first expectation, order the blocks once and lower bound
each remaining block's contribution by its marginal in this order.
For the second, restoring the deleted blocks gives at least their
marginals \(f(Y_j\mid Y_{-j})\), so
\(\E f(Y_{\bar J})\le f(S)-x\sum_jf(Y_j\mid Y_{-j})=f(S)-x(f(S)-D_0)\).
The last step expands
\(f(S\cup H)\) in the two possible orders, which gives
\(f(S\mid H)-f(S)=f(H\mid S)-f(H)\).

For the upper estimate, we divide the records of \(H\) according to the number of deleted blocks that meet \(A_e\). Let \(L_e=\{j:Y_j\cap A_e\ne\varnothing\}\)
and \(B=\{e\in H:|L_e\cap J|\ge2\}\).
Since the blocks are disjoint, the number of deleted indices in
\(L_e\) has the binomial distribution with \(|L_e|\) trials and
success probability \(x\). Adding trials up to \(p-1\) can only
increase the probability of two or more successes. Hence
\(\Pr(e\in B)\le q_p(x)\). We show that the expected contribution of \(B\)
after adding \(H\setminus B\) is at most \(q_p(x)f(H)\). Let the weights of the records of \(H\) be their marginals of \(f\) in a fixed order. By \cref{eq:deletion-loss},
\(f(B\mid H\setminus B)\) is at most the weight of \(B\), and the additional conditioning on \(Y_{\bar J}\) can only decrease this
value. The expected weight of \(B\) is at most \(q_p(x)\) times the total weight \(f(H)\).

Write \(u_e=f(e\mid Q\cup A_e)\).
A record with \(L_e\cap J=\varnothing\) contributes at most
\(u_e\) given \(Y_{\bar J}\), since this set contains
\(Q\cup A_e\). For \(j\in J\), let
\(B_j=\{e\in H:L_e\cap J=\{j\}\}\subseteq H_j\). Then
\[
 \begin{aligned}
 f(B_j\mid Y_{\bar J})
 &=f(B_j\mid Y_{\bar J}\cup Y_j)
       + I_f(Y_j;B_j\mid Y_{\bar J})\\
 &\le\sum_{e\in B_j}u_e + I_j
       +f(Y_j\mid Y_{\bar J})-f(Y_j\mid Y_{-j}).
 \end{aligned}
\]
The first term uses \(Q\cup A_e\subseteq Y_{\bar J}\cup Y_j\) for \(e\in B_j\).
For the second term, enlarge \(B_j\) to
\(H_j\cup Y_{J\setminus\{j\}}\) and expand the difference of marginals.
The union of \(Y_{\bar J}\) and \(Y_{J\setminus\{j\}}\) is \(Y_{-j}\), so
\[
 \begin{aligned}
 I_f(Y_j;B_j\mid Y_{\bar J})
 &\le f(Y_j\mid Y_{\bar J})-f(Y_j\mid Y_{-j}\cup H_j)\\
 &=f(Y_j\mid Y_{\bar J})-f(Y_j\mid Y_{-j})+I_j .
 \end{aligned}
\]
The sets \(B_j\) are disjoint, so we pay each \(u_e\) at most once.

To sum the terms \(f(Y_j\mid Y_{\bar J})-f(Y_j\mid Y_{-j})\), let
\(F(z)=\E f(Y_{R_z})\), where \(R_z\) includes each index independently with probability \(z\). Differentiating in each inclusion probability
separately shows that \(F'(z)\) is the sum over \(j\)
of the expected marginal of \(Y_j\) at a rate-\(z\) sample of
the other blocks. Each marginal is nonincreasing in \(z\)
by coupling the samples by common uniform priorities. Hence \(F\)
is concave and \(F'(1)=f(S)-D_0\).
Conditional on \(j\in J\), the set \(\bar J\) is a rate-\((1-x)\)
sample of the other indices. Consequently
\[
 \begin{aligned}
 \E\sum_{j\in J}
  \bigl(f(Y_j\mid Y_{\bar J})-f(Y_j\mid Y_{-j})\bigr)
 &=x(F'(1-x)-F'(1))\\
 &\le xD_0/(1-x).
 \end{aligned}
\]
The inequality follows by integrating the decreasing nonnegative
function \(F'(z)-F'(1)\) on \([0,1-x]\), since its integral over
\([0,1]\) is \(F(1)-F(0)-F'(1)=D_0\). On \([0,1-x]\) the function is at
least \(F'(1-x)-F'(1)\), which gives
\((1-x)(F'(1-x)-F'(1))\le D_0\).

The upper estimate is the sum of four parts, namely the records of \(B\), the terms \(u_e\), the terms \(I_j\) with
\(\Pr(j\in J)=x\), and the last display. Combining it with the lower estimate and collecting the coefficients
\(x+x/(1-x)=x(2-x)/(1-x)\) of \(D_0\) yields
\[
 (x-q_p(x))f(H)+(1-x)f(H\mid S)\le
   \frac{x(2-x)}{1-x}D_0+x\sum_j I_j+\sum_{e\in H}\E u_e .
\]
Integrating over \(t\) against \(\pi_p\) and using \cref{eq:entropy-constants,eq:entropy-moment} proves the claim.
\end{proof}

The witnesses that the feasibility system provides need not be disjoint. We group the records that occur in exactly the same witnesses. Such a
group can be charged to any one of its witnesses, so the comparison for disjoint sets is needed only once.

\begin{lemma}[Overlapping deletions]\label[lemma]{lem:recover-overlap}
Let \(Y_o\subseteq S\) for \(o\in T\) have size and load at most
\(p\ge2\). With \(H,A_e,\epsilon_e\) as in
\cref{lem:disjoint-recovery}, there are sets
\(H_o\subseteq\{e\in H:A_e\cap Y_o\ne\varnothing\}\)
such that each \(e\in H\) belongs to at most \(d=p-1\) of them and the following inequality holds.
Write \(I_o=f(H_o\mid S\setminus Y_o)-f(H_o\mid S)\).
With \(w=w^*_S\) and \(L=p f(S)-\sum_{o\in T}w(Y_o)\),
\begin{equation}\label{eq:recover-overlap}
 A_p' f(H)+(1-U_p)f(H\mid S)
 \le B_p'\left(L+p\sum_{o\in T} a_S(Y_o)\right)
       +U_p\sum_{o\in T} I_o+\sum_{e\in H}\epsilon_e .
\end{equation}
\end{lemma}
\begin{proof}
We first construct a partition of \(S\). For each record that occurs fewer than \(p\) times, we add a separately indexed singleton for each missing occurrence. Let
\(T^+\) be the enlarged index set. The added singletons have total weight \(L\).
For \(s\in S\) write \(J(s)=\{o\in T^+:s\in Y_o\}\), so
\(|J(s)|=p\). We partition \(S\) into the nonempty sets
\(V_J=\{s\in S:J(s)=J\}\).
Every \(V_J\) equals \(\bigcap_{o\in J}Y_o\), because membership in all the indicated sets accounts for all \(p\) occurrences.
In particular each part has size at most \(p\).

We apply \cref{lem:disjoint-recovery} to these parts. The quantity \(D_0\)
there is \(f(S)-\sum_J\ell_S(V_J)=\sum_Ja_S(V_J)\), because
\(w(S)=f(S)\). Write
\(H_J'=\{e\in H:A_e\cap V_J\ne\varnothing\}\) and
\(I_J'=f(H_J'\mid S\setminus V_J)-f(H_J'\mid S)\).
Since the weights of the parts sum to \(f(S)\), the result is
\[
 A_p'f(H)+(1-U_p)f(H\mid S)\le B_p'\sum_J a_S(V_J)+U_p\sum_J I_J'
                   +\sum_{e\in H}\epsilon_e .
\]
If \(J\) contains an added index, then \(V_J\) is a singleton.
For this part \(I_J'=\ell_S(V_J)-f(V_J\mid(S\setminus V_J)
\cup H_J')\le\ell_S(V_J)\). Since \(U_p\le B_p'\),
its total contribution is at most
\(B_p'(a_S(V_J)+\ell_S(V_J))=B_p'w(V_J)\).
Such parts consist of records with at least one missing occurrence, and
\(L\) counts the weight of each record once per missing occurrence.
Together these parts cost at most \(B_p'L\).

It remains to bound the two sums over the parts with \(J\subseteq T\). The function \(a_S=w-\ell_S\) is
nonnegative and submodular, since \(w\) is modular and \(\ell_S\) is supermodular. Thus
\(a_S(X\cap Y)\le a_S(X)+a_S(Y)-a_S(X\cup Y)\le a_S(X)+a_S(Y)\). Since \(V_J=\bigcap_{o\in J}Y_o\) and a witness \(Y_o\) contains at most \(p\) parts, iterating this inequality gives
\[
 \sum_{J\subseteq T} a_S(V_J)\le\sum_{J\subseteq T}\sum_{o\in J}a_S(Y_o)
                    \le p\sum_{o\in T}a_S(Y_o).
\]
For the second sum we assign each part \(V_J\) with \(J\subseteq T\) to a distinct \(o\in J\). To see that this is possible, join each such part to its \(p\) indices in \(T\). Each index has degree at most \(p\) since its witness contains all the adjacent parts. Any collection of parts therefore has at least as many neighboring indices as parts, so Hall's marriage theorem gives the assignment.

Set \(H_o=H_J'\) when \(V_J\) is assigned to \(o\), and \(H_o=\varnothing\) otherwise. The support \(A_e\) meets at most \(p-1\) parts since they are disjoint. Hence \(e\) occurs in at most \(p-1\) sets \(H_o\). Moreover \(V_J\subseteq Y_o\) on each assigned pair, and diminishing returns gives
\[
 I_J'\le f(H_o\mid S\setminus Y_o)-f(H_o\mid S)=I_o .
\]
Consequently \(\sum_{J\subseteq T}I_J'\le\sum_{o\in T}I_o\).
Combining these bounds proves \cref{eq:recover-overlap}.
\end{proof}

\subsubsection{Finding partners for a specified record}\label{sec:augment}

This part describes the search for partners in \cref{alg:oneMS}. On parity systems its analysis needs simultaneous control of how often a
record is deleted and of the total cost of the deletions, for one family of insertions. The next lemma obtains both bounds from a basis exchange after a weighted
scan.

\begin{lemma}[Witnesses of bounded total weight]\label[lemma]{lem:extension-budget}
For matroid \(p\)-parity let \(S'\) and \(R\) be disjoint
feasible sets, and give \(S'\) nonnegative record weights \(w\).
Write \(\pt(Q)\) for the points in a family \(Q\) of records and
\(S'_x=\{s\in S':w_s\ge x\}\).
There are witnesses for inserting each \(e\in R\) into \(S'\),
with size and load at most \(p\), whose total weight is at most
\[
 \int_0^\infty D_x(R)\,dx,\qquad
 D_x(R)=|\pt(R)|-r_M(\pt(R)\mid \pt(S'_x)).
\]
\end{lemma}
\begin{proof}
Contract a maximal set of points of \(\pt(R)\) independent over
\(\pt(S')\), leaving a set \(V\) of uncontracted points of \(R\).
Then \(\pt(S')\) is independent and spans \(V\). Starting with \(V\),
scan the individual points of \(\pt(S')\) in decreasing order of their
record weights, adding each whenever independence is preserved.
The resulting basis has size \(|\pt(S')|\), because \(\pt(S')\) is independent
and spans the restriction to \(V\cup \pt(S')\). Write \(B\) for the
rejected points. Then \(|B|=|V|\). At each level \(x>0\), exactly \(D_x(R)\) points
of \(\pt(S'_x)\) have been rejected. The accepted count on the prefix is \(r_M(\pt(S'_x)\mid \pt(R))\) in the matroid before this
last contraction, since \(V\) and the contracted points make up \(\pt(R)\).
Expanding the rank of \(\pt(S'_x)\cup \pt(R)\)
in two orders gives
\[
 |\pt(S'_x)|+r_M(\pt(R)\mid \pt(S'_x))=|\pt(R)|+r_M(\pt(S'_x)\mid \pt(R)),
\]
as both sets are independent. Hence
\(|\pt(S'_x)|-r_M(\pt(S'_x)\mid \pt(R))=|\pt(R)|-r_M(\pt(R)\mid \pt(S'_x))=D_x(R)\),
which proves the count. Hence the total weight of \(B\)
is the stated integral.

We contract the accepted points of \(\pt(S')\). Now \(B,V\) are disjoint
bases. We partition \(V\) by records and apply the partition exchange
theorem of \citet[Proposition~6]{Las15}. This gives a partition
of \(B\) whose part for each record \(e\in R\) can be replaced
by \(V\cap \pt(e)\), with the same cardinality. Lifting the contractions
restores the accepted points of \(\pt(S')\) and the contracted points of
\(\pt(R)\), which include \(\pt(e)\setminus V\). The points of \(\pt(S')\) outside
the part of \(e\), together with \(\pt(e)\), are therefore independent. Deleting all
records of \(S'\) that meet that part produces the desired
witness for \(e\). Its size is at most \(|V\cap \pt(e)|\le p\). Every record of \(S'\)
has at most \(p\) points and the parts of \(B\) are disjoint, so the
load is at most \(p\). The cost of each witness is at most the
weight of its part.
\end{proof}

Let \(S\) be the current solution and \(P\supseteq S\) the pool. Each search keeps one specified record \(o\) throughout. The
algorithm tries every \(o\in P\setminus S\) as well as each new arrival. A stored record may start a search because two stored records can be
useful together even when the current slot is empty. If \(o\) is new, it is the only arrival that the search uses.

For each \(o\), the algorithm enumerates the sets \(Y\subseteq S\) with \(|Y|\le p\) for which \(X+o\) is feasible, where
\(X=S\setminus Y\). At any step the current feasible set has the form
\[
 U=V_0\cup\{o\}\cup J_0,\qquad V_0\subseteq X,\qquad
 J_0\subseteq P\setminus(S\cup\{o\}),
\]
with \(V_0=X\) and \(J_0=\varnothing\) at the start. Write \(w_X=w_X^*\) for the Shapley weights on \(X\). For
\(0\le\delta<1/k_p\) and \(z>1\) let
\[
 b=z(1+\delta(b_p-1)),\qquad
 g=f(J_0\mid V_0+o),\qquad
 \Psi(U)=g-b w_X(X\setminus V_0).
\]
By diminishing returns, deleting a member of \(V_0\) can only increase \(g\). This separates the cost of deleting partners in
\(J_0\) from the penalty for deleting members of \(V_0\).

A step inserts one record of \(P\setminus(S\cup U)\) and deletes at
most \(p\) records from \(U-o\), preserving feasibility.
Let \(M\) be the largest feasible singleton value in \(P\cup\{o\}\).
The search takes any step that increases \(\Psi\) by more than \(\xi M/r\), where \(0<\xi<1\), and stops when none
exists. Only the final \(U\) is a candidate for the slot. All value queries are on feasible sets. At the start \(\Psi=0\), and every step increases it. Also
\(g=f(J_0\mid V_0+o)\) is at most the sum of at most \(r\) singleton values.
Since \(0\le\Psi(U)\le g\le rM\) throughout, the
search takes at most \(r^2/\xi\) steps, and none if \(M=0\).
Each step tests at most \(|P|(r+1)^p\) moves.

\begin{lemma}[Result of one search]\label[lemma]{lem:augment-trial}
Let \(w=w_S^*\), \(a_S(Y)=w(Y)-\ell_S(Y)\) and
\(\Phi=f+\delta D\). At termination,
\[
 \Phi(U)-\Phi(S)\ge f(o\mid X)-w(Y)
           +(1-\delta k_p)a_S(Y)+(1-1/z)g .
\]
Let \(B\subseteq P\setminus(S\cup\{o\})\) have size at most \(r\).
Suppose \(D_e\subseteq U-o\) are witnesses of size and load at most
\(p\) for inserting each \(e\in B\setminus J_0\) into \(U\).
Then
\[
 f(B\mid X+o)\le(p+1)g+b\tau+\xi M,\qquad
 \tau=\sum_{e\in B\setminus J_0}w_X(D_e\cap V_0).
\]
\end{lemma}
\begin{proof}
For the first bound, note that removing \(Y\) costs \(\ell_S(Y)\) in \(f\) and, by \cref{eq:D-small}, at most
\(k_p a_S(Y)\) in \(D\). Let \(R_0=X\setminus V_0\). By \cref{eq:D-large}, removing \(R_0\)
from \(X\) costs at most
\[
 (1+\delta(b_p-1))\ell_X(R_0)
     +\delta j_p\bigl(w_X(R_0)-\ell_X(R_0)\bigr)
 \le (1+\delta(b_p-1)) w_X(R_0)
\]
in \(\Phi\), since \(\delta j_p\le1+\delta(b_p-1)\). Indeed \(j_p-b_p+1\le k_p\). This follows directly for \(p=2\), and for \(p\ge3\) it follows from \(b_p\ge3p\) and \((1-1/p)^{p-1}>1/e>1/3\). The bound on \(b_p\) holds at \(p=3\) and persists because \(b_{p+1}/b_p=(4p+2)/(p+1)>2\).
By \cref{eq:D-entry}, the change of \(D\) on adding \(e\) to a set \(S'\) is at least an average of marginals of \(e\) on subsets of
\(S'\cup B_e=S'\) minus the marginal on \(S'\), so the additions cannot decrease \(D\). They increase \(f\) by
\(f(o\mid V_0)+g\ge f(o\mid X)+g\). Collecting the four changes,
\[
 \Phi(U)-\Phi(S)\ge f(o\mid X)+g-\ell_S(Y)-\delta k_pa_S(Y)
                      -(1+\delta(b_p-1))w_X(R_0).
\]
Here \(\ell_S(Y)=w(Y)-a_S(Y)\). Since \(\Psi(U)\ge0\), we have
\(bw_X(R_0)\le g\), and \(b=z(1+\delta(b_p-1))\) turns the last term into at
most \(g/z\). This gives the score bound.

For the second bound, let \(e\in B\setminus J_0\). The move that inserts \(e\) with witness \(D_e\) was tested at termination. Deleting \(D_e\cap J_0\) first costs
\(f(U)-f(U\setminus(D_e\cap J_0))\) in \(g\).
Deleting \(D_e\cap V_0\) next cannot decrease \(g\), and the marginal
of \(e\) after the deletions is at least \(f(e\mid U)\).
The penalty increases by \(b w_X(D_e\cap V_0)\). Hence
\[
 f(e\mid U)\le f(U)-f(U\setminus(D_e\cap J_0))
                   +b w_X(D_e\cap V_0)+\xi M/r .
\]
This holds because the step changes \(\Psi\) by at least
\(f(e\mid U)-\bigl(f(U)-f(U\setminus(D_e\cap J_0))\bigr)-bw_X(D_e\cap V_0)\),
and at termination this change is at most \(\xi M/r\).
We order \(U\) with \(V_0+o\) first. The ordered weights on \(J_0\)
sum to \(g\), so the deletion losses sum to at most \(pg\) by the
load bound and \cref{eq:deletion-loss}. Since \(|B|\le r\), the second assertion follows from
\[
 f(B\mid X+o)\le f(B\mid V_0+o)
  \le f(J_0\cup B\mid V_0+o)
  \le g+\sum_{e\in B\setminus J_0} f(e\mid U),
\]
by summing the preceding bound on \(f(e\mid U)\) over \(B\setminus J_0\).
\end{proof}

\subsubsection{The gain from the stored optimal records}\label{sec:warm}

We now combine the trials with several records and the searches. Fix \(0<\delta<1/k_p\) and let \(\Phi=f+\delta D\). A feasible
move from \(S\) to \(S'\) has score \(\Phi(S')-\Phi(S)\). The algorithm tests the bounded exchanges of
\cref{lem:parity-pairs,lem:exchange-groups} with all available records and the final sets of \cref{lem:augment-trial}, and it breaks
ties by a fixed order that is independent of the arrival order. Let \(\Delta_0\) be the maximum score that uses only the pool and
\(g_o\) the maximum score that uses \(o\) as the only arrival. Both maxima include zero.

For the comparison let \(C=S\cap O\), \(A=(O\cap P)\setminus S\), \(T=O\setminus P\), \(O'=A\cup T\), and \(H=A\cup C\). We order
\(A\) before \(T\) and define
\[
 v_o=f(o\mid S\cup O'_{<o})\quad(o\in O'),\qquad V=v(A)=f(H\mid S).
\]
These numbers sum to \(f(O\cup S)-f(S)\). Expanding in the induced order shows that the joint marginal of any group of
records of \(O'\) after deletions is at least the sum of their \(v_o\). Let \(w=w^*_S\) and
\(a_S(Y)=w(Y)-\ell_S(Y)\), and let \(Y_o^*\) for \(o\in O'\) be the witnesses in \cref{eq:exchange} for \(S,O\). On an exchange
system we take simultaneous witnesses. Define
\begin{equation}\label{eq:recover-RG}
 R=p f(S)+\sum_{o\in T}g_o+2|A|\Delta_0-v(O'),\qquad
 G=p f(S)-\sum_{o\in O'}\ell_S(Y_o^*).
\end{equation}
The number \(R\) is the slack of the ordinary comparison, and \(G\) is the difference between the full deletion budget and the actual losses. Since
\(\ell_S=w-a_S\) and \(w(S)=f(S)\), we can write \(G=L+J\) with
\begin{equation}\label{eq:recover-LJ}
 L=p f(S)-\sum_{o\in O'}w(Y_o^*)\ge0,\qquad
 J=\sum_{o\in O'}a_S(Y_o^*)\ge0 ,
\end{equation}
where \(L\ge0\) follows from the load bound. We also use a cover of \(S\) that gives each nonempty witness the coefficient \(1/p\) and
completes the coverage with singletons. Since \(g_1(S)-g_1(S\setminus B)=\ell_S(B)\), this cover satisfies
\begin{equation}\label{eq:recover-cover}
 pR_{1,\alpha}(S)=pf(S)-p\sum_B\alpha_B\ell_S(B)
 \le pf(S)-\sum_{o\in O'}\ell_S(Y_o^*)=G ,
\end{equation}
and \cref{eq:D-R} gives \(D(S)\le (b_p-1)G/p\).

A small value of \(R\) has two consequences. The trials with several records bound \(V\), which counts only the value that \(S\) does
not cover. The searches and the potential bound \(f(H)\), which includes the covered value. For the second bound we need the
total cost of the partners in the searches. For \(o\in O'\), consider the search that starts with \(Y=Y_o^*\), and let
\begin{equation}\label{eq:recover-anchor}
 X_o=S\setminus Y_o^*,\qquad
 m_o=f(o\mid X_o)-v_o\ge0 .
\end{equation}
Let \(A_e\) be sets as in \cref{lem:disjoint-recovery} with \(A_e=\{e\}\) for \(e\in C\). \Cref{lem:recover-overlap} for the family \(Y_o^*\) gives a set \(H_o\), and we let \(B_o=H_o\setminus\{o\}\). The witnesses avoid \(C\), so all sets
\(B_o\) lie in \(A\), and each \(e\) belongs to at most \(d=p-1\) of them. Let \(\tau_o\) be the witness cost \(\tau\) in \cref{lem:augment-trial} for
\(B=B_o\).
The total cost of all these witnesses is at most linear in \(V\), \(R\), and \(J\).

\begin{lemma}[Total cost of the partners]\label[lemma]{lem:partner-budget}
Let \((\chi_0,\gamma_0)=(1,d+1)\) for matroid \(p\)-parity and \((\chi_0,\gamma_0)=(p,pd)\) for \(p\)-exchange systems. The
witnesses \(D_e\) in \cref{lem:augment-trial} can be chosen so that
\begin{equation}\label{eq:partner-budget}
 \sum_{o\in O'}\bigl(b\tau_o-v(B_o)\bigr)
 \le (b\chi_0-1)d V+b\gamma_0 R+bp J .
\end{equation}
\end{lemma}
\begin{proof}
Let \(g_o=\Delta_0\) for \(o\in A\). In both classes we replace \(w_{X_o}\) in \(\tau_o\) by \(w\). A uniform order on \(S\)
restricts to a uniform order on \(X_o\), and the marginals of the surviving records can only increase. The increases sum to
\(f(X_o)-w(X_o)=a_S(Y_o^*)\), and the witnesses have load at most \(p\). The replacement therefore costs at most
\(p\,a_S(Y_o^*)\).

Consider first an exchange system. Let \(Z_o=X_o\cap\bigcup_{e\in B_o}Y_e^*\). By simultaneous exchange,
\((X_o\setminus Z_o)\cup\{o\}\cup B_o\) is feasible. We compare the final trial set \(U\) with this set using \cref{eq:exchange}. Each
witness avoids \(o\), and it can remove records of \(V_0\) only from \(Z_o\), since \(X_o\setminus Z_o\) belongs to the comparison set. By the load bound
and the replacement of the weights,
\[
 \tau_o\le p\,w_{X_o}(Z_o)\le p\bigl(w(Z_o)+a_S(Y_o^*)\bigr)
 \le p\sum_{e\in B_o} w(Y_e^*)+p\, a_S(Y_o^*).
\]
For \(e\in O'\) let \(q_e'=w(Y_e^*)+g_e-v_e\). The trial that inserts \(e\) alone costs at most
\(\ell_S(Y_e^*)+\delta k_pa_S(Y_e^*)\le w(Y_e^*)\) by \cref{eq:D-small} and \(\delta k_p\le1\), so \(q_e'\ge0\). Since
\(\sum_ew(Y_e^*)\le pf(S)\), we have \(\sum_e q_e'\le pf(S)+\sum_eg_e-v(O')\le R\). Moreover
\(w(Y_e^*)=q_e'-g_e+v_e\le q_e'+v_e\), and hence
\[
 bp\, w(Y_e^*)-v_e\le(bp-1)v_e+bp\, q_e'.
\]
Every \(e\) occurs in at most \(d\) sets \(B_o\), and these sets lie in \(A\). Summing over \(o\) gives
\[
 \sum_{o\in O'}(b\tau_o-v(B_o))\le d(bp-1)V+bpd\,R+bpJ ,
\]
which is \cref{eq:partner-budget} with \(\chi_0=p\) and \(\gamma_0=pd\).

Consider now a parity system. We contract the points of \(C\) and use the rank deficits \(D_x(Q)\) and their integrals, written here as
\(\bar d(Q)=\int_0^\infty D_x(Q)\,dx\), of \cref{sec:parity-pairs} for the set \(S\setminus C\) with weights \(w\). For each \(o\) we apply
\cref{lem:extension-budget} to the final trial set \(U-o\) and to \(B_o\setminus J_0\), in the original matroid contracted by the points of
\(o\) alone. The two sets are disjoint and feasible there, because \(U\) and \(B_o\cup\{o\}\) are feasible. Each \(s\in V_0\) has weight
\(w_s\), and all other members of \(U-o\) have weight zero. This gives witnesses of size and load at most \(p\) that preserve \(o\).

At a level \(x>0\), the conditioning points in the rank bound are the points of \(o\) and of the records in \(V_0\) of weight
at least \(x\). We enlarge them to the points of \(o\), all of \(C\), and the members of \(S\setminus C\) of weight at least \(x\), which
cannot increase the conditional rank. We also enlarge \(B_o\setminus J_0\) to \(B_o\), since adding points cannot decrease the difference between
cardinality and rank. In the contraction by \(\pt(C)\), let \(F_x=\pt(\{s\in S\setminus C:w_s\ge x\})\). The resulting bound at level \(x\)
is
\[
 |\pt(B_o)|-r_M(\pt(B_o)\mid F_x\cup \pt(o))
 =D_x(B_o\cup\{o\})-D_x(o),
\]
by expanding \(r_M(\pt(B_o\cup\{o\})\mid F_x)\) with \(\pt(o)\) first. Integrating over \(x\) and adding the cost of replacing the weights gives
\begin{equation}\label{eq:partner-parity}
 \tau_o\le \bar d(B_o\cup\{o\})-\bar d(o)+p\, a_S(Y_o^*).
\end{equation}

In the fixed order of \(O'\), let
\(L_e=\bar d(O'_{<e}\cup\{e\})-\bar d(O'_{<e})-\bar d(e)\). At every level the difference between cardinality and conditional rank is supermodular and vanishes on the empty set, so \(\bar d\) has the same properties and \(L_e\ge0\). By supermodularity and telescoping,
\[
 \bar d(B_o\cup\{o\})-\bar d(o)
     \le L_o+\sum_{e\in B_o}(\bar d(e)+L_e).
\]
Let \(q_e'=\bar d(e)+g_e-v_e\). By \cref{eq:rank-trial}, the scan for \(e\) alone gives a witness of cost at most \(\bar d(e)\) and size at most
\(p\). By \cref{eq:D-small} its deletion cost in \(\Phi\) is at most this weight, so \(q_e'\ge0\). Since
\(\bar d(O')\le p\, w(S\setminus C)\),
\[
 \sum_{e\in O'}(q_e'+L_e)
   = \bar d(O')+\sum_{e\in O'}g_e-v(O')\le R .
\]
As before \(\bar d(e)\le q_e'+v_e\), so \(b(\bar d(e)+L_e)-v_e\le(b-1)v_e+b(q_e'+L_e)\). Summing \cref{eq:partner-parity} and
using the multiplicity of the sets \(B_o\) gives
\[
 \begin{aligned}
 \sum_{o\in O'}(b\tau_o-v(B_o))
 &\le bp J+b\sum_{o\in O'} L_o
       +d\sum_{e\in A}\bigl((b-1)v_e+b(q_e'+L_e)\bigr)\\
 &\le bp J+(b-1)d V+b(d+1)R .
 \end{aligned}
\]
This is \cref{eq:partner-budget} for parity.
\end{proof}

The next lemma shows that a small slack \(R\) limits both the uncovered value \(V\) and the total value \(f(H)\) of the stored optimal records.

\begin{lemma}[Recovered value]\label[lemma]{lem:recovery-charge}
Let \(\lambda\) be the coefficient in \cref{eq:pair-claim} for the class in question, and use the penalty
\(b=z(1+\delta(b_p-1))\) with \(z>1\) in the search of \cref{lem:augment-trial}. Let \(\alpha_0=1-\delta k_p\), \(d=p-1\), and
\[
 \begin{aligned}
 M_1&=U_p\bigl(1+(b\chi_0-1)d\bigr),\\
 M_0&=U_p b\gamma_0+
  \max\left\{\frac{p(B_p'+U_p b)}{\alpha_0},
                 \frac{U_p(p+1)}{1-1/z}\right\},
 \end{aligned}
\]
with \((\chi_0,\gamma_0)\) from \cref{lem:partner-budget}. Then
\begin{align}
 R&\ge \alpha_0G,\qquad \lambda V\le R+p\delta(b_p-1)G,
                                                     \label{eq:recover-R}\\
 A_p'f(H)&\le M_1 V+M_0 R+
           \frac{R-\alpha_0G}{\delta}+U_p r\xi W .\label{eq:recover-H}
\end{align}
\end{lemma}
\begin{proof}
To prove \(R\ge\alpha_0G\), consider for \(e\in A\) the trial that inserts \(e\) after deleting \(Y_e^*\). \Cref{lem:D-changes}(i) gives a set \(A_e\) of size at most \(p-1\). Sampling from all of \(S\) in place of the survivors can only decrease the conditional
marginal. With \(\epsilon_e\) as in \cref{lem:disjoint-recovery}, the insertion therefore increases \(\Phi\) by at least
\[
 (1-\delta)f(e\mid S\setminus Y_e^*)+\delta\epsilon_e
   \ \ge\ v_e+\delta(\epsilon_e-v_e),
\]
since \(\epsilon_e\ge f(e\mid S)\ge v_e\). For \(e\in C\) we have \(A_e=\{e\}\) and \(\epsilon_e=0\). For \(o\in T\) we bound the
insertion by \(v_o\), since inserting a record cannot decrease \(D\). By \cref{eq:D-small}, each deletion costs at most
\(\ell_S(Y_o^*)+\delta k_p a_S(Y_o^*)\). By \cref{eq:recover-RG,eq:recover-LJ}, the deletion costs sum to at most
\(p f(S)-G+\delta k_pG\). Summing the gains of these trials over \(O'\) gives
\[
 |A|\Delta_0+\sum_{o\in T}g_o
 \ge v(O')+\delta\Bigl(\sum_{e\in A}\epsilon_e-V\Bigr)
      -pf(S)+(1-\delta k_p)G .
\]
Since \(R\) contains the larger term \(2|A|\Delta_0\), this proves
\begin{equation}\label{eq:recover-eps}
 R\ge\alpha_0G+\delta\left(\sum_{e\in H}\epsilon_e-V\right)
      \ge\alpha_0G .
\end{equation}

For the bound on \(V\), we apply the comparison for joint trials with costs that include the potential. For the cover in
\cref{eq:recover-cover} let \(q_s\) be the costs of \cref{cor:D-weights}. By \cref{eq:D-weights}, deleting a set \(Y\) costs
\[
 \begin{aligned}
 \ell_S(Y)+\delta\bigl(D(S)-D(S\setminus Y)\bigr)
 &\le\ell_S(Y)+\delta k_pa_S(Y)+\delta(b_p-1)\sum_{s\in Y}q_s\\
 &\le\sum_{s\in Y}u_s,\qquad u_s=w_s+\delta(b_p-1)q_s ,
 \end{aligned}
\]
where the last step uses \(\delta k_p\le1\) and \(a_S(Y)=w(Y)-\ell_S(Y)\). By \cref{cor:D-weights,eq:recover-cover},
\(\sum_sq_s\le G\), so the costs \(u_s\) sum to at most \(f(S)+\delta(b_p-1)G\).

We contract \(C\) and use \cref{eq:pair-claim} with costs \(u_s\), values \(v_o\), and allowance \(\Delta_0\). For parity the
contraction is on the points of \(C\), and for exchange systems the simultaneous witnesses avoid \(C\). Every trial gain is at most the corresponding
score, because inserting the group cannot decrease \(D\). Hence
\[
 \sum_{o\in T}g_o\ge v(O')-pf(S)-p\delta(b_p-1)G+\lambda V
                       -(1+\lambda)|A|\Delta_0 .
\]
As \(\lambda\le1\), the last term is at most the allowance \(2|A|\Delta_0\) in \(R\), and \(\lambda V\le R+p\delta(b_p-1)G\).

For \cref{eq:recover-H}, let \(g_o=\Delta_0\) for \(o\in A\), and let \(g_o'\) be the final partner marginal \(g\) of the search for
\(o\) that starts with \(Y=Y_o^*\). The first bound in \cref{lem:augment-trial} gives, with \cref{eq:recover-anchor},
\[
 g_o\ge v_o+m_o-w(Y_o^*)+\alpha_0a_S(Y_o^*)+(1-1/z)g_o' .
\]
We sum over \(O'\), use \(\sum_ow(Y_o^*)=pf(S)-L\), and drop a nonnegative term \(|A|\Delta_0\) to obtain
\begin{equation}\label{eq:all-anchor}
 R\ge L+\alpha_0 J+
       \sum_{o\in O'}\bigl(m_o+(1-1/z)g_o'\bigr).
\end{equation}

To bound the losses \(I_o\), we apply \cref{lem:recover-overlap} to the witnesses \(Y_o^*\) with index set \(O'\). By diminishing returns on
adding \(o\) to the two conditioning sets, and since \(f(H_o\cup\{o\}\mid S)\ge v_o+v(B_o)\),
\[
 \begin{aligned}
 I_o
 &=f(H_o\mid X_o)-f(H_o\mid S)\\
 &\le f(H_o\cup\{o\}\mid X_o)-f(H_o\cup\{o\}\mid S)\\
 &\le m_o+ f(B_o\mid X_o+o)-v(B_o).
 \end{aligned}
\]
The last step expands \(f(H_o\cup\{o\}\mid X_o)=f(o\mid X_o)+f(B_o\mid X_o+o)\) and uses \(f(o\mid X_o)=v_o+m_o\). The second
bound in \cref{lem:augment-trial} gives \(f(B_o\mid X_o+o)\le(p+1)g_o'+b\tau_o+\xi M\). Since \(|O'|\le r\) and \(M\le W\), summing over \(o\) and using
\cref{eq:partner-budget} gives
\begin{equation}\label{eq:recover-I}
 \sum_{o\in O'} I_o\le
 \sum_{o\in O'}(m_o+(p+1)g_o')+(b\chi_0-1)d V+b\gamma_0 R+bp J+r\xi W .
\end{equation}

We next show that
\begin{equation}\label{eq:recover-sum}
 B_p'(L+pJ)+U_p\sum_{o\in O'} I_o
 \le U_p(b\chi_0-1)d V+M_0R+U_p r\xi W .
\end{equation}
After \cref{eq:recover-I} is inserted, the left side contains \(L\) with coefficient \(B_p'\), \(J\) with coefficient
\(p(B_p'+U_pb)\), \(m_o\) with coefficient \(U_p\), and \(g_o'\) with coefficient \(U_p(p+1)\). The corresponding
coefficients in \cref{eq:all-anchor} are \(1\), \(\alpha_0\), \(1\), and \(1-1/z\). Each quotient is at most the maximum in \(M_0\), so
these terms sum to at most this maximum times \(R\), and the term \(U_pb\gamma_0R\) is the first part of \(M_0R\).

By \cref{eq:recover-eps}, \(\sum_e\epsilon_e\le V+(R-\alpha_0G)/\delta\). Inserting this bound and \cref{eq:recover-sum} into
\cref{eq:recover-overlap}, whose left side is \(A_p'f(H)+(1-U_p)V\), gives
\[
 A_p'f(H)\le V-(1-U_p)V+U_p(b\chi_0-1)dV+M_0R
          +\frac{R-\alpha_0G}\delta+U_pr\xi W .
\]
The coefficient of \(V\) is \(U_p(1+(b\chi_0-1)d)=M_1\), which proves \cref{eq:recover-H}.
\end{proof}

The coefficient \(\delta\) of \(D\) decreases to zero during the last part of the stream, and this decrease costs a multiple of \(D(S)\). We
therefore reserve a part \(hG\) of the gain. For \(0\le h<\alpha_0\) define
\begin{equation}\label{eq:recovery-rate}
 \begin{aligned}
 N_0&=M_0+M_1/\lambda+1/\delta,\\
 N_1&=\frac{M_0+M_1(1+p\delta(b_p-1)/\alpha_0)/\lambda}
                  {1-h/\alpha_0},\\
 \omega(\delta,h)&=\frac{A_p'}{\max\{N_0,N_1\}} ,
 \end{aligned}
\end{equation}
and let \(\omega(0,h)=0\).

\begin{lemma}[Recovered value with a reserve]\label[lemma]{lem:recover-reserve}
For \(0\le\delta<1/k_p\) and \(0\le h<\alpha_0\),
\begin{equation}\label{eq:recover-reserve}
 R-hG\ge \omega(\delta,h) f(H)-r\xi W .
\end{equation}
\end{lemma}
\begin{proof}
For \(\delta=0\) the claim is \(R\ge hG\), which follows from the first bound in \cref{eq:recover-R}, whose proof also applies to \(\delta=0\). Let
\(\delta>0\). We substitute the bound on \(V\) from \cref{eq:recover-R} in \cref{eq:recover-H}. For fixed \(R\), the right side of the result is affine in
\(G\in[0,R/\alpha_0]\), apart from the error \(U_pr\xi W\). At \(G=0\) it equals \(N_0 R\). At \(G=R/\alpha_0\) we have \((R-\alpha_0G)/\delta=0\) and
\(R-hG=(1-h/\alpha_0)R\), so it equals
\[
 \bigl(M_0+M_1(1+p\delta(b_p-1)/\alpha_0)/\lambda\bigr)R=N_1(R-hG).
\]
Since \(\max\{N_0,N_1\}(R-hG)\) is also affine in \(G\) and is at least the right side at both endpoints, it is at least the right side
throughout. Hence \(A_p'f(H)\le\max\{N_0,N_1\}(R-hG)+U_pr\xi W\). Dividing by \(\max\{N_0,N_1\}\) does not enlarge the error, because
\(N_0\ge1/\delta>k_p\ge1\) and \(U_p\le1\).
\end{proof}

\subsection{Two exchange intervals attain \texorpdfstring{\(p+1\)}{p+1}}\label{sec:two-intervals}

This subsection fixes the lengths of the two intervals and adds their gains. The first interval increases the value of the solution as in \cref{sec:smoothed}, and the last interval recovers value from the stored optimal records. Together they give the factor \(p+1\).

\subsubsection{Dividing the pass between the two exchange rules}\label{sec:ms-limit}

The algorithm uses a single seed \(S^0\) with sample mass \(\rho\) and stores the seed, every nonsample record that passes its filter,
and every winning arrival. The first exchange interval starts at \(S=S^0\) with \(z_s=0\) on every seed record. It runs the rule of
\cref{eq:price-score}, where the seed and all earlier winners remain available. The other passing records are stored but not used in this
interval. Its length is \(1-\rho-L\), with \(L\) specified below.
Each interval has \(m\ge10c\) equal slots. \Cref{lem:tail-value} applies to the first interval, because the additional storage does not affect
the comparisons.

Write \(s\) for the mass remaining after a slot of the last interval and \(u=L/m\) for its mass. The coefficient of \(D\) decreases to zero by the end of the pass. Its rate of decrease determines how much of the gain we must reserve. In particular we can decrease the coefficient by a fraction \(cu\) per slot at no cost, since the other terms in the potential are also multiplied by \(1-cu\).

We use \(z=6/5\) in the search rule. Put \(L_0=11/(20c)\) for \(p=2\) and \(L_0=1/(2c)\) for \(p\ge3\). For \(0\le s\le L_0\), put \(x=s/L_0\) and set
\begin{equation}\label{eq:recovery-schedule}
\begin{aligned}
 p=2:\quad& K=189/50,\quad cL=13/20,\quad l=1/40,\quad
 \delta(s)=s(17-7x)/20,\\
 &h(s)=\big[(17-14x)/20-3\delta(s)\big]_+,\\
 p\ge3:\quad& K=1359/500+2/p,\quad cL=\min\{c/3,2\},\\
 &\delta(s)=\frac{9ps}{10(b_p-1)},\quad h(s)=\frac9{10}(1-cs).
\end{aligned}
\end{equation}
For \(L_0<s\le L\) set \(h(s)=0\). We keep \(\delta(s)=\delta(L_0)\) if \(p=2\). For \(p\ge3\) let
\begin{equation}\label{eq:recovery-middle}
 \psi(v)=\min\{v-1/2,2/3\}\quad(v\ge1/2),\qquad
 \delta(s)=\delta(L_0)(1+\psi(cs)).
\end{equation}
The bound with \(k_p\) in \cref{eq:D-weights} lets us use a larger coefficient during the earlier slots. As \(s\) increases past \(L_0\), the slope drops by half to \(c\delta(L_0)\) and then to zero when \(\delta\) reaches \(3p/(4c(b_p-1))\). Thus \(\delta\) is nondecreasing and concave, and \(h(s)=[(b_p-1)(\delta'(s)-c\delta(s))/p]_+\). At a corner we use the left derivative, and at zero we use the right derivative.

The last interval starts without prices. A slot uses the scores of \cref{sec:warm} and selects the best positive move using the pool and at most one arrival from this slot. A passing arrival joins the pool at the end of its slot even if it loses. Since \(\delta(0)=0\), the last slot scores improvements in \(f\) itself.

The first interval reduces the shortfall of the sample by a factor \(a_K(1-\rho-L)\), with \(a_K\) from \cref{eq:tail-weights}. We compare this remaining shortfall with a lower bound on what the last interval recovers. We make the comparison even when the first interval is shorter by a length \(l\), which \cref{sec:prefix-gain} uses to improve the sample.

Write \(s_0=\log(c/(p+1/K))\). For \(p\ge3\) let \(\tau=cL\) and \(T(v)=\sum_{j=0}^{10}(-v)^j/j!\). The two changes of slope in \(\delta\) give the terms evaluated at \(1/2\) and \(7/6\) in the following integral bound. Put
\begin{equation}\label{eq:schedule-large}
\begin{aligned}
 \Psi_p&=1+\frac{21}{100}\,2^{3-p},\qquad \lambda_p=1-1/\Psi_p,\\
 \mathcal L_c&=1-\frac2c-\frac23\left(1-\frac5{2c}\right)T(1/2)
             -\frac13\left(1-\frac{19}{6c}\right)T(7/6)\\
 &\qquad-\frac{13}{18}\left(1-\frac{\tau+1}c\right)T(\tau)
            +\frac{\lambda_p}{36},\\
 J_p&=\frac{9p A_p'\mathcal L_c}{10\Psi_p c(b_p-1)},\qquad
 l_*=1-L-s_0+\frac{\log(KJ_p)+\tau}{1+pK}.
\end{aligned}
\end{equation}

Take a rational \(l\) with \(0\le l_*-l\le1/(10^4(1+pK))\).
The algorithm needs \(l\) but not the exact value of \(l_*\), and \cref{app:schedule} shows how to find such an \(l\) in polynomial time.

The value that the last interval recovers is bounded with a simple function in place of \(\omega\). Define
\begin{equation}\label{eq:under-omega}
 \underline\omega(s)=
 \begin{cases}
 A_2'\delta(s)/(1+8\delta(s)),&p=2,\\
 A_p'\delta(s)(1+\lambda_p(1-2cs))/\Psi_p,&p\ge3,\ s\le L_0,\\
 A_p'\delta(L_0)(1+2\psi(cs)/3)/\Psi_p,&p\ge3,\ s>L_0 .
 \end{cases}
\end{equation}
The next lemma shows that the recovered value is at least the remaining shortfall of the first interval, even if this interval is shorter by \(l\).

\begin{lemma}[Comparison of the two intervals]\label[lemma]{lem:schedule}
Let \(p\ge2\). For the choices in \cref{eq:recovery-schedule}, \(K<K_p\), and the statements \(0\le\delta(s)<1/k_p\),
\(0\le h(s)<1-k_p\delta(s)\), and \(\underline\omega(s)\le\omega(\delta(s),h(s))\) hold for all \(0\le s\le L\). The function \(\underline\omega\)
is nondecreasing with values in \([0,1]\). Moreover \(l\ge1/60\), \(1-L-l\ge1/2>s_0\), and
\begin{equation}\label{eq:recovery-sum}
 c\int_0^L e^{-cs}(1-s)\underline\omega(s)\,ds\ge
 D_*:= e^{-cL}a_K(1-L-l).
\end{equation}
For \(p\ge3\), \(e^{-1/10^4} J_p\le D_*\le J_p\).
\end{lemma}

The proof is in \cref{app:schedule}. It first shows that \(\underline\omega\) is a lower bound on the rate in \cref{eq:recovery-rate} and then compares the integral with \(D_*\).

\subsubsection{The gain in the last interval}\label{sec:ms-step}

We first allow exact evaluations and uncapped storage. When \(i\) slots are left after the move, let
\(s=iu\), \(\delta_i=\delta(s)\), and \(a_i^*=(1-cu)^i\). For input \(S\) and output \(S'\) write
\[
 F_i(S)=a_i^*(f(S)+\delta_i D(S)),\qquad
 G_i=(f+\delta_iD)(S')-(f+\delta_iD)(S).
\]
We denote by \(\E_i\) the expectation conditional on the seed choices, the previous winning moves, and the identities and slots of all earlier arrivals that were
added to the pool.

\begin{lemma}[One slot of the last interval]\label[lemma]{lem:partner-step}
Use the function \(\underline\omega\) of \cref{eq:under-omega}. In every slot of the last interval,
\begin{equation}\label{eq:partner-step}
 \E_i F_i(S')\ge F_{i+1}(S)+u a_i^*
 \left(W+\underline\omega(iu) f(H)-r\xi W-2r\E_iG_i\right),
\end{equation}
and \(\sum_iG_i\le2W\) on every execution.
\end{lemma}
\begin{proof}
For a record outside the pool, the history restricts only its own label. The record lost the comparisons on its label and, if this
label was an earlier nonsample label, it failed the filter of the seed. Conversely, replaying the comparisons shows by induction that these restrictions
produce the same winners and pools. By the product argument in the proof of \cref{lem:history}, the labels of different records remain independent. A
record outside the pool arrives in the current slot with conditional probability at least \(u\), since this label retains all its original mass.

The maximum score rule gives \(G_i\ge\Delta_0\). For \(o\in T\), the largest available score without \(o\) is
independent of the arrival of \(o\), is at least \(\Delta_0\), and is at most \(G_i\). \Cref{lem:best-move} with \(\tau=1\) and \(\Gamma=G=G_i\) therefore gives
\[
 \E_iG_i\ge u\sum_{o\in T}g_o-u|T|\,\E_iG_i .
\]
By \cref{eq:recover-RG} and
\(v(A\cup T)=f(O\cup S)-f(S)\ge W-f(S)\),
\[
 \sum_{o\in T}g_o=R-pf(S)+v(A\cup T)-2|A|\Delta_0
 \ge W-cf(S)+R-2|A|\,\E_iG_i .
\]
Since \(|T|+2|A|\le2r\), it follows that
\begin{equation}\label{eq:partner-gain}
 \E_i G_i\ge u\bigl(W-cf(S)+R\bigr)-2ru\,\E_i G_i .
\end{equation}

The time dependence of \(F_i\) pays for the term \(cf(S)\). It also costs part of \(R\), because
\(\delta_i\) decreases as the stream advances. The function \(\delta\) is nondecreasing and concave, so
\(\delta_{i+1}\le\delta(s)+u\delta'(s)\) and
\[
 (1-cu)\delta_{i+1}-\delta_i
 \le u(\delta'(s)-c\delta(s))\le\frac{pu}{b_p-1}h(s).
\]
The second inequality uses \(h(s)=[(b_p-1)(\delta'(s)-c\delta(s))/p]_+\) from \cref{eq:recovery-schedule}.
Multiplying by \(D(S)\le(b_p-1)G/p\) bounds this cost by \(u h(s)G\).

Since \(a^*_{i+1}=(1-cu)a_i^*\),
\[
 F_i(S')-F_{i+1}(S)
 =a_i^*\Bigl(G_i+cuf(S)-\bigl((1-cu)\delta_{i+1}-\delta_i\bigr)D(S)\Bigr).
\]
We take conditional expectations and insert \cref{eq:partner-gain}. The terms \(cuf(S)\) cancel, and the remainder is at least
\(ua_i^*(W+R-h(s)G-2r\E_iG_i)\). \Cref{lem:recover-reserve,lem:schedule} give \cref{eq:partner-step}.

For the last claim, the sum of the \(G_i\) telescopes except for the decreases of the coefficient of \(D\). Since \(D\le(b_p-1)W\) on
every feasible set, \(\sum_i G_i\le (1+(b_p-1)\delta(L))W\le 2W\).
\end{proof}

It remains to bound how much of the optimum has entered the pool. Let \(v=\E f(S^0)/W\), \(d_0=[1-cv]_+\), and \(\Delta=(2p+1)\eta\).

\begin{lemma}[Factor of the two intervals]\label[lemma]{lem:partner-end}
For \(\rho\le1/2\) and a slot of the last interval with remaining mass \(s\) after the slot,
\begin{equation}\label{eq:partner-mass}
 \E f(H)/W\ge(1-s-u)d_0-3\rho-\Delta .
\end{equation}
The expected output of the algorithm divided by \(W\) is at least
\begin{equation}\label{eq:partner-end}
 \frac1c-4\rho-\Delta-r\xi-\frac{5r+20c^2+2}{m}.
\end{equation}
\end{lemma}
\begin{proof}
We first prove \cref{eq:partner-mass}. By \cref{lem:new-seed}, the total charge of the optimal records has expectation at least
\((1-cv-\Delta)W\). Each charge is at most the fixed weight of the record and is zero if the record fails the filter. The sample has expected optimal weight
\(\rho W\). The nonsample optimal records that pass the filter therefore have expected weight at least \((d_0-\rho-\Delta)W\), which also
holds when \(cv>1\) because weights are nonnegative. Conditional on the sample, these records have independent nonsample labels. The fraction that
arrives before the current slot has expectation \(1-(s+u)/(1-\rho)\ge1-s-u-2\rho\), since \(\rho\le1/2\) and \(s+u\le1\). These records are all in
the pool, and by diminishing returns \(f(H)\) is at least their total fixed weight. This proves \cref{eq:partner-mass}. The calculation conditions only
on the sample, so we use it after averaging \cref{eq:partner-step} over the history.

To prove \cref{eq:partner-end}, we begin with the first interval. \Cref{lem:tail-value} gives an expected fraction of at least
\begin{equation}\label{eq:partner-first}
 \frac{1-a_K(1-L)d_0}{c}-\rho-\frac{r+20c^2}{m},
\end{equation}
since shortening the interval by \(\rho\) changes the coefficient by at most \(c\rho\) and \(d_0\le1\).

Let \(S_{\rm in}\) be the solution at the start of the last interval, where
\(F_m\ge a_m^* f\). We sum \cref{eq:partner-step} over \(i=m-1,\ldots,0\) and use \(u\sum_i a_i^*=(1-a_m^*)/c\) and \(F_0=f\).
Apart from errors,
\[
 \E f(S_{\rm out})\ge a_m^*\,\E f(S_{\rm in})+\frac{1-a_m^*}cW
     +u\sum_{i=0}^{m-1}a_i^*\,\underline\omega(iu)\,\E f(H).
\]
By \cref{eq:partner-first}, the first two terms are at least \((1-a_m^*a_K(1-L)d_0)W/c\) apart from errors, and \(a_m^*\le e^{-cL}\).
To bound the third term, observe that \(0\le e^{-cu}-(1-cu)\le(cu)^2/2\). Since \(cu=cL/m\le2/m\), the difference of the \(i\)th powers satisfies
\[
 0\le e^{-ciu}-a_i^*\le i(cu)^2/2\le2i/m^2 .
\]
Define
\[
 J_*=\int_0^L e^{-cs}(1-s)\underline\omega(s)\,ds .
\]
On \([iu,(i+1)u]\), the three factors in the integrand are at most \(a_i^*+2i/m^2\), \(1-(i+1)u+u\), and \(\underline\omega((i+1)u)\), respectively. All original factors lie in \([0,1]\), so replacing them one at a time costs at most the sum of the three changes. Summing the exponential errors uses \(\sum_{i=0}^{m-1}2i/m^2<1\), and the changes in \(\underline\omega\) telescope. Thus
\begin{align*}
 J_*-u\sum_{i=0}^{m-1}a_i^*(1-(i+1)u)\underline\omega(iu)
 &\le u+Lu+u\bigl(\underline\omega(L)-\underline\omega(0)\bigr)\\
 &\le(2L+L^2)/m<1/m ,
\end{align*}
where the last inequality uses \(L\le1/3\).

By \cref{eq:partner-mass}, the third term is at least \(J_*d_0 W\) apart from errors, and by \cref{eq:recovery-sum}
\[
 J_*d_0W\ge e^{-cL}a_K(1-L-l)d_0W/c
       \ge e^{-cL}a_K(1-L)d_0W/c .
\]
This cancels the negative term
in the first two terms. Since \(0\le \underline\omega(iu)\le1\) and \(\sum_iG_i\le2W\), the errors sum to at most those in \cref{eq:partner-end}.
\end{proof}

\subsection{A short interval after the sample goes below \texorpdfstring{\(p+1\)}{p+1}}\label{sec:prefix-gain}

The two intervals give the factor \(p+1\). They do not give a smaller factor if the sample has value exactly \(W/c\) and no optimal
record passes the filter. To improve this case, the sample comparisons also use the marginal that a record would have if only a random subset of its
predecessors were kept. This gives an extra credit to the winners of the sample, and a short interval of exchanges after the
sample pays for this credit.

The improvement comes from counting blocked records in two ways. One threshold is enough to bound the contribution of an optimal
record that a prefix prevents from entering. On matroid parity, however, a single bundle may lose several units of rank when we condition on the prefix, and
on an exchange system several members of a single witness may lie in the prefix. The additional units are lost if every blocked record is counted only once. We use them to pay for overlapping contributions in the sample. The comparison uses two different sets, because some of the original choices may
already have been replaced.

Let \(S\) be the ordered sample seed, \(B\) the feasible solution
at the start of an exchange slot, and \(O\) an optimum. We give the
records of \(S\) nonnegative prices \(b_s\) in nonincreasing order.
Write \(P_x=\{s\in S:b_s\ge x\}\) for \(x>0\). We say that \(o\in O\) is \emph{blocked} by \(P_x\) if \(o\in P_x\) or \(P_x+o\notin\I\), and we define
\[
 T_b=\int_0^\infty |\{o\in O:o\text{ is blocked by }P_x\}|\,dx.
\]
Give \(B\) arbitrary nonnegative prices \(u_s\), and extend both
price vectors by zero outside their sets. Let \(Y_o\) for \(o\in O\setminus B\) be the witnesses in \cref{eq:exchange} for \(B,O\), which we take to be simultaneous on
exchange systems, and let \(Y_o=\{o\}\) for \(o\in B\cap O\). These additional witnesses preserve the load bound, since the others avoid
\(B\cap O\).

\begin{lemma}[Two sets of prices]\label[lemma]{lem:two-prices}
For either class there are numbers \(d_o\ge0\) for \(o\in O\)
with the following two properties. Each \(o\) can enter \(B\)
after at most \(p\) deletions of total price at most \(d_o\),
using deletion and reinsertion for a common record. Also, for every
\(\lambda>0\),
\begin{equation}\label{eq:two-prices}
 T_b+\lambda\sum_{o\in O}\left(d_o-\max_{s\in Y_o}u_s\right)
 \le p\sum_{s\in S\cup B}\max\{b_s,\lambda u_s\},
\end{equation}
where the maximum over an empty witness is zero.
\end{lemma}
\begin{proof}
Fix \(x>0\), and let \(P=P_x\) and \(Q=\{s\in B:\lambda u_s\ge x\}\).
In each class we define a nonnegative integer \(k_o(Q)\) for \(o\in O\) and prove
\begin{equation}\label{eq:two-level}
 |\{o\in O:o\text{ is blocked by }P\}|
    +\sum_o [k_o(Q)-1]_+\le p|P\cup Q|.
\end{equation}
The lemma then follows by integrating over the levels.

On a parity system, write \(E(A)\) for the points of a family \(A\). We may give an empty bundle a private point independent of all
other points without changing feasibility. For a record set \(V\) let
\[
 k_o(V)=|E(\{o\})|-r_M(E(\{o\})\mid E(V)).
\]
This rank deficit is nondecreasing in \(V\), and a record blocked by \(P\) has \(k_o(P)\ge1\), including when it lies in \(P\). We show
that its indicator plus \([k_o(Q)-1]_+\) is at most \(k_o(P\cup Q)\). If \(k_o(Q)\ge1\), the sum is at most
\(1+k_o(Q)-1=k_o(Q)\). If \(k_o(Q)=0\), the sum is the indicator, which is at most \(k_o(P)\). By adding the bundles of \(O\) in any order
and using rank submodularity we obtain
\[
 \sum_o k_o(P\cup Q)
 \le |E(O)|-r_M(E(O)\mid E(P\cup Q))
 \le r_M(E(P\cup Q))\le p|P\cup Q|.
\]
The second inequality uses independence of \(E(O)\), which gives
\(|E(O)|-r_M(E(O)\mid F)=r_M(E(O))+r_M(F)-r_M(E(O)\cup F)\le r_M(F)\).
In particular \(P\cup Q\) need not be feasible.

On an exchange system, let \(k_o(Q)=|Y_o\cap Q|\). The records with \(k_o(Q)=0\) all fit together with \(Q\).
By simultaneous exchange, all such records outside \(B\) can enter without removing a member of \(Q\), and the common records are already
present. None of these records lies in \(Q\).
We add the members of \(P\setminus Q\) one at a time and protect only \(P\cap Q\) and the members of \(P\) added so far. A
member that is already present counts for itself. Otherwise extendibility allows the insertion with at most \(p\) deletions, since the protected
set together with the new member lies in \(P\).
Every record with \(k_o(Q)=0\) that was neither counted nor
deleted is outside \(P\) and extends \(P\), because the final set is
feasible and contains \(P\). Each of the \(|P\setminus Q|\) insertions accounts for at most \(p\) records, which are either one record that counts for itself or the at most \(p\) deleted
ones. Thus at most
\(p|P\setminus Q|\) of these records are blocked.
For a record with \(k_o(Q)\ge1\), the indicator plus \(k_o(Q)-1\) is at most
\(k_o(Q)\). These records therefore contribute at most \(\sum_o k_o(Q)\le p|Q|\), by the load bound. Adding the two
bounds and using \(|P\cup Q|=|P\setminus Q|+|Q|\) proves
\cref{eq:two-level}.

To integrate over the levels, let \(B_y=\{s\in B:u_s\ge y\}\) and \(d_o=\int_0^\infty k_o(B_y)\,dy\). On exchange systems this
is \(u(Y_o)\). For parity and \(o\notin B\), the decreasing-price
scan in \cref{eq:rank-trial} gives a deletion set of cost at
most \(d_o\), using at most \(p\) deletions even after scanning
zero-price records. For \(o\in B\cap O\) we have \(d_o\ge u_o\).
These deletion sets need not be the witnesses \(Y_o\).

In either class \(k_o(B_y)>0\) implies \(Y_o\cap B_y\ne\varnothing\).
For parity this follows because the witness leaves a feasible
insertion, or deletes \(o\) itself in the common case.
The integral of \(\ind\{k_o(B_y)>0\}\) is therefore at most
\(\max_{s\in Y_o}u_s\). We now integrate \cref{eq:two-level} over \(x\), where \(Q=B_{x/\lambda}\). Since \([k-1]_+=k-\ind\{k>0\}\) for nonnegative
integers \(k\),
\[
 \int_0^\infty[k_o(B_{x/\lambda})-1]_+\,dx
 =\lambda\int_0^\infty\bigl(k_o(B_y)-\ind\{k_o(B_y)>0\}\bigr)\,dy
 \ge\lambda\Bigl(d_o-\max_{s\in Y_o}u_s\Bigr).
\]
The integral of \(|P\cup Q|\) counts each record up to the
larger of its two prices, since \(s\in P_x\) for \(x\le b_s\) and \(s\in Q\) for
\(x\le\lambda u_s\). This gives \cref{eq:two-prices}.
\end{proof}

\subsubsection{The extra marginal from sampling a prefix}\label{sec:sample-credit}

Fix \(0<t<1\). For an ordered set \(B\) let \(B_{<s}\) be
the predecessors of \(s\) and let
\[
 w_s^B=f(s\mid B_{<s}),\qquad n_s^B=\E f(s\mid (B_{<s})_t),
 \qquad d_s^B=n_s^B-w_s^B .
\]
In this subsection, a vector evaluated at a set denotes the sum of its coordinates on this set. The ordered marginal in \(g_t\) is
\(t n_s^B\), so \(t n^B(B)=g_t(B)\le f(B)\).
The extra marginal \(d_s^B\) is nonnegative.
We also use a second set of weights. Put the sample \(B_t\) first and the remaining records last, preserve the original order
within both sets, and let \(v_s\) be the expected marginal of \(s\) in this new order. Then \(v(B)=f(B)\) and \(v(Y)\ge\ell_B(Y)\)
for every \(Y\subseteq B\), by averaging \cref{eq:deletion-loss}.
Moreover
\begin{equation}\label{eq:sample-base}
 t n_s^B\le v_s\le t n_s^B+(1-t)w_s^B=w_s^B+t d_s^B .
\end{equation}
To prove this, we distinguish whether \(s\) is sampled. With probability \(t\) it is, and then exactly its sampled predecessors precede it, so this case contributes \(tn_s^B\).
An unsampled record has at least its original predecessors before it, so its marginal is between zero and \(w_s^B\), and it
contributes between zero and \((1-t)w_s^B\).

The largest price in each witness enters \cref{eq:two-prices}. We use the full weights \(v_s\) on parity systems,
where they must cover the actual deletion costs. On exchange systems the witnesses are simultaneous and
we can use just the sampled part \(t n_s^B\). The next lemma allows an additional penalty on top of either price.

\begin{lemma}[Largest weights in the witnesses]\label[lemma]{lem:first-bonus}
Let \(Y_o\subseteq B\) be a family of size and load at most \(p\), and let \(R=p f(B)-\sum_o\ell_B(Y_o)\) and
\(a=(1-t)^p\). Then \(R\ge0\) and the following bounds hold.
\begin{enumerate}[label=(\roman*)]
\item Let \(u^0=v\) or \(u^0=t n^B\), and let \(z^B=w^B+t d^B\). For every \(q\ge0\),
\begin{equation}\label{eq:largest-base}
 \sum_o\max_{s\in Y_o}(u_s^0+qz_s^B)
 \le p u^0(B)-pt\,d^B(B)+pq f(B)+(1+q)R.
\end{equation}
\item The loss from sampling satisfies
\begin{equation}\label{eq:miss-group}
 f(B)-g_t(B)\ge a(f(B)-R/p).
\end{equation}
\end{enumerate}
\end{lemma}
\begin{proof}
The number \(R\) is nonnegative by the load bound and \(v(Y)\ge\ell_B(Y)\).

\emph{Part (i).} We add separately indexed singleton witnesses until each record occurs \(p\) times. The extra singletons only
reduce \(R\) and increase the left side of \cref{eq:largest-base}, so it suffices to prove (i) for the completed family.

For each member \(Y\) of this family and each \(s\in Y\), let
\[
 n_{s,Y}=\E f(s\mid (B\setminus Y)\cup(Y_{<s})_t),
 \qquad e_{s,Y}=n_s^B-n_{s,Y}\ge0,
\]
where the inequality follows by coupling the samples. To bound the sum of these differences, define for \(U\subseteq B\)
\[
 J(U)=p f(U)-\sum_Y f(U\cap Y\mid B\setminus Y).
\]
The function \(J\) is nondecreasing. When \(s\notin U\) is added, the first term increases by \(pf(s\mid U)\). Each of the \(p\) terms
involving \(s\) has the conditioning set \((B\setminus Y)\cup(U\cap Y)\), which contains \(U\), so it increases by at most
\(f(s\mid U)\).
We now expand \(J(B_t)\) in the original order. The record \(s\) is sampled with probability \(t\), and its predecessors in the sample are
\((B_{<s})_t\). The
first term of \(J\) contributes \(ptn_s^B\) in expectation, and the term of a
witness \(Y\ni s\) contributes \(-tn_{s,Y}\). As \(s\) lies in exactly \(p\)
witnesses of the completed family, the total is
\(t\sum_{Y\ni s}(n_s^B-n_{s,Y})\). At \(U=B\) we have
\(J(B)=pf(B)-\sum_Y\ell_B(Y)\), which is at most \(R\) since the completed
family has more witnesses. This gives
\begin{equation}\label{eq:sample-slack}
 t\sum_Y\sum_{s\in Y}e_{s,Y}=\E J(B_t)\le J(B)\le R .
\end{equation}

Fix \(s\in Y\). By monotonicity,
\[
 n_{s,Y}\le f(s\mid B\setminus Y)
 \le f(Y_{<s}+s\mid B\setminus Y)\le w^B(Y_{<s}+s).
\]
The last inequality expands the marginal in the original order, where the conditioning set of each term includes every record that preceded it in
\(B\). Subtracting \(w_s^B\) from
\(n_s^B=n_{s,Y}+e_{s,Y}\le w^B(Y_{<s})+w_s^B+e_{s,Y}\) shows that
\(d_s^B\le w^B(Y_{<s})+e_{s,Y}\).
Let \(r_s=u_s^0-t d_s^B\). For either choice of \(u^0\), \cref{eq:sample-base} gives
\(r_s\ge tn_s^B-td_s^B=t w_s^B\ge0\). Hence
\[
 \begin{aligned}
 u_s^0&\le r_s+t w^B(Y_{<s})+t e_{s,Y}\le r(Y)+t e_{s,Y},\\
 z_s^B&\le w_s^B+t w^B(Y_{<s})+t e_{s,Y}\le w^B(Y)+t e_{s,Y}.
 \end{aligned}
\]
Choose a maximizer of \(u_s^0+qz_s^B\) in each nonempty witness.
Each record occurs exactly \(p\) times, so the terms \(r(Y)+q w^B(Y)\)
sum to \(p u^0(B)-pt d^B(B)+pq f(B)\). We use only one term
\((1+q)t e_{s,Y}\) per witness. By \cref{eq:sample-slack} these terms
sum to at most \((1+q)R\), proving \cref{eq:largest-base}.

\emph{Part (ii).} We return to the original witnesses. Let \(D=B\setminus B_t\), and order \(B\setminus D\) before
\(D\).
By \cref{eq:deletion-loss} and the load bound,
\(\sum_{o:Y_o\subseteq D}\ell_B(Y_o)\le p\ell_B(D)\).
This holds because the ordered marginals of the records of \(D\) sum to
\(f(B)-f(B\setminus D)=\ell_B(D)\), and \cref{eq:deletion-loss} bounds
\(\ell_B(Y_o)\) by the part of this sum on \(Y_o\subseteq D\).
Each witness is contained in \(D\) with probability
\((1-t)^{|Y_o|}\ge a\).
Taking expectations gives
\[
 a\sum_o\ell_B(Y_o)\le p\,\E\ell_B(D)=p\bigl(f(B)-g_t(B)\bigr),
\]
and \(\sum_o\ell_B(Y_o)=pf(B)-R\). Dividing by \(p\) gives \cref{eq:miss-group}.
\end{proof}

\subsubsection{Modifying the sample and paying for replacements}\label{sec:early}

The interval immediately after the sample has length \(l\) from \cref{lem:schedule}. The sample comparison gives weight \(\beta\) to the marginal on
a sampled prefix, and the interval uses a penalty of mean \(\theta\) for removing a seed record. A deletion in the first slot can affect all
later comparisons, whereas a deletion in the last slot cannot affect any of them. The penalty therefore decreases during the
interval. The constants below separate the cost of replacing records from the cost of missing profitable insertions. The algorithm uses \(t\) and \(\beta\) for the sample and \(\theta\) and \(\rho_*\) for the penalties.

Let \(\iota=1\) for parity and \(\iota=0\) for exchange systems. For a family in both classes either analysis applies. Define
\begin{equation}\label{eq:early-parameters}
\begin{aligned}
 t&=\frac{2+\iota}{3c},\qquad a=(1-t)^p,\qquad
 d_0=1+\iota(1-t),\qquad k=1+\iota\left(1+\frac1{4pc}\right),\\
 \theta&=\min\left\{\frac{a}{2\bigl(pk(d_0-a)/t+2ad_0\bigr)},
                        \frac{p+t}{2k(1+1/l)}\right\},\\
 b_*&=\frac{1+kp\theta/t}{1-a\theta},\qquad
 C=k/t+b_*a/p,\qquad P_*=p/t+b_*,\\
 q_0&=t+\iota(1-t),\qquad P_A=pq_0/t+\iota/4+(1-a)b_*,\\
 \zeta&=b_*a(1-\theta d_0)-pk\theta d_0/t,\\
 P_F&=P_A+cC,\qquad L_*=\frac{P_*}{2\theta},\qquad
 \rho_*=\frac{P_F}{P_F+L_*},\qquad h_*=1-\rho_*/3,\\
 \Theta&=2\theta/h_*,\qquad
 \beta=\frac{c}{P_A+\max\{h_*L_*,C(1+1/l)\}+\zeta}.
\end{aligned}
\end{equation}
The second cap on \(\theta\) limits the penalty when the extra interval is short.
The coefficient \(q_0\) measures how much of a gain in \(f\) enters the prices.
It equals one for parity systems and \(t\) for exchange systems.
\begin{lemma}[Constants of the extra interval]\label[lemma]{lem:early-constants}
These constants satisfy \(2\theta\le\Theta\le 2t/p\), \(b_*<2\), \(a/2<\zeta<a\), and
\begin{equation}\label{eq:early-lambda}
 \beta\le\frac{2t}{p^2},\qquad \frac\beta t(1+\Theta)\le1,\qquad
 \beta\zeta<\frac1{cp^2}.
\end{equation}
On parity systems \(\Theta\le1/(4pc)\).
\end{lemma}

The proof is in \cref{app:schedule}.

The sample phases are those of \cref{sec:epochs} with \(J=1\). For a feasible extension of a prefix \(Q\), the
algorithm compares
\begin{equation}\label{eq:biased-comparison}
 m(e,Q)=(1-\beta)f(e\mid Q)+\beta\,\E f(e\mid Q_t).
\end{equation}
This score is nonincreasing in \(Q\) by coupling the samples. For the moment the comparisons are exact. The winning scores are rounded
up to thresholds \(a_j\) by the grid of \cref{sec:epochs} with the maximum winning score as its scale. This maximum is at most \(W\), since
each score is bounded by the corresponding feasible singleton value. The filter tests the same score against \(a_j\). Write \(S\) for the
seed and \(F=f(S)\). Let \(H\) be the total fixed weight of all sample records in \(O\), including those discarded during sampling, and
of all nonsample records in \(O\) that pass the filter.

The algorithm uses \(m\) equal slots of total mass \(l\) immediately after the sample, which shortens the first
interval of \cref{sec:ms-limit} by \(l\). It begins with \(B=S\). Each seed member has a fixed price
\begin{equation}\label{eq:early-z}
 z_s=\iota(1-t)w_s^S+t n_s^S,\qquad z(S)=\iota(1-t)F+g_t(S)\le d_0 F .
\end{equation}
The seed and all previous winners compete with the arrivals of each slot. Number the slots \(j=1,\ldots,m\) in chronological order. Let \(x_j=(m-j)/m\) be the fraction of slots after slot \(j\). The penalty in slot \(j\) is
\begin{equation}\label{eq:early-profile}
 \theta_j=m\int_{x_j}^{x_j+1/m}T(x)\,dx,\qquad
 T(x)=\Theta x(1-\rho_*+\rho_* x) .
\end{equation}
The function \(T\) is a quadratic polynomial with rational coefficients. The algorithm therefore computes each penalty exactly by evaluating a cubic at the two endpoints.

The shape of \(T\) balances two effects. A deletion in slot \(j\) can cost value in the fraction \(x_j\) of the slots, which suggests a penalty proportional to \(x_j\). A gain in slot \(j\) raises the value of the solution in the same fraction of the slots, and this uses up part of the gain in the averaged comparison. The number \(P_F\) will be the coefficient of the value in that comparison. The quadratic term in \(T\) shifts some of the penalty to the first slots, where \(P_Fx_j\) is largest.
These penalties average to \(\theta\), and in every slot they are large enough to pay for the term \(P_*x_j\) of the averaged comparison.

\begin{lemma}[Penalties in the extra interval]\label[lemma]{lem:early-penalties}
We have \(0\le T(x_j)\le\theta_j\le\Theta\) for every slot \(j\), and \(\frac1m\sum_{j=1}^m\theta_j=\theta\). Moreover
\begin{equation}\label{eq:early-joint}
 P_*x_j\le\bigl(h_*L_*+P_F(1-x_j)\bigr)\theta_j .
\end{equation}
\end{lemma}
\begin{proof}
Since \(0<\rho_*<1\), the function \(T\) increases on \([0,1]\) from zero to \(\Theta\). The number \(\theta_j\) is the mean of \(T\) over \([x_j,x_j+1/m]\), which proves the first claim. These intervals partition \([0,1]\), so
\[
 \frac1m\sum_{j=1}^m\theta_j=\int_0^1T(x)\,dx
 =\Theta\left(\frac{1-\rho_*}2+\frac{\rho_*}3\right)
 =\frac{\Theta}2\left(1-\frac{\rho_*}3\right)=\frac{\Theta h_*}2=\theta .
\]

For \cref{eq:early-joint} write \(x=x_j\). For \(x=0\) both sides are nonnegative and the left side vanishes, so let \(x>0\). From \(\theta_j\ge T(x)\) and \(P_*/\Theta=h_*P_*/(2\theta)=h_*L_*\) we get
\[
 \frac{P_*x}{\theta_j}\le\frac{P_*x}{T(x)}=\frac{h_*L_*}{1-\rho_*(1-x)} .
\]
We subtract \(h_*L_*\) and use \(h_*\le1\) and \(1-\rho_*(1-x)\ge1-\rho_*\). This gives
\[
 \frac{h_*L_*}{1-\rho_*(1-x)}-h_*L_*
 =\frac{h_*L_*\,\rho_*(1-x)}{1-\rho_*(1-x)}
 \le\frac{L_*\rho_*}{1-\rho_*}(1-x)=P_F(1-x) .
\]
The last equality holds because \(\rho_*=P_F/(P_F+L_*)\) means \(\rho_*/(1-\rho_*)=P_F/L_*\). Multiplying by \(\theta_j\) proves \cref{eq:early-joint}.
\end{proof}

We now describe the moves. For a candidate \(o\notin B\) the score is the maximum of zero and
\begin{equation}\label{eq:early-price}
 f((B\setminus Y)+o)-f(B)-\theta_j z(Y\cap S)
\end{equation}
over feasible insertions with \(|Y|\le p\). The best positive move is made. The prices stay fixed even if a record returns. In the order of
\(B\), the current seed members come first in their original relative order, followed by the other members.

Let \(V_j\) be the winning score of slot \(j\), which is zero if no move is made, and let
\(Z_j=z(Y_j\cap S)\) for its deletion set \(Y_j\), taken to be empty if there is no move. Let \(D_j\) be the set of missing seed records at the start of slot \(j\), and let \(\Delta_j\) be the increase in \(f\) during this slot. Then
\begin{equation}\label{eq:early-payment}
 \Delta_j\ge V_j+\theta_j Z_j,\qquad
 \frac1m\sum_j z(D_j)\le\sum_j x_j Z_j .
\end{equation}
The first bound holds because the score in \cref{eq:early-price} is the increase in \(f\) minus \(\theta_jZ_j\). For the second bound, each record of \(D_i\) was deleted from the current solution in some slot \(j<i\). A record deleted in slot \(j\) can belong to \(D_i\) only for the \(m-j\) slots \(i>j\). Summing the prices over these slots and dividing by \(m\) gives the factor \(x_j=(m-j)/m\).

The pool keeps every winning arrival and every passing arrival. An arrival that passes without winning can compete again only in the last interval. After
the extra slots, the prices are reset to zero, and the two intervals of \cref{sec:ms-limit} start from the current solution with all
previous winners and the seed available.

The analysis allows errors in the estimates of the sampled marginals. Let \(\eta\le1/10\) be the grid
accuracy. If a nonsample record fails the filter, we assume only that every feasible test satisfies \(m(e,S_{<j})\le a_j+4\eta W/r\), where
\(S_{<j}\) is the prefix before position \(j\). The winning comparison that is used for rounding is at most its exact score. In
\cref{eq:early-price} we allow upper estimates \(z_s\le\widehat z_s\le z_s+2\eta W/r\), extended by zero outside \(S\). Then
\cref{eq:early-payment} still holds, and \(\widehat z(S)\le z(S)+2\eta W\).

We first analyze one slot. At the start of slot \(j\) let
\[
 A=f(B)-F,\qquad D=S\setminus B,\qquad U=F-g_t(S),\qquad \lambda=\beta/t .
\]
Let \(g_o\) be the score of \(o\in O\) if it is available, with \(g_o=0\) on \(B\). We use the witnesses \(Y_o\) of \cref{lem:two-prices} and the numbers
\begin{equation}\label{eq:early-slacks}
 R_*=c f(B)-W+\sum_{o\in O} g_o,\qquad
 R=p f(B)-\sum_o\ell_B(Y_o),\qquad
 R_0=R_*+p\theta_j\bigl(z(S)+2\eta W\bigr).
\end{equation}
The next three lemmas bound \(T_b\) from below, bound the second term on the left of \cref{eq:two-prices} from below, and bound the right side of \cref{eq:two-prices}. In \cref{lem:two-prices} we give the record of \(S\) at inserting position \(j'\) the price
\(b_s=\min_{i\le j'}a_i\), so the prices are nonincreasing in the order of insertion.

\begin{lemma}[Optimal records blocked by the sample]\label[lemma]{lem:early-blocked}
With these prices,
\begin{equation}\label{eq:early-lower}
 W-F+\beta U\le H+T_b+5\eta W .
\end{equation}
\end{lemma}
\begin{proof}
Every set \(P_x\) in \cref{lem:two-prices} consists of
the first insertions of \(S\). For \(o\in O\) let \(s\) be the first inserted record after which \(o\) is blocked. By down-closure,
\(P_x\) blocks \(o\) exactly when \(s\in P_x\), which holds for \(0<x\le b_s\). The contribution of \(o\) to \(T_b\) is therefore
\(b_s\), the running minimum of the thresholds at its first blocking position. It is zero if \(o\) extends the whole seed.

In the fixed order of \(O\) let
\[
 v'_o=(1-\beta) f(o\mid S\cup O_{<o})
              +\beta\,\E f(o\mid S_t\cup O_{<o}),
\]
which is at most the fixed weight of \(o\). By coupling the samples on the two prefixes, \(v'_o\) is at most the comparison
in \cref{eq:biased-comparison} at every position up to the first blocking one. If a nonsample record \(o\) fails the filter, then
\(v'_o\le a_i+4\eta W/r\) at every such position \(i\), so \(v_o'\) is at most the part of \(o\) in \(T_b\) plus \(4\eta W/r\). If \(o\) extends the
entire seed, some position was empty, and its threshold is at most \(\eta W/r\). There are at most \(r\) such records, and the records that are
sampled or pass the filter contribute at most \(H\). Hence \(\sum_ov'_o\le H+T_b+5\eta W\).

On the other hand, expanding the two marginals over \(O\) and using monotonicity gives
\[
 \sum_ov'_o=(1-\beta)(f(O\cup S)-F)+\beta\,\E(f(O\cup S_t)-f(S_t))
 \ge W-(1-\beta)F-\beta g_t(S)=W-F+\beta U .
\]
Combining the two bounds proves \cref{eq:early-lower}.
\end{proof}

For the solution \(B\) we use the prices
\begin{equation}\label{eq:early-second-prices}
 u_s=u_s^0+\iota\theta_j\widehat z_s,\qquad
 u_s^0=\begin{cases}
 v_s&\text{on parity systems},\\
 t n_s^B&\text{on exchange systems}.
 \end{cases}
\end{equation}
Write \(X=S\cap B\). All predecessors in \(B\) of a record \(s\in X\) are original predecessors in \(S\), so
\begin{equation}\label{eq:early-monotone}
 n_s^B\ge n_s^S,\qquad w_s^B\ge w_s^S\qquad(s\in X).
\end{equation}
The next lemma bounds the costs \(d_o\) of the insertions for these prices.

\begin{lemma}[Deletion costs above the largest price]\label[lemma]{lem:early-discount}
We have \(0\le R\le R_0\), and
\begin{equation}\label{eq:early-discount}
 \sum_o\left(d_o-\max_{s\in Y_o}u_s\right)
 \ge pt\,d^B(B)-kR_0+\iota p\theta_j\bigl(z(S)-f(B)\bigr).
\end{equation}
\end{lemma}
\begin{proof}
\Cref{lem:first-bonus} gives \(R\ge0\). The score of \(o\) is at least its marginal after deleting \(Y_o\) minus the deletion loss and the
penalty. On a common record the marginal equals the loss. The marginals sum to at least \(f(O\cup B)-f(B)\ge W-f(B)\), and by the load bound
the penalties sum to at most \(p\theta_j\widehat z(S)\le p\theta_j(z(S)+2\eta W)\). Hence
\[
 \sum_og_o\ge W-f(B)-\sum_o\ell_B(Y_o)-p\theta_j\widehat z(S)
          =W-cf(B)+R-p\theta_j\widehat z(S),
\]
which means that \(R\le R_0\).

On exchange systems \(d_o=u^0(Y_o)\) and \(k=1\). We complete the family with singletons until each record occurs
\(p\) times. The left side of \cref{eq:early-discount} is unchanged, since a singleton contributes zero, and the slack \(R\) can only decrease.
The completed witness costs sum to \(p u^0(B)\), and \cref{eq:largest-base} with \(q=0\)
bounds the sum of the largest prices by \(pu^0(B)-pt\,d^B(B)+R\). The difference is at least \(pt\,d^B(B)-R_0\).

On parity systems the insertion in \cref{lem:two-prices} has loss plus penalty at most \(d_o\),
since \(v\) covers the loss of every deletion. Its marginal is at least \(f(o\mid B)\), so \(g_o\ge f(o\mid B)-d_o\) and
\[
 \sum_o d_o\ge W-f(B)-\sum_o g_o=p f(B)-R_* .
\]
For the largest prices we apply \cref{eq:largest-base} with \(q=\theta_j\) and \(v(B)=f(B)\).
On \(X\), \cref{eq:early-z,eq:early-monotone} give \(z_s\le (1-t)w_s^B+t n_s^B=z_s^B\).
Outside \(X\) the additional penalty vanishes. The errors \(\widehat z_s-z_s\) count at most \(p\) times each, and hence
\[
 \sum_o\max_{s\in Y_o}u_s
 \le p f(B)-pt\,d^B(B)+p\theta_j f(B)+(1+\theta_j)R+2p\theta_j\eta W.
\]
We subtract this from the lower bound on \(\sum_od_o\) and use \(R_*+2p\theta_j\eta W=R_0-p\theta_jz(S)\) and \(R\le R_0\). The difference is at least
\[
 pt\,d^B(B)-(2+\theta_j)R_0+p\theta_j\bigl(z(S)-f(B)\bigr).
\]
Since \(\theta_j\le\Theta\le1/(4pc)\) by \cref{lem:early-constants}, \(2+\theta_j\le k\). With \(R_0\ge0\) this proves \cref{eq:early-discount}.
\end{proof}

We next bound the sum of the larger prices and combine it with the last lemma.

\begin{lemma}[Upper bound on the blocked weight]\label[lemma]{lem:early-larger}
We have
\begin{equation}\label{eq:early-cap}
 T_b\le pF+3p\eta W+
 \lambda\bigl(p(q_0 A+z(D))+\iota p\theta_j(A+2\eta W)+kR_0\bigr).
\end{equation}
\end{lemma}
\begin{proof}
We bound \(\sum_s\max\{b_s,\lambda u_s\}\), first without the penalty
and without the rounding of the thresholds. The exact score of \(s\in S\) is \((1-\beta)w_s^S+\beta n_s^S\), and it is at least the price \(b_s\) before rounding. By \cref{eq:sample-base} and \(\beta=\lambda t\), we have \(\lambda u_s^0\le \beta n_s^B+\iota\lambda(1-t)w_s^B\).

We first show that on \(X\) both prices are bounded by
\begin{equation}\label{eq:early-both}
 \beta n_s^B+(1-\beta)w_s^S+
             \iota\lambda(1-t)(w_s^B-w_s^S).
\end{equation}
For the exact score this follows from \cref{eq:early-monotone}. The difference between \cref{eq:early-both} and the bound on \(\lambda u_s^0\) is
\begin{equation}\label{eq:early-unused}
 (1-\beta-\iota\lambda(1-t))w_s^S\ge(1-\lambda)w_s^S\ge0 .
\end{equation}

We next sum the larger prices over \(S\cup B\). On \(D\) only the exact score occurs, and on \(B\setminus S\) only the bound on \(\lambda u_s^0\). We sum the terms with \(n\), the terms with \((1-\beta)w^S\), and the terms with \(\iota\) separately. The differences \(w_s^B-w_s^S\) on \(X\) and the weights \(w_s^B\) on \(B\setminus S\) sum to \(f(B)-w^S(X)=A+w^S(D)\). The sum of the larger prices is
therefore at most
\[
\begin{aligned}
 &\beta n^B(B)+\beta n^S(D)+(1-\beta)F
                 +\iota\lambda(1-t)(A+w^S(D))\\
 &\qquad = F+\beta d^B(B)+\lambda(q_0 A+z(D)).
\end{aligned}
\]
The equality uses \(n^B(B)=F+A+d^B(B)\), \(\beta=\lambda t\), \(q_0=t+\iota(1-t)\), and \(tn^S(D)+\iota(1-t)w^S(D)=z(D)\).

We now add the penalty and the rounding. Only parity systems include a penalty in \(u\). By \cref{eq:early-lambda}, \(1-\lambda\ge \lambda\theta_j\), so
the unused part \cref{eq:early-unused} pays for \(\lambda\theta_j w_s^S\).
On these systems \(\iota=1\), and \cref{eq:early-z} gives \(\widehat z_s-w_s^S\ge t(n_s^S-w_s^S)\ge0\) for all \(s\in S\).
Thus the rest of the penalty increases the sum of the larger prices by at most
\(\iota\lambda\theta_j(z(S)-F+2\eta W)\).

Rounding increases the bound at each winning position by at most \(\eta\) times the exact score plus \(\eta W/r\).
The scores sum to \((1-\beta)F+(\beta/t)g_t(S)\le 2F\), so rounding adds at most \(3\eta W\).

We substitute these bounds in \cref{eq:two-prices} and use \cref{eq:early-discount}. The term
\(p\beta d^B(B)\) on the right cancels against \(\lambda pt\, d^B(B)\) on the left. On parity systems the terms with \(z(S)\) cancel as well, and \(\lambda p\theta_j\bigl(f(B)-F\bigr)=\lambda p\theta_jA\) remains. This is \cref{eq:early-cap}.
\end{proof}

The last three lemmas together give two bounds for one slot. The first bound controls the shortfall of the sample, and the second one bounds \(U\) from below.

\begin{lemma}[Comparison in one extra slot]\label[lemma]{lem:early-slot}
At the start of slot \(j\),
\begin{equation}\label{eq:seed-loss-budget}
\begin{aligned}
 W-cF+\beta(1+kp\theta_j/t)U
 &\le H+(3p+5+2(k+\iota)p\lambda\theta_j)\eta W\\
 &\quad+\beta\left(\frac kt R_*+\left(\frac{pq_0}t+\frac\iota4\right)A
           +\frac pt z(D)+\frac{pk\theta_j}t d_0F\right)
\end{aligned}
\end{equation}
and
\begin{equation}\label{eq:early-U}
 (1-a\theta_j)U\ge
 a(1-\theta_j d_0)F-(1-a)A-z(D)-aR_*/p-2a\theta_j\eta W.
\end{equation}
\end{lemma}
\begin{proof}
By \cref{eq:early-z},
\begin{equation}\label{eq:early-R0}
 z(S)=d_0F-U,\qquad
 R_0=R_*+p\theta_j\bigl(d_0F-U+2\eta W\bigr).
\end{equation}
By \cref{eq:early-lower,eq:early-cap},
\[
\begin{aligned}
 W-F+\beta U&\le H+pF+(3p+5)\eta W\\
 &\quad+\lambda\bigl(p(q_0A+z(D))+\iota p\theta_j(A+2\eta W)+kR_*+kp\theta_j(d_0F-U+2\eta W)\bigr).
\end{aligned}
\]
We move \(pF\) and the term \(-\lambda kp\theta_j U\) to the left. On parity systems \(p\theta_j/t\le\frac14\), because \(\theta_j\le1/(4pc)\) and \(t=1/c\). As \(A\ge0\), the term \(\iota\lambda p\theta_jA\) is at most \(\beta\frac\iota4A\). With \(\lambda=\beta/t\) this proves \cref{eq:seed-loss-budget}.

To prove \cref{eq:early-U}, we expand \(g_t(S)\) in the original order. The terms for \(X\) can only increase if we omit
\(D\), so \(g_t(S)\le g_t(X)+t n^S(D)\le g_t(B)+z(D)\). By \cref{eq:miss-group} and \(R\le R_0\),
\(f(B)-g_t(B)\ge a(f(B)-R_0/p)\). Thus
\[
 U\ge F-z(D)-g_t(B)
  \ge F-z(D)-(1-a)f(B)-\frac{aR_0}p .
\]
We insert \(f(B)=F+A\) and \cref{eq:early-R0} and move the resulting term \(a\theta_j U\) to the left, which gives
\cref{eq:early-U}.
\end{proof}

The next lemma bounds the value at the end of the extra slots. A shortfall from the improved factor must appear in the weight
\(H\) of the optimal records that were sampled or passed the filter.

\begin{lemma}[Value after the extra slots]\label[lemma]{lem:early-gain}
For either class and \(m\ge r\), the solution \(B_{\rm end}\) after the extra slots satisfies
\[
 (c-\sigma)\E f(B_{\rm end})\ge W-\frac{\E H}{1+\beta C}-20c\eta W,
 \qquad \sigma=\frac{\beta\zeta}{1+\beta C} .
\]
\end{lemma}
\begin{proof}
We take expectations in the two bounds of \cref{lem:early-slot} and average them over the \(m\) slots. An overbar denotes
this average. The variables \(F,U,H\) depend only on the sample and its comparisons, so a term with \(\theta_j F\) or \(\theta_j U\)
averages to \(\theta\E F\) or \(\theta\E U\). In particular \cref{eq:early-U} becomes
\[
(1-a\theta)\E U\ge a(1-\theta d_0)\E F
 -(1-a)\overline A-\overline{z(D)}
 -a\overline{R_*}/p-2a\theta\eta W .
\]
We multiply this bound by \(\beta b_*\). Since \((1-a\theta)b_*=1+kp\theta/t\), its left side is then the term with \(\E U\) in the average of
\cref{eq:seed-loss-budget}. After substitution, the coefficient of \(\E F\) on the left is
\(-c+\beta\zeta\), where \(\zeta=b_*a(1-\theta d_0)-pk\theta d_0/t\).
On the right the coefficient of \(\overline{R_*}\) is \(\beta C\), the coefficient of
\(\overline{z(D)}\) is \(\beta P_*\), and that of \(\overline A\) is
\(\beta P_A\). Since \(3p+5+2(k+\iota)p\lambda\theta+2\beta b_*a\theta\le20c\),
\begin{equation}\label{eq:early-average}
 W-c\E F+\beta\zeta\E F
 \le \E H+\beta C\overline{R_*}
         +\beta P_A\overline A+\beta P_*\overline{z(D)}+20c\eta W .
\end{equation}

Write \(A_*=\E f(B_{\rm end})-\E F=\sum_j\E\Delta_j\). At the start of slot \(i\) we have \(A=\sum_{j<i}\Delta_j\), so each increase \(\Delta_j\) is counted in exactly \(m-j\) slots. Hence
\[
 \overline A=\sum_j x_j\E\Delta_j,\qquad
 \overline{z(D)}\le\sum_j x_j\E Z_j
\]
by \cref{eq:early-payment}.

We next bound the average of \(\sum_og_o\). Fix a slot \(j\) and the previous winners, and let \(\E_j\) denote the conditional expectation. By \cref{lem:history}, each optimal record \(o\notin B\) is available with conditional probability at least \(u=l/m\), independently of the other records. We apply \cref{lem:best-move} to the records of \(O\setminus B\) with \(\tau=1\) and \(\Gamma=G=V_j\). Since \(g_o=0\) for \(o\in O\cap B\), the sum of the scores extends to \(O\), and
\[
 \E_jV_j\ge u\sum_{o\in O}g_o-ru\,\E_jV_j .
\]
Thus \(u\sum_og_o\le(1+ru)\E_jV_j\). We take expectations, sum over the slots, and divide by \(mu=l\). With \(m\ge r\) this gives
\[
 \overline{\textstyle\sum_og_o}\le\left(\frac1l+\frac rm\right)\sum_j\E V_j\le\left(1+\frac1l\right)\sum_j\E V_j .
\]

The gain \(\Delta_j\) now has to pay for three terms. Put \(M=\max\{h_*L_*,C(1+1/l)\}\). For each slot, \cref{eq:early-joint} and the first bound in \cref{eq:early-payment} give
\[
 \begin{aligned}
 C(1+1/l)V_j+P_*x_j Z_j
 &\le M V_j+\bigl(M+P_F(1-x_j)\bigr)\theta_j Z_j\\
 &\le\bigl(M+P_F(1-x_j)\bigr)(V_j+\theta_jZ_j)
 \le\bigl(M+P_F(1-x_j)\bigr)\Delta_j .
 \end{aligned}
\]
We add \(P_Fx_j\Delta_j\) on both sides, which turns the right side into \((M+P_F)\Delta_j\). Taking expectations and summing over the slots, we get
\[
 C\,\overline{\textstyle\sum_og_o}+P_*\overline{z(D)}+P_F\overline A
 \le (M+P_F)A_* .
\]

Since \(R_*=cF-W+cA+\sum_o g_o\) and \(P_F=P_A+cC\), moving \(cF-W\) to the left side of \cref{eq:early-average} gives
\[
 (1+\beta C)(W-c\E F)+\beta\zeta\E F
 \le \E H+20c\eta W+\beta(P_F+M) A_* .
\]
By \cref{eq:early-parameters}, \(\beta(P_A+M)=c-\beta\zeta\). The coefficient of \(A_*\) is therefore \(c(1+\beta C)-\beta\zeta\), and the coefficient of \(\E F\) on the left is the negative of this
number. As \(\E F+A_*=\E f(B_{\rm end})\), we obtain
\[
 (1+\beta C)W\le\E H+20c\eta W
   +\bigl(c(1+\beta C)-\beta\zeta\bigr)\E f(B_{\rm end}).
\]
Dividing by \(1+\beta C\) proves the lemma.
\end{proof}

\subsubsection{The value after all three intervals}

The estimate in \cref{eq:recovery-sum} pays for the shortfall of the first interval. To bound the gain beyond \(W/c\), we keep the full integral and choose the deletion probability in the comparison for each slot. The choice in \cref{eq:deletion-rate} maximizes the coefficient \(A_p'\) of the recovered value. A smaller deletion probability gives a smaller coefficient, but it also decreases \(M_0\) and \(M_1\) in \cref{lem:recovery-charge}, and the rate depends on all three numbers. We therefore lower the cap \(\xi_p\) on the deletion probability to a number \(u\).

Put \(\xi_2=1\). For \(0\le u\le\xi_p\) define
\begin{equation}\label{eq:recovery-cap}
 \begin{aligned}
 X_u&=\min\{(1-t)^p,u\}, & U(u)&=\E X_u,\\
 A(u)&=\E[X_u-q_p(X_u)],&
 B(u)&=\E\left[X_u+\frac{X_u}{1-X_u}\right],
 \end{aligned}
\end{equation}
where \(t\) has density \(\pi_p\). Let \(\omega_u(\delta,h)\) denote \cref{eq:recovery-rate} with \(A_p',U_p,B_p'\) replaced throughout by \(A(u),U(u),B(u)\), respectively. As before the rate is zero for \(\delta=0\). The summation over slots in \cref{lem:partner-end} needs a recovery rate nondecreasing in the remaining time. We therefore take an infimum over the larger remaining times and put
\begin{equation}\label{eq:sharp-rate}
 \omega_+(s)=\inf_{s\le v\le L}\ \max_{0\le u\le\xi_p}\omega_u(\delta(v),h(v)),\qquad
 R_*^+=c\int_0^L e^{-cs}(1-s)\omega_+(s)\,ds .
\end{equation}

The rate \(\omega_+\) is at least \(\underline\omega\) and satisfies the same comparison for one slot, so it can replace \(\underline\omega\).

\begin{lemma}[Choice of the deletion probability]\label[lemma]{lem:sharp-rate}
For every \(0\le u\le\xi_p\), \cref{eq:recover-reserve} holds with \(\omega_u(\delta,h)\) in place of \(\omega(\delta,h)\). The function \(\omega_+\) is nondecreasing and satisfies
\[
 \underline\omega(s)\le\omega_+(s)\le A_p'\delta(s)\le1.
\]
In particular \(R_*^+\ge D_*\), and \cref{eq:partner-step} holds with \(\omega_+\) in place of \(\underline\omega\).
\end{lemma}

The proof is in \cref{app:schedule}. The probabilities enter only the comparison. The algorithm does not have to evaluate the maximum, the infimum, or the integral.

The extra slots give the strongest guarantee when few optimal records pass the filter. The remaining intervals gain from these records, so we keep both solutions. For the choices in \cref{sec:ms-limit} let
\begin{equation}\label{eq:strict-factor}
 \begin{aligned}
 D_*&=e^{-cL}a_K(1-L-l),&
 g_*&=\frac{\sigma}{c-\sigma},&
 q_*&=\frac{c}{(1+\beta C)(c-\sigma)},\\
 \kappa_p&=\frac{R_*^+g_*}{q_*(1-D_*)+R_*^+},&
 M_p&=\frac{c}{1+\kappa_p}.
 \end{aligned}
\end{equation}
Here \(0<D_*<1\), and \(0<q_*<1\) since
\((1+\beta C)(c-\sigma)=c+\beta(cC-\zeta)>c\).
In particular \(\kappa_p>0\) and \(M_p<c\).
The three intervals together improve the fraction \(1/c\) by the factor \(1+\kappa_p\).

\begin{lemma}[Three intervals]\label[lemma]{lem:strict-end}
For \(\eta\le1/(100c)\), \(\rho\le1/2\), and \(m\ge\max\{r,10c\}\), the better of \(B_{\rm end}\) and the final solution satisfies
\begin{equation}\label{eq:strict-end}
 \frac{\E f(S_{\rm out})}{W}\ge
 \frac{1+\kappa_p}{c}
 -(c+3)\rho-21\eta-r\xi-\frac{5r+20c^2+4}{m}.
\end{equation}
\end{lemma}
\begin{proof}
Let \(h=\E H/W\). Dividing the bound in \cref{lem:early-gain} by \((c-\sigma)W/c\) and using \(20c/(c-\sigma)\le21\) from \cref{lem:early-constants}, we obtain
\begin{equation}\label{eq:strict-start}
 c\,\E f(B_{\rm end})/W-1\ge g_*-q_*h-21c\eta .
\end{equation}
The coefficient \(q_*\) leaves part of the gain from the stored records available for the comparison below.
We now follow the two intervals. In \cref{eq:tail-value} the shortened first interval has the coefficient \(a_K(1-L-l-\rho)\). Removing
\(\rho\) from the argument costs at most \(c\rho\) in the returned fraction, since \(|a'_K|\le c\). 

We next bound the optimal weight in the pool before a slot of the last interval with remaining mass \(s\) after the slot. Of the expected weight \(hW\) of the optimal records that are sampled or pass the filter, the sampled ones have expected weight at most \(\rho W\). Conditional on the sample and the comparison coins, the nonsample labels of the passing records are independent and uniform on \([\rho,1]\). Such a record has arrived before the slot with probability \(1-\frac{s+u}{1-\rho}\ge1-s-u-2\rho\), since \(\rho\le\frac12\) and \(s+u\le1\). As \(h\le1\), the pool has expected optimal weight at least
\[
 (h-\rho)(1-s-u-2\rho)W\ge\bigl((1-s-u)h-3\rho\bigr)W .
\]
The history now also contains the winners of the extra slots. The comparisons in these slots use only the seed, the previous winners, and a single new candidate, so every restriction concerns the label and the coins of one record. The product argument in the proof of \cref{lem:history} therefore applies to the longer history.

We sum \cref{eq:partner-step} with \(\omega_+\) in place of \(\underline\omega\), which is allowed by \cref{lem:sharp-rate}. The starting solution contributes with the coefficient \(a_m^*=(1-cu)^m\), where \(e^{-cL}-2/m\le a_m^*\le e^{-cL}\), and the optimum contributes \((1-a_m^*)W/c\). For the stored optimal records we get
\[
 u\sum_{i=0}^{m-1}a_i^*\,\omega_+(iu)\bigl((1-(i+1)u)h-3\rho\bigr)W .
\]
In the proof of \cref{lem:partner-end} the sum \(u\sum_ia_i^*(1-(i+1)u)\underline\omega(iu)\) was compared with an integral. That comparison uses only that the rate is nondecreasing with values in \([0,1]\), which \(\omega_+\) satisfies. The sum is therefore at least \(\int_0^Le^{-cs}(1-s)\omega_+(s)\,ds-1/m=R_*^+/c-1/m\), and the stored records contribute at least \(R_*^+hW/c\) apart from errors. With \cref{eq:strict-start}, the expected value of the final solution divided by \(W\), before errors, is at least
\[
 \frac1c+\frac{D_*}{c}(g_*-q_*h)+\frac{R_*^+}{c}h
 =\frac1c\bigl(1+D_*g_*+(R_*^+-q_*D_*)h\bigr).
\]

The errors are those of \cref{eq:tail-value,eq:partner-step} and the integral approximation in \cref{lem:partner-end}. An additional \(2/m\) pays for the lower estimate on \(a_m^*\) in the positive term. In total they are at most
\((c+3)\rho+21\eta+r\xi+(5r+20c^2+4)/m\), which also covers the error in the fraction obtained from \(B_{\rm end}\).

The better solution has expected value at least the larger of the two expectations. The function \(g_*-q_*h\) decreases in \(h\), whereas \(D_*g_*+(R_*^+-q_*D_*)h\) increases since \(R_*^+\ge D_*\) and \(q_*<1\). They agree at
\[
 h=\frac{(1-D_*)g_*}{q_*(1-D_*)+R_*^+},
\]
where their common value is \(\kappa_p\). Hence their maximum is at least \(\kappa_p\) for every \(h\), proving \cref{eq:strict-end}.
\end{proof}

The algorithm can be implemented with finite precision for every accuracy \(\varepsilon\). To obtain a factor strictly below \(c\), it suffices to take \(\varepsilon<c-M_p\). For \(p\ge3\), \cref{lem:strict-size} allows the choice \(\varepsilon=1/\bigl(32400(p+1)p^2\binom{3p}p\bigr)\).

\begin{lemma}[Finite precision with three intervals]\label[lemma]{lem:finite-strict}
Let \(\varepsilon>0\) and \(\gamma=\min\{1,\varepsilon\}/(10^6c^5)\). The algorithm with three intervals has an implementation whose output
has expected value at least \((1/M_p-30c\gamma)W\). It stores \(\widetilde O(r\operatorname{poly}(p,1/\varepsilon))\) words on every
execution.
\end{lemma}

\Cref{sec:precision-strict} contains the proof. It replaces the exact values of \(D\), of the Shapley weights, and of the sampled marginals by estimates from random samples and bounds the loss
from each replacement.

\subsection{Proof of \texorpdfstring{\cref{thm:strict}}{the strict bound} and size of the saving}\label{sec:strict-size}

\begin{proof}[Proof of \cref{thm:strict}]
\Cref{lem:early-gain,lem:strict-end} apply to both classes. By \cref{lem:finite-strict}, the implemented algorithm attains an expected fraction of at least
\(1/M_p-30c\gamma\). Since \(M_p<c\), the increase in the factor is at most
\(30c^3\gamma/(1-30c^2\gamma)<\varepsilon\).

For the running time, the bounded trials enumerate at most \(p+1\) insertions and \(p(p+1)\) deletions. The number of possible
starting deletions of the searches is at most \((r+1)^p\) per record, and each search takes polynomial time for fixed \(p\). Each value of
\(D\) is estimated by \cref{lem:D-computation}, one call at a time, and the fractional covers in the analysis are never stored. All trials
check feasibility before they query a value.

The algorithm also runs in fixed-parameter time. The cap of \cref{lem:historical-storage}, the number of slots, and the bounds on the
lengths of the searches depend only on \(r\), \(p\), and \(1/\varepsilon\). The arrivals are processed individually, and the enumerations involve only the
capped pool, the current solution, and one arrival. The dependence of the estimation time on the failure probability adds only
polynomial factors in \(\log(n+1)\).
\end{proof}

We evaluate the factors at \(p=3\) for the two MS entries of \cref{tab:comparison}.

\begin{lemma}[The factors at \(p=3\)]\label[lemma]{lem:strict-value-three}
We have \(M_3^{\rm par}<3.999999433\) and \(M_3^{\rm ex}<3.999996882\).
\end{lemma}

The proof is in \cref{app:schedule}.

The improvement over \(p+1\) is exponentially small in \(p\).

\begin{lemma}[Size of the saving]\label[lemma]{lem:strict-size}

For \(p\ge3\), in both classes,
\begin{equation}\label{eq:strict-large}
 \frac{1}{32400\,(p+1)p^2\binom{3p}p}
 <c-M_p<
 \frac{3}{8\,(p+1)p^2\binom{3p}p}.
\end{equation}
\end{lemma}

The proof is in \cref{app:schedule}.

Thus the saving has order \(1/(p^3\binom{3p}p)\), and \(M_p-h_p\) tends to one half.

\section{Lower bounds}\label{sec:lowerbounds}

This section proves \cref{thm:lower}. All constructions hide information that the algorithm needs in order to
combine records. \Cref{sec:lower} hides a repeated color and gives the bound \(p\) on both structured classes. \Cref{sec:low,sec:low-groups,sec:window} hide layers of records
and give bounds above \(p\) on general systems. \Cref{sec:hidden} hides records in blocks and gives \(h_p\) for submodular objectives. In
\cref{sec:ns-hidden}, hidden colors raise this bound to \(p+1\) for nonmonotone objectives and polynomially many queries. The constructions after \cref{sec:lower} share \cref{lem:recover-names}, which bounds the number of earlier names that an algorithm with limited memory can use.

\subsection{Unit weights: detecting a repeated color}\label{sec:lower}

This subsection proves \cref{thm:lower}(i), first for one pass and then for \(K\) passes. In the hard
instances every feasible pair consists of records with the same color, so an algorithm that finds such a pair detects a repeated color in the stream. To
make the optimum large, each record has one of \(p\) bucket indices, and a feasible set contains at most one record from each bucket. The optimum
for a repeated color is then the number of buckets that it occupies.

The source problem asks whether a random stream contains a planted value, called the \emph{needle}. We use the following form of the lower
bound of \citet{BGLWWZ24}. Their Theorem~1.9 is stated for high success probability. We state it for error at most \(0.002\), the smaller of the two thresholds in the proof of their Lemma~1.12.

\begin{lemma}[{\citealp[Theorem~1.9 and Section~5]{BGLWWZ24}}]\label[lemma]{thm:needle}
Let \(0<\theta\le1/2\). Under \(D_0\), draw \(N_0\) independent
uniform samples from \([Q]\). Under \(D_1\), first choose a uniform
\(z\in[Q]\). Independently at each position, plant \(z\) with
probability \(\theta\) and otherwise draw a fresh uniform sample
from \([Q]\). If \(N_0\le Q/100\), every \(K\)-pass, \(s_0\)-bit
algorithm that distinguishes \(D_0\) and \(D_1\) with sum of the two
distributional error probabilities at most \(0.002\) satisfies
\[
 K s_0\theta^2N_0=\Omega(1).
\]
\end{lemma}

\subsubsection{Encoding a repeated color}

For the integer \(p\ge2\) and the factor \(1\le\alpha<p\) of \cref{thm:lower}(i), let
\begin{equation}\label{eq:delta}
 \delta=\frac{p-\alpha}{\alpha(p-1)},\qquad
 \ell=\log\frac{4p}{\max\{2,p-\alpha\}} .
\end{equation}
In particular \(0<\delta\le1\) and \(\log 4\le\ell\le\log(2p)\). A record \((x,b,t)\) consists of a color \(x\in[Q]\), a
bucket \(b\in[p]\), and a tag \(t\in[n]\). The tags distinguish records whose other two fields agree. The objective is cardinality. The
common predicate accepts the empty set and satisfies
\begin{equation}\label{eq:colorfamily}
 S\in\I\quad\Longleftrightarrow\quad
 \text{the records in \(S\) have one color and distinct buckets}
 \qquad(S\ne\varnothing).
\end{equation}
We use two types of instances. In a \emph{negative} instance all colors are distinct. In a \emph{positive} instance one color \(z\) occurs on the
records of a set \(A\) that occupies at least \((p+\alpha)/2\) buckets, and the records of \(B=N\minus A\) have distinct colors different from
\(z\).

\begin{lemma}[Repeated colors]\label[lemma]{lem:color-instances}
\begin{enumerate}[label=(\roman*)]
\item On negative and positive instances, \(\I\) is an intersection of \(p\) partition matroids of rank at most \(p\). In particular it is a matroid
\(p\)-parity system and a \(p\)-exchange system.
\item Let an algorithm have expected factor \(\alpha\) in uniform order on these instances. Its output \(S\) satisfies \(|S|\le1\) on every negative instance and
\(\Pr[|S|\ge2]\ge\delta/2\) on every positive instance.
\end{enumerate}
\end{lemma}
\begin{proof}
\emph{Part (i).} On a negative instance, \(\I\) consists of the empty set and the singletons. It is the intersection of
\(p\) copies of the uniform matroid of rank one. On a positive instance let \(A_i\) be the set of records of \(A\) in bucket \(i\).
Then
\begin{equation}\label{eq:positivefamily}
 \I=\{S\subseteq A:\ |S\cap A_i|\le1\text{ for all }i\in[p]\}
         \ \cup\ \{S\subseteq N:\ |S|\le1\}.
\end{equation}
For each \(i\) we use a partition matroid with parts \(B\cup A_i\) and \(A_j\) for \(j\ne i\), where empty parts are omitted and
all capacities are one. Its rank is at most \(p\). A subset of \(A\) satisfies the constraints of all matroids exactly when it uses distinct
buckets. Two members of \(B\) violate the first part of every matroid, and a member of \(B\) together with a member of \(A_j\) violates
that part of matroid \(j\). Hence the intersection of these matroids is \cref{eq:positivefamily}.

Every intersection of \(p\) matroids is a \(p\)-matchoid and therefore a matroid \(p\)-parity system by \cref{prop:classes}. For the
simultaneous exchange property, let \(S,O\) be feasible and let \(Y_o=S\minus O\) for each \(o\in O\minus S\). There are at most \(p\) such
witnesses, and each has size at most \(p\). For nonempty \(C\subseteq O\minus S\),
\[
 \left(S\minus\bigcup_{o\in C}Y_o\right)\cup C=(S\cap O)\cup C\subseteq O ,
\]
which is feasible by down-closure. The empty exchange leaves \(S\) unchanged.

\emph{Part (ii).} On a negative instance every feasible set has at most one record. On a positive instance let \(A\) occupy
\(k\ge(p+\alpha)/2\) buckets. One record from each occupied bucket attains the optimum \(k\), and the output has at most \(p\) records in every case.
Hence
\begin{equation}\label{eq:detect}
 \frac{p+\alpha}{2\alpha}\le\frac{k}{\alpha}\le\E|S|
 \le 1+(p-1)\Pr[|S|\ge2].
\end{equation}
The left side minus one is \((p-\alpha)/(2\alpha)=(p-1)\delta/2\). Subtracting one and dividing by \(p-1\) proves the claim.
\end{proof}

\subsubsection{A detector from copies of the algorithm}

We now build a detector for the needle problem from copies of the given algorithm for the constrained problem. The construction also applies to several passes, where each copy
scans the same block in the same order on every pass. Assume \(n\ge2p\ell\), so that \(\theta=p\ell/n\) is allowed in \cref{thm:needle}. A
source stream of length \(N_0=Rn\) is divided into \(R\) consecutive blocks. For each block we draw a uniform permutation of
\([n]\) for the tags and \(n\) independent uniform bucket indices, independently of the source and of the copies. A separate copy of the given
algorithm reads the source symbols of each block as colors. The detector accepts if the output of some copy has at least two records. We
use the parameters
\begin{equation}\label{eq:needle-parameters}
 R=\left\lceil8\log(10^4)/\delta\right\rceil,\qquad
 Q=\left\lceil10^5 R n^2\right\rceil,\qquad N_0=Rn .
\end{equation}

The given algorithm has a guarantee only on the instances described above. To define the detector on every block, we retain the \(2^s\) memory
states of the algorithm and add one absorbing rejection state. An undefined transition or a memory overflow leads to this state, and so does any undefined
probability mass of a randomized transition. This leaves the behavior on every promised instance unchanged. On other blocks, an oracle call is answered
by the predicate \cref{eq:colorfamily} and the cardinality of the submitted records, which requires no access to the set of colors in the block.

\begin{lemma}[Detector]\label[lemma]{lem:detector}
There is a fixed choice of all tags and buckets for which the sum of the two error probabilities of the detector for \(D_0\) and
\(D_1\) is below \(0.002\).
\end{lemma}
\begin{proof}
We show that a block is a positive instance with probability at least \(1/4\). Fix the needle \(z\) under \(D_1\). Let \(M\) count the buckets in
a given block that contain no planted position. A position is planted in a given bucket with probability \(\theta/p\), independently between
positions. Summing over the buckets gives
\begin{equation}\label{eq:binomial}
 \E[M\mid z]=p(1-\theta/p)^n
 \le p e^{-n\theta/p}=p e^{-\ell}=\frac{\max\{2,p-\alpha\}}4 .
\end{equation}
By Markov's inequality, \(M<\max\{1,(p-\alpha)/2\}\) with probability at least \(1/2\). If the maximum is one, then \(M=0\).
Otherwise \(p-M>(p+\alpha)/2\). In both cases at least \((p+\alpha)/2\) buckets are occupied.

Conditional on the planted positions and their buckets, the remaining colors are independent and uniform. A pair of these background
positions collides with probability \(1/Q\), and a background color equals \(z\) with probability \(1/Q\). The probability of any such
collision is at most \((\binom n2+n)/Q\le n^2/Q\le1/2\), since \(Q\ge2n^2\). Without a collision, the records of color \(z\) are exactly the
planted ones, and the block is a positive instance.

\Cref{lem:color-instances}(ii) applies to each fixed set of records in uniform order. To verify this
condition, we condition on the event that enough buckets are occupied and that there is no background collision, but not on the positions of
the planted records. For fixed \(z\), permuting the positions preserves this event and the joint distribution of the planting decisions, colors,
buckets, and tags. Given the unordered set of tagged records, all its \(n!\) orders therefore have equal probability, where the tags
make the records distinct. Hence a copy accepts its block with probability at least
\(\frac14\cdot\frac\delta2=\frac\delta8\) for every fixed needle.

Under \(D_1\), conditional on the needle, the blocks and their auxiliary randomness are independent. The probability that
all copies reject is at most \((1-\delta/8)^R\le e^{-\delta R/8}\le10^{-4}\). Under \(D_0\), acceptance requires a color collision within some
block, which has probability at most \(R\binom n2/Q\le 1/(2\cdot10^5)\).

Let \(\omega\) denote all choices of tags and buckets, and let \(e_0(\omega)\) and \(e_1(\omega)\) be the two error
probabilities for fixed \(\omega\), averaged over the source stream and the coins of the copies. The two bounds give
\(\E_\omega[e_0(\omega)+e_1(\omega)]\le10^{-4}+1/(2\cdot10^5)<0.002\). Hence some fixed choice \(\omega^*\) has a sum below \(0.002\).
\end{proof}

We now bound the space for one pass.

The source model permits transition functions that depend on the pass and the position. Section~2 of \citet{BGLWWZ24} writes the
memory update at position \(j\) of pass \(i\) as
\begin{equation}\label{eq:transition}
 m_{i,j}=F_{i,j}(x_j,m_{i,j-1},r_{i,j}),
\end{equation}
where \(x_j\) is the input symbol, \(m_{i,j-1}\) is the preceding state, and \(r_{i,j}\) is private randomness. The fixed tags and
buckets of \cref{lem:detector} can therefore be constants of the functions \(F_{i,j}\).

\begin{proof}[Proof of \cref{thm:lower}(i) for one pass]
For \(n<2p\ell\) we have \(\delta n/(p^2\ell^2)\le2/(p\ell)\le1\), so \(s+1\ge1\) is sufficient. For \(n\ge2p\ell\) we use the detector of
\cref{lem:detector}. The position \(j\) determines the block, the position within that block, and the tag and bucket in \(\omega^*\).
The feasibility answer in \cref{eq:colorfamily} and the objective value are functions of the queried records. The transition function can compute both
from the current record and the records that the copy reconstructs from its state.

Only one copy is active at a time. At the end of a block the detector updates a bit that indicates whether any copy has accepted and starts a new copy
on the next block. The copy uses at most \(s+1\) bits, so the detector uses at most \(s+2\). Since
\(\theta^2N_0=(p\ell/n)^2Rn=p^2\ell^2R/n\), \cref{thm:needle} gives
\[
 (s+2)p^2\ell^2 R/n=\Omega(1).
\]
As \(s+2\le2(s+1)\) and \(R=O(1/\delta)\),
\begin{equation}\label{eq:quant-lower-one-pass}
 s+1=\Omega\left(\frac{\delta n}{p^2\ell^2}\right).
\end{equation}
For fixed \(p,\alpha\) the right side is linear in \(n\). By \cref{eq:needle-parameters}, the three fields of a record use
\(O_{p,\alpha}(\log n)\) bits in total. The hard instances belong to both classes by \cref{lem:color-instances}(i).
\end{proof}

We now extend the bound to several passes. A one-pass detector can discard the memory of a block when it reaches the next block. With \(K\) passes, each copy must resume its
computation at the start of its block on the next pass. The detector therefore stores the states of all copies, which gives a second factor
of \(R\) in the space bound.

\begin{proof}[Proof of \cref{thm:lower}(i) for \(K\) passes]
Let \(\delta,\ell\) be as in \cref{eq:delta}. For \(n<2p\ell\), \(\delta^2 n/(p^2\ell^2)\le2/(p\ell)\le1\), so
\(K(s+1)\ge1\) gives the claim. For larger \(n\) we use \(\theta=p\ell/n\) and the detector above with the parameters in
\cref{eq:needle-parameters} and one \(K\)-pass copy per block.

The tag and bucket assigned to a position stay fixed on all passes. Conditional on the event that a block
is a positive instance, its order on the first pass is uniform given the set of tagged records. This was shown in the proof of \cref{lem:detector}, and it does not depend on the number of passes. On later passes the copy
sees exactly this order again, which is the repeated-pass model of \cref{thm:lower}(i). \Cref{lem:color-instances}(ii) therefore still applies, and a copy
accepts with probability at least \(\delta/8\) under \(D_1\) for each fixed needle. Under \(D_0\), a block with distinct colors gives an output of
size at most one, regardless of the number of passes. Given the needle, the \(R\) blocks are independent. Under \(D_1\) all copies therefore reject with probability at most \((1-\delta/8)^R\le10^{-4}\). Under \(D_0\) some block has a color collision with probability at most \(R\binom n2/Q\le1/(2\cdot10^5)\). The sum of the two error probabilities, averaged over the tags and buckets, is below \(0.002\), and hence it is below \(0.002\) for some fixed choice \(\omega^*\) of tags and buckets.

The detector makes \(K\) scans of the source stream. At position \((b-1)n+j\) of each pass, it obtains the tag
and bucket for position \(j\) of block \(b\) from the transition function in \cref{eq:transition}, appends them to the current color, and
updates only copy \(b\). Between two visits to the block the state of the copy does not change. By induction over the visits, its final
state has the same law as in a separate \(K\)-pass run. After the last pass the detector accepts if some copy outputs at least two records.

For the space bound, each copy has at most \(s+1\) bits including the rejection state, and one additional bit combines the outputs.
\Cref{thm:needle} gives
\[
 K\bigl(R(s+1)+1\bigr)\frac{p^2\ell^2 R}{n}=\Omega(1).
\]
Since \(R(s+1)+1\le2R(s+1)\) and \(R=O(1/\delta)\),
\begin{equation}\label{eq:quant-lower}
 K(s+1)=\Omega\left(\frac{n}{p^2\ell^2R^2}\right)
       =\Omega\left(\frac{\delta^2 n}{p^2\ell^2}\right).
\end{equation}
For fixed \(p,\alpha\) this is \(\Omega_{p,\alpha}(n)\), with the same record length as in the one-pass construction.
\end{proof}

\subsection{Linear objectives: single layers of slots}\label{sec:low}

This subsection and the next two prove \cref{thm:lower}(ii). The construction adapts the layers of different weights and the hidden record types in the
adversarial-order construction of BFLS~(Section~6). In adversarial order a layer can be presented before it is recognizable. In random order the algorithm may recognize a useful record early enough to
store it. We therefore arrange that recognizing the records of one layer requires a sufficiently valuable set of records from earlier
layers. The time needed to assemble such a set limits how many records the algorithm can recognize.

Each layer contains groups of records, and every group is divided
into slots of \(p\) records each. A solution that does not use the hidden types earns
one place per occupied slot, regardless of how many records of
that slot it contains. For a fixed time \(u\), the probability that all \(p\) records
of a slot miss \([u,t]\) is \((1-t+u)^p\) for \(u\le t\le1\).
Thus the wait from \(u\) until the next arrival, censored at
\(1-u\), has the law of the first waiting time in \cref{eq:intro-wait}
with the same censoring. In the proof we compare the progress
of the algorithm with a deterministic schedule of such times \(u\).
This lets us use the formula even though the algorithm chooses
its queries adaptively.

We first count the occupied slots in a prefix of each layer. This gives the bound for unrestricted computation at \(p\ge3\). In \cref{sec:low-groups} we group the layers to prove the polynomial query bound at \(p\ge3\) and the unrestricted bound at \(p=2\). In \cref{sec:window} we return to single layers and change which slots we count to obtain the polynomial query bound at \(p=2\).

\subsubsection{The progress through the layers}
Write \(k(t)=p(1-t)^{p-1}\) for \(0\le t\le1\) and
\((k*f)(t)=\int_0^t k(t-u)f(u)\,du\). Conditioning on one increment in \cref{eq:intro-wait} gives \(F_j=k*F_{j-1}\)
for \(j\ge1\), and summing over \(j\) gives
\begin{equation}\label{eq:slot-renewal}
 V=1+k*V .
\end{equation}
The density of \(T_j\) satisfies
\(F_j'(t)\le p^j t^{j-1}/(j-1)!\) by integration over a simplex. The derivatives therefore sum uniformly
to \(V'\), and differentiating \cref{eq:slot-renewal} gives \(V'=k+k*V'\).

The density \(V'\) of the partial sums lies between \(p\) and \(p+2\).

\begin{lemma}[Density of the partial sums]\label[lemma]{lem:density}
Let \(p\ge2\) and \(h(t)=pt(1-t)^{p-1}\). Then
\begin{equation}\label{eq:density-renewal}
 V'=p+h+V'*h ,
\end{equation}
and \(p\le V'(t)\le p+2\) for \(0\le t\le1\).
\end{lemma}
\begin{proof}
Since \(\int_0^tk(u)\,du=1-(1-t)^p\), subtracting \(p\) from \(V'=k+k*V'\) gives
\[
 V'-p=k-p+k*p+k*(V'-p)=k-p(1-t)^p+k*(V'-p)=h+k*(V'-p),
\]
where the last step uses \(p(1-t)^{p-1}-p(1-t)^p=pt(1-t)^{p-1}\).
Iterating this identity, we obtain \(V'-p=h+\sum_{j\ge1}k^{*j}*h\), where \(k^{*j}\) is the \(j\)-fold convolution power. The remainder tends to zero uniformly by the factorial bound on the densities. The same bound shows that \(\sum_{j\ge1}k^{*j}=V'\), which proves \cref{eq:density-renewal}.

As \(h\) and \(V'\) are nonnegative, \(V'\ge p\). For the upper bound, \(\int_0^1h=p\cdot\frac{(p-1)!}{(p+1)!}=\frac1{p+1}\). The maximum of \(h\) is attained at \(t=1/p\) and equals \((1-1/p)^{p-1}=(1+\frac1{p-1})^{-(p-1)}\le\frac12\) by Bernoulli's inequality. The maximum \(M\) of \(V'\) therefore satisfies
\[
 M\le p+\frac12+\frac M{p+1},\qquad\text{so}\qquad
 M\le\frac{p+1}p\left(p+\frac12\right)=p+\frac32+\frac1{2p}\le p+2 .\qedhere
\]
\end{proof}

We use \(m\) layers and raise the target by \(c=1/m\) at each layer. In units of \(c\), the weight of the slots that are recognizable at
time \(t\) will be at most \(V(t)\) up to discretization errors.
By \cref{eq:slot-renewal}, the expected weight of the slots that have an arrival after they became recognizable will then be about \((k*V)(t)=V(t)-1\). Set
\[
 \mathcal A(t)=cV(t),\qquad \mathcal B(t)=c\,(V(t)-1),\qquad
 d_i(t)=ic-\mathcal B(t)\quad(0\le i\le m),
\]
put \(J'=p\int_0^1\mathcal A(t)\,dt=cpI_p\), and take \(m>V(1)\), so that \(\mathcal A(1)<1\).

The total weight allowed in the layers has to satisfy two requirements. The \(p\)-system property needs a weight above \(1+p(V(1)-1)/(p-1)\), and with an unrestricted number of queries we need a weight above
\begin{equation}\label{eq:layer-costs}
 H_{\rm mem}=1+pI_p
\end{equation}
to make room for repeated arrivals in a slot. For \(p\ge3\) the second requirement is the stronger one. Indeed \cref{lem:renewal}(ii) gives
\[
 \frac{V(1)-1}{p-1}\le\frac{p+1}{p-1}\le2<\frac{14}5\le\frac{p+3}{2}-\frac1{p+2}\le I_p .
\]
The next lemma gives the lower bound for finitely many layers. Its factor tends to \(p+1/I_p\) as \(m\) increases.

\begin{lemma}[Finite layers]\label[lemma]{le:layer-family}
For \(p\ge3\) and every integer \(m>V(1)\), the conclusion of \cref{thm:lower}(ii) for an unrestricted number of queries holds with \(B_{\rm mem}\) replaced
by \(pH_{\rm mem}/(H_{\rm mem}-d_m(1))\).
\end{lemma}

We first specify the layers and their feasibility tests. The proof then bounds how many slots the algorithm can occupy by each time in the pass.

\subsubsection{The instance}
Choose rational numbers \(1<\kappa<p\) and
\(u>\mathcal A(1)\), and
let \(w_1,\ldots,w_m\) be rational numbers satisfying
\begin{align}
 w_i&>\frac{\kappa u-c}{\kappa-1},\label{eq:layer-weight}\\
 w_i&>J'+u-\mathcal B(1).\label{eq:observed-cap}
\end{align}
The first condition is used for the \(p\)-system property and the second for the repeated arrivals.
Write \(D_i=u/w_i\), \(g_i=c/w_i\), and \(H=\sum_i w_i\). As \(c\le\mathcal A(1)<u\), the right side of \cref{eq:layer-weight} is greater than \(u\), and rearranging \cref{eq:layer-weight} gives
\begin{equation}\label{eq:unconditional-layer}
 0<g_i\le D_i<1,\qquad 1-g_i<\kappa(1-D_i).
\end{equation}
As \((\kappa,u)\) approaches \((p,\mathcal A(1))\),
the lower limits in \cref{eq:layer-weight,eq:observed-cap} approach \(c(1+p(V(1)-1)/(p-1))\) and
\(cH_{\rm mem}\), respectively. The second limit is larger, as shown above. Since \(cm=1\), we can take
\(H\) arbitrarily close to \(H_{\rm mem}\).
Fix a rational spacing \(\delta>0\) such that all \(D_i/\delta\)
and \(g_i/\delta\) are integers, and an integer \(L\ge1\) that will divide the arrival times into intervals.

Put \(N=\lfloor n/m\rfloor\), and let each of the \(m\) layers have \(N\) or
\(N+1\) records. A record of layer \(i\) has weight \(w_i/M_i\),
where \(M_i=C_i M\). The integer \(C_i\) clears the denominators
of \(\kappa,\delta,\kappa\delta\), so that all counts below are integers. We choose the \(C_i\)
successively so large that
\begin{equation}\label{eq:sep}
 \kappa\sum_{j<i}M_j\le(p-\kappa)(1-D_i)M_i.
\end{equation}
These choices do not depend on the common multiplier \(M\), which is a large constant. For large \(n\) all sets below fit in their layers.

Layer \(i\) has one group for each index
\(\delta,2\delta,\ldots,D_i\). A group consists of \(\delta M_i\)
slots of \(p\) records each, and the remaining records of the layer are \emph{ungrouped}. The records are assigned uniformly to the slots
and to the ungrouped part subject to these sizes. Some records are \emph{good}. In
each group we choose a uniform subset of \(\kappa\delta M_i\) good
records, and we choose \(\kappa(1-D_i)M_i\) good records uniformly
among the ungrouped records. All these choices are
independent. A record displays only its layer and its name. The names are given by
a uniform injection into \([n^4]\) that is independent of all other choices.

We next define the feasible sets. For a set \(S\) let \(S_i\) denote its records of layer \(i\), and let
\[
 x_i(S)=\sum_{j\le i}w_j(1-|S_j|/M_j),\qquad x_0(S)=0 .
\]
Thus \(x_i(S)\) is the weight that is missing in the first \(i\) layers. Layer \(i\) has one test for each index \(z\in\{0,\delta,\ldots,D_i\}\). The test at \(z\) is \emph{active} for \(S\)
if
\begin{equation}\label{eq:active}
 w_i z\le\max\{c,ic-x_{i-1}(S)\}.
\end{equation}
In particular every test with \(z\le g_i\) is active for every set.

Let \(P_i(z,S)\) be the number of slots in groups with index at most \(z\) that meet \(S_i\). The \emph{ordinary test} at \(z\) is
\begin{equation}\label{eq:tail}
 |S_i|-P_i(z,S)\le(1-z)M_i.
\end{equation}
At \(z=0\) this is the size limit \(|S_i|\le M_i\).
Let \(A_i(z,S)\) consist of all members of \(S_i\) except those
that are the only selected member of a slot in a group with index at most \(z\).
A set passes an active test at \(z\) if it satisfies \cref{eq:tail}
or if every record of \(A_i(z,S)\) is good. The second possibility is called the \emph{alternative}. At \(z=0\) it requires that all of \(S_i\)
is good. A set is feasible if it passes every active test.

Removing a record can only increase the numbers \(x_i(S)\), so it does not activate a test. It does not increase
\(|S_i|-P_i(z,S)\), and it can only shrink \(A_i(z,S)\).
The system is therefore down-closed. Layer \(i\) has \(\kappa M_i\) good
records, and by the test at zero a feasible set has at most \(\kappa M_i\) records
of this layer. The set of all good records is feasible.
Hence the rank is \(r=\kappa\sum_i M_i\), and the optimum is
\(\kappa H\).

\begin{lemma}[System property]\label[lemma]{le:ratio}
The family is a \(p\)-system.
\end{lemma}
\begin{proof}
Fix a set of records, a maximal feasible subset \(S\) of it, and any feasible
subset \(T\) of it. We show that \(|T|\le p|S|\). Let \(i\) be the last layer with
\(|S_i|\ge(1-D_i)M_i\).

We first consider the layers \(j>i\), or all layers if there is no such \(i\). Here \(|S_j|<(1-D_j)M_j\). If we add a record to \(S_j\), the count \(|S_j|+1\) is at most the integer \((1-D_j)M_j\), and \cref{eq:tail} holds at every index \(z\le D_j\).
The addition can activate tests in later layers, but these layers also satisfy \cref{eq:tail} at every index. The enlarged set is thus feasible, and by maximality of \(S\) no record of layer \(j\) can be added. Hence \(T_j\subseteq S_j\)
for \(j>i\). If there is no layer \(i\), then \(T\subseteq S\), and we are done.

In layer \(i\) we prove that
\begin{equation}\label{eq:layer-ratio}
 |T_i|\le p|S_i|-(p-\kappa)(1-D_i)M_i .
\end{equation}
If \(T_i\subseteq S_i\), then \(|T_i|\le\kappa|S_i|=p|S_i|-(p-\kappa)|S_i|\), and \cref{eq:layer-ratio} follows from the choice of \(i\).

Suppose that \(T_i\not\subseteq S_i\), and let \(e\in T_i\setminus S_i\). Adding \(e\) to \(S\) does not change the activity of the tests in layer \(i\), and all later layers still pass. By maximality, \(S+e\) fails an active test of layer \(i\) at some index \(z'\). It violates
\cref{eq:tail} there, and removing \(e\) decreases the left side by at most one. Since all numbers are integers,
\begin{equation}\label{eq:layer-tight}
 |S_i|-P_i(z',S)\ge(1-z')M_i .
\end{equation}
Let \(z\) be the smallest active index at which \cref{eq:layer-tight} holds. We claim that no record \(e\in T_i\setminus S_i\) lies in a slot of a group with index at most \(z\) that does not meet \(S\). Otherwise let \(z'\ge z\) be a failed index for \(S+e\). Adding \(e\) raises both
\(|S_i|\) and \(P_i(z',S)\) by one, and \(A_i(z',S+e)=A_i(z',S)\) because \(e\) is alone in its slot. As \(S\) passes the test at \(z'\), so does \(S+e\), a contradiction. All records of \(T_i\) in groups with index at most \(z\) therefore lie in slots that meet \(S\), and
there are at most \(pP_i(z,S)\) of them.

We next show that \(T_i\) has at most \(\kappa(1-z)M_i\) records outside these groups. Exactly \(\kappa(1-z)M_i\) good records of the layer are outside them. Suppose first that the test at \(z\) is active for \(T\). If \(T\) satisfies \cref{eq:tail}, then the number of its records outside the groups is at
most \(|T_i|-P_i(z,T)\le(1-z)M_i\). If the alternative holds, all records of \(T_i\) outside the groups are good. The bound therefore holds in both cases. Suppose now that the test at \(z\) is inactive for \(T\), so that \(z>g_i\) and the test at \(g_i\) is active for \(T\). If its alternative holds, the records outside the groups
with index at most \(z\) are again good. If \cref{eq:tail} holds at \(g_i\), then at most \((1-g_i)M_i\) records of \(T_i\) lie outside the groups with index at most \(g_i\), and by \cref{eq:unconditional-layer} this is less than \(\kappa(1-D_i)M_i\le\kappa(1-z)M_i\).

Combining the two counts with \cref{eq:layer-tight} at \(z\) gives
\[
 |T_i|\le pP_i(z,S)+\kappa(1-z)M_i
 \le p|S_i|-(p-\kappa)(1-z)M_i ,
\]
and \(z\le D_i\) proves \cref{eq:layer-ratio}.

In the layers \(j<i\) the set \(T\) has at most \(\kappa\sum_{j<i}M_j\) records, which is at most the amount subtracted in \cref{eq:layer-ratio} by \cref{eq:sep}. Together with \(|T_j|\le|S_j|\) for \(j>i\) we obtain \(|T|\le p|S|\).
\end{proof}

\subsubsection{The comparison oracle}
We give each record an independent uniform arrival time in \([0,1]\) and
divide the times into \(L\) equal intervals with endpoints \(t_j=j/L\). The algorithm sees only the order. Each request, which is a query or the output, belongs to the interval of the latest arrival.

The \emph{comparison oracle} uses only the ordinary tests, and it treats some grouped records as ungrouped until the interval of their arrival is over. Define
\begin{equation}\label{eq:layer-errors}
 e_0=0,\qquad e_i=(p+1)e_{i-1}+\frac pL+4w_i\delta,\qquad
 h_{i,j}=\min\left\{D_i,\frac{\mathcal A(t_j)+e_{i-1}}{w_i}\right\}.
\end{equation}
A record of layer \(i\) that arrives in interval \(j\) is \emph{visible} if its group has index at most \(h_{i,j}\). In the interval of its arrival, the comparison oracle uses the true slot of a visible record and treats every other record as ungrouped. In later intervals it uses the true
slots of all records.

Let \(R_{i,j}\) be the number of distinct slots of layer \(i\) with a visible arrival in the first \(j\) intervals, and let \(V_i\) be the number of all visible arrivals in layer
\(i\), counting repetitions of slots.
In units of the layer weight, the expected number of occupied slots follows the function \(\mathcal B\). The number of all visible arrivals is at most \(J'\) in expectation, up to small errors.

\begin{lemma}[Occupied slots]\label[lemma]{lem:vis-limit}
For all \(i,j\),
\[
 \left|\frac{w_i\E R_{i,j}}{M_i}-\mathcal B(t_j)\right|
 \le e_{i-1}+w_i\delta+\frac pL,
 \qquad
 \frac{w_i\E V_i}{M_i}\le J'+p e_{i-1}+\frac pL .
\]
\end{lemma}
\begin{proof}
A slot is eligible in interval \(s\) if its group has index at most \(h_{i,s}\). The number of eligible slots is \(b_sM_i/w_i\) with
\(b_s=w_i\delta\lfloor h_{i,s}/\delta\rfloor\).
Since \(\mathcal A(t_s)<u=w_iD_i\), \cref{eq:layer-errors} gives \(\mathcal A(t_s)-w_i\delta\le b_s\le\mathcal A(t_s)+e_{i-1}\).

As \(\mathcal A\) is nondecreasing, a slot that is eligible in interval \(s\) stays eligible. If \(s\) is its first such interval, the slot has a visible arrival in the first \(j\ge s\) intervals unless all its
\(p\) records miss the time interval \([t_{s-1},t_j]\). The probability of a visible arrival is therefore
\[
 1-(1-t_j+t_{s-1})^p=\int_{t_{s-1}}^{t_j}k(t_j-v)\,dv ,
\]
where \(k(t_j-v)=p(1-t_j+v)^{p-1}\). We sum over all slots and collect the integral over \([t_{s-1},t_s]\) for every slot that is eligible in interval \(s\). This gives
\[
 \frac{w_i\E R_{i,j}}{M_i}
 =\sum_{s=1}^j b_s\int_{t_{s-1}}^{t_s}k(t_j-v)\,dv .
\]
Replacing \(b_s\) by \(\mathcal A(t_s)\) changes the sum by at most
\(e_{i-1}+w_i\delta\), because \(\int_0^{t_j}k\le1\). Replacing \(\mathcal A(t_s)\) by
\(\mathcal A(v)\) inside the integrals changes it by at most \(p/L\), since
\(k\le p\) and the increments \(\mathcal A(t_s)-\mathcal A(t_{s-1})\)
sum to at most one. The result is \(\int_0^{t_j}k(t_j-v)\mathcal A(v)\,dv=\mathcal B(t_j)\).

For the second bound, each of the \(p\,b_sM_i/w_i\) records in eligible slots arrives in interval \(s\) with probability \(1/L\), so
\(w_i\E V_i/M_i=(p/L)\sum_{s=1}^L b_s\). We use \(b_s\le \mathcal A(t_s)+e_{i-1}\) and \(\frac1L\sum_s\mathcal A(t_s)\le\int_0^1\mathcal A(t)\,dt+\frac1L\).
\end{proof}

Let \(U_i\) be the set of records of layer \(i\) that are grouped but not visible
and that occur in some request after the interval of their arrival.
Consider the event
\begin{equation}\label{eq:conc}
 R_{i,j}\le\E R_{i,j}+\delta M_i\quad\text{for all }i,j .
\end{equation}
On this event the comparison oracle accepts only sets with a large missing weight.

\begin{lemma}[Missing weight of a request]\label[lemma]{le:env}
Suppose that \cref{eq:conc} holds and that \(|U_i|\le\delta M_i\) for all \(i\).
If a request \(S\) in interval \(j\) passes the tests of the comparison oracle
in the layers \(1,\ldots,i\), then \(x_i(S)\ge d_i(t_j)-e_i\). Moreover, every active index in layer \(i\) is at most \(h_{i,j}\) if \(S\) passes the layers \(1,\ldots,i-1\).
\end{lemma}
\begin{proof}
We use induction on \(i\), starting with \(x_0=0\ge-\mathcal B(t_j)=d_0(t_j)\). Let \(x=x_{i-1}(S)\). By the induction hypothesis \(x\ge d_{i-1}(t_j)-e_{i-1}\), and \(ic-d_{i-1}(t_j)=c+\mathcal B(t_j)=\mathcal A(t_j)\ge c\). Hence
\begin{equation}\label{eq:layer-active}
 \max\{c,ic-x\}\le\mathcal A(t_j)+e_{i-1} .
\end{equation}
By \cref{eq:active} every active index is at most \(h_{i,j}\), which is the second claim. Records that are treated as ungrouped in their arrival interval lie in groups beyond \(h_{i,j}\). They do not contribute to \(P_i(z,S)\) at an active index \(z\).

Let \(z\) be the largest active index. We show that
\begin{equation}\label{eq:layer-target}
 x+w_i z\ge ic-w_i\delta-e_{i-1}.
\end{equation}
If \(ic-x\le u\), then \(w_iz\ge ic-x-w_i\delta\) by the spacing of the indices. If \(ic-x>u\), then \(z=D_i\) and \(w_iz=u>\mathcal A(t_j)\ge ic-x-e_{i-1}\) by \cref{eq:layer-active}.

At this test at most \(R_{i,j}+|U_i|\) slots are counted, since each counted slot contains a visible arrival or a record of \(U_i\). The ordinary test gives \(1-|S_i|/M_i\ge z-(R_{i,j}+|U_i|)/M_i\). With \cref{eq:conc,eq:layer-target,lem:vis-limit} we obtain
\begin{align*}
 x_i(S)&\ge x+w_i z-\frac{w_i(R_{i,j}+|U_i|)}{M_i}\\
 &\ge ic-\mathcal B(t_j)-2e_{i-1}-4w_i\delta-\frac pL
 \ge d_i(t_j)-e_i ,
\end{align*}
where the last step uses \(p+1\ge2\) in \cref{eq:layer-errors}.
\end{proof}

\subsubsection{Recovering previously seen names}\label{sec:name-count}
A memory bound limits how many names from an earlier interval can occur in later queries or in the output. An algorithm may encode its
state arbitrarily, so counting the records that it stores explicitly does not prove such a bound. We instead count the names that a
continuation of the computation can recover.

A \emph{use} of a record is an occurrence in a query to either oracle or in the output. The comparison experiment stops just before a
request that contains an unseen record, an overflow of the space bound, or a violation of the query bound when one is imposed. We count
only uses before this stopping time. These conventions do not affect a run as long as the answers agree with those on the true instance, since a
request with an unseen record is also illegal for the true algorithm.

The counting argument applies to both the layered construction and the submodular construction of \cref{sec:hidden}, so we state it in a general form. The \emph{comparison
type} of a record contains everything that the comparison oracles use about the record in addition to its name. In the layered construction the type
consists of the layer, the arrival interval, and the true slot label, with a separate symbol for an ungrouped record. We condition on the
arrival intervals of all positions, so that the comparison oracle knows the interval of each request.

\begin{lemma}[Names used after a cut]\label[lemma]{lem:recover-names}
Suppose \(n\) records receive distinct names by a uniform injection
into \([n^4]\), independent of their order and comparison types.
All data of a record that the algorithm sees, other than its name, are determined by its comparison type. Suppose there are at most \(C\) types, and both comparison oracles
are determined by the queried names and types, possibly together
with the number of arrivals so far and a fixed schedule of intervals.
Suppose the cut location, schedule, order, and types are jointly
independent of the names. For an algorithm with \(s\) bits
of memory let
\[
 h=\left\lceil\frac{s+4\log_2 n+4}{2\log_2 n}\right\rceil .
\]
If \(n\ge\max\{2,2C\}\), the probability of using at least \(h\)
distinct names from before the cut after that cut is at most
\begin{equation}\label{eq:old-name-count}
 A(s,n,C)=2^s C^h\left(\frac{n}{n^4-n}\right)^h
       \le (16n^4)^{-1}.
\end{equation}
\end{lemma}
\begin{proof}
We condition on the cut location, the schedule, the ordered comparison types, all
names after the cut, and fresh coins for the continuation. The names and types determine the stream after the cut. The set of names before the cut remains a uniform subset of the remaining universe. It has size
at most \(n\), and the universe has size at least \(n^4-n\). We do
not condition on the memory state at the cut, since that state can contain
information about these names.

There are at most \(2^s\) possible states at the cut, including all
persistent control information. For each state and each ordered list
of \(h\) comparison types, we simulate the continuation. When a name that does not occur after the cut is used for the first time, the simulation assigns it the next type on the list, and it reuses
this type on later occurrences. If a request contains
several new names, they are processed in a fixed order. The simulated
oracle can answer from the names, types, and fixed schedule. The simulation stops
once it has specified \(h\) distinct names of this kind, and simulations that never do so are ignored.

If the actual computation uses \(h\) distinct names from before the
cut, one of these simulations starts in the actual state and supplies
the correct type on each first use. Up to the \(h\)th name it produces
the same requests and answers, so all \(h\) names that it specifies belong
to the random set of names before the cut. For any one simulation the specified names are
fixed by the conditioning. Sampling without replacement bounds the
probability that all \(h\) of them occur before the cut by
\((n/(n^4-n))^h\), since each successive conditional probability is at most the first. The union bound over at most \(2^s C^h\)
simulations gives the first expression in \cref{eq:old-name-count}.

For \(n\ge2C\) and \(n\ge2\) we have
\(Cn^3\le n^4/2\le n^4-n\), and hence \(Cn/(n^4-n)\le n^{-2}\) and \(A(s,n,C)\le2^sn^{-2h}\).
The choice of \(h\) gives \(2h\log_2n\ge s+4\log_2n+4\), so
\(2^s n^{-2h}\le 2^{-4}n^{-4}\).
\end{proof}

The second lemma bounds how many of the used records have a special hidden label, such as a slot that the comparison oracle does not yet use. All constructions in \cref{sec:low,sec:low-groups,sec:window} use it. We call the records of one layer that arrive in one interval a \emph{cell}.

\begin{lemma}[Special records among the used ones]\label[lemma]{lem:special-used}
Every record of a cell has data that the algorithm sees on arrival and a hidden label. Let \(\mathcal U\) be a set of at least \(N_0\ge1\) records of the cell. Fix the arrival times, the displayed data of all records, the coins of the algorithm, all hidden labels outside \(\mathcal U\), and the list of the hidden labels in \(\mathcal U\), and suppose that these labels are assigned to the records of \(\mathcal U\) by a uniform permutation. Suppose further that no answer depends on the hidden label of a record of \(\mathcal U\) before the record is first used after the interval of its arrival. Let \(X\) of the labels in the list belong to a fixed set of special labels. For every integer \(h\ge1\), the expected number of records with a special label among the first \(h\) distinct records of \(\mathcal U\) that are used after the interval is at most \(hX/N_0\).
\end{lemma}
\begin{proof}
We order the records of \(\mathcal U\) by their first use after the interval, with a fixed order for records that are first used in the same request. Consider the first \(h\) of them. If fewer than \(h\) are used, we append unused records of \(\mathcal U\) in a fixed order until we have \(h\) records or all of \(\mathcal U\).

We next show that the hidden labels of these records are a sample without replacement. All other random choices are fixed, so the requests depend only on the answers that the algorithm has received. Before a record of the sequence is first used, no answer depends on its hidden label. The answers up to this time therefore depend only on the hidden labels of the records that precede it in the sequence. Given these labels, the remaining labels are still assigned to the remaining records by a uniform permutation. This remains true even though the algorithm chooses its requests adaptively.

By symmetry each position of the sequence holds a special label with probability \(X/|\mathcal U|\). There are at most \(h\) positions, so the expected number of special labels is at most \(hX/|\mathcal U|\le hX/N_0\). Appending records can only increase the number of special labels, which proves the claim.
\end{proof}

In the layered construction write \(D=\max_i D_i\),
\(M_-=\min_i M_i\), \(M_+=\max_i M_i\), and
\(C=mL(1+D M_+)\). There are at most \(C\) comparison types,
since each slot determines its group, and \(C\) does not depend on \(n\).
Define
\begin{equation}\label{eq:layer-risk}
 \Delta_N=\frac{mL}{\delta^2 M_-}+L A(s,n,C)
       +\frac{4mL^2}{N}\left(1+\frac{h(pD+\kappa)}{\delta}\right).
\end{equation}

Except with this small probability, hiding slot labels does not change whether a request passes the ordinary tests.

\begin{lemma}[Agreement of the ordinary tests]\label[lemma]{lem:layer-agreement}
For sufficiently large \(n\), the following statements hold in the comparison run except with probability at most \(\Delta_N\).
\begin{enumerate}[label=(\roman*)]
\item \Cref{eq:conc} holds, and every cell is nonempty.
\item In each layer \(i\), at most \(\delta M_i\) distinct records that are used
after their arrival interval are grouped but not visible or are
ungrouped and good. In particular \(|U_i|\le\delta M_i\).
\item On every request, the ordinary tests with the comparison labels and with the true labels give the same answers up to and including the first layer that rejects the request, or in all layers if no layer rejects it.
\end{enumerate}
\end{lemma}
\begin{proof}
\emph{Part (i).} Conditional on the slot assignments, the indicators of the occupied slots
in \(R_{i,j}\) are independent, because the slots are disjoint and the arrival times are independent.
Their sum has variance at most \(D_i M_i\le M_i\), and its conditional
mean does not depend on the assignments. Chebyshev's inequality with deviation \(\delta M_i\)
and the union bound over the \(mL\) pairs \((i,j)\) give the first term in \cref{eq:layer-risk}. A layer of size
\(N_i\) contributes \(N_i/L\) records to a cell in expectation, with variance at most \(N_i/L\). By Chebyshev's inequality and a union bound, every
cell has at least \(N/(2L)\) records except with probability \(4mL^2/N\).

\emph{Part (ii).} We apply \cref{lem:recover-names} at the interval boundaries.
Except with probability \(L A(s,n,C)\), fewer than \(h\) distinct
earlier names are used after each boundary. Consider one cell of layer \(i\) with at least \(N/(2L)\) records. At most \(pD M_+\) of them are visible, so at least \(N/(4L)\) are not visible for large \(n\).

We apply \cref{lem:special-used} to the set \(\mathcal U\) of the records of this cell that are not visible. The hidden label of a record consists of its slot, or a symbol for an ungrouped record, together with its good flag. During the interval of their arrival the comparison oracle treats all records of \(\mathcal U\) as ungrouped, and afterwards it uses the hidden label of a record only when the record occurs in a request. We fix the names, layers, and arrival times of all records, the coins of the algorithm, and the hidden labels of all other records. Permuting the hidden labels in \(\mathcal U\) does not change which records are visible, so these labels are assigned by a uniform permutation. We call a label special if the record is grouped or good. At most \((pD+\kappa)M_i\) records of the cell have special labels. The lemma with \(N_0=N/(4L)\) bounds the expected number of special labels among the first \(h\) records that are used after the interval by \(4Lh(pD+\kappa)M_i/N\).

We sum over the \(mL\) cells. By Markov's inequality, the total number in some layer exceeds \(\delta M_i\) with probability at most the last term in \cref{eq:layer-risk}. The bound on the number of used names enters as a separate failure event, since conditioning on it
could bias the sample. If no failure occurs, fewer than \(h\) records of each cell are used after their arrival interval, so all special ones among them have been counted. This proves (ii).

\emph{Part (iii).} The two versions of the rule differ only for records that are grouped, not visible, and used in the interval of their arrival. For a given request we examine the layers in order. If the request passes the first \(i-1\) layers, then by \cref{le:env} every active index in layer \(i\) is at most \(h_{i,j}\), and these records
lie in groups with a larger index. They contribute to neither version of \(P_i(z,S)\). The two versions therefore give the same answer in layer \(i\). If this answer is a rejection, the request is rejected in both versions and nothing remains to be shown. Otherwise we continue with layer \(i+1\).
\end{proof}

\subsubsection{The bound for single layers}

It remains to show that the alternative in the definition of a feasible set does not help the algorithm. The weight in \cref{eq:observed-cap} leaves room for all good records that the algorithm can use.

\begin{lemma}[The alternative has no effect]\label[lemma]{lem:alternative}
There is \(\omega>0\) that depends only on \(m,\kappa,u\) and the \(w_i\) such that the following holds for all sufficiently large \(L\) and sufficiently small \(\delta\). Every request of the comparison run that fails the ordinary test at an active index \(z\) with the true labels also fails the alternative at \(z\), except with probability at most
\[
 \Psi_N=\frac{m(p^2+4\kappa)}{\omega^2 M_-}
\]
in addition to \(\Delta_N\). The number of queries is arbitrary.
\end{lemma}
\begin{proof}
We first bound the number of repeated visible arrivals. By \cref{lem:vis-limit},
\[
 \frac{w_i\E(V_i-R_{i,L})}{M_i}\le J'-\mathcal B(1)+(p+1)e_{i-1}+w_i\delta+\frac{2p}L .
\]
By \cref{eq:observed-cap}, \(J'-\mathcal B(1)<w_i-u=w_i(1-D_i)\), and the error terms vanish as \(L\to\infty\) and \(\delta\to0\).
Hence there is \(\omega>0\) such that, for all large \(L\) and small \(\delta\),
\[
 \E(V_i-R_{i,L})\le(1-D_i-3\omega)M_i
 \qquad (1\le i\le m).
\]
Conditional on the assignments, \(V_i-R_{i,L}\) is a sum of independent contributions of at most \(M_i\) slots. Each contribution lies in
\([0,p]\), and the conditional mean does not depend on the assignments. The variance is therefore at
most \(p^2 M_i\). Except with probability \(mp^2/(\omega^2 M_-)\),
every layer satisfies
\begin{equation}\label{eq:visible-repeats}
 V_i-R_{i,L}\le(1-D_i-2\omega)M_i .
\end{equation}
Let also \(L\ge2\kappa/\omega\) and \(\delta<\omega\). The number of good records in a cell of layer \(i\) has mean and variance at most
\(\kappa M_i/L\le\omega M_i/2\). By Chebyshev's inequality and a union bound over the \(mL\) cells, every cell has at most \(\omega M_i\) good arrivals except with
probability \(4m\kappa/(\omega^2 M_-)\).

Outside these events and those of \cref{lem:layer-agreement}, consider a request \(S\) that satisfies the alternative at an index \(z\) of layer \(i\). We show that it satisfies \cref{eq:tail}. For a set \(S'\) of records of layer \(i\), the number \(\phi(S')=|S'|-P_i(z,S')\) does not decrease when records are added, and it increases by at most the number of added records.
A record that is alone in a slot of a group with index at most \(z\) contributes one to \(|S_i|\) and one to \(P_i(z,S)\). Removing all these records leaves \(A_i(z,S)\) and does not change \(\phi\), so \(\phi(S_i)=\phi(A_i(z,S))\), and all records of \(A_i(z,S)\) are good.

At most \((\delta+\omega)M_i\) records of \(A_i(z,S)\) are not visible. Those that arrived in the current interval are good arrivals of one cell, and there are at most \(\omega M_i\) of them. The others are counted in \cref{lem:layer-agreement}(ii).
The visible records of \(A_i(z,S)\) belong to the set of all visible arrivals of the layer. This set has \(V_i\) records in \(R_{i,L}\) slots, of which at most \((D_i-z)M_i\) lie in groups with index above \(z\). By monotonicity, \(\phi\) is at most \(V_i-R_{i,L}+(D_i-z)M_i\) on the visible records of \(A_i(z,S)\). With \cref{eq:visible-repeats}
we obtain
\[
 |S_i|-P_i(z,S)
 \le (1-D_i-2\omega)M_i+(D_i-z)M_i+(\delta+\omega)M_i
 \le (1-z)M_i.\qedhere
\]
\end{proof}

The true run and the comparison run differ only with small probability. An algorithm with a smaller factor must therefore recover linearly many names.

\begin{proof}[Proof of \cref{le:layer-family}]
We couple the run on the true instance with the comparison run by using
the same records, order, and coins. Outside events of probability
at most \(\Delta_N+\Psi_N\), \cref{lem:layer-agreement}(iii) and \cref{lem:alternative} show that the comparison oracle and the true oracle give the same answer to every request of the comparison run. By induction
over the requests, the two computations are identical through the
output. The output \(S\) is feasible and belongs to the last interval, which
is nonempty. By \cref{le:env} its weight is \(H-x_m(S)\le H-d_m(1)+e_m\).
On the remaining event its weight is at most the optimum \(\kappa H\). Hence
\begin{equation}\label{eq:layer-output}
 \E f(S)\le H-d_m(1)+e_m+\kappa H(\Delta_N+\Psi_N).
\end{equation}

Fix \(\alpha<pH_{\rm mem}/(H_{\rm mem}-d_m(1))\), and suppose that an algorithm has factor \(\alpha\). On every instance its expected value is at least \(\kappa H/\alpha\).
We choose \((\kappa,u)\) close to
\((p,\mathcal A(1))\) and the rational weights
close to their lower limits, so that \(H\) is close to \(H_{\rm mem}\) and \(\kappa H/\alpha>H-d_m(1)\). Since \(e_m\to0\) as \(L\to\infty\) and \(\delta\to0\) for fixed \(m\), we can then choose \(L\) large and \(\delta\) small enough that the requirements of \cref{lem:alternative} hold and
\[
 \theta=\frac{\kappa H/\alpha-(H-d_m(1)+e_m)}{\kappa H}>0 .
\]
By \cref{eq:layer-output}, \(\Delta_N+\Psi_N\ge\theta\), where \(\theta\) does not depend on \(M\) and \(n\).

We show that all terms except the last one in \cref{eq:layer-risk} are small. We choose the constant \(M\) so large
that \(\frac{mL}{\delta^2M_-}+\Psi_N\le\theta/2\). Then \(L A(s,n,C)+4mL^2/N\to0\) as \(n\to\infty\), and for large \(n\) it follows that
\[
 \frac{4mL^2}N\cdot\frac{h(pD+\kappa)}\delta\ge\frac\theta4 ,
\]
and hence \(h=\Omega(n)\). By the definition of \(h\) in \cref{lem:recover-names}, \(s=\Omega(n\log n)\). The rank \(\kappa\sum_iC_iM\) does not depend on \(n\).
\end{proof}

As \(m\) increases, \(d_m(1)=1-(V(1)-1)/m\) tends to one, and the factor in \cref{le:layer-family} tends to
\[
 \frac{pH_{\rm mem}}{H_{\rm mem}-1}=\frac{p(1+pI_p)}{pI_p}=p+\frac1{I_p}=Q_p^{\rm pool}\qquad(p\ge3).
\]

\subsection{Linear objectives: groups of layers}\label{sec:low-groups}

This subsection proves the bound for polynomially many queries at \(p\ge3\) and the bound for unrestricted computation at \(p=2\).

\subsubsection{The construction}

For polynomially many queries, and at \(p=2\) also for unrestricted queries, the bound \cref{eq:layer-weight} on the weights is too expensive. It comes from the rank inequality, where we compare a maximal set whose tests are active up to the last index of a layer with a competitor whose tests are active only up to the first one. The competitor may then contain many more ungrouped records. We now let the preceding layers pay for this difference. If the maximal set contains many records of the preceding layers, these records pay. If it contains few of them, we allow it to take more ungrouped records in the new layer. This allowance must not change much when one record is added. We therefore divide the preceding layers into many disjoint groups, and the allowance depends on the fraction of the groups that contain few records.

In this subsection the symbols \(g_j,u_j,H_j,e_j,d_j,D_j\) refer to the following construction and not to the layers of \cref{sec:low}.

Write \(U=V(1)\). There are levels \(0,\ldots,l\) with parameters
\begin{equation}\label{eq:tree-par}
 0\le g_j\le u_j<H_j,\qquad e_j=H_j-u_j,\qquad
 \sum_j g_j=1,\qquad \sum_j u_j=U .
\end{equation}
In a layer of level \(j\), \(u_j\) is the total weight of the slots if each slot counts for one record, \(g_j\) is the first index that a test can have, and \(e_j\) is the weight allowed outside the slots. The displayed equalities refer to the limiting indices. In a finite instance we use rational approximations on a common grid, as specified below. We keep every \(e_j\) positive, though some of them tend to zero.

We first describe one layer of level \(j\) in local units. It has a count parameter \(M\), and its records have weight \(1/M\). It has \(u_jM\) slots of \(p\) records each, ordered by an index in \([0,u_j]\), and the other records are ungrouped. In each interval of the grid a uniform fraction \(\kappa/p\) of the grouped records is good, where \(1<\kappa<p\), and \(\kappa e_jM\) further good records are chosen uniformly among the ungrouped records. The slot assignment is uniform, and the good subsets are independent given the assignment. As before, we divide the input as evenly as possible among the individual layers and use an independent uniform injection of names into \([n^4]\).

For a set \(S\) let \(s\) be the number of its records in the layer divided by \(M\), and let \(P(v)\) be the number of slots with index at most \(v\) that meet \(S\), divided by \(M\). There are three ways in which the layer can pass. The \emph{ordinary test} at \(v\) is
\begin{equation}\label{eq:chain-ordinary}
 s-P(v)\le H_j-v .
\end{equation}
In the finite instance the tests use grid points, with exactly \(M(v-v')\) slots in \((v',v]\) for any two grid points \(v'<v\). Thus \(P(v)-P(v')\le v-v'\), and the ordinary test at \(v\) implies the test at every smaller grid point. The \emph{alternative} requires that all ungrouped records of \(S\) in the layer and all its records in slots with at least two records of \(S\) are good. Under the alternative the weight of \(S\) outside the slots through \(v\) is at most
\begin{equation}\label{eq:chain-alt}
 p(u_j-v)+\kappa e_j<p(H_j-v).
\end{equation}
The third way is the \emph{extra test}, which depends on the preceding layers and is defined below.

We build families of layers recursively. A family of depth zero is one layer of level zero with a current index \(z_0\in[g_0,u_0]\). It passes under the ordinary test at \(z_0\) or the alternative. We require
\begin{equation}\label{eq:tree-base}
 H_0-g_0<p e_0 .
\end{equation}
A family of depth \(j\ge1\) consists of \(K\) disjoint families of depth \(j-1\), called \emph{groups}, and one new layer of level \(j\) with a current index \(z_j\in[g_j,u_j]\). Every group must pass its own tests, and the weights in the groups are divided by \(K\). If \(M'\) is the count parameter of the last layer of a group and \(M\) that of the new layer, we put \(r_j=KM'/M\) and take \(0<r_j\le1\). Thus, if the groups contain on average \(aM'\) records, they contain \(r_jaM\) records together. We may choose \(K\) separately at each depth and scale all counts to clear denominators.

To decide whether a group contains few or many records we also count some empty slots. Choose \(d_j>0\) for \(j\ge1\) and set
\begin{equation}\label{eq:tree-width}
 W_j=u_j-g_j,\quad c_j=u_j-d_j>g_j,\qquad
 p d_j\le W_j<p d_j+(p-1)e_j .
\end{equation}
In a layer of level \(i\ge1\) the slots with index in \((c_i,z_i]\) are \emph{marked}. There are none if \(z_i\le c_i\), and there are no marks at level zero. Let \(m_i\) be the number of marked slots of the layer that do not meet \(S\), divided by its count parameter. The \emph{adjusted count} of a group is the number of its records plus the number of its empty marked slots, summed over all its layers and divided by \(M'\). It does not change when a record enters an empty marked slot.

For the thresholds we choose \(D_j>0\) for \(j\ge1\), put \(A_0=B_0=H_0\) and \(L_0=0\), and define
\begin{equation}\label{eq:tree-totals}
 \begin{aligned}
 A_j&=r_j A_{j-1}+H_j,\\
 L_j&=r_j L_{j-1}+d_j,\\
 B_j&=r_j B_{j-1}+H_j+d_j-r_jD_j .
 \end{aligned}
\end{equation}
These are counts in units of the count parameter of the last layer of a family of depth \(j\). The number \(A_j\) is the count of a family in which every layer of level \(i\) has weight \(H_i\), and \(L_j\) bounds the number of marked slots. We show in \cref{lem:stage-labels} that \(B_j\) bounds the adjusted count of a set that passes without the alternative.

A group in a family of depth \(j\) is \emph{low} if its adjusted count is at most \(A_{j-1}-D_j\), and it is \emph{high} if its adjusted count exceeds \(B_{j-1}\). Let \(x\) and \(b\) be the fractions of low and high groups, respectively. In the new layer we omit the index \(j\) and put
\begin{equation}\label{eq:tree-shift}
 v=\max\{z,g+bW\},\qquad f=xd .
\end{equation}
The new layer passes under the alternative, the ordinary test at \(v\), or the extra test
\begin{equation}\label{eq:tree-extra}
 s-P(u)\le e+f .
\end{equation}
High groups thus move the ordinary test to a larger index, and low groups increase the number of records that are allowed outside the occupied slots.

These families are down-closed. If a record is deleted, the number of records of its group decreases by one and at most one new empty mark appears, so no adjusted count increases. Then \(b\) does not increase and \(x\) does not decrease, so no test becomes harder. In the same way, decreasing an index can only remove marks and makes no test harder. The set of all good records is feasible, since every layer passes under the alternative. In a feasible set each layer of level \(j\) has weight at most \(pH_j\). Under the alternative this is \cref{eq:chain-alt} at \(v=0\). Under the ordinary test the weight is at most \(H_j\). Under the extra test it is at most \(H_j+d_j\), and \(pd_j\le W_j\le H_j\).

The parameters have to satisfy one more condition, which we express in terms of
\[
 C_j=A_j-B_j/p-L_j .
\]
We require, for every \(j\ge1\),
\begin{equation}\label{eq:tree-credit}
 r_j(C_{j-1}-D_j)>d_j,\qquad r_jD_j<d_j .
\end{equation}
The second inequality and \cref{eq:tree-totals} give \(B_j\ge A_j\) by induction. Inserting \cref{eq:tree-totals} in the definition of \(C_j\) gives the recursion
\begin{equation}\label{eq:tree-C}
 C_0=(1-1/p)H_0,\qquad
 C_j=r_j C_{j-1}+(1-1/p)H_j-d_j-(d_j-r_jD_j)/p .
\end{equation}

\subsubsection{The rank comparison}

Consider a set of records, a subset \(S\) that is maximal feasible for one vector of indices \((z_0,\ldots,z_j)\), and a subset \(T\) that is feasible for another vector. We say that a family satisfies the \emph{rank inequality} if always \(|T|\le p|S|\). The vectors can differ because the two sets may contain different records of preceding stages. All threshold values in the tests are integral numbers of records. We begin with the marked slots.

\begin{lemma}[Empty marked slots]\label[lemma]{lem:marks}
Let \(S\) and \(T\) be as above in a family of depth \(j\).
\begin{enumerate}[label=(\roman*)]
\item The set \(T\) contains no record of a marked slot that does not meet \(S\).
\item If a layer of level \(i\) has \(m_i\) empty marked slots for \(S\), in units of its count parameter, then \(T\) has weight at most \(p(H_i-m_i)\) in this layer.
\end{enumerate}
\end{lemma}
\begin{proof}
\emph{Part (i).} Suppose that a record of an empty marked slot is added to \(S\). Its index is at most \(z_i\le v\). In the ordinary test at \(v\) both \(s\) and \(P(v)\) increase by \(1/M\), in the extra test \(s\) and \(P(u)\) do, and the alternative is preserved because the record is alone in its slot. The layer therefore still passes. No adjusted count changes, so all later tests are unaffected. By maximality the record is not available, and in particular it is not in \(T\).

\emph{Part (ii).} At level zero \(m_0=0\), and the bound \(pH_0\) was shown above. Let \(i\ge1\), and omit the index. By part (i), \(T\) meets at most \((u-m)M\) slots of the layer. If \(T\) passes under the alternative, its weight is at most \(p(u-m)+\kappa e<p(H-m)\). If it passes an ordinary test, its weight is at most \(H\). Since \(pd\le W\le H\) and \(m\le d\), we have \(p(H-m)\ge pH-pd\ge(p-1)H\ge H\). If it passes an extra test, its weight is at most \((u-m)+e+d=H-m+d\). This is at most \(p(H-m)\), because \((p-1)(H-m)\ge H-d\ge(p-1)d\ge d\).
\end{proof}

We next compare \(S\) and \(T\) in the groups of a family of depth \(j\ge1\). For a group \(\gamma\) let \(S_\gamma,T_\gamma\) be the parts of the two sets in it, and define its \emph{margin} and the total margin by
\[
 \beta_\gamma=\frac{p|S_\gamma|-|T_\gamma|}M,\qquad
 \mathcal B=\sum_\gamma\beta_\gamma .
\]
Let \(x\) and \(b\) be the fractions of low and high groups for \(S\), and let \(b_T\) be the fraction of high groups for \(T\). We call a group \emph{critical} if some available record outside \(S_\gamma\) could be added without violating the tests inside the group. By maximality of \(S\) such an addition violates the tests of the new layer. The addition increases the adjusted count by one record, and it affects the new layer only if the group becomes high or stops being low. We say that the group is critical at the upper or at the lower threshold, respectively.

\begin{lemma}[Margins of the groups]\label[lemma]{lem:group-margin}
Assume \cref{eq:tree-credit}, and suppose that the families of depth \(j-1\) satisfy the rank inequality.
\begin{enumerate}[label=(\roman*)]
\item A group that is critical at the lower threshold has margin at least \(-pr_jD_j/K\). Every other group has nonnegative margin.
\item A group that is not low for \(S\) and not high for \(T\) has margin greater than \(pd_j/K\). The same holds for every critical group that is not high for \(T\).
\item If no group is critical at the lower threshold, then
\begin{equation}\label{eq:tree-nocrit}
 \mathcal B\ge p d_j[1-x-b_T]_+ .
\end{equation}
\item In all cases
\begin{equation}\label{eq:tree-crit}
 \mathcal B+p d_jx\ge p d_j(1-b_T).
\end{equation}
\end{enumerate}
\end{lemma}
\begin{proof}
Since \(M'/M=r_j/K\), a difference of \(\theta M'\) records in one group contributes \(\theta r_j/K\) to its margin.

\emph{Part (i).} If a group is not critical, then \(S_\gamma\) is maximal in the group, and its margin is nonnegative by the rank inequality. Consider a critical group. Let \(n\) be its adjusted count and \(m'\) the number of its empty marked slots divided by \(M'\). Then \(|S_\gamma|=(n-m')M'\). Summing \cref{lem:marks}(ii) over the layers of the group, with the conversion factors in \cref{eq:tree-totals}, gives \(|T_\gamma|\le p(A_{j-1}-m')M'\). Hence
\[
 p|S_\gamma|-|T_\gamma|\ge p(n-A_{j-1})M' .
\]
If the group is critical at the upper threshold, then \(n=B_{j-1}\ge A_{j-1}\) by integrality, and the margin is nonnegative. If it is critical at the lower threshold, then \(n=A_{j-1}-D_j\), and the margin is at least \(-pD_jr_j/K\).

\emph{Part (ii).} In both cases the adjusted count of \(S_\gamma\) is at least \(A_{j-1}-D_j\). There are at most \(L_{j-1}M'\) marked slots in the group, so \(|S_\gamma|\ge(A_{j-1}-D_j-L_{j-1})M'\). Since the group is not high for \(T\), \(|T_\gamma|\le B_{j-1}M'\). The margin is therefore at least
\[
 \frac{r_j}K\bigl(p(A_{j-1}-D_j-L_{j-1})-B_{j-1}\bigr)=\frac{pr_j}K(C_{j-1}-D_j)>\frac{pd_j}K
\]
by \cref{eq:tree-credit}.

\emph{Part (iii).} By part (i) all margins are nonnegative. A fraction of at least \(1-x-b_T\) of the \(K\) groups is neither low for \(S\) nor high for \(T\), and part (ii) applies to these groups.

\emph{Part (iv).} We distribute the amount \(pd_jx\) equally among the \(xK\) low groups, so that each of them receives \(pd_j/K\). We show that every group then has a nonnegative total, and that every group that is not high for \(T\) has a total of at least \(pd_j/K\). A group that is critical at the lower threshold is low. Its total is at least \(p(d_j-r_jD_j)/K>0\) by part (i) and \cref{eq:tree-credit}, and it is at least \(pd_j/K\) by part (ii) if it is not high for \(T\). Any other low group has a nonnegative margin and receives \(pd_j/K\). A group that is not low has a nonnegative margin, and by part (ii) the margin exceeds \(pd_j/K\) if the group is not high for \(T\). Summing over the groups proves \cref{eq:tree-crit}.
\end{proof}

These margins compensate for the different indices of \(S\) and \(T\) in the new layer.

\begin{lemma}[Rank comparison for groups]\label[lemma]{lem:chain-ratio}
Assume \cref{eq:tree-base,eq:tree-width,eq:tree-credit}, and let the numbers of groups be sufficiently large. Then every family satisfies the rank inequality. If \(S\) has weight at least \(e_i\) in some layer of level \(i\), then \(p|S|-|T|\) is at least a positive constant times the last count parameter. The constant depends only on the parameters, the ratios \(r_j\), and the numbers of groups.
\end{lemma}
\begin{proof}
We use induction on the depth. We also use repeatedly that a record can be added to a set in a layer whose weight is less than \(e_i\). By integrality the weight is at most \(e_i\) afterwards, and then both the ordinary test at every index and the extra test hold.

Consider depth zero, and let \(z\) be the index for \(S\). If \(s<e_0\), then every available record can be added, so \(T\subseteq S\). Let \(s\ge e_0\). If \(T\subseteq S\), then \(ps-|T|/M\ge(p-1)e_0\). Otherwise some record of \(T\setminus S\) cannot be added. It violates the ordinary test at \(z\), and by integrality
\[
 s\ge P(z)+H_0-z .
\]
Every slot through \(z\) that meets \(T\) also meets \(S\), since a first record in such a slot preserves the ordinary test and the alternative. Hence \(T\) has weight at most \(pP(z)\) in these slots. Outside of them its weight is at most \(H_0-g_0<pe_0\le p(H_0-z)\) under an ordinary test, whose index is at least \(g_0\), and less than \(p(H_0-z)\) by \cref{eq:chain-alt} under the alternative. Thus \(|T|/M<pP(z)+p(H_0-z)\le ps\), with a difference that is bounded below by a positive constant.

Let now \(j\ge1\), and assume the claim for depth \(j-1\). We omit the index \(j\) and write \(T_{\rm new}\), \(S_{\rm new}\) for the parts of the sets in the new layer. If \(s<e\), every available record of the new layer can be added, and an addition in a group cannot make the new layer fail. Thus \(T_{\rm new}\subseteq S_{\rm new}\), and every \(S_\gamma\) is maximal in its group. The rank inequality follows from the induction hypothesis, and a positive difference in one group is only scaled by the fixed factor \(r_j/K\).

Let \(s\ge e\). We show that
\begin{equation}\label{eq:tree-goal}
 ps+\mathcal B-\frac{|T_{\rm new}|}M
\end{equation}
is at least a positive constant. If no group is critical and \(T_{\rm new}\subseteq S_{\rm new}\), this holds because \(\mathcal B\ge0\) by \cref{eq:tree-nocrit} and \(ps-s\ge(p-1)e\). We therefore assume that there is a critical group or that \(T_{\rm new}\not\subseteq S_{\rm new}\). There are two cases.

Suppose first that the new layer passes for \(S\) under the extra test or the alternative. Both are preserved when a first record enters a slot, so every slot that meets \(T_{\rm new}\) meets \(S_{\rm new}\). We claim that
\begin{equation}\label{eq:tree-critical-size}
 s-P(u)\ge e+f-\frac dK .
\end{equation}
If a record of \(T_{\rm new}\setminus S_{\rm new}\) exists, adding it violates the extra test, and by integrality \(s-P(u)\ge e+f\). Otherwise there is a critical group. An addition in it does not change the alternative or the left side of the extra test. The new layer therefore passes under the extra test and not under the alternative, and the addition violates the extra test by decreasing \(x\) by \(1/K\). This gives \cref{eq:tree-critical-size}.

The grouped records of \(T_{\rm new}\) have weight at most \(pP(u)\). Its ungrouped records have weight at most \(\kappa e\) under the alternative. Under an ordinary test at an index \(v_T\ge g+b_TW\) their weight is at most \(H-v_T\le e+W(1-b_T)\), and under the extra test it is at most \(e+d(1-b_T)\le e+W(1-b_T)\), because at most a fraction \(1-b_T\) of the groups is low for \(T\). By \cref{eq:tree-critical-size,eq:tree-crit},
\[
 ps+\mathcal B\ge pP(u)+pe+pd(1-b_T)-\frac{pd}K .
\]
The expression in \cref{eq:tree-goal} is therefore at least
\[
 \min\bigl\{(p-\kappa)e,\ (p-1)e+(pd-W)(1-b_T)\bigr\}-\frac{pd}K
 \ge\min\bigl\{(p-\kappa)e,\ (p-1)e+pd-W\bigr\}-\frac{pd}K ,
\]
since \(pd\le W\). The minimum is positive by \cref{eq:tree-width}, and \(pd/K\) is smaller for large \(K\).

Suppose now that \(S\) passes only under the ordinary test at \(v\). Then \(v<u-f\), since otherwise \(s-P(u)\le s-P(v)\le H-v\le e+f\) and the extra test would hold. An addition that takes a group out of the low class does not affect the ordinary test, so all critical groups are critical at the upper threshold, and \cref{eq:tree-nocrit} holds. Put \(q=H-v\), so that \(q>e+f\). A first record in a slot through \(v\) preserves the ordinary test, so every slot through \(v\) that meets \(T_{\rm new}\) meets \(S_{\rm new}\). We claim that
\begin{equation}\label{eq:tree-ordinary-size}
 s\ge P(v)+q-\frac WK .
\end{equation}
If a record of \(T_{\rm new}\setminus S_{\rm new}\) cannot be added, then \(s\ge P(v)+q\) by integrality. Otherwise there is a critical group. After an addition in it the ordinary test fails at some index \(v'\) with \(v\le v'\le v+W/K\), and \(s>P(v')+H-v'\ge P(v)+q-W/K\).

By \cref{eq:tree-ordinary-size} and the bound \(pP(v)\) on the weight of \(T_{\rm new}\) in the slots through \(v\), the expression in \cref{eq:tree-goal} is at least \(pq+\mathcal B-pW/K-t_{\rm out}\), where \(t_{\rm out}\) is the weight of \(T_{\rm new}\) outside these slots. We bound \(t_{\rm out}\) for the possible tests of \(T_{\rm new}\).
\begin{itemize}[itemsep=1pt,topsep=3pt]
\item Under the alternative, \(t_{\rm out}\le p(u-v)+\kappa e=pq-(p-\kappa)e\).
\item Under an ordinary test at \(v_T\ge v\), the ordinary test at \(v\) holds as well and \(t_{\rm out}\le q\).
\item Under an ordinary test at \(v_T<v\), \(t_{\rm out}\le H-v_T\le e+W(1-b_T)\). By \cref{eq:tree-crit} and \(q>e+f\), \(pq+\mathcal B\ge pe+pd(1-b_T)\).
\item Under the extra test, at most \(u-v\) slots lie above \(v\), and \(t_{\rm out}\le(u-v)+e+(1-b_T)d=q+(1-b_T)d\). By \cref{eq:tree-nocrit} and \(q>e+xd\),
\[
 (p-1)q+\mathcal B>(p-1)e+(p-1)xd+pd[1-x-b_T]_+\ge(p-1)e+(1-b_T)d .
\]
\end{itemize}
Thus \(pq+\mathcal B-t_{\rm out}\) is at least \(\min\{(p-\kappa)e,(p-1)e+pd-W\}\) in all cases, and it exceeds \(pW/K\) by a positive constant for large \(K\). This completes the induction.
\end{proof}

\subsubsection{The order of the tests}

It remains to choose how the indices depend on the progress of a solution. Let \(y\) be a number that increases from \(1\) to \(U\). The indices always sum to \(y\), and we increase one of them at a time. In the limiting schedule we first increase \(z_0\) from \(g_0\) to \(u_0\). We then visit levels \(1,\ldots,l\), increasing each \(z_j\) from \(g_j\) to a number \(\bar c_j\) with \(g_j<\bar c_j\le c_j\). Finally we visit levels \(1,\ldots,l\) again to increase \(z_j\) from \(\bar c_j\) to \(u_j\). We call \((\bar c_j,u_j]\) the \emph{final interval} of level \(j\). We take \(\bar c_j=c_j\) if \(l>1\), so that the final intervals contain exactly the slots that can be marked. For \(l=1\) we allow \(\bar c_1<c_1\).

We translate the indices into times by the function \(V\), which bounds the progress that the algorithm can make by time \(t\). The final interval of level \(j\) begins at the time \(t_j\) with
\begin{equation}\label{eq:tree-start}
 V(t_j)=U-\sum_{i=j}^l(u_i-\bar c_i) .
\end{equation}
A slot outside the final intervals has the \emph{recognition time} \(\sigma\), which is the first time \(t\) at which its index is reached for \(y=V(t)\). It is zero for the slots with index at most \(g_j\).

A low group must have enough missing records to pay for the extra records that it permits. We therefore bound the expected number of slots of a group that are still empty at time \(t_j\). An empty marked slot already contributes to the adjusted count, so we consider only the slots outside the final intervals. For \(i<j\) let \(\mathcal U_i\) be the set of these slots at level \(i\), with all slots included for \(i=0\), and let \(\mu\) be the measure on slots that gives weight one to a unit of the index. The number \(\rho_{ij}=\prod_{k=i+1}^{j-1}r_k\) converts the count units of level \(i\) to those of level \(j-1\), where an empty product is one. Put
\begin{equation}\label{eq:tree-missing}
 M_j^*=\sum_{i<j}\rho_{ij}\int_{\mathcal U_i}(1-t_j+\sigma)^p\,d\mu .
\end{equation}
The integrand is the probability that all \(p\) records of the slot miss the interval \([\sigma,t_j]\). We require
\begin{equation}\label{eq:tree-time}
 D_j>d_j+M_j^*\qquad(j\ge1) .
\end{equation}

If all slots of a final interval were recognizable as soon as the interval begins, the algorithm would have too many chances to fill them. We therefore use many copies of the family in each stage, and in the final intervals the copies advance one after the other. In the limit we label a copy by \(\theta\in[0,1]\) in the order in which it advances. All slots in the final interval of level \(j\) in this copy have the same limiting recognition time, which is given by
\begin{equation}\label{eq:tree-turn}
 V(\sigma)=V(t_j)+\theta(u_j-\bar c_j).
\end{equation}
The endpoints \(g_j,\bar c_j,u_j\) of the schedule are the same for every copy. The allowances \(H_j\) and the group thresholds may depend continuously on \(\theta\), with uniform slack in all strict inequalities. For \(l=1\), \(d_1\) may also vary provided \(\bar c_1\le u_1-d_1\) throughout. We write \(\overline H\) for the integral of \(\sum_jH_j\) over \(\theta\).

For unrestricted queries we also need room for repeated arrivals. A slot with recognition time \(\sigma\) has \(p(1-\sigma)\) expected arrivals after this time, and at least one with probability \(1-\sigma^p\). We require in each copy and layer
\begin{equation}\label{eq:tree-repeats}
 H_j>\int_{\text{slots of level }j}\bigl(p(1-\sigma)+\sigma^p\bigr)\,d\mu .
\end{equation}
Subtracting \(u_j\) on both sides shows that \(e_j\) exceeds the expected weight of the repeated arrivals.

\subsubsection{The lower bound for groups}

Under the conditions above, the lower bound depends only on the total allowance \(\overline H\). A smaller allowance gives a larger bound.

\begin{lemma}[Lower bound with groups]\label[lemma]{lem:chain}
Assume \cref{eq:tree-base,eq:tree-width,eq:tree-credit,eq:tree-time}, and let \(\overline H>1\). Then the conclusion of \cref{thm:lower}(ii) for polynomially many queries holds for every factor below \(p\overline H/(\overline H-1)\). If \cref{eq:tree-repeats} holds as well, the conclusion for unrestricted queries holds for these factors. Both statements remain true for limits of such parameters.
\end{lemma}

We use \(m\) successive stages. Each stage consists of \(N_0\) copies of the family with \(\theta=(k-1)/N_0\), \(1\le k\le N_0\), and the weights in each copy are divided by \(N_0\). Let \(H_*\) be the mean of \(\sum_jH_j\) over the copies, which tends to \(\overline H\) as \(N_0\to\infty\). For a set \(S\) let \(x_i(S)\) be \(iH_*\) minus the weight of \(S\) in the first \(i\) stages, with \(x_0=0\). The indices in stage \(i\) are determined by the preceding stages through
\begin{equation}\label{eq:chain-y}
 y=\min\{U,\max\{1,i-x_{i-1}(S)\}\}.
\end{equation}

In each final interval the copies take turns. Fix \(\nu>0\) smaller than every \(\bar c_j-g_j\), and end the first visit to level \(j\ge1\) at \(\bar c_j-\nu\) in every copy. At the second visit to this level, the copies wait at \(\bar c_j-\nu\) until their turn, then advance at rate \(N_0\) up to \(u_j\). The mean over the copies of the sums of the indices is thus \(y\), and all indices are nondecreasing in \(y\). All layers of one level in one copy have the same index.

For the finite construction, we fix the numbers of copies and groups. We approximate the parameters by rational numbers such that the weak linear inequalities and the equalities between endpoints remain valid, including \(p d_j\le W_j\). The totals and the group thresholds are defined by their formulas with these rational parameters. In the schedule and its cutoffs, the sums of the rational endpoints replace \(1\) and \(U\), while the function \(V\) in the analysis stays unchanged. We then take a common grid through the endpoints, the group thresholds, and all possible \(g+bW\) and \(xd\). We round the varying indices down to this grid, and choose count parameters that clear all denominators, including those in the numbers of good records.

For fixed replication counts the unrounded indices are continuous piecewise linear functions of \(y\) and the endpoints. We can therefore take the grid fine enough that the changes of indices, cutoffs, and sums of endpoints are all at most \(\xi\), with \(8\xi<\nu\). The strict rank inequalities persist by continuity. The convergence of the recognition times below ensures the same for the integral inequalities. In bounds on the number of slots we can round the endpoints \(u_j\) down and keep their sum at most \(U\).

\begin{lemma}[The stages form a \(p\)-system]\label[lemma]{lem:stage-system}
If the counts of each stage are sufficiently large compared with those of the preceding stages, the family of all stages is a \(p\)-system.
\end{lemma}
\begin{proof}
Deleting a record in one stage does not increase \(y\) in any later stage, so no later index increases, and the family is down-closed.

Let \(S\) be maximal in a set of records, and let \(T\) be a feasible subset of the same set. Let \(i\) be the last stage in which \(S\) has weight at least \(e_j\) in some layer, in local units, where \(j\) is the level of this layer. In all later stages every layer has weight less than \(e_j\). After one more record its weight is at most \(e_j\) by integrality, so it passes the ordinary test at every index. Neither an addition in a later stage nor the change of the indices caused by an addition in an earlier stage can therefore violate a test in the later stages. Hence \(T\) is contained in \(S\) in the later stages. If there is no such stage \(i\), then \(T\subseteq S\).

In stage \(i\), \(S\) is maximal in every copy for the indices given by the preceding stages, because an addition in one copy has no effect on the other copies of the same stage. Consider the difference between \(p\) times the size of \(S\) and the size of \(T\) in one copy. By \cref{lem:chain-ratio} it is nonnegative in every copy, and in at least one copy it exceeds a positive constant times the count parameter of this stage. In the stages before \(i\) the set \(T\) has at most a constant times their count parameters many records. If the count parameter of stage \(i\) is large enough, the difference in stage \(i\) pays for them. Thus \(|T|\le p|S|\).
\end{proof}

By \cref{lem:stage-system} the instance is a \(p\)-system. All good records together form a feasible set of weight \(\kappa mH_*\). As the rank bound we supply the sum of the numbers \(pH_jM\) over the individual layers, rounded up.

As for single layers, we compare the true run with a run whose oracle knows less. The comparison run uses only the ordinary and the extra tests. We divide the pass into \(L\) intervals and let \(t\) be the right endpoint of the current one. In stage \(i\) we compute the indices of the copies at
\[
 y_i^+(t)=\min\{\widetilde U,V(t)+2\eta_i\},\qquad \eta_i=10^i/\sqrt{N_0},
\]
where \(\widetilde U\le U\) is the rational upper cutoff and \(\xi<\eta_1\). A slot is \emph{allowed} at time \(t\) if its index is at most the index of its layer plus \(2\xi\). Moreover, for \(j\ge1\), all slots of a layer of level \(j\) are allowed once its index is at least \(\bar c_j-4\xi\). A record is \emph{visible} if its slot is allowed when it arrives. As in the case of single layers, the comparison run treats a grouped record that is not visible as ungrouped during its arrival interval, and it uses the true slots of all records afterwards. It does not use the good flags.

Let \(R(t)\) denote the number of slots of a layer with a visible arrival by time \(t\), divided by its count parameter. In a copy we average the layers of each level and sum over the \(l+1\) levels. We then average over the copies. This corresponds to the division of the weights.
This averaged number is at most \(V(t)-1\) up to small errors.

\begin{lemma}[Occupied slots in a stage]\label[lemma]{lem:stage-occupancy}
In stage \(i\), the sum of \(\E R(t)\) over the levels, averaged over the copies, is at most
\begin{equation}\label{eq:chain-occupancy}
 V(t)-1+2\eta_i+\frac U{N_0}+6(l+1)\xi+\frac{pU}L .
\end{equation}
As \(N_0,L\to\infty\) and \(\nu,\xi\to0\), the first times at which the slots are allowed converge to the recognition times defined above, uniformly in the copies and except for slots of total weight tending to zero.
\end{lemma}
\begin{proof}
At any one time only one level can be advancing through a final interval. The waiting copies have index \(\bar c_j-\nu<\bar c_j-4\xi\), so only the copy that is currently advancing can have slots allowed far beyond its index. The mean allowed weight at time \(t\) is therefore at most \(V(t)+2\eta_i+U/N_0+6(l+1)\xi\). A slot that is allowed from time \(\sigma\) on has a visible arrival by time \(t\) with probability
\[
 1-(1-t+\sigma)^p=\int_\sigma^tk(t-v)\,dv .
\]
Summing over the slots gives the convolution of the allowed weight with \(k\). Since \(\int_0^tk\le1\) and \(k*V=V-1\), the main term is \(V(t)-1\) and the error terms do not increase. The use of right endpoints changes the result by at most \(pU/L\), because the allowed weight is nondecreasing and \(k\le p\).

It remains to prove the convergence of the recognition times. We compare the index sum at which a slot becomes allowed with the index sum at which it is reached in the limiting schedule. There are three sources of error.
\begin{itemize}[itemsep=1pt,topsep=3pt]
\item Shortening each first visit by \(\nu\) and extending the corresponding final interval by \(\nu\) shifts a visit by at most \(2(l+1)\nu\) in the index sum.
\item In a final interval one turn changes the mean of the index sums by at most \(U/N_0\).
\item The rational approximations, the rounding, and the two margins \(2\xi\) and \(4\xi\) change the index sum by at most \(6(l+1)\xi\), if the endpoint approximations are sufficiently fine.
\end{itemize}
Together with the advance \(2\eta_i\) in \(y_i^+\), the index sum changes by at most
\[
 \tau_i=2\eta_i+U/N_0+2(l+1)\nu+6(l+1)\xi .
\]
By \cref{lem:density}, \(V'\ge p\) on \([0,1]\), so the inverse of \(V\) on \([1,U]\) has slope at most \(1/p\). The time at which a slot is reached therefore changes by at most \(\tau_i/p\), and the use of right endpoints adds at most \(1/L\). This applies to all slots except those in the strips of width \(\nu\) that are left for the second visits and those within the margins of an endpoint. The total weight of the excluded slots tends to zero with \(\nu\) and \(\xi\).
\end{proof}

The next lemma collects the events under which the comparison run follows its expected course. Let \(\Lambda\) be the number of individual layers in all stages, let \(M_-\) and \(M_+\) be the smallest and the largest count parameter, let \(H_+\) be the largest number \(H_j\), and put \(N=\lfloor n/\Lambda\rfloor\). The comparison type of a record consists of its individual layer, its slot or a symbol for an ungrouped record, and its arrival interval. There are at most \(C=\Lambda L(1+UM_+)\) types. We use the numbers \(h\) and \(A(s,n,C)\) of \cref{lem:recover-names}, where \(s\) is the number of bits of memory.

\begin{lemma}[Typical comparison runs]\label[lemma]{lem:stage-events}
Let \(L\ge4pU/\xi\) and let \(n\) be sufficiently large. The following statements hold in the comparison run except with probability at most
\begin{equation}\label{eq:stage-risk}
 \Delta_N=\frac{2\Lambda LU}{\xi^2M_-}+\frac{\Lambda L}{\xi M_-}+L A(s,n,C)
       +\frac{4\Lambda L^2}N\left(1+\frac{hpH_+}\xi\right).
\end{equation}
\begin{enumerate}[label=(\roman*)]
\item Every cell is nonempty, and fewer than \(\xi M\) grouped records of a layer with count parameter \(M\) arrive in any one interval.
\item In every layer and at the end of every interval, the number \(R(t)\) deviates from its expectation by at most \(\xi\). The same holds if we count only the slots outside the final intervals.
\item In every layer with count parameter \(M\), at most \(\xi M\) of the records that are used after their arrival interval are grouped but not visible or are ungrouped and good.
\end{enumerate}
\end{lemma}

The proof is in \cref{app:groups}. It follows the argument of \cref{lem:layer-agreement}.

On these events both oracles give the same answers, apart from the alternative.

\begin{lemma}[Agreement of the tests]\label[lemma]{lem:stage-labels}
Assume the events of \cref{lem:stage-events}, and let a request pass all stages before stage \(i\) in the comparison run with \(y\le V(t)+2\eta_i\). Consider the tests of a copy in stage \(i\) up to the first one that rejects the request.
\begin{enumerate}[label=(\roman*)]
\item No group is high, so \(v=z_j\) in \cref{eq:tree-shift}.
\item The decision whether the layer passes under the ordinary test or the extra test is the same with the comparison labels and with the true labels.
\end{enumerate}
\end{lemma}
\begin{proof}
\emph{Part (i).} We show by induction on \(j\) that a family of depth \(j\) that passes without the alternative has an adjusted count of at most \(B_j\). For \(j=0\) the count is at most \(H_0=B_0\). Let \(j\ge1\). By the induction hypothesis no group is high, so \(b=0\) and \(v=z_j\). Let \(x\) be the fraction of low groups. The mean adjusted count of the groups is at most
\[
 (1-x)B_{j-1}+x(A_{j-1}-D_j)\le B_{j-1}-xD_j .
\]
The new layer satisfies \(s+m_j\le H_j+xd_j\). Under the ordinary test at \(z_j\) this follows from \(P(z_j)+m_j\le z_j\), and under the extra test it follows from \(P(u_j)+m_j\le u_j\). The adjusted count of the family is therefore at most
\[
 r_j(B_{j-1}-xD_j)+H_j+xd_j=r_jB_{j-1}+H_j+x(d_j-r_jD_j)\le B_j ,
\]
where the last step uses \(r_jD_j<d_j\) and \(x\le1\).

\emph{Part (ii).} Both indices use the same rational cutoffs. Since \(y\le V(t)+2\eta_i\) and \(y\) is bounded by the upper cutoff, \(y\le y_i^+(t)\). The indices are nondecreasing, so every slot with index at most \(z_j\) is allowed in the current interval. The two versions of the labels therefore agree for the ordinary test at \(z_j\) and for the marked slots. This settles level zero. Consider a layer of level \(j\ge1\). If all its slots are allowed, the extra test agrees as well. Otherwise the slots are allowed up to an index \(v'\) with \(z_j\le v'\le\bar c_j-2\xi\le c_j-2\xi\). A record of the request in a slot above \(v'\) is not visible. It was used after its arrival interval or it arrived in the current one, so fewer than \(2\xi M\) slots above \(v'\) meet the request, even with the true labels. Hence in both versions
\[
 P(u_j)-P(z_j)\le v'-z_j+2\xi\le c_j-z_j .
\]
If the extra test holds, then
\[
 s\le P(u_j)+e_j+xd_j\le P(z_j)+(c_j-z_j)+e_j+d_j=P(z_j)+H_j-z_j ,
\]
and the ordinary test holds as well. Both versions therefore accept if and only if the ordinary test holds. The extra test alone can change its answer in a layer that passes the ordinary test. Only their disjunction is used. The marks agree in either case, so a passing family has the same adjusted count in both runs. This proves agreement successively from the innermost groups up to the last layer.
\end{proof}

The next lemma shows that a low group misses enough weight to pay for the additional records that the extra test permits.

\begin{lemma}[Missing weight in a copy]\label[lemma]{lem:stage-missing}
Assume the events of \cref{lem:stage-events}, let the error parameters be sufficiently small, and let a request pass all stages before stage \(i\) with \(y\le V(t)+2\eta_i\). If it passes a copy in stage \(i\) in the comparison run, then the sum of \(H_j-s_j\) over the levels of the copy, with layers of one level averaged, is at least the sum of \(z_j-R_j(t)\) minus \((l+1)\xi\).
\end{lemma}
\begin{proof}
For a layer of level \(j\) put
\[
 \phi_j=(H_j-s_j)-(z_j-R_j(t))+\xi .
\]
For a family that ends at level \(j\), let \(F_j\) be the sum of these numbers over its layers in units of weight, and let \(G_j\) be the sum in units of the count parameter of its last layer. With a bar for the average over the groups,
\[
 F_0=G_0=\phi_0,\qquad F_j=\overline F_{j-1}+\phi_j,\qquad G_j=r_j\overline G_{j-1}+\phi_j .
\]
We prove by induction that \(F_j\ge0\) and \(F_j\ge G_j\) for every family in the copy. For \(j=l\) the first inequality is the claim.

If a layer passes under the ordinary test, then \(H_j-s_j\ge z_j-P(z_j)\). A slot counted in \(P(z_j)\) contains a visible record or a record that was not visible and is used after its arrival interval, so \(P(z_j)\le R_j(t)+\xi\). Hence \(\phi_j\ge0\). This proves both claims for \(j=0\).

Let \(j\ge1\). In every group \(F_{j-1}\ge0\), \(F_{j-1}\ge G_{j-1}\), and \(r_j\le1\), so \(F_{j-1}\ge r_jF_{j-1}\ge r_jG_{j-1}\). Averaging over the groups gives \(F_j\ge G_j\). If \(\phi_j\ge0\), then \(F_j\ge0\) follows as well. Suppose that \(\phi_j<0\). Then the layer passes under the extra test, which gives \(H_j-s_j\ge u_j-P(u_j)-xd_j\). In the comparison run every current record in a slot is visible, since invisible records are treated as ungrouped in their arrival interval. Previously invisible records used later account for at most \(\xi M\) slots by \cref{lem:stage-events}(iii), so \(P(u_j)\le R_j(t)+\xi\). Thus
\begin{equation}\label{eq:phi-lower}
 \phi_j\ge u_j-z_j-xd_j\ge-xd_j .
\end{equation}
Moreover \(z_j>u_j-xd_j\ge c_j\). Hence the final interval of this copy at level \(j\) has begun, and by \cref{eq:tree-start} and \(y\le V(t)+2\eta_i\) we have \(t\ge t_j\) up to an error that tends to zero.

We show that every low group has \(F_{j-1}>d_j\). Let \(\Sigma\) denote the sum over the layers of the group in units of the count parameter of its last layer. Since the group is low,
\[
 \Sigma(H_i-s_i-m_i)=A_{j-1}-(\text{adjusted count})\ge D_j ,
\]
and by the definition of \(\phi_i\)
\[
 G_{j-1}=\Sigma(H_i-s_i-m_i)-\Sigma\bigl(z_i-R_i(t)-m_i-\xi\bigr) .
\]
The number \(z_i-R_i(t)\) is at most the number of slots through \(z_i\) without a visible arrival. Such a slot is of one of three kinds. It is marked and does not meet the request, or it is marked and meets the request in a record that was not visible, or it lies outside the final interval. The first two kinds contribute at most \(m_i+\xi\). For the third kind, the probability that a slot has no visible arrival by time \(t\) is at most \((1-t_j+\sigma)^p\) up to an error that tends to zero, because it decreases with \(t\). By \cref{eq:tree-missing} and the concentration events, the second sum is at most \(M_j^*+\zeta\), where \(\zeta\) tends to zero with the error parameters. By \cref{eq:tree-time} we can choose these so small that
\[
 F_{j-1}\ge G_{j-1}\ge D_j-M_j^*-\zeta>d_j .
\]
A fraction \(x\) of the groups is low, and the other groups have \(F_{j-1}\ge0\). Hence \(\overline F_{j-1}\ge xd_j\), and \(F_j\ge0\) by \cref{eq:phi-lower}.
\end{proof}

The bound on the missing weight limits how many stages a request can pass by time \(t\).

\begin{lemma}[Progress through the stages]\label[lemma]{lem:stage-progress}
Assume the events of \cref{lem:stage-events}, and let the error parameters be sufficiently small. If a request in the interval with right endpoint \(t\) passes the stages \(1,\ldots,i\) in the comparison run, then
\begin{equation}\label{eq:chain-invariant}
 i-x_i\le V(t)-1+\eta_{i+1}.
\end{equation}
\end{lemma}
\begin{proof}
We use induction on \(i\). For \(i=0\) both \(i\) and \(x_0\) vanish. Assume the claim for \(i-1\). Since \(V(t)\ge1\),
\[
 \max\{1,i-x_{i-1}\}\le V(t)+\eta_i ,
\]
so \(y\le V(t)+\eta_i\) even with the rational lower cutoff, which is at most \(1+\xi\). We also have \(i-x_{i-1}\le y+\eta_i+\xi\). This follows directly unless the upper cutoff applies, in which case we use the last display, \(V(t)\le U\), and the fact that the upper cutoff is at least \(U-\xi\).

We average \cref{lem:stage-missing} over the copies. The mean of the sums of the \(z_j\) is \(y\) up to rounding. With \cref{lem:stage-occupancy} and the concentration of \(R_j(t)\),
\[
 x_i-x_{i-1}\ge y-(V(t)-1)-2\eta_i-\frac U{N_0}-10(l+1)\xi-\frac{pU}L .
\]
Combining this with \(i-x_{i-1}\le y+\eta_i+\xi\) gives
\[
 i-x_i\le V(t)-1+3\eta_i+\frac U{N_0}+11(l+1)\xi+\frac{pU}L .
\]
We choose \(N_0\) large, then \(\nu\) and \(\xi\) small, and then \(L\) large, so that the last three terms sum to less than \(\eta_1\le\eta_i\). The right side is then at most \(V(t)-1+4\eta_i\le V(t)-1+\eta_{i+1}\).
\end{proof}

It remains to exclude the alternative. For polynomially many queries the algorithm is unlikely to find a large set of good records. For unrestricted queries the allowance \(e_j\) is larger than the number of repeated arrivals that the algorithm can use.

\begin{lemma}[The alternative in the groups]\label[lemma]{lem:stage-alternative}
Consider the requests of the comparison run and the layers in which the ordinary test at the current index fails with the true labels. The alternative fails in all these layers as well, except with the following probability in addition to \(\Delta_N\).
\begin{enumerate}[label=(\roman*)]
\item If the algorithm makes at most \(Q(n)\) queries, the probability is at most
\[
 \Psi_N=(Q(n)+1)\Lambda\left(\frac\kappa p\right)^{e_-M_-},\qquad e_-=\min e_j>0 ,
\]
for all sufficiently large \(n\), where the minimum is over all layers.
\item If \cref{eq:tree-repeats} holds, there is a number \(\omega>0\) that depends only on the parameters of the levels such that, for \(\xi\le\omega\) and sufficiently small error parameters, the probability is at most
\[
 \Psi_N=\frac{\Lambda(p^2U+4pH_+)}{\omega^2M_-}
\]
for any number of queries.
\end{enumerate}
\end{lemma}

The proof is in \cref{app:groups}. It adapts the argument of \cref{lem:alternative}.

With the alternative excluded, the two runs agree, and the progress bound limits the value of the output.

\begin{proof}[Proof of \cref{lem:chain}]
We run the algorithm on the true instance and in the comparison run with the same records, order, and coins. Suppose that the events of \cref{lem:stage-events,lem:stage-alternative} hold. We show that the two oracles give the same answer to every request of the comparison run.

Consider a request in the interval with right endpoint \(t\), and examine its stages in order. If it passes the stages before stage \(i\) in the comparison run, then \(y\le V(t)+2\eta_i\) in stage \(i\), as shown in the proof of \cref{lem:stage-progress}. Consider the tests of stage \(i\) in order. As long as no layer has rejected the request, \cref{lem:stage-labels} shows that no group is high and that the disjunction of the two tests agrees under both labelings. Thus a layer that passes one of the two tests passes for both oracles. If it fails both, then the ordinary test fails with the true labels, the alternative fails by \cref{lem:stage-alternative}, and both oracles reject the request. This proves the claim. By induction over the requests, the two runs are identical through the output.

The output \(S\) is feasible and belongs to the last interval, whose right endpoint is \(1\). By \cref{lem:stage-progress} its weight is at most
\[
 mH_*-x_m(S)\le m(H_*-1)+U-1+\eta_{m+1} .
\]
On the remaining event of probability at most \(\Delta_N+\Psi_N\), its weight is at most the total \(pmH_*\) of the numbers \(pH_j\) over all layers. Therefore
\begin{equation}\label{eq:stage-output}
 \E f(S)\le m(H_*-1)+U-1+\eta_{m+1}+pmH_*(\Delta_N+\Psi_N) .
\end{equation}

Let \(1\le\alpha<p\overline H/(\overline H-1)\), and suppose that an algorithm has factor \(\alpha\). The good records form a feasible set of weight \(\kappa mH_*\), so \(\E f(S)\ge\kappa mH_*/\alpha\). We choose the parameters in the following order. As \(m\to\infty\), \(\kappa\to p\), and \(H_*\to\overline H\),
\[
 \frac{\kappa mH_*}{m(H_*-1)+U}\longrightarrow\frac{p\overline H}{\overline H-1}>\alpha .
\]
We fix \(m\) and \(\kappa\) for which the quotient exceeds \(\alpha\) once \(H_*\) is close to \(\overline H\). We then take \(N_0\) large, \(\nu\) and \(\xi\) small, and \(L\) large, so that \(H_*\) is close enough to \(\overline H\), \(\eta_{m+1}\le1\), and all requirements of the preceding lemmas hold. The number
\[
 \theta'=\frac{\kappa mH_*/\alpha-\bigl(m(H_*-1)+U-1+\eta_{m+1}\bigr)}{pmH_*}
\]
is then positive, and \(\Delta_N+\Psi_N\ge\theta'\) by \cref{eq:stage-output}.

The numbers of copies and groups and the ratios of the count parameters are now fixed. All count parameters are fixed multiples \(C_\iota M_0\) of a common number \(M_0\), which we still have to choose. For unrestricted queries we take \(M_0\) to be a constant so large that
\[
 \frac{2\Lambda LU}{\xi^2M_-}+\frac{\Lambda L}{\xi M_-}+\Psi_N\le\frac{\theta'}2 .
\]
For at most \(n^b\) queries we take \(M_0=\lceil C_0\log n\rceil\) with \(e_-(\min_\iota C_\iota)C_0\log(p/\kappa)>b+1\). Then \(\Psi_N\le(n^b+1)\Lambda n^{-b-1}\) tends to zero, and so do the first two terms. In both cases \(C=O(\log n)\), so \(LA(s,n,C)+4\Lambda L^2/N\to0\) by \cref{eq:old-name-count}. For large \(n\) the last term in \cref{eq:stage-risk} must account for the rest, that is,
\[
 \frac{4\Lambda L^2}N\cdot\frac{hpH_+}\xi\ge\frac{\theta'}4 .
\]
Since \(N\ge n/\Lambda-1\) and all other numbers are constant, \(h=\Omega(n)\). By the definition of \(h\) in \cref{lem:recover-names}, \(s=\Omega(n\log n)\). The rank bound is a constant multiple of \(M_0\). It is constant for unrestricted queries and \(\Theta(\log n)\) for polynomially many queries.

Finally, let \(\overline H\) be a limit of values \(\overline H'\) for parameters that satisfy the conditions. For a factor below \(p\overline H/(\overline H-1)\) we choose such parameters with \(\overline H'\) so close to \(\overline H\) that the factor is also below \(p\overline H'/(\overline H'-1)\), and apply the preceding argument.
\end{proof}

\subsubsection{The choice of the parameters}

For \(p\ge3\) and polynomially many queries we use five levels and choose the parameters such that the total allowance tends to \(U\).

\begin{lemma}[Parameters for \(p\ge3\)]\label[lemma]{lem:five-levels}
Let \(p\ge3\). There are parameters for \(l=4\) that satisfy the conditions of \cref{lem:chain} for polynomially many queries and for which \(\overline H\) is arbitrarily close to \(V(1)\).
\end{lemma}

The proof is in \cref{app:groups}.

For \(p=2\) and unrestricted queries we use two levels. The allowance of each copy has to cover its repeated arrivals. A copy that advances early has more of them, so we let the allowance and the number \(d_1\) depend on the position \(\theta\) of the copy.

\begin{lemma}[Two levels at \(p=2\)]\label[lemma]{lem:two-levels}
Let \(p=2\). There are parameters for \(l=1\) that satisfy the conditions of \cref{lem:chain} for unrestricted queries and for which \(\overline H\) is arbitrarily close to \(1+2I_2\).
\end{lemma}

The proof is in \cref{app:groups}.

\subsection{Linear objectives: a moving interval of slots at \texorpdfstring{\(p=2\)}{p = 2}}\label{sec:window}

This subsection proves the bound for polynomially many queries at \(p=2\). We return to one layer at a time. In \cref{sec:low} a test counts the occupied slots in a prefix of the layer, and a slot that enters the prefix stays there. The rank comparison is then expensive, because at the last test the prefix is the whole layer and leaves little room for ungrouped records. We now drop a slot from the test once enough later slots have entered. The slots in a test form an interval of length at most half the length of the layer, so at least half a layer of arbitrary records is always allowed. The price is that the algorithm need not fill the slots that have left the interval. We compute this loss from the times at which the slots entered.

In this subsection \(k(u)=2(1-u)\), and the symbols \(D,d,W,H,\Delta\) refer to the construction below.

\subsubsection{The time inequality}

Let \(D>1\), and let \(W\) be a continuous nondecreasing function on \([0,1]\) with \(W(0)=1\) and \(W(1)\le2D\). The number \(W(t)\) will bound the length of the slots that are recognizable by time \(t\). For \(0<x\le W(t)\) let
\[
 \sigma(x)=\min\{u:W(u)\ge x\},\qquad
 R_t(x)=1-(1-t+\sigma(x))^2 ,
\]
and put \(R_t(x)=0\) for \(x>W(t)\). A slot at position \(x\) is recognizable from time \(\sigma(x)\) on. Each of its two records misses the time interval \([\sigma(x),t]\) with probability \(1-t+\sigma(x)\), so \(R_t(x)\) is the probability that at least one of them arrives in this interval. At time \(t\) the test counts the slots in \((b(t),W(t)]\) with \(b(t)=[W(t)-D]_+\). We require
\begin{equation}\label{eq:window-time}
 1+b(t)+\int_{b(t)}^{W(t)}R_t(x)\,dx\le W(t)
 \qquad(0\le t\le1).
\end{equation}
Equivalently, the expected length of the empty slots in the interval is at least one. The slots that have left the interval contribute their full length \(b(t)\), whether they are occupied or not.

We compare this condition with the function \(V\) of single layers. For every \(b\ge0\),
\begin{equation}\label{eq:window-indicator}
 \int_b^{W(t)}R_t(x)\,dx=\int_0^tk(t-u)\,[W(u)-b]_+\,du ,
\end{equation}
because \(R_t(x)=\int_0^tk(t-u)\ind_{\{x\le W(u)\}}\,du\). At \(b=0\) the right side is \((k*W)(t)\), so the left side of \cref{eq:window-time} equals
\begin{equation}\label{eq:window-loss}
 1+(k*W)(t)+\int_0^{b(t)}(1-t+\sigma(x))^2\,dx .
\end{equation}
Without the last integral, equality would give \(W=V\) by \cref{eq:slot-renewal}. The last integral is the expected length of the slots to the left of the interval that have had no arrival between recognition and time \(t\).

\begin{lemma}[Moving interval]\label[lemma]{lem:window}
Suppose that \(D\) and \(W\) satisfy the conditions above and \cref{eq:window-time}. Then a factor below \(4D/(2D-1)\) for linear objectives on \(2\)-systems requires \(\Omega(n\log n)\) bits in one pass with polynomially many queries, on instances of rank \(\Theta(\log n)\).
\end{lemma}

The next two parts construct the instance and analyze the comparison run. The proof of \cref{lem:window} follows at the end of the second part.

\subsubsection{The instance}

Fix a query bound \(n^b\) and a number \(m\) of layers. Choose rational numbers \(1<d<D\), \(1<\kappa<2\), and \(\epsilon>0\), and put
\[
 H=2d+3\epsilon .
\]
We use a grid of spacing \(\delta\) on \([0,2d]\), where \(d/\delta\) is an integer, and write \(\lfloor y\rfloor_\delta\) for rounding down to the grid.

As in \cref{sec:low}, the records are divided as evenly as possible among the layers and receive uniform distinct names in \([n^4]\). A record of layer \(i\) has weight \(1/M_i\), where \(M_i=C_i\lceil C_0\log n\rceil\) for a constant \(C_0\). The positive integers \(C_i\) clear the denominators of all counts and allowances below. We choose them successively such that
\begin{equation}\label{eq:window-sep}
 2H\sum_{j<i} C_j\le\epsilon C_i .
\end{equation}

Layer \(i\) has \(2dM_i\) slots of two records each, with \(\delta M_i\) slots in every grid interval. The records are assigned to the slots uniformly, and the remaining records are ungrouped. Among the \(4dM_i\) grouped records a uniform subset of \(2\kappa dM_i\) records is \emph{good}. All choices are independent between the layers. A record displays only its name and its layer.

For a set \(S\) let \(s_i=|S_i|/M_i\) be its weight in layer \(i\), and let
\[
 x_i=\sum_{j\le i}(H-s_j),\qquad x_0=0,\qquad v_i=i-x_{i-1} .
\]
The number \(v_i\) determines the first test of layer \(i\), which is
\[
 z_i=\lfloor\min\{2d,[v_i]_+\}\rfloor_\delta .
\]
For a grid point \(z\) let \(I_z=([z-d]_+,z]\), and let \(P_i(z)M_i\) be the number of slots in \(I_z\) that meet \(S_i\). The \emph{ordinary test} at \(z\) is
\begin{equation}\label{eq:window-test}
 s_i\le 2d-|I_z|+P_i(z)+\epsilon\left(3-\frac z{2d}\right).
\end{equation}
The \emph{alternative} requires that \(S_i\) contains no ungrouped record and that both records of every slot with two records of \(S_i\) are good. Layer \(i\) passes if it satisfies the ordinary test at some grid point \(z\ge z_i\) or the alternative. A set is feasible if all its layers pass.
These tests define a \(2\)-system. The set of all good records has weight \(2\kappa d\) in every layer, while a feasible set has weight at most \(H\) in a layer that passes an ordinary test.

\begin{lemma}[The moving interval gives a \(2\)-system]\label[lemma]{lem:window-system}
The feasible sets form a \(2\)-system of rank \(\Theta(\log n)\). The set of all good records is feasible and has weight \(2\kappa dm\). A feasible set has weight at most \(H\) in every layer that passes an ordinary test and at most \(4d<2H\) in every other layer.
\end{lemma}
\begin{proof}
We first show that the family is down-closed. Deleting a record from an earlier layer increases \(x_{i-1}\), so \(v_i\) and \(z_i\) do not increase, and every test that was allowed in layer \(i\) is still allowed. Deleting a record from layer \(i\) decreases \(s_iM_i\) by one and \(P_i(z)M_i\) by at most one, so an ordinary test that holds is preserved. The alternative is preserved as well.

A layer that contains only good records passes under the alternative, so the set of all good records is feasible. In layer \(i\) it has weight \(2\kappa d\). Since \(P_i(z)\le|I_z|\), an ordinary test implies \(s_i\le2d+3\epsilon=H\). Under the alternative the layer contains only grouped records, whose total weight is \(4d<2H\). The rank therefore lies between \(2\kappa d\sum_iM_i\) and \(2H\sum_iM_i\). As the rank bound we supply \(r=\lceil2H\sum_iM_i\rceil\).

It remains to compare two sets. Let \(S\) be a maximal feasible subset of a set of records, and let \(T\) be any feasible subset of the same set. We show that \(|T|\le2|S|\). Let \(i\) be the last layer with \(s_i\ge d+2\epsilon\).

We first consider the layers \(j>i\), or all layers if there is no such \(i\). Here \(s_j<d+2\epsilon\). The right side of \cref{eq:window-test} is at least \(d+2\epsilon\) at every \(z\), because \(|I_z|\le d\) and \(z\le2d\). By integrality, layer \(j\) still passes the ordinary test at every grid point after one more record is added to it. An addition to an earlier layer changes only the first tests of the later layers, so these layers pass as well. By maximality, no available record of layer \(j\) lies outside \(S\), and \(T_j\subseteq S_j\). If there is no layer \(i\), then \(T\subseteq S\), and we are done.

In layer \(i\) we prove that
\begin{equation}\label{eq:window-margin}
 2s_i-\frac{|T_i|}{M_i}\ge\epsilon .
\end{equation}
Adding a record of \(T_i\setminus S_i\) to \(S\) does not change \(z_i\), and all later layers still pass. By maximality, such an addition violates every test of layer \(i\) that is allowed for \(S\). There are four cases.
\begin{itemize}[itemsep=2pt,topsep=3pt]
\item If \(T_i\subseteq S_i\), the left side of \cref{eq:window-margin} is at least \(s_i\ge d+2\epsilon\).
\item If \(T_i\) passes an ordinary test, then \(|T_i|/M_i\le H\), and \(2s_i\ge2d+4\epsilon=H+\epsilon\).
\item Suppose that \(T_i\not\subseteq S_i\), that \(T_i\) passes under the alternative, and that \(S_i\) passes the ordinary test at \(z\). Adding a record of \(T_i\setminus S_i\) violates this test. By integrality the test holds with equality for \(S_i\). If the added record were in a slot of \(I_z\) that does not meet \(S_i\), both sides of the test would increase by \(1/M_i\), and the test would still hold. All records of \(T_i\) in \(I_z\) therefore lie in slots that meet \(S_i\), and there are at most \(2P_i(z)M_i\) of them. The slots outside \(I_z\) contain at most \(2(2d-|I_z|)M_i\) records, and \(T_i\) has no ungrouped record. With equality in \cref{eq:window-test},
\[
 \frac{|T_i|}{M_i}\le2P_i(z)+2(2d-|I_z|)=2s_i-2\epsilon\left(3-\frac z{2d}\right)\le2s_i-4\epsilon .
\]
\item Suppose that \(T_i\not\subseteq S_i\), that \(T_i\) passes under the alternative, and that \(S_i\) passes only under the alternative. A record in a slot that does not meet \(S_i\) can be added without violating the alternative. Every slot that meets \(T_i\) therefore meets \(S_i\). Let \(P_i^*M_i\) be the number of slots that meet \(S_i\), so \(|T_i|\le2P_i^*M_i\). The ordinary test at \(2d\) is always allowed, and it fails for \(S_i\). At most \(dM_i\) slots lie outside \(I_{2d}\). Hence
\begin{equation}\label{eq:window-rest}
 s_i>d+2\epsilon+P_i(2d)\ge P_i^*+2\epsilon ,
\end{equation}
and \(2s_i-|T_i|/M_i>4\epsilon\).
\end{itemize}
This proves \cref{eq:window-margin}.

In the layers \(j<i\) the set \(T\) has at most \(2H\sum_{j<i}M_j\le\epsilon M_i\) records by \cref{eq:window-sep}. Together with \cref{eq:window-margin} and \(|T_j|\le|S_j|\) for \(j>i\) we obtain \(|T|\le2|S|\).
\end{proof}

\subsubsection{The comparison run}

We divide the pass into \(L\) time intervals as in \cref{sec:low}. Fix a small \(\tau>0\), and put \(\eta_i=10^i\tau\) and \(\Delta=D-d\). We choose \(d\) close to \(D\), then \(\delta\) and \(\xi>0\) small, and then \(L\) large, such that
\begin{equation}\label{eq:window-error}
 7\Delta+3\delta+2\xi+\frac{4D}L<\tau,\qquad
 2\xi<\frac{\epsilon\delta}{2d},\qquad L\ge\frac{8d}\xi .
\end{equation}
In the interval with right endpoint \(t\), a grouped record of layer \(i\) is \emph{visible} on arrival if its slot has position at most
\[
 w_i(t)=\lfloor\min\{2d,W(t)+\eta_i\}\rfloor_\delta .
\]
During the interval of its arrival, the comparison oracle uses the true slot of a visible record and treats every other record as ungrouped. In later intervals it uses the true slots of all records. It tests feasibility only with the ordinary tests, so its answers do not depend on the good flags. Let \(R_i(t)M_i\) be the number of slots in \(I_{w_i(t)}\) with a visible arrival by time \(t\).
With high probability the numbers of occupied slots are close to their expectations, few hidden records are used later, and the alternative never helps.

\begin{lemma}[Typical runs for the moving interval]\label[lemma]{lem:window-events}
Fix all parameters except \(n\), and let \(C_0>(b+2)/(2\epsilon\log(2/\kappa))\). Suppose that the memory is \(o(n\log n)\) bits along a sequence of stream lengths. Along this sequence, the following statements hold in the comparison run with probability tending to one, for all layers \(i\) and all intervals.
\begin{enumerate}[label=(\roman*)]
\item At most \(\xi M_i\) grouped records of layer \(i\) arrive in the interval, and \(R_i(t)\le\E R_i(t)+\xi\) at its right endpoint \(t\).
\item At most \(\xi M_i\) records of layer \(i\) are grouped, not visible, and used after the interval of their arrival.
\item No request passes a layer under the alternative while it fails all ordinary tests of this layer that are allowed with the true slots.
\end{enumerate}
\end{lemma}
\begin{proof}
\emph{Part (i).} Each of the \(4dM_i\) grouped records of layer \(i\) arrives in a given interval independently with probability \(1/L\). The number of such arrivals has mean and variance at most \(4dM_i/L\le\xi M_i/2\) by \cref{eq:window-error}. By Chebyshev's inequality it exceeds \(\xi M_i\) with probability at most \(2/(\xi M_i)\). The positions at which records are visible depend on the time alone. The events that different slots have a visible arrival therefore depend on disjoint pairs of records and are independent. Since \(R_i(t)M_i\) counts at most \(dM_i\) slots, Chebyshev's inequality bounds the probability of \(R_i(t)>\E R_i(t)+\xi\) by \(d/(\xi^2M_i)\). The numbers of layers and intervals are fixed and \(M_i\to\infty\), so a union bound proves the claim.

\emph{Part (ii).} The comparison type of a record consists of its cell and its slot, or a symbol for an ungrouped record. There are \(C=O(\log n)\) types. As the memory is \(o(n\log n)\), the number \(h\) in \cref{lem:recover-names} is \(o(n)\). By that lemma, fewer than \(h\) distinct earlier names are used after the end of each interval, except with probability at most \(LA(s,n,C)\to0\).

Write \(N=\lfloor n/m\rfloor\). By Chebyshev's inequality, with probability tending to one every cell has at least \(N/(2L)\) records. At most \(4dM_i=O(\log n)\) of them are grouped, so at least \(N/(4L)\) are not visible for large \(n\). 

We apply \cref{lem:special-used} to the set \(\mathcal U\) of the records of the cell that are not visible. As in the proof of \cref{lem:layer-agreement}, the hidden label of a record consists of its slot, or a symbol for an ungrouped record, together with its good flag. A label is special if the record is grouped. During the interval of their arrival the comparison oracle treats all records of \(\mathcal U\) as ungrouped, and afterwards it uses the hidden label of a record only when the record occurs in a request. We fix the names, layers, and arrival times of all records, the coins of the algorithm, the hidden labels of all other records, and the list of the hidden labels in \(\mathcal U\). Permuting the labels in this list does not change which records are visible, so they are assigned to the records of \(\mathcal U\) by a uniform permutation. The expected number of grouped records among the first \(h\) that are used after the interval is therefore at most
\[
 4dM_i\cdot\frac{h}{N/(4L)}=\frac{16dLh}N\,M_i=o(M_i) .
\]
By Markov's inequality, the sum of these numbers over the cells of layer \(i\) is at most \(\xi M_i\) with probability tending to one. If fewer than \(h\) earlier names are used after each interval, the sum counts all records in the statement.

\emph{Part (iii).} Consider a request \(S\) that fails every ordinary test of layer \(i\) that is allowed with the true slots. The test at \(2d\) is one of them, so \cref{eq:window-rest} holds. The \(s_iM_i\) records of \(S_i\) meet only \(P_i^*M_i\) slots. At least \(2\epsilon M_i\) of its records therefore are ungrouped or lie in slots with two records of \(S_i\). Under the alternative there are no ungrouped records, and all these records are good. Conditional on the slot assignments, the good flags are independent of the comparison run. Since a fraction \(\kappa/2\) of the grouped records is good, the probability of this event is at most
\[
 \left(\frac\kappa2\right)^{2\epsilon M_i}\le n^{-2\epsilon C_0\log(2/\kappa)}\le n^{-b-2} .
\]
There are at most \(n^b+1\) requests, including the output, and \(m\) layers. The union bound tends to zero.
\end{proof}

The expected number of occupied slots in the interval is at most the integral in \cref{eq:window-time}, up to small errors.

\begin{lemma}[Occupied slots in the moving interval]\label[lemma]{lem:window-occupied}
For every layer \(i\) and every right endpoint \(t\) of an interval,
\begin{equation}\label{eq:window-occ}
 \E R_i(t)\le \int_{b(t)}^{W(t)} R_t(x)\,dx+
             2\eta_i+4\Delta+2\delta+\frac{4D}L .
\end{equation}
\end{lemma}
\begin{proof}
For a time \(u\) let \(\widehat u\) be the right endpoint of the interval that contains \(u\). A slot at position \(x\) has a visible arrival by time \(t\) if one of its two records arrives in an interval with right endpoint \(\widehat u\le t\) and \(x\le w_i(\widehat u)\). As \(w_i\) is nondecreasing, these intervals form a final segment \([t',t]\) of \([0,t]\) if there are any. The probability of a visible arrival is \(1-(1-t+t')^2=\int_{t'}^tk(t-u)\,du\). Summing over the slots of \(I_w\) with \(w=w_i(t)\) gives
\[
 \E R_i(t)=\int_{I_w}\int_0^t k(t-u)\ind_{\{x\le w_i(\widehat u)\}}\,du\,dx .
\]

We first replace \(I_w\) by the interval \((b(t),W(t)]\). The right endpoint \(w\) of \(I_w\) exceeds \(W(t)\) by at most \(\eta_i\). Its left endpoint is at least \(b(t)-2\Delta-\delta\). Indeed, if \(W(t)+\eta_i\le2d\), then \(w-d\ge W(t)-\delta-d\ge W(t)-D-\delta\). Otherwise \(w=2d\), and \(w-d=d=D-\Delta\ge W(t)-D-\Delta\), because \(W(t)\le2D\). The inner integral is at most one, so the part of \(I_w\) outside \((b(t),W(t)]\) contributes at most \(\eta_i+2\Delta+\delta\).

We next compare the integrand with the one using \(W(u)\). For fixed \(u\), the length of the positions counted by \(w_i(\widehat u)\) and missed by \(W(u)\) is at most \([w_i(\widehat u)-W(u)]_+\). Since \(w_i(\widehat u)\le W(\widehat u)+\eta_i\), the excess of the original double integral over the new one is at most
\[
 \int_0^tk(t-u)\bigl(\eta_i+W(\widehat u)-W(u)\bigr)\,du\le\eta_i+\frac{4D}L .
\]
Here we use \(\int_0^1k=1\) for the first term. For the second term we use \(k\le2\) and the fact that the increments of \(W\) over the \(L\) intervals, each of length \(1/L\), sum to at most \(2D\). What remains is \(\int_{b(t)}^{W(t)}R_t(x)\,dx\). The two errors sum to less than the error in \cref{eq:window-occ}.
\end{proof}

The function \(W\) therefore limits how far a request can get by a given time.

\begin{lemma}[Progress with the moving interval]\label[lemma]{lem:window-progress}
Suppose that the events of \cref{lem:window-events} hold. Then the comparison oracle and the true oracle give the same answer to every request of the comparison run. If a request in the interval with right endpoint \(t\) passes the layers \(1,\ldots,i\), then
\begin{equation}\label{eq:window-progress}
 v_{i+1}=1+i-x_i\le W(t)+\eta_{i+1} .
\end{equation}
\end{lemma}
\begin{proof}
We examine the layers of a request in order. The number \(v_1=1\) is at most \(W(t)+\eta_1\). Suppose that the request passes the layers before layer \(i\) for both oracles and that \(v_i\le W(t)+\eta_i\). We show that the oracles agree in layer \(i\) and that \cref{eq:window-progress} holds if the layer passes. Write \(w=w_i(t)\) and \(R=R_i(t)\).

For the comparison of the two oracles, note that by the assumption on \(v_i\) the first test satisfies \(z_i\le w\). A slot at a position up to \(w\) is visible in the current interval, so for \(z\le w\) both oracles use the same number \(P_i(z)\). Now let \(z>w\) be a grid point. The interval \(I_z\) contains no slots below \(I_w\). Consider a slot above \(w\) that meets the request. Its records in the request were not visible on arrival, because \(w_i\) is nondecreasing in time. They arrived in the current interval or are used after the interval of their arrival. By \cref{lem:window-events}(i) and (ii) there are at most \(2\xi M_i\) such records. For either oracle therefore
\[
 P_i(z)\le P_i(w)+2\xi .
\]
We have \(|I_z|\ge|I_w|\), and the last term of \cref{eq:window-test} is smaller at \(z\) than at \(w\) by at least \(\epsilon\delta/(2d)>2\xi\). If the ordinary test holds at \(z\), it therefore holds at \(w\) as well. For either oracle the layer passes an ordinary test if and only if it passes one with \(z_i\le z\le w\), and for these tests the oracles agree. If no ordinary test holds with the true slots, the alternative fails by \cref{lem:window-events}(iii), and both oracles reject. This proves the agreement in layer \(i\).

Suppose now that the layer passes. Then \cref{eq:window-test} holds at some grid point \(z_i\le z\le w\). We have
\begin{equation}\label{eq:window-round}
 v_i-z\le2\Delta+\eta_i+\delta .
\end{equation}
Indeed, \(z\ge z_i\ge v_i-\delta\) if \(v_i\le2d\). If \(v_i>2d\), then \(z=2d\), and \(v_i-2d\le2D+\eta_i-2d=2\Delta+\eta_i\).

The function \([z-d]_++P_i(z)\) is nondecreasing on the grid. When \(z\) increases by \(\delta\), the interval \(I_z\) loses at most \(\delta M_i\) slots at its left end. It loses none if \(z+\delta\le d\), and otherwise \([z-d]_+\) increases by \(\delta\). Since \(|I_z|=z-[z-d]_+\) and \(H=2d+3\epsilon\), \cref{eq:window-test} gives
\[
 s_i-H\le-|I_z|+P_i(z)=-z+[z-d]_++P_i(z)\le-z+[w-d]_++P_i(w) .
\]
By the definition of \(x_i\) and \cref{eq:window-round},
\begin{equation}\label{eq:window-step}
 i-x_i=v_i+s_i-H\le2\Delta+\eta_i+\delta+[w-d]_++P_i(w) .
\end{equation}

We bound the last two terms. Since \(w\le W(t)+\eta_i\) and \(d=D-\Delta\), \([w-d]_+\le b(t)+\eta_i+\Delta\). A slot in \(I_w\) that the request meets has a visible arrival or contains a record that was not visible and is used after the interval of its arrival. With \cref{lem:window-events}(i) and (ii) we obtain \(P_i(w)\le R+\xi\le\E R+2\xi\). Inserting both bounds and \cref{eq:window-occ} in \cref{eq:window-step} gives
\[
 1+i-x_i\le 1+b(t)+\int_{b(t)}^{W(t)}R_t(x)\,dx+4\eta_i+7\Delta+3\delta+2\xi+\frac{4D}L .
\]
By \cref{eq:window-time,eq:window-error} the right side is at most \(W(t)+4\eta_i+\tau\le W(t)+\eta_{i+1}\). This proves \cref{eq:window-progress} and completes the induction over the layers.
\end{proof}

We now compare the value of the output with the optimum.

\begin{proof}[Proof of \cref{lem:window}]
Suppose that an algorithm with memory \(o(n\log n)\) along a sequence of stream lengths has a factor \(\alpha<4D/(2D-1)\). We run it on the true instance and in the comparison run with the same records, order, and coins. The value oracle depends only on the names and the displayed layers, so it is the same in both runs. If the events of \cref{lem:window-events} hold, the feasibility oracles agree on every request by \cref{lem:window-progress}. By induction over the requests, the two runs are identical through the output.

On these events the output \(S\) is feasible. Let \(t_*\) be the right endpoint of the interval that contains the last arrival. We apply \cref{eq:window-progress} at \(t=t_*\) with \(i=m\) and use \(W(t_*)\le W(1)\). The weight of \(S\) is therefore
\[
 \sum_{i=1}^ms_i=mH-x_m\le m(H-1)+W(1)-1+\eta_{m+1}
\]
On the remaining event its weight is at most \(2Hm\) by \cref{lem:window-system}. The probability of this event tends to zero, so
\[
 \limsup\E f(S)\le m(H-1)+W(1)-1+\eta_{m+1} .
\]
By \cref{lem:window-system} the optimum is at least \(2\kappa dm\). The factor therefore satisfies
\[
 \alpha\ge\frac{2\kappa dm}{m(H-1)+W(1)-1+\eta_{m+1}} .
\]
We may choose the parameters before \(n\) grows. First fix \(m\), and let \(\tau\) and \(\epsilon\) tend to zero, \(d\) to \(D\), and \(\kappa\) to two. The right side tends to \(4Dm/(m(2D-1)+W(1)-1)\). This number tends to \(4D/(2D-1)\) as \(m\) increases, so suitable parameters contradict the choice of \(\alpha\).
\end{proof}

\subsubsection{The length of the interval}\label{sec:window-size}

The bound \(4D/(2D-1)\) decreases with \(D\), so we look for the least \(D\) that admits a function \(W\) with \cref{eq:window-time}. We obtain it by an iteration that starts with \(W_0=1\). For \(D\ge1\) and \(j\ge0\) let
\begin{equation}\label{eq:window-iterate}
 \begin{aligned}
 b_j(t)&=[W_j(t)-D]_+,\\
 W_{j+1}(t)&=1+b_j(t)+\int_0^tk(t-u)\,[W_j(u)-b_j(t)]_+\,du,\\
 D_\circ&=\inf\{D\ge1:\ W_j(1)\le2D\text{ for all }j\ge0\} .
 \end{aligned}
\end{equation}
Here \(W_j\) depends on \(D\).

\begin{lemma}[The least interval length]\label[lemma]{lem:window-least}
There is a function \(W\) that satisfies the hypotheses of \cref{lem:window} with \(D=D_\circ\), and there is none for \(D<D_\circ\). Moreover \(W\ge V\) for every such function.
\end{lemma}
\begin{proof}
For a bounded nondecreasing function \(f\ge1\) on \([0,1]\) and \(b\ge0\) write
\[
 J_f(t,b)=\int_0^t k(t-u)[f(u)-b]_+\,du=\int_0^tk(v)[f(t-v)-b]_+\,dv .
\]
The second form shows that \(J_f\) is nondecreasing in \(t\). It is nondecreasing in \(f\). If \(b\) increases by \(\beta\), then \(J_f(t,b)\) decreases by at most \(\beta\), because \(\int_0^1k=1\). Thus \(b+J_f(t,b)\) is nondecreasing in each of \(t\), \(b\), and \(f\). By induction in \cref{eq:window-iterate} every \(W_j\) is nondecreasing in \(t\), and since \(W_1\ge1=W_0\), the functions \(W_j\) increase with \(j\).

We first show that every admissible function bounds the iterates. Let \(W\) satisfy the hypotheses of \cref{lem:window} for some \(D\). By \cref{eq:window-indicator}, \cref{eq:window-time} says that \(1+b(t)+J_W(t,b(t))\le W(t)\). If \(W_j\le W\), then \(b_j\le b\), and the monotonicity of \(b+J_f(t,b)\) gives \(W_{j+1}\le W\). As \(W_0\le W\), we obtain \(W_j\le W\) for all \(j\). In particular \(W_j(1)\le W(1)\le2D\), so \(D\ge D_\circ\).

Conversely, we obtain an admissible function as the limit of the iterates. Let \(D\ge1\) satisfy \(W_j(1)\le2D\) for all \(j\). The increasing functions \(W_j\) have a pointwise limit \(W\), and dominated convergence gives
\begin{equation}\label{eq:window-fixed}
 W(t)=1+b(t)+J_W(t,b(t)),\qquad b(t)=[W(t)-D]_+ .
\end{equation}
The function \(W\) is nondecreasing with \(W(0)=1\) and \(W(1)\le2D\). From \(b+J_W(t,b)\ge J_W(t,0)\) we get \(W\ge1+k*W\). Iterating this inequality gives \(W\ge1+k*1+k*k*1+\cdots=V\). The same argument applies to every function that satisfies \cref{eq:window-time}. Since \(V(1)\ge11/3\) by \cref{eq:V-bounds}, it follows that \(D\ge W(1)/2>1\).

It remains to show that \(W\) is continuous. By dominated convergence, \(J_W\) is jointly continuous in \(t\) and \(b\). If \(b(t)>0\), then \(W(t)=D+b(t)\), and \cref{eq:window-fixed} becomes
\[
 J_W(t,b(t))=D-1>0 .
\]
As a function of \(b\), \(J_W(t,b)\) is strictly decreasing wherever it is positive. Hence this equation has a positive solution only if \(J_W(t,0)>D-1\), and then the solution is unique. If \(b(t)=0\), then \cref{eq:window-fixed} gives \(1+J_W(t,0)=W(t)\le D\). Thus \(b(t)\) is the smallest \(b\ge0\) with \(J_W(t,b)\le D-1\). Let \(t'\to t\), and let \(b'\) be a limit point of \(b(t')\). By continuity \(J_W(t,b')\le D-1\), with equality if \(b'>0\). This again determines \(b'=b(t)\), so \(b\) is continuous. Then \(W\) is continuous by \cref{eq:window-fixed}. We may now apply \cref{eq:window-indicator} to \(W\), so \cref{eq:window-fixed} gives \cref{eq:window-time} with equality.

Finally we show that the infimum is attained. Suppose that \(D\) changes by \(\beta>0\) and that \(W_j\) changes by at most \(\beta_j\) at every point. Then \(b_j\) changes by at most \(\beta_j+\beta\), and by \cref{eq:window-iterate} \(W_{j+1}\) changes by at most \(3\beta_j+2\beta\). By induction each \(W_j(1)\) is continuous in \(D\), so the set in the definition of \(D_\circ\) is closed. It is nonempty, since for \(D=V(1)\) the function \(W=V\) satisfies \cref{eq:window-time} with \(b=0\). Hence \(D_\circ\) belongs to the set, and the preceding construction gives a function \(W\) for \(D=D_\circ\).
\end{proof}

We bound \(D_\circ\) from both sides. The upper bound gives the number in \cref{cor:linear-gaps}(iii). The lower bound shows that \(2D_\circ>V(1)\), so this construction does not reach the upper bound \(Q_2=2V(1)/(V(1)-1)\).

\begin{lemma}[The size of \(D_\circ\)]\label[lemma]{lem:window-length}
We have
\[
 V(1)+\frac1{256}<2D_\circ\le 2V\!\left(\frac{403911}{10^6}\right).
\]
In particular \(4D_\circ/(2D_\circ-1)>2.682237\).
\end{lemma}
\begin{proof}
For the upper bound we construct a function \(W\) for \(D=V(403911/10^6)\). We take \(W=V\) until \(W\) reaches \(D\). Afterwards we write \(W=D+F\), where \(F\) is a polynomial on each side of the time at which \(F=1\). At this time the slots that are recognizable from the start have left the interval. \Cref{app:groups} gives the two polynomials, verifies \cref{eq:window-time}, and shows that \(1.96576545<D<1.96576546\). By \cref{lem:window-least}, \(D_\circ\le D\). Since \(4D/(2D-1)\) decreases with \(D\), the last claim follows from the upper bound on \(D\).

For the lower bound let \(D=D_\circ<2\), and let \(W\) be the function in \cref{lem:window-least}. For \(3/4\le t\le1\) we have \(W(t)\ge V(t)\ge1+2t\ge5/2\) by \cref{lem:density}, so \(b(t)\ge W(t)-2\ge1/2\). The last integral in \cref{eq:window-loss} is therefore at least \((1-t)^2/2\). With \(W\ge V\), \cref{eq:window-time} gives
\[
 W(t)\ge1+(k*W)(t)+\frac{(1-t)^2}2\ge V(t)+\frac{(1-t)^2}2\qquad(3/4\le t\le1) .
\]
We insert this bound in \(W(1)\ge1+(k*W)(1)\), where \(k(1-u)=2u\), and obtain
\[
 2D_\circ\ge W(1)\ge V(1)+\int_{3/4}^1 u(1-u)^2\,du=V(1)+\frac{13}{3072}>V(1)+\frac1{256} .\qedhere
\]
\end{proof}

\subsubsection{Proof of \texorpdfstring{\cref{thm:lower}(ii)}{the lower bound} and comparison with the upper bounds}

\begin{proof}[Proof of \cref{thm:lower}(ii)]
Consider unrestricted queries. For \(p\ge3\) the claim follows from \cref{le:layer-family} as \(m\) increases, as shown at the end of \cref{sec:low}. For \(p=2\), \cref{lem:chain,lem:two-levels} give the bound \(2\overline H/(\overline H-1)=2+2/(\overline H-1)=2+1/I_2=Q_2^{\rm pool}\).

Consider polynomially many queries. For \(p\ge3\), \cref{lem:chain,lem:five-levels} give the bound
\[
 \frac{pV(1)}{V(1)-1}=p+\frac p{V(1)-1}=Q_p .
\]
For \(p=2\), \cref{lem:window} applies with \(D=D_\circ\) by \cref{lem:window-least}, and it gives the bound \(4D_\circ/(2D_\circ-1)\).
\end{proof}

For MS on general systems, linear objectives give one lower bound and the submodular construction of \cref{sec:hidden} gives another. We compare the two numbers.

\begin{lemma}[Comparison with \texorpdfstring{\(h_p\)}{the submodular bound}]\label[lemma]{lem:compare-hp}
For \(p\ge2\), \(B_{\rm poly}>h_p\).
\end{lemma}
\begin{proof}
At \(p=2\), \(e^{1/2}>\sum_{i=0}^6 2^{-i}/i!>1+\frac1{1.682237}\), so \(h_2=1+\frac1{e^{1/2}-1}<2.682237<B_{\rm poly}\). Let \(p\ge3\). By \cref{eq:V-bounds}, \(V(1)-1\le p+1\), so \(B_{\rm poly}=Q_p\ge p+\frac p{p+1}\).

We next bound \(h_p\). For \(x>0\), collecting the coefficients of \(x^j\) gives
\[
 (12-6x+x^2)(e^x-1)-12x
 =\sum_{j\ge5}(j-3)(j-4)\frac{x^j}{j!}>0 .
\]
Hence \(\frac1{e^x-1}<\frac1x-\frac12+\frac x{12}\), and with \(x=1/p\)
\begin{equation}\label{eq:hp-upper}
 h_p=1+\frac1{e^{1/p}-1}<p+\frac12+\frac1{12p}.
\end{equation}
Since \(\frac p{p+1}\ge\frac34>\frac12+\frac1{36}\) for \(p\ge3\), this proves the claim.
\end{proof}

\begin{proof}[Proof of \cref{cor:linear-gaps}]
The upper bounds are \cref{thm:explicit}(i) and (iii), and the lower bounds are \cref{thm:lower}(ii). The lower bounds hold for memory \(o(n\log n)\) on instances of constant or logarithmic rank. On such instances every algorithm with memory near-linear in the rank uses \(\operatorname{polylog}(n)=o(n\log n)\) bits for fixed \(p\) and accuracy, so the lower bounds apply to all these algorithms. In parts (i) and (ii) the two factors coincide. For part (iii), the bounds on \(V(1)\) in the proof of \cref{lem:two-levels} give \(Q_2=2+2/(V(1)-1)<2.725677\). By \cref{lem:window-length}, \(B_{\rm poly}=4D_\circ/(2D_\circ-1)>2.682237\). Subtracting gives the stated difference.
\end{proof}

The common values of the matching bounds at \(p=3\) in \cref{tab:comparison} are \(Q_3\approx3.7893\) and \(Q_3^{\rm pool}\approx3.3538\), by the bounds on \(V(1)\) and \(I_3\) in the proof of \cref{lem:values-three}.

\subsection{Monotone objectives: hidden blocks}\label{sec:hidden}

\citet[Theorem~44]{FHK23} obtain the threshold \(h_p\) for monotone submodular maximization with polynomially many queries on
\(p\)-extendible systems. This subsection proves the same threshold on intersections of partition matroids with no limit on the number of
queries. The objective and the feasibility oracle conceal the special records whenever a query contains at most one of them, and a space
bound then follows from \cref{lem:recover-names}.

The threshold satisfies \(p+\frac12<h_p<p+1\). For the upper bound, \(e^{1/p}>1+\frac1p\) gives \(1-e^{-1/p}>\frac1{p+1}\). For the lower bound, the series \(\log\frac{1+y}{1-y}=2(y+\frac{y^3}3+\cdots)>2y\) at \(y=\frac1{2p}\) gives \(e^{1/p}<\frac{2p+1}{2p-1}\), and hence \(1-e^{-1/p}<\frac2{2p+1}\).

Fix an integer \(d\) with \(R=pd\ge2\). The stream consists of \(d\) disjoint blocks of
\(N=\lfloor n/d\rfloor\) or \(N+1\) records each, and the block index is public. In each block a uniform \(p\)-element subset of
\emph{special} records is chosen independently, and the other records are \emph{ordinary}. The names are a uniform injection into \([n^4]\) that is independent of
all special flags. In one block, every singleton and every subset of the special records is feasible. This is
\cref{eq:positivefamily} with one special record in each of \(p\) buckets, where the bucket assignments and special flags are now hidden. A
set is feasible exactly when its intersection with every block is feasible.

For a queried set, let \(a\) and \(b\) be the numbers of special and ordinary records. The ground set contains only \(R\) special
records, so \(a\le R\) even for infeasible queries. With \(u=1-1/R\), the objective is
\begin{equation}\label{eq:hidden-value}
 f(a,b)=\min\{1-R^{-2},\,1-(1-a/R)u^b\}.
\end{equation}

The comparison oracles allow at most one record per block and give a set \(S\) the value
\(\min\{1-R^{-2},1-u^{|S|}\}\). They do not depend on the special flags. The supplied rank bound stays \(R\), although the comparison system has rank
\(d\le R\).
The two experiments can differ only if a request combines two special records, and with little memory this is unlikely.

\begin{lemma}[Hidden blocks]\label[lemma]{lem:hidden-blocks}
The family is an intersection of \(p\) partition matroids of rank \(R\) and a \(p\)-exchange system, and \(f\) is monotone submodular with optimum
\(1-R^{-2}\). Both oracles agree with the comparison oracles on every set with at most one special record. In the comparison experiment
with \(L\) equal time intervals, the probability that any query or the output contains two special records is at most
\begin{equation}\label{eq:hidden-risk}
 \Gamma=\frac{\binom R2}{L}+L A(s,n,d)+\frac{Lhp}{N},
\end{equation}
where \(h\) and \(A(s,n,d)\) are from \cref{lem:recover-names}.
\end{lemma}
\begin{proof}
In partition matroid \(i\), within each block the ordinary records together with the \(i\)th special record form one part
of capacity one, and each other special record is a singleton part of capacity one. No part meets two blocks, so these \(p\)
matroids represent the family. The rank is \(R\), attained by all special records. For simultaneous exchange we use the witnesses in the proof of
\cref{lem:color-instances}(i) separately within each block. Each witness has size at most \(p\), and a record can occur only in the at most
\(p\) witnesses of its own block. A simultaneous exchange is feasible because its restriction to each block is feasible.

The marginals of an ordinary and of a special record before capping are \((1-a/R)u^b/R\) and \(u^b/R\), since
\((1-a/R)(u^b-u^{b+1})=(1-a/R)u^b/R\) and increasing \(a\) by one lowers \((1-a/R)u^b\) by \(u^b/R\). Both are nonnegative and
nonincreasing in each count, which proves monotonicity and submodularity on all sets. Capping a monotone function at a constant replaces
each marginal by its minimum with the amount that is left before the cap. This amount is nonincreasing as the set grows, so the capped
function is still monotone submodular. The cap also bounds the bit lengths of the values. Once \(u^b\le R^{-2}\) it applies for every
\(a\), and for smaller \(b\) only finitely many rational values occur for fixed \(R\). All special records together attain the optimum
\(1-R^{-2}\).

We next compare the oracles. For \(a\in\{0,1\}\), the identity \(1-a/R=u^a\) shows that the comparison value equals
\cref{eq:hidden-value}. A set with at most one special record in total is feasible in the true system exactly when it has at most one
record per block. Thus both answers agree for every such set, including the value of an infeasible set.

To bound the probability of two special records, we run the comparison algorithm with the stopping convention of \cref{sec:name-count} and
generate the order by independent uniform arrival times. Two given special records arrive in the same interval with probability \(1/L\), so some pair does
with probability at most \(\binom R2/L\). If a query contains special records from two different intervals, the name of the earlier record is
used after the cut at the end of its own interval. The same holds for the output, which we count in the interval of the last arrival.

The comparison type of a record is its block, so by \cref{lem:recover-names} with \(C=d\) the probability of using \(h\) or more old
names after some cut is at most \(L A(s,n,d)\). Conditional on the comparison run, the special flags in each block are still a uniform
subset of size \(p\), because the run uses only comparison answers. Each name used across a cut is therefore special with probability at most \(p/N\), and
at most \(h\) names need to be examined at each of the at most \(L\) cuts. The union bound gives \cref{eq:hidden-risk}.
\end{proof}

\begin{proof}[Proof of \cref{thm:lower}(iii)]
If no query and no output of the comparison run contains two special records, induction over the requests gives identical queries and answers in the two experiments. By feasibility the output then contains at most one record per block, so it has at most \(d\) records and value at most
\(1-u^d\). On the exceptional event its value is at most one. The guarantee holds on each instance. Averaging over the instances and using
\cref{lem:hidden-blocks} gives
\[
 \frac{1-R^{-2}}{\alpha}\le \E f(S)\le 1-u^d+\Gamma .
\]
As \(d\) grows, the numerator on the left tends to one and \(u^d=(1-1/(pd))^d\to e^{-1/p}\). Since \(\alpha<h_p\), we can fix
\(d\) so large that \(\epsilon_1=(1-R^{-2})/\alpha-(1-u^d)>0\). Then \(\Gamma\ge\epsilon_1\). We fix \(L\) so large that the first term
of \cref{eq:hidden-risk} is below \(\epsilon_1/3\). By \cref{eq:old-name-count}, the second term is below \(\epsilon_1/3\) for all
sufficiently large \(n\). Hence \(h\ge\epsilon_1N/(3Lp)\), which is \(\Omega(n)\) for fixed \(p,d,L\). By the definition of
\(h\), \(s=\Omega(n\log n)\) bits. The family is also a matroid \(p\)-parity system by \cref{prop:classes}.

For objectives that are not monotone, we add one publicly recognizable record \(z\) with a new singleton
part of capacity one in each matroid. The new objective agrees with \(f\) on sets without \(z\) and is zero on sets that contain
\(z\). Every old marginal becomes zero in the presence of \(z\), so it can only decrease. The marginal of \(z\) on an old set \(S\) is
\(-f(S)\), which is also nonincreasing. The objective is therefore submodular. Adding \(z\) to a positive singleton strictly decreases the
value, and the optimum is unchanged.

An algorithm for these instances can be run on the original stream by inserting \(z\) at an independent uniform position. Queries that contain
\(z\) have value zero, and their feasibility is tested without \(z\). Deleting \(z\) from the output preserves feasibility and cannot
decrease the value. The simulation uses only \(O(\log n)\) additional bits for the position, so the same space bound holds.
\end{proof}

For cardinality, one block already forces the algorithm to remember a linear number of names. This improves the dependence on \(n\) in
\cref{eq:quant-lower-one-pass} for one pass and fixed parameters.

\begin{proposition}[Cardinality in one pass]\label[proposition]{cor:hidden-cardinality}
For an integer \(p\ge2\) and \(1\le\alpha<p\), one-pass random-order cardinality maximization with factor \(\alpha\) requires
\(\Omega_{p,\alpha}(n\log n)\) bits on intersections of \(p\) partition matroids of rank \(p\) with a common feasibility oracle.
\end{proposition}
\begin{proof}
We use the instance of \cref{lem:hidden-blocks} with the single block \(d=1\), \(R=p\), and give the cardinality objective to both
computations. A query or output with at most one special record again has identical answers in the two systems, and the bound
\cref{eq:hidden-risk} does not depend on the objective. Outside this event every feasible output has size at most one. The optimum has size \(p\), so
\(p/\alpha\le1+(p-1)\Gamma\), which rearranges to \(\Gamma\ge(p-\alpha)/(\alpha(p-1))=\delta\) for \(\delta\) in \cref{eq:delta}. We take
a fixed \(L>3\binom p2/\delta\) and then \(n\) so large that \(L A(s,n,1)<\delta/3\). The last term in \cref{eq:hidden-risk} gives
\(h\ge\delta n/(3Lp)\), and thus \(s=\Omega_{p,\alpha}(n\log n)\).
\end{proof}

\subsection{Nonmonotone objectives: a second coloring}
\label{sec:ns-hidden}

For nonmonotone objectives, a second set of records raises the lower bound to \(p+1\) for polynomially many queries, which proves
\cref{thm:lower}(iv). A color links each of these records to a part of the value obtained in the blocks. The optimum collects all its block value in one color and takes the new records of
every other color. To exploit this difference, the algorithm needs several special records in many blocks or a set concentrated on a few
colors. The memory bound excludes the first possibility, and the query bound excludes the second.

The objective adapts the smoothing argument of \citet[Lemma~3.2]{Von13} to the counts in the blocks. Two features are different here. The ordinary
counts can be arbitrarily large relative to the rank, and the objective must agree exactly with a function of the public counts when only a small
fraction of the special records occurs in a query.

Fix an integer \(q\ge2\), the number of colors, and let
\(\lambda=1-e^{-1/(pq)}\).

For \(0\le a\le1\), \(t_i\ge0\) and \(0\le y_i\le1\) with
\(1\le i\le q\), write \(\bar t,\bar y\) for the means of the
two vectors and \(U=a+\sum_i(t_i+y_i)\). Define
\[
\begin{aligned}
 F&=\sum_{i=1}^q
 \bigl(1-(1-a\ind\{i=1\})e^{-t_i}\bigr)(1-y_i)
       +\lambda\sum_i y_i,\\
 H&=q\bigl(1-e^{-\bar t-a/q}\bigr)(1-\bar y)
       +\lambda\sum_i y_i,\\
 D&=a^2+\sum_i\bigl((t_i-\bar t)^2+(y_i-\bar y)^2\bigr),
 \qquad z=\frac{D}{(1+\bar t)^2}.
\end{aligned}
\]
Both \(F\) and \(H\) are nonnegative. The first gives a special role to color one, and the optimum attains a large value of \(F\). The second uses only totals, so a query that sees values of \(H\) learns nothing about the colors. The quantity \(D\)
is the squared distance from \((a,t,y)\) to the point
\((0,\bar t\mathbf1,\bar y\mathbf1)\).
There is a smooth function that equals \(F\) far from this point and \(H\) near it. The term \(\eta U/(1+U)\) makes all its second derivatives negative.

\begin{lemma}[Smoothed objective]\label[lemma]{lem:ns-smooth}
For any rational \(0<\eta<1\) there is a number \(0<\tau<1/4\)
depending only on \(q,\eta\) and a twice continuously differentiable
function \(B\) with the following properties. The difference
\(B-\eta U/(1+U)\) lies between \(F\) and \(H\), equals \(F\)
when \(z\ge1/4\), and equals \(H\) when \(z\le\tau\).
Every second partial derivative of \(B\), including each unmixed one,
is at most \(-\eta/(1+U)^3\).
\end{lemma}

The proof is in \cref{app:smooth}. It interpolates between \(H\) and \(F\) with a slowly varying function of \(z\).

Let \(1\le\alpha<p+1\). Since
\[
 \frac{1+(q-1)\lambda}{q\lambda}
 =\frac{1}{q\lambda}+1-\frac1q\longrightarrow p+1\qquad(q\to\infty),
\]
we can fix \(q\) and a positive rational \(\eta<1/4\) with \(1+(q-1)\lambda>\alpha(q\lambda+\eta)\). Let \(\tau\) be the number of
\cref{lem:ns-smooth} for this choice, and fix \(\xi>0\) so small that
\begin{equation}\label{eq:ns-parameters}
 1+(q-1)\lambda>\alpha(q\lambda+\eta+\xi),
 \qquad 4\xi^2<\tau/2 .
\end{equation}
Let \(d=\lceil A\log n\rceil\) and \(R=pd\), where the constant \(A\) is chosen in the proof of \cref{thm:lower}(iv).

The instance uses the blocks of \cref{sec:hidden} on \(n-qR\) records, with \(d\) blocks whose sizes differ by at most one. The \(p\)
special records in each block have color one, and the ordinary records have independent uniform colors from \([q]\). The remaining
\(qR\) records form a publicly identified set \(Z\). They are colored uniformly subject to exactly \(R\) records of each color,
independently of the blocks. All colors and special flags are hidden. The names are a uniform injection into \([n^4]\) that is independent of the
order, flags, and colors. A feasible set satisfies the block constraints and contains at most \((q-1)R\) members of \(Z\), so the rank is
\(r=qR\).

For a set of records we count in units of \(R\) records. Let \(a\) be the number of its special records. For each color \(i\) let \(t_i\) be the number of its
ordinary records and \(y_i\) the number of its members of \(Z\) in this color. The objective is the function \(B\) of
\cref{lem:ns-smooth}, rounded down to a multiple of \(n^{-6}\).
This gives an instance of the required kind. The special records together with all members of \(Z\) outside color one show that its optimum is large.

\begin{lemma}[Colored instance]\label[lemma]{lem:ns-instance}
For all sufficiently large \(n\), the family is an intersection of \(p\) partition matroids and a \(p\)-exchange system. The objective is
nonnegative, submodular, and nonmonotone, and
\begin{equation}\label{eq:ns-opt}
 \OPT\ge 1+(q-1)\lambda-n^{-6}.
\end{equation}
\end{lemma}
\begin{proof}
We add \(Z\) as one part of capacity \((q-1)R\) to every partition matroid of \cref{lem:hidden-blocks}. For
simultaneous exchange, the witnesses on \(Z\) match incoming records to distinct outgoing records after any free places are used. Together
with the block witnesses they satisfy the definition.

The objective is nonnegative and at most \(2q+1\), so each answer takes \(O(\log n)\) bits. To prove submodularity, consider the second difference of \(B\) for adding two distinct records, which may belong to the same coordinate. Integrating the corresponding second partial derivative over two increments of size \(1/R\) and
using \(U\le n/R\) bounds it by \(-\eta/(R^2(1+n/R)^3)\). Rounding changes this difference by at most \(4n^{-6}\), as it involves
four values. The first bound has order \(\eta R/(R+n)^3\), which exceeds \(4n^{-6}\) for large \(n\). Hence all second differences are nonpositive.

For the optimum, we take all special records and all members of \(Z\) outside color one. This set satisfies the block constraints and
contains exactly \((q-1)R\) members of \(Z\). Here \(a=1\) and \(\bar t=0\), so \(D\ge1\) and \(z\ge1\), and \(B\) uses \(F\). In \(F\),
color one contributes one because \(y_1=0\), and every other color has \(t_i=0,y_i=1\) and contributes \(\lambda\). This gives
\cref{eq:ns-opt}.

The objective is not monotone, because adding the \(R\) members of \(Z\) of color one to the special records alone reduces \(F\) by \(1-\lambda\). For
large \(n\) this exceeds the changes from the perturbation and the rounding, since \(1-\lambda=e^{-1/(pq)}>1/2>\eta\).
\end{proof}

The comparison experiment uses the true feasibility oracle and the supplied rank \(qR\). It replaces
\(B\) by \(H+\eta U/(1+U)\) with the same rounding. This objective is submodular by the preceding argument with \(\theta=0\). For a query
with \(m\) block records and \(k\) members of \(Z\), we have \(\bar t+a/q=m/(qR)\), and its value before rounding is
\begin{equation}\label{eq:ns-compare}
 q(1-e^{-m/(qR)})\left(1-\frac{k}{qR}\right)+
 \lambda\frac{k}{R}+\eta\frac{m+k}{R+m+k}.
\end{equation}
The two value oracles agree whenever \(z\le\tau\). The comparison value does not depend on any flag or color, but the feasibility answers can
depend on the flags.
With little memory, these answers reveal only few of the special records. A request is a query or the output.

\begin{lemma}[Few special records in requests]\label[lemma]{lem:ns-marked}
Suppose that along a sequence of stream lengths the memory is \(s=o(n\log n)\) bits. With probability tending to one, every request of the
comparison run contains at most \(2\xi R\) special records, and the feasible output contains at most \(d+\xi R\) block records.
\end{lemma}
\begin{proof}
To obtain bounds that hold simultaneously for adaptive requests, we count the blocks in which earlier answers may have revealed the special
records.

We generate the order by independent uniform arrival times, fix an integer \(L\) with
\(\binom p2/L<\xi/4\) and \(2/L<\xi\), and divide the time interval into \(L\) equal parts. A request is assigned to the interval of
the latest arrival. A cell consists of the records of one block in one interval. Let \(N=\lfloor(n-qR)/d\rfloor\). The size of a cell is binomial with mean at least
\(N/L\), so by Chebyshev's inequality and the union bound all cells have at least \(N/(2L)\) records except with probability at most \(4dL^2/N\). In
the same way, every interval contains at most \(2R/L\) of the \(R\) special records except with probability at most \(L^2/R\).

We mark every block with two special records in the same interval. Each block is marked with probability at most
\(\binom p2/L\), independently across blocks. Since \(d\) tends to infinity, Chebyshev's inequality shows that at most \(\xi d/2\)
blocks are marked at this stage with probability tending to one. It remains to bound the number of additional marks that result from older names.

We apply \cref{lem:recover-names} at the boundaries of the intervals. The comparison type specifies the block and the
flag, with one extra type for \(Z\), so \(C=2d+1\), and the lemma applies for all large \(n\). An old name is a name that is used in a
request after its arrival interval, and every such use crosses a cut. Except with probability at most \(L A(s,n,C)\), the total number of
distinct old names is at most \(Lh\), where \(h=o(n)\) by the assumption on \(s\). For the rest of the argument we stop the count of old
names at \(Lh\) and analyze this stopped process before we exclude the failure of the name bound.

Fix the names, arrival times, block assignments, coins of the algorithm, and numbers of special records in each cell,
and assume that the cell sizes satisfy the lower bound above. In each unmarked block a cell contains at most one special record, and
its position is uniform in its cell, independently across cells. We reveal all flags in each marked block to the analysis only.

The requests are processed chronologically. In an unmarked block we expose the flags of its old names when they are first used as old names, with ties
broken in a fixed order. We mark the block and expose all its flags as soon as a special record is found or half of one cell has been
examined. After these exposures, all old names of a still unmarked block in the request are ordinary, and among its records from the current interval
at most one is special. The block therefore passes the feasibility test exactly when the request contains at most one of its records. This answer does not
depend on the remaining locations, and the value \cref{eq:ns-compare} uses only counts. By induction, the unexposed special position in each
remaining cell is uniform among its unexamined positions, even conditional on the requests so far.

Each examination in a still unmarked block finds a special record with probability at most \(4L/N\), so the
expected number of marks obtained in this way is at most \(4L^2h/N\). Each mark for examining half of a cell needs at least
\(N/(4L)\) distinct old names, so there are at most \(4L^2h/N\) such marks. Since \(N\) is asymptotic to \(n/d\), both bounds are
\(o(d)\). By Markov's inequality and the bound on old names, at most \(\xi d\) blocks are ever marked with probability tending to one.

All special records in a request belong to marked blocks or to the current interval. Their number is at most
\(p\xi d+2R/L\le2\xi R\). A feasible output contains at most one record per unmarked block and at most \(p\) per marked block. As
\(R=pd\), it contains at most \(d+p\xi d=d+\xi R\) block records.
\end{proof}

\begin{proof}[Proof of \cref{thm:lower}(iv)]
Suppose, for contradiction, that an algorithm with factor \(\alpha<p+1\) uses \(s=o(n\log n)\) bits along a sequence of stream lengths and at most \(n^b\)
queries.

By \cref{lem:ns-marked}, the output has \(m\le d+\xi R\) block records with probability tending
to one. For \(m=d\) we have \(1-e^{-d/(qR)}=1-e^{-1/(pq)}=\lambda\), so the first two terms of \cref{eq:ns-compare} sum to
\(q\lambda(1-k/(qR))+\lambda k/R=q\lambda\) for every \(k\). Their derivative with respect to \(m\) is
\(e^{-m/(qR)}(1-k/(qR))/R\in[0,1/R]\). The comparison value of the output is therefore at most \(q\lambda+\eta+\xi\) on this event.

To compare the value oracles, we condition on the flags and the comparison run. The colors of the ordinary records and of the
members of \(Z\) keep their original distributions. For a fixed comparison request let \(m'\) be its number of ordinary records, and choose
\(\gamma>0\) with \(2q\gamma^2<\tau/2\). Suppose that
\begin{equation}\label{eq:ns-balance}
 |t_i-\bar t|\le\gamma(1+\bar t)\qquad\text{and}\qquad|y_i-\bar y|\le\gamma\qquad\text{for all colors }i .
\end{equation}
The three parts of \(D\) are then at most \(4\xi^2\), \(q\gamma^2(1+\bar t)^2\), and \(q\gamma^2\), since \(a\le2\xi\). As
\((1+\bar t)^2\ge1\), \cref{eq:ns-parameters} gives \(z\le4\xi^2+2q\gamma^2\le\tau\), and the two oracles agree on this request.

We bound the probability that \cref{eq:ns-balance} fails. The number of ordinary records of color \(i\) is binomial with mean \(m'/q\), and \(\bar t=m'/(qR)\), so the first condition allows
a deviation of \(\gamma(R+m'/q)\) in this number. For \(m'>0\), Hoeffding's inequality~\citep[Theorem~2]{Hoeffding63} bounds the
probability of a violation by
\[
 2\exp\left(-2\gamma^2\frac{(R+m'/q)^2}{m'}\right)
 \le 2\exp(-8\gamma^2R/q),
\]
since \((R+m'/q)^2\ge4Rm'/q\). For the second condition, the number of records of color \(i\) in \(Z\) is that of a sample without
replacement of size \(k\le qR\) from the \(qR\) members of \(Z\). The corresponding inequality for sampling without
replacement~\citep[Theorem~4]{Hoeffding63} gives probability at most \(2\exp(-2\gamma^2R/q)\). A sample of size zero gives no error. The union
bound over colors and requests is at most \(4q(n^b+1)\exp(-2\gamma^2 R/q)\), which tends to zero if \(A\) is chosen with
\(2\gamma^2p A/q>b+1\).

Outside the exceptional events, induction over the requests gives identical answers and output values in the two runs. On
the exceptional events the true value is at most \(2q+1\). Averaging the guarantee over the random instances and using \cref{eq:ns-opt} gives
\[
 \frac{1+(q-1)\lambda-n^{-6}}{\alpha}
 \le q\lambda+\eta+\xi+o(1),
\]
which contradicts \cref{eq:ns-parameters}. Hence \(s=\Omega(n\log n)\).
\end{proof}

\section{Conclusion}\label{sec:conclusion}

For linear objectives, one random pass with memory near-linear in the rank has optimal factor \(p\) on matroid parity and exchange systems, already in polynomial time for fixed \(p\). On general \(p\)-systems the optimal linear factor is \(p+1/I_p\) in fixed-parameter time for \(p\ge2\), and \(p+p/(V(1)-1)\) in polynomial time for \(p\ge3\). One linear question remains on general systems. At \(p=2\) in polynomial time the optimal factor lies between \(2.682237\) and \(2.725677\). By \cref{lem:window-length}, even the least interval length in our construction gives a factor strictly below \(Q_2\). A lower bound that matches \(Q_2\) therefore needs a different argument.

For MS on general systems with \(p\ge2\), the excess over \(p+1\) is at most \(3.14\) in polynomial time and \(\min\{2/5,6.2/(p+3)\}\) in fixed-parameter time. On extendible systems the MS factor is at most \(p+1.89\), and the NS factor is below \(p+3\) for \(p\ge23\). For MS on parity and exchange systems the lower bound \(h_p\) leaves a gap that tends to one half. In the lower-bound construction one
deletion admits each special record. In a general exchange the loss from several deletions can exceed the sum of their individual losses. We do not know whether this difference forces a factor above \(h_p\).

For NS on all four classes, one-pass algorithms with memory near-linear in the rank and polynomially many queries have factor at least \(p+1\). On parity and exchange systems, the algorithm of BFLS with exact search attains \(p+1+\varepsilon\) in fixed-parameter time. On general systems the excess in our polynomial-time guarantee is at most \((1+o(1))\log p\). The loss arises because
frequent offers can place a harmful record into too many seeds. It remains open whether a polynomial-time algorithm can keep this excess bounded independently of \(p\).

\section*{Use of generative AI}
This paper extends its first version, arXiv:2612.12415v1. OpenAI's GPT, including its Codex tool, helped to prove the new results beyond that version and to draft their proofs. Anthropic's Claude helped with editing the paper and with verifying the proofs and the numerical bounds. The author has gone over all the proofs and takes full responsibility for the content of the paper.

\appendix

\section{Proof of \texorpdfstring{\cref{lem:epoch-partition}}{the partition lemma}
on assigning records to feasible prefixes}
\label{app:epoch}\label{app:epoch-partition}

The proof assigns an element that belongs to both feasible sets to its own insertion. The \(p\)-system property then bounds how many
other elements each insertion receives.

\begin{proof}[Proof of \cref{lem:epoch-partition}]
Write \(S_i=\{s_1,\ldots,s_i\}\), with \(S_0=\varnothing\).
We have \(p\) places in each part \(T_i\). If \(s_i\in T\), reserve one
place in \(T_i\) for \(s_i\). This assignment is valid since \(s_i\)
is absent from \(S_{i-1}\) and \(S_{i-1}+s_i=S_i\) is feasible.
If \(S=\varnothing\), maximality in \(S\cup T\) and feasibility of \(T\)
give \(T=\varnothing\), so there is nothing to assign.

For \(e\in T\setminus S\), the singleton \(\{e\}\) is feasible and
\(S+e\) is infeasible. Let \(d(e)\) be the first index \(i\) for which
\(S_i+e\notin\I\). Down-closure implies that \(S_{j-1}+e\) is feasible
exactly for \(1\le j\le d(e)\). Thus \(d(e)\) is the last part to
which \(e\) can be assigned.

Fix \(i\) and let \(B_i=\{e\in T\setminus S:d(e)\le i\}\).
No member of \(B_i\) extends \(S_i\), so \(S_i\) is a basis of
\(S_i\cup B_i\). On the other hand, \((S_i\cap T)\cup B_i\) is a
subset of \(T\) and hence feasible. It extends to a basis of
\(S_i\cup B_i\). Comparing these two bases gives
\[
 |S_i\cap T|+|B_i|\le p|S_i|=pi.
\]
Among the first \(i\) parts there are exactly \(pi-|S_i\cap T|\)
unreserved places, enough for all of \(B_i\).

We list the elements of \(T\setminus S\) by nondecreasing \(d(e)\) and
assign them in this order to the earliest free places. For an element
with \(d(e)=i\), at most \(|B_i|-1\) elements have preceded it.
The preceding count guarantees a free place in the first \(i\) parts.
Every assignment therefore satisfies the prefix condition. Together
with the reservations, these assignments partition \(T\) as required.
\end{proof}

\section{Proof of \texorpdfstring{\cref{lem:historical-storage}}{the storage lemma}
on storage and finite sampling}
\label{app:historical-storage}

The proof of part (i) has two ideas. A sample comparison controls all later records that pass the test at the same position. By submodularity,
only the first position with each distinct threshold needs to be counted, even when different positions test different prefixes. The other parts
bound the space, the effect of finite sampling, and the number of queries.

\begin{proof}[Proof of \cref{lem:historical-storage}(i)]
Fix position \(j\) of seed \(k\). We reveal which records appeared in earlier phases, their phases, and their internal
orders. This fixes the pool and \(S_{k,j-1}\). If an algorithm chooses competitors from the pool at random, we also reveal the coins of that
choice, which may depend only on earlier phases and independent coins.

Let \(R\) be the records still unseen. In the independent-label
description of \cref{lem:phases}, the conditioning only says that each
member of \(R\) avoided the earlier phases. Their remaining labels are
independent. If those earlier phases have total probability
\(\pi_{\rm pre}\), every member of \(R\) belongs to the current sample
phase with probability
\[
 \frac{\rho/(Jr)}{1-\pi_{\rm pre}}\ge\frac{\rho}{Jr}.
\]
The argument conditions neither on the length of the current phase nor on any later length. The algorithms may draw all lengths in
advance, because their choices of prefixes and competitors do not use this information.

For \(e\in R\), let \(\mu(e)=\max\{0,f(e\mid S_{k,j-1})\}\)
when \(S_{k,j-1}+e\) is feasible, and set \(\mu(e)=0\) otherwise. We order \(R\) by decreasing \(\mu\), breaking
ties by the fixed order. If fewer than \(h\) records of \(R\) have
positive value, then fewer than \(h\) records of \(R\) can pass a test
at position \(j\), because thresholds are nonnegative and a passing
record has positive marginal. Otherwise, let \(T\) be the first \(h\)
records in this order. The set \(T\) is fixed by the conditioning, and
its records land in the current sample phase independently, each with
probability at least \(\rho/(Jr)\). Hence
\[
\Pr\bigl[\text{no record of \(T\) is in the current phase}\bigr]
\le\Bigl(1-\frac{\rho}{Jr}\Bigr)^h
\le\exp\Bigl(-\frac{\rho h}{Jr}\Bigr)
\le\frac{\gamma}{Jr},
\]
where the second step uses \(1-x\le e^{-x}\) and the third uses
\(h\ge(Jr/\rho)\log(Jr/\gamma)\) from
\cref{eq:historical-storage-parameters}.
Suppose that a record \(e'\in T\) lands there, and let \(e_h\) be the
\(h\)-th record of the order. The record \(e'\) is fresh and therefore competes at position
\(j\). The winner has gain at least \(\mu(e')\), even if the pool
supplies additional competitors. The threshold may depend on the
rest of this seed, but \cref{eq:epoch-rounding} always gives
\begin{equation}\label{eq:storage-threshold}
a_j\ge g_j\ge\mu(e')\ge\mu(e_h).
\end{equation}
A record \(e\in R\) passes a test at position \(j\) only if
\(\mu(e)>a_j\), and by \cref{eq:storage-threshold} this forces
\(\mu(e)>\mu(e_h)\), so \(e\) precedes \(e_h\) in the order. Fewer than
\(h\) records precede \(e_h\). Every record that arrives in a later
phase lies in \(R\), so fewer than \(h\) later records pass a test at
position \(j\). A union bound over the \(Jr\) sample positions shows
that, with probability at least \(1-\gamma\), this holds at every
sample position.

Fix an execution in this event, and suppose that positions \(j<j'\) of one seed \(k\) have the same
threshold \(a\). A record \(e\) arriving
after \(S_k\) was built lies outside both prefixes. If it passes at \(j'\), it also passes at \(j\), because
\[
 S_{k,j-1}+e\subseteq S_{k,j'-1}+e\in\I,\qquad
 f(e\mid S_{k,j-1})\ge f(e\mid S_{k,j'-1})>a
\]
by down-closure and diminishing returns. The union of all passing
records for this threshold is therefore contained in the set passing
at its first occurrence. Since the seed uses at most \(k_0+1\)
thresholds, its filter accepts fewer than \((k_0+1)h\) later records.
Every record stored in a filter phase is
accepted by at least one filter, and a union over the \(J\) seeds
bounds their number by \(J(k_0+1)h\). Each sample phase stores at most
one record, so sample phases store at most \(Jr\) records.
\end{proof}

\begin{proof}[Proof of \cref{lem:historical-storage}(ii)]
The pool is stored once, and each seed is represented by pointers into
the pool. The prefixes and thresholds of all seeds take \(O(Jr)\)
words, the current candidate and the best seed take \(O(r)\) words,
and the \(J(r+1)\) phase counters take \(O(Jr)\) words. Together
with at most \(J(k_0+1)h+Jr\) pool records, this gives the first bound
in \cref{eq:historical-storage}. For the second bound,
\(\log(1+\eta)\ge\eta/2\) for \(0<\eta\le1\) gives
\(k_0+1=O(\eta^{-1}\log(r/\eta+1))\), and
\(h=O((Jr/\rho)\log(Jr/\gamma+1))\).

We couple the capped and the uncapped algorithm by giving them the same
phases, orders, and coins. The executions agree until storing a new record would exceed the
cap. By part (i) this event has probability at most \(\gamma\). The
uncapped output is feasible and has value at most \(\OPT\), while the capped output is feasible and nonnegative. Thus the cap
decreases the expected returned value by at most \(\gamma\OPT\).
\end{proof}

\begin{proof}[Proof of \cref{lem:historical-storage}(iii)]
\label{app:epoch-finite-randomness}
Let \(M=J(r+1)\). The vector of the \(M\) phase lengths can be sampled by \(n\) independent draws of a phase index, where the length of a
phase is the number of draws of its index. These auxiliary draws produce lengths only, and the stream permutation is independent of them.

Let \(b=\lceil\log_2(nM/\xi)\rceil\), and let \(0=t_0\le t_1\le\cdots\le t_M=1\) be the cumulative sums of the phase probabilities in the
order of the phases. The sampler draws
\(n\) independent uniform integers from \(\{0,1,\ldots,2^b-1\}\), and
for each drawn integer \(Z\) it increments the counter of the unique
phase \(i\) with \(t_{i-1}\le Z/2^b<t_i\), ignoring empty
intervals corresponding to zero-probability phases. It uses the counters as
the phase lengths. These draws do not look at the input, which is
read once afterwards.

To compare this sampler with exact multinomial sampling, couple one
draw with a uniform variable \(U\in[0,1)\) by setting
\(Z=\lfloor2^bU\rfloor\). The exact phase of the draw is determined by
\(U\) and the sampled phase by \(Z/2^b\). They differ only if one of the
\(M-1\) internal boundaries \(t_i\) lies in \((Z/2^b,U]\), and for a
fixed boundary the set of such \(U\) has length at most \(2^{-b}\). A
union bound over the boundaries and the \(n\) draws shows that the two
length vectors differ with probability at most
\(n(M-1)2^{-b}\le\xi\). When they agree, the two algorithms, run on the
same input permutation, have the same execution. Every output is
feasible with value between zero and \(\OPT\), so the sampler changes
the expected returned value by at most \(\xi\OPT\). The sampler uses
\(nb\) random bits and \(M=O(Jr)\) counters, each between zero and
\(n\). For rational parameters, the boundaries are rational and the
comparisons use exact integer arithmetic.
\end{proof}

\begin{proof}[Proof of \cref{lem:historical-storage}(iv)]
A filter-phase arrival is tested against at most \(Jr\) stored
prefixes. A sample position scans the pool, which has at most \(n\)
records, together with the fresh records of its phase, and compares
each candidate with the current prefix. Each comparison uses one
feasibility query and, only if the extended prefix is feasible, two
value queries. There are \(Jr\) sample positions and at most \(n\)
filter arrivals. Even if the pool is scanned from scratch at every
position, the total is \(O(nJr)\) queries of each type. Every value
query is on a feasible set.
\end{proof}

\section{Proofs of the explicit bounds in \texorpdfstring{\cref{sec:general}}{the section on general and extendible systems}}\label{app:explicit}

This appendix contains the proofs of \cref{sec:general} that evaluate constants, round parameters, or bound sums. They appear in the order of the statements.

\begin{proof}[Proof of \cref{lem:program-values}]
We begin with general \(p\)-systems. We use \(k\ge2\) equal filter probabilities,
\(v_i=1\), \(d_i=k\) for \(i>1\), \(t_1=0\), and \(t_i=k-1-s\) for \(i>1\).
Here \(s\in\{0,1\}\), so the allowances are nonnegative.
For \(i>j\), \(L_{ji}\ge1/k\) and \((d_i-1)\lambda_{i-1}=(k-1)/k\)
give \(R_{ji}=0\). Thus \(\Phi_{ji}=1/k\), every row equals its
diagonal term \(v_j=1\), and \(A=1\). The first seed receives no
offers, so \(I_*=\sum_{i=2}^{k+1}1/k=1\). There are \(k+1\) seeds,
so \(B=k+1\).
Dividing the weights and allowances by \(k-h\) gives denominator one
and total weight \((k+1)/(k-h)\le3\), as required.

The numerator of the normalized objective adds \(cB=c(k+1)\) and the \(k\)
allowances \(t_i=k-1-s\), so its value is
\((c(k+1)+k(k-1-s))/(k-h)\).
For NS take \(c=p+1,s=1,h=1\). With \(\ell=k-1\) we have
\(k(k-2)=\ell^2-1\) and \(c(k+1)=(p+1)(\ell+2)\), so the quotient is
\[
 \frac{(p+1)(\ell+2)+\ell^2-1}\ell=p+1+\ell+\frac{2p+1}\ell .
\]
Let \(j\) be a minimizer in the definition of \(\sigma(2p+1)\) and take \(k=1+j\). Then \(\ell=j\), and the quotient
equals \(p+1+\sigma(2p+1)\). For all general parameters, \(k=2\) gives the value \((3c+2(1-s))/(2-h)\), which is at most \(3c\).

Under extendibility take \(s=c-1\), \(k=c+1\) equal probabilities,
\(d_i=c\), \(t_i=0\), and \(v_J=1\). Define \(v_j=1-v_{j+1}/k\)
backwards, so \(1-1/k\le v_j\le1\). Since \(b_i=cv_i\),
\cref{eq:cutoff,eq:unequal} give
\[
 R_{ji}=v_i(1-c\Phi_{ji})
       =v_i\bigl[1-L_{ji}-(c-1)\lambda_{i-1}\bigr]_+.
\]
With equal probabilities the bracket is \(1/k\) for \(i=j+1\)
and zero for \(i\ge j+2\). The recursion now makes each row
\(v_j+\sum_{i>j}R_{ji}\) equal to one. In particular \(A=1\), and
the first row yields
\[
 1=v_1+\sum_{i>1}v_i(1-c\Phi_{1i})=B-cI_*,
 \qquad I_*=(B-1)/c.
\]
Here the first equality is the row equation at \(z_1\), and the second
uses \(\Phi_1(0)=0\) for the seed without offers together with
\(\Phi_{1i}=\Phi_i(0)\).
Summing the recursion over \(j=1,\ldots,k\) and adding \(v_J=1\) gives
\(B=k+1-(B-v_1)/k\). Solving for \(B\) and using \(v_1=1-v_2/k>1-1/k\) gives
\[
 B=k+\frac{v_1}{k+1}>k+\frac{k-1}{k(k+1)}.
\]
Here \(v_2<1\) since \(k=c+1\ge3\) and \(v_3>0\). As \(k-1=c\), it follows that
\[
 \frac{cB}{B-1}=c+\frac{c}{B-1}
 <c+\frac{k(k+1)}{k(k+1)+1}
 =c+1-\frac1{(c+1)(c+2)+1}.
\]
The denominator of the program is \(B-A-hI_*=(B-1)(1-h/c)\). For MS the displayed bound therefore applies directly. For NS we multiply by \(c/(c-1)\) and take \(c=p+1\). The first two terms become \(p+3+2/p\), and the subtracted term satisfies
\[
 \frac{p+1}{p((p+2)(p+3)+1)}>\frac1{(p+2)^2},
\]
since the difference of the cross products is \(p+4\). After normalization the total weight is below \((c+1)/(c-h)\le3\) in both cases.

\end{proof}

\begin{proof}[Proof of \cref{lem:program-algorithm}]
We first replace the infimum by a finite program. Let
\(\tau=\min\{1,\varepsilon\}\), and let \(n_0\) be the smallest multiple of \(2(c+1)\) that is at least
\(1000(c+1)^2/\tau\). We take all triples \((z,u,d)\) on the grid
of mesh \(1/n_0\) with \(0\le u\le z\le1\) and
\(1+s\le d\le n_0\). The list has \(O(n_0^4)\) seeds, and
\cref{eq:offer-program} has \(n_0+1\) rows besides nonnegativity.
In the proof of \cref{lem:program-values}, the choice with \(k=2\) for general systems and the choice with \(k=c+1\) for extendible systems belong to this grid. Both have value at most \(3c\), so the optimum of the finite program is at most \(3c\). Since the objective is at least \(cB\), an optimal solution has \(B\le3\).

We show that the grid optimum exceeds the infimum by at most
\(\tau/5\). Consider any finite list in the original program with denominator one and \(N_0\le3c\). We round each time and
cutoff upwards to the grid, and we round \(d_i\) upwards and clip it at \(n_0\). The weights stay unchanged, except that
identical triples are combined by adding their weights. The new objective is at most \(N_0+B/n_0\). The inclusion
coefficient \(\Phi_i(0)=\min\{1/d_i,z_i-u_i+u_i/d_i\}\) increases by at most \(1/n_0\). The reason is that rounding up the cutoff
and the unclipped value \(d_i\) can only decrease this coefficient, and in the clipped case the new coefficient is at
most \(1/n_0\).

We next bound the change of \(A\). For a new row at grid time \(x>0\), consider the old row at a point \(x'\) just
above \(x-1/n_0\) that lies below all old times and cutoffs in \((x-1/n_0,x]\). The comparisons of \(x\) with the
rounded times and cutoffs then agree with those of \(x'\) before rounding. For \(x=0\) we take \(x'=0\). In the first
branch of \cref{eq:cutoff}, before the minimum with one is taken, the quantity \(u_i-x'+d_i(z_i-u_i)\) decreases by at most
\(d_i/n_0\). This holds because increasing the time or \(d_i\) increases the quantity, while increasing the cutoff
costs at most \((d_i-1)/n_0\). When \(d_i>n_0\) the bound is automatic because \(0\le K_i\le1\).
Thus \(A\) increases by at most
\(\sum_i v_i d_i/n_0\le N_0/n_0\), using \(c\ge1+s\).
The old denominator was one, and \(hI_*\) increases by at most \(B/n_0\), so
the new denominator is at least \(1-(N_0+B)/n_0\).
After rescaling the denominator to one, the objective is at most
\[
 \frac{N_0+B/n_0}{1-(N_0+B)/n_0}
 \le N_0+\tau/5 ,
\]
by \(B\le3\) and \(N_0\le3c\). Taking the infimum proves the
claim, including when \(P(c,s,h)=3c\), since the grid already
attains that bound. All grid coefficients are rational with polynomial
bit length, so rational linear programming uses polynomial time and
space in \(p,1/\tau\) \citep[pp.~1093--1096]{Khachiyan79}.
The algorithm uses only the triples with positive weights, keeping
the two endpoints if needed.

It remains to implement the grid optimum. Let \[
 \eta=\rho=\frac{\tau}{1000(p+2)},\qquad
 \gamma=\frac{\tau}{10^4(p+2)^2}.
\]
Write \(D=(B-A-hI_*)/B\), \(C_0=c+\sum_i t_i/B\), and \(F=C_0/D\).
At an optimum, scaling down would improve the objective if \(B-A-hI_*>1\), so \(F\) equals the optimum. Since
\(B\le3\), we have \(D\ge1/3\), and \cref{lem:program-values} gives \(F\le3c\le6(p+2)\). From \cref{eq:weighted-combined} the
uncapped factor with exact randomness is at most
\(F'=(C_0+\Delta)/(D-(1+h)\rho)\). This is \cref{eq:weighted-combined}
divided by \(B\). Since \(C_0=FD\),
\[
 F'-F=\frac{C_0+\Delta-FD+(1+h)\rho F}{D-(1+h)\rho}
     =\frac{\Delta+(1+h)\rho F}{D-(1+h)\rho},
\]
which increases with \(h\le1\). Its excess satisfies
\[
 F'-F
 \le\frac{\Delta+2\rho F}{D-2\rho}
 \le\frac{(2p+1)\tau/(1000(p+2))+12\tau/1000}
          {1/3-2\rho}
 <\frac{\tau}{5}.
\]

Next we account for the storage cap. In each sample phase the competitors from the pool are chosen before the fresh records
arrive, so the proof of \cref{lem:historical-storage} bounds the number of filter arrivals by
\[
 J\bigl(1+\lceil\log_{1+\eta}(r/\eta)\rceil\bigr)
 \left\lceil(Jr/\rho)\log(Jr/\gamma)\right\rceil
\]
except with probability at most \(\gamma\). We use this cap and return
the empty set on overflow. We assign probability \(\gamma/2\) to a
mismatch in the phase sampler. For the offer coins, at most \(nJ\)
draws are needed. We round each bias down to a multiple of \(2^{-b}\)
with \(b=\lceil\log_2(2nJ/\gamma)\rceil\). As long as the histories agree, the exact and rounded coins use the same uniform random variable, so the
conditional chance that a draw is the first mismatch is at most \(2^{-b}\). A union bound over all draws bounds the
probability of any mismatch by \(\gamma/2\). Since \(F'\le7(p+2)\), the cap and both
sampling errors increase the factor by at most
\[
 \frac{2\gamma(F')^2}{1-2\gamma F'}<\tau/5
\]
by \cref{eq:filter-loss}. Together with the grid approximation, the increases
are below \(\varepsilon\).

The cap uses \(\widetilde O(rJ^2(p+2)^2/\tau^2)\) records and
\(J=O(n_0^4)\). Storing the order and selected gain of each insertion
requires \(O(Jr)\) words. Each stored record stores the indices of its arrival interval
and earliest accepting filter. The offer probabilities in
\cref{eq:delayed-offer} are rational with polynomial bit length.
The preliminary optimization needs \(\operatorname{poly}(p,1/\tau)\)
additional words.
These bounds give the claimed memory and
polynomial running time.
\end{proof}

\begin{proof}[Proof of \cref{lem:short-phase}]
Let \(x=\log(p+1)/p\). Then \((p+1)^{-1/p}=e^{-x}>1-x\), so \(d=1/(1-e^{-x})>1/x=p/\log(p+1)\). Since \(p+1\le2^p\), we have \((p+1)^{-1/p}\ge\frac12\) and hence \(d\ge2\).
The definition of \(d\) gives \((1-1/d)^p=1/(p+1)\). Inserting this in \cref{eq:Cp} yields
\[
 C_p(d)=\frac{p(1-1/d)^p}{1-(1-1/d)^p}=\frac{p/(p+1)}{p/(p+1)}=1 ,
\]
so with \(s=1\) all allowances in \cref{eq:discount-allowance} vanish at the rate \(d\).

We use one initial phase of length \(L=1-m/d\) followed by \(m\) phases of length \(1/d\). Here \(0\le L<1/d\), because \(m\le d<m+1\). The seeds are numbered from zero and have the times and cutoffs
\[
 z_0=0,\qquad z_i=L+\frac{i-1}d\quad(1\le i\le m+1),\qquad u_0=0,\qquad u_i=z_{i-1}\quad(i\ge1),
\]
and every seed uses the rate \(d_i=d\). In particular \(z_{m+1}=1\).

We first compute the charge per unit of weight in \cref{eq:fresh-row} at a seed time \(x=z_j\) for a later seed \(i>j\) with \(i\ge2\). There \(l=z_i-u_i=1/d\) and \(w\le1\), so \(l/w\ge1/d\) and the charge is zero.
The only remaining pair is \(j=0\) and \(i=1\). Then \(u_1=x=0\), so \(w=1\) and \(l=L\), and the charge is
\[
 \alpha=\left(1+\frac1p\right)(1-L)^p-\frac1p
 =\frac{p+1}p\left(\frac md\right)^p-\frac1p=m+1-k ,
\]
where the last step inserts the definition of \(k\). The bracket is nonnegative because \(L\le1/d\). The chord bound after \cref{eq:fresh-row} gives \(\alpha\le1-dL=1-(d-m)\). From \(0\le\alpha\le m+1-d\) we conclude that \(d\le k\le m+1\).

Give seed zero the weight \(1-\alpha\) and every other seed the weight one. If \(L=0\), then \(\alpha=1\) and we omit seed zero. At time zero the charges sum to \((1-\alpha)+\alpha=1\). At a later seed time only the seed built at this time is charged, and its weight is one. Hence
\[
 A=1,\qquad B=(1-\alpha)+(m+1)=m+2-\alpha=k+1 .
\]
A phase of length \(1/d\) contributes \(1/d\) to \(I_*\) and the first phase contributes \(L\) by \cref{eq:cutoff}, so \(I_*=L+m/d=1\). The allowances are zero, and dividing the weights by \(B-A-hI_*=k-h\) gives
\begin{equation}\label{eq:discount-equal}
 P_*(p,1,h)\le\frac{(p+1)(k+1)}{k-h}\qquad(h\in\{0,1\}).
\end{equation}
For \(h=0\) the right side is \((p+1)(1+1/k)\), and for \(h=1\) it is \((p+1)(1+2/(k-1))\).
\end{proof}

The next three lemmas prepare the proof of \cref{lem:ext-delay}. We write \(c=p+1\) and use a grid with \(m\) steps and one seed at every grid time \(i/m\). The delay is the same number \(D\) of grid steps for all seeds, so the cutoff of seed \(i\) is \([i-D]_+/m\). On general systems all seeds have the same rate \(d\), and on extendible systems \(d=c\). For exact search we use one choice for all \(p\ge2\), namely
\begin{equation}\label{eq:delay-pool}
 m=128,\qquad D=30,\qquad d=\tfrac{47}{20}.
\end{equation}
For polynomial time on general systems we take \(m=128\) and use one choice on each of the following ranges \(p_0\le p\le p_1\).
\begin{equation}\label{eq:delay-gen}
 \begin{array}{c|rrrrrrr}
 p_0&18&29&38&46&53&58&62\\
 p_1&28&37&45&52&57&61&65\\ \hline
 D&11&8&7&6&6&5&5\\
 20d&132&180&217&249&275&294&309
 \end{array}
\end{equation}
On extendible systems we take
\begin{equation}\label{eq:delay-ext}
 (m,D)=(7,2)\ \text{ for }c=2,\qquad (m,D)=(48c+80,\,48)\ \text{ for }3\le c\le17 .
\end{equation}
All these grids are allowed in \cref{lem:effective}, and all rates \(d\) in \cref{eq:delay-pool,eq:delay-gen} are multiples of \(1/20\) in \([2,2(p+1)]\).

The first lemma shows that the charges at the left endpoint of a range also bound the charges in the rest of the range.

\begin{lemma}[One rate for a range of \(p\)]\label[lemma]{lem:rate-range}
Let \(p_0\ge2\), let \(b\) be an integer with \(20<b\le20(p_0+1)\) and \(b^{p_0}\ge(p_0+1)(b-20)^{p_0}\), and let \(d=b/20\). For every integer \(p\ge p_0\) we have \(C_p(d)\le1\), and for the same numbers \(w,l\) the charge in \cref{eq:fresh-row} for \(p\) is at most the charge for \(p_0\).
\end{lemma}
\begin{proof}
Put \(v=1-\frac1d=\frac{b-20}b\). By \cref{eq:Cp}, \(C_p(d)=\frac{p\,v^p}{1-v^p}\), and this is at most one if and only if \(v^{-p}\ge p+1\). We prove the last inequality by induction on \(p\ge p_0\). For \(p=p_0\) it is the assumption. Suppose that it holds for some \(p\ge p_0\). Since \(b-20\le20p_0<20(p+1)\),
\[
 v^{-1}=1+\frac{20}{b-20}\ge1+\frac1{p+1},\qquad\text{so}\qquad
 v^{-(p+1)}\ge(p+1)\left(1+\frac1{p+1}\right)=p+2 .
\]

For the charges put \(u=1-l/w\in[0,1]\). Inserting \(1+C_p(d)/p=1/(1-v^p)\) in \cref{eq:fresh-row}, the charge with \(v_i=1\) becomes
\begin{equation}\label{eq:delay-charge-u}
 w\left[\frac{u^p-v^p}{1-v^p}\right]_+ .
\end{equation}
It vanishes for \(u\le v\), for every \(p\). Let \(u>v\). The function \(x\mapsto x^{p/p_0}\) is convex, so on the interval \([v^{p_0},1]\) it lies below its chord. At \(x=u^{p_0}\) this gives
\[
 u^p\le v^p+(1-v^p)\,\frac{u^{p_0}-v^{p_0}}{1-v^{p_0}} .
\]
Subtracting \(v^p\) and dividing by \(1-v^p\) shows that \cref{eq:delay-charge-u} for \(p\) is at most its value for \(p_0\).
\end{proof}

The number \(b=20d\) satisfies the assumptions in \cref{eq:delay-pool} with \(p_0=2\) and in every column of \cref{eq:delay-gen}, as is checked by substitution. For example, \(47^2=2209\ge3\cdot27^2=2187\). On general systems we therefore compute all charges at \(p_0\), where \(p_0=2\) for exact search. Every seed then costs \(c_i=p+1\).

The formulas in \cref{eq:fresh-row,eq:effective-cutoff} simplify for a constant delay. For integers \(q,W\) with \(0\le q\le m\) and \(W>0\) put
\begin{equation}\label{eq:delay-C}
 \mathcal C(q,W)=
 \begin{cases}
 \displaystyle\frac{[b^{p_0}(m-q)^{p_0}-(b-20)^{p_0}W^{p_0}]_+}
 {m\,(b^{p_0}-(b-20)^{p_0})\,W^{p_0-1}}
     &\text{on general systems},\\[8pt]
 \displaystyle\frac{[c(m-q)-(c-1)W]_+}{m}
     &\text{on extendible systems}.
 \end{cases}
\end{equation}

The second lemma expresses all charges through this function.

\begin{lemma}[Charges for a constant delay]\label[lemma]{lem:delay-charges}
Let a record be first accepted at time \(j/m\), and let \(i=j+q\) with \(0\le q\le m-j\). If \(j\ge1\), its charge in seed \(i\) is \(r_q\), and if \(j=0\), its charge is \(s_q\), where
\[
 r_q=\begin{cases}
 1&q<D,\\
 \mathcal C(q,m)&D\le q<2D,\\
 \mathcal C(q,m+D-q)&q\ge2D,
 \end{cases}
 \qquad s_q=\mathcal C(q,m-[q-D]_+).
\]
In particular \(r_0=s_0=1\).
\end{lemma}
\begin{proof}
Write \(x=j/m\), and let \(w=1-a_i(x)+x\) and \(l=i/m-a_i(x)\) as in \cref{eq:effective-cutoff}. For an eligible record
\[
 w-l=1-\frac im+x=\frac{m-q}m .
\]
With \(w=W/m\) we have \(1-l/w=(m-q)/W\). On general systems, \cref{eq:delay-charge-u} with \(v=(b-20)/b\) gives the charge \(\mathcal C(q,W)\). On extendible systems the charge is \([w-cl]_+=[c(w-l)-(c-1)w]_+=\mathcal C(q,W)\). It remains to determine \(a_i(x)\).

Let first \(j\ge1\).
\begin{itemize}[itemsep=1pt,topsep=3pt]
\item If \(q<D\), the cutoff \([i-D]_+/m\) is smaller than \(j/m\). The record is not eligible, there is no offer, and the charge is one.
\item If \(D\le q<2D\), the seeds built by the cutoff have times \(k/m\) with \(k\le i-D\). Their own cutoffs are \([k-D]_+/m\), and \(k-D\le i-2D<j\). None of them offers the record, so \(a_i(x)=x\) and \(W=m\).
\item If \(q\ge2D\), the seed at time \((i-D)/m\) has the cutoff \((i-2D)/m\ge j/m\). It is the last seed built by the cutoff, so \(a_i(x)=(i-D)/m\) and \(W=m+D-q\).
\end{itemize}

Let now \(j=0\), so \(i=q\). Every cutoff is at least zero, so the record is eligible in every seed. The seed at time \([i-D]_+/m\) is built by the cutoff of seed \(i\), and its own cutoff is at least zero. Hence \(a_i(0)=[q-D]_+/m\) and \(W=m-[q-D]_+\).

For \(q=0\) we have \(W=m\), and both formulas in \cref{eq:delay-C} give \(\mathcal C(0,m)=1\).
\end{proof}

On general systems we round the numbers \(r_q\) and \(s_q\) up to multiples of \(10^{-6}\), which gives upper bounds on the charges with small denominators. We keep the notation \(r_q,s_q\) for the rounded numbers, so on general systems the sums below are bounds on the total charges. On extendible systems we do not round.

We choose the weights in reverse chronological order. Let \(v_n\) be the weight of the seed at time \((m-n)/m\). The weights fill every row exactly, that is, the total charge at first acceptance time \(j/m\) will be \(f_j=1-j/m\) for exact search and \(f_j=1\) for polynomial time. Put
\[
 R(z)=\sum_{q=0}^m r_qz^q,\qquad
 H(z)=\begin{cases}
 \dfrac{z}{m(1-z)}&\text{for exact search},\\[6pt]
 1&\text{for polynomial time},
 \end{cases}
\]
and let \([z^n]\) denote the extraction of a coefficient. We define
\begin{equation}\label{eq:delay-weights}
 v_n=[z^n]\frac{H(z)}{(1-z)R(z)}\quad(0\le n<m),\qquad
 v_m=1-\sum_{q=1}^m s_q v_{m-q}.
\end{equation}
At first acceptance time \(j/m\) with \(j\ge1\) the total charge is
\[
 \sum_{q=0}^{m-j}r_qv_{m-j-q}=[z^{m-j}]\frac{H(z)}{1-z}=f_j ,
\]
since \([z^n]\frac1{1-z}=1\) and \([z^n]\frac z{m(1-z)^2}=\frac nm\). At \(j=0\) the total charge is \(\sum_{q=0}^ms_qv_{m-q}=1=f_0\) by the definition of \(v_m\). All rows are thus filled exactly. It remains to show that the weights are nonnegative.

\begin{lemma}[Nonnegative weights]\label[lemma]{lem:delay-weights}
For the parameters in \cref{eq:delay-pool,eq:delay-gen,eq:delay-ext}, \(v_n\ge0\) for \(0\le n<m\).
\end{lemma}
\begin{proof}
We first write the denominator in a form that separates its signs. By \cref{lem:delay-charges} the sequence \(r_q\) equals one for \(q<D\). It is nonincreasing for \(q\ge D\) except for a possible rise from \(q=2D-1\) to \(q=2D\). For \(D\le q<2D\) this holds because \(\mathcal C(q,m)\) decreases in \(q\). For \(q\ge2D\) let \(W=m+D-q\). Then \(m-q=W-D\), and the charge is \(W/m\) times a nondecreasing function of \((m-q)/W=1-D/W\). Both factors decrease when \(q\) increases. Rounding up preserves these inequalities. Hence
\begin{equation}\label{eq:delay-split}
 (1-z)R(z)=1-az^D+\omega z^{2D}-P(z),\qquad
 a=1-r_D,\qquad \omega=r_{2D}-r_{2D-1} ,
\end{equation}
where \(P\) is a polynomial with nonnegative coefficients. Its lowest power is at least \(D+1\), because \(r_q=1\) for \(q<D\) and the coefficient of \(z^D\) is accounted for by \(a\). Put
\[
 L(z)=\frac1{1-az^D+\omega z^{2D}} .
\]
Expanding in powers of \(P\) gives
\begin{equation}\label{eq:delay-expand}
 \frac1{(1-z)R(z)}=\sum_{k\ge0}P(z)^kL(z)^{k+1} .
\end{equation}
If the coefficients of \(L\) are nonnegative through degree \(m-1\), then so are those of \cref{eq:delay-expand}, and \(v_n\ge0\) for polynomial time. The first five coefficients of \(L\) at the powers \(z^{0},z^D,z^{2D},z^{3D},z^{4D}\) are
\begin{equation}\label{eq:delay-L}
 1,\quad a,\quad a^2-\omega,\quad a(a^2-2\omega),\quad a^4-3a^2\omega+\omega^2 .
\end{equation}

If \(\omega\ge0\) and \(a^2\ge4\omega\), then \(1-ay+\omega y^2=(1-\lambda_1y)(1-\lambda_2y)\) with real \(\lambda_1,\lambda_2\ge0\). The reciprocal of each factor has nonnegative coefficients, and hence so does \(L\). This settles the following two cases.
\begin{itemize}[itemsep=1pt,topsep=3pt]
\item For the seven columns of \cref{eq:delay-gen}, substituting \(q=D,2D-1,2D\) in \cref{lem:delay-charges} gives \(a\ge\frac{84}{100}\) and \(0\le\omega\le\frac{12}{100}\).
\item On extendible systems with \(4\le c\le17\), \cref{eq:delay-C} gives \(r_D=1-\frac{48c}m\). Moreover \(r_{2D-1}=0\), since \(cq=95c\ge m\), and \(r_{2D}=\frac{c(m-96)-(c-1)(m-48)}m=\frac{m-48(c+1)}m=\frac{32}m\). Thus \(a=\frac{48c}m\) and \(\omega=\frac{32}m\). The inequality \(a^2\ge4\omega\) is equivalent to \((48c)^2\ge128(48c+80)\), which holds for \(c\ge4\).
\end{itemize}

For \(c=3\) the same formulas give \(m=224\), \(a=\frac9{14}\), and \(\omega=\frac17\). Since \(m<5D\), only the five coefficients in \cref{eq:delay-L} matter, and substitution shows that they are positive. For \(c=2\) we have \(m=7\) and \(D=2\), and \(a=\frac47\) and \(\omega=0\), so \(L\) has nonnegative coefficients.

It remains to consider exact search, where \(m=128<5D\). For these values we have \(a>\frac{617}{1000}\) and \(\frac{173}{1000}<\omega<\frac{174}{1000}\), so \(a^2>2\omega>0\). The first four numbers in \cref{eq:delay-L} are positive. The fifth may be negative, but it is greater than \(-1\), because
\[
 a^4-3a^2\omega+\omega^2=(a^2-\omega)(a^2-2\omega)-\omega^2>-\omega^2>-1 .
\]
We multiply \cref{eq:delay-expand} by \(H(z)=\frac z{m(1-z)}\) and consider the terms separately. The coefficients of \(L(z)/(1-z)\) are the partial sums of the coefficients of \(L\). Through degree \(m-1\) they are nonnegative, since the first coefficient is one and only the fifth can be negative. For \(k\ge1\) every power in \(P(z)^k\) is at least \(D+1\). The coefficient of \(L(z)^{k+1}\) at \(z^{4D}\) therefore enters only at powers of at least \(5D+1>m\), and all lower coefficients of \(L(z)^{k+1}\) are nonnegative. Thus \(v_n\ge0\) for \(n<m\) in this case as well.
\end{proof}

We now evaluate the weights. All numbers below are rounded down.

\begin{proof}[Proof of \cref{lem:ext-delay}]
We use the parameters in \cref{eq:delay-pool,eq:delay-gen,eq:delay-ext} and the weights in \cref{eq:delay-weights}. \Cref{lem:delay-weights} shows that \(v_n\ge0\) for \(n<m\), and the values of \(v_m\) below are positive. Put \(B=\sum_{n=0}^mv_n\).

For exact search on general systems, the sums of \(v_n\) over \(1\le n\le32\), \(33\le n\le64\), \(65\le n\le96\), and \(97\le n\le128\), multiplied by \(10^6\), are
\[
 259789,\qquad477377,\qquad686428,\qquad1076681 ,
\]
and \(v_m>\frac15\). As \(v_0=0\), it follows that \(B>\frac52\). The weights \(v_n/B\) sum to one, and at first acceptance time \(x\in T\) their charges sum to at most \((1-x)/B\). They satisfy the constraints in \cref{eq:pool-program} with \(b=1/B\), where the rows at grid times suffice by the definition of \(Z^{\rm pool}_p\). Every seed costs \(p+1\), so
\[
 Z^{\rm pool}_p\le p+1+\frac1B<p+1+\frac25 .
\]

For general systems in polynomial time we obtain the following values.
\[
 \begin{array}{c|rrrrrrr}
 p_0&18&29&38&46&53&58&62\\ \hline
 1000v_m&394&436&497&500&588&508&555\\
 1000B&10408&13614&16081&18117&19772&20949&22024
 \end{array}
\]
The charges in every row sum to at most one, so \(A\le1\) in \cref{eq:effective-program}, and with \(h=0\)
\[
 Z^{\rm gen}_{p,0}\le\frac{(p+1)B}{B-1}=p+1+\frac{p+1}{B-1}\le p+1+\frac{p_1+1}{B-1}
\]
for \(p_0\le p\le p_1\). In each column \(50(p_1+1)<157(B-1)\). For example, in the last column \(50\cdot66=3300<157\cdot21.024\). Hence \(Z^{\rm gen}_{p,0}<p+1+\frac{157}{50}\).

For extendible systems put \(x=B-c-1\). We obtain the following values.
\[
\begin{array}{c|rrrrrrrr}
 c&2&3&4&5&6&7&8&9\\ \hline
 1000v_m&473&104&131&158&193&225&254&280\\
 1000x&394&753&862&943&1005&1053&1091&1122\\[2pt]
 c&10&11&12&13&14&15&16&17\\ \hline
 1000v_m&302&320&336&350&362&373&383&391\\
 1000x&1148&1170&1188&1204&1218&1230&1241&1250
\end{array}
\]
All rows have total charge one, so \(A=1\). For NS we also need the number \(I\) in \cref{eq:effective-program}. Fix \(x=j/m\) and consider a seed \(i\ge j\). For an eligible record, \(w=1-a_i(x)+x\) gives
\[
 c\,\phi_i(x)=\min\{1,\ cl+1-w\}=1-[w-cl]_+=1-r_i(x) .
\]
For a record that is not eligible, \(\phi_i(x)=0\) and \(r_i(x)=1\), so the two sides are again equal. Seeds \(i<j\) contribute nothing. Seed \(i\) has the weight \(v_{m-i}\), and the charges in the row \(j/m\) sum to one. Hence
\[
 \sum_{i=j}^m v_{m-i}\,\phi_i(j/m)=\frac1c\left(\sum_{n=0}^{m-j}v_n-1\right).
\]
The right side is largest at \(j=0\), so \(I=(B-1)/c\). With \(B=c+1+x\) the two values of \cref{eq:effective-program} are
\[
 \frac{cB}{B-1}=c+\frac c{c+x}\qquad\text{for MS}
\]
and
\[
 \frac{cB}{(B-1)(1-\frac1c)}=\frac c{c-1}\left(c+\frac c{c+x}\right)
 =p+3+\frac1p\left(2-\frac{cx}{c+x}\right)\qquad\text{for NS}.
\]
In the last step we used \(\frac{c^2}{c-1}=p+2+\frac1p\) and \(\frac{c^2}{(c-1)(c+x)}=\frac cp\bigl(1-\frac x{c+x}\bigr)=1+\frac1p-\frac{cx}{p(c+x)}\). The table gives \(\frac c{c+x}<\frac{89}{100}\) for \(2\le c\le9\), which proves the bound for MS. It also gives \(\frac{cx}{c+x}>\frac35\) for \(3\le c\le17\). The bound for NS follows, since \(2-\frac35=\frac75\).

The following integer recurrence reproduces the three tables. Let \(N\) be a common multiple of \(m\) and of the denominators of all \(r_q\) and \(s_q\), and put \(w_n=N^nv_n\). Multiplying \cref{eq:delay-weights} by \((1-z)R(z)\) and comparing coefficients of \(z^n\) gives
\[
 w_n=N^n[z^n]H(z)+\sum_{q=1}^nN^q(r_{q-1}-r_q)\,w_{n-q}\qquad(0\le n<m),
\]
and \(w_m=N^m-\sum_{q=1}^mN^qs_qw_{m-q}\). All these numbers are integers. A sum of weights is the sum of the corresponding numbers \(N^{m-n}w_n\) divided by \(N^m\).
\end{proof}

\begin{proof}[Proof of \cref{lem:uniform-count}]
Consider the probability that the sum of \(k\) independent uniform variables is at most \(x\). The simplex of nonnegative coordinates with sum at most \(x\) has
volume \(x^k/k!\), and requiring \(j\) specified coordinates to exceed one replaces \(x\) by \(x-j\). By inclusion and exclusion the probability is
\[
 \frac1{k!}\sum_{j=0}^{\min\{k,\lfloor x\rfloor\}}
     (-1)^j\binom kj(x-j)^k .
\]
We sum over \(k\ge0\), including the empty sum, and exchange the order of summation. For fixed \(j\),
\[
 \sum_{k\ge j}\frac{(-1)^j}{k!}\binom kj(x-j)^k
 =\frac{(-1)^j}{j!}\sum_{k\ge j}\frac{(x-j)^k}{(k-j)!}
 =\frac{(-1)^j(x-j)^je^{x-j}}{j!}.
\]
Summing over \(j\) gives \cref{eq:uniform-count}.

For the estimates put \(G(x)=N(x)-2x-\frac23\), which is a continuous function on \([0,\infty)\). For \(x\ge1\), conditioning on the first increment gives \(N(x)=1+\int_{x-1}^xN(u)\,du\), and \(\int_{x-1}^x2u\,du=2x-1\). Subtracting the linear terms, we obtain
\begin{equation}\label{eq:count-average}
 G(x)=\int_{x-1}^xG(u)\,du \qquad(x\ge1).
\end{equation}

We need a second identity, and the constant \(\frac23\) is chosen for it. Let
\[
 K(x)=\int_{x-1}^x(u-x+1)G(u)\,du\qquad(x\ge1).
\]
The factor \(u-x+1\) equals one at \(u=x\) and zero at \(u=x-1\), so \(K'(x)=G(x)-\int_{x-1}^xG(u)\,du=0\) by \cref{eq:count-average}. As \(N(u)=e^u\) on \([0,1]\),
\[
 K(1)=\int_0^1u\left(e^u-2u-\frac23\right)du=1-\frac23-\frac13=0 ,
\]
and therefore \(K(x)=0\) for all \(x\ge1\). We subtract \(2K(x)=0\) from \cref{eq:count-average} and substitute \(u=x-1+v\). This gives
\begin{equation}\label{eq:count-contract}
 |G(x)|=\left|\int_0^1(1-2v)\,G(x-1+v)\,dv\right|
 \le \frac12\max_{x-1\le u\le x}|G(u)| ,
\end{equation}
since \(\int_0^1|1-2v|\,dv=\frac12\).

Let \(M_j=\max_{j\le x\le j+1}|G(x)|\) for integers \(j\ge0\). For \(x\in[j+1,j+2]\) the interval \([x-1,x]\) is contained in \([j,j+2]\), so \cref{eq:count-contract} gives \(M_{j+1}\le\frac12\max\{M_j,M_{j+1}\}\). The maximum cannot be \(M_{j+1}\) unless \(M_{j+1}=0\). Hence
\begin{equation}\label{eq:count-halving}
 M_{j+1}\le\tfrac12M_j\qquad(j\ge0).
\end{equation}

We next show that \(M_1<\frac1{18}\). For \(0\le y\le1\), \cref{eq:uniform-count} gives
\[
 g(y):=G(1+y)=(e-y)e^y-2y-\frac83,\qquad g'(y)=(e-1-y)e^y-2,\qquad g''(y)=(e-2-y)e^y .
\]
At the endpoints \(g(0)=e-\frac83\) and \(g(1)=e(e-1)-\frac{14}3\), and both numbers lie in \((0,\frac1{18})\). At a point \(y\) in the interior with \(g'(y)=0\) we have \((e-y)e^y=2+e^y\), and hence
\[
 g(y)=e^y-2y-\frac23 .
\]
The function \(e^y-2y\) is convex with its minimum at \(\log2\). At every such point \(g(y)\ge\frac43-2\log2>-\frac1{18}\). If \(g\) has a local maximum at \(y\), then \(g''(y)\le0\), so \(y\ge e-2>\log2\). There \(e^y-2y\) is increasing, and \(g(y)\le e-2-\frac23=g(0)<\frac1{18}\). These cases cover the minimum and the maximum of \(g\) on \([0,1]\), and \(M_1<\frac1{18}\).

By \cref{eq:count-halving}, \(|G(p)|\le M_p\le2^{1-p}M_1\le\frac1{9\cdot2^p}\) for every \(p\ge1\). Finally \cref{eq:uniform-count} gives \(N(2)=e^2-e\) and \(N(3)=e^3-2e^2+\frac e2\). With \(2.7182818<e<2.7182819\) we obtain \(N(2)>4+\frac23\) and \(-\frac1{7200}<N(3)-6-\frac23<0\).
\end{proof}

\begin{proof}[Proof of \cref{lem:cap-precision}]
Let \(\tau=\min\{1,\varepsilon\}\) and \(F=p+1+\beta\le p+2\). We bound the increase of the factor in two parts. The first part comes from the errors \(p\eta\) and \(\zeta\) in the assumed inequality, and the second one comes from the storage cap and the rounded draws.

For the first part, the assumed inequality gives the factor \((F+p\eta)/(1-R-\zeta)\) before the storage cap. The choice \(\rho=\eta\) gives \(\zeta\le(p+9)\eta\). Since \(1-R\ge\frac12\), the increase over \(F/(1-R)\) is
\[
 \frac{F+p\eta}{1-R-\zeta}-\frac F{1-R}
 =\frac{p\eta(1-R)+F\zeta}{(1-R)(1-R-\zeta)}
 \le\frac{2p\eta+4(p+2)\zeta}{1-2\zeta}<\frac\tau2 .
\]
The last inequality holds because \(2p+4(p+2)(p+9)\le50(p+2)^2\), so the numerator is at most \(50(p+2)^2\eta=\tau/200\), and \(2\zeta<\frac12\). As \(F/(1-R)\le2(p+2)\), the factor before the storage cap is at most \(2p+5\le4(p+1)\).

For the second part, we cap the number of records stored in filter phases. As explained in \cref{sec:caps}, the sampling argument of \cref{lem:historical-storage} applies to capped scores. In each seed only the first test and the first test for each threshold on the grid matter. The grid has at most \(\lceil\log_{1+\eta}(r/\eta)\rceil+2\) thresholds including zero, so the cap
\[
 J\left(\lceil\log_{1+\eta}(r/\eta)\rceil+3\right)\left\lceil\frac{Jr}\rho\log\frac{Jr}\gamma\right\rceil
\]
is exceeded with probability at most \(\gamma\). The phase sampler of \cref{lem:historical-storage}(iii) differs from the exact phases with probability at most \(\gamma/2\). For the draws, we round all cumulative probabilities to multiples of \(2^{-b}\) with \(2^b\ge2nJ\Lambda/\gamma\) and use the same uniform random number for the exact and the rounded draw. Each cumulative probability moves by at most \(2^{-b}\), so the two draws differ with probability at most \(\Lambda2^{-b}\). There are at most \(nJ\) draws, and all of them agree except with probability at most \(\gamma/2\).

If none of these events occurs, the output is unchanged. The expected value therefore decreases by at most \(2\gamma W\). By \cref{eq:filter-loss} with \(A=4(p+1)\) and \(\delta=2\gamma\), the factor increases by at most
\[
 \frac{32\gamma(p+1)^2}{1-8\gamma(p+1)}<\frac\tau2 .
\]
The two increases sum to less than \(\varepsilon\). The seeds take \(O(Jr)\) words. The caps, draws, and offer probabilities have bit lengths polynomial in \(p,J,1/\varepsilon\) and logarithmic in \(n\), so they take \(\widetilde O(\operatorname{poly}(p,J,1/\varepsilon))\) words per stored record and seed. Together with the cap on the number of stored records this gives the space bound.
\end{proof}

\begin{proof}[Proof of \cref{lem:repeated-constants}]
Write \(v=1+\gamma_hs_h\), \(z=1/P\), and
\[
 B_h(z)=\frac{d_h}M\sum_x\frac1{1-(v-13z/20)x}.
\]
The required mass is \((17/40+17z/20)B_h(z)\). We first bound it at \(z=0\). The denominator at the largest endpoint is
\(1-v\beta_h=s_h(1-\gamma_h\beta_h)>0\).
The right endpoint sum of \(1/(1-vx)\) differs from its integral by at most the mesh times its largest value. The mass at zero is therefore at most
\[
 \frac{17}{40}\left[
  \frac1v\log\frac{1-v\beta_{h-1}}{1-v\beta_h}
  +\frac{d_h}{M s_h(1-\gamma_h\beta_h)}\right].
\]
The last term inside the brackets is less than \(1/2000\), since \(d_h/s_h\le17/3\) and \(\gamma_h\le57/100\).
For \(h=1\) the ratio in the logarithm is \(100000/7809\), and for \(h=2\) it is below \(1359/125\) by substitution. For \(h\ge3\) divide the numerator and denominator by \(s_h\). Since \(s_{h-1}=5s_h\), the ratio is
\[
 \frac{5-\gamma_h+5\gamma_h s_h}{1-\gamma_h+\gamma_hs_h}
 \le\frac{5-\gamma_h}{1-\gamma_h}=\frac{443}{43}.
\]
The three logarithms are less than \(2551/1000,\ 2387/1000,\ 7/3\), respectively. In each case the sum \(\sum_{j=0}^{11}y^j/j!\) at the stated upper bound \(y\) exceeds the corresponding ratio. Using \(v=5423/5000\) at age one, \(v=1+(57/100)(9/320)\) at age two, and \(v\ge1\) thereafter gives mass less than one in all three cases.

For \(h\ge2\) every endpoint satisfies \(x\ge17/20\), so \(x/(1-vx)\ge17/3\). Consequently
\[
 B_h(z)\le \frac{B_h(0)}{1+221z/60},\qquad
 \frac{17}{40}+\frac{17z}{20}\le\frac{17}{40}(1+221z/60).
\]
These two inequalities give mass below one for all \(z\ge0\).

At age one the smallest endpoints require a separate argument. We claim that \(1/B_1(z)\) is concave. Write \(D_x=1-(v-13z/20)x\), \(a_x=13x/20\), and \(d=d_1/M\). By Cauchy--Schwarz,
\[
 B_1'(z)^2=\left(\sum_x\frac{da_x}{D_x^2}\right)^2
 \le\left(\sum_x\frac d{D_x}\right)\left(\sum_x\frac{da_x^2}{D_x^3}\right)
 = B_1(z)B_1''(z)/2 .
\]
This is equivalent to \((1/B_1)''\le0\). Thus it suffices to check \(1/B_1(z)>17/40+17z/20\) at \(z=0\) and \(z=1/18\). We have proved the first inequality. Since \(P=p+1\ge19\), the interval between these endpoints contains \(1/P\). At the second endpoint put \(v_*=5423/5000-13/360\). The same integral estimate gives
\[
 \left(\frac{17}{40}+\frac{17}{360}\right)B_1(1/18)
 <\left(\frac{17}{40}+\frac{17}{360}\right)
 \left(\frac{2219}{1000v_*}+\frac1{2000}\right)<1,
\]
where \(1/(1-17v_*/20)<\sum_{j=0}^{11}(2219/1000)^j/j!\). This proves the probability bound for every \(p\ge18\).

For the cap bound we have \(A_1=1+1/M\), \(\mu_2=\mu_3=3\), and \(A_h\le9/8\) at all greater ages. For \(h\ge4\) the lengths \(d_h\) form a geometric sequence of ratio \(1/5\) and sum to \(s_3\). Their mean age after normalization is \(4+1/4\), since the mean of the geometric tail starting at zero is \((1/5)/(1-1/5)\). Consequently
\[
 \sum_{h\ge1}h\,d_hA_h
 \le d_1(1+1/M)+\frac{2d_2}{1-a_2/3}
          +\frac{3d_3}{1-a_3/3}+\frac{153}{32}s_3
 <\frac{527}{400}.\qedhere
\]
\end{proof}

\begin{proof}[Proof of \cref{lem:later-ages}]
Let \(b=\frac15\), \(a=s_{g+1}/s_g\), and \(y=s_{g+1}\). In the first sum, the term \(h=g+1\) is \(\mu_1s_g(1-a)/(1-y)\). For \(h\ge g+2\) we have \(d_h=s_ga(1-b)b^{h-g-2}\), and the multipliers \(\mu_{h-g}\) are \(3,3,9,9,\ldots\). We keep the denominator \(1-yb\) for \(h=g+2\) and use the lower bound \(1-yb^2\) for all larger \(h\). Since \(\sum_{h\ge g+2}\mu_{h-g}b^{h-g-2}=3(1+b)/(1-3b^2)\),
\[
 \frac1{s_g}\sum_{h>g}\frac{\mu_{h-g}d_h}{\beta_h}
 \le\frac{\mu_1(1-a)}{1-y}+
 \frac{3a(1-b)}{1-yb}+
 \frac{3a(1-b)}{1-yb^2}\left(\frac{1+b}{1-3b^2}-1\right).
\]
For \(g=1\) we have \(a=\frac3{16}\) and \(y=\frac9{320}\), and \(\frac{17}{40}\) times the right side is below \(\frac{141}{250}=\gamma_1\). For \(g\ge2\) we have \(a=\frac15\) and \(y\le\frac9{1600}\), and the same product is below \(\frac{57}{100}=\gamma_g\). In both cases \(s_g\) times the right side is at most \(\frac15\), because \(s_1=\frac3{20}\) and \(s_g\le\frac9{320}\) for \(g\ge2\). Since \(K\le\frac{17P}{40}+\frac{17}{20}\), the first claim follows.

For the second claim, \(s_{h-1}\le s_gb^{h-1-g}\) and \(s_g\le\frac3{20}\), so the left side is at most
\[
 \frac35\cdot\frac{3/20}{17/20}\sum_{k\ge1}\mu_kb^{k-1}
 =\frac35\cdot\frac3{17}\left(\mu_1+\frac{3b(1+b)}{1-3b^2}\right)<\frac9{50}.\qedhere
\]
\end{proof}

\begin{proof}[Proof of \cref{lem:three-law}]
First take \(u=1\) and set \(b_0=0\). Let \(L_h\) be the right endpoint sum for \(1/(1-\Lambda_hz)\) on \([b_{h-1},b_h]\) with \(M\) equal intervals. The integrand is increasing. Its right endpoint sum exceeds its integral by at most the length of an interval times the difference of the endpoint values. Thus
\[
 L_h\le-\frac{\log(1-\tau_h)}{\Lambda_h}
   +\frac{b_h-b_{h-1}}{M}\left(\frac1{1-\Lambda_h b_h}-\frac1{1-\Lambda_h b_{h-1}}\right),
 \qquad \tau_h=\frac{\Lambda_h(b_h-b_{h-1})}{1-\Lambda_h b_{h-1}} .
\]
For \(0\le x<1\), the series for the logarithm gives
\[
 -\log(1-x)\le\sum_{j=1}^6\frac{x^j}{j}+\frac{x^7}{7(1-x)}.
\]
Using \(\Lambda_1\le10477/10000\) in the increasing integrand, this bound gives an integral below \(18639/50000\) at both ages. The endpoint correction at either age is below \(1/100000\). Hence \(L_h<37279/100000<c\), so \(P_h(1)=kL_h/P\le1\) since \(k/P\le1/c\).

For \(0\le u\le1\), both endpoints at each age are at most their values at one, as \(u\le S(u)\). At age one the product of \(S(u)\) and the length of the interval is at most \(b_1\). At age two the product is \(u(b_2-b_1 S(u))\), which increases to \(b_2-b_1\) since its derivative is at least \(b_2-b_1(1+b_2)>0\). Thus every endpoint probability is at most its value at one.
\end{proof}

\begin{proof}[Proof of \cref{lem:three-values}]
For MS, \(F_p^{\rm ext}-p-1=\frac{(p+1)A}{J-A}\). Since \(J=k+1\) and \(p/k\to c\), the limit is \(cA\), and \(cA<\frac{77}{100}\) by substitution.

For NS we first compute the limit \(I_\infty\) of \(I\). Omitting the two indicators in \(I\) changes it by at most \(3/k\) and preserves its limit. Let \(L_h(u)\) denote the right endpoint sum of \(1/(1-\Lambda_h z)\) with \(M\) equal intervals on \([x_{h-1}(u),x_h(u)]\). Then \(P_h(u)=(k/P)S(u)L_h(u)\). Since \(s_{\alpha,h}\) differs from \(1-\alpha/k\) by at most \(2/k\), the average of \(v_\alpha\) tends to \(1-c/2\). For the first two ages we integrate over \(c\le s\le1\) with \(u=(s-c)/b_2\). The functions \(L_h\) are continuous and \(k/P\to1/c\), so
\[
 I_\infty=1-\frac c2+\frac1{2c}
  +\frac{b_2}c\int_0^1 S(u)\bigl(L_1(u)+L_2(u)\bigr)\,du .
\]
By the endpoint estimate of \cref{lem:three-law}, the error in replacing either sum by its integral is less than \(1/50000\). Indeed the interval lengths are at most \(b_1,b_2\), respectively, and the endpoint differences are at most \(\Lambda_h b_h/(1-\Lambda_h b_h)\). Write \(s=S(u)\). The sum of the two integrals is
\[
 \int_0^{b_2u/s}\frac{dz}{1-b_1z}
  +\int_0^{b_1u}\left(\frac1{1-\Lambda_1z}-\frac1{1-b_1z}\right)dz .
\]
We integrate each term with weight \(s\,du\) using the geometric series. For the first put \(M_j=\int_0^1u(u/s)^j\,du\). Substituting \(s=c+b_2u\) gives
\[
 \begin{aligned}
 b_2^3M_1&=(1-c^2)/2-2cb_2+c^2\log(1/c),\\
 b_2^4M_2&=(1-c^2)/2-3cb_2+3c^2\log(1/c)-c^2b_2 .
 \end{aligned}
\]
The bound \(\log(1/c)\le\sum_{j=1}^{10}b_2^j/j+b_2^{11}/(11c)\) gives \(M_1<406/1000\) and \(M_2<345/1000\). Since \(u/s\le1\), the first weighted integral is at most
\[
 \frac{b_2}2+\frac{b_1b_2^2}2 M_1+
 \left(\frac{b_1^2b_2^3}3+\frac{b_1^3b_2^4}{4(1-b_1b_2)}\right) M_2
 <\frac{34145}{100000}.
\]
For the second, let \(d_j=c/(j+2)+b_2/(j+3)=\int_0^1s u^{j+1}\,du\). The corresponding bound is
\[
 \sum_{j=1}^4\frac{(\Lambda_1^j-b_1^j)b_1^{j+1}}{j+1}d_j
 +\frac{\Lambda_1^5 b_1^6}{6(1-\Lambda_1b_1)}d_5
 <\frac{1264}{100000}.
\]
Here the tail uses \(d_j\le d_5\) for \(j\ge5\). Multiplying \(I_\infty\) by \(c\) and adding the two endpoint errors gives
\[
 c(A+I_\infty)\le\frac12+c\left(A+1-\frac c2\right)
   +b_2\,\frac{34145+1264+4}{100000}
 <\frac{359}{200}.
\]
Since \(\widehat F_p^{\rm ext}-p-1=\frac{(p+1)(A+I)}{J-A-I}\) and \((p+1)/J\to c\), the limit of \(\widehat F_p^{\rm ext}-p\) is \(1+c(A+I_\infty)<\frac{559}{200}\).

It remains to prove \cref{eq:three-finite}. We show that \(I\le I_\infty\) for \(p\ge12\) by comparing the averages over \(\alpha\) in the definition of \(I\) with the integrals in \(I_\infty\). For \(s\in[0,1]\) put \(u(s)=[s-c]_+/b_2\) and
\[
 g_h(s)=\frac{S(u(s))L_h(u(s))}c\quad(h=1,2),\qquad g_3(s)=\min\{1,s/c\} .
\]
These functions are nondecreasing. For \(g_3\) this is clear. By \cref{eq:three-law}, \(S(u)L_h(u)\) is a sum of \(M\) terms \(S(u)\Delta/(1-\Lambda_hz)\), and the proof of \cref{lem:three-law} shows that \(S(u)\Delta\) and every right endpoint \(z\) increase with \(u\). They are also at most one, since \(S(1)=1\) and \(L_h(1)<c\) by the same proof.

Let \(g\) be any nondecreasing function on \([0,1]\) with values in \([0,1]\). The numbers \(1-\alpha/k\) for \(0\le\alpha<k\) are the right endpoints of the \(k\) intervals of length \(1/k\). Hence
\[
 \frac1k\sum_{\alpha=0}^{k-1}g\left(1-\frac\alpha k\right)\le\int_0^1g(s)\,ds+\frac1k ,
\]
because the sums over the right and over the left endpoints differ by at most \((g(1)-g(0))/k\). If we replace \(\alpha\) by \([\alpha-\nu]_+\) for an integer \(\nu\ge0\), the sum gains at most \(\nu\) terms \(g(1)\) and loses the \(\nu\) smallest ones, so the average increases by at most \(\nu/k\).

By \cref{eq:three-prob}, the parameters at ages one, two, and three are the values of \(s\) for the shifts \(\nu=2,1,2\). The three averages exceed their integrals by at most \(3/k\), \(2/k\), and \(3/k\), respectively. We also have \(k/P\le1/c\), so \(P_h(u)\le g_h\), and dropping the two indicators only increases \(I\). The last term of \(I\) is \(\frac{(k-2)(k-3)}{2k(p+1)}\), and its limit is \(\frac1{2c}\). Therefore
\begin{equation}\label{eq:three-gap}
 I-I_\infty\le\frac8k+\frac{(k-2)(k-3)}{2k(p+1)}-\frac1{2c}.
\end{equation}

We bound the right side. From \(P=p+c\) and \(k=\lfloor P/c\rfloor\) we get \(p/c<k\le p/c+1\). The function \(k-5+6/k=\frac{(k-2)(k-3)}k\) increases for \(k\ge3\), so
\[
 \frac{(k-2)(k-3)}k\le\frac pc-4+\frac{6}{k}\le\frac pc-4+\frac{6c}p .
\]
Inserting this in \cref{eq:three-gap} and combining the last two terms over the denominator \(2c(p+1)\) gives
\[
 I-I_\infty\le\frac{8c}p-\frac{1+4c-6c^2/p}{2c(p+1)} .
\]
The right side is nonpositive if and only if \(16c^2(p+1)\le p(1+4c)-6c^2\), that is, if \(p(1+4c-16c^2)\ge22c^2\). For \(c=\frac{233}{625}\) this holds for all \(p\ge12\).

Thus \(c(A+I)\le c(A+I_\infty)<\frac{359}{200}\) for \(p\ge12\). Since \(J=k+1>P/c\), we have \(cJ>p+c\). The factor
\[
 \widehat F_p^{\rm ext}=\frac{(p+1)\,cJ}{cJ-c(A+I)}
\]
decreases in \(cJ\) and increases in \(c(A+I)\), which proves \cref{eq:three-finite}.
\end{proof}

\begin{proof}[Proof of \cref{lem:values-three}]
For the linear factors, \cref{lem:uniform-count} gives \(N(3)-1>5+\frac23-\frac1{7200}\), and hence \(3/(N(3)-1)<0.5295\). For \(V(1)\) and \(I_3\) we use a power series. Let \(k(t)=3(1-t)^2\) be the density of a waiting time. Conditioning on the first waiting time gives \(V(t)=1+\int_0^tk(t-u)V(u)\,du\), and differentiating three times yields
\(V'''=3V''-6V'+6V\). The Taylor coefficients \(v_j=V^{(j)}(0)\) therefore satisfy
\begin{equation}\label{eq:three-taylor}
 v_0=1,\quad v_1=v_2=3,\qquad
 v_{j+3}=3v_{j+2}-6v_{j+1}+6v_j .
\end{equation}
Induction gives \(|v_j|\le5^j\), so truncating the Taylor series
of \(V\) after degree \(40\) changes the value by at most
\(2\cdot5^{41}/41!\) on \([0,1]\). Evaluating and integrating the polynomial gives
\[
 4.800612<V(1)<4.800613,\qquad 2.826690214<I_3<2.826690215 .
\]
Hence \(0.7893<3/(V(1)-1)<0.7894\) and \(0.3537<1/I_3<0.3538\).

For the submodular factors we take \(m=16384\). At each time \(z_i=i/m\) we use one rate, giving weight zero to all other rates. To specify the delay vector, let \(g\) be linear between consecutive points \(j/16\), \(0\le j\le16\). We give its common value at the first four points and then its remaining thirteen values in order. Set \(D_i=\lfloor m g(z_i)/200+1/2\rfloor\).
\begin{center}
\begin{tabular}{@{}lcl@{}}
\toprule
Factor & \(g(0),\ldots,g(3/16)\) & \(g(4/16),\ldots,g(1)\)\\
\midrule
\(Z^{\rm gen}_{3,0}\) & \(34\) & \(38,39,43,43,42,44,46,36,31,40,52,25,36\)\\
\(Z^{\rm pool}_3\) & \(36\) & \(36,39,41,44,43,45,44,37,36,37,38,37,37\)\\
\(Z^{\rm gen}_{3,1}\) & \(34\) & \(36,32,39,39,37,38,41,33,34,36,47,49,34\)\\
\(Z^{\rm ext}_{3,0}\) and \(Z^{\rm ext}_{3,1}\) & \(38\) & \(40,45,41,37,34,31,33,36,33,33,40,35,33\)\\
\bottomrule
\end{tabular}
\end{center}
In the first two rows \(d_i=1689/625\), and in the last row \(d_i=4\). In the third row use \(d_i=1689/625\) up to but excluding \(6/16\). For \(\min\{\lfloor16z_i\rfloor,15\}=6,\ldots,15\) the values of \(20d_i\) are
\[
 55,\ 60,\ 65,\ 64,\ 64,\ 66,\ 65,\ 64,\ 65,\ 65 ,
\]
respectively. In each row \(g\) increases by at most \(12\) between consecutive points, so \(m g(z_i)/200\) can increase by at most \(16\cdot12/200<1\) in one step. Hence \(D_{i+1}\le D_i+1\) and the cutoffs are nondecreasing. For \(x\le u_i\) put \(j=[i-D_i]_+\), so \(z_j=u_i\). If \(u_j\ge x\), then \(a_i(x)=u_i\). Otherwise no seed built by time \(u_i\) has a cutoff of at least \(x\), and \(a_i(x)=x\).

Give the constraint at \(x\in T\) capacity \(f_x=1-x\) for exact search and \(f_x=1\) otherwise. We choose the weights in the order \(i=m,m-1,\ldots,0\), using the remaining capacity in each constraint.
To make the computation exact, we round \(r_i(x)\) and \(\phi_i(x)\) up to multiples of \(2^{-30}\), denote the results by \(\bar r_i(x)\) and \(\bar\phi_i(x)\), and put
\[
 v_i=2^{-30}\left\lfloor 2^{30}
 \min_{x\in T:\,\bar r_i(x)>0}
 \frac{f_x-\sum_{j>i}\bar r_j(x)v_j}{\bar r_i(x)}\right\rfloor .
\]
The minimum is over a nonempty set, since \(\bar r_i(z_i)=1\). By induction in decreasing \(i\), all numerators are nonnegative, so \(v_i\ge0\), and
\(\sum_{j\ge i}\bar r_j(x)v_j\le f_x\) for every \(x\).

Let \(B=\sum_iv_i\). For the polynomial-time factors the row bounds give \(A\le1\) in \cref{eq:effective-program}, so the factor is at most
\[
 \frac{\sum_i c_i v_i}
 {B-1-h\max_{x\in T}\sum_i\bar\phi_i(x)v_i}
\]
if the denominator is positive. For exact search, the weights \(v_i/B\) and \(b=1/B\) satisfy the constraints in \cref{eq:pool-program}, and the objective is \((1+\sum_i c_i v_i)/B\). For the four rows of the table, \(2^{30}B\) equals
\[
 5160675037,\qquad 3034082035,\qquad 5531525065,\qquad 6346974940 .
\]
The contributions to \(2^{30}B\) in the third row determine \(\sum_i c_i v_i\). They are
\[
\begin{array}{c|rrrrrr}
 d_i&1689/625&55/20&60/20&64/20&65/20&66/20\\ \hline
 &1834082987&523437940&82972245&1449340323&1496970939&144720631
\end{array}
\]
For NS, \(2^{60}\max_{x\in T}\sum_i\bar\phi_i(x)v_i\) equals \(1488779361092331615\) on general systems and \(1415522736254566400\) on extendible systems.

The following integer recurrence computes these sums. Write \(H=2^{30}\), \(x=k/m\), \(y=ma_i(x)\), \(w=m-y+k\), and \(l=i-y\) for \(x\le u_i\). With \(d_i=a/b\), put \(P=a^3\) and \(Q=(a-b)^3\). By \cref{eq:fresh-row}, on general systems
\[
 H\bar r_i(x)=\left\lceil\frac{H[P(w-l)^3-Qw^3]_+}{m(P-Q)w^2}\right\rceil
\]
when \(w>0\), and the charge is zero if \(w=0\). On extendible systems \(H\bar r_i(x)=H[w-4l]_+/m\). In both cases
\[
 H\bar\phi_i(x)=\left\lceil \frac{H\min\{mb,al+b(y-k)\}}{ma}\right\rceil .
\]
For \(x>u_i\) we use \(H\bar r_i(x)=H\ind_{\{k\le i\}}\) and \(H\bar\phi_i(x)=0\). The remaining capacities start at \(H^2f_x\). At step \(i\) we divide each remaining capacity with positive charge by \(H\bar r_i(x)\) and round down, and the smallest quotient is \(Hv_i\). We then subtract \((Hv_i)(H\bar r_i(x))\) from the capacity at \(x\) and add \((Hv_i)(H\bar\phi_i(x))\) to the inclusion sum at \(x\). This computation gives the integers stated above. Substituting them in the two expressions for the factor proves the five bounds.
\end{proof}

\section{Proof of \texorpdfstring{\cref{prop:classes}}{the proposition} on classes with bounded exchanges}\label{app:exchange}

We first recall the definition of \(p\)-exchange systems. A down-closed
family \(\I\) is a \(p\)-exchange system~\citep{FNSW11} if, for all
\(S,O\in\I\), there are sets \(Y_o\subseteq S\minus O\), one for each
\(o\in O\minus S\), such that \(|Y_o|\le p\), every element of
\(S\minus O\) lies in at most \(p\) of these sets, and
\[
\left(S\minus\bigcup_{o\in C}Y_o\right)\cup C\in\I
\qquad\text{for every }C\subseteq O\minus S.
\]\label{app:base}
Choosing \(C=\{o\}\) gives \cref{eq:exchange}, which proves the
proposition for \(p\)-exchange systems.

For parity systems we use the following partition exchange theorem. \citet[Proposition 6]{Las15} proves the version for bases, and
BFLS state the version for independent sets.

\begin{lemma}[{\citealp[Corollary 4.13]{BFLS26}}]\label[lemma]{lem:partition}
Let \(X,T\) be independent sets of a matroid.
For every partition \(T_1,\ldots,T_\ell\) of \(T\), there is a
partition \(D_1,\ldots,D_\ell\) of \(X\) such that
\((X\minus D_i)\cup T_i\) is independent for every \(i\).
\end{lemma}

The proof for parity systems adapts the construction of BFLS~(Lemma 4.14). It adds a basis extension, which bounds the size of each
deletion set by the size of the entering bundle. With this bound the algorithm finds all the moves it needs by enumerating deletion sets of size at most
\(p\).

\begin{proof}[Proof of \cref{prop:classes} for parity systems and matchoids]
Let \(\mathcal M=(E,\mathcal J)\) be the underlying matroid. Each record
\(e\in N\) is a bundle \(\pt(e)\subseteq E\) of at most \(p\) points, the
bundles are pairwise disjoint, and with \(\pt(A)=\bigcup_{e\in A}\pt(e)\) a
set \(A\subseteq N\) is feasible exactly when \(\pt(A)\in\mathcal J\).

Fix feasible sets \(S\) and \(O\), and assume that \(O\minus S\) is
nonempty, since otherwise there is nothing to prove. Let
\(Z=\pt(S\cap O)\), which is independent, and work in the contracted
matroid \(\mathcal M/Z\), in which a set \(I\subseteq E\minus Z\) is
independent exactly when \(I\cup Z\in\mathcal J\). The sets
\[
X=\pt(S\minus O),\qquad T=\pt(O\minus S)
\]
are disjoint and independent in \(\mathcal M/Z\), because \(\pt(S)\) and
\(\pt(O)\) are independent in \(\mathcal M\). We apply \cref{lem:partition}
in \(\mathcal M/Z\) to the partition of \(T\) into the bundles
\(\pt(o)\), \(o\in O\minus S\). It gives pairwise disjoint sets
\(D_o\subseteq X\) such that \((X\minus D_o)\cup \pt(o)\) is independent
in \(\mathcal M/Z\).

The sets \(D_o\) may be larger than \(p\), and the next step replaces them by smaller sets. Fix
\(o\), and extend the independent set \((X\minus D_o)\cup \pt(o)\) to a
basis \(B_o\) of \(X\cup \pt(o)\) in \(\mathcal M/Z\). All bases of
\(X\cup \pt(o)\) have the same size, and \(X\) is an independent subset
of \(X\cup \pt(o)\), so \(|B_o|\ge|X|\). Let \(D'_o=X\minus B_o\). Since
\(B_o\) contains \(X\minus D_o\), we have \(D'_o\subseteq D_o\), so the
sets \(D'_o\) are still pairwise disjoint. Since \(B_o\) contains
\(\pt(o)\), is contained in \(X\cup \pt(o)\), and \(X\cap \pt(o)=\varnothing\),
\[
|D'_o|=|X|-|B_o\cap X|=|X|+|\pt(o)|-|B_o|\le|\pt(o)|\le p,
\]
and \((X\minus D'_o)\cup \pt(o)=B_o\) is independent in \(\mathcal M/Z\).

Let \(Y_o\subseteq S\minus O\) be the set of records whose bundles meet
\(D'_o\). Distinct records have disjoint bundles, so each record of
\(Y_o\) contains a different point of \(D'_o\), and
\(|Y_o|\le|D'_o|\le p\). Removing the bundles of \(Y_o\) removes every
point of \(D'_o\), so \(\pt((S\minus O)\minus Y_o)\cup \pt(o)\) is a subset
of \(B_o\) and is independent in \(\mathcal M/Z\). Adding back \(Z\)
shows that \(\pt((S\minus Y_o)+o)\in\mathcal J\), that is,
\((S\minus Y_o)+o\in\I\). For the load bound, fix \(s\in S\minus O\).
Every \(o\) with \(s\in Y_o\) has a point of \(D'_o\) inside \(\pt(s)\),
and the sets \(D'_o\) are pairwise disjoint, so there are at most
\(|\pt(s)|\le p\) such \(o\). This proves \cref{eq:exchange} for parity
systems.

It remains to represent \(p\)-matchoids. A \(p\)-matchoid is given by matroids \((N_i,\mathcal J_i)\) such that each record belongs to at
most \(p\) of the sets \(N_i\), and a set is feasible when its intersection with every \(N_i\) is independent in
\(\mathcal J_i\). We replace every incidence \(e\in N_i\) by a copy
\((e,i)\), take the direct sum of the matroids on the copied ground
sets, and let the bundle of \(e\) consist of its copies. A record that
lies in no \(N_i\) receives one point of an additional free matroid.
The bundles are disjoint and have at most \(p\) points, and a union of
bundles is independent in the direct sum exactly when the original set
satisfies every matchoid constraint. This is a matroid \(p\)-parity
representation, which proves the proposition for \(p\)-matchoids.
\end{proof}

\section{Proofs of the bounds on the nonmonotone factor \texorpdfstring{\(T_p\)}{T}}\label{app:Tp}

This appendix proves \cref{lem:rate-limit,lem:ns-value-three,lem:nscap}. It uses the notation of \cref{sec:hybrid}.

\begin{proof}[Proof of \cref{lem:rate-limit}]
We first compare the finite rate with an integral. By \cref{eq:credit-rate},
\[
 \beta_N=1-\sum_{j=0}^NP_j=\prod_{j=0}^N\left(1-\frac{u_{j+1}-u_j}{ph_j+u_{j+1}}\right)=\prod_{j=0}^N\frac{ph_j+u_j}{ph_j+u_{j+1}},
\]
and therefore
\begin{equation}\label{eq:rate-sum}
 -\log\beta_N=\sum_{j=0}^N
       \int_{u_j}^{u_{j+1}}\frac{dy}{p h_j+y}.
\end{equation}
Consider the first \(N\) intervals. For \(y\in[u_j,u_{j+1}]\) let \(s(y)\in[1,h]\) be the unique solution of \(y=\ell g(s)\). Since \(g\) is increasing on \([1,h]\), we have \(h_j\le s(y)\le h_{j+1}=h_j+(h-1)/N\).
Replacing \(h_j\) by \(s(y)\) in \cref{eq:rate-sum} decreases the integrand by
\[
 \frac1{ph_j+y}-\frac1{ps(y)+y}=\frac{p(s(y)-h_j)}{(ph_j+y)(ps(y)+y)}\in\left[0,\frac{h-1}{pN}\right].
\]
These intervals have total length \(u_N\le1\), so the sum decreases by at most \((h-1)/(pN)\le2/(pN)\). We compute the new sum with \(y=\ell g(s)\), \(dy=\ell\log s\,ds\). Since \(\ell=p/c\), the first \(N\) intervals contribute
\[
 \int_1^h\frac{\ell\log s}{ps+\ell g(s)}\,ds=\int_1^h\frac{\log s}{cs+g(s)}\,ds=\int_0^z\frac{x}{c+w(x)}\,dx=I(z),
\]
where we substituted \(s=e^x\) and used \(g(s)/s=\log s-1+1/s=w(x)\). The last interval is unchanged and contributes
\[
 \log\frac{ph+1}{ph+\ell g(h)}=\log\frac{1+e^{-z}/p}{1+w(z)/c}.
\]
By \cref{eq:rate-law} the new sum is \(-\log\beta\). Hence \(0\le\log\beta-\log\beta_N\le2/(pN)\). As \(e^{-x}\) has derivative of magnitude at most one for \(x\ge0\), it follows that \(0\le\beta-\beta_N\le2/(pN)\), which is the first part of
\cref{eq:rate-limit}. The bounds on \(\mu\) follow by letting \(N\to\infty\) in \cref{lem:mark-balance}.

For the limit, \cref{eq:rate-law} gives
\[
 -p\log\beta=pI(z)+p\log\left(1+\frac{e^{-z}}p\right)-p\log\left(1+\frac{w(z)}c\right).
\]
Since \(0\le w(x)\le1/e\) on \([0,1]\), the first term converges uniformly to \(z^2/2\). By \(0\le b-\log(1+b)\le b^2/2\) for \(b\ge0\), the other two terms converge uniformly to \(e^{-z}\) and \(-w(z)\). Thus
\[
 -p\log\beta\ \longrightarrow\ \frac{z^2}2+e^{-z}-w(z)=v(z).
\]
Finally \(0\le-\log(1-\mu)-\mu\le\mu^2/(1-\mu)\), and \(\mu\le1/c\) gives \(p\mu^2/(1-\mu)\le1/c\). Hence \(p\mu\) has the same limit as \(-p\log\beta\).
\end{proof}

The five parameters in \cref{eq:Tp} can be reduced to a search over \(M\) and \(h\). For \(z>0\) define
\begin{equation}\label{eq:FU}
 F_{z,y}(s)=\frac{z b(s)-y}{a(s)},\qquad
 U_{z,l,d}(y)=\max_{l\le s\le d}F_{z,y}(s),
\end{equation}
and
\begin{equation}\label{eq:J-function}
 J(s)=\begin{cases}
 e^{-s}-p(1-s)/c & s\le s_0,\\
 \dfrac{1+pKs_0}{1+pK}e^{-s} &s\ge s_0 .
 \end{cases}
\end{equation}

The derivative of \(F_{z,y}(s)\) has the sign of \(zJ(s)-y\), so the maximizing lengths solve a monotone equation.

\begin{lemma}[Optimal lengths]\label[lemma]{lem:lengths}
The maximum in \cref{eq:Tp} is attained with \(K=K_p\). For this \(K\) the following statements hold.
\begin{enumerate}[label=(\roman*)]
\item The maximum of \(\mathcal R_p\) is the unique zero of the continuous strictly decreasing function
\begin{equation}\label{eq:hybrid-root}
 H(y)=\max_{M,h}\left\{
 \frac{M\beta}{c}+U_{1,0,2/c}(y)
         +M U_{\beta,L(h),\min\{1/c,1-M\mu\}}(y)\right\},
\end{equation}
where the maximum is over the pairs with a nonempty interval for \(q\).
\item The function \(J\) is strictly decreasing. The maximum \(U_{z,l,d}(y)\) is attained at \(s=l\) if \(y\ge z J(l)\), at \(s=d\) if
\(y\le z J(d)\), and at the unique solution of \(J(s)=y/z\) otherwise.
\item The maximum of \(b\) on \([0,2/c]\) is attained at
\begin{equation}\label{eq:single-root}
 Q_*=\min\left\{\frac2c,\ s_0+
   \frac{1}{pK}\log\frac{1+pK}{1+pKs_0}\right\}.
\end{equation}
\end{enumerate}
Hence \(1/T_p\) is the larger of \(b(Q_*)\) and the zero of \(H\).
\end{lemma}
\begin{proof}
For the choice of \(K\), fix the value \(a_*=a(s)\) at the end of an interval, and write \(T_K\) for the function \(T\) in \cref{eq:T-map}.
Separating variables in \(a'=-cT_K(a)\) gives
\[
 s=\int_{a_*}^1\frac{dx}{cT_K(x)},\qquad
 b(s)=\frac1c\int_{a_*}^1
 \exp\left(-\int_{a_*}^x\frac{dz}{cT_K(z)}\right)dx .
\]
The second identity substitutes \(x=a(v)\) in the integral for \(b(s)\) in \cref{eq:tail-integrals}, where the time from
\(v\) to \(s\) is the inner integral.
The function \(T_K(x)\) is nondecreasing in \(K\) for each \(x\). A larger \(K\) therefore reaches the same final coefficient \(a_*\) in no more time and gives at least as large a value of
\(b\). We apply this to the two lengths separately. The shorter second interval still has length at least \(L(h)\), since
\(a(L(h))=1/h\) for every permitted \(K\). The replacement keeps the denominator in \cref{eq:hybrid} and can only increase its
numerator. The same argument applies to the single interval, so \(K=K_p\) is optimal.

\emph{Part (i).} For a candidate fraction \(y\), subtract \(y\) times the denominator in \cref{eq:hybrid} from its
numerator. The two lengths then occur in separate terms, and maximizing over them gives the expression in \cref{eq:hybrid-root}.
Each denominator in \cref{eq:hybrid} is at least \(M+1\).
Consequently \(H\) decreases strictly, and it is continuous since
the denominators are bounded above on the compact domain. At the
optimal fraction \(y\), every numerator minus \(y\) times its
denominator is nonpositive and at least one is zero.

\emph{Part (ii).} Since \(a'=-cT_K(a)\),
\[
 F'_{z,y}(s)=\frac{zb'(s)a(s)+(zb(s)-y)cT_K(a(s))}{a(s)^2}
 =\frac{cT_K(a(s))}{a(s)^2}\left(z\Bigl(b(s)+\frac{a(s)b'(s)}{cT_K(a(s))}\Bigr)-y\right).
\]
We show that \(b+ab'/(cT_K(a))\) equals the function \(J\) in \cref{eq:J-function}, so that \(F'_{z,y}(s)\) has the sign of
\(zJ(s)-y\).
For \(s\le s_0\) we have \(b(s)=se^{-s}\), \(a(s)=ce^{-s}-p\), and \(cT_K(a)=ce^{-s}\), and hence
\[
 J(s)=se^{-s}+\frac{(ce^{-s}-p)(1-s)e^{-s}}{ce^{-s}}
     =se^{-s}+(1-s)e^{-s}-\frac{p(1-s)}c=e^{-s}-\frac{p(1-s)}c .
\]
For \(s\ge s_0\) we have \(cT_K(a)=(1+pK)a\), so the function is \(b+b'/(1+pK)\). Here
\(b(s)=e^{-s}(s_0+1/(pK))-e^{pKs_0}e^{-(1+pK)s}/(pK)\). The term proportional to \(e^{-(1+pK)s}\) cancels, and the other term is
multiplied by \(1-1/(1+pK)=pK/(1+pK)\). This gives the second branch of \cref{eq:J-function}, and the two branches agree at \(s_0\).

On the first branch \(J'(s)=-e^{-s}+p/c<0\), since \(e^{-s_0}=(p+1/K)/c>p/c\). The second branch is strictly decreasing as well. The
function \(F_{z,y}\) therefore increases while \(J(s)>y/z\) and decreases afterwards, which proves the claim.

\emph{Part (iii).} The derivative of \(b\) on \([0,s_0]\) is \((1-s)e^{-s}>0\), since \(s_0\le1/p<1\). For
\(s\ge s_0\), multiplying \(b'(s)\) by \(pK e^s\) gives \((1+pK)e^{-pK(s-s_0)}-1-pKs_0\). This is decreasing and vanishes at the second
expression in \cref{eq:single-root}, which proves the claim.
\end{proof}

An upper bound on \(I(z)\) in \cref{eq:rate-law} gives a lower
bound on \(\beta\). This lower bound determines a feasible number of seeds and an explicit factor.
Let \(K=K_p\), \(1<h\le e\), \(z=\log h\), and \(q=L(h)\), and define
\[
 \begin{aligned}
 m_1&=\frac{z^3}3-\frac{z^2}2+1-\frac{1+z}h,\\
 m_2&=\frac{z^4}4-\frac{2z^3}3+\frac{z^2}2+
        2\left(1-\frac{1+z+z^2}h\right)+\frac14\left(1-\frac{1+2z}{h^2}\right),\\
 I^+&=\frac{z^2}{2c}-\frac{m_1^2}{c(c m_1+m_2)},\qquad
 \beta_0=\max\left\{\frac pc,\,
   \frac{1+w(z)/c}{1+1/(ph)}e^{-I^+}\right\},\\
 M_0&=\min\left\{2p,\left\lfloor\frac{1-q}{1-\beta_0}\right\rfloor\right\}.
 \end{aligned}
\]
For \(0\le Q\le2/c\), let
\begin{equation}\label{eq:elementary-NS}
 \mathcal T_p(h,Q)=
 \frac{1/a(Q)+M_0 h}
 {M_0\beta_0(1/c+hqe^{-q})+b(Q)/a(Q)} .
\end{equation}

This expression bounds \(T_p\) for every choice of \(h\) and \(Q\), so it suffices to evaluate it for one good choice.

\begin{lemma}[An explicit nonmonotone factor]\label[lemma]{lem:elementary-ns}
For \(p\ge2\), \(1<h\le e\), and \(0\le Q\le2/c\), we have \(T_p\le\mathcal T_p(h,Q)\).
\end{lemma}
\begin{proof}
We first bound \(I(z)\). Integration by parts shows that \(m_j=\int_0^zxw(x)^j\,dx\) for \(j=1,2\), where \(e^{-z}=1/h\). The Cauchy--Schwarz inequality for the measure \(xw(x)\,dx\) on \([0,z]\) gives
\[
 m_1^2\le\int_0^zxw(x)(c+w(x))\,dx\int_0^z\frac{xw(x)}{c+w(x)}\,dx=(cm_1+m_2)\int_0^z\frac{xw(x)}{c+w(x)}\,dx .
\]
Since \(\frac x{c+w}=\frac1c\bigl(x-\frac{xw}{c+w}\bigr)\), it follows that
\[
 I(z)=\frac{z^2}{2c}-\frac1c\int_0^z\frac{xw(x)}{c+w(x)}\,dx\le I^+ .
\]
By \cref{eq:rate-law} and \(\mu\le1/c\) from \cref{eq:rate-limit}, we obtain \(p/c\le\beta_0\le\beta<1\).

We next check that \((q,Q,K,M_0,h)\) is feasible in \cref{eq:Tp}. We have \(q=-\log(1-x)\) with \(x=(1-1/h)/c\). Since \(1-1/h\le1-1/e<c/(c+1)\), this gives \(q\le x/(1-x)<1/c\). Hence \((1-q)/(1-\beta_0)\ge c(1-1/c)=p\), and \(p\le M_0\le2p\).
By the choice of \(M_0\), \(M_0\mu\le M_0(1-\beta_0)\le1-q\), so \(q\le\min\{1/c,1-M_0\mu\}\).

It remains to evaluate \cref{eq:hybrid}. As \(q=L(h)\le s_0\), the first branches in \cref{eq:tail-weights,eq:tail-integrals} give \(a(q)=1/h\) and \(b(q)=qe^{-q}\). The numerator of \(\mathcal R_p\) is nondecreasing in \(\beta\). Replacing \(\beta\) by \(\beta_0\) therefore gives
\[
 \mathcal R_p(q,Q,K,M_0,h)\ge\frac{M_0\beta_0/c+b(Q)/a(Q)+M_0\beta_0hqe^{-q}}{1/a(Q)+M_0h}=\frac1{\mathcal T_p(h,Q)},
\]
and \cref{eq:Tp} gives \(1/T_p\ge1/\mathcal T_p(h,Q)\).
\end{proof}

\begin{proof}[Proof of \cref{lem:ns-value-three}]
In both cases we take \(M=2p\) and \(q=L(h)\). The three other parameters of \cref{eq:Tp} are
\[
 \begin{array}{c|ccc}
 p&h&K&Q\\ \hline
 2&99/40&37827/10000&197/500\\
 3&38/15&17069/5000&577/2000
 \end{array}
\]
We use \(I^+\) from the proof of \cref{lem:elementary-ns}, which depends only on \(h\) and \(p\). With \(z=\log h\) put
\[
 \beta_-=\frac{1+w(z)/c}{1+1/(ph)}e^{-I^+}\le\beta .
\]
The numbers below are lower bounds in units of \(10^{-8}\). Adding one to each integer gives an upper bound in the same units.
\[
\setlength{\arraycolsep}{3pt}
 \begin{array}{c|rrrrrrrr}
 p&q&s_0&m_1&m_2&I^+&\beta_-&a(Q)&b(Q)\\ \hline
 2&22146146&28131949&6725588&1424434&12989851&80615324&10070179&24084133\\
 3&16406811&19451700&7404037&1639733&10361988&86132428&10184263&19099406
 \end{array}
\]
The table uses the following rational bounds. For \(v>1\), put \(u=(v-1)/(v+1)\). Integrating the geometric series gives
\[
 0<\log v-2\sum_{j=0}^{24}\frac{u^{2j+1}}{2j+1}
 \le\frac{2u^{51}}{51(1-u^2)} .
\]
We use this with \(v\) equal to \(h\), \(c/(p+1/h)\), \(c/(p+1/K)\), and \(K\), which give \(z\), \(q\), \(s_0\), and \(\log K\). In \(m_1\) and \(m_2\) we replace positive powers of \(z\) with positive coefficients by their lower bounds and those with negative coefficients by their upper bounds to get the lower endpoints, and reverse the choices for the upper endpoints. In \(I^+\) we use the lower numerator and the upper denominator of the subtracted term for an upper bound. For \(e^{-x}\), \(x\ge0\), the Taylor polynomials of degrees \(15\) and \(16\) give lower and upper bounds. In \cref{eq:tail-weights} we have \(q<s_0<Q\). Using the second branch for \(a(Q),b(Q)\) gives the last two columns. All substitutions use the rational bounds before truncation.

We next check that the parameters are feasible in \cref{eq:Tp}. In both rows \(e<K\). The number \(K\log K-K+1\) is below \(2.24995<9/4\) at \(p=2\) and below \(1.77776<16/9\) at \(p=3\). These limits are the values \((c/p)^2\) of this function at \(K_p\), so \(K<K_p\). In both rows \(1<h<e\), \(Q<2/c\), and \(q<\min\{1/c,1-2p(1-\beta_-)\}\). Hence \(q<1-M\mu\).

It remains to evaluate \cref{eq:hybrid}. As \(q<s_0\), the first branches in \cref{eq:tail-weights} give \(a(q)=1/h\) and \(b(q)=qe^{-q}\) with \(e^{-q}=(p+1/h)/c\), so \(b(q)/a(q)=q(ph+1)/c\). We multiply the numerator and the denominator of \cref{eq:hybrid} by \(a(Q)\) and replace \(\beta\) by the smaller number \(\beta_-\). With \(M=2p\) this gives \(\mathcal R_p\ge X/Y\), where
\[
 X=b(Q)+2p\beta_-a(Q)\frac{1+(ph+1)q}{c},
 \qquad Y=1+2ph\,a(Q).
\]
The table then gives, with the lower endpoints in \(X\) and the upper endpoint in \(Y\),
\[
 \frac{199}{49}X-Y>\frac5{10^6}\quad(p=2),\qquad
 \frac{10027}{2000}X-Y>\frac2{10^6}\quad(p=3).
\]
Since \(T_p\le Y/X\), these inequalities prove both claims.
\end{proof}

We now show that \(T_p\) is below \(p+2\) for every \(p\ge4\), and we determine the limit of \(T_p-p\). Both statements use the difference between the denominator of \cref{eq:hybrid} and \(c\) times its numerator. Let
\[
 D_0(s)=\int_0^s(1-a(t))e^{t-s}\,dt .
\]

The function \(D_0\) measures the loss of an interval relative to \(1-a(s)\).

\begin{lemma}[The excess over \texorpdfstring{\(p+1\)}{p+1}]\label[lemma]{lem:mark-diff}
Every \(s\ge0\) satisfies
\begin{equation}\label{eq:D0}
 cb(s)=1-a(s)-D_0(s).
\end{equation}
If \(R\) and \(F\) denote the numerator and denominator of \cref{eq:hybrid}, then
\begin{equation}\label{eq:mark-diff}
 F-cR=1+\frac{D_0(Q)}{a(Q)}
         +\frac{M}{a(q)}\bigl(\mu+\beta D_0(q)\bigr).
\end{equation}
\end{lemma}
\begin{proof}
By \cref{eq:tail-integrals}, \(b(s)=\int_0^sT(a(t))e^{t-s}\,dt\) and \(cT(a)=-a'=(1-a)'\). Since \(a(0)=1\), integration by parts gives
\[
 cb(s)=\int_0^s(1-a)'(t)e^{t-s}\,dt=1-a(s)-\int_0^s(1-a(t))e^{t-s}\,dt ,
\]
which is \cref{eq:D0}. We insert it for \(b(Q)\) and \(b(q)\) in \(R\) and obtain
\begin{align*}
 cR&=M\beta+\frac{1-a(Q)-D_0(Q)}{a(Q)}+M\beta\,\frac{1-a(q)-D_0(q)}{a(q)}\\
   &=\frac1{a(Q)}-1-\frac{D_0(Q)}{a(Q)}+\frac{M\beta}{a(q)}-\frac{M\beta D_0(q)}{a(q)} .
\end{align*}
Subtracting this from \(F=1/a(Q)+M/a(q)\) and using \(1-\beta=\mu\) gives \cref{eq:mark-diff}.
\end{proof}

For \(p\ge4\) we use one explicit choice of the parameters. Write \(r_0=1/e\), \(u=1-r_0\), and \(t=1/c\le1/5\), and let
\begin{equation}\label{eq:ns-uniform-choice}
 h=e,\qquad M=2p,\qquad K=e+\frac2p,\qquad
 q=L(e),\qquad Q=L(K)+\frac1{1+pK}.
\end{equation}

These parameters are feasible, and the three terms in \cref{eq:mark-diff} are small.

\begin{lemma}[Estimates for one choice of the parameters]\label[lemma]{lem:ns-three}
Let \(p\ge4\). The parameters in \cref{eq:ns-uniform-choice} are feasible in \cref{eq:Tp}, and
\begin{equation}\label{eq:ns-three}
 \frac\mu t\le\frac12+\frac{183}{1000}t,\qquad
 \frac{D_0(q)}t\le\frac15+\frac t{20},\qquad
 \frac{D_0(Q)}t\le\frac{13}{25}.
\end{equation}
\end{lemma}
\begin{proof}
We use \(2718/1000<e<27185/10000\), which follows by summing \(1/j!\) through \(j=7\) and bounding the remaining
terms by a geometric series. In particular \(r_0<368/1000\) and \(u<6322/10000<633/1000\).

We first bound the offer rate. In \cref{eq:rate-law} we have \(z=1\), \(w(1)=r_0\), and
\[
 I(1)=t\int_0^1\frac{x}{1+tw(x)}\,dx=\frac t2-t^2\int_0^1\frac{xw(x)}{1+tw(x)}\,dx .
\]
Since \(0\le w\le r_0\) and \(\int_0^1xw(x)\,dx=5/6-2r_0\), the last integral lies between \((5/6-2r_0)/(1+r_0/5)>9/100\) and \(5/6-2r_0<1/10\). Hence
\[
 \frac t2-\frac{t^2}{10}\le I(1)\le\frac t2-\frac9{100}t^2 .
\]
Let \(E=1-e^{-I(1)}\). From \(E\ge I(1)-I(1)^2/2\) and \(I(1)\le t/2\) we get \(E\ge\frac t2-\frac{t^2}{10}-\frac{t^2}8\ge\frac9{20}t\), because \(t\le1/5\). For an upper bound, the polynomial \(x-x^2/2+x^3/6\) is increasing and bounds \(1-e^{-x}\) from above. At
\(x=t/2-9t^2/100\) we have \(\frac{241}{500}t\le x\le\frac t2\), so
\[
 E\le\frac t2-\left(\frac9{100}+\frac12\Bigl(\frac{241}{500}\Bigr)^2\right)t^2+\frac{t^3}{48}
 \le\frac t2-\frac{201}{1000}t^2 ,
\]
where \(t^3/48\le t^2/240\). In \cref{eq:rate-law}, \(1-\frac{1+r_0t}{1+r_0/p}=\frac{r_0(1-pt)}{p+r_0}\). As \(1-pt=t\) and \(p+r_0=c-u=(1-ut)/t\), this equals \(r_0t^2/(1-ut)\), and
\[
 \mu=1-\frac{1+r_0t}{1+r_0/p}(1-E)=E+\frac{r_0t^2}{1-ut}(1-E).
\]
The factor of \(t^2\) in the last term is at most \(\frac{368}{1000}\cdot\frac{1-9t/20}{1-633t/1000}\). This is increasing in \(t\) and at most \(384/1000\) at \(t=1/5\). Adding the two bounds proves the first estimate in \cref{eq:ns-three}.

We next check the constraints in \cref{eq:Tp}. Since \(g(e)=g'(e)=1\) and \(g''(x)=1/x\le1/e\) for \(x\ge e\), we have
\[
 g(K)\le1+\frac2p+\frac{2}{ep^2}<\left(1+\frac1p\right)^2=\left(\frac cp\right)^2=g(K_p),
\]
so \(e\le K<K_p\). Next, \(s_0=L(K)=-\log(1-x)\) with \(x=(1-1/K)/c\), and \(-\log(1-x)\le x/(1-x)\) gives \(s_0\le(1-1/K)/(p+1/K)\le1/p\). With \(1/(1+pK)<1/(2p)\) we obtain \(Q\le3/(2p)\le2/c\). For \(q\), the first estimate and \(2p\mu=2(1-t)\mu/t\) give
\[
 1-2p\mu\ge1-(1-t)\left(1+\frac{366}{1000}t\right)=\frac{634t+366t^2}{1000},
\]
and
\[
 q=-\log(1-ut)\le ut+\frac{u^2t^2}{2(1-ut)}<\frac{633t+230t^2}{1000}.
\]
Hence \(L(e)=q\le\min\{1/c,1-2p\mu\}\), and all constraints in \cref{eq:Tp} hold.

To estimate \(D_0\) on the first branch, write for \(0\le d<1\)
\begin{equation}\label{eq:short-D}
 \mathcal D(d)=d+\frac{1-dt}{t}\log(1-dt)
  =\sum_{k\ge2}\frac{d^k t^{k-1}}{k(k-1)} .
\end{equation}
Let \(s\le s_0\) and \(e^{-s}=1-dt\). By \cref{eq:tail-weights}, \(1-a(y)=c(1-e^{-y})\) for \(y\le s\), and
\[
 D_0(s)=c\int_0^s(1-e^{-y})e^{y-s}\,dy=c\bigl(1-e^{-s}-se^{-s}\bigr)=\mathcal D(d).
\]
Since \(k(k-1)\ge6\) for \(k\ge3\), the series gives
\begin{equation}\label{eq:short-D-bound}
 \frac{d^2}2\le\frac{\mathcal D(d)}t\le\frac{d^2}2+\frac{d^3 t}{6(1-dt)} .
\end{equation}
For \(s=q\) we have \(d=u<6322/10000\), and \(t\le1/5\) yields the second estimate in \cref{eq:ns-three}.

For the third estimate we express \(D_0(Q)\) as a function of \(v_0=1/K\). For \(0<v<1\) let
\[
 d=1-v,\qquad A=1-dt,\qquad w_0=\frac{vt}A,
\]
and define
\begin{equation}\label{eq:long-D}
 D(v)=1-e^{-w_0}+\mathcal D(d) e^{-w_0}
     -v w_0\frac{e^{-w_0}-r_0}{1-w_0}.
\end{equation}
We claim that \(D_0(Q)=D(v_0)\). Let \(v=v_0\). Then \(e^{-s_0}=A\), and \(t(p+v)=1-t+tv=A\) gives \(1/(1+pK)=v/(v+p)=w_0\), so \(Q=s_0+w_0\). The second branch of \cref{eq:tail-weights} gives \(a(Q)=r_0v\). From
\(b(s)=e^{-s}(s_0+\frac1{pK})-\frac1{pK}e^{pKs_0-(1+pK)s}\) on this branch,
\[
 cb(Q)=cA\left(s_0+\frac v p\right)e^{-w_0}-cA\,\frac vp\,r_0 .
\]
Here \(cAs_0=-\frac{1-dt}t\log(1-dt)=d-\mathcal D(d)\). Moreover \(1-w_0=(A-vt)/A=(1-t)/A\) and \(p=(1-t)/t\) give \(cAv/p=v/(1-w_0)\). Therefore
\[
 cb(Q)=\left(d-\mathcal D(d)+\frac{v}{1-w_0}\right)e^{-w_0}
                      -\frac{r_0v}{1-w_0}.
\]
We insert this and \(a(Q)=r_0v\) into \cref{eq:D0}. Since \(d+\frac v{1-w_0}=1+\frac{vw_0}{1-w_0}\) and \(\frac{r_0v}{1-w_0}-r_0v=\frac{r_0vw_0}{1-w_0}\), the result is \cref{eq:long-D}.

The function \(D\) is decreasing. To prove this, we compute \(dw_0/dv=w_0(1-w_0)/v\) and \(\frac{d}{dv}\mathcal D(1-v)=\log A\). Since \(A/t=v/w_0\), we also have
\[
 \mathcal D(d)\frac{dw_0}{dv}=\left(d+\frac v{w_0}\log A\right)\frac{w_0(1-w_0)}v=\frac{dw_0(1-w_0)}v+(1-w_0)\log A .
\]
The first two terms of \cref{eq:long-D} therefore have derivative \(e^{-w_0}\bigl(w_0(1-w_0)+w_0\log A\bigr)\), where we used \((1-d)/v=1\). The last term, without its sign, has derivative
\[
 \frac{2w_0(e^{-w_0}-r_0)}{1-w_0}-w_0^2e^{-w_0}.
\]
Subtracting gives
\[
 D'(v)=w_0 e^{-w_0}
 \left(1+\log A-2\,\frac{1-e^{-(1-w_0)}}{1-w_0}\right)<0 .
\]
The sign follows from \(\log A\le0\) and \(1-e^{-x}\ge x(1-r_0)>x/2\) for \(0<x\le1\), which holds by concavity.

Since \(K\le e+1/2\), we have \(v_0>31/100\), and hence \(D_0(Q)\le D(31/100)\). We put \(v=31/100\) and \(d=69/100\). Then \(A\ge431/500\) and \(w_0<3/40\). On this range
\[
 1-e^{-w_0}\le w_0\left(1-\frac{12w_0}{25}\right),\quad
 e^{-w_0}\le1-\frac{24w_0}{25},\quad
 \frac{e^{-w_0}-r_0}{1-w_0}\ge\frac{79}{125}-\frac{2w_0}{5}.
\]
The first two bounds follow from the cubic and quadratic Taylor bounds. The third uses \(e^{-w_0}\ge1-w_0\) and
\(r_0/(1-w_0)=r_0+r_0w_0/(1-w_0)\le\frac{368}{1000}+\frac{2w_0}5\). With these three bounds, \cref{eq:long-D} becomes
\[
 D(v)\le w_0\left(1-\frac{79v}{125}\right)+\mathcal D(d)-\frac{24}{25}w_0\mathcal D(d)-w_0^2\left(\frac{12}{25}-\frac{2v}5\right).
\]
We divide by \(t\) and use \(w_0/t=v/A=v+vdt/A\), \cref{eq:short-D-bound}, and \(w_0^2/t\ge v^2t/A\). This yields
\[
 \frac{D(v)}{t}
 \le v\left(1-\frac{79v}{125}\right)+\frac{d^2}2
 +\frac{t}{A}\left(vd\Bigl(1-\frac{79v}{125}\Bigr)+\frac{d^3}6
       -v^2\Bigl(\frac{12}{25}-\frac{2v}5\Bigr)-\frac{12vd^2}{25}\right).
\]
The first two terms sum to less than \(488/1000\), the parenthesis is below
\(122/1000\), and \(t/A\le100/431\). The total is below \(13/25\).
\end{proof}

\begin{proof}[Proof of \cref{lem:nscap}]
\emph{Part (i).} We use the parameters of \cref{lem:ns-three} and prove a lower bound on \(p+2-F/R\). For these parameters \(a(q)=r_0\) and \(a(Q)=r_0/K\), so \(F=(K+2p)/r_0\). By \cref{eq:mark-diff},
\[
 F-cR=1+\frac{KD_0(Q)}{r_0}+\frac{2p}{r_0}\bigl(\mu+\beta D_0(q)\bigr).
\]
We multiply \(F/(p+2)-(F-cR)\) by \(r_0/(2pt)\). From \(2pt=2(1-t)\), \(t(p+2)=1+t\), and \(1/p=t/(1-t)\) we obtain
\begin{equation}\label{eq:ns-difference}
 \frac{r_0}{2pt}\left(\frac F{p+2}-(F-cR)\right)
 =\frac1{1+t}-\frac{\mu+\beta D_0(q)}t-
 \frac{r_0+K(D_0(Q)-t/(1+t))}{2(1-t)} .
\end{equation}
The function \(\mu+(1-\mu)D\) is nondecreasing in both arguments on the unit square. By \cref{eq:ns-three},
\[
 \frac{\mu+\beta D_0(q)}t\le\frac12+\frac{183t}{1000}+\left(1-\frac t2\right)\left(\frac15+\frac t{20}\right)\le\frac7{10}+\frac{133t}{1000}.
\]
In the last term of \cref{eq:ns-difference}, \(D_0(Q)-\frac t{1+t}\le\frac{13t}{25}-\frac t{1+t}<0\). We can therefore bound the term from above with \(r_0<368/1000\) and \(K>\frac{27}{10}+\frac{2t}{1-t}\). Multiplying the resulting lower bound on \cref{eq:ns-difference}
by \(1000(1-t)^2(1+t)\) gives
\begin{align*}
 &1000(1-t)^2-(1-t)^2(1+t)(700+133t)-184(1-t^2)\\
 &\qquad-t(27-7t)(26t-24)=P(t).
\end{align*}
On \([0,1/5]\) the derivative satisfies \(P'(t)\le-785+2294/5<0\), and \(P(1/5)=992/625>0\), so \(P(t)>0\). The left side of \cref{eq:ns-difference} also equals
\[
 \frac{r_0cR}{2pt(p+2)}\left(p+2-\frac FR\right).
\]
Since \(F-cR>0\) by \cref{eq:mark-diff}, \(cR<F=(K+2p)/r_0\). With \(K<4\) and \(t(p+2)=1+t\) we conclude that
\[
 p+2-\frac F R
 >\frac{2p}{K+2p}\cdot\frac{P(t)}{1000(1-t)^2}
 >\frac{p}{p+2}\cdot\frac{P(t)}{1000(1-t)^2}=\frac{P(t)}{1000(1-t^2)} .
\]
The last equality uses \(p/(p+2)=(1-t)/(1+t)\). By \cref{eq:Tp}, \(T_p\le F/R\).

\emph{Part (ii).} We first find the limits of the functions \(a\) and \(D_0\). By \cref{lem:lengths} we may take \(K=K_p\). This value converges to \(e\), since \(g(K_p)=(c/p)^2\to1=g(e)\) and
\(g\) is strictly increasing above one. Hence
\(c s_0=-c\log(1-(1-1/K_p)/c)\to u\). We scale a length as \(s=x/c\). The first branch of
\cref{eq:tail-weights} is \(a(x/c)=1-c(1-e^{-x/c})\), and the second decays at rate \((1+pK_p)/c\to e\) in \(x\). Therefore
\begin{equation}\label{eq:limit-a}
 a(x/c)\longrightarrow
 a_\infty(x)=\begin{cases}
 1-x &0\le x\le u,\\
 e^{-1}\exp(-e(x-u)) &u\le x\le2 .
 \end{cases}
\end{equation}
The convergence is uniform on \([0,2]\), because each expression
converges uniformly on its own branch, the slopes in \(x\) are bounded, and the two limits agree at \(u\).
In particular \(a(x/c)\) stays bounded away from zero. Substituting \(t=y/c\) in the definition of \(D_0\) gives
\begin{equation}\label{eq:limit-D}
 cD_0(x/c)\ \longrightarrow\ \int_0^x(1-a_\infty(y))\,dy
\end{equation}
uniformly on \([0,2]\).

The term \(b(Q)\) in \cref{eq:Tp} does not matter in the limit. By \cref{eq:D0}, \(cb(Q)\le1-a(Q)\), which stays bounded away from one, so \(1/b(Q)-p\to\infty\).

Consider any sequence of feasible choices for two intervals, and take a subsequence on which
\(\log h\to z\), \(cq\to x\), and \(M/c\to m_0\). The constraint \(q\ge L(h)\) and \(cL(h)\to1-e^{-z}\) give \(x\ge1-e^{-z}\). From \(q\le1/c\) we get \(x\le1\). Finally \(M\ge p\) and \(M\mu\le1\) with \(p\mu\to v(z)\) from \cref{eq:rate-limit} give \(1\le m_0\le1/v(z)\).

We evaluate \cref{eq:mark-diff} along this subsequence. By \cref{eq:limit-D}, the terms for \(Q\) are \(1+O(1/c)\), and
\[
 F-cR\longrightarrow1+\frac{m_0v(z)+m_0\int_0^x(1-a_\infty(y))\,dy}{a_\infty(x)} .
\]
Moreover \(F/c\to m_0/a_\infty(x)\), because \(1/a(Q)\) is bounded. As \(F-cR\) is bounded, \(R\) has the same limit as \(F/c\). Writing \(F/R=c+(F-cR)/R\), we obtain
\[
 \frac FR-p=1+\frac{F-cR}{R}
 \ \longrightarrow\
 1+\frac{a_\infty(x)}{m_0}+v(z)
                +\int_0^x(1-a_\infty(y))\,dy .
\]

For given \(x\) and \(z\) this limit is smallest at \(m_0=1/v(z)\), and this value is attained. We set \(h=e^z\),
\(q=\max\{x/c,L(h)\}\), \(Q=0\), and
\(M=\min\{2p,\lfloor(1-q)/\mu\rfloor\}\).
Then \(M\ge p\) because \(q,\mu\le1/c\), and \(M/c\to1/v(z)\)
because \(v(z)\ge1/2\). Hence \(\lim(T_p-p)\) is the minimum of
\[
 1+(1+a_\infty(x))v(z)+\int_0^x(1-a_\infty(y))\,dy
\]
over \(0\le z\le1\) and \(1-e^{-z}\le x\le1\). For fixed \(x\) we take the largest allowed \(z\), since \(v'(z)=z-1\le0\). If \(x\le u\), this gives \(x=1-e^{-z}\), so \(a_\infty(x)=e^{-z}\), the integral is \(x^2/2\),
and the expression becomes \(B(z)\). If \(x\ge u\), then
\(z=1\) and \(v(1)=1/2\). The derivative in \(x\) is then
\(1-(1+e/2)a_\infty(x)>0\) because \(a_\infty(x)\le1/e\).
The minimum therefore occurs at some \(x\le u\) and equals \(\min_{0\le z\le1}B(z)\).
Finally \(B(1)=2-(e-1)/(2e^2)<2\).
\end{proof}

\section{Proof of \texorpdfstring{\cref{lem:finite-exchange}}{the lemma} on finite parameters for exchanges with prices}\label{sec:precision-new}

Let \(\tau=\min\{1,\varepsilon\}\), \(\gamma=\tau/(10^6c^5)\), \(\nu=\gamma/(10^{24}c^6)\), \(\rho=\nu\), \(\eta=\gamma\), and
\(m=\lceil 5(r+20c^2)/\gamma\rceil\). We first bound the loss with exact random choices and uncapped filters, then describe the rounding of
the parameters, and finally account for the arithmetic, the storage cap, and the random draws. All losses are stated for the returned fraction, that is, for the expected value divided by \(W\).

\subsection{Slots, discounts, and lengths}

Replacing the limits of short slots by \(m\) slots costs at most \(\gamma\).

\begin{lemma}[Loss from finitely many slots]\label[lemma]{lem:finite-slots}
With these parameters, the error term in \cref{eq:tail-value,eq:whole-pass} is at most \(\gamma\). If \(a_m\) is replaced by \(a(q)\) in \cref{eq:credited-tail}, the total error is at most \(\gamma\).
\end{lemma}
\begin{proof}
The error \((r+20c^2)/m\) is at most \(\gamma/5\) by the choice of \(m\). For linear objectives the error is \((r+20p^2)/m\), which is smaller.

For the second claim we show that \(0\le V_i^*\le eW\). Let \(z_s\) be the initial scores in \cref{eq:credited-value}. They are at most the marginals at insertion, so \(\sum_{s\in S_i}z_s\le f(S_i)\). Since \(\ell u_j\le1\), we have \(\ell D_i\le\sum_{s\in S_i\setminus O}z_s\le f(S_i)\), and hence \(V_i^*\ge0\). Since \(h_j\le e\), we have \(\ell E_i\le(e-1)f(S_i)\), and hence \(V_i^*\le ef(S_i)\le eW\). The proof of \cref{lem:tail-value} shows that \(|a_m-a(q)|\le2c^2/m\). The replacement therefore costs at most
\[
 \frac{2ec^2}m\le\frac{2ec^2\gamma}{5(r+20c^2)}\le\frac{2e\gamma}{100}<\frac\gamma{10} .
\]
Together with \((r+20c^2)/m\le\gamma/5\) this is less than \(\gamma\).
\end{proof}

We next round the discounts and the lengths. This step applies to NS and includes the case \(q=1-M\mu\). Here \(\mu\) is the limiting rate in \cref{eq:rate-law}. We put
\[
 N=\lceil4/\nu\rceil,\qquad \xi=\nu/N
\]
and use \(N\) in \cref{eq:credit-rate}. By \cref{eq:rate-limit} the finite rate \(\mu_N\) satisfies \(0\le\mu_N-\mu\le2/(pN)\le\nu\).

The grid is defined as follows. We take \(K\) to be \(K_p\) rounded down to within \(\nu\). It remains above \(e\). Indeed \(g(K_p)-g(e)=(c/p)^2-1\ge2/p\) and \(g'\le\log4\) on \([e,4]\), so \(K_p-e\ge2/(p\log4)>\nu\). We enumerate the integers \(p\le M\le2p\), and grids for \(q\in[0,1/c]\) and \(Q\in[0,2/c]\) of mesh at most \(\nu\) that contain the endpoints. For \(h\) we use a grid of mesh at most \(\xi\) on \([1,\bar e]\), where \(\bar e\) is a rational number with \(e-\xi\le\bar e\le e\). We compute a rational number \(\overline L(h)\) with \(L(h)\le\overline L(h)\le L(h)+\nu\), and we use only grid points with \(q\ge\overline L(h)\).

At a grid point we replace each \(u_j\) with \(1\le j\le N\) by a rational upper bound with error at most \(2\xi\), and then take successive maxima so that the sequence is nondecreasing. We keep \(u_0=0\) and \(u_{N+1}=1\). A maximum of rounded values with smaller indices exceeds \(u_j\) by at most \(2\xi\), because the exact numbers are nondecreasing. For \(j\le N\) the rounded numbers stay below one, since \(u_j\le\ell=1-1/c\). We use the rounded discounts both for the scores and in \cref{eq:credit-rate}, with the same numbers \(h_j\) as before, and we write \(\widehat\mu\) for the resulting rate and \(\widehat\beta=1-\widehat\mu\).
The discounts still balance after the rounding, and the grid contains a point close to every feasible choice of the parameters.

\begin{lemma}[Rounded discounts]\label[lemma]{lem:finite-discounts}
\begin{enumerate}[label=(\roman*)]
\item \Cref{lem:mark-balance,lem:credited-tail} hold with the rounded discounts. In particular \(1/(pe+1)\le\widehat\mu\le1/c\).
\item For every feasible point \((q,Q,M,h)\) in \cref{eq:Tp} there is a grid point \((q',Q',M,h')\) with
\[
 |q-q'|\le2\nu,\qquad |Q-Q'|\le\nu,\qquad 0\le h-h'\le2\xi,\qquad |\widehat\mu(h')-\mu(h)|\le13\nu .
\]
It satisfies \(M\widehat\mu(h')+q'\le1+50000c\nu\).
\end{enumerate}
\end{lemma}
\begin{proof}
\emph{Part (i).} The proof of \cref{lem:mark-balance} uses only that the discounts are nondecreasing with \(u_0=0\) and \(u_{N+1}=1\), and that \(1\le h_j\le e\). The proof of \cref{lem:credited-tail} uses the discounts only through \(\delta_j=\ell^2g(h_j)\le\ell u_j\), which still holds because the discounts were rounded up.

\emph{Part (ii).} Let \(h'\) be the largest grid point that is at most \(h\). Since \(\bar e\ge e-\xi\), \(0\le h-h'\le2\xi\). We round \(Q\) to a nearest grid point. For \(q\) we take the smallest grid point \(q'\ge\max\{q,\overline L(h')\}\). The function \(L\) is increasing, so
\[
 \overline L(h')\le L(h')+\nu\le L(h)+\nu\le q+\nu .
\]
Such a grid point exists because \(1/c\) is a grid point and \(\overline L(h')\le1/c\). For the last inequality, with \(u=1-e^{-1}\),
\[
 L(e)=-\log\left(1-\frac uc\right)\le\frac u{c-u}<\frac6{7c},
\]
and \(\nu<\frac1{7c}\). As the mesh is at most \(\nu\), \(q\le q'\le q+2\nu\).

We next compare \(\widehat\mu(h')\) with \(\mu_N(h)\). Each number \(h_j\) changes by at most \(h-h'\le2\xi\). Since \(\ell g'\le1\) on \([1,e]\), the exact discounts change by at most \(2\xi\), and with the rounding by at most \(4\xi\). By \cref{eq:credit-rate},
\[
 1-\mu_N=\prod_{j=0}^N\left(1-\frac{u_{j+1}-u_j}{ph_j+u_{j+1}}\right).
\]
In each fraction the numerator changes by at most \(8\xi\) and the denominator by at most \((2p+4)\xi\). For numerators \(x,x'\in[0,1]\) and denominators \(y,y'\ge p\),
\[
 \left|\frac xy-\frac{x'}{y'}\right|
 \le\frac{|x-x'|}{y}+\frac{x'|y-y'|}{yy'}
 \le\frac{8\xi}p+\frac{(2p+4)\xi}{p^2}\le\frac{12\xi}p ,
\]
where the last step uses \(p\ge2\). Two products of \(N+1\) factors in \([0,1]\) differ by at most the sum of the differences of their factors. Hence
\[
 |\widehat\mu(h')-\mu_N(h)|\le\frac{12(N+1)\xi}p=\frac{12(N+1)\nu}{pN}\le12\nu .
\]
With \(|\mu_N(h)-\mu(h)|\le\nu\) this gives the bound \(13\nu\). Finally \(M\mu(h)+q\le1\) and \(M\le2p\), so \(M\widehat\mu(h')+q'\le1+26p\nu+2\nu\le1+50000c\nu\).
\end{proof}

The algorithm keeps a grid point only if \(M\widehat\mu+q\le1+50000c\nu\). For the actual run it reduces the rate slightly to
\begin{equation}\label{eq:finite-rate}
 \lambda=\min\{\widehat\mu,(1-q-\nu)/M\} .
\end{equation}
This rate replaces \(\mu\) in all phase lengths and offer probabilities, while the conditional distribution of the discount index remains \(P_j/\widehat\mu\).
With this rate the final phase is long enough, and the bounds on the seeds change by a small amount only.

\begin{lemma}[Seeds with the reduced rate]\label[lemma]{lem:finite-seeds}
For every grid point that is kept, the final nonsample phase has probability at least \(q\). In \cref{eq:ns-initial} with \(\beta\) replaced by \(\widehat\beta\), the right side decreases by at most \(\gamma J\). The inclusion bounds of \cref{lem:ns-initial} hold with \(\widehat\mu\) in place of \(\mu\).
\end{lemma}
\begin{proof}
By \cref{eq:finite-rate}, \(1-M\lambda\ge q+\nu\). The final nonsample phase therefore has probability at least
\[
 (1-\rho)(1-M\lambda)\ge(1-\nu)(q+\nu)=q+\nu\bigl(1-(q+\nu)\bigr)\ge q .
\]

We next show that
\begin{equation}\label{eq:finite-ratio}
 0\le1-\lambda/\widehat\mu\le200000c^2\nu<\gamma .
\end{equation}
If \(\lambda<\widehat\mu\), then \(M\lambda=1-q-\nu\), and since the grid point is kept,
\[
 M(\widehat\mu-\lambda)\le(1+50000c\nu-q)-(1-q-\nu)=50000c\nu+\nu .
\]
Moreover \(M\widehat\mu\ge p/(pe+1)\ge2/(2e+1)>1/4\). Dividing by \(M\widehat\mu\) gives at most \(4(50000c+1)\nu\le200000c^2\nu\), because \(c\ge3\). The last inequality in \cref{eq:finite-ratio} is the choice of \(\nu\).

We now repeat the proof of \cref{eq:mark-repeat} with the offer probability \(\lambda\). By \cref{eq:mark-decrease}, an offer still decreases the expected charge by at least \(y/\widehat\mu\), where \(y\) is the excess that remains if the offer is suppressed. In a later seed the labels in \([x,u_i^{\rm cut})\) receive an offer with probability \(\lambda\), so their expected contribution is at most \((1-\lambda/\widehat\mu)y\). The remaining labels have mass \(1-u_i^{\rm cut}+x\) and total offer mass \(\lambda(1-u_i^{\rm cut}+x)\), so their expected contribution is at most \((1-u_i^{\rm cut}+x)(1-\lambda/\widehat\mu)y\). For an optimal record \(o\) the excess is at most \(w_o\). By \cref{eq:finite-ratio}, each seed thus adds at most \(\gamma w_o\) to the charge of \(o\), and all records together add at most \(\gamma W\) per seed. This gives the loss \(\gamma J\).

The inclusion probabilities are at most \(\rho+\lambda\le\rho+\widehat\mu\).
\end{proof}

The rounding decreases the guaranteed fraction by less than \(\gamma\).

\begin{lemma}[Rounded parameters]\label[lemma]{lem:finite-choice}
Let \(\mathcal R_p\) be the fraction in \cref{eq:hybrid}. At the grid point of \cref{lem:finite-discounts}(ii), with \(\widehat\beta\) in place of \(\beta\) and the rounded \(K\), it is smaller than at the original point with \(K=K_p\) by less than \(\gamma\). The same holds for the fraction \(b(Q)\) of the single interval.
\end{lemma}
\begin{proof}
We first bound the changes of \(a(s)\) and \(b(s)\) for \(0\le s\le2/c\). Since \(T(x)\le Kx\le4x\), \cref{eq:tail-integrals} gives \(a(s)\ge e^{-4cs}\ge e^{-8}>1/3000\).

Changing \(K\) by at most \(\nu\) changes \(T(x)\) by at most \(\nu\) at each fixed \(x\in[0,1]\). The right side \(-cT(a)\) of the differential equation is nonincreasing in \(a\), so the difference of the two solutions grows at a rate of at most \(c\nu\), and \(a(s)\) changes by at most \(c\nu\) for \(s\le1\). Since \(T\) has slopes at most four, the integral for \(b\) in \cref{eq:tail-integrals} changes by at most \((4c+1)\nu\). Changing \(s\) by at most \(2\nu\) changes \(a(s)\) by at most \(2c\nu\) and \(b(s)\) by at most \(4\nu\), because \(|a'|=cT\le c\) and \(|b'|\le2\). Together
\[
 |\Delta a|\le4c\nu,\qquad |\Delta b|\le8c\nu,\qquad
 \left|\Delta\frac1a\right|\le3000^2\cdot4c\nu<4\cdot10^7c\nu .
\]

We insert these bounds in \cref{eq:hybrid}. Here \(M\le2p<2c\), the values of \(b\) and \(\beta\) lie in \([0,1]\), and \(\beta\) changes by at most \(13\nu\). The changes of the three terms of the numerator are at most
\[
 \frac{13M\nu}c\le26\nu,\qquad
 3000\cdot8c\nu+4\cdot10^7c\nu<5\cdot10^7c\nu,\qquad
 M\bigl(3000\cdot13\nu+5\cdot10^7c\nu\bigr)<2\cdot10^8c^2\nu .
\]
The denominator changes by at most \((M+1)\,4\cdot10^7c\nu<10^8c^2\nu\). Both changes are below \(10^{10}c^2\nu\). For the numerators \(R,R'\) and the denominators \(F,F'\ge1\) at the two points, \cref{eq:mark-diff} gives \(R\le F\), and
\[
 \left|\frac RF-\frac{R'}{F'}\right|\le\frac{|R-R'|}{F'}+\frac RF\cdot\frac{|F-F'|}{F'}\le2\cdot10^{10}c^2\nu<\gamma .
\]
For the single interval, \(b(Q)\) changes by at most \(8c\nu<\gamma\).
\end{proof}

The algorithm evaluates the fractions at the grid points that it keeps, and the fraction of the single interval, to within \(\gamma\). It uses the largest computed value. By \cref{lem:finite-choice} the best grid value is within \(\gamma\) of the optimum, and the two evaluation errors cost at most \(2\gamma\). The loss from the choice of the parameters is therefore at most \(3\gamma\).

For MS and L the only parameter is \(K\). We round \(K_p\) or \(K_p^{\rm L}\) down to within \(\nu\). The first bound in the preceding proof holds for \(s\le1\), so \(a(1)\) changes by at most \(c\nu\) for MS and by at most \(p\nu\) for L. The returned fraction \((1-a(1))/c\), or \((1-a(1))/p\) for L, loses at most \(\nu\).

These computations take polynomial time. The roots \(K_p\) and \(K_p^{\rm L}\) lie in \([2,4]\), where the derivative of \(K\log K-K+1\) is at least \(\log2\). An evaluation of this function with error below \(\frac{\nu\log2}8\) therefore decides on which side of the root a point lies, unless the point is within \(\nu/4\) of the root. Bisection thus finds the root to accuracy \(\nu\). The arguments of exponentials are reduced by halving and those of logarithms by powers of two. On the reduced ranges we use the Taylor series, and for the logarithm on \([1,2]\) the series in \((x-1)/(x+1)\), whose absolute value is at most \(1/3\). Geometric series bound the tails. The search stores only the current and the best parameters.

\subsection{Prices, storage, and random draws}

We next round the prices. Let \(\zeta\le\gamma/(m+pr+1)\) be a power of two. The algorithm rounds each multiplier \(h_s\) up to a multiple of \(\zeta\). It stores the score \(z_e\) of an inserted record rounded down to a multiple of \(\zeta f(\{e\})\), or zero if \(f(\{e\})=0\). All decisions, including those in a replay, use the rounded numbers.
The rounding errors of the prices add up to a loss of at most \(\gamma\) over the whole interval.

\begin{lemma}[Rounded prices]\label[lemma]{lem:finite-prices}
In every interval with prices, this rounding decreases the returned fraction by at most \(\gamma\).
\end{lemma}
\begin{proof}
By submodularity the score of an entering record \(e\) is at most \(f(\{e\})\le W\), so rounding decreases \(z_e\) by at most \(\zeta W\). We follow the proof of \cref{lem:price-step}. If \(e\in O\) enters, the term \(b_ig\) becomes \(b_iz_e\ge b_ig-\zeta W\), because \(b_i\le1\). If \(e\notin O\), the potential contains \(-C_{ii}z_e\), which can only increase. There are at most \(m\) insertions, so this costs at most \(m\zeta W\). A deletion of \(s\) is charged at least \(h_sz_s\) after rounding, so the payment for the credit \(B_{j(s),i}z_s=a_ih_sz_s\) is preserved.

In \cref{eq:price-charge} the rounded multipliers increase the charge by at most \(p\zeta\sum_sz_s\le p\zeta f(S)\le p\zeta W\). This term is multiplied by \(ut_i\), and \(u\sum_it_i\le1\). It therefore costs at most \(p\zeta W\) in total.

In the interval with initial credits, rounding the scores of the seed decreases the credit of each optimal record by at most \(B_{mm}^s\zeta W\le\zeta W\) and costs at most \(r\zeta W\). The three losses sum to at most \((m+p+r)\zeta W\le(m+pr+1)\zeta W\le\gamma W\).
\end{proof}

The rational coefficients in \cref{eq:price-discrete} are recomputed from the start whenever they are needed. With the product of the denominators of the parameters over the steps as common denominator, their bit length is linear in \(m\) times the bit length of the parameters. Since \(m\) is linear in \(r\) for fixed \(p\) and \(\gamma\), this length is \(\widetilde O(r\operatorname{poly}(p,1/\varepsilon))\). Only a constant number of these long numbers are needed at once, so they fit within the space bound. Each stored score consists of a singleton value and a grid index.

We apply \cref{lem:historical-storage} to the records that pass the filters, with overflow probability at most \(\gamma\). The algorithms for the whole pass need no filters and store at most \(m\) winners, one per slot. The two processes for NS can be replayed from their winning insertions, where the deletion choices are recomputed with the fixed tie order and the ordered marginals.

The admission probabilities are computed as follows. For the survival probabilities in \cref{eq:survival-mass} we average the products of the probabilities that the offers fail over the filter labels. The \(N+1\) masses \(P_j\) of the discounts are rational numbers, which we compute one after the other from \cref{eq:credit-rate} with the remaining mass \(1-\sum_{k<j}P_k\). Their common denominator has a bit length polynomial in \(p\) and \(1/\nu\). The number of seeds is at most \(2p+1\), so the denominators of the survival probabilities also have polynomial length. The admission probabilities in the slots use at most \(m\) further multiplications per evaluation. Their bit length is therefore again \(\widetilde O(r\operatorname{poly}(p,1/\varepsilon))\), and only a constant number of them are needed at once.

It remains to use finitely many random bits. The number of draws is bounded by a polynomial \(N_{\rm d}\), which includes the multinomial sampler for the phases, the choice of the seed, and the discount indices. We round the probabilities of each draw so that it differs from the exact draw with probability at most \(\gamma/N_{\rm d}\). For a discount index we round the cumulative probabilities to multiples of \(2^{-b'}\), which changes the outcome with probability at most \((N+1)2^{-b'}\), and we choose \(b'\) accordingly. All draws agree with the exact ones except with probability \(\gamma\), so this rounding costs at most \(\gamma\). For the two intervals the counts are generated from the common refinement of their endpoints and the seed phases, and the number of counters is linear in the total number of phases and slots.

\subsection{Total error}

For NS the losses add up to at most \(11\gamma\), and for MS and L to less.

\begin{proof}[Proof of \cref{lem:finite-exchange}]
For MS and L the losses are \(\gamma\) from \cref{lem:finite-slots}, \(\nu\) from the choice of \(K\), \(\gamma\) from \cref{lem:finite-prices}, and \(\gamma\) from the random draws. Their sum is below \(30c\gamma\).

For NS we follow the proof of \cref{lem:hybrid} with the errors included. The two lower bounds on the expected value \(y\) of the better output lose the following amounts.
\begin{itemize}[itemsep=1pt,topsep=3pt]
\item The slots cost at most \(\gamma\) by \cref{lem:finite-slots}.
\item The inclusion probability \(\rho\) of the sample multiplies \(b(Q)\) and \(b(q)\) by \(1-\rho\) and \(1-\rho-\widehat\mu\) in place of \(1\) and \(1-\widehat\mu\). This costs at most \(\rho<\gamma\).
\end{itemize}
A loss that is common to both bounds carries over to their weighted average, and hence to \(y\). The sum of the expected values \(\E V_i^*/W\) is at least \((M\widehat\beta-(2\rho+\Delta+\gamma)J)/c\) by \cref{lem:finite-seeds}. After division by the denominator in \cref{eq:hybrid}, which is at least \(M+1=J\), the errors of the seeds cost at most
\[
 \frac{2\rho+\Delta+\gamma}c=\frac{2\nu+(2p+2)\gamma}c<3\gamma .
\]
The choice of the parameters costs at most \(3\gamma\), and the rounded prices, the storage cap, and the random draws cost at most \(\gamma\) each. The sum is at most \(11\gamma<30c\gamma\). If the single interval is chosen, only a part of these losses occurs. This proves the bound on the expected value.

The capped filters, the ordered seeds, the counters, the recorded histories, the workspace of the enumeration, and the temporary numbers fit in \(\widetilde O(r\operatorname{poly}(p,1/\varepsilon))\) words. Each trial tests one insertion with at most \(p\) deletions, so the enumeration takes polynomial time for fixed \(p\), and the degree does not depend on \(\varepsilon\). The algorithm checks feasibility before it queries a value.
\end{proof}

\section{Proof of \texorpdfstring{\cref{lem:D-computation}}{the lemma} on estimating the potential}\label{sec:D-computation}

The minimization in \cref{eq:D-definition} has one variable for each nonempty subset of at most \(p\) records. The algorithm can enumerate these
subsets, but storing the full vector of coefficients would exceed the space bound. It therefore stores one number and a constant number of
counters per record and uses a projected gradient update. We first give unbiased samples for the coefficients, then bound the
error of the optimization, and finally account for the sampling errors.

If \(S=\varnothing\) or \(M=0\), the algorithm returns zeros. Otherwise we divide all values by \(M\) in this section, so that each
value on a subset of \(S\) is in \([0,r]\).

\subsection{Samples for the coefficients}

The minimization in \cref{eq:D-definition} has the form
\[
 \min_\alpha \left(c_0+\sum_B\alpha_B c_B\right)
\]
with the unit total coefficient conditions on \(S\).
For a function \(H\) of a sampled subset, write
\[
 \mathcal P(H)=\int_0^1\pi_p(t)\,\E H(S_t)\,dt,\qquad
 \mathcal R(H)=\int_0^1t^{-p}\pi_p(t)\,\E H(S_t)\,dt.
\]
Let \(H_B(X)=f(B\mid X\setminus B)\) and
\(J_B(X)=f(X)-f(X\setminus B)\). Then
\begin{equation}\label{eq:D-coefficients}
 c_0=\mathcal R(f)-f(S),\qquad
 c_B=\mathcal P(H_B)-\mathcal R(J_B).
\end{equation}
To verify these identities, we expand \cref{eq:D-definition} and use \(f(B\mid X)+J_B(X)=H_B(X)\). The coefficient of \(\alpha_B\) is
\(\mathcal P(f(B\mid\cdot))-(\mathcal R(J_B)-\mathcal P(J_B))\), and the constant is
\(-\mathcal P(f(S)-f)+\mathcal R(f)-\mathcal P(f)=\mathcal R(f)-f(S)\), since \(\int_0^1\pi_p=1\).

Both averages can be sampled without any numerical integration, by inserting extra symbols into a random order.

\begin{lemma}[Unbiased samples]\label[lemma]{lem:D-samples}
Order the records of \(S\) and \(k\) extra symbols uniformly at random, and let \(X\) be the set of records that precede the \(i\)-th extra symbol.
\begin{enumerate}[label=(\roman*)]
\item For \(p\ge3\), \(\E H(X)=\mathcal P(H)\) if \((k,i)=(2p,p+1)\), and \(\E[b_pH(X)]=\mathcal R(H)\) if \((k,i)=(p,1)\).
\item For \(p=2\), \(\E H(X)=\mathcal P(H)\) if \((k,i)=(10,7)\), and \(\E[3H(X)]=\mathcal R(H)\) if \((k,i)=(8,5)\).
\end{enumerate}
\end{lemma}
\begin{proof}
We generate the order by independent uniform priorities in \([0,1]\). The \(i\)-th smallest of \(k\) extra priorities has density
\[
 \varphi_{k,i}(t)=\frac{k!}{(i-1)!\,(k-i)!}\,t^{i-1}(1-t)^{k-i},
\]
because one symbol has priority \(t\), \(i-1\) of the others have a smaller priority, and \(k-i\) have a larger one. Conditional on this priority \(t\), each record precedes the symbol independently with probability \(t\), so \(X\) has the law of \(S_t\) and
\[
 \E H(X)=\int_0^1\varphi_{k,i}(t)\,\E H(S_t)\,dt .
\]

\emph{Part (i).} We have
\[
 \varphi_{2p,p+1}(t)=\frac{(2p)!}{p!\,(p-1)!}\,t^p(1-t)^{p-1}=pb_p\,t^p(1-t)^{p-1}=\pi_p(t),
\]
which proves the first claim. Moreover \(b_p\varphi_{p,1}(t)=pb_p(1-t)^{p-1}=t^{-p}\pi_p(t)\), which proves the second.

\emph{Part (ii).} For \(p=2\) the density is \(\pi_2(t)=\varphi_{10,7}(t)=840t^6(1-t)^3\). Since \(\varphi_{8,5}(t)=280t^4(1-t)^3\), we have \(3\varphi_{8,5}(t)=t^{-2}\pi_2(t)\).
\end{proof}

The Shapley weight \(w_S^*(\{s\})\) is the expected marginal of \(s\) on its predecessors in a uniform order of \(S\), so one such order gives an unbiased sample for each of these numbers.

\subsection{The packing problem}

We first assume that every coefficient estimate, including estimates recomputed during a scan, has error at
most \(\gamma\). We set
\[
 L=4(b_p+1)(r+1)^2,\qquad
 \kappa=\frac{\xi}{16 L(r+1)},\qquad
 \gamma=\frac{\kappa}{8(r+1)^2}.
\]
Replacing every set by its singletons gives a reference objective
\(C_0=c_0+\sum_{s\in S}c_{\{s\}}\). For \(|B|\ge2\) let
\[
 d_B=\frac{\sum_{s\in B}c_{\{s\}}-c_B}{L}.
\]
In \cref{eq:D-coefficients} we have \(0\le\mathcal P(H_B)\le r\) and \(0\le\mathcal R(J_B)\le b_pr\), because \(\int_0^1t^{-p}\pi_p(t)\,dt=b_p\). Hence \(|c_B|\le(b_p+1)r\). The numerator of \(d_B\) contains at most \(r+1\) such numbers, so \(|d_B|\le1\).
The target value is \(C_0-L\,P^*\), where \(P^*\) maximizes
\(\sum_{|B|\ge2}d_B z_B\) over \(z_B\ge0\) with
\(\sum_{B\ni s}z_B\le1\) for all \(s\), because the unused amount at
each record is its singleton coefficient. In particular
\(0\le P^*\le r\).

The algorithm solves this packing problem iteratively. It starts with \(x_s=0\) for every \(s\) and uses \(T=\lceil 2r^4/\kappa^2\rceil\) iterations with
\(\eta=\kappa/r^3\). At iteration \(i\), with current vector \(x_i\), it scans the sets \(B\) of size between two and \(p\) and an empty choice with
\(d_\varnothing=0\). It chooses a maximizer \(B_i\) of \(\widehat d_B-\sum_{s\in B}x_{i,s}\), where \(\widehat d_B\) is computed from the
coefficient estimates, and updates
\[
 x_{i+1,s}=\min\{1,\max\{0,x_{i,s}+
          \eta(r\mathbf 1_{\{s\in B_i\}}-1)\}\}.
\]
During the scans it stores the estimated singleton coefficients, the number of choices that contain each record, and the
sum of the chosen \(\widehat d_{B_i}\).
The average of the chosen coefficients, reduced by the excess coverage \(E\), estimates the optimum of the linear program.

\begin{lemma}[Error of the optimization]\label[lemma]{lem:D-packing}
Let \(u_s\) be \(r/T\) times the number of iterations with \(s\in B_i\), let \(\bar P=\frac rT\sum_id_{B_i}\), and let \(E=\sum_s[u_s-1]_+\). Then \(P^*-2\kappa\le\bar P-E\le P^*\). The estimate of \(D(S)\) from \(\bar P-E\) and the estimated coefficients has error at most \(\xi\).
\end{lemma}
\begin{proof}
Let \(F_B(x)=\sum_s x_s+r(d_B-\sum_{s\in B}x_s)\). For \(x\ge0\) the maximum of
\(F_B(x)\) over the scanned sets, including the empty choice, is at least \(P^*\). To see this, average with weights
\(z_B^*/r\) from an optimum and put the remaining probability on
the empty choice. The coefficient on each \(x_s\) in the average is
nonnegative by the packing constraints. The weights sum to at most \(1/2\),
because every set has at least two members and the loads are at most one. The
average of \(F_B(x)\) is
\(\sum_sx_s(1-\sum_{B\ni s}z_B^*)+\sum_Bd_Bz_B^*\ge P^*\).
Each estimate of \(d_B\) has error at most \((r+1)\gamma/L\), so
\(F_{B_i}(x_i)\ge P^*-\kappa\).

The update subtracts \(\eta\) times the gradient of \(F_{B_i}\),
then clips each coordinate to \([0,1]\). For any \(x\in[0,1]^S\)
this clipping cannot increase the squared distance to \(x\).
Expanding that distance before clipping gives
\[
 2\eta(F_{B_i}(x_i)-F_{B_i}(x))
 \le \|x_i-x\|_2^2-\|x_{i+1}-x\|_2^2+\eta^2 r^3 ,
\]
since each gradient coordinate has absolute value at most \(r\).
Here the gradient of \(F_{B_i}\) has coordinates \(1-r\ind\{s\in B_i\}\), and
\(F_{B_i}\) is affine, so
\(F_{B_i}(x_i)-F_{B_i}(x)\) equals the inner product of the gradient with
\(x_i-x\). The squared norm of the gradient is at most \(r\cdot r^2\).
The initial squared distance is at most \(r\). Summing and dividing
by \(2\eta T\) bounds the average difference by
\(r/(2\eta T)+\eta r^3/2\le\kappa/4+\kappa/2\le\kappa\).
Consequently the average \(F_{B_i}(x)\) is at least
\(P^*-2\kappa\) for every such \(x\).

Let \(\bar z_B\) be \(r/T\) times the number of choices of
\(B\ne\varnothing\), so that \(u_s=\sum_{B\ni s}\bar z_B\) and \(\bar P=\sum_B d_B\bar z_B\).
The average of \(F_{B_i}(x)\) over the iterations is
\(\bar P+\sum_sx_s(1-u_s)\). Its minimum over \([0,1]^S\) takes \(x_s=1\) exactly
when \(u_s>1\) and equals \(\bar P-E\).
Minimizing the preceding average coordinate by coordinate therefore gives
\[
 \bar P-E\ge P^*-2\kappa .
\]
On the other hand, the vector \(\bar z\) can be made feasible by
reducing coefficients of sets containing each overloaded record
until its load is one. This only decreases the other loads and
reduces the objective by at most \(E\), since \(d_B\le1\).
Consequently \(\bar P-E\le P^*\), so this expression estimates
\(P^*\) to within \(2\kappa\) without constructing an optimal cover.
The counts give \(E\) exactly. Estimating \(\bar P\) uses the
accumulated sum of the chosen \(\widehat d_{B_i}\), multiplied by
\(r/T\). The error in the resulting estimate for \(D(S)\) is at most
\[
 2L\kappa+(r+1)\gamma+r(r+1)\gamma
 \le\frac\xi{8(r+1)}+(r+1)^2\gamma\le\frac\xi8+\frac\kappa8<\xi .
\]
The first term is the optimization error, the second is from
\(C_0\), and the third bounds the accumulated coefficient errors. Indeed each \(\widehat d_{B_i}\) has error at most \((r+1)\gamma/L\), and the estimate multiplies their sum by \(Lr/T\).
\end{proof}

\subsection{Number of samples and random bits}

It remains to implement the estimates with finitely many samples.

\begin{proof}[Proof of \cref{lem:D-computation}]
By \cref{lem:D-packing}, it suffices that all estimates have error at most \(\gamma\). We estimate the averages in \cref{eq:D-coefficients} by the samples of \cref{lem:D-samples}. The scans and the initial estimates need at most
\(N=20(T+1)(r+1)^{p+2}\) scalar expectations. Each of them uses
\[
 H_0=\left\lceil
 \frac{128r^2 b_p^2}{\gamma^2}
     \log_2\frac{4N}{\beta}\right\rceil
\]
independent samples. Each observation, including its multiplier,
is in \([0,2b_p r]\). We round down in units of \(\gamma/8\) before
accumulating the sum. Hoeffding's inequality applied before
rounding gives sampling error at most \(\gamma/8\) except with
probability \(\beta/(2N)\). The total error per expectation is
at most \(\gamma/4\) including rounding.
Each coefficient uses at most two such expectations. The same
bounds hold conditionally on earlier samples for each requested
estimate. A union bound gives total error probability at most
\(\beta/2\).

With finite random bits, a permutation is generated by successive uniform choices of an unused
position. Each permutation
uses at most \(r+2p+10\) integer choices per observation. For each
choice from \(k\) possibilities, draw \(\lceil\log_2 k\rceil\)
bits and reject outcomes at least \(k\), trying at most
\(\lceil\log_2(2NH_0(r+2p+10)/\beta)\rceil\) times. On exhausting
the attempts take a fixed outcome. Each attempt succeeds with
probability at least one half. A union bound over all choices gives
probability at most \(\beta/2\) of any discrepancy from the ideal
integer draws. This proves the stated success probability.

We round the accuracy and failure parameters down to powers of two
if necessary, and round the logarithm in the sample count up to
an integer. The sample sums use integer counters with a common
scale. Each price is a multiple of a fixed rational step or differs
from an endpoint by such a multiple. Thus the bit lengths of the
counters and prices are polynomial in \(p,\log(r+1),\log(1/\xi)\)
and \(\log\log(4/\beta)\). The sample count and the retry limit each grow at most linearly
in \(\log(1/\beta)\), so their counters need only logarithmic
space in this quantity. Only one permutation
and one scanned set are needed at a time.
\end{proof}

\section{Proofs for the constants in \texorpdfstring{\cref{sec:ms-proof}}{the section on monotone objectives}}\label{app:schedule}

This appendix proves \cref{lem:entropy,lem:entropy-moment,lem:schedule,lem:early-constants,lem:sharp-rate,lem:strict-value-three,lem:strict-size}.

\begin{proof}[Proof of \cref{lem:entropy}]
For \(p=2\) we have \(q_2=0\) and \(U_2=A_2'=\int_0^1 840t^6(1-t)^5\,dt=5/33\).

Let \(p\ge3\) and \(C=\binom{p-1}2\). The upper bound uses \(x_t\le y_t\), and the density \(\pi_p(t)=pb_pt^p(1-t)^{p-1}\) gives
\[
 A_p'\le U_p\le\E y_t=pb_p\int_0^1t^p(1-t)^{2p-1}\,dt=\frac{b_p}{2\binom{3p}p},\qquad
 \E y_t^2=pb_p\int_0^1t^p(1-t)^{3p-1}\,dt=\frac{b_p}{3\binom{4p}p}.
\]
For the lower bound fix \(0<v\le1\) and put \(\bar x_t=\min\{y_t,1/(2C)\}\). A union bound over pairs gives \(q_p(x)\le Cx^2\). By the optimality of \(x_t\) for the exact probability and of \(\bar x_t\) for the quadratic bound,
\[
 x_t-q_p(x_t)\ge\bar x_t-q_p(\bar x_t)
 \ge\bar x_t-C\bar x_t^2\ge vy_t-Cv^2y_t^2 .
\]
The last inequality is strict on a set of positive probability. On the interval where \(y_t>1/(2C)\), the ratio \(\bar x_t/y_t=1/(2Cy_t)\) is strictly increasing, so \(vy_t\) can equal the unique quadratic maximizer at most once there. Consequently
\[
 A_p'> v\E y_t-Cv^2\E y_t^2
 =\frac{b_p}{2\binom{3p}p}v(1-r_pv),
\]
where the last step uses \(C\E y_t^2/\E y_t=\frac{(p-1)(p-2)}2\cdot\frac{2\binom{3p}p}{3\binom{4p}p}=r_p\).
Taking a maximizing \(v\) proves the strict inequality in \cref{eq:entropy-values}.

It remains to show that \(F(r_p)\ge\frac16\). We have \(\binom{3p}p/\binom{4p}p=\prod_{i=0}^{p-1}\frac{3p-i}{4p-i}\le(3/4)^p\), so
\(r_p\le(p-1)(p-2)(3/4)^p/3\). From \(p\) to \(p+1\) this bound is multiplied by \(\frac{3p}{4(p-2)}\), which is at least one exactly for \(p\le8\). Its maximum is therefore attained at \(p=8\) and \(p=9\), where it is below \(\frac32\). The choice \(v=\frac13\) gives \(F(r_p)\ge\frac13\bigl(1-\frac{r_p}3\bigr)>\frac16\).
\end{proof}

\begin{proof}[Proof of \cref{lem:entropy-moment}]
Bernoulli's inequality, applied to \((1-t)^{-p}=(1+t/(1-t))^p\), gives \((1-t)^{-p}\ge1+pt/(1-t)\). Since \(x_t\le(1-t)^p\),
\[
 \frac1{1-x_t}\le\frac1{1-(1-t)^p}=1+\frac1{(1-t)^{-p}-1}
                 \le 1+\frac{1-t}{pt}.
\]
We claim that
\begin{equation}\label{eq:entropy-ratio}
 \E\left[x_t\frac{1-t}t\right]\le2U_p .
\end{equation}
For \(p\ge3\) the corresponding equality for \(y_t\) follows from the beta integrals
\[
 \frac{\E[y_t(1-t)/t]}{\E y_t}
 =\frac{\int_0^1t^{p-1}(1-t)^{2p}\,dt}{\int_0^1t^p(1-t)^{2p-1}\,dt}
 =\frac{(p-1)!\,(2p)!}{p!\,(2p-1)!}=2 .
\]
For \(p=2\) we use the density in the definition of \(\pi_2\) and \(x_t=(1-t)^2\), and the ratio is \(\int_0^1t^5(1-t)^6\,dt/\int_0^1t^6(1-t)^5\,dt=1\).

Let \(p\ge3\). The ratio \(g(t)=x_t/y_t=\min\{1,\xi_p/y_t\}\) is nondecreasing in \(t\), whereas \(h(t)=(1-t)/t\) is decreasing. Let \(t,t'\) be independent with the probability density \(y_t\pi_p(t)/\E y_t\). Then \((g(t)-g(t'))(h(t)-h(t'))\le0\). Taking expectations shows that \(g\) and \(h\) have nonpositive covariance under this density, so
\[
 \frac{\E[x_th(t)]}{\E y_t}\le\frac{\E x_t}{\E y_t}\cdot\frac{\E[y_th(t)]}{\E y_t}=\frac{2\,\E x_t}{\E y_t},
\]
which is \cref{eq:entropy-ratio}. We keep the sharper ratio one for \(p=2\). Combining the bounds,
\[
 \E\left[\frac{x_t(2-x_t)}{1-x_t}\right]=\E\left[x_t+\frac{x_t}{1-x_t}\right]
 \le 2U_p+\frac1p\E\left[x_t\frac{1-t}t\right]\le B_p'.\qedhere
\]
\end{proof}

The next paragraphs show how to compute the length \(l\) of \cref{sec:ms-limit}.
To approximate \(A_p'\), first enclose \(\xi_p\) by bisection on \([0,1/(p-2)]\), where \(q_p'\) is increasing. Rational comparisons of \(p\)th powers then enclose \(t_0=1-\xi_p^{1/p}\), the point where \(x_t\) changes formula. On the left of \(t_0\) the factor \(x_t-q_p(x_t)\) is constant. Evaluating this factor at either endpoint of the interval for \(\xi_p\) incurs an error at most \(1+p^2\) times the interval width, since \(0\le q_p'\le p^2\).

On the right the integrand is a polynomial in \(t\) with rational coefficients. We integrate the density on the left and this polynomial on the right, omitting the interval that encloses \(t_0\). Its mass is at most \(pb_p\) times its length. Both polynomials have degree and coefficient lengths polynomial in \(p\). Since \(\xi_p\ge1/((p-1)(p-2))\) and \cref{eq:entropy-values} bounds \(A_p'\) from below, the number of bits for any relative precision is polynomial in \(p\) and the number of digits requested.

For the logarithms in \(s_0\) and \(l_*\), we divide each argument by a power of two to put it in \([1,2)\). For the reduced argument and for \(2\) we use
\[
 \log v=2\sum_{j\ge0}\frac{w^{2j+1}}{2j+1},\qquad w=(v-1)/(v+1).
\]
The ratio of consecutive terms is at most \(1/9\), so a geometric series bounds the remainder. Since the logarithm is monotone, evaluating it at the endpoints of the rational intervals gives an interval for \(l_*\). We refine it to the required length and take \(l\) as its lower endpoint.

We first show that \(\underline\omega\) is a lower bound on the rate in \cref{eq:recovery-rate}, separately for \(p\ge3\) and \(p=2\).

\begin{lemma}[Recovery rate near the end of the pass]\label[lemma]{lem:schedule-rate}
Let \(p\ge3\) and \(0<s\le L_0\). For the choices in \cref{eq:recovery-schedule}, \(0\le\delta(s)<1/k_p\) and \(0\le h(s)<1-k_p\delta(s)\). At \((\delta,h)=(\delta(s),h(s))\) the numbers in \cref{eq:recovery-rate} satisfy
\begin{equation}\label{eq:rate-early}
 \delta\max\{N_0,N_1\}\le1+2cs(\Psi_p-1),
\end{equation}
and \(\underline\omega(s)\le\omega(\delta(s),h(s))\).
\end{lemma}
\begin{proof}
Let \(v=cs\in(0,1/2]\) and
\[
 y=(b_p-1)\delta=\frac{9pv}{10c},\qquad \alpha=1-k_p\delta,\qquad
 a_p=\frac1c\left(\frac12+\frac7{10}\,p\,2^{1-p}\right).
\]
We first bound \(\alpha\) and \(\alpha-h\), and then the two quantities \(\delta N_0\) and \(\delta N_1\).

We need the auxiliary bounds
\begin{equation}\label{eq:rate-aux}
 \frac c{b_p}\le\frac3{10}\,p\,2^{1-p},\qquad
 \frac{k_p p}{(b_p-1)c}\le1-a_p,\qquad
 \frac{j_p p}{(b_p-1)c}\le 2 .
\end{equation}
The first holds at \(p=3\). When \(p\) increases by one, its left side is multiplied by \((p+2)/(4p+2)\le1/2\) and its right side by \((p+1)/(2p)\ge1/2\), so it holds for all \(p\ge3\). For the second bound,
\((1-1/p)^{p-1}=(1+1/(p-1))^{-(p-1)}\le1/2\) gives \(pk_p/b_p\le p-p2^{1-p}+1/2\). By the first bound this is at most \(c-c/b_p\), so \(pk_p/(b_p-1)\le c\). Hence
\[
 \frac{pk_p}{b_p-1}=\frac{pk_p}{b_p}+\frac1{b_p}\cdot\frac{pk_p}{b_p-1}
 \le p-p2^{1-p}+\frac12+\frac c{b_p}\le c-\frac12-\frac7{10}\,p\,2^{1-p}=c(1-a_p).
\]
The third bound is equivalent to \(p(2-2^{1-p})\le2c-2c/b_p\), that is, to \(2c/b_p\le2+p2^{1-p}\), and follows from the first.

Since \(\delta=\frac{9pv}{10c(b_p-1)}\), \cref{eq:rate-aux} gives \(j_p\delta\le\frac9{10}\cdot2v\le\frac9{10}\) and \(\alpha\ge1-\frac9{10}(1-a_p)v\ge\frac{11}{20}\). With \(h=\frac9{10}(1-v)\ge0\) it also gives
\begin{equation}\label{eq:rate-gap}
 \alpha-h\ge \frac1{10}+\frac9{10}a_p v>0 .
\end{equation}
Moreover \(k_p\ge\frac34b_p\), so \(\alpha\le1-\frac34\cdot\frac{9pv}{10c}\le1-\frac v2\), where \(p/c\ge3/4\).

We next bound \(M_0\) and \(M_1\). The search price satisfies
\[
 b=\frac65(1+y)\le\frac65\left(1+\frac9{20}-\frac9{20c}\right)\le\frac74-\frac{27}{50c}.
\]
Set
\[
 Q=\frac74p(p-1),\qquad
 V=\max\left\{\frac{49}8p^2,\frac74 p^3\right\}.
\]
In both classes \(b\gamma_0\le Q\), since \(\gamma_0\le p(p-1)\). We claim that \(M_1/\lambda\le U_pV\). On parity systems \(\chi_0=1\) and \(1/\lambda=\frac{11p}2+2+\frac6{p-2}\le\frac{49p}6\), with equality at \(p=3\), and
\[
 1+(b-1)(p-1)
 \le \frac{3p}4+\frac14-\frac{27(p-1)}{50c}\le\frac{3p}4 .
\]
On exchange systems \(\chi_0=1/\lambda=p\) and \(1+(bp-1)(p-1)\le bp^2\le\frac74p^2\). This proves the claim.
Next, \(B_p'/U_p=2+2/p\) and \(1/(1-1/z)=6\) for \(z=6/5\). In the maximum that defines \(M_0/U_p\), the first entry is \(p(2+2/p+b)/\alpha\) with \(p(2+2/p+b)\le\frac{15p}4+2\), and the second is \(6c\). Since \(\alpha\ge\frac{11}{20}\) and \(1-\frac v2\ge\frac34\), we have \(\frac{15p}4+2\le7c\alpha\) and \(\frac{15p}4+2\le6c(1-\frac v2)\). Therefore
\begin{equation}\label{eq:rate-M0}
 \frac{M_0}{U_p}\le Q+7c,\qquad
 \frac{\alpha M_0}{U_p}\le\left(1-\frac v2\right)(Q+6c).
\end{equation}

By \cref{eq:entropy-values}, \(U_p\le b_p/(2\binom{3p}p)\). Define
\[
 Z_p=\frac{9p b_p}{40c(b_p-1)\binom{3p}p},\qquad
 d_p=\frac1{10}+\frac9{20}a_p ,
\]
so that \(U_p\delta\le2vZ_p\le Z_p\). From \cref{eq:recovery-rate,eq:rate-M0},
\[
 \delta N_0=1+\delta\left(M_0+\frac{M_1}\lambda\right)\le1+Z_p(Q+7c+V).
\]
For \(N_1\) we multiply numerator and denominator by \(\alpha\). With \(p\delta(b_p-1)=py=\frac{9p^2v}{10c}\) and \cref{eq:rate-gap} this gives
\[
 \delta N_1=\frac{\delta\bigl(\alpha M_0+(M_1/\lambda)(\alpha+py)\bigr)}{\alpha-h}
 \le2Z_p\,\frac{v(1-\frac v2)(Q+6c+V)+\frac{9p^2V}{10c}v^2}{\frac1{10}+\frac9{10}a_pv}.
\]
Both \(v^2\) and \(v(1-v/2)\), divided by \(\frac1{10}+\frac9{10}a_pv\), are nondecreasing on \([0,1/2]\). For the second, the derivative has the sign of \(\frac{1-v}{10}-\frac9{20}a_pv^2\), which is positive because \(a_p\le a_3=41/160\). The bound is therefore largest at \(v=1/2\), and
\begin{equation}\label{eq:schedule-denoms}
 \delta N_0\le1+Z_p(Q+7c+V),\qquad
 \delta N_1\le\frac{Z_p}{d_p}
 \left(\frac34(Q+6c+V)+\frac{9p^2V}{20c}\right).
\end{equation}

The right sides of \cref{eq:schedule-denoms} decrease with \(p\). To prove this, we compare consecutive values of each factor. The ratio of consecutive binomial coefficients in \(Z_p\) is
\begin{equation}\label{eq:binom-ratio}
 R_p=\frac{\binom{3p+3}{p+1}}{\binom{3p}p}
 =\frac{3(3p+1)(3p+2)}{2(p+1)(2p+1)},
\end{equation}
which increases with \(p\) and satisfies \(\frac{165}{28}=R_3\le R_p<\frac{27}4\).
The factor \(p/c\) grows by the ratio \(1+\frac1{p(p+2)}\le\frac{16}{15}\), and \(b_p/(b_p-1)\) decreases. Each term in the parentheses grows by a ratio of at most \((4/3)^5\). For \(Q\) this ratio is \((p+1)/(p-1)\le2\). Every other term is a constant times a product of at most five factors \(p\) or \(c\), possibly divided by \(c\), and each factor grows by a ratio of at most \(4/3\).
Finally \(d_p/d_{p+1}\le\frac{13}{10}\). In the difference \(d_p-\frac{13}{10}d_{p+1}\), the constant contributes \(-\frac3{100}\), and the part of \(a_p\) proportional to \(1/c\) contributes a negative amount because \(\frac1c<\frac{13}{10(c+1)}\) for \(c\ge4\). The remaining part is \(\frac9{20}\cdot\frac7{10}\bigl(e_p-\frac{13}{10}e_{p+1}\bigr)\) with \(e_p=p2^{1-p}/c\). As \(e_p\le e_3=\frac3{16}\) and \(e_{p+1}\ge\frac12e_p\), it is at most
\(\frac9{20}\cdot\frac7{10}\cdot\frac{7}{20}\cdot\frac3{16}<\frac3{100}\).
Since \(\frac{16}{15}\bigl(\frac43\bigr)^5\frac{13}{10}<\frac{165}{28}\), both right sides decrease.

At \(p=3\) we have \(Q=\frac{21}2\), \(c=4\), \(V=\frac{441}8\), \(Z_3=\frac{9}{4256}\), and \(d_3=\frac{689}{3200}\). The two bounds in \cref{eq:schedule-denoms} are then below \(\frac65\) and \(\frac{121}{100}\). For the first bound, \(Q+7c+V\) grows by a factor at most \((4/3)^3\). Thus \(Z_p(Q+7c+V)\) decreases by a factor at most
\(\frac{16}{15}(\frac43)^3\frac{28}{165}<1/2\) at each increment of \(p\). In the estimate of \(\delta N_0-1\) we can keep the factor \(2v\) from \(U_p\delta\le2vZ_p\). This gives
\[
 \delta N_0\le 1+2v(\Psi_p-1).
\]
The bound for \(\delta N_1\) at \(p=4\) is below \(3/5\) and decreases thereafter. At \(p=3\) we compare the bound before maximizing over \(v\) with \(1+2v(\Psi_p-1)\). After multiplication by the positive denominator the difference is
\[
 (1+2v(\Psi_3-1))\Bigl(\tfrac1{10}+\tfrac9{10}a_3 v\Bigr)
 -2Z_3\left[v(1-v/2)(Q+6c+V)+\frac{9p^2V}{10c}v^2\right].
\]
The coefficient of \(v^2\) is negative, since \(2Z_3(9p^2V/(10c)-(Q+6c+V)/2)>1/4\) and \(2(\Psi_3-1)9a_3/10<1/10\). At zero the difference is \(1/10\), and at \(1/2\) it is positive by \cref{eq:schedule-denoms}. By concavity it is positive on \([0,1/2]\), which gives the same bound for \(\delta N_1\) and proves \cref{eq:rate-early}.

The right side of \cref{eq:rate-early} equals \(\Psi_p\bigl(1-\lambda_p(1-2v)\bigr)\), since \(\Psi_p\lambda_p=\Psi_p-1\). Taking reciprocals and using \(1/(1-u)\ge1+u\) with \(u=\lambda_p(1-2v)\), we obtain
\[
 \omega(\delta,h)\ge\frac{A_p'\delta}{1+2v(\Psi_p-1)}
 \ge\frac{A_p'\delta}{\Psi_p}\bigl(1+\lambda_p(1-2v)\bigr).
\]

This is \(\underline\omega(s)\) by \cref{eq:under-omega}.
\end{proof}

For \(s>L_0\) no part of the gain is reserved, and \(\delta\) grows more slowly.

\begin{lemma}[Recovery rate in the earlier slots]\label[lemma]{lem:schedule-rate-late}
Let \(p\ge3\) and \(L_0<s\le L\), and put \(\delta_1=3p/(4c(b_p-1))\). Then \(0\le\delta(s)\le\delta_1<1/k_p\), and at \((\delta,h)=(\delta_1,0)\) both \(\delta N_0\) and \(\delta N_1\) are at most \(\frac{15}{13}\Psi_p\). Moreover \(\delta N_0\) and \(\delta N_1\) are convex functions of \(\delta\) on \([\delta(L_0),\delta_1]\) at \(h=0\), and \(\underline\omega(s)\le\omega(\delta(s),0)\).
\end{lemma}
\begin{proof}
Write
\[
 \delta_0=\delta(L_0),\qquad \delta_1=\frac53\delta_0
     =\frac{3p}{4c(b_p-1)} .
\]
The second bound in \cref{eq:rate-aux} gives \(k_p\delta_1\le3/4\), so \(1-k_p\delta_1\ge1/4\), and \(\delta(s)\le\delta_1\) by \cref{eq:recovery-middle}.
We first bound both denominators at \(\delta_1\), and then interpolate.

Put
\[
 Z'_p=\frac{3p b_p}{8c(b_p-1)\binom{3p}p},\qquad
 Q'=\frac{21}{10}p(p-1),\qquad
 V'_*=\max\left\{9p^2,\frac{21}{10}p^3\right\}.
\]
By \cref{eq:entropy-values}, \(U_p\delta_1\le Z'_p\).
At \(\delta_1\) we have \(b\le21/10\), so \(b\gamma_0\le Q'\) and \(M_1/\lambda\le U_p V'_*\).
On parity systems this uses \(1+(b-1)(p-1)\le11p/10\) and \(1/\lambda\le49p/6\), whose product is below \(9p^2\).
On exchange systems it uses \(p(1+(bp-1)(p-1))\le bp^3\).
The maximum in \(M_0/U_p\) is at most \(17c\), since its two entries are bounded by \(4p(2+2/p+21/10)\) and \(6c\).
It follows that
\[
 \begin{aligned}
 \delta_1 N_0-1 &\le Z'_p(Q'+17c+V'_*),\\
 \delta_1 N_1 &\le Z'_p\bigl(Q'+17c+V'_*(1+3p^2/c)\bigr).
 \end{aligned}
\]
For \(p=4\) we have \(Q'=\frac{126}5\), \(V'_*=144\), and \(Z'_4<6.149\cdot10^{-4}\), so the right sides are below \(4/25\) and \(101/100\), respectively. For \(p=5\) we have \(Q'=42\), \(V'_*=\frac{525}2\), and \(Z'_5<1.045\cdot10^{-4}\), so they are below \(1/20\) and \(2/5\). They decrease for \(p\ge5\), since the expressions in parentheses grow by a factor at most \((5/4)^5\) and the factor for \(Z'_p\) is at most \((16/15)(28/165)\) by \cref{eq:binom-ratio}. Their product is less than one. This gives
\[
 \delta_1 N_i\le \frac{15}{13}\Psi_p\qquad(i=0,1)
\]
for \(p\ge4\), using \(\Psi_4=221/200\) and \(\Psi_p\ge1\) thereafter.

For \(p=3\), \(b=15/8\), \(Z'_3=15/4256\), and \(k_3=20(3/4+4/27)\) gives \(1-k_3\delta_1>23/50\).
With these values the definitions of \(M_0\) and \(M_1\) in \cref{lem:recovery-charge} give \(M_0/U_3\le41\) and \(M_1/(\lambda U_3)\le68\). Thus
\[
 \delta_1N_0\le1+109Z'_3<\frac{15}{13}\Psi_3,\qquad
 \delta_1N_1\le Z'_3\left(41+68\left(1+\frac{27}{16}\frac{50}{23}\right)\right)
   <\frac{15}{13}\Psi_3 .
\]

At \(h=0\) both \(\delta N_0\) and \(\delta N_1\) are convex on \([\delta_0,\delta_1]\). To see this, we write the term \(\delta(1/\delta)\) as one. Each expression is then built from nonnegative nondecreasing convex functions of \(\delta\), including \(b\) and \(1/(1-k_p\delta)\), by sums, products, and maxima, and these operations preserve all three properties.
For \(y=\psi(cs)\) we have \(\delta=\delta_0(1+y)\). The desired bound \(\Psi_p(1+y)/(1+2y/3)\) is concave in \(y\). Its two endpoint values are \(\Psi_p\) at zero and \(15\Psi_p/13\) at \(2/3\). At \(y=0\) we use \cref{eq:rate-early} at \(s=L_0\), where the right side is \(\Psi_p\), because decreasing \(h\) to zero cannot increase \(N_0\) or \(N_1\). At \(y=2/3\) we use the bounds at \(\delta_1\). A convex function that is below a concave function at both endpoints is below it on the whole interval. Taking reciprocals gives the last line of \cref{eq:under-omega}.
\end{proof}

For \(p=2\) we use the quadratic function \(\delta\) in \cref{eq:recovery-schedule} and compute directly.

\begin{lemma}[Recovery rate for \texorpdfstring{\(p=2\)}{p = 2}]\label[lemma]{lem:schedule-two}
Let \(p=2\) and \(0<s\le L_0\). Then \(0\le\delta(s)\le1/j_2\), \(0\le h(s)<1-k_2\delta(s)\), and \(\underline\omega(s)\le\omega(\delta(s),h(s))\).
\end{lemma}
\begin{proof}
Here \(L_0=11/60\), \(b_2=3\), \(k_2=51/8\), \(j_2=29/4\), and \(U_2=A_2'=5/33\). With \(x=s/L_0\in(0,1]\),
\[
 \delta=\frac{11x(17-7x)}{1200}\le\frac{11}{120},\qquad
 \alpha=1-\frac{51}8\delta\ge\frac{53}{128},\qquad
 b=\frac65(1+2\delta)\le\frac{71}{50},
\]
and \(j_2\delta<1\). Let \(h_0=\frac{17-14x}{20}-3\delta\), so that \(h=[h_0]_+\). Since \(\delta\le\frac{187x}{1200}\),
\[
 \alpha-h_0=\frac3{20}+\frac{7x}{10}-\frac{27}8\delta>0 ,
\]
and \(\alpha>0\), so \(h<\alpha\).

In \cref{lem:recovery-charge} we have \(d=1\) and \(\gamma_0=2\) in both classes. On parity systems \(M_1/\lambda=21bU_2\), and on exchange systems \(M_1/\lambda=2\cdot2b\,U_2\), so \(M_1/\lambda\le21bU_2\). With \(B_2'/U_2=5/2\) the maximum in \(M_0/U_2\) is at most
\[
 \max\{18,(5+2b)/\alpha\}
 \le\max\{18,(5+2\cdot71/50)128/53\}<19 .
\]
It follows that
\begin{equation}\label{eq:two-N0}
 N_0-\frac1\delta=M_0+\frac{M_1}\lambda
 \le U_2(23b+19)<8 .
\end{equation}
For \(N_1\) we use \(p\delta(b_2-1)=4\delta\). If \(h=0\), \cref{eq:recovery-rate,eq:two-N0} give
\[
 N_1=M_0+\frac{M_1}\lambda\left(1+\frac{4\delta}\alpha\right)
 \le 8+\frac{84bU_2\delta}\alpha<8+\frac1\delta ,
\]
since \(84bU_2\delta/\alpha<5\) and \(1/\delta\ge120/11\). If \(h=h_0>0\), then
\[
 N_1=\frac{\alpha M_0+(M_1/\lambda)(\alpha+4\delta)}{\alpha-h_0}.
\]
To prove \(\delta N_1\le1+8\delta\), it suffices to show
\[
 (1+8\delta)(\alpha-h_0)
  -U_2\delta\bigl((2b+19)\alpha+21b(\alpha+4\delta)\bigr)\ge0 .
\]
Substituting for \(\alpha,b,h_0\) gives
\[
 \frac3{20}+\frac{7x}{10}-A\delta
 +\delta\left(\frac{28x}5-\frac{45}8\delta\right)+\frac{501}{22}\delta^3,
 \qquad A=\frac{12191}{1320}.
\]
Put \(q=(187-77x)/1200\), so \(\delta=xq\). After dropping the positive cubic term we obtain
\[
 \frac3{20}-\left(\frac{187A}{1200}-\frac7{10}\right)x
 +\left(\frac{77A}{1200}+q\left(\frac{28}5-\frac{45}8q\right)\right)x^2 .
\]
The coefficient of \(x^2\) is concave in \(q\) and exceeds one at both endpoints \(11/120\) and \(187/1200\). Also \(187A/1200-7/10<3/4\). Thus the expression is at least \(3/20-3x/4+x^2>0\), since this quadratic has negative discriminant. In all cases \(\delta\max\{N_0,N_1\}\le1+8\delta\), as claimed.
\end{proof}

For \(p\ge3\) the integral of the recovered value over the interval is at least \(J_p\).

\begin{lemma}[Integral of the recovery rate]\label[lemma]{lem:schedule-integral}
For \(p\ge3\),
\[
 c\int_0^L e^{-cs}(1-s)\underline\omega(s)\,ds\ge J_p .
\]
Moreover \(\frac{252}{1000}<\mathcal L_4<\frac{253}{1000}\), \(\frac{298}{1000}<\mathcal L_5<\frac{299}{1000}\), \(\frac{334}{1000}<\mathcal L_6<\frac{335}{1000}\), and \(\mathcal L_c\) increases for \(c\ge6\) with \(\mathcal L_c<\frac{79}{200}\).
\end{lemma}
\begin{proof}
Put \(v=cs\) and \(w_c(v)=e^{-v}(1-v/c)\). By \cref{eq:under-omega}, the left side divided by \(9pA_p'/(10\Psi_p c(b_p-1))\) is
\[
 \int_0^\tau \min\{v,1/2\} w_c(v)\,dv
 +\lambda_p\int_0^{1/2}v(1-2v)w_c(v)\,dv
 +\frac13\int_{1/2}^\tau \psi(v)w_c(v)\,dv .
\]
Integrating the first term by parts gives
\[
 1-\frac2c-\left(1-\frac5{2c}\right)e^{-1/2}
 -\frac12\left(1-\frac{\tau+1}c\right)e^{-\tau}.
\]
We use Taylor's bound \(e^{-v}\le T(v)\) for \(v\ge0\) after combining the integrals. In the second integral \(w_c(v)\ge 1-5v/4\) follows from \(e^{-v}\ge1-v\) and \(c\ge4\). Hence this integral is at least \(1/24-5/384>1/36\).

For the last integral we have \(7/6<\tau\). Put
\(H(t)=\int_t^\tau w_c(v)\,dv\), so
\(H(t)=(1-(t+1)/c)e^{-t}-(1-(\tau+1)/c)e^{-\tau}\).
Changing the order of integration gives
\[
\begin{aligned}
 \int_{1/2}^\tau \psi(v)w_c(v)\,dv
 &=\int_{1/2}^{7/6} H(t)\,dt\\
 &=\left(1-\frac5{2c}\right)e^{-1/2}
   -\left(1-\frac{19}{6c}\right)e^{-7/6}
   -\frac23\left(1-\frac{\tau+1}c\right)e^{-\tau}.
\end{aligned}
\]
We add one third of this expression to the first integral before bounding the exponentials. Each exponential then has a negative coefficient. Using \(T\) as an upper bound, and the lower bound \(1/36\) on the second integral, gives the first claim.

The bounds at \(c=4,5,6\) follow by substituting the rational values of \(T\).
For \(c\ge6\) write \(\mathcal L_c=u-w/c+\lambda_p/36\), where
\[
 \begin{aligned}
 u&=1-\frac23 T(1/2)-\frac13 T(7/6)-\frac{13}{18}T(2)<\frac{79}{200},\\
 w&=2-\frac53 T(1/2)-\frac{19}{18}T(7/6)-\frac{13}6 T(2)>\frac7{20}.
 \end{aligned}
\]
In passing to \(c+1\) the increase in \(-w/c\) is \(w/(c(c+1))\).
The loss in \(\lambda_p/36\) is at most \((21/3600)2^{4-c}\), since \(\lambda_p=1-1/\Psi_p\) and \(\Psi_p\ge1\). After multiplication by \(c(c+1)\) this loss is at most \((21/3600)(42/4)<7/20\), since \(c(c+1)2^{4-c}\) decreases for \(c\ge6\). Hence \(\mathcal L_c\) increases to \(u<79/200\).
\end{proof}

\begin{proof}[Proof of \cref{lem:schedule}]
We first check the pointwise statements. Let \(g(y)=y\log y-y+1\). We have \(g(e)=g'(e)=1\) and \(g''(y)\le1/e\) for \(y\ge e\), so
\(g(e+2/p)\le1+2/p+2/(ep^2)<(c/p)^2=g(K_p)\).
Since \(1359/500<e\), this proves \(K<K_p\) for \(p\ge3\).
For \(p=2\), the series \(\log K=2\sum_{j\ge0}\frac{w^{2j+1}}{2j+1}\) with \(w=\frac{K-1}{K+1}\) through \(j=12\), with the remainder bounded by
\(\frac{2w^{27}}{27(1-w^2)}\), gives
\(\log K<133/100\). Hence \(g(K)<\frac{189}{50}\cdot\frac{133}{100}-\frac{189}{50}+1=2.2474<\frac94=(c/p)^2\).
For \(p\ge3\), \cref{lem:schedule-rate,lem:schedule-rate-late} give the pointwise bounds throughout \((0,L]\). For \(p=2\), \cref{lem:schedule-two} gives them on \((0,L_0]\). At \(s=0\) both \(\underline\omega\) and \(\omega\) vanish. For \(p=2\) and \(s>L_0\) the value of \(\delta\) stays fixed and \(h=0\), so the bound at \(L_0\) continues to hold. Each branch of \(\underline\omega\) is nondecreasing. In the first branch for \(p\ge3\) this follows from the derivative \(1+\lambda_p(1-4v)\ge1-\lambda_p>0\) of \(v(1+\lambda_p(1-2v))\) for \(0\le v\le1/2\). The branches agree at \(L_0\), and \(\underline\omega\le\omega\le A_p'\delta\le1\) since \(N_0\ge1/\delta\) whenever \(\delta>0\).

We next show that \(l_*>1/50\). Put \(y=(1-1/K)/c\). As \(s_0=-\log(1-y)\), the power series gives
\[
 s_0\le\frac y{1-y}-\frac{y^2}2
      =\frac{K-1}{1+pK}-\frac{y^2}2 .
\]
Substituting this bound in \cref{eq:schedule-large} shows that it suffices to have \(E_p\exp(-(1+pK)y^2/2)<J_p\), where
\begin{equation}\label{eq:schedule-length}
 E_p=\frac1K\exp\left(-\frac{49}{50}(1+pK)
       +(K-1)\left(1+\frac{\tau p}{c}\right)\right).
\end{equation}
Here we used \(\tau((1+pK)/c-1)=\tau p(K-1)/c\).

Let \(\underline J_p\) be \(J_p\) with \(A_p'\) replaced by \(b_p F(r_p)/(2\binom{3p}p)\), which is smaller by \cref{eq:entropy-values}. For \(p=3,4,5\) we compare the two sides directly. Here \(F(r)=1-r\) for \(r\le1/2\) and \(F(r)=1/(4r)\) otherwise. We write the left side, which is \(E_3e^{-(1+3K)y^2/2}\) for \(p=3\) and \(E_p\) for \(p=4,5\), as \(e^{-z}/K\). The following table contains the numbers.
\[
\begin{array}{c|ccccccc}
 p&\tau&K&z&Ke^{z}&r_p&F(r_p)&1/\underline J_p\\ \hline
 3&4/3&3.3846\ldots&6.334\ldots&>1900&14/55&41/55&<1530\\
 4&5/3&3.218&8.419\ldots&>14500&99/182&91/198&<11000\\
 5&2&3.118&10.6102&>120000&1001/1292&323/1001&<78000
\end{array}
\]
For the lower bounds on \(Ke^z\) we use \(e^z\ge\sum_{j=0}^{16}z^j/j!\). In each row \(Ke^z>1/\underline J_p\), as required.

For \(p\ge5\) we have \(\tau=2\). The part of \(\log E_p\) after the term \(-49(1+pK)/50\) decreases with \(p\), since
\[
 \frac{d}{dp}\left((K-1)(1+2p/c)-\log K\right)
 =-\frac2{p^2}\left(1+\frac{2p}c-\frac1K\right)+\frac{2(K-1)}{c^2}<0 .
\]
Indeed \(p/c\ge5/6\), \(K>8/3\), and \(K-1<11/5\). Since \(pK\) increases by \(1359/500\) per step, \(E_{p+1}/E_p<7/100\).

For \(\underline J_p\) we use two properties of the function in \cref{lem:entropy}. The function \(F(r)\) is nonincreasing, and \(rF(r)=\max_{0\le y\le r}y(1-y)\) is nondecreasing. Therefore
\[
 \frac{F(r_{p+1})}{F(r_p)}\ge\min\left\{1,\frac{r_p}{r_{p+1}}\right\}.
\]
The quotient \(\binom{3p}p/\binom{4p}p=\prod_{i=1}^p\frac{2p+i}{3p+i}\) is multiplied by at most \(\frac34\) when \(p\) increases by one, since every old factor decreases and the new factor equals \(\frac34\). Hence \(r_{p+1}/r_p\le\frac{3p}{4(p-2)}\). For \(p\ge5\) the last ratio is at most \(5/4\). In \cref{eq:schedule-large} the factors \(p/c\), \(\mathcal L_c\), and \(1/\Psi_p\) increase, while \(1<b_p/(b_p-1)\le20/19\). Using \(R_p<27/4\) from \cref{eq:binom-ratio}, we obtain
\[
 \frac{\underline J_{p+1}}{\underline J_p}
 \ge\frac{19}{20}\frac1{R_p}\frac{F(r_{p+1})}{F(r_p)}
 >\frac{19}{20}\cdot\frac4{27}\cdot\frac45>\frac7{100}.
\]
By induction \(E_p<\underline J_p<J_p\) for \(p\ge5\). Together with the first two cases this proves \(l_*>1/50\), so \(l\ge l_*-10^{-4}>1/60\).

For the lower bound on \(1-L-l\), use \(2\binom{3p}p A_p'\le b_p\) to write
\[
 \binom{3p}p J_p\le \frac{9p b_p\mathcal L_c}{20c(b_p-1)\Psi_p}<\frac9{50},
\]
since \(pb_p\le c(b_p-1)\) and \(\mathcal L_c<79/200\). This gives \(Ke^\tau J_p<4^{-p}\) for \(p\ge6\), because \(K<31/10\), \(e^2<15/2\), and \(\binom{3p}p>(9/2)4^p\) by \cref{eq:binom-ratio} and \(\binom{18}6=18564\).
For \(p=3,4,5\), substituting the rational values of \(\mathcal L_c\) in the middle expression gives bounds of \(2/25,1/10,3/25\), respectively. Multiplying by the corresponding upper bounds \(17/5,17/5,16/5\) for \(K\) and \(4,11/2,15/2\) for \(e^\tau\) gives numbers below \(\binom{3p}p/4^p\) in all three cases.
Since \(l\le l_*\) and \(s_0\ge(1-1/K)/c\),
\begin{align*}
 (1+pK)(1-L-l)&\ge (1+pK)s_0-\log\bigl(Ke^\tau J_p\bigr)\\
 &\ge\frac{p(K-1)}c+p\log 4>\frac{1+pK}2 .
\end{align*}
The last step uses \(p(K-1)/c>3/2\), \(\log4>1359/1000\), and \(\frac{1+pK}2=\frac32+\frac{1359}{1000}p\). Hence \(1-L-l>\frac12\), while \(s_0\le (K-1)/(1+pK)<\frac12\). The second branch of \cref{eq:tail-weights} now applies and gives
\[
 D_*=\frac{e^{-\tau}}K\exp\bigl(-(1+pK)(1-L-l-s_0)\bigr)=J_p\exp\bigl((1+pK)(l-l_*)\bigr).
\]
Since \(0\le l_*-l\le1/(10^4(1+pK))\), this lies between \(e^{-1/10^4}J_p\) and \(J_p\), and \cref{eq:recovery-sum} follows from \cref{lem:schedule-integral}.

Let now \(p=2\), and put \(w_3(v)=e^{-v}(1-v/3)\), which is decreasing and convex on \([0,3]\). Here \(c=3\), \(cL_0=11/20\), \(cL=13/20\), and \(l=1/40\). On \([0,L_0]\) substitute \(s=L_0x\), so \(v=11x/20\) and \(\delta=11x(17-7x)/1200\). To integrate the reciprocal in \cref{eq:under-omega}, put \(z=(1-16\delta)/3\). Then
\[
 \frac1{1+8\delta}=\frac{2/3}{1-z}
 =\frac23\left(1+z+z^2+z^3+\frac{z^4}{1-z}\right)
 \ge \frac23(1+z+z^2+z^3).
\]
Since \(|z|\le1/3\), this lower bound is positive. We also use \(e^{-v}\ge1-v+v^2/2-v^3/6>0\). The contribution of this interval to \cref{eq:recovery-sum} is at least
\[
 \frac{11A_2'}{30}\int_0^1 (1-L_0x)
  \left(1-v+\frac{v^2}2-\frac{v^3}6\right)\delta
  (1+z+z^2+z^3)\,dx
 >\frac{1980}{10^6}.
\]
The last inequality follows by integrating the polynomial term by term, with \(\int_0^1 x^j\,dx=1/(j+1)\) and \(A_2'=5/33\).
On \([L_0,L]\) the coefficient \(\delta\) equals \(11/120\). By convexity, the integral of \(w_3\) from \(11/20\) to \(13/20\) is at least \(w_3(3/5)/10\). The degree-five Taylor lower bound on \(e^{-3/5}\) therefore gives a contribution of at least
\[
 \frac1{10}\left(\sum_{j=0}^5\frac{(-3/5)^j}{j!}\right)\frac45\cdot
 \frac5{33}\cdot\frac{11}{208}>\frac{351}{10^6}.
\]
The two contributions sum to more than \(233/10^5\).

For the right side let \(y=(1-1/K)/3\). The logarithm series gives
\[
 s_0\le s_+=y+\frac{y^2}2+\frac{y^3}3+\frac{y^4}{4(1-y)}
 <0.28131<\frac{91}{120}=1-L-l ,
\]
where \(y=\frac{139}{567}\).
With \(a=(1+2K)(1-L-l-s_+)+13/20>4.7333\), the second branch of \cref{eq:tail-weights} gives
\[
 D_*\le \frac{e^{-a}}K\le\left(K\sum_{j=0}^{15}\frac{a^j}{j!}\right)^{-1}<\frac{233}{10^5} .
\]
This proves \cref{eq:recovery-sum} for \(p=2\).
\end{proof}

\begin{proof}[Proof of \cref{lem:early-constants}]
We first bound \(\theta\) by the first entry of its minimum, and then derive the other bounds.

On parity systems \(t=1/c\), so \(a=(1+1/p)^{-p}\le\frac12\) by the binomial theorem. Moreover \(d_0-a=2-t-a\ge1\) and \(k\ge2\). Dropping the term \(2ad_0\) in the definition of \(\theta\) gives
\[
 \theta\le\frac{at}{2pk(d_0-a)}\le\frac t{8p},\qquad
 \frac{kp\theta}t\le\frac a{2(d_0-a)}\le\frac14 .
\]
We also need a slightly better bound on \(\theta\). Keeping the quadratic term in the binomial expansion gives \(1/a\ge2+\frac{p-1}{2p}\ge\frac94\). Thus \(a\le\frac49\), and \(d_0-a=2-t-a\ge2-\frac13-\frac49=\frac{11}9\). Inserting both bounds in the first display gives \(\theta\le\frac t{4p}\cdot\frac a{d_0-a}\le\frac{t}{11p}\), that is, \(2\theta\le\frac{2t}{11p}\).

On exchange systems \(k=d_0=1\) and \(1-t=\frac{3p+1}{3p+3}\), so
\[
 \frac1a=\left(1+\frac2{3p+1}\right)^p\ge 1+\frac{2p}{3p+1}
 \ge\frac{11}7 .
\]
Dropping the term \(2a\) in the definition of \(\theta\) gives
\[
 \frac{kp\theta}t=\frac{p\theta}t\le\frac a{2(1-a)}\le\frac78,\qquad
 \theta\le\frac{7t}{8p}\le\frac7{72},
\]
where the last step uses \(p\ge2\) and \(t\le\frac29\).

Thus \(\theta\le t/p\) on both classes. Also \(a\theta<\frac1{16}\), since \(a\theta\le\frac7{11}\cdot\frac7{72}\) on exchange systems and \(a\theta\) is smaller on parity systems. Hence \(b_*<(1+\frac78)/(1-\frac1{16})=2\).

We turn to \(\zeta\). The definition of \(b_*\) gives \(b_*=1+kp\theta/t+a\theta b_*\). Substituting this for \(b_*\) in the first term \(b_*a\) of \(\zeta\) and collecting terms yields
\[
 \zeta=a-\theta(d_0-a)\left(\frac{pk}t+b_*a\right).
\]
The subtracted number is positive. Since \(b_*<2\), it is smaller than
\(\theta\bigl(pk(d_0-a)/t+2ad_0\bigr)\le a/2\). Therefore \(a/2<\zeta<a\).

We next bound \(P_F/L_*=2\theta(P_A+cC)/P_*\). From \(a\le1\) and \(P_*=p/t+b_*\) we get \(C=k/t+b_*a/p\le kP_*/p\). From \(q_0\le1\) we get \(P_A=pq_0/t+\iota/4+(1-a)b_*\le P_*+\iota/4\). Therefore
\[
 \frac{P_F}{L_*}\le 2\theta\left(1+\frac{\iota}{4P_*}+\frac{ck}p\right)\le\frac12 .
\]
Indeed, on parity systems \(2\theta\le1/24\), \(P_*\ge6\), \(c/p\le3/2\), and \(k\le49/24\). On exchange systems \(2\theta\le7/36\) and the parenthesis is at most \(5/2\). It follows that \(\rho_*\le1/3\) and \(h_*\ge8/9\). Since \(\Theta=2\theta/h_*\), it follows that \(2\theta\le\Theta\le9\theta/4\). On both classes \(\theta\le\frac{7t}{8p}\), so \(\Theta\le\frac{63t}{32p}<\frac{2t}p\). On parity systems \(2\theta\le\frac{2t}{11p}\) gives \(\Theta\le\frac{9t}{44p}\le\frac1{4pc}\), since \(t=1/c\).

The denominator of \(\beta\) is at least \(h_*L_*=P_*/\Theta\). Since \(P_*\ge p/t\) and \(ct\le1\),
\[
 \beta\le\frac{c\Theta}{P_*}\le\frac{\Theta}p\le\frac{2t}{p^2}.
\]
Since \(p\ge2\) and \(\Theta\le1\), it follows that \(\frac\beta t(1+\Theta)\le\frac2{p^2}\cdot2\le1\).

Finally \(\beta\zeta<\frac{2ta}{p^2}\), and \(2ta\le\frac1c\) because \(t=\frac1c\), \(a\le\frac12\) on parity systems and \(t=\frac2{3c}\), \(a\le\frac7{11}\) on exchange systems.
\end{proof}

\begin{proof}[Proof of \cref{lem:sharp-rate}]
We first follow the deletion probability \(x_t\) through the proofs in \cref{sec:recover-overlap}, with \(X_u\) in its place. The proof of \cref{lem:disjoint-recovery} uses only \(0\le x_t\le(1-t)^p\) until it integrates over \(t\), and \(X_u\) satisfies this condition. Its last inequality before the integration is
\[
 (X_u-q_p(X_u))f(H)+(1-X_u)f(H\mid S)\le
   \left(X_u+\frac{X_u}{1-X_u}\right)D_0+X_u\sum_j I_j+\sum_{e\in H}\E u_e .
\]
Since \(X_u/(1-X_u)\le(1-t)/t\) and \((1-t)/t\) is integrable against \(\pi_p\), we may integrate this inequality. We obtain the statement of \cref{lem:disjoint-recovery} with \(A(u),U(u),B(u)\) in place of \(A_p',U_p,B_p'\). The proof of \cref{lem:recover-overlap} uses only \(U_p\le B_p'\) beyond that statement, and \(U(u)\le B(u)\) by \cref{eq:recovery-cap}. The proofs of \cref{lem:recovery-charge,lem:recover-reserve} use in addition \(0\le U_p\le1\) and \(N_0\ge1/\delta\). These conditions also hold for the new constants, which proves the first claim.

We next compare \(\omega_u\) with the original rate. At \(u=\xi_p\) we have \(X_u=x_t\), so \(A(\xi_p)=A_p'\) and \(U(\xi_p)=U_p\), and \(B(\xi_p)\le B_p'\) by \cref{eq:entropy-moment}. For \(\delta>0\) the denominator of \cref{eq:recovery-rate} is nondecreasing in \(B_p'\). Hence \(\omega_{\xi_p}(\delta,h)\ge\omega(\delta,h)\). By dominated convergence \(A(u),U(u),B(u)\) are continuous in \(u\), and the denominator is at least \(1/\delta\). The maximum over \(u\) in \cref{eq:sharp-rate} is therefore attained, and with \cref{lem:schedule}
\[
 \underline\omega(v)\le\omega(\delta(v),h(v))\le\max_{0\le u\le\xi_p}\omega_u(\delta(v),h(v)) .
\]
For an upper bound we use that \(x-q_p(x)\) is nondecreasing on \([0,\xi_p]\), so \(A(u)\le A_p'\). With \(N_0\ge1/\delta\) this gives \(\omega_u(\delta,h)\le A_p'\delta\).

The infimum in \cref{eq:sharp-rate} is over a smaller set for larger \(s\), so \(\omega_+\) is nondecreasing. For \(v\ge s\) the maximum is at least \(\underline\omega(v)\ge\underline\omega(s)\), since \(\underline\omega\) is nondecreasing. Thus \(\omega_+(s)\ge\underline\omega(s)\). The choice \(v=s\) gives \(\omega_+(s)\le A_p'\delta(s)\le1\). Integrating the lower bound and using \cref{eq:recovery-sum}, we get \(R_*^+\ge D_*\).

It remains to prove \cref{eq:partner-step} with \(\omega_+\). The proof of \cref{lem:partner-step} uses the rate only when it applies \cref{lem:recover-reserve} with \(\delta=\delta(iu)\) and \(h=h(iu)\) in the slot with remaining mass \(iu\). In this slot we apply the first claim with a cap that attains the maximum at \(v=iu\). The resulting rate is at least \(\omega_+(iu)\), and \(f(H)\ge0\).
\end{proof}

\begin{proof}[Proof of \cref{lem:strict-value-three}]
Here \(c=4\), \(b_3=20\), \(K=\frac{5077}{1500}\), \(cL=\frac43\), and \(\Psi_3=\frac{121}{100}\). We bound the quantities in \cref{eq:strict-factor} in the order in which they are defined.

We begin with \(A_3'\), \(J_3\), and \(l\). At \(p=3\) we have \(\xi_3=\frac12\). Thus \(A_3'\) is the integral of \(60t^3(1-t)^2(x_t-x_t^2)\), where \(x_t=\frac12\) for \(t\le1-2^{-1/3}\) and \(x_t=(1-t)^3\) afterwards. With \(y=1-t\) and \(d=2^{-1/3}\) this is
\[
 A_3'=60\int_0^d y^2(1-y)^3(y^3-y^6)\,dy+15\int_d^1y^2(1-y)^3\,dy
     =-\frac{23}{48}+\frac{81}{56}\,d-\frac{81}{88}\,d^2 ,
\]
where we used \(d^3=\frac12\) to reduce the higher powers of \(d\). Cubing the rational endpoints gives \(0.79370052598409<d<0.79370052598410\), and hence
\[
 0.08901442262<A_3'<0.08901442264 .
\]
\Cref{eq:schedule-large} is a rational expression for \(c=4\), and it gives
\[
 \mathcal L_4=\frac{1446531983443614799}{5734752219876556800},\qquad
 0.2522396657<\mathcal L_4<0.2522396659 .
\]
Therefore
\[
 0.00065923242<J_3=\frac{27A_3'\mathcal L_4}{760\,\Psi_3}<0.00065923244 .
\]
It remains to bound the logarithms in \(l_*\). For \(x>1\) and \(q=(x-1)/(x+1)\) the series of \(\log\frac{1+q}{1-q}\) gives
\[
 0<\log x-2\sum_{j=0}^{9}\frac{q^{2j+1}}{2j+1}\le\frac{2q^{21}}{21(1-q^2)} .
\]
We apply these bounds to \(x=4/(3+1/K)\), which gives \(s_0\), and to \(x=512KJ_3\) and \(x=2\), which give \(\log(KJ_3)=\log(512KJ_3)-9\log2\). The results are
\[
 0.19375161<s_0<0.19375162,\qquad -6.1051790<\log(KJ_3)<-6.1051789 .
\]
With \(l_*=1-L-s_0+(\log(KJ_3)+\tau)/(1+3K)\), \(L=\frac13\), and \(\tau=\frac43\) we obtain \(0.04510<l_*<0.04511\). Since \(l_*-l\le10^{-4}/(1+3K)<10^{-5}\), the length \(l\) lies between \(0.04509\) and \(0.04511\). By \cref{lem:schedule}, \(D_*\ge(1-10^{-4})J_3\).

The following table contains the constants of the extra interval in \cref{eq:early-parameters} for both classes, with truncated decimals.
\[
\renewcommand{\arraystretch}{1.12}
\begin{array}{l|cc@{\qquad}l|cc}
 &\text{parity}&\text{exchange}&&\text{parity}&\text{exchange}\\ \hline
 t&1/4&1/6&P_A&12.9176&3.6854\\
 a&27/64&125/216&\zeta&0.216131&0.314534\\
 k&97/48&1&h_*L_*&1035.66&287.65\\
 \theta&0.0062623&0.0331038&\beta&0.00381389&0.0137147\\
 b_*&1.154912&1.627038&\sigma&0.000799171&0.00396997\\
 C&8.245742&6.313857&g_*&0.000199832&0.000993480\\
 P_*&13.154912&19.627038&q_*&0.969704&0.921222
\end{array}
\]
For \(\theta\) the first entry of the minimum applies, because the second entry is above \(0.034\) for parity and above \(0.068\) for exchange systems. For \(\beta\) the first entry of the maximum applies, because \(C(1+1/l)\) is below \(192\) for parity and below \(147\) for exchange systems. The entries of the table therefore do not depend on \(l\).

We next bound the rate in \cref{eq:sharp-rate} from below. We use the single cap \(u=(3/4)^3=27/64\) for all slots, and we denote the three moments in \cref{eq:recovery-cap} by \(U^\circ,A^\circ,B^\circ\). Then \(X_u=27/64\) for \(t\le1/4\), and \(X_u=(1-t)^3\) afterwards. Integrating \(60t^3(1-t)^2\) times \(X_u\) and \(X_u-X_u^2\) on the two pieces gives
\[
 U^\circ=\frac{52839}{458752}<0.11518,\qquad
 A^\circ=\frac{114752511}{1291845632}>0.08882834617 .
\]
Since \(X_u\le27/64\) and \(\E X_u^2=U^\circ-A^\circ\),
\[
 B^\circ=2U^\circ+\E\frac{X_u^2}{1-X_u}
 \le 2U^\circ+\frac{64}{37}(U^\circ-A^\circ)<\frac{12}5U^\circ .
\]
The rate decreases with this cost, so replacing \(B^\circ\) by \(12U^\circ/5\) gives a lower bound on the rate. Write \(v=4s\). Then
\[
 \delta=\begin{cases}27v/760,&0\le v\le1/2,\\
 27(1+\psi(v))/1520,&1/2<v\le4/3,\end{cases}
 \quad b=\frac65(1+19\delta),\qquad
 \alpha_0=1-20\left(\frac34+\frac4{27}\right)\delta .
\]
Here \(b\) is the penalty in \cref{lem:recovery-charge} with \(z=6/5\) and \(b_3-1=19\), and \(\alpha_0=1-k_3\delta\) with \(k_3=20(\frac34+\frac4{27})\). Put \(B=M_1/(\lambda U^\circ)\) and \(A=M_0/U^\circ+B\). We have \(1/\lambda=49/2\) and \((\chi_0,\gamma_0)=(1,3)\) for parity, and \(1/\lambda=3\) and \((\chi_0,\gamma_0)=(3,6)\) for exchange. By \cref{lem:recovery-charge},
\[
 B=\begin{cases}49(2b-1)/2&\text{for parity},\\3(6b-1)&\text{for exchange},\end{cases}
 \qquad A=B+\gamma_0 b+\max\left\{\frac{36/5+3b}{\alpha_0},24\right\},
\]

We claim that \(N_0\ge N_1\) whenever \(\delta>0\). Clearing denominators in \cref{eq:recovery-rate} reduces this to
\[
 \alpha_0-h\ge U^\circ\delta(hA+57\delta B).
\]
On the first interval \(h=9(1-v)/10\), \(A\le83\), and \(B\le55\). With these upper bounds and \(U^\circ\) replaced by \(0.11518\), the left side minus the right side is a concave quadratic in \(v\). It is \(1/10\) at zero and exceeds \(0.037\) at \(1/2\). On the second interval \(h=0\), \(\alpha_0>0.4682\), \(\delta\le9/304\), and \(B\le67.375\), so the right side is below \(0.395\).

It follows that the rate is \(A^\circ\delta/(1+U^\circ\delta A)\). As a function of \(\delta\), \(A\) is convex since \(b\) is affine and \((36/5+3b)/\alpha_0\) has nonnegative second derivative. At the endpoints of the two increasing pieces of \(\delta\) we have the following upper bounds on \(A\).
\[
 \begin{array}{l|ccc}
 v&0&1/2&7/6\\ \hline
 \text{parity}&61.9&82.96&100.393\\
 \text{exchange}&49.8&59.52&69.393
 \end{array}
\]
Interpolate each row linearly in \(\delta\) and denote the result by \(\bar A\), keeping the last value for \(v\ge7/6\). By convexity \(\bar A\ge A\). With \(\mathcal D(v)=1+0.11518\delta\bar A\), the rate is at least \(A^\circ\delta/\mathcal D(v)\). The slope of \(\bar A\) in \(\delta\) is less than \(1700\) on each piece. The derivative of \(\delta/\mathcal D(v)\) in \(\delta\) therefore has positive numerator
\[
 1-0.11518\delta^2\bar A'\ge 1-0.11518(9/304)^2\cdot1700>0 .
\]
Since \(\delta\) is nondecreasing in \(v\), the function \(A^\circ\delta/\mathcal D(v)\) is a nondecreasing lower bound on \(\omega_u\) at our cap \(u\), and hence on the maximum over all caps. A nondecreasing lower bound is preserved by the infimum in \cref{eq:sharp-rate}. The substitution \(v=4s\) gives
\[
 R_*^+\ge A^\circ\int_0^{4/3} e^{-v}(1-v/4)\frac{\delta}{\mathcal D(v)}\,dv .
\]

We evaluate this integral on the three intervals between the points \(0,\frac12,\frac76,\frac43\). We replace \(A^\circ\) by \(0.08882834617\) and \(e^{-v}\) by \(\sum_{i=0}^{11}(-v)^i/i!\), a positive lower bound on this interval by Taylor's theorem. Put \(u=1-\mathcal D(v)/m\). We use
\[
 \frac{1}{\mathcal D(v)}
 =\frac{1+u+u^2+u^3}{m}+\frac{u^4}{\mathcal D(v)}
 \ge\frac{1+u+u^2+u^3}{m}.
\]
We take \(m=1.14\) for parity and \(m=1.10\) for exchange up to \(1/2\), and \(m=1.26\) and \(m=1.18\), respectively, afterwards. Integrating each polynomial term by term gives the following lower bounds in units of \(10^{-8}\).
\[
 \begin{array}{l|rrr|r}
 &[0,1/2]&[1/2,7/6]&[7/6,4/3]&\text{sum}\\ \hline
 \text{parity}&23862&38504&6444&68810\\
 \text{exchange}&24427&40879&6995&72301
 \end{array}
\]

The number \(\kappa_3\) in \cref{eq:strict-factor} increases with \(R_*^+\) and with \(D_*\), since \(q_*,g_*>0\) and \(D_*<1\). Substituting the last column, \(D_*\ge(1-10^{-4})J_3\), and the exact expressions for \(g_*\) and \(q_*\) from \cref{eq:early-parameters,eq:strict-factor} gives
\[
 \kappa_3^{\rm par}>1.4179\cdot10^{-7},\qquad \kappa_3^{\rm ex}>7.7962\cdot10^{-7}.
\]
The claim follows by substituting these bounds in \(M_3=4/(1+\kappa_3)\).
\end{proof}

\begin{proof}[Proof of \cref{lem:strict-size}]
For every \(p\ge3\), the proof of \cref{lem:entropy} bounds \(2\binom{3p}p A_p'/b_p\) between \(1/6\) and one. Since \(3/4<pb_p/(c(b_p-1))\le1\), \(1<\Psi_p\le121/100\), and \(252/1000<\mathcal L_c<79/200\), \cref{eq:schedule-large} and \cref{lem:schedule} give
\[
 \frac1{90\binom{3p}p}<D_*<\frac{9}{50\binom{3p}p}.
\]
We have \(1/3<a<1\) since \(t\le1/c\) and \((1+1/p)^p<e\).
We show that
\begin{equation}\label{eq:strict-parameters}
 \frac{t}{24p}\le\theta\le\frac{t}p,\qquad
 P_*\le\frac{7p}{6t},\qquad C\le3/t,\qquad
 \frac{t}{24p^2}\le\beta\le\frac{2t}{p^2}.
\end{equation}
The upper bounds on \(\theta\) and \(\beta\) are in \cref{lem:early-constants}. Since
\(k\le2+1/48\), \(d_0-a\le5/3\), and \(2ad_0t/p\le1/3\), we have
\(k(d_0-a)+2ad_0t/p\le4\).
Thus the first candidate for \(\theta\) is at least \(at/(8p)>t/(24p)\).
The second is at least \(p/(6\cdot61)\ge t/(24p)\) since \(1+1/l\le61\), \(p\ge3\), and \(t\le1/4\).
The bounds on \(P_*\) and \(C\) follow from \(b_*<2\) and \(p/t\ge12\).
Also \(P_A+\zeta\le P_*+1/4+1\le 2p/t\).
Since \(h_* L_*\le P_*/(2\theta)\le14p^2/t^2\), the denominator of \(\beta\) is at most
\[
 2p/t+\max\{14p^2/t^2,183/t\}\le 15p^2/t^2.
\]
Using \(c\ge2/(3t)\) gives \(\beta\ge 2t/(45p^2)>t/(24p^2)\).

Since \(\zeta>a/2>1/6\) and \(\beta C\le6/p^2\le2/3\), \cref{eq:strict-parameters,eq:early-lambda} give
\(1/(360cp^2)\le t/(240p^2)<\sigma<\beta\zeta<1/(cp^2)\).
For \(p\ge3\) we have \(\delta(s)\le \delta_1:=3p/(4c(b_p-1))\). Since \(\omega_+(s)\le A'_p\delta(s)\) and \(c\int_0^L e^{-cs}(1-s)\,ds\le1\), we obtain
\[
 R_*^+\le A'_p\delta_1\le \frac{3}{8\binom{3p}p},
\]
where the last inequality uses \(2\binom{3p}p A'_p\le b_p\) and \(p b_p\le c(b_p-1)\). In \cref{eq:strict-factor} decreasing \(R_*^+\) to \(D_*\) gives a lower bound on \(\kappa_p\), and the denominator is at least \(q_*\). Hence
\[
 D_*g_*\le\kappa_p\le \frac{R_*^+g_*}{q_*}=\frac{R_*^+\beta\zeta}c .
\]
Thus \(c-M_p=c\kappa_p/(1+\kappa_p)\) satisfies
\[
 D_*\sigma\le \frac{cD_*\sigma}{c-\sigma+D_*\sigma}
     \le c-M_p < R_*^+\beta\zeta .
\]

Inserting the bounds on \(D_*\), \(R_*^+\), \(\sigma\), and \(\beta\zeta\) proves \cref{eq:strict-large}.
\end{proof}

\section{Proof of \texorpdfstring{\cref{lem:finite-strict}}{the lemma} on finite precision with three intervals}\label{sec:precision-strict}

Let \(\tau=\min\{1,\varepsilon\}\), \(\gamma=\tau/(10^6 c^5)\), \(\nu=\gamma/(10^{20}c^5)\), \(\rho=\nu\), \(\eta=\gamma\), and
\(m=\lceil 2(r+20c^2)/\gamma\rceil\). We first replace the exact values in the last interval and in the sample by estimates, then bound the storage, and finally add the errors, including those from the prices and the random draws.

\subsection{Estimates in the last interval}

The searches of \cref{lem:augment-trial} use \(\xi=\gamma/(10r)\). Let \(\zeta_0=\xi/(100(r+1)^2)\). Every estimate in the last
interval uses \cref{lem:D-computation} with accuracy \(\zeta_0\).

The rule with estimates is as follows.
\begin{itemize}[itemsep=1pt,topsep=3pt]
\item Each search estimates the Shapley weights once on its initial set \(X\), adds \(\zeta_0\max_{x\in X}f(\{x\})\) to each estimate, and replaces negative numbers by zero. It uses these weights throughout, with the stopping threshold \(\xi M/(2r)\) in place of \(\xi M/r\), and it stops after \(\lceil2r^2/\xi\rceil\) accepted moves in any case.
\item The score of a candidate \(S'\) is the estimated change of \(f+\delta D\) minus \(\delta\zeta_0\) times the sum of the largest singleton values in \(S\) and in \(S'\), where an empty maximum is zero.
\end{itemize}

For the analysis we fix independent sequences of random bits for each slot and each arriving record, and another sequence for the trials on the pool alone. In the \emph{auxiliary run} we replace each estimate that fails by the exact quantity. With the sequences fixed, every score in the auxiliary run is a function of the history and the single candidate.
The estimates then change the comparison in each slot by a term of order \(r\zeta_0W\).

\begin{lemma}[Estimated scores]\label[lemma]{lem:finite-scores}
In the auxiliary run, \cref{lem:augment-trial} holds with the true Shapley weights. \Cref{eq:partner-step} holds with an additional loss of \(8r\zeta_0W\) inside the parentheses. The latter decreases the bound \cref{eq:partner-end} by at most \(8r\zeta_0<\gamma\).
\end{lemma}
\begin{proof}
Consider one search, and let \(M\) be the singleton maximum in \cref{lem:augment-trial}. The estimates have error at most \(\zeta_0M\), so the weights that the search uses are upper bounds on the true weights with error at most \(2\zeta_0M\) each. The penalty in \(\Psi\) is \(b\) times the weight of the deleted records of \(V_0\). A step changes this set by at most \(r\) records, so the changes of \(\Psi\) computed with the two kinds of weights differ by at most
\[
 2br\zeta_0M\le\frac{5r\,\xi M}{100(r+1)^2}\le\frac{\xi M}{2r},
\]
where \(b\le\frac{21}{10}\) as in the proofs of \cref{lem:schedule-rate-late,lem:schedule-two}. When the search stops because no step increases the computed \(\Psi\) by more than \(\xi M/(2r)\), no step therefore increases the true \(\Psi\) by more than \(\xi M/r\). Since \(0\le\Psi\le rM\) for the computed weights and every step increases \(\Psi\) by more than \(\xi M/(2r)\), there are fewer than \(2r^2/\xi\) steps, so the search always stops for this reason. The proof of \cref{lem:augment-trial} also uses \(bw_X(X\setminus V_0)\le g\). This holds because the computed \(\Psi\) is nonnegative and the computed weights are upper bounds. Hence both assertions of the lemma hold with the true weights.

For the scores, the estimates of \(D(S)\) and \(D(S')\) have errors of at most \(\zeta_0\) times the respective singleton maxima. The score of a candidate is therefore at most the true change of \(\Phi=f+\delta D\). It is smaller than this change by at most \(2\delta\zeta_0\) times the sum of the two maxima, which is at most \(4\zeta_0W\).

We now follow the proof of \cref{lem:partner-step}. The independence of the labels requires that every score is a function of the history and one candidate. The bound on \(\E_iG_i\) requires that the actual gain \(G_i\) is at least the winning score. Both hold. In \cref{lem:recovery-charge} we use the true changes of \(\Phi\) for the candidates that the algorithm forms. The proof there uses only the inequalities of \cref{lem:augment-trial} and the bounded trials. Each true maximum \(g_o\) or \(\Delta_0\) exceeds the computed maximum by at most \(4\zeta_0W\). The definition of \(R\) in \cref{eq:recover-RG} contains \(|T|+2|A|\le2r\) such maxima, so the total loss is at most \(8r\zeta_0W\).

In \cref{eq:partner-step} this loss is multiplied by \(ua_i^*\), and \(u\sum_ia_i^*\le L\le1\). It costs at most \(8r\zeta_0=\frac{8r\xi}{100(r+1)^2}<\gamma\) in \cref{eq:partner-end}.
\end{proof}

We next bound the number of estimates. The algorithm enumerates the trials at most once for each arrival and once for each slot. The bounded trials have at most \(p+1\) insertions and \(p(p+1)\) deletions, so there are at most \((n+1)^{(p+1)^2}\) of them per enumeration. The searches have at most \((n+1)^p\) starting sets, and each search estimates one vector of weights and evaluates its final candidate. With the estimates for the current solutions, the number of calls is at most
\[
 N_*=100(m+n+1)^2(n+1)^{4(p+1)^2},
\]
also with a storage cap. We use the failure probability \(\gamma/N_*\) for each call. By a union bound, the actual run agrees with the auxiliary run except with probability at most \(\gamma\). Since the returned value lies in \([0,W]\), this costs at most \(\gamma\).

\subsection{Estimates in the sample and storage}

For the modified seed of \cref{sec:early}, the algorithm estimates the expected marginal \(\E f(e\mid Q_t)\) in \cref{eq:biased-comparison}. If \(f(\{e\})=0\), the estimate is zero. Otherwise the marginal divided by \(f(\{e\})\) lies in \([0,1]\). Its estimate \(\widehat n\) is the mean of
\[
 n_0=\left\lceil8r^2\eta^{-2}\log(2N_*/\gamma)\right\rceil
\]
independent observations, each rounded down to a multiple of \(2^{-\lceil\log_2(2r/\eta)\rceil}\le\eta/(2r)\) before the summation. We use the endpoints
\[
 \widehat n^-=\max\{0,\widehat n-\eta/r\},\qquad \widehat n^+=\min\{1,\widehat n+\eta/r\} .
\]
The score \(\underline m(e,Q)\) is \cref{eq:biased-comparison} with the expected marginal replaced by \(\widehat n^-f(\{e\})\). The algorithm uses it to choose the winners of the sample and to round their scores up to the thresholds \(a_j\). A later record passes the filter at position \(j\) if
\begin{equation}\label{eq:finite-filter}
 \underline m(e,S_{<j})>a_j+2\eta f(\{e\})/r .
\end{equation}
The upper estimate \(\widehat z_s\) in \cref{eq:early-price} uses \(\widehat n^+f(\{s\})\) in place of \(n_s^S\) in \cref{eq:early-z}.
With high probability all these estimates are accurate, and the errors allowed in \cref{sec:early} cover them.

\begin{lemma}[Estimated comparisons]\label[lemma]{lem:finite-sample}
Except with probability at most \(\gamma\), every estimate in the sample and in the filter differs from \(\E f(e\mid Q_t)/f(\{e\})\) by at most \(\eta/r\) for \(f(\{e\})>0\), and it satisfies
\begin{equation}\label{eq:finite-lower}
 m(e,Q)-2\eta f(\{e\})/r\le\underline m(e,Q)\le m(e,Q) .
\end{equation}
In this case the assumptions on the errors in \cref{sec:early} hold.
\end{lemma}
\begin{proof}
By Hoeffding's inequality, the mean of \(n_0\) observations in \([0,1]\) has an error above \(\eta/(2r)\) with probability at most
\[
 2\exp\left(-2n_0\frac{\eta^2}{4r^2}\right)
 \le2\left(\frac{\gamma}{2N_*}\right)^4\le\frac\gamma{N_*} .
\]
Rounding adds at most \(\eta/(2r)\), so the total error is at most \(\eta/r\) except with this probability. There are at most \(n(r+1)\) estimates, one for each comparison in the sample and one for each record and position in the filter, since the extra slots reuse the stored numbers \(\widehat z_s\). Their total failure probability is at most \(\gamma\).

If the error is at most \(\eta/r\), then \(\widehat n^-\) is at most the true number and is smaller by at most \(2\eta/r\). Since \(\beta\le1\), this gives \cref{eq:finite-lower}. In the same way \(z_s\le\widehat z_s\le z_s+2\eta f(\{s\})/r\le z_s+2\eta W/r\), as required for \cref{eq:early-payment}. The winning score \(\underline m\) is at most the exact score of the winner. If a record \(e\) fails the filter, then at every feasible test
\[
 m(e,S_{<j})\le\underline m(e,S_{<j})+2\eta f(\{e\})/r\le a_j+4\eta f(\{e\})/r\le a_j+4\eta W/r .
\]
These are the assumptions stated before \cref{lem:early-blocked}.
\end{proof}

The storage bound needs a separate argument, because the estimated scores are not monotone in the prefix.

\begin{lemma}[Storage with estimated scores]\label[lemma]{lem:finite-storage}
In the auxiliary run, in which every estimate satisfies \cref{eq:finite-lower}, the bound of \cref{lem:historical-storage}(i) on the number of stored records holds for the filter \cref{eq:finite-filter}.
\end{lemma}
\begin{proof}
We follow the proof in \cref{app:historical-storage}. We fix the random bits of the estimates separately for each record and position before its label is revealed. At position \(j\) we order the records that have not arrived by \(\mu(e)=\underline m(e,S_{<j})\) if \(S_{<j}+e\) is feasible, and set \(\mu(e)=0\) otherwise. This order does not depend on the remaining labels. With the overall probability in that proof, fewer than \(h\) of the records that arrive later have \(\mu(e)>a_j\).

Suppose that positions \(j<j'\) have the same threshold \(a\), and that a later record \(e\) passes at \(j'\). By down-closure \(S_{<j}+e\) is feasible. The exact score \(m\) does not increase when the prefix grows, so \cref{eq:finite-lower,eq:finite-filter} give
\[
 \underline m(e,S_{<j})\ge m(e,S_{<j})-\frac{2\eta f(\{e\})}r\ge m(e,S_{<j'})-\frac{2\eta f(\{e\})}r
 \ge\underline m(e,S_{<j'})-\frac{2\eta f(\{e\})}r>a .
\]
Thus \(e\) is one of the fewer than \(h\) records with \(\mu(e)>a\) at the first position with threshold \(a\). Hence fewer than \(h\) records pass for each distinct threshold, and the rest of the proof applies.
\end{proof}

By \cref{lem:finite-storage} the storage cap changes the output with probability at most \(\gamma\). The three intervals store at most \(3m\) further arrivals, one winner per slot, and these do not affect the filter. For each record of the pool the algorithm stores its first slot, including records that pass the filter without winning. It keeps at most \(r\) indices for \(B_{\rm end}\) and compares the value of \(B_{\rm end}\) with that of the final solution by two exact queries. Beyond the pool, only one arrival, the current best trial, and the working sets of one search are needed at a time.

\subsection{Total error}

The losses of the three intervals add up to less than \(31\gamma\).

\begin{proof}[Proof of \cref{lem:finite-strict}]
We have \(\eta\le1/(100c)\), \(\rho\le1/2\), and \(m\ge\max\{r,10c\}\), so \cref{lem:strict-end} applies in the auxiliary run. We bound the errors in \cref{eq:strict-end}. Since \(5r+20c^2+4\le5(r+20c^2)\) and \(m\ge2(r+20c^2)/\gamma\),
\[
 (c+3)\rho+21\eta+r\xi+\frac{5r+20c^2+4}m
 \le\gamma+21\gamma+\frac\gamma{10}+\frac{5\gamma}2<25\gamma .
\]
The other losses are the following.
\begin{itemize}[itemsep=1pt,topsep=3pt]
\item The estimated scores cost at most \(\gamma\) by \cref{lem:finite-scores}, and the failures of the two kinds of estimates cost at most \(\gamma\) each.
\item Only the first main interval uses the prices of \cref{eq:price}. We round them as in \cref{sec:precision-new}, with a power of two \(\zeta_1\le\gamma/(m+pr+1)\) in place of \(\zeta\). By \cref{lem:finite-prices} this costs at most \(\gamma\).
\item The storage cap costs at most \(\gamma\).
\item We round the probabilities of all random draws, including the draws with probability \(t\) for the sampled prefixes and the multinomial sampler for the common refinement of all phases and slots. The number of draws is polynomial for fixed \(p\). If each draw differs from the exact one with probability at most \(\gamma\) divided by this number, the total cost is at most \(\gamma\).
\end{itemize}
The sum is less than \(31\gamma\le30c\gamma\).

The coefficients in \cref{eq:price-discrete} are recomputed as in \cref{sec:precision-new}, and each stored score uses a singleton value and a grid index. By \cref{lem:D-computation} each estimate needs \(O(r+p)\) counters and values. The estimate \(\widehat n\) needs one counter and one accumulated value. With the storage bound this gives \(\widetilde O(r\operatorname{poly}(p,1/\varepsilon))\) words on every execution.
\end{proof}

\section{Proofs for the groups of layers and the moving interval}\label{app:groups}

This appendix proves \cref{lem:stage-events,lem:stage-alternative} on the comparison run and \cref{lem:five-levels,lem:two-levels} on the parameters for the groups. It also proves the upper bound on \(D_\circ\) in \cref{lem:window-length}.

\begin{proof}[Proof of \cref{lem:stage-events}]
\emph{Part (i).} An individual layer has at least \(N\) records, and each of them arrives in a given interval independently with probability \(1/L\). The size of a cell therefore has a mean \(\bar n\ge N/L\) and a variance of at most \(\bar n\). By Chebyshev's inequality it is below \(\bar n/2\) with probability at most \(4/\bar n\le4L/N\). A union bound over the \(\Lambda L\) cells shows that every cell has at least \(N/(2L)\) records except with probability \(4\Lambda L^2/N\).

A layer of level \(j\) with count parameter \(M\) has \(pu_jM\le pUM\) grouped records. The number of them that arrive in a given interval has mean and variance at most \(pUM/L\le\xi M/4\). To reach \(\xi M\) it must exceed its mean by at least \(\frac34\xi M\), which has probability at most \(\frac{\xi M/4}{(3\xi M/4)^2}=\frac4{9\xi M}\). Summing over the cells gives at most \(\Lambda L/(\xi M_-)\).

\emph{Part (ii).} The slots that are allowed at a given time are determined by the time alone. Whether a slot has a visible arrival by time \(t\) therefore depends only on the arrival times of its own \(p\) records, and these events are independent for different slots. The number of slots with a visible arrival in a layer with count parameter \(M\) has a variance of at most \(UM\). By Chebyshev's inequality, \(R(t)\) deviates from its mean by more than \(\xi\) with probability at most \(U/(\xi^2M)\). There are two families of slots, \(L\) times, and \(\Lambda\) layers, which gives the first term in \cref{eq:stage-risk}.

\emph{Part (iii).} By \cref{lem:recover-names} at the \(L\) ends of the intervals, fewer than \(h\) distinct earlier names are used after each of them, except with probability \(L A(s,n,C)\). Consider a cell with at least \(N/(2L)\) records. At most \(pUM_+\) of them are grouped, so at least \(N/(4L)\) of them are not visible for large \(n\). 

We apply \cref{lem:special-used} to the set of the records of the cell that are not visible. As in the proof of \cref{lem:layer-agreement}, the hidden label of a record consists of its slot, or a symbol for an ungrouped record, together with its good flag, and a label is special if the record is grouped or good. The comparison run treats these records as ungrouped during the interval of their arrival and uses the hidden label of a record afterwards only once the record occurs in a request. A permutation of the hidden labels does not change which records are visible, so the assumptions of the lemma hold. A layer of level \(j\) with count parameter \(M\) has \(pu_jM\) grouped records and at most \(\kappa e_jM\) ungrouped good ones. Together these are at most \(pH_jM\le pH_+M\) records. With \(N_0=N/(4L)\), the expected number of special labels among the first \(h\) records that are used after the interval is at most \(h\,pH_+M\cdot4L/N\).

By Markov's inequality, applied to the sum over the \(L\) cells of a layer, and a union bound over the layers, the number of such records exceeds \(\xi M\) in some layer with probability at most \(4\Lambda L^2hpH_+/(\xi N)\). If this does not happen and fewer than \(h\) names are used after each cut, then all records that the statement counts have been included.
\end{proof}

\begin{proof}[Proof of \cref{lem:stage-alternative}]
Consider a request \(S\) and a layer of level \(j\) with count parameter \(M\). Let \(A\) be the set of the records of \(S\) in this layer that are ungrouped or lie in a slot with at least two records of \(S\). The alternative requires that all records of \(A\) are good. The records outside \(A\) lie alone in their slots, so there are at most \(P(u_j)M\) of them, and
\begin{equation}\label{eq:stage-shared}
 |A|\ge(s-P(u_j))M .
\end{equation}

\emph{Part (i).} If the ordinary test at \(z_j\) fails, then \(s-P(z_j)>H_j-z_j\). Since \(P(u_j)-P(z_j)\le u_j-z_j\), it follows that \(s-P(u_j)>H_j-u_j=e_j\), and \cref{eq:stage-shared} gives \(|A|>e_jM\ge e_-M_-\).

The slot assignments, names, arrival times, and coins of the algorithm determine the comparison run and hence the set \(A\) for each request and layer. Conditional on the slot assignment, the comparison run uses no good flags, so their conditional distribution is unchanged. In each interval of the grid the fraction \(\kappa/p\) of the grouped records is good. Among the ungrouped records of the layer the fraction is at most \(\kappa e_jM/(N-pUM)\), which is below \(\kappa/p\) for large \(n\), because \(M=O(\log n)\). Within each of these classes the good records form a uniform subset of fixed size, and the classes are independent. If a class has \(b\) records and \(g\le\kappa b/p\) of them are good, then \(a\) given records of the class are all good with probability
\[
 \prod_{i=0}^{a-1}\frac{[g-i]_+}{b-i}\le\left(\frac gb\right)^a\le\left(\frac\kappa p\right)^a .
\]
Multiplying over the classes, all records of \(A\) are good with probability at most \((\kappa/p)^{|A|}\le(\kappa/p)^{e_-M_-}\). A union bound over the \(Q(n)+1\) requests, including the output, and over the \(\Lambda\) layers proves the claim.

\emph{Part (ii).} We first bound the number of repeated visible arrivals. Let \(V\) be the number of visible arrivals of the layer in the whole pass, and let \(R\) be the number of its slots with a visible arrival, both divided by \(M\). A slot that is allowed from time \(\sigma\) on has \(p(1-\sigma)\) visible arrivals in expectation, and it has at least one with probability \(1-\sigma^p\). By \cref{lem:stage-occupancy}, the times at which the slots are allowed converge to the recognition times, except for slots of total weight tending to zero, and each slot has at most \(p\) arrivals. Hence \(\E(V-R)\) converges to
\[
 \int_{\text{slots of level }j}\bigl(p(1-\sigma)-1+\sigma^p\bigr)\,d\mu
 =\int_{\text{slots of level }j}\bigl(p(1-\sigma)+\sigma^p\bigr)\,d\mu-u_j ,
\]
uniformly in the copies. By \cref{eq:tree-repeats} the limit is less than \(H_j-u_j=e_j\). There is thus a number \(\omega>0\) such that \(\E(V-R)\le e_j-3\omega\) in every layer if the error parameters are sufficiently small.

The number \((V-R)M\) is a sum of independent contributions of at most \(UM\) slots, each in \([0,p]\), so its variance is at most \(p^2UM\). By Chebyshev's inequality and a union bound, every layer satisfies
\begin{equation}\label{eq:stage-repeats}
 V-R\le e_j-2\omega
\end{equation}
except with probability \(\Lambda p^2U/(\omega^2M_-)\). The layer has \(\kappa u_jM+\kappa e_jM=\kappa H_jM\) good records. The number of them that arrive in a given interval has mean and variance at most \(\kappa H_+M/L\). For \(L\ge2\kappa H_+/\omega\) the mean is at most \(\omega M/2\), and Chebyshev's inequality shows that more than \(\omega M\) good records arrive in this interval with probability at most \(4\kappa H_+/(L\omega^2M)\). Summing over the intervals and layers gives at most \(4\Lambda pH_+/(\omega^2M_-)\).

Outside these events and those of \cref{lem:stage-events}, let the layer pass under the alternative. We show that it passes the ordinary test at \(u_j\) and hence at \(z_j\). For a set \(S'\) of records of the layer let \(\phi(S')\) be the number of its records minus the number of slots that meet it. Adding a record to \(S'\) increases \(\phi\) by zero or one. Removing a record that is alone in its slot does not change \(\phi\), so
\[
 (s-P(u_j))M=\phi(S)=\phi(A) .
\]
All records of \(A\) are good. Those that are not visible and arrived in the current interval number at most \(\omega M\). Those that are not visible and arrived earlier number at most \(\xi M\) by \cref{lem:stage-events}(iii). The visible records of \(A\) belong to the set of all visible arrivals of the layer, on which \(\phi\) equals \((V-R)M\). Since \(\phi\) does not decrease when records are added, \cref{eq:stage-repeats} gives
\[
 s-P(u_j)\le(e_j-2\omega)+\omega+\xi\le e_j=H_j-u_j .
\]
This is the ordinary test at \(u_j\).
\end{proof}

\begin{proof}[Proof of \cref{lem:five-levels}]
Put \(g_0=u_0=1\) and, for \(1\le j\le4\), \(g_j=0\) and \(u_j=pd_j\). With \(d_*=(U-1)/p-0.96\) we choose
\begin{equation}\label{eq:tree-p}
\begin{array}{c|cccc}
 j&1&2&3&4\\ \hline
 d_j&0.280&0.325&0.355&d_*\\
 D_j&0.330&0.415&0.481&0.520\\
 r_j&0.843&0.780&0.733&1.85\,d_*
\end{array}
\end{equation}
The first three numbers \(d_j\) sum to \(0.96\), so \(\sum_ju_j=1+p(0.96+d_*)=U\). By \cref{eq:V-bounds}, \(U-1\ge p+1-\frac1{p+1}\), and hence \(d_*>0\). For \(p=3\) the bound \(U<4.800613\) in the proof of \cref{lem:values-three} gives \(d_*<0.308\), and for \(p\ge4\) the bound \(U\le p+2\) gives \(d_*\le\frac{p+1}p-0.96\le0.29\). In particular \(r_4<1\). We choose every \(H_j\) slightly larger than \(u_j\). Then \cref{eq:tree-base} holds because \(H_0-g_0=e_0<pe_0\), and \cref{eq:tree-width} holds because \(W_j=u_j=pd_j\). In the limit \(\sum_jH_j=U\).

We next check \cref{eq:tree-credit}. The second inequality holds in every column by inspection, where \(r_4D_4=0.962\,d_*<d_*\). In the limit \(H_j=u_j\), \cref{eq:tree-C} becomes
\[
 C_0=1-\frac1p,\qquad
 C_j=r_j C_{j-1}+(p-2)d_j-\frac{d_j-r_jD_j}p .
\]
The numbers \(C_0,\ldots,C_3\) increase with \(p\), because \(r_j\) and \(d_j\) do not depend on \(p\) for \(j\le3\) and \(r_jD_j<d_j\). Substituting \(p=3\) gives
\[
 C_0\ge\tfrac23,\qquad C_1>0.8413,\qquad C_2>0.9807,\qquad C_3>1.073 .
\]
The four numbers \(r_j(C_{j-1}-D_j)\) then exceed \(d_j\). For \(j=1,2,3\) they are above \(0.2838\), \(0.3325\), and \(0.3662\), and for \(j=4\) the claim follows from \(1.85(1.073-0.520)>1\). These inequalities are strict and persist when the \(H_j\) are slightly larger than \(u_j\).

It remains to check \cref{eq:tree-time}. Fix \(j\), and let \(q=\sum_{1\le i<j}d_i\) and \(w=1-t_j\). The slots of the earlier levels outside the final intervals consist of the slots of level zero, of weight one, which are recognizable from the start, and of slots of weight \((p-1)d_i\) in each level \(1\le i<j\). The latter become recognizable one after the other while \(V\) increases from \(1\) to \(1+(p-1)q\). The slot at position \(x\in[0,(p-1)q]\) in this order has the recognition time \(\sigma\) with \(V(\sigma)=1+x\), and the lower bound in \cref{eq:V-bounds} gives \(\sigma\le\frac{x}{p+1}+\frac1{(p+1)^2}\). Since \(\rho_{ij}\le1\),
\begin{equation}\label{eq:tree-integral}
 M_j^*\le w^p+\int_0^{(p-1)q}
 \left(w+\frac{x}{p+1}+\frac1{(p+1)^2}\right)^p dx
 \le w^p+\left(w+\frac{(p-1)q}{p+1}+\frac1{(p+1)^2}\right)^{p+1},
\end{equation}
where the second term is absent for \(j=1\).

To bound \(w\), we use that \cref{eq:tree-start} gives \(V(1)-V(t_j)=\frac{U-1}p-q\). By \cref{lem:density}, \(V'\ge p\), so \(pw\le\frac{U-1}p-q\). The upper bound on \(V(t_j)\) in \cref{eq:V-bounds} gives \((p+1)w\le p+2-V(t_j)\). Hence
\begin{equation}\label{eq:tree-w}
 w\le\min\left\{\frac1p\left(\frac{U-1}p-q\right),\
 \frac1{p+1}\left(p+2-U+\frac{U-1}p-q\right)\right\}.
\end{equation}

Let \(p=3\), where \(3.8<U-1<3.801\). For \(j=1,2,3,4\) we have \(q=0\), \(0.280\), \(0.605\), and \(0.960\), and \cref{eq:tree-w} bounds \(w\) by \(\frac{11}{30}\), \(\frac{89}{300}\), \(0.2155\), and \(0.103\). With these bounds, \cref{eq:tree-integral} shows that \(M_j^*\) is below \(0.050\), \(0.089\), \(0.124\), and \(0.175\), respectively. The numbers \(D_j-d_j\) are at least \(0.050\), \(0.090\), \(0.126\), and \(0.212\), which proves \cref{eq:tree-time}.

Let \(p\ge4\). Since \(U-1\le p+1\), \cref{eq:tree-w} gives \(w\le\frac{1-q}p+\frac1{p^2}\), and in particular \(w^p\le(5/16)^4<0.01\). For \(j=1\) this proves \cref{eq:tree-time}. For \(j\ge2\) let
\[
 \bar b=\frac{1-q}p+\frac1{p^2}+\frac{(p-1)q}{p+1}+\frac1{(p+1)^2}
\]
be the resulting bound on the base of the second term in \cref{eq:tree-integral}.
\begin{itemize}[itemsep=1pt,topsep=3pt]
\item For \(q=0.280\) we have \(\bar b\le q+\frac{1-q}4+\frac1{16}+\frac1{25}<0.563\), and \(M_2^*\le0.01+0.563^5<0.090=D_2-d_2\).
\item For \(q=0.605\) we have \(\bar b\le q\). Multiplying by \(p+1\) shows that this is equivalent to
\[
 (1-q)\Bigl(1+\frac1p\Bigr)+\frac{p+1}{p^2}+\frac1{p+1}\le2q ,
\]
whose left side is at most \(1.01\) for \(p\ge4\). Hence \(M_3^*\le0.01+0.605^5<0.126=D_3-d_3\).
\item For \(q=0.960\) we have
\[
 (p+1)(1-\bar b)=(p+1)(1-q)+2q-(1-q)\Bigl(1+\frac1p\Bigr)-\frac{p+1}{p^2}-\frac1{p+1}>1.55 .
\]
The left side increases with \(p\), so it suffices to substitute \(p=4\). Therefore \(\bar b^{\,p+1}\le e^{-(p+1)(1-\bar b)}<e^{-1.55}<0.22\), and \(M_4^*<0.23\le D_4-d_*\).
\end{itemize}
This proves \cref{eq:tree-time} in all cases.

\end{proof}

The remaining proofs are for \(p=2\), where \(V\) is elementary. Differentiating \(V=1+k*V\) with \(k(t)=2(1-t)\) twice gives \(V''=2V'-2V\), with the initial values \(V(0)=1\) and \(V'(0)=2\). Hence
\begin{equation}\label{eq:tree-two}
 V(t)=e^t(\cos t+\sin t),\qquad I_2=\int_0^1V(t)\,dt=e\sin1 .
\end{equation}

To check the parameter inequalities by rational arithmetic, we use the Taylor expansion at zero. Let \(y_0=1\), \(y_1=2\), and \(y_{i+2}=2y_{i+1}-2y_i\), so that \(y_i=V^{(i)}(0)\). We approximate \(V(t)\) and \(V'(t)\) by \(\sum_{i=0}^{17}y_it^i/i!\) and \(\sum_{i=0}^{17}y_{i+1}t^i/i!\). By \cref{eq:tree-two} the derivative of order \(j\) is at most \(\sqrt2\,e\,2^{j/2}\le4\cdot2^j\) in absolute value on \([0,1]\). Taylor's theorem then bounds both errors by \(4\cdot2^{19}/18!<10^{-9}\). For a polynomial \(\Theta(t)=\sum_{k=0}^2q_kt^k\) with \(|\Theta|\le1\) on \([0,b]\subseteq[0,1]\), integrating each monomial gives
\begin{equation}\label{eq:tree-sum}
 \left|\int_0^b \Theta(x)V'(x)\,dx-
 \sum_{i=0}^{17}\sum_{k=0}^2
 \frac{q_k y_{i+1}b^{i+k+1}}{i!(i+k+1)}\right|<10^{-9}.
\end{equation}

\begin{proof}[Proof of \cref{lem:two-levels}]
By \cref{eq:tree-two}, \(V'(x)=2e^x\cos x\). Put
\[
 b=\frac{13}{25},\qquad h=V(b)-1,\qquad z=\int_0^b(2x-x^2)V'(x)\,dx .
\]
The Taylor bounds and \cref{eq:tree-sum} give
\[
\begin{gathered}
 1.295<h<1.296,\qquad 0.588<z<0.589,\\
 3.756049<V(1)<3.756050,\qquad 2.28735<I_2<2.28736,\qquad V(0.84)<3.271 .
\end{gathered}
\]

At level zero take \(g_0=z\) and \(u_0=z+h\). The first \(z\) units of slots are recognizable at time zero, the remaining \(h\) during \([0,b]\). Thus \cref{eq:tree-repeats} has right side
\[
 2z+\int_0^b\bigl(2(1-x)+x^2\bigr)V'(x)\,dx=2z+2h-z=z+2h .
\]
We take \(z+2h\) as the limiting value of \(H_0\). Then \(e_0=h\) in the limit, and \cref{eq:tree-base} holds with equality. It becomes strict when \(H_0\) increases.

At level one we take \(g_1=1-z\) and \(u_1=V(1)-u_0\), so \(W=u_1-g_1=V(1)-1-h\) lies between \(1.460\) and \(1.462\). The final interval has length \(0.48\), so \(\bar c_1=u_1-0.48\). In the copy at \(\theta\) let the limiting value \(H_1(\theta)\) be equal to the integral in \cref{eq:tree-repeats}, and define
\begin{equation}\label{eq:tree-dtheta}
 d_1(\theta)=\frac{g_1+2W-H_1(\theta)}2 .
\end{equation}
Then \(e_1=H_1(\theta)-u_1=W-2d_1(\theta)\) in the limit, and \cref{eq:tree-width} holds after \(H_1\) increases slightly, provided that \(0<d_1(\theta)<\frac W2\).

We compute the averages over \(\theta\). Averaged over the copies, the weight of the slots with recognition time at most \(t\) is \(V(t)\). In the final interval this follows from \cref{eq:tree-turn}, since the fraction of the copies that have advanced equals the fraction of the interval that \(V\) has traversed. The integral of \(2(1-\sigma)\) over all slots is therefore \(2\int_0^1V(t)\,dt=2I_2\). The integral of \(\sigma^2\) is the expected weight of the slots that receive no arrival after their recognition, which is \(V(1)-(k*V)(1)=1\). Hence
\[
 \overline H=1+2I_2,\qquad
 \int_0^1 d_1(\theta)\,d\theta=\frac{g_1+2W-(1+2I_2-z-2h)}2=V(1)-1-I_2 .
\]

We next bound \(d_1(\theta)\) in every copy. Since \(V(1)-0.48>V(0.84)\), the final interval begins at a time \(t_1>0.84\). Only the contribution of the final interval to \(H_1(\theta)\) depends on \(\theta\). It is \(0.48\bigl(1+(1-\sigma)^2\bigr)\) with \(0\le1-\sigma<0.16\), so \(H_1(\theta)\) varies by at most \(0.48\cdot0.16^2\), and \(d_1(\theta)\) differs from its mean by at most \(0.24\cdot0.16^2<0.0062\). The mean lies between \(0.4686\) and \(0.4688\). Hence \(0.462<d_1(\theta)<0.475<0.48\), so \(\bar c_1<c_1\) and \(d_1(\theta)<W/2\).

Take \(D_1=0.77\) and \(r_1=0.59\). In the limit \(C_0=\frac{H_0}2=\frac z2+h>1.589\), so
\[
 r_1(C_0-D_1)>0.59(1.589-0.77)>0.483>d_1(\theta),\qquad r_1D_1=0.4543<d_1(\theta) ,
\]
which is \cref{eq:tree-credit}. For \cref{eq:tree-time}, the slots of level zero give
\[
 M_1^*\le 0.16^2z+\int_0^b(0.16+x)^2 V'(x)\,dx<0.291
\]
by \cref{eq:tree-sum}, and \(M_1^*+d_1(\theta)<0.766<D_1\).
Increasing \(H_0\) and \(H_1(\theta)\) slightly with \(d_1(\theta)\) fixed makes all inequalities strict, including \cref{eq:tree-repeats}.
\end{proof}

\begin{proof}[Proof of the upper bound in \cref{lem:window-length}]
Let \(a=403911/10^6\), \(D=V(a)\), and \(b=691861451/10^9\), and write \(k(u)=2(1-u)\). We take \(W(t)=V(t)\) for \(t\le a\). There \(W(t)\le D\), and \cref{eq:window-time} holds with equality by \cref{eq:slot-renewal}. For \(t\ge a\) we write \(W(t)=D+F(t)\), where \(F\) increases from zero to at most \(D\). Then \(b(t)=F(t)\) in \cref{eq:window-time}. We first derive the inequality that \(F\) must satisfy.

The slots in \((0,D]\) have recognition times given by \(V\), and their expected occupied length at \(t\ge a\) is
\[
 \int_0^D R_t(x)\,dx=D-1+V'(a)(t-a)-D(t-a)^2 .
\]
Indeed, \(R_t(x)=1-(1-t+\sigma(x))^2\) is quadratic in \(t\) with leading coefficient \(-1\), so the integral is quadratic with leading coefficient \(-D\). At \(t=a\) its value is \((k*V)(a)=V(a)-1=D-1\). For \(t\le a\) the integral of \(R_t\) over \((0,V(t)]\) is \(V(t)-1\), and a slot has \(R_t(x)=0\) at the time when it enters. The derivative at \(a\) is therefore \(V'(a)\). By \cref{eq:window-indicator} the slots above \(D\) contribute \(\int_a^tk(t-u)F(u)\,du=2\int_a^t(1-t+u)F(u)\,du\).

The integral in \cref{eq:window-time} runs over the slots in \((F(t),D+F(t)]\). It equals the sum of these two contributions minus the integral of \(R_t\) over \((0,F(t)]\). Inserting this in \cref{eq:window-time} and subtracting \(D+F(t)\) on both sides gives the equivalent condition
\begin{equation}\label{eq:window-check}
 \int_0^{F(t)}R_t(x)\,dx
 \ge V'(a)(t-a)-D(t-a)^2+2\int_a^t(1-t+u)F(u)\,du .
\end{equation}

The recognition time of the slot at position \(F(t)\) is zero for \(F(t)\le1\) and positive afterwards. We therefore use one polynomial until \(F\) reaches one and another polynomial afterwards. Put
\[
 F(t)=
 \begin{cases}
 P((t-a)/(b-a)), &a\le t\le b,\\
 Q((t-b)/(1-b)), &b\le t\le1 .
 \end{cases}
\]
A third polynomial \(J\) will bound \(V^{-1}(1+x)\) from above on \([0,1]\). The entries of the following table are the coefficients of the indicated powers multiplied by \(10^9\).
\[
\begin{array}{c|rrr}
 j & P & Q & J\\ \hline
 0 &0&1000000000&85\\
 1 &1230234599&919519055&499998874\\
 2 &-358425371&57838509&-124962073\\
 3 &189569035&-11024055&62114026\\
 4 &-96673734&-1067253&-32033717\\
 5 &54702450&547152&15841352\\
 6 &-29024768&-50085&-5678125\\
 7 &13034079&0&1016467\\
 8 &-4024121&0&0\\
 9 &607831&0&0
\end{array}
\]

We have \(P(0)=0\), \(P(1)=Q(0)=1\), and \(Q(1)=1965763323/10^9\). The Taylor bounds following \cref{eq:tree-two} give
\[
 D_0=\frac{196576545}{10^8}<D<\frac{196576546}{10^8},
 \qquad V'(a)<K=\frac{275430900}{10^8}.
\]
In particular \(Q(1)<D\), and the upper bound on \(D\) gives \(4D/(2D-1)>2.682237\).

For the inverse bound let \(T(x)=\sum_{j=0}^{12}y_jx^j/j!\) with \(y_0=1\), \(y_1=2\), \(y_{j+2}=2y_{j+1}-2y_j\). By \cref{eq:tree-two}, \(|V^{(j)}(x)|\le\sqrt2 e^{1/2}2^{j/2}\le4\cdot2^j\) on \([0,1/2]\). Hence \(|V(x)-T(x)|\le4/13!\) there. We verify below that \(0\le J\le1/2\) and \(T(J(x))-1-x\ge4/13!\). Since \(V'(x)>0\) on \([0,1]\), these inequalities give the stated inverse bound.

Write \(A_j(y)=\int_0^y J(x)^j\,dx\) for \(j=1,2\), and \(q=[F(t)-1]_+\). The recognition time \(\sigma(x)\) is zero for \(x\le1\), and it is \(V^{-1}(x)\le J(x-1)\) for \(1<x\le F(t)\). Replacing \(\sigma(x)\) by a larger number decreases \(R_t(x)\). Expanding \(1-(1-t+\sigma(x))^2=2t-t^2-2(1-t)\sigma(x)-\sigma(x)^2\) gives
\[
 \int_0^{F(t)} R_t(x)\,dx\ge
 (2t-t^2)F(t)-2(1-t)A_1(q)-A_2(q) .
\]
Subtract from this last expression
\[
 K(t-a)-D_0(t-a)^2+2\int_a^t(1-t+u)F(u)\,du
\]
and denote the difference by \(G(t)\). Since \(V'(a)<K\) and \(D_0<D\), the subtracted expression is at least the right side of \cref{eq:window-check}. It therefore suffices to prove \(G\ge0\) on \([a,1]\).

All remaining claims are inequalities for polynomials on \([0,1]\) with rational coefficients. We check them by expansion in the Bernstein basis. For \(L(x)=\sum_{j=0}^n l_jx^j\) put
\[
 B_i(L)=\sum_{j=0}^i\frac{\binom ij}{\binom nj}l_j .
\]
By the binomial theorem \(L(x)=\sum_{i=0}^n B_i(L)\binom ni x^i(1-x)^{n-i}\), so \(L\) lies between the least and greatest \(B_i(L)\) on \([0,1]\). The following lower bounds hold for every \(0\le i\le n\).
\[
\begin{array}{l|r|r}
 L(x)& n & B_i(L)\ \text{at least}\\ \hline
 P'(x)&8&4/5\\
 Q'(x)&5&9/10\\
 J(x)&7&0\\
 1/2-J(x)&7&1/13\\
 T(J(x))-1-x-4/13!&84&9/10^8\\
 G(a+(b-a)x)/x&10&2/10^7\\
 G(b+(1-b)x)&90&5/10^7
\end{array}
\]
The first two rows show that \(F\) is increasing, so in the last two rows \(q\) is zero and \(Q(x)-1\), respectively. The polynomial \(G(a+(b-a)x)\) vanishes at \(x=0\) and we divide out that factor. For the last two rows we need the integral of \(F\) in \(G\) as a polynomial. Consider a piece of length \(h\) that starts at \(l\), with \(F(l+hy)=\sum_j c_j y^j\), and let \(t=l+hx\). Substituting \(u=l+hy\), so that \(1-t+u=1-h(x-y)\), gives
\[
 2\int_l^t(1-t+u)F(u)\,du=
 2h\sum_j c_j\left(\frac{x^{j+1}}{j+1}-\frac{h x^{j+2}}{(j+1)(j+2)}\right).
\]
Write \([x^j]\) for the extraction of a coefficient. For \(t\ge b\) the first piece contributes in addition
\[
 2\int_a^b(1-t+u)F(u)\,du=2(b-a)\sum_j [x^j]P(x)\left(\frac{1-t+a}{j+1}+\frac{b-a}{j+2}\right).
\]
In the row before the last one, the first coefficient \(B_0\) is
\[
 (2a-a^2)\frac{1230234599}{10^9}-K(b-a)>\frac5{10^7}.
\]
For the last row, the coefficient of \(y^{j+1}\) is \(([x^j]J(x))/(j+1)\) in \(A_1(y)\) and \(([x^j]J(x)^2)/(j+1)\) in \(A_2(y)\), and we substitute \(y=Q(x)-1\).

The table shows that \(G\ge0\) on both pieces, so \cref{eq:window-check} and hence \cref{eq:window-time} hold for all \(t\). The function \(W\) is continuous and increasing with \(W(0)=1\), and \(W(1)=D+Q(1)<2D\). It therefore satisfies the hypotheses of \cref{lem:window}, and \cref{lem:window-least} gives \(D_\circ\le D\).
\end{proof}

\section{Proof of \texorpdfstring{\cref{lem:ns-smooth}}{the lemma} on the smoothed objective}\label{app:smooth}

The proof adapts the smoothing argument of \citet[Lemma~3.2]{Von13}.

\begin{proof}[Proof of \cref{lem:ns-smooth}]
The function \(B\) interpolates between \(F\) and \(H\), which agree in value and first derivatives at the center point. We first check the second derivatives of the two
functions, then bound their difference, and finally choose the interpolation.

Each summand of \(F\) is affine in \(a\) and in \(y_i\) and concave in \(t_i\). Its mixed partial derivatives are nonpositive. For \(i=1\) the first derivatives in \(a,t_1,y_1\) are
\[
 e^{-t_1}(1-y_1),\qquad(1-a)e^{-t_1}(1-y_1),\qquad
 \lambda-1+(1-a)e^{-t_1},
\]
and each of them is nonincreasing in \(a\), \(t_1\), and \(y_1\). The other
colors have the same form with \(a=0\).
For \(H\) let \(x=\bar t+a/q\). The derivatives are \(e^{-x}(1-\bar y)\) in
\(a\) and in each \(t_i\), and \(\lambda-1+e^{-x}\) in each \(y_i\). They are
nonincreasing in every coordinate.
Let \(J=F-H\). At \((0,\bar t\mathbf 1,\bar y\mathbf 1)\) both functions equal \(q(1-e^{-\bar t})(1-\bar y)+q\lambda\bar y\).
Their derivatives in \(a\) and each \(t_i\) are
\(e^{-\bar t}(1-\bar y)\), and those in each \(y_i\) are
\(\lambda-1+e^{-\bar t}\), as the preceding formulas show at
\(a=0,t_i=\bar t,y_i=\bar y\). Thus \(J\) and its gradient vanish there. The squared distance to this point is \(D\). If \(z\le1/4\),
then \(|t_i-\bar t|\le\sqrt D\le(1+\bar t)/2\), so
every \(t_i\) on the segment to this point is at least
\((\bar t-1)/2\). The mean \(\bar t\) is constant along this segment. Each nonzero second derivative of \(F,H\)
contains an exponential factor \(e^{-t_i}\) or \(e^{-\bar t-a/q}\).
Thus on the segment their absolute values are bounded by
\(4e\exp(-\bar t/2)\). Integrating along the segment gives
\[
 |J|\le C_q D e^{-\bar t/2},\qquad
 |\partial_i J|\le C_q\sqrt D e^{-\bar t/2}
\]
for a constant depending only on \(q\), where indices of partial
derivatives range over all coordinates. We allow \(C_q\) to increase
in the following estimates.

For the interpolation, let \(\psi\) be zero on \([0,1/2]\), one on \([1,\infty)\), and
\(10v^3-15v^4+6v^5\) between them, with \(v=2x-1\) at argument \(x\). This polynomial has derivative \(30v^2(1-v)^2\), and its first
two derivatives vanish at zero and one. Hence \(\psi\) is twice continuously differentiable and nondecreasing. For a positive integer \(K\) set
\[
 \theta(z)=\frac1K\sum_{j=0}^{K-1}\psi(4\cdot 2^jz).
\]
This function vanishes for \(z\le 2^{-K}/4\) and equals one for
\(z\ge1/4\). At most one summand has a nonzero first or second
derivative at each \(z\), since \(\psi'\) lives on \([1/2,1]\) and the
arguments differ by powers of two. For the active index \(4\cdot2^jz\le1\), so
\(z\cdot4\cdot2^j|\psi'|\) and \(z^2(4\cdot2^j)^2|\psi''|\) are bounded.
Therefore
\(z|\theta'(z)|+z^2|\theta''(z)|\le C_q/K\).
For \(0<z\le1/4\), differentiating \(D/(1+\bar t)^2\) gives
\[
 |\partial_i z|\le C_q z/\sqrt D,\qquad
 |\partial_{ij}z|\le C_q z/D.
\]
These bounds use \(|\partial_i D|\le2\sqrt D\), \(|\partial_{ij}D|\le2\)
and \(\sqrt D\le(1+\bar t)/2\).
To see the first bound, \(\partial_iz\) is
\(\partial_iD/(1+\bar t)^2\) minus \(2D\,\partial_i\bar t/(1+\bar t)^3\). The two
terms are at most \(2z/\sqrt D\) and \(2z/(1+\bar t)\le z/\sqrt D\). For the second,
\(\bar t\) is linear, so
\[
 \partial_{ij}z=\frac{\partial_{ij}D}{(1+\bar t)^2}
 -\frac{2(\partial_iD\,\partial_j\bar t+\partial_jD\,\partial_i\bar t)}{(1+\bar t)^3}
 +\frac{6D\,\partial_i\bar t\,\partial_j\bar t}{(1+\bar t)^4}.
\]
Since \(0\le\partial_i\bar t\le1\) and \(1+\bar t\ge2\sqrt D\), the three terms are at most
\(2z/D\), \(4z/D\), and \(3z/(2D)\) in absolute value.
By the chain rule
\(\partial_i\theta=\theta'\partial_iz\) and
\(\partial_{ij}\theta=\theta''\partial_iz\,\partial_jz+\theta'\partial_{ij}z\).
Consequently the first and second partial derivatives of the
composite function \(\theta(z)\) have absolute values at most
\(C_q/(K\sqrt D)\) and \(C_q/(KD)\), respectively.

Let \(B=H+\theta(z)J+\eta U/(1+U)\). Then \(H+\theta J=(1-\theta)H+\theta F\) lies between \(F\) and
\(H\), and its second derivatives are
\[
 (1-\theta)\partial_{ij}H+\theta\,\partial_{ij}F
 +\partial_i\theta\,\partial_jJ+\partial_j\theta\,\partial_iJ
 +J\,\partial_{ij}\theta .
\]
The terms without
derivatives of \(\theta\) form a convex combination of the
corresponding derivatives of \(H,F\), which are nonpositive. The remaining three terms
are bounded in total absolute value by \(C_q e^{-\bar t/2}/K\),
by the bounds on \(J\) and its first derivatives. They vanish
where \(\theta\) is constant. Since \(U\le1+q+q\bar t\),
we may choose \(K\) depending only on \(q,\eta\) so that the error
is at most \(\eta/(1+U)^3\) everywhere. This is possible because
\((2+q+q\bar t)^3e^{-\bar t/2}\) is bounded in terms of \(q\). The last summand of \(B\)
contributes \(-2\eta/(1+U)^3\) to every second derivative.
This proves the lemma with \(\tau=2^{-K}/4\).
\end{proof}

\setlength{\bibsep}{3pt plus 1pt minus 1pt}
\bibliography{references}

\end{document}